\documentclass[12pt]{article}

\usepackage[height=8.85in,width=6.45in]{geometry}

\usepackage[svgnames]{xcolor}
\usepackage[colorlinks,citecolor=DarkGreen,linkcolor=FireBrick,linktocpage,pagebackref,unicode]{hyperref} 

\usepackage{amsmath,amsfonts,amssymb,amsthm}
\usepackage{mathtools}
\usepackage{mathrsfs}
\usepackage{bm}
\usepackage{cancel}
\usepackage{dsfont}
\usepackage{siunitx}

\usepackage{array}
\usepackage{float}

\usepackage{booktabs}
\usepackage{longtable}
\usepackage{multirow}
\usepackage{hhline}
\usepackage{caption}
\usepackage{subcaption}

\usepackage{graphicx}
\usepackage{pdflscape}
\usepackage{tikz}
\usepackage{tikz-3dplot}
\usepackage{contour}
\contourlength{1pt}

\usepackage{titlesec}
\usepackage{picture}

\usepackage{fancybox}
\usepackage{boites}
\usepackage{tcolorbox}
\tcbuselibrary{skins,theorems,breakable}

\usepackage{cite}

\usepackage{comment}

\usepackage{myalgebra}
\usepackage{mygeometry}
\usepackage{mymonoidalcat}
\usepackage{mytikzsetup}

\makeatletter %

\renewenvironment{proof}[1][\proofname]{\par
    \pushQED{\qed}%
    \normalfont \topsep6\p@\@plus6\p@\relax
    \trivlist
    \item[\hskip\labelsep
        \itshape
    \textbf{#1}]\ignorespaces
}{%
    \popQED\endtrivlist\@endpefalse
}
\makeatother %

\theoremstyle{remark}

\mathtoolsset{showonlyrefs=true}
\numberwithin{equation}{section}

\makeatletter
\@addtoreset{equation}{section}
\makeatother

\makeatletter
\newcommand{\tcboxtitlecounter}[1]{\csname thetcb@cnt@#1\endcsname}
\makeatother

\newtcolorbox[auto counter,number within=section]{myaxiom}[2][breakable]{%
colback=red!5!white,colframe=red!75!black,fonttitle=\bfseries,
title={Axiom~\tcboxtitlecounter{myaxiom}: #2},#1}

\newtcolorbox[auto counter,number within=section]{myaxiomph}[2][breakable]{%
colback=red!5!white,colframe=red!75!black,fonttitle=\bfseries,
title={Axiom${}^{\text{ph}}$~\tcboxtitlecounter{myaxiomph}: #2},#1}

\newtcolorbox[auto counter,number within=section]{myassump}[2][breakable]{%
colback=red!5!white,colframe=red!75!black,fonttitle=\bfseries,
title={Assumption~\tcboxtitlecounter{myassump}: #2},#1}

\newtcolorbox[auto counter,number within=section]{myassumpph}[2][breakable]{%
colback=red!5!white,colframe=red!75!black,fonttitle=\bfseries,
title={Assumption${}^{\text{ph}}$~\tcboxtitlecounter{myassumpph}: #2},#1}

\newtcolorbox[auto counter,number within=section]{mytheo}[2][breakable]{%
colback=blue!5!white,colframe=blue!75!black,fonttitle=\bfseries,
title={Theorem~\tcboxtitlecounter{mytheo}: #2},#1}

\newtcolorbox[auto counter,number within=section]{mytheoph}[2][breakable]{%
colback=blue!5!white,colframe=blue!75!black,fonttitle=\bfseries,
title={Theorem${}^{\text{ph}}$~\tcboxtitlecounter{mytheoph}: #2},#1}

\newtcolorbox[auto counter,number within=section]{myprop}[2][breakable]{%
colback=blue!5!white,colframe=blue!75!black,fonttitle=\bfseries,
title={Proposition~\tcboxtitlecounter{myprop}: #2},#1}

\newtcolorbox[auto counter,number within=section]{mypropph}[2][breakable]{%
colback=blue!5!white,colframe=blue!75!black,fonttitle=\bfseries,
title={Proposition${}^{\text{ph}}$~\tcboxtitlecounter{mypropph}: #2},#1}

\newtcolorbox[auto counter,number within=section]{mylem}[2][breakable]{%
colback=blue!5!white,colframe=blue!75!black,fonttitle=\bfseries,
title={Lemma~\tcboxtitlecounter{mylem}: #2},#1}

\newtcolorbox[auto counter,number within=section]{mydef}[2][breakable]{%
colback=green!5!white,colframe=green!75!black,fonttitle=\bfseries,
title={Definition~\tcboxtitlecounter{mydef}: #2},#1}

\newtcolorbox[auto counter,number within=section]{mydefph}[2][breakable]{%
colback=green!5!white,colframe=green!75!black,fonttitle=\bfseries,
title={Definition${}^{\text{ph}}$~\tcboxtitlecounter{mydefph}: #2},#1}

\newtcolorbox[auto counter,number within=section]{myconj}[2][breakable]{%
colback=LightSkyBlue!5!white,colframe=Crimson!75!black,fonttitle=\bfseries,
title={Conjecture~\tcboxtitlecounter{myconj}: #2},#1}

\newtcolorbox[auto counter,number within=section]{myconjph}[2][breakable]{%
colback=LightSkyBlue!5!white,colframe=Crimson!75!black,fonttitle=\bfseries,
title={Conjecture${}^{\text{ph}}$~\tcboxtitlecounter{myconjph}: #2},#1}

\newtcolorbox[use counter from=mytheo]{mycol}[2][breakable]{%
fonttitle=\bfseries,enhanced,
attach boxed title to top left=
{xshift=-2mm,yshift=-2mm},
title={Corollary~\tcboxtitlecounter{mycol}: #2},#1}

\newtcolorbox{marker}[1][breakable]{enhanced,
  	before skip=2mm,after skip=3mm,
  	boxrule=0.4pt,left=5mm,right=2mm,top=1mm,bottom=1mm,
  	colback=yellow!50,
  	colframe=yellow!20!black,
  	sharp corners,rounded corners=southeast,arc is angular,arc=3mm,
  	underlay={%
  	  	\path[fill=tcbcolback!80!black] ([yshift=3mm]interior.south east)--++(-0.4,-0.1)--++(0.1,-0.2);
  	  	\path[draw=tcbcolframe,shorten <=-0.05mm,shorten >=-0.05mm] ([yshift=3mm]interior.south east)--++(-0.4,-0.1)--++(0.1,-0.2);
  	  	\path[fill=yellow!50!black,draw=none] (interior.south west) rectangle node[white]{\Huge\bfseries !} ([xshift=4mm]interior.north west);
  	  	},
  	drop fuzzy shadow,#1}

\newtcolorbox[auto counter, number within=section]{myexample}[2][]{
    breakable,
    empty,
    outer arc=0pt,
    arc=0pt,
    attach boxed title to top left,
    boxed title style={
        empty,
        left=-2mm,
        right=-2mm
    },
    coltitle=black,
    colframe=black,
    colback=white,
    fonttitle=\bfseries,
    title={Example~\tcboxtitlecounter{myexample}~#2},#1,
}
\newtcolorbox[auto counter, number within=section]{myremark}[2][]{
    breakable,
    empty,
    outer arc=0pt,
    arc=0pt,
    attach boxed title to top left,
    boxed title style={
        empty,
        left=-2mm,
        right=-2mm
    },
    coltitle=black,
    colframe=black,
    colback=white,
    fonttitle=\bfseries,
    title={\underline{\textit{Remark~\tcboxtitlecounter{myremark}}}~#2},#1,
}

\newcommand{\exref}[1]{\textbf{Example~\ref{#1}}}
\newcommand{\remref}[1]{\textit{Remark~\ref{#1}}}

\mathchardef\mhyphen="2D
\newcommand{\lto}{\longrightarrow}
\newcommand{\lmto}{\longmapsto}
\newcommand{\btl}{\blacktriangleleft}
\newcommand{\btr}{\blacktriangleright}

\usepackage{stmaryrd}

\newcommand{\mathfig}[2][]{%
  \mathord{\vcenter{\hbox{\includegraphics[#1]{#2}}}}%
}

\usepackage{subfiles}

\begin{document}
\title{Higher Algebra}

\begin{titlepage}
\begin{flushright}
RIKEN-iTHEMS-Report-26
\end{flushright}

\vskip 3cm

\begin{center}

{\Large \bfseries How to Build a Commuting Projector Model}

\vskip 1cm
Toshinori Pierre Takama$^{1}$, Andrea Grigoletto$^{2,3}$, Kantaro Ohmori$^{4}$
\vskip 1cm

\begin{tabular}{ll}
    & $^1$ \emph{Center for Gravitational Physics and Quantum Information,}
        \\
    & $\;$ \emph{Yukawa Institute for Theoretical Physics, Kyoto University, Kyoto 606-8502, Japan}
    \\
    & $^2$ \emph{Mathematics Institute, Uppsala University,
Box 480, SE-75106 Uppsala, Sweden}\\
    & $^3$ \emph{Center for Geometry and Physics, Uppsala University, Box 516, SE-75120 Uppsala, Sweden}\\
    & $^4$ \emph{RIKEN Center for Interdisciplinary Theoretical and Mathematical}\\ 
    & $\;$ \emph{Sciences (iTHEMS), RIKEN, Wako, Saitama 351-0198, Japan} 
\end{tabular}

\vskip 1cm

\end{center}

\noindent

Gapped phases of matter are captured in a remarkably compact way by higher categories.
However, a category is not yet a lattice model, so to write one down, further microscopic choices are needed.
Gaiotto and Johnson-Freyd argued that, whenever a gapped boundary exists, a condensation from the vacuum provides such choices by reducing the phase to a network of phases of one dimension lower. 
By repeating the procedure until the network dissolves into $(0+1)$-dimensional systems, that is vector spaces, we turn the categorical description into an explicit commuting projector Hamiltonian, acting on a tensor product of local vector spaces.
Geometrically, each step punches holes in the phase, i.e. regions of vacuum surrounded by a gapped boundary, and the local terms of the Hamiltonian then fill the holes and punch them again.
We work out these sequences of condensations to describe commuting projector Hamiltonians in $(1+1)$ and $(2+1)$ dimensions.
In $(1+1)$ dimensions, we classify all the condensations from the vacuum and solve the resulting models exactly.
The algebras which define them need not have a unit, and we show that the phase can nevertheless always be recovered, by a non-unital version of the Tannakian reconstruction.
In $(2+1)$ dimensions, the Levin--Wen string-net model and Kitaev's quantum double model arise from the same construction and differ only in the second condensation.
Moreover, we obtain an explicit plaquette operator on the framed plane for every fusion category, including those without any pivotal structure, which were discovered only recently and are beyond the reach of the original string-net construction.

\end{titlepage}

\setcounter{tocdepth}{2}
\tableofcontents

\newpage

\section{Introduction}

\subsection{For physicists}

\paragraph{Topological orders and lattice models.}
Topological orders, such as fractional quantum Hall states, are gapped phases of matter that exhibit a set of interconnected quantum phenomena: long-range entanglement, anyonic excitations, and edge modes~\cite{Wen1990rigid,ChenGuWen2010,Wen2017zoo}.
A remarkable development is that topological orders are classified in terms of category theory~\cite{Kitaev2006anyons,KongWen2014braidedfusioncategoriesgravitational,Theo2022}. At first glance this mathematical theory might look highly abstract,  but it turns out to be well suited to describing physics such as topological order.

A prominent case where this relation is well established is that of $(2+1)$-dimensional non-chiral topological orders. The categorical data, a fusion category, provide both a macroscopic characterization of the phase, and a microscopic construction, the Levin--Wen string-net model~\cite{LevinWen2004}. In addition, an alternative microscopic construction is often available: Kitaev's quantum double model~\cite{Kitaev2003} and its generalizations, e.g.~\cite{BMCA2013hierarchy,Meusburger2017kitaev}.
Both models are constructed from given algebraic data.
The phase does not determine these data uniquely, since a microscopic construction needs more information than the phase contains.
In this paper we start from the phase itself: what else do we have to choose in order to obtain a lattice model, and which choices lead to these two models?

\paragraph{Condensations.}
An answer at a mesoscopic level was given by Gaiotto and Johnson-Freyd~\cite[Section~2.4]{gaiotto2025condensationshighercategories}, in terms of condensation algebras.
A condensation algebra $A$ in a topological phase is a collection of excitations in the phase whose condensation defines a new phase and a gapped interface between the original phase and the new phase~\cite{kong2014anyon,KZZZ2024condensation}.
We write
\begin{equation}
    \text{original phase} \lcond \text{new phase} 
\end{equation}
and say that the original phase is condensed onto the new phase.
The familiar example is anyon condensation~\cite{BaisSlingerland2009condensate,kong2014anyon,Burnell2018condensation}, where the original phase is a nontrivial topological order.

In particular, taking the original phase to be the trivial phase, i.e.\ the vacuum, this provides a prescription for obtaining a nontrivial phase out of tensor product states.
This is the only case considered in this paper: every arrow starts from a trivial vacuum. We denote the vacuum in $d$ space dimensions by $\nVecC{d}$ and the phase that we want to realize by $\mathcal{C}$, and call the latter the target phase:
\begin{align}
    \nVecC{d} \lcond \Cat{C}.
    \label{eq:intro-vacuum-to-C}
\end{align}
While the trivial vacuum has no anyons, it can still support lower-dimensional gapped phases on a subspace. For example, starting from a $(2+1)$-dimensional Ising spin system in the disordered phase, making the ferromagnetic coupling strong along a line yields a wall of a nontrivial $(1+1)$-dimensional phase, with two vacua, inside the trivial $(2+1)$-dimensional phase.
Therefore, we can condense a nested network of such lower-dimensional phases: walls, the junctions where walls meet, and so on.
The condensation algebra $A$ in $\nVecC{d}$ encodes precisely the data necessary to construct such a network, with relations which guarantee that the detailed shape of the network does not matter. 
The junctions are an essential part of these data: if the junctions of the Ising walls above require all the walls to be in the same vacuum, the condensation gives the ordered phase of the $(2+1)$-dimensional Ising model; if instead they require an even number of walls to be in the second vacuum, it gives, in the simplest case, the toric code.

Section 2.4 of \cite{gaiotto2025condensationshighercategories}
describes how this procedure can be interpreted as a commuting projector Hamiltonian system.
Indeed, their definition of a condensation is a categorical analogue of an idempotent, or a projection $P=P^2$: the original phase is in the role of the space on which $P$ acts, and the new phase in the role of its image.
Relating it to a commuting projector Hamiltonian is therefore natural.
They call the result a ``topological effective description'': the Hamiltonian is defined recursively on the network of defects in the trivial phase, and not yet in terms of local vector spaces and matrix elements.
In $(2+1)$ dimensions, Mulevi\v{c}ius, Runkel and Vo\ss~\cite{MRV2023internallevinwenmodels} construct explicit commuting projector models from an algebraic datum of this kind, called an orbifold datum, and both the string-net and the quantum double models are among their examples.
There the datum is given, and the new phase is computed from it; here we start from the phase and choose the data step by step.
Freed, Hopkins and Teleman~\cite{FHT2025discretequantumsystemstopological} start from a topological field theory with defects, and their state spaces are in general not tensor products.
We compare with these works in more detail in the paragraph ``Relation to previous work'' below.

\begin{figure}[htbp]
    \centering
    \includegraphics[width=\linewidth]{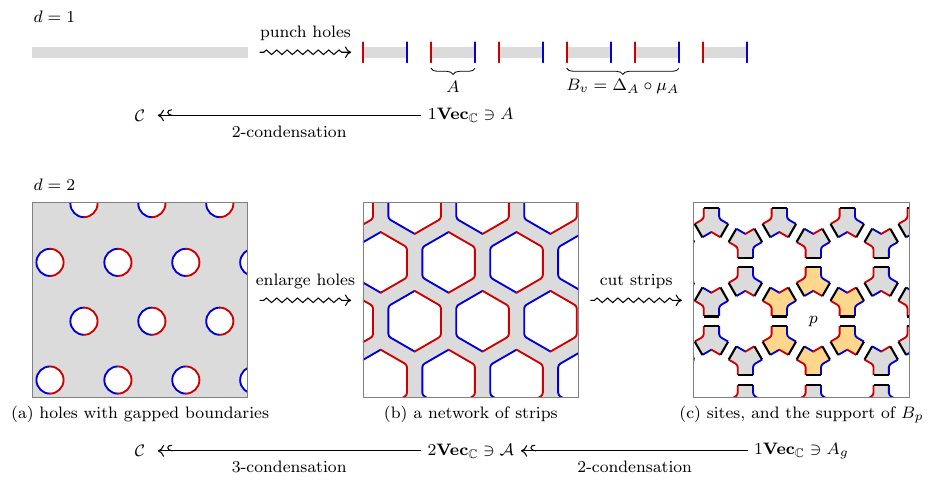}
    \caption{
    The procedure of punching holes. Each picture is a time slice.
    The phase is gray and the vacuum is white.
    The squiggly arrows are the operations on the phase.
    The condensation arrows below them go in the opposite direction, from the vacuum with a condensation algebra to the phase.
    The two sides of a hole carry the two boundary conditions of the condensation (blue and red, as in the figures of the main text); in the unital case the two are adjoint to each other.
    For $d=1$, each segment between two holes is a site with the vector space $A$, and the local term $B_v$ fills and punches one hole.
    For $d=2$, enlarging the holes (a) leaves a network of strips (b), which is the network of the condensation algebra $\Cat{A}$.
    Each strip is itself a $(1+1)$-dimensional phase condensed from the vacuum by the algebra $A_g$, and cutting it (black) leaves one site at each vertex (c).
    The plaquette term $B_p$ acts on the six sites around the hole $p$.
    Figures~\ref{fig:intro-vertex-unzip} and~\ref{fig:intro-edge-unzip-plaquette} show the same steps in spacetime.
    }
    \label{fig:intro-physicists-holes}
\end{figure}

\paragraph{Punching holes.}
In this paper we make the construction of Gaiotto and Johnson-Freyd explicit, by repeating it until only vector spaces are left.
Our first input for realizing a $(d+1)$-dimensional topological order is a linear $d$-category $\mathcal{C}$, which should be regarded as the topological phase itself, or the corresponding continuum topological quantum field theory, that we aim to realize.\footnote{%
More precisely, $\Cat{C}$ describes the renormalization group fixed point of the phase. In the main text such a fixed point is called a gapped system, and a phase is a deformation class of systems (Remark~\ref{rem:iso-vs-phase}).}
The main procedure is to punch holes in the $d$-dimensional continuum space , so that only a thin neighborhood of a $(d-1)$-dimensional network is left (Figure~\ref{fig:intro-physicists-holes}); following ~\cite{AFT2014stratified}, we call this operation an ``unzip''.
Inside each hole is the vacuum, and at its boundary we specify a topological, i.e.\ gapped, boundary condition.
A hole can be punched and filled by local operations, and filling a hole right after punching it does nothing.
The boundary condition, together with the ``hole-collapsing projection'' that fills a hole and punches it again, is the data of the condensation \eqref{eq:intro-vacuum-to-C} from the vacuum onto the target phase (Remark~\ref{rem:punchHole}).
After enlarging the holes, what is left is the network of the condensation algebra in the vacuum, as in Figure~\ref{fig:intro-physicists-holes}(b).

This procedure gives a network of topological phases in $d-1$ space dimensions, together with the operation that reproduces the target phase, but not yet a microscopic lattice model when $d\ge 2$. 
We proceed by applying the procedure recursively to the network of phases: the condensation algebra of one step is in particular a phase in one dimension lower, and we take it as the target phase of the next step.

At the $k$-th step, for $1 \le k \le d$, we need to choose a gapped boundary condition for a gapped phase in $d-k+1$ space dimensions, i.e.\ a $(d-k+2)$-condensation from the trivial vacuum onto this phase. 
After the last step each remaining piece carries a vector space. The tensor product of these is the space of states (Remark~\ref{rem:tensor-product-states}), and the operations that fill and punch the holes give the local terms of the Hamiltonian.
With this iterated condensation data, which we call a sequence of condensations, we expect that a concrete lattice model can be constructed in any dimension. In this paper we carry out this program explicitly for $d=1$ and $d=2$.

\paragraph{(1+1) dimensions.}
For $d=1$, the iteration stops at the first step, $\nVecC{1}\lcond\Cat{C}$, and the whole data is a condensation algebra $A$ in $\nVecC{1}$, i.e.\ a vector space equipped with a multiplication $\mu_A$, a comultiplication $\Delta_A$, and suitable relations~\eqref{eq:1+1d-cond-alg}.
In terms of the holes, $A$ is the space of states on a segment between two holes, $\mu_A$ fills a hole, $\Delta_A$ punches one, and filling a hole right after punching it does nothing:
\begin{equation*}
    \vcenter{\hbox{\includegraphics{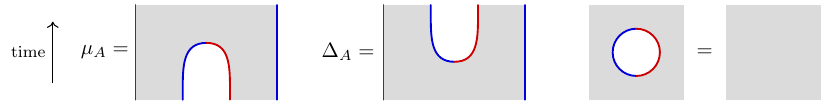}}}
\end{equation*}
The local term of the Hamiltonian at a hole $v$ is $1-B_v$, with the projector $B_v=\Delta_A\circ\mu_A$.

Let us first assume that $A$ has a unit.
The target phase itself then corresponds to the Morita class of $A$, or to a finite semisimple linear ($1$-)category $\Cat{C}$ with an equivalence
\begin{equation}
    \Cat{C} \simeq \RMod_{A}(\nVecC{1})
\end{equation}
to the category of $A$-modules.
This linear category $\Cat{C}$ records the gapped boundary conditions (objects) and the boundary-changing operators (morphisms).
More explicitly, an object $b$ of $\Cat{C}$ decomposes as
\begin{equation}
    b \cong \bigoplus_{s\in\Simp(\Cat{C})} n_s\, s,
\end{equation}
where the simple objects $s$ are the simple boundary conditions, one for each vacuum of the $(1+1)$-dimensional gapped phase.
In this dimension a (bosonic) gapped phase is classified by the number of its vacua (two for the Ising wall above), and correspondingly a finite semisimple linear category is specified by the number of its simple objects.

For a fixed $\Cat{C}$ such an $A$ is not unique.
Indeed, for any object of the form
\begin{equation}
    g \cong \bigoplus_{s\in\Simp(\Cat{C})} n_s\, s
    \qquad \text{with } n_s>0 \text{ for all } s,
\end{equation}
the algebra $A_g \coloneqq \End_{\Cat{C}}(g) \cong \bigoplus_s \mathrm{Mat}_{n_s}(\mathbb{C})$ satisfies $\Cat{C}\simeq\RMod_{A_g}(\nVecC{1})$, and every unital $A$ is of this form (Proposition~\ref{prop:1+1d-unit}).
This is a simple case of the Tannakian reconstruction (Theorem~\ref{thm:Tannakian} and Remark~\ref{rem:Tannakian-KarCat}), and $g$ is called a generator of $\Cat{C}$.
One can regard a generator as a higher analogue of a basis of a vector space: a linear category is a ``higher'' vector space, and $g$ is a ``basis'', which is not unique.
In terms of the holes, $g$ is the boundary condition imposed on them, which is called the Dirichlet boundary in Section~\ref{subsec:gauging-viewpoint}; it has to contain every simple boundary condition at least once, so that no vacuum is lost.
For example, when $\Cat{C}$ has a single vacuum and $g$ consists of $n$ copies of the simple object, $A_g=\mathrm{Mat}_n(\mathbb{C})$.
A site then carries two legs, $\mathbb{C}^n\otimes(\mathbb{C}^n)^{*}$, and with the comultiplication $\Delta_A(E_{ij})=\frac{1}{n}\sum_{k}E_{ik}\otimes E_{kj}$ the local term $B_v$ is the projector onto the maximally entangled state of the two legs next to the hole $v$ (Example~\ref{ex:1+1d-unital}).

Once $A$ is picked, the rest of the story in this dimension is almost spelled out in the literature on state sums and matrix product states (MPS)~\cite{FHK1994lattice,KTY2017MPS,ShiozakiRyu2017MPS,Cirac2020MPS}.
What we add is the derivation by punching holes, in the same form as in $(2+1)$ dimensions below, and the case without a unit.

As noticed in~\cite{gaiotto2025condensationshighercategories}, a condensation algebra $A$ does not need to have a unit.\footnote{Physically, a unit of $A$ corresponds to a local projective measurement that does not affect the expectation value of any operator, in any vacuum, away from the measurement point.}
The boundary conditions on the two sides of a hole then need not be adjoint to each other.
Such an $A$ is not a direct sum of matrix algebras, but the construction goes through, and $\Cat{C}$ is recovered as the category of those $A$-modules that have a property called firmness (Theorem~\ref{thm:1+1d-reconstruction}).
The absence of a unit therefore does not change the phase; it only affects the lattice realization.
Every $A$-module describes a boundary in time, i.e.\ an MPS, and the firm ones are exactly those that also describe a boundary in space, which we regard as a sign of the emergent rotational symmetry of spacetime (Remark~\ref{rem:1+1d-rotation}).

\paragraph{$(2+1)$ dimensions.}
For $d=2$, the gapped phases $\Cat{C}$ that can be realized as a condensation from the trivial vacuum, $\nVecC{2}\lcond\Cat{C}$, are classified by Morita classes of multifusion categories $\Cat{A}$~\cite{KitaevKong2012boundary,FSV2013boundary,DR2018fusion2categoriesstatesuminvariant,gaiotto2025condensationshighercategories}.\footnote{A condensation algebra in $\nVecC{2}$ need not have a unit. A multifusion category is one with a unit: the multifusion categories are the separable algebras in $\nVecC{2}$~\cite{Decoppet2023Morita}, and every separable algebra is a condensation algebra~\cite{Decoppet2023rigid}. Conversely, every condensation algebra in $\nVecC{2}$ is expected to be Morita equivalent to a multifusion category~\cite[Conjecture~3.3.5]{gaiotto2025condensationshighercategories}.}${}^{,}$\footnote{In a multifusion category the unit object need not be simple, which allows for phases with several vacua, such as the ordered phase of the Ising model. For simplicity we take $\Cat{A}$ to be a fusion category in the rest of this subsection.}
This class of phases is called non-chiral.
Remembering the Morita class of $\Cat{A}$ is equivalent to remembering the (equivalence class of the) linear $2$-category $\Cat{C}$ of $\Cat{A}$-module categories:
\begin{align}
    \Cat{C}\simeq\RMod_{\Cat{A}}(\nVecC{2}).
    \label{eq:intro-C-ModA}
\end{align}
In other words, this linear $2$-category $\Cat{C}$ records the gapped boundary conditions (objects), the interfaces between them ($1$-morphisms), and the interface-changing operators ($2$-morphisms).

Note that the $2$-category $\Cat{C}$ of boundary conditions does not necessarily specify uniquely an $\Cat{A}$ that satisfies~\eqref{eq:intro-C-ModA}.\footnote{Even once $\Cat{A}$ is specified, the equivalence~\eqref{eq:intro-C-ModA} might not be unique. For the toric code, $\Cat{A}=\mathrm{Vec}_{\mathbb{Z}_2}$, there are two distinct equivalences, corresponding to the electric and the magnetic boundary conditions.}
Thus choosing $\Cat{A}$ amounts to choosing, together with the bulk phase, a boundary condition, which we call the Dirichlet boundary condition as in Section~\ref{subsec:gauging-viewpoint}; it is the regular module $\Cat{A}_{\Cat{A}}$, and its boundary excitations form $\Cat{A}$.
This is the same structure as in $(1+1)$ dimensions, one level higher: the Dirichlet boundary condition plays the role of the generator $g$, and $\Cat{A}$, the category of its endomorphisms, that of the algebra $A_g$.

This additional choice of a boundary condition is exactly what the first step needs: we punch holes in the surface and impose the Dirichlet boundary condition on each of them.
This gives the $3$-condensation $\nVecC{2}\lcond\Cat{C}$, whose condensation algebra is $\Cat{A}$.

After the first step we get a network of $(1+1)$-dimensional gapped phases on the $1$-skeleton of the punched surface, which is a honeycomb lattice in Figure~\ref{fig:intro-physicists-holes}(b).
Each edge of the graph carries the $(1+1)$-dimensional phase that corresponds to $\Cat{A}$ as a linear $1$-category, i.e.\ forgetting the tensor structure $\otimes$, while the junctions of the graph record the tensor structure.
This phase has one vacuum for each simple object of $\Cat{A}$ (two for the toric code); these are the string types of the string-net model.

Then, to go down to a lattice model, we iterate what we have done in $(1+1)$ dimensions, now with $\Cat{A}$ as the target phase.
That is, we choose a generator $g$ of $\Cat{A}$ as a linear category, which gives a $2$-condensation $\nVecC{1}\lcond\Cat{A}$, and decompose each $(1+1)$-dimensional phase as in the commuting projector model based on $A_g=\End_{\Cat{A}}(g)$: we cut every edge of the graph and impose $g$ on the cuts.
One piece remains at each vertex of the honeycomb lattice.
It carries the vector space $\Hom{\Cat{A}}(g,\, g\otimes g)$ at one kind of vertex and $\Hom{\Cat{A}}(g\otimes g,\, g)$ at the other, and the space of states is the tensor product of these.
The plaquette term $B_p$ acts on the six sites around a hole $p$, shaded in Figure~\ref{fig:intro-physicists-holes}(c).
It first bridges the six cuts around $p$, which brings us back to (b) near $p$; then it fills the hole and punches it again; finally it cuts the six edges again.
These three steps are drawn in spacetime, from bottom to top, in Figure~\ref{fig:intro-edge-unzip-plaquette}(b).
The $B_p$ are commuting projectors: filling after punching does nothing, for the holes and for the cuts alike, and operations at different places can be exchanged.
The Hamiltonian is $H_{\text{tot}}=\sum_p(1-B_p)$, and we compute $B_p$ explicitly (Section~\ref{sec:Bp-general} and Theorem~\ref{thm:Bp-multifus-simple}).

\paragraph{Levin--Wen and quantum double models.}
An obvious choice of the generator, which works for any $\Cat{A}$, is
\begin{equation}
    g=\bigoplus_{a\in\Simp(\Cat{A})} a,
\end{equation}
for which $A_g\cong\bigoplus_{a}\mathbb{C}$ is commutative.
With this choice we recover the Levin--Wen string-net model (Section~\ref{subsec:LevinWen}), with one difference in the presentation.
In the string-net model each edge carries one label $a\in\Simp(\Cat{A})$.
Here each edge has been cut into two halves, and each half carries its own label.
That the two labels agree is not imposed on the space of states; instead it is a part of $B_p$, which vanishes unless the two labels agree on each of the six edges around $p$.
When they agree, $B_p$ is the plaquette operator of the string-net model, in the form given for pivotal $\Cat{A}$ in~\cite{Runkel2020nonspherical} (Theorem~\ref{thm:LW-sitewise-intertwiner}).

On the other hand, when $\Cat{A}$ is equivalent, as a fusion category, to the category of right modules of a finite-dimensional semisimple Hopf algebra $H$, for example a group algebra, it is also natural to take $g=H$, regarded as a right module over itself.
It contains each simple module $a$ as many times as its dimension $d_a$,
\begin{equation}
    g\cong\bigoplus_{a\in\Simp(\Cat{A})} d_a\, a,
\end{equation}
and its endomorphisms are the left multiplications by the elements of $H$, so that $A_g=\End_{\Cat{A}}(g)\cong H$ as an algebra.
In this case we recover Kitaev's quantum double model, in the form of~\cite{Meusburger2017kitaev}, on the honeycomb lattice with each edge subdivided once (Section~\ref{sec:quantum-double-condensations}).
Our space of states is the subspace of Kitaev's on which the Gauss law holds at the trivalent vertices, and our $B_p$ is Kitaev's plaquette operator times the Gauss law projectors at the six new vertices around $p$ (Theorem~\ref{thm:qd-sitewise-intertwiner}).
For finite groups, an explicit map between the two models is known~\cite{Buerschaper2009QDtoLW}; in our context, they differ only in the choice of $g$ and the corresponding 2-condensation data.

\paragraph{Summary.}
We can now answer the question raised at the beginning.
What we have to choose, in addition to the phase, is a sequence of condensations from the trivial vacuum, one for each dimension.
The first one is the condensation of Gaiotto and Johnson-Freyd, which turns the phase into a network of phases in one dimension lower.
We apply the same step again to the phases on the network, and each step lowers the dimension by one.
At the end we obtain vector spaces and linear maps, and the abstract condensation has cut down to a concrete lattice model: a tensor product of local vector spaces, with a commuting projector Hamiltonian that we can write down explicitly.

We carry this out for $d=1$ and $d=2$.
In $(2+1)$ dimensions there are two steps,
\begin{equation}
    \nVecC{2}\lcond\Cat{C}
    \qquad\text{and}\qquad
    \nVecC{1}\lcond\Cat{A}.
\end{equation}
The first is the choice of a gapped boundary condition of $\Cat{C}$, which gives the fusion category $\Cat{A}$, and the second is the choice of a generator $g$ of $\Cat{A}$.
We compute $B_p$ for every fusion category $\Cat{A}$ and every generator $g$, without using a pivotal structure on $\Cat{A}$.
The string-net model and the quantum double model come out as two special cases.
They share the first step and differ only in the second: they are the same phase written in two different ``bases''.

\paragraph{Scope.}
The construction applies to the phases that admit a gapped boundary.
In $(2+1)$ dimensions we work on the plane with a fixed framing, and we sketch the closed disk case; we do not discuss other surfaces or the ground state degeneracy.
The projectors are idempotent linear maps; we do not use an inner product, and Hermiticity would require additional structure.

\subsection{For mathematicians}

The cobordism hypothesis identifies a fully extended framed topological field theory in $(d+1)$ spacetime dimensions with a fully dualizable object of a symmetric monoidal $(d+1)$-category $\mathbb{T}_{d+1}$~\cite{BaezDolan1995cobordism,lurie2009classificationtopologicalfieldtheories}.
In our linear setting, $\mathbb{T}_{d+1}$ is built from higher linear categories, linear functors, and higher linear transformations.
Physically, its objects describe gapped quantum systems\footnote{Such a gapped system is effectively described by a fully extended framed TFT.  Physically, this is the case of gapped, framed, \emph{non-chiral} (a.k.a. \emph{anomaly-free}), \emph{renormalization group (RG) fixed point system}.} 
and its $k$-morphisms describe codimension-$k$ topological interfaces; composition describes fusion of interfaces, and the tensor product of $\mathbb{T}_{d+1}$ describes stacking of systems.
We seek a construction that represents a chosen object $\Cat{C}$ of $\mathbb{T}_{d+1}$ by an exactly solvable local lattice model, which consists of local vector spaces and commuting local operators on a lattice.
To construct such a lattice model it is not enough to choose an object $\mathcal{C}$ of $\mathbb{T}_{d+1}$; additional data are needed, on both the algebraic and the geometric side.

On the algebraic side, we need a \emph{sequence of condensations in the $(d+1)$-category $\mathbb{T}_{d+1}$ starting from its monoidal unit $1_{\mathbb{T}_{d+1}}$}.
Condensations are higher retracts~\cite{gaiotto2025condensationshighercategories,Theo2022}.
The first condensation is from $1_{\mathbb{T}_{d+1}}$ to $\Cat{C}$.
Gaiotto and Johnson-Freyd state that this condensation determines a commuting projector Hamiltonian system, which provides a mesoscopic ``topological effective description'' of the phase~\cite[Theorem~2.4.4]{gaiotto2025condensationshighercategories}.
This description is in terms of a network of defects in the trivial phase, labelled by objects and morphisms of $\mathbb{T}_{d}$.
To obtain a lattice model whose local degrees of freedom are objects of $\mathbb{T}_1=\mathrm{Vect}$, we need to specify further condensations in the successive endomorphism categories: a $k$-condensation for each $k=d,d-1,\ldots,2$.

\begin{figure}[H]
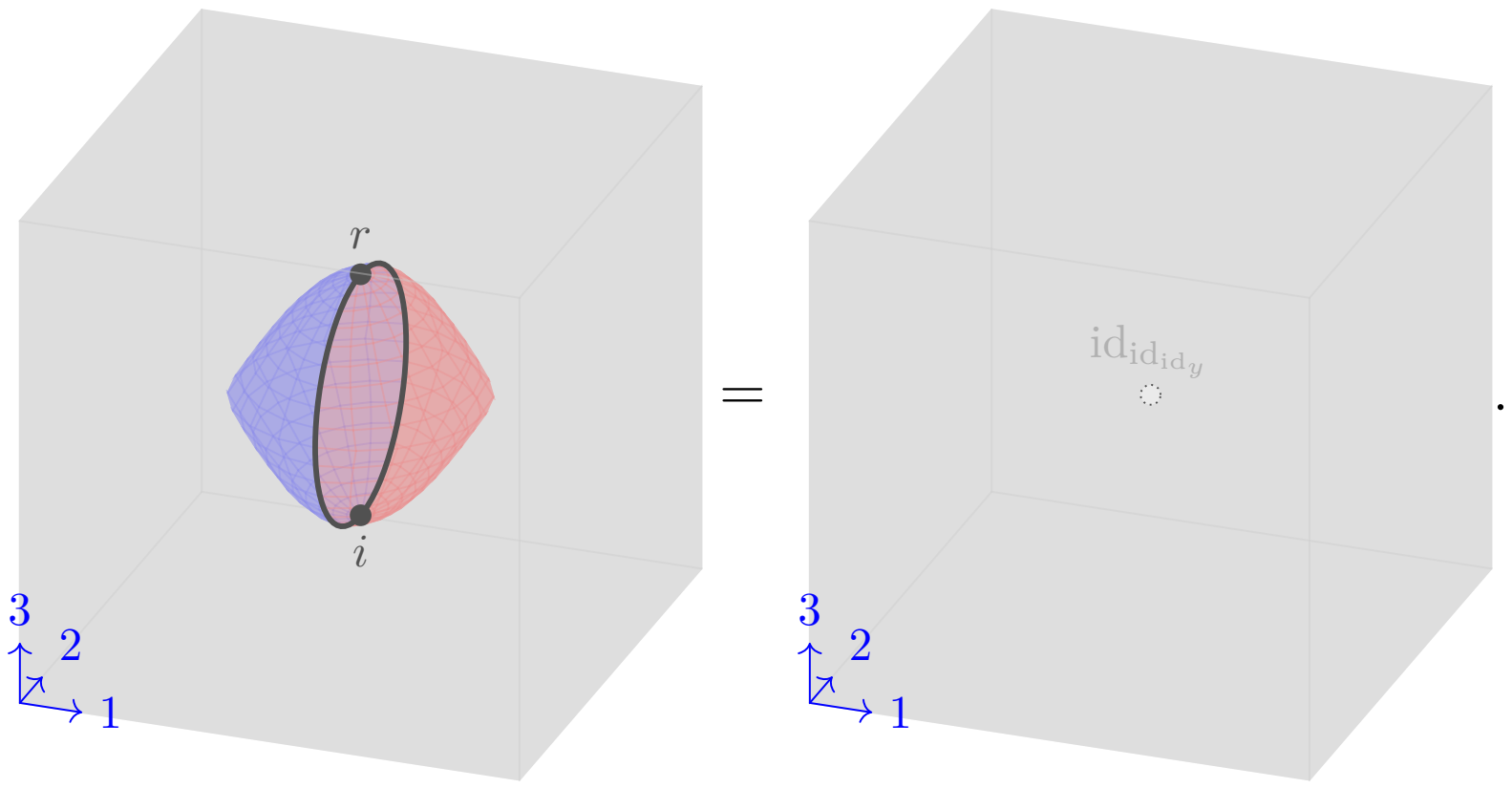

    \centering
    \begin{align}
        \mathfig[width=.3\linewidth]{./tikz/3d/out/3cond-punchHole.pdf}
        =
        \mathfig[width=.3\linewidth]{./tikz/3d/out/3cond-id.pdf}.
    \end{align}
    \caption{The graphical calculus of a 3-condensation $x \lcond y$. It performs a spherical blow-up along a point stratum colored by the identity 3-morphism $\Id_{\Id_{\Id_y}}$.}
    \label{fig:3-cond-punch-hole}
\end{figure}

On the geometric side, the additional input is a stratification of $\mathbb{R}^d$ with framing data compatible with the $(d+1)$-dimensional graphical calculus of $\mathbb{T}_{d+1}$.
Graphically, the $k$-condensation permits an \emph{unzip}~\cite{AFT2014stratified}, or spherical blow-up, of codimension-$k$ strata in the ambient diagram (Figure~\ref{fig:3-cond-punch-hole}).
A blow-up of the vertices and edges of a polygonal decomposition of a surface was used in~\cite{Davidovich2011statesums} to derive two-dimensional state sums from the cobordism hypothesis.
The proposed prescription applies these operations successively to separate a $\Cat{C}$-colored diagram into local pieces.
Identifying endomorphisms of the monoidal unit with linear categories of lower categorical levels allows the resulting components to be read as vector spaces, whose tensor product is the lattice state space.
Reconnecting and then separating the pieces near a plaquette defines the plaquette projection operator.
Thus the condensation sequence determines the local algebraic operations, while the stratification specifies how to assemble them.

In $(2+1)$ dimensions, we implement this prescription on a triangulated, $3$-framed plane.
The $3$-condensation unzips the vertices, and the $2$-condensation unzips the remaining edges.
The construction gives explicit local vector spaces and plaquette operators satisfying
\begin{align}
    (B_p)^2=B_p,
    \qquad B_pB_q=B_qB_p.
    \label{eq:intro-commuting-projectors}
\end{align}
These identities follow from the splitting equalities of the condensations and the functoriality of the composition in $\mathbb{T}_{d+1}$.
The construction uses no units for the induced condensation algebras, and no homotopy fixed point data, which would be needed to pass from the framed theory to another tangential structure, such as an orientation.
In particular, for a fusion category we obtain a Levin--Wen-type formula for $B_p$ on the framed plane without using a pivotal or spherical structure; fusion categories that admit no pivotal structure, to which the original Levin--Wen prescription does not apply, were recently found in \cite{LinZheng2026nopivotal,LWZ2026pivotalspherical}.
For special choices of the condensation data,  Theorem~\ref{thm:LW-sitewise-intertwiner} and Theorem~\ref{thm:qd-sitewise-intertwiner}  match our state space and $B_p$ with those of the usual Levin--Wen and quantum double models. We compare these results with \cite{MRV2023internallevinwenmodels,FHT2025discretequantumsystemstopological} in the paragraph ``Relation to previous work" below.
In $(1+1)$ dimensions the same prescription gives the fixed-point model of a special Frobenius algebra without unit or counit, and we recover $\Cat{C}$ as its category of firm modules (Theorem~\ref{thm:1+1d-reconstruction}).
The explicit constructions and comparisons in this paper concern $(1+1)$ and $(2+1)$ dimensions;
the prescription in general dimension and its relation to full dualizability are proposals.

\paragraph{The algebraic input.}
Our ambient $(d+1)$-category is $\mathbb{T}_{d+1} \coloneqq \nPrC{d}$, rather than a higher Morita category of $\mathbb{E}_1$-algebras in $\nPrC{(d-1)}$~\cite{JFS2015oplax}.
The higher presentable setting is developed in~\cite{stefanich2020presentableinftyncategories,Aoki2025nPr}; the recursive linear framework used here starts with the presentably symmetric monoidal category $\nPrC{0}=\VEC{\mathbb{C}}$ and takes
\begin{align}
    \nPrC{d}=\Mod_{\nPrC{(d-1)}}(\PrL).
\end{align}
For $d\geq1$, we denote its monoidal unit $\nPrC{(d-1)}$ by $\nVecC{d}$ and interpret it as the trivial vacuum.
The same notation is used for the vacuum in the small, condensation-complete formulation in $\nKarCatC{d}$ employed in the concrete graphical construction below.
The reduction process of categorical degrees relies on the equivalences for endomorphisms of the vacuum in Lemma~\ref{lem:StRing-Pr} and Remark~\ref{rem:KarCat-unit}:
\begin{align}
    \label{eq:End1}
    \End_{\nPrC{d}} (\nVecC{d}) \simeq \nVecC{d}.
\end{align}
These are the successive-level compatibility underlying the Stefanich-ring viewpoint discussed in~\cite{Scholze2026Gestalten}.

A $k$-condensation is a categorified version of a split surjection~\cite[Definition~2.1.1]{gaiotto2025condensationshighercategories}.
It consists of morphisms $f\colon x\to y$ and $g\colon y\to x$, together with a $(k-1)$-condensation from $fg$ to $\Id_y$; a $0$-condensation is an equality.
As introduced in \cite{gaiotto2025condensationshighercategories}, we write this set of data as $f\colon x \lcond y \opcolon g$.
Thus a $1$-condensation is an ordinary retraction, and the higher definition successively replaces its splitting equality by specified splitting higher morphisms.
For an object $\Cat{C}$ of the ambient $(d+1)$-category, the proposed algebraic input begins with
\begin{align}
    f^{(d+1)}\colon\nVecC{d}
    &\lcond\Cat{C}\opcolon g^{(d+1)},\\
    f^{(d)}\colon\Id_{\nVecC{d}}
    &\lcond g^{(d+1)}f^{(d+1)}\opcolon g^{(d)}.
\end{align}
The sequence continues in endomorphism categories until it reaches a $2$-condensation.
In particular, the later condensations refer to the composites produced at the preceding stage; they are not independent choices of retracts.
The $(d+1)$-condensation is internal to the $(d+1)$-category $\mathbb{T}_{d+1}$, and its succeeding $d$-condensation is internal to its endomorphism $d$-category $\End_{\mathbb{T}_{d+1}}(\nVecC{d}) \simeq \nVecC{d}$.
Iterative use of the equivalence \eqref{eq:End1} shows that the $k$-condensation at each stage is internal to the $k$-category $\nVecC{k}$.
The graphical meaning of a $k$-condensation as an \emph{unzip}~\cite{AFT2014stratified}, or spherical blow-up, of codimension-$k$ strata is explained in Remark~\ref{rem:punchHole}.

\begin{figure}[!htbp]
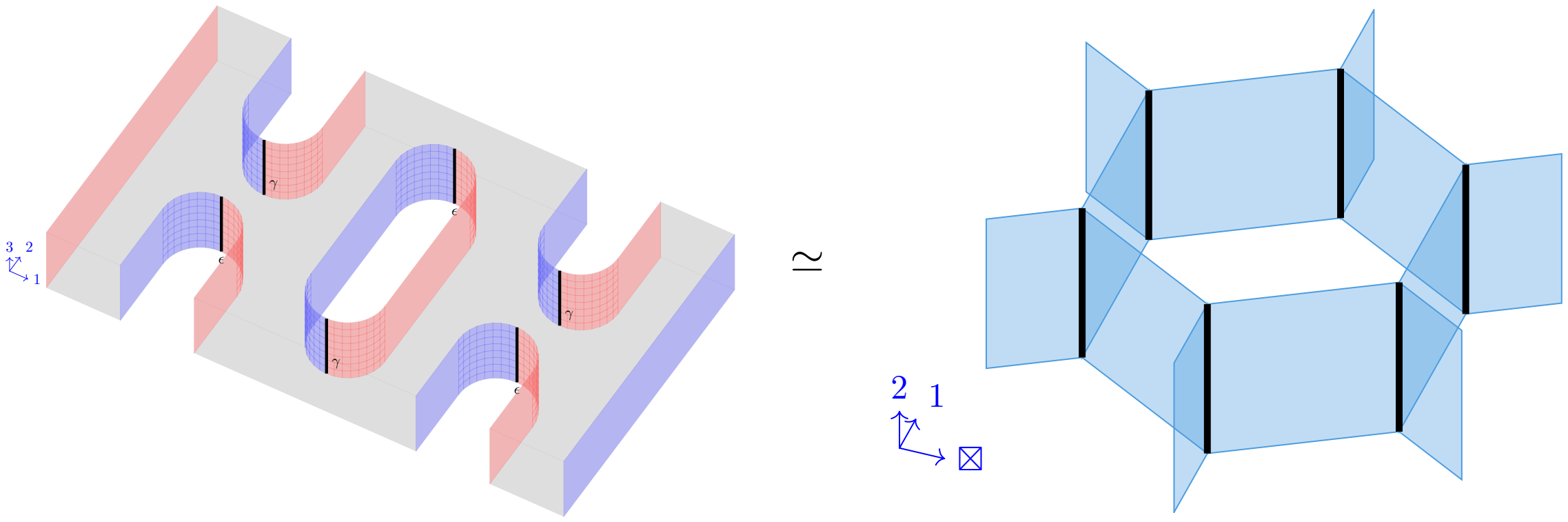

    \centering
    \begin{align*}
        \mathfig[width=.43\linewidth]{./tikz/3d/out/thick-hexagon.pdf}
        \quad\simeq\quad
        \mathfig[width=.40\linewidth]{./tikz/3d/out/shrinked-hexagon.pdf}
    \end{align*}
    \caption{
        Geometric de-categorification in $(2+1)$ dimensions. 
        Shrinking the gray three-dimensional regions on the left gives the two-dimensional stratified space embedded in $\mathbb{R}^{3}$ on the right.
        Under the equivalence $\End_{\mathbb{T}_3}(\nVecC{2})\simeq\nVecC{2}$, we read the right hand side as a graphical calculus of the one-object 3-category $\deloop{(\nVecC{2})} \subset \mathbb{T}_{3}$.
    }
    \label{fig:intro-decategorification}
\end{figure}

Taken in the order $d+1,d,\ldots,2$, these condensations implement successive \emph{de-categorifications}, with the $k$-condensation corresponding to step $d+2-k$.
Here, de-categorification means geometrically lowering the categorical level by one: we identify endomorphisms over $\nVecC{(k-1)}$ with objects of $\nVecC{(k-1)}$ and regard the remaining $n$-condensations, for $n<k$, as condensations internal to the symmetric monoidal $(k-1)$-category $\nVecC{(k-1)}$.
In the graphical calculus, this amounts to shrinking the $k$-dimensional strata to obtain a $(k-1)$-dimensional stratified space embedded in the ambient $\mathbb{R}^{d+1}$.
Figure~\ref{fig:intro-decategorification} illustrates this shrinking operation in $(2+1)$ dimensions.
Equivalently, by repeatedly applying~\eqref{eq:End1}, we reinterpret the graphical calculus of the $(d+1)$-category $\mathbb{T}_{d+1}$ as that of
\begin{align*}
    \bm{\mathrm{B}}^{d+1-k}(\nVecC{k}) \subset \cdots \subset \deloop{(\nVecC{d})} \subset \mathbb{T}_{d+1}.
\end{align*}
Completing the sequence yields vector spaces and linear operators.
More generally, stopping after the $k$-condensation, and thus retaining only the $n$-condensations with $k\leq n\leq d+1$, leaves local data at the level of $(k-2)$-categories.
We therefore expect a $(k-2)$-th categorified lattice model for $2\leq k\leq d+1$; compare \cite[Section 6.4]{KZZZ2024condensation}.
For example, in $(2+1)$ dimensions the $3$-condensation first produces linear 1-categorical local data, and the subsequent $2$-condensation produces the vector space and the local projectors of an ordinary lattice model.

Condensation monads are categorified idempotents, and they do not necessarily have units or counits~\cite{gaiotto2025condensationshighercategories}.
Their data include multiplication, comultiplication, categorified specialness of the multiplication, and higher coherence.
Starting in $\nPrC{d}$ allows us to use these data directly, without first choosing an $\mathbb{E}_1$ algebra presentation in a higher Morita category.
In the unital examples, a sequence of atomic generators~\cite{reutter2025enrichedinftycategoriesmarkedmodule} supplies tensor--Hom adjunctions, and suitable splittings promote these adjunctions to the required sequence of condensations.
This is a form of \emph{Tannak-Krein duality} in $\nPrC{k}$, which is established in~\cite{reutter2025enrichedinftycategoriesmarkedmodule}.
The small condensation-complete counterpart, mentioned in Remark~\ref{rem:Tannakian-KarCat}, is established in certain low-dimensional settings but remains conjectural in general categorical degree.
The related foundations on higher Cauchy completions and higher multifusion categories have been established in~\cite{Zetto2026thesis}.
Our use of these presentations is also related to the reconstruction of Hopf algebras from higher-categorical retract data in~\cite{johnsonfreyd2025buildhopfalgebra}.

\paragraph{Geometric input and the construction.}
The algebraic sequence alone does not specify a lattice Hamiltonian.
One must also choose a stratification of $\mathbb{R}^d$ with local framing data compatible with the ambient $(d+1)$-framing and with the compositions represented by its strata.
The distinction matters because every direction of a framed higher-categorical diagram has different meanings.
The theory of framed stratifications and categorical labels in~\cite{ayala2020factorizationhomologyihigher} provides a natural setting for this geometric input.
We expect suitable solid framings to organize the higher-dimensional compatibility conditions.

We begin with the identity diagram on $\Cat{C}$ equipped with the chosen stratification.
Each point stratum, of codimension $d+1$ in the ambient $\mathbb{R}^{d+1}$, is labelled by the identity $(d+1)$-morphism $\Id_{\Id_{\cdots_{\Id_{\Cat{C}}}}}$
\footnote{Therefore, our starting point is identity $(d+1)$-morphisms composed along the codimension $k < d+1$-strata.}.

\begin{figure}[H]
    \centering
    \begin{subfigure}[b]{.30\linewidth}
        \centering
        \includegraphics[width=\linewidth]{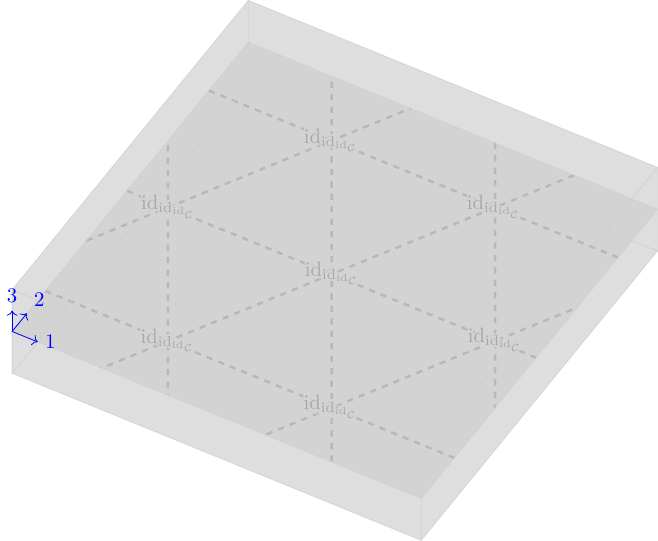}
        \caption{A geometric input}
    \end{subfigure}\hfill
    \begin{subfigure}[b]{.30\linewidth}
        \centering
        \includegraphics[width=\linewidth]{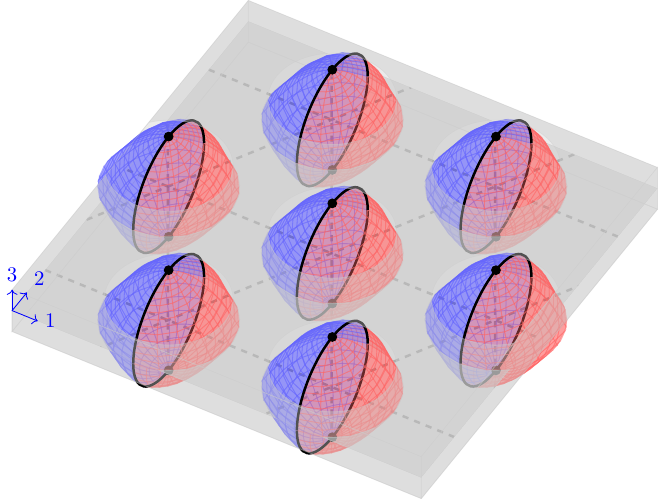}
        \caption{Vertex unzip}
    \end{subfigure}\hfill
    \begin{subfigure}[b]{.30\linewidth}
        \centering
        \includegraphics[width=\linewidth]{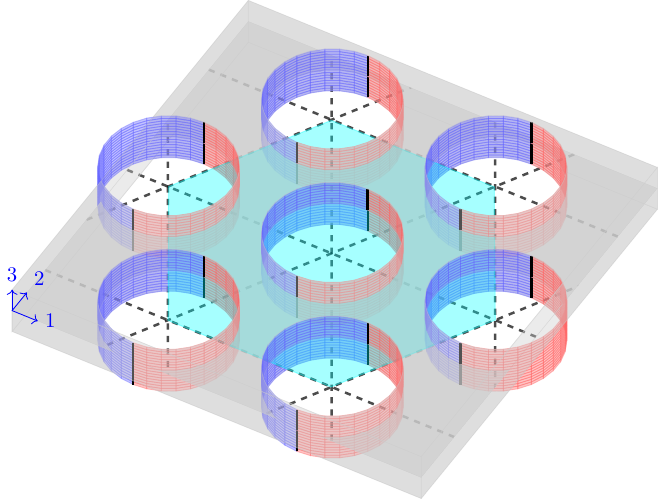}
        \caption{Honeycomb lattice}
    \end{subfigure}
    \caption{
        The first unzip in $(2+1)$ dimensions. 
        (a) The initial triangulated, $3$-framed plane, with each vertex labelled by $\Id_{\Id_{\Id_{\Cat{C}}}}$.
        (b) The $3$-condensation blows up these vertices.
        (c) Pushing the resulting hemispherical morphisms to $\mathbb{R}^2\times\{\pm\infty\}$ leaves the honeycomb plaquettes. 
        The cyan region marks a plaquette of a once categorified lattice model.
    }
    \label{fig:intro-vertex-unzip}
\end{figure}

For $d=2$, the input consists of the $3$-condensation~\eqref{eq:choice-3cond} and the $2$-condensation~\eqref{eq:choice-2cond}, together with the specified triangulation of the $3$-framed plane.
Each vertex initially carries $\Id_{\Id_{\Id_{\Cat{C}}}}$.
The first condensation permits spherical blow-ups, or \emph{unzips}, at the vertices of the triangulation.
Pushing the resulting hemispherical morphisms away from the plane produces the plaquettes of a honeycomb lattice, as shown in Figure~\ref{fig:intro-vertex-unzip}.

\begin{figure}[H]
    \centering
    \begin{subfigure}[c]{.36\linewidth}
        \centering
        \includegraphics[width=\linewidth]{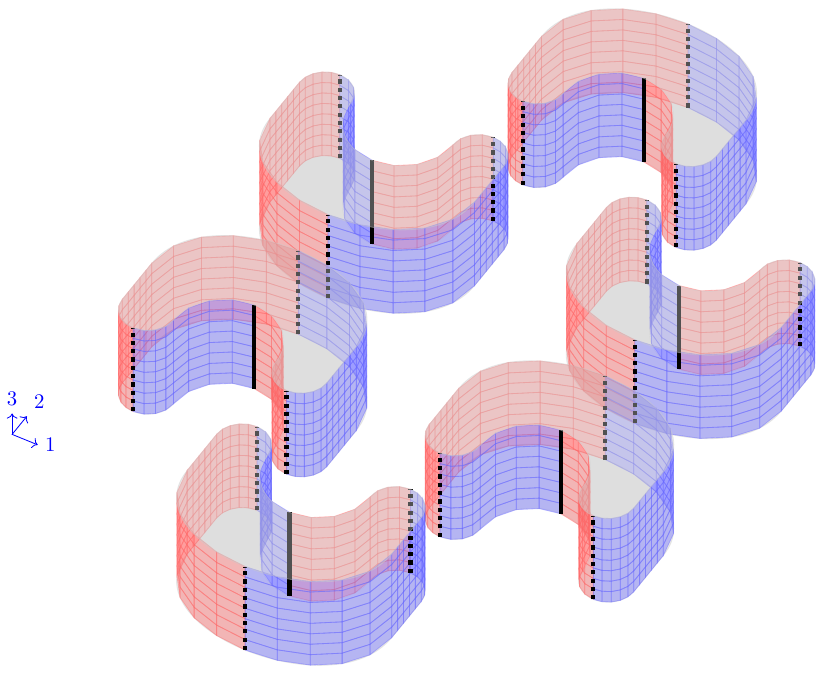}
        \caption{Local state spaces}
    \end{subfigure}\hfill
    \begin{subfigure}[c]{.60\linewidth}
        \centering
        \(\begin{aligned}
            &\mathfig[width=.5\linewidth]{./tikz/3d/out/hopfish-plaquette-step3.pdf} \\[-.7ex]
            &\circ \mathfig[width=.5\linewidth]{./tikz/3d/out/hopfish-plaquette-step2.pdf} \\[-.7ex]
            &\circ \mathfig[width=.5\linewidth]{./tikz/3d/out/hopfish-plaquette-step1.pdf}
        \end{aligned}\)
        \caption{The plaquette operator}
    \end{subfigure}
    \caption{
        The second unzip and the local operator. 
        (a) The $2$-condensation separates the remaining edges around a plaquette; the successive endomorphism equivalences identify each connected component with an object of $\nVecC{1}$, i.e. a local vector space on a vertex of a honeycomb lattice. 
        (b) The local operator is decomposed into three factors, composed from bottom to top. Together they describe the death and birth of a hemisphere with bridging and unbridging along the edges.}
    \label{fig:intro-edge-unzip-plaquette}
\end{figure}

The second condensation unzips the remaining edges, separating the diagram into connected components whose labels are the local vector spaces.
The plaquette operator reconnects these components by the death and birth of a hemisphere, as illustrated in Figure~\ref{fig:intro-edge-unzip-plaquette}.

The splitting equalities of condensations imply the idempotence of the plaquette operator, and compatibility of the local graphical operations gives commutativity for distinct plaquettes.
Section~\ref{sec:Bp-general} expands this operation into eight explicit steps involving associators, coassociators, Frobeniusators, and the chosen splittings.
This also explains how generalized $F$-, co-$F$-, and Frobenius symbols enter the local formula.
Throughout this work, projectors are understood as idempotent linear maps; a positive inner product and self-adjointness require additional structure compatible with higher dagger structures.

\paragraph{Explicit formulas and comparison results.}
For a multifusion category $\Cat{A}$, we compute the coassociator and Frobeniusator by taking mates of the associator.
In this sense, $\Cat{A}$ can be regarded as a unital condensation monad $\Cat{A} \in \Obj{\End_{\mathbb{T}_{3}}(\nVecC{2})}$ in the ambient 3-category $\mathbb{T}_{3}$, and its \emph{condensate}
\footnote{
    The \emph{condensate} of a condensation monad $\Cat{A}$ is the categorified retract (i.e. condensation) of the categorified split idempotent $\Cat{A}$~\cite[Definition 2.3.1.]{gaiotto2025condensationshighercategories}.
    It was also proved that it is unique up to contractible choice if it exists~\cite[Theorem 2.3.2.]{gaiotto2025condensationshighercategories}.
}
gives a unital 3-condensation
\begin{align}
    (\mhyphen) \boxtimes \Cat{A} \colon \nVecC{2} \lcond \RMod_{\Cat{A}} (\nVecC{2}) \opcolon \text{Forget}.
\end{align}
Additionally, we choose an atomic generator $g \in \Obj{\Cat{A}}$ to obtain a unital 2-condensation
\begin{align}
    (\mhyphen) \otimes_{\mathbb{C}} g \colon \nVecC{1} \lcond \Cat{A} \opcolon \Hom{\Cat{A}} (g,\, \mhyphen).
\end{align}
Under these choices of the algebraic input, we perform explicit computation of the plaquette operator shown in the Figure~\ref{fig:intro-edge-unzip-plaquette}-(b).
For a fusion category $\Cat{A}$ and its arbitrary generator, these calculations give the loop-insertion formula of Theorem~\ref{thm:Bp-multifus-simple}.
Choosing the generator $g \coloneqq \bigoplus_{a\in\Simp(\Cat{A})}a$ gives the explicit framed Levin--Wen plaquette operator of Section~\ref{subsec:LevinWen}: its matrix element consists of six ordinary $F$-symbols and the cup and cap mate coefficients in~\eqref{eq:Bp-LevinWen}.
The formula keeps track of duality without requiring a pivotal structure.

Framed TQFT from fusion categories already arises from full dualizability~\cite{DSPS2013dualizable}, and string-net constructions extend beyond the spherical setting~\cite{Runkel2020nonspherical,FSY2025stringnetmodelspivotalbicategories}.
In particular, Kn\"otzele, Schweigert, and Traube construct string-net spaces on $2$-framed surfaces without assuming pivotality or semisimplicity~\cite{KST2023TwistedDC}.
In our concrete $(2+1)$-dimensional setting, finite semisimplicity of the underlying linear category $\Cat{A}$ follows automatically from the existence of the $2$-condensation from $\nVecC{1}$.
For generator presentations, this implication is the separability criterion of the tensor-Hom adjunction, given by Proposition~\ref{prop:fin-ss-separable}.
Our contribution here is the explicit local commuting-projector operator obtained from the condensation sequence, including its formula independent of a pivotal or spherical structure.
In the terminology of the cobordism hypothesis, we work at the framed level without requiring the additional homotopy-fixed-point data for an oriented extension.

The two comparisons recover the familiar models at the level of local operators:
\begin{enumerate}
    \item
    When $\Cat{A}$ is pivotal fusion and $g=\bigoplus_a a$, let $\mathcal{H}_p^{\text{cond}}$ denote the state space defined by Figure~\ref{fig:intro-edge-unzip-plaquette}-(a).
    Let $\mathcal{H}^{\text{LW}}_p$ denote the state space of Levin-Wen model associated to the pivotal fusion category $\Cat{A}$~\cite{Runkel2020nonspherical}.
    We construct an isomorphism of state spaces
    \begin{align}
        J_p \colon \mathcal{H}^{\text{cond}}_p \xrightarrow{\cong} \mathcal{H}^{\text{LW}}_p
    \end{align}
    in Lemma~\ref{lem:LW-local-isomorphisms}, and Theorem~\ref{thm:LW-sitewise-intertwiner} shows the equality
    \begin{align}
        J_p B_p^{\mathrm{cond}}=B_p^{\mathrm{LW}}J_p.
    \end{align}
    Here the comparison uses the pivotal string-net projector of~\cite{Runkel2020nonspherical}; the spherical and unitary Levin--Wen settings are special cases~\cite{LevinWen2004,kirillov2011stringnetmodelturaevviroinvariants}.

    \item If $H$ is a finite-dimensional semisimple Hopf algebra over $\mathbb{C}$, take $\Cat{A}=\RMod_H(\nVecC{1})$ and its regular generator $g=H_H$, with the integral-normalized splittings specified in Section~\ref{sec:quantum-double-condensations}.
    On the honeycomb lattice with each edge subdivided once (Figure~\ref{fig:hexagon-split}), Lemma~\ref{lem:qd-trivalent-gauss-image} identifies our state space $\mathcal{H}^{\text{cond}}_p$ with the common image of the trivalent Gauss projectors:
    \begin{align}
        J_p \colon \mathcal{H}^{\text{cond}}_p \xrightarrow{\cong} \operatorname{Im} \left( \prod_{\substack{v \in \partial p \\ \text{trivalent}}} A_v\right) \subset \mathcal{H}^{\text{Kit}}_p.
    \end{align}
    Here $\mathcal{H}^{\text{Kit}}_p \coloneqq H^{\otimes 18}$ denotes the kinematic state space of the Kitaev's quantum double model, and $A_v$ is its vertex projector which imposes a Gauss law constraint on a vertex $v$~\cite{Kitaev2003,Meusburger2017kitaev}.
    Theorem~\ref{thm:qd-sitewise-intertwiner} then gives
    \begin{align}
        J_p B_p^{\mathrm{cond}}
        =\left(\prod_{\substack{w\in\partial p\\\text{bivalent}}}A_w\right)
          B_p^{\mathrm{Kit}}J_p,
    \end{align}
    where $B_p^{\mathrm{Kit}}$ is the quantum-double plaquette projector in the conventions of~\cite{Meusburger2017kitaev}.
    Thus the remaining bivalent Gauss constraints are explicitly retained.
\end{enumerate}
These identities specify the sense in which the construction literally reproduces the local terms of the two models after the stated local identifications and constraints.
Explicit relations between quantum-double and string-net models are already known~\cite{Buerschaper2009QDtoLW}.
The point of our comparisons is that both operators follow from a common 3-condensation prescription with different choices of 2-condensations, with the constraints visible in the operator identities.

\paragraph{Relation to previous work.}

Our starting point is~\cite[Section~2.4]{gaiotto2025condensationshighercategories}.
There, a condensation from the vacuum is said to determine a commuting projector Hamiltonian on a network of defects labelled by the condensation monad $e=gf$ in $\mathbb{T}_d$.
In $(2+1)$ dimensions the Hamiltonian is described as a sum of projectors which eliminate individual faces of the network~\cite[Example~2.4.7]{gaiotto2025condensationshighercategories}.
Our choice of further condensations, down to a $2$-condensation, reduces this description to objects and morphisms of $\mathbb{T}_1=\mathrm{Vect}$; in particular, in $(2+1)$ dimensions we obtain an explicit plaquette operator as a linear map.

Mulevi\v{c}ius, Runkel and Vo\ss~\cite{MRV2023internallevinwenmodels} construct commuting projector Hamiltonian models internal to an ambient modular tensor category $\mathcal{B}$, from an orbifold datum $\mathbb{A}$ in $\mathcal{B}$~\cite{CRS2017orbifold-ndim,CRS2018orbifoldRT}.
They prove that the ground state space on a closed oriented surface is the Reshetikhin--Turaev state space for the modular category $\mathcal{C}_{\mathbb{A}}$.
In particular, for the trivial ambient category $\mathcal{B}=\mathrm{Vect}$, their construction provides a commuting projector Hamiltonian on a tensor product state space, and $\mathrm{Vect}_{\mathbb{A}}$ is then the Drinfeld center of a spherical fusion category.
Their explicit examples include the Levin--Wen model and Kitaev's quantum double model of a semisimple Hopf algebra.\footnote{%
An explicit map between the Levin--Wen model and Kitaev's quantum double model for finite groups was found in~\cite{Buerschaper2009QDtoLW}.}
As noted in~\cite{MRV2023internallevinwenmodels}, an orbifold datum is a special case of a condensation monad, in the delooping of the bicategory of algebras in $\mathcal{B}$; it is unital and counital, and has an $SO(3)$ homotopy fixed-point structure built in.
Compared to their work, this paper works directly with the condensations on a patch of the framed plane, without reference to a topological field theory on closed surfaces.
We treat only phases condensed from the vacuum, and only the framed plane and disk, without a statement about ground spaces on closed surfaces.
On the other hand, our construction does not rely on a pivotal or spherical structure on the fusion category, and it allows condensations without unit or counit: these are treated in $(1+1)$ dimensions in Section~\ref{sec:1+1d}.
We compare our sequence of condensation algebras with their orbifold datum in $(2+1)$ dimensions in Appendix~\ref{subsec:orbifold}.

Freed, Hopkins and Teleman~\cite{FHT2025discretequantumsystemstopological} construct commuting projector models from a topological field theory with defects, and identify the ground space with the state space of the theory. Their state spaces are in general
not tensor products, and they remark that a local description requires blowing up the cells of the lattice \cite[Remarks 2.8 and 2.12]{FHT2025discretequantumsystemstopological}. 
We explicitly describe such a blow-up as the unzip.

Kim and Ranard~\cite{KimRanard2024stringnets} prove that a ground state with gappable boundary that satisfies the entanglement bootstrap axioms can be mapped to a string-net state by a constant-depth circuit.
Their circuit follows the same geometric steps as our two unzips: it punches hexagonal holes with gapped boundaries and then disentangles the remaining strips.
Their input is a state and their result is a classification of phases, whereas our input is a sequence of condensations and our result is a commuting projector model.

Fusion categories are fully dualizable~\cite{DSPS2013dualizable} and hence define framed three-dimensional topological field theories by the cobordism hypothesis~\cite{BaezDolan1995cobordism,lurie2009classificationtopologicalfieldtheories}.
Beyond the spherical case, string-net spaces have been defined for pivotal fusion categories~\cite{Runkel2020nonspherical}, pivotal bicategories~\cite{FSY2025stringnetmodelspivotalbicategories}, twisted pivotal categories~\cite{HSS2026twistedpivotal}, and on $2$-framed surfaces without a pivotal structure or semisimplicity~\cite{KST2023TwistedDC}.
A string-net space is a single vector space attached to a surface and plays the role of the ground space; these works give no local state spaces and no Hamiltonian, apart from the plaquette idempotent of~\cite{Runkel2020nonspherical}, which acts on string-net spaces and uses the pivotal structure.
Levin--Wen plaquette operators without tetrahedral symmetry are written explicitly in~\cite{HahnWolf2020stringnets,LLB2021stringnets} for unitary fusion categories.
Our plaquette operator is defined and computed without using a pivotal structure or unitarity; in particular it is defined for the fusion categories without a pivotal structure found in~\cite{LinZheng2026nopivotal,LWZ2026pivotalspherical}, which are necessarily not unitary.

\paragraph{Relation to condensation completion and full dualizability.}
Gaiotto and Johnson-Freyd \cite{gaiotto2025condensationshighercategories} constructed an $(n+1)$-category, $\Sigma^{n}\mathrm{Vect}$ in their notation, by iterating delooping and condensation completion.
By construction, every object of $\Sigma^{n}\mathrm{Vect}$ is condensed from the unit by a condensation monad, which is an object of $\Sigma^{n-1}\mathrm{Vect}$ and hence is again condensed from the unit, and so on.
The sequence of condensations in our sense, therefore, always exists in their small condensable setting; it is not a condition but a choice, and the lattice model depends on it.

They also argue that, among all module $n$-categories over $\Sigma^{n-1}\mathrm{Vect}$, the $1$-dualizable ones are exactly the objects of $\Sigma^{n}\mathrm{Vect}$, and that these are fully dualizable~\cite[Section~4]{gaiotto2025condensationshighercategories}.
Hence a module $n$-category over $\Sigma^{n-1}\mathrm{Vect}$ is fully dualizable if and only if it is condensed from the unit, in which case it admits a sequence of condensations as above.
An interesting question is whether the same holds in the presentable setting: for an object of $\nPrC{n}$ satisfying suitable finiteness conditions, is full dualizability equivalent to the existence of a sequence of condensations, one from $\nVecC{k}$ for each $k=n,n-1,\dots,1$? 
For sequences arising from atomic generators, one can also ask how the condition is reflected in full dualizability of the reconstructed $\mathbb{E}_1$-algebras in their higher Morita categories.

\subsection{Organization of the paper}

Section~\ref{sec:preliminaries} introduces the categorical language used throughout the paper.
We review higher categories and their framed graphical calculus, explain the role of higher linear categories and the trivial vacuum, and describe condensations and condensation monads.
The punching- and filling-hole identities provide the graphical operations used in the construction.
We also explain their interpretation in terms of gauging.

Section~\ref{sec:1+1d} gives the construction in $(1+1)$ dimensions, which reappears in Section~\ref{sec:2+1d} as the second step of the construction in $(2+1)$ dimensions.
Starting from a $2$-condensation, we unzip the vertices of a line to obtain the local state spaces of our models and then define the plaquette operators by closing and reopening the holes at the vertices.
We then provide a complete classification of the $2$-condensations from the vacuum and solve all the resulting models exactly, independently of any unitality assumption.
Finally, we study the boundaries of the chain in space and in time, the latter being MPSs, and we show that the system can always be recovered from the condensation algebra alone, as the category of its \emph{firm} modules.

Section~\ref{sec:2+1d} gives the construction in $(2+1)$ dimensions.
Starting from a $3$-condensation and a subsequent $2$-condensation, we unzip the vertices and edges of a triangulated, $3$-framed plane to obtain the local state spaces.
We define the plaquette operator by the death and birth of a hemisphere and establish its idempotence and commutativity using the condensation identities.
Subsection~\ref{sec:Bp-general} then expands this operator into eight steps involving associators, coassociators, Frobeniusators, and the chosen splittings. Section~\ref{subsec:2+1d-boundary} sketches the construction on a closed disk.

Section~\ref{sec:Levin-Wen} makes the condensation data explicit for multifusion categories and their progenerators.
We compute the generalized symbols and derive a loop-insertion formula for fusion categories.
Choosing the direct sum of all the simple objects as the generator gives the framed Levin--Wen formula in Subsection~\ref{subsec:LevinWen}.
The section concludes with the pivotal comparison of Theorem~\ref{thm:LW-sitewise-intertwiner}, including the edge-matching constraints.

Section~\ref{sec:quantum-double-condensations} treats a finite-dimensional semisimple Hopf algebra and its regular module.
We construct the corresponding condensations, compute their structure maps and the plaquette operator, and compare the resulting model with Kitaev's quantum-double model.
The comparison identifies the local state spaces with the trivalent Gauss-projector image and retains the remaining bivalent Gauss constraints in the plaquette identity.

Section~\ref{sec:futureWork} discusses future directions.
Appendix~\ref{subsec:orbifold} explicitly compares our condensation data with the orbifold data of \cite{MRV2023internallevinwenmodels}.
Appendix~\ref{app:detailedComputation} contains the detailed computations of the generalized symbols and plaquette operators, covering arbitrary fusion-category generators, the Levin--Wen choice, and the quantum-double example.

\subsection{Conventions and List of symbols}
\label{subsec:symbols}

Our conventions follow~\cite{gaiotto2025condensationshighercategories,Theo2022,KZZZ2024condensation}.
In addition, 
\begin{itemize}
     \item Throughout this paper, a non-negative integer $d$ denotes the \emph{spatial dimension}, and therefore \emph{spacetime dimension} is $(d+1)$.
     \item Throughout this paper, $n$-category means a weak $n$-category.
\end{itemize}

The following table collects the symbols used throughout the paper, together with the place where they are introduced.
Here $\Cat{C}$ denotes an $n$-category, $x,\, y \in \Obj{\Cat{C}}$, and $\Cat{A}$ a monoidal category.

{\small
\renewcommand{\arraystretch}{1.25}
\begin{longtable}{@{}>{\raggedright\arraybackslash}p{0.29\linewidth}>{\raggedright\arraybackslash}p{0.53\linewidth}>{\raggedright\arraybackslash}p{0.14\linewidth}@{}}
\toprule
Symbol & Meaning & Reference \\
\midrule
\endfirsthead
\toprule
Symbol & Meaning & Reference \\
\midrule
\endhead
\bottomrule
\endfoot

\multicolumn{3}{@{}l}{\textit{Categories and morphisms}} \\
$\inftyMap{\Cat{C}}(x,\, y)$ & the mapping $(n-1)$-category of $\Cat{C}$ from $x$ to $y$ & \\
$\Hom{\Cat{C}}(x,\, y)$, $\End_{\Cat{C}}(x)$ & morphisms and endomorphisms in a $1$-category $\Cat{C}$ & \\
$\circ$ & composition of $n$-morphisms of an $n$-category & Sec.~\ref{sec:preliminaries} \\
$\odot$ & composition of $(n-1)$-morphisms of an $n$-category; in a $2$-category, composition of $1$-morphisms & Sec.~\ref{sec:preliminaries} \\
$\square$ & composition of $(n-2)$-morphisms of an $n$-category; in a $3$-category, composition of $1$-morphisms & Sec.~\ref{sec:preliminaries} \\
$\circ_1$ & composition of $1$-morphisms of an $n$-category for general $n$ & Sec.~\ref{subsec:condensations} \\
$\Left{F}$, $\Right{F}$ & left and right adjoint of $F$ & Def.~\ref{def:adjunction} \\
$\boxtimes$, $\boxtimes_{d+1}$ & Deligne tensor product; stacking of $(d+1)$-dimensional systems & Sec.~\ref{sec:preliminaries} \\

\midrule
\multicolumn{3}{@{}l}{\textit{Higher categories of systems}} \\
$\VEC{\mathbb{C}}$ & complex vector spaces & \\
$(\mhyphen)^{\FD}$ & full subcategory of fully dualizable objects; $\VEC{\mathbb{C}}^{\FD}$ is finite dimensional vector spaces & \\
$\nKarCatC{d}$ & Cauchy complete $\mathbb{C}$-linear $d$-categories, the small setting & Rem.~\ref{rem:nKarCat} \\
$\PrL$ & presentable $(\infty,1)$-categories and colimit-preserving functors & Eq.~\eqref{eq:nPrC} \\
$\nPrC{d}$ & presentable $\mathbb{C}$-linear $d$-categories: $\nPrC{d} \coloneqq \Mod_{\nPrC{(d-1)}}(\PrL)$, $\nPrC{0} \coloneqq \VEC{\mathbb{C}}$
& Sec.~\ref{subsec:LW-2cond} \\
$\mathbb{T}_{d+1}$ & the $(d+1)$-category of non-chiral gapped $(d+1)$-dimensional systems: $\mathbb{T}_{d+1} \coloneqq \nPrC{d}$, or $\mathbb{T}_{d+1} \coloneqq \nKarCatC{d}$& \\
$\nVecC{d}$ & the monoidal unit of $\mathbb{T}_{d+1}$: if $\mathbb{T}_{d+1} = \nPrC{d}$, then $\nVecC{d} = \nPrC{(d-1)}$; if $\mathbb{T}_{d+1} = \nKarCatC{d}$, then $\nVecC{d} \coloneqq \Sigma^{d-1}(\VEC{\mathbb{C}}^{\FD})$ & \\
$\deloop{\Cat{A}}$ & delooping: the one-object $(n+1)$-category of a monoidal $n$-category $\Cat{A}$ & \\
$\Sigma$ & suspension $\Sigma(\mhyphen) \coloneqq \Kar\bigl(\deloop{(\mhyphen)}\bigr)$ & Rem.~\ref{rem:KarCat-unit} \\
$\Kar$, $\MAT$, $\Cau$ & Karoubi completion, additive completion, Cauchy completion $\Cau \coloneqq \Kar \circ \MAT$ & Def.~\ref{def:Karoubi-completeness}, Rem.~\ref{rem:Tannakian-KarCat} \\
$\Omega^k_{\tau}(\mathbb{T}_{d+1})$ & the $(d+1-k)$-category of codimension $k$ operators in $\tau$ & Def.~\ref{def:codim-k-operators} \\
$\mathbb{E}_k$, $\Alg_{\mathbb{E}_1}(\mathbb{T}_d)$ & the $\mathbb{E}_k$-operad; $\mathbb{E}_1$-algebras (monoidal objects) in $\mathbb{T}_d$ & Lem.~\ref{lem:monoidal-str} \\
$\RMod_{\Cat{A}}$, $\LMod_{\Cat{A}}$, $\BMod$, $\Mod$ & right, left and bimodules; modules over a symmetric monoidal object & \\
$\Mor_{\mathbb{E}_1}(\mathbb{T}_d)$ & the Morita $(d+1)$-category of $\mathbb{E}_1$-algebras in $\mathbb{T}_d$ & Rem.~\ref{rem:Morita} \\

\midrule
\multicolumn{3}{@{}l}{\textit{Condensations}} \\
$f \colon x \lcond y \opcolon g$ & an $n$-condensation of $x$ onto $y$, with $f \colon x \to y$ and $g \colon y \to x$ & Def.~\ref{def:n-cond} \\
$\epsilon$, $\gamma$ & the $2$-morphisms $f \odot g \Rightarrow \Id_y$ and $\Id_y \Rightarrow f \odot g$ of a $2$-condensation, with $\epsilon \circ \gamma = \Id_{\Id_y}$ & Ex.~\ref{def:2-cond} \\
$g \odot f$ & the condensation monad of a condensation & Def.~\ref{def:cond-monad}, Prop.~\ref{prop:cond-condmonad} \\
\end{longtable}
}

\subsection*{Acknowledgement}

The authors thank Lukas M\"{u}ller and Mayuko Yamashita for fruitful discussions.
T.P.T. is also grateful to Markus Zetto for sharing his Ph.D. thesis prior to its public release and for insightful discussions on its contents.

T.P.T. is supported by JSPS KAKENHI Grant Number JP26KJ1547.
A.G. is supported by the VR project grant No. 2023-05590, the VR Centre for Geometry and Physics (VR grant No. 2022-06593), and 
K.O.\ is supported by JST PRESTO Grant No.\ JPMJPR26A3, Japan, JSPS KAKENHI
Grant-in-Aid No.\ 24K00522, and RIKEN ECL program.
A.G.\ and K.O.\ also acknowledge support by the Simons Foundation Grant \#888984 (Simons Collaboration on Global
Categorical Symmetries).

\subsection*{AI declaration}

In preparing this paper, the author used Chat-GPT 5.6 Sol and later models to develop the 2D and 3D GUI for TikZ drawing\footnote{\url{https://t2sp.github.io/stratified-tikz/}}, convert some of the authors' handwritten string diagrams into TikZ pictures, and verify the author's handwritten computations of the plaquette operators.
Large language models (ChatGPT and Claude) were also used to assist with literature searches, and writing and auditing the manuscript.
The authors assume full responsibility for the content.

\ifSubfilesClassLoaded{%
  \bibliographystyle{myjalpha}
  \bibliography{summaries/TQFTrefs}%
}{}

\end{document}

\section{Preliminaries}
\label{sec:preliminaries}

In this section, we introduce a rough sketch of definitions of weak $n$-categories, $\mathbb{C}$-linear $n$-categories, condensations, and condensation monads in a graphical way.
The main target of this section is rather a physicist than a mathematician, since the notion of graphical calculus of weak $n$-categories is still under development.
The readers can consult for example~\cite[Sec.3.7.]{Yau2020bicategory} for graphical calculus of bicategories a.k.a. string diagrams,
and consult ~\cite{Barrett2024GrayCat} for graphical calculus of 3-categories\footnote{Indeed \emph{Gray categories}.  Every tricategory is triequivalent to a Gray category.}.

\subsection{{$n$}-categories}

A weak $0$-category is a set.
A \emph{weak $n$-category}\footnote{Often called an $(n,\, n)$-category.} $\Cat{C}$ is an $(\infty,\, 1)$-category enriched over the $(\infty,\, 1)$-category $\nCat{(n-1)}$ of weak $(n-1)$-categories~\cite[Remark 6.1.3.]{GepnerHaugseng2013enriched}.
Roughly unpacking this definition, $\Cat{C}$ consists of the following;
\begin{itemize}
    \item A set of \emph{objects} $\Obj{\Cat{C}}$.  We also call its elements as \emph{0-morphisms}.
    \item For each $(k+1)$-tuple of objects $x_0,\, \dots,\, x_k \in \Obj{\Cat{C}}$, a weak $(n-1)$-category $\inftyMap{\Cat{C}} (x_0,\, \dots,\, x_k)$ of composable k-tuple of $1$-morphisms, satisfying the Segal condition;
    \begin{align}
        \inftyMap{\Cat{C}}(x_0,\, \dots,\, x_k) \simeq \prod_{i=0}^{k-1} \inftyMap{\Cat{C}}(x_i,\, x_{i+1})
    \end{align}
    \item Simplicial structure on the sequence of mapping weak $(n-1)$-categories. 
    The face maps
    \begin{align}
        d^k_i \colon \inftyMap{\Cat{C}}(x_0,\, \dots,\, x_k) \lto \inftyMap{\Cat{C}}(x_0,\, \dots,\, \widehat{x_i},\, \dots,\, x_k)
    \end{align}
    implements a \emph{composition of 1-morphisms functor}\footnote{This is a functor of weak $(n-1)$-categories.}
    \begin{align}
        \inftyMap{\Cat{C}}(x_1,\, x_2) \times \inftyMap{\Cat{C}}(x_0,\, x_1) \xleftarrow{\simeq} \inftyMap{\Cat{C}}(x_0,\, x_1,\, x_2) \xrightarrow{d^2_1} \inftyMap{\Cat{C}}(x_0,\, x_2)
    \end{align}
    and the degeneracy maps
    \begin{align}
        s^k_i \colon \inftyMap{\Cat{C}}(x_0,\, \dots,\, x_k) \lto \inftyMap{\Cat{C}}(x_0,\, \dots,\, x_i,\, x_i,\, \dots,\, x_k)
    \end{align}
    implements an \emph{identity 1-morphisms}.
\end{itemize}
A 1-morphism of the weak $(n-1)$-category $\inftyMap{\Cat{C}}(x,\, y)$ is called a \emph{2-morphism in $\Cat{C}$}, and we can compose 2-morphisms by using a composition of 1-morphisms functor (for convenience, we call such a $(n-2)$-functor a \emph{composition of 2-morphisms functor}) of mapping weak $(n-1)$-categories.
Similarly, the weak $n$-category $\Cat{C}$ has \emph{$k$-morphisms} for each $1 \le k \le n$, and we can compose $k$-morphisms by using a \emph{composition of $l$-morphisms functor}\footnote{This is a functor between $(n-l)$-categories.} for each $1 \le l \le k$. The composition of $k$-morphisms is strict only for $k=n$, i.e. for $k < n$, there is a nontrivial associator involving a composition of $k$-morphisms.

Throughout this paper, we will write $n$-category as abbreviation of a weak $n$-category. In particular, $2$-category will mean a bicategory and $3$-category will mean a tricategory\footnote{For a graphical calculus of a tricategory, we implicitly use a \emph{Gray category} which is triequivalent to the given tricategory.}.

\subsection{Graphical calculus of {$n$}-categories}

We can roughly understand the data of a weak $n$-category $\Cat{C}$ by observing a configuration of stratifications (defects)\footnote{The stratification should locally have a framing data compatible with the global framing of $\mathbb{R}^n$.} on a \emph{framed} $\mathbb{R}^n$.
The essential correspondence, called a \emph{graphical calculus}, is as follows:
\begin{itemize}
    \item A $k$-morphism in $\Cat{C}$ corresponds to a \emph{colored codimension $k$-strata (defects)}\footnote{If it has many disjoint codimension $k$-``stratas", the coloring is assigned to each strata.} in $\mathbb{R}^k$. We call such a configuration \emph{a diagram of a $k$-morphism}.
    \item A composition of $k$-morphisms functor corresponds to a \emph{concatenation of diagrams of $k$-morphisms in the $k$-th direction}.
    \item An identity $k$-morphism has \emph{the same color as that of adjacent codimension $(k-1)$-strata}.
\end{itemize}
For later use, we explicitly perform a graphical calculus of a 3-category $\Cat{C}$.
Mathematically rigorous treatment can be found in~\cite{Barrett2024GrayCat}.
\begin{itemize}
    \item A codimension $0$-stratum (i.e. $\mathbb{R}^3$) describes an object $x \in \Obj{\Cat{C}}$:
    \begin{align}
        \mathfig[width=.3\linewidth]{./tikz/3d/out/codim-0.pdf}.
    \end{align}
    \item A codimension $1$-stratum (i.e. a surface) on $\mathbb{R}^3$ describes a 1-morphism $f \in \Obj{\inftyMap{\Cat{C}}(x,\, y)}$:
    \begin{align}
        \mathfig[width=.3\linewidth]{./tikz/3d/out/codim-1.pdf}.
    \end{align}
    The identity 1-morphism $\Id_x \in \Obj{\inftyMap{\Cat{C}} (x,\, x)}$ has the same color as $x$:
    \begin{align}
        \mathfig[width=.3\linewidth]{./tikz/3d/out/codim-1_id.pdf}.
    \end{align}
    \item A codimension $2$-stratum (i.e. a line) on $\mathbb{R}^3$ between two surfaces describes a 2-morphism $\phi \in \Obj{\inftyMap{\inftyMap{\Cat{C}}(x,\, y)} (f,\, g)}$:
    \begin{align}
        \mathfig[width=.3\linewidth]{./tikz/3d/out/codim-2.pdf}.
    \end{align}
    The identity 2-morphism $\Id_f \in \Obj{\inftyMap{\inftyMap{\Cat{C}}(x,\, y)} (f,\, f)}$ has the same color as $f$:
    \begin{align}
        \mathfig[width=.3\linewidth]{./tikz/3d/out/codim-2_id.pdf}.
    \end{align}
    \item A codimension $3$-stratum (i.e. a point) on $\mathbb{R}^3$ between two lines describes a 3-morphism $\alpha \in \Hom{\inftyMap{\inftyMap{\Cat{C}}(x,\, y)} (f,\, g)} (\phi,\, \psi)$:
    \begin{align}
        \mathfig[width=.3\linewidth]{./tikz/3d/out/codim-3.pdf}.
    \end{align}
    The identity 3-morphism $\Id_\phi \in \Hom{\inftyMap{\inftyMap{\Cat{C}}(x,\, y)} (f,\, g)} (\phi,\, \phi)$ has the same color as $\phi$:
    \begin{align}
        \mathfig[width=.3\linewidth]{./tikz/3d/out/codim-3_id.pdf}.
    \end{align}
\end{itemize}
As diagrams suggests, we can insert identity $k$-morphisms anywhere on a codimension $(k-1)$-stratum.

We can compose $1$-morphisms only in the 1st direction (i.e. $x$-direction):
\begin{align}
    \mathfig[width=.25\linewidth]{./tikz/3d/out/codim-1_g.pdf} 
    \;\square
    \mathfig[width=.25\linewidth]{./tikz/3d/out/codim-1.pdf}
    \coloneqq \mathfig[width=.25\linewidth]{./tikz/3d/out/codim-1_compose.pdf}
\end{align}

We can compose $2$-morphisms in either the 1st or the 2nd direction (i.e. $x,\, y$-directions).
Concatenation along the 1st direction determines the action of a composition of 1-morphisms functor\footnote{This is a functor between 2-categories.}
\begin{align}
    \square \colon \inftyMap{\Cat{C}} (y,\, z) \times \inftyMap{\Cat{C}} (x,\, y) \lto \inftyMap{\Cat{C}} (x,\, z)
\end{align}
on 2-morphisms of $\Cat{C}$. For example, $\square$ acts on 
\begin{align}
    (\psi,\, \phi) \in \inftyMap{\inftyMap{\Cat{C}}(y,\, z)}(g,\, g') \times \inftyMap{\inftyMap{\Cat{C}}(x,\, y)}(f,\, f')
\end{align}
as follows:
\begin{align}
    \mathfig[width=.25\linewidth]{./tikz/3d/out/codim-2_psi.pdf} 
    \;\square
    \mathfig[width=.25\linewidth]{./tikz/3d/out/codim-2_phi.pdf}
    \coloneqq \mathfig[width=.25\linewidth]{./tikz/3d/out/codim-2_compose.pdf}
\end{align}
Concatenation along the 2nd direction determines the action of a composition of 2-morphisms functor\footnote{This is a functor between 1-categories.}
\begin{align}
    \odot \colon \inftyMap{\inftyMap{\Cat{C}} (x,\, y)}(g,\, h) \times \inftyMap{\inftyMap{\Cat{C}} (x,\, y)}(f,\, g) \lto \inftyMap{\inftyMap{\Cat{C}} (x,\, y)}(f,\, h)
\end{align}
on 2-morphisms of $\Cat{C}$:
\begin{align}
    \mathfig[width=.25\linewidth]{./tikz/3d/out/codim-2_eta.pdf} 
    \;\odot
    \mathfig[width=.25\linewidth]{./tikz/3d/out/codim-2_xi.pdf}
    \coloneqq \mathfig[width=.25\linewidth]{./tikz/3d/out/codim-2_compose-2nd.pdf}
\end{align}

We can compose $3$-morphisms in all directions (i.e. $x,\, y,\, z$-directions).\footnote{Concatenation in the 1st direction determines the action of a composition of 1-morphisms functor on 3-morphisms in $\Cat{C}$. Concatenation in the 2nd direction determines the action of a composition of 2-morphisms functor on 3-morphisms in $\Cat{C}$.}
In particular, a composition of $3$-morphisms functor\footnote{Actually this is a functor between 0-categories, i.e. a map.} is graphically a vertical stacking of the diagrams.

Homotopies that preserve the stratification are encoded by the associativity, unitality and interchange coherence data of the composition functors.
Since the composition of $3$-morphisms is strictly associative and unital, codimension-$3$ strata can be moved freely as long as the strata of lower codimension are unchanged.
In a general $\Cat{C}$ these are the only homotopies: they slide strata past one another, but a surface must stay transverse to the $x$-direction and a line to the $x$- and $y$-directions.
Folding a surface or turning a line back is not among them, since it requires additional data that a general $\Cat{C}$ need not provide.

To identify these data, suppose that a surface colored by a $1$-morphism $f \colon x \lto y$ is folded.
Along the $x$-direction the second sheet is crossed from $y$ to $x$, so it must be colored by a $1$-morphism $g \colon y \lto x$.
The fold line, where the pair of sheets ends, must be colored by a $2$-morphism between $\Id_x$ and $g \square f$, or between $f \square g$ and $\Id_y$ for the opposite fold.
Finally, a homotopy can undo the fold only if an S-shaped double fold is equivalent to the flat surface.
These data and conditions are those of an adjunction.

\begin{mydef}[label=def:adjunction]{Adjoints}
    Given $x,\, y \in \Obj{\Cat{C}}$, an \emph{adjunction} $f \dashv g$ between $1$-morphisms $f \colon x \lto y$ and $g \colon y \lto x$ consists of a \emph{unit} $\eta \colon \Id_x \Longrightarrow g \square f$ and a \emph{counit} $\epsilon \colon f \square g \Longrightarrow \Id_y$,
    \begin{align}
        \eta = \mathfig[]{./tikz/2d/out/adj-unit.pdf},
        \qquad
        \epsilon = \mathfig[]{./tikz/2d/out/adj-counit.pdf},
    \end{align}
    satisfying the \emph{zig-zag identities}
    \begin{align}
        (\epsilon \square \Id_f) \odot (\Id_f \square \eta)
        &= \mathfig[]{./tikz/2d/out/adj-zigzag-f.pdf} \simeq \mathfig[]{./tikz/2d/out/adj-id-f.pdf} = \Id_f, \\
        (\Id_g \square \epsilon) \odot (\eta \square \Id_g)
        &= \mathfig[]{./tikz/2d/out/adj-zigzag-g.pdf} \simeq \mathfig[]{./tikz/2d/out/adj-id-g.pdf} = \Id_g
    \end{align}
    up to invertible $3$-morphisms.
    The diagrams show the plane of the first two directions.
    We call $f$ a \emph{left adjoint} of $g$, and $g$ a \emph{right adjoint} of $f$.
    When $\Cat{C} = \deloop{\Cat{A}}$ for a monoidal $\Cat{A}$, an adjunction is a duality between objects of $\Cat{A}$, and $\epsilon$ and $\eta$ are usually called the \emph{evaluation} and the \emph{coevaluation}.
    Adjunctions between $k$-morphisms are defined in the same way in the mapping categories, and $\Cat{C}$ \emph{has adjoints} if every $k$-morphism with $0<k<n$ has a left and a right adjoint~\cite[Definition~2.3.13]{lurie2009classificationtopologicalfieldtheories}.
\end{mydef}

Thus $\eta$ and $\epsilon$ are the fold lines, and in general a codimension-$k$ stratum can bend only if its $k$-morphism has an adjoint.
Since so far we assumed no adjoints, the diagrams above are rigid, as appropriate for a general $(\infty,\, n)$-category. This is the viewpoint of the $\beta$-version of factorization homology~\cite{ayala2020factorizationhomologyihigher,Ayala2019factorizationhomologyprimer}.
However, we note that in the literature the graphical calculus is more commonly meant with respect to $(\infty,n)$-categories with adjoints, where strata bend freely. In this case the existence of a graphical calculus for $(\infty,n)$ categories is the content of the tangle hypothesis and cobordism hypothesis with singularities~\cite{BaezDolan1995cobordism,lurie2009classificationtopologicalfieldtheories}.

\begin{myremark}[label=rem:htpy-fixed-point]{}
The graphical calculus presented above assumes that $\mathbb{R}^n$ is \emph{framed},, so that every direction is distinguished.
However, when an $n$-category describes $n$-dimensional gapped systems at RG fixed points and their defects, as will be the case later, this is often not the case, since such systems can have emergent spacetime symmetries.
For example, a system may have an emergent $\LSO(n)$-symmetry, making it invariant under rotations.
Mathematically, as suggested by the cobordism hypothesis in the case of categories with adjoints~\cite{lurie2009classificationtopologicalfieldtheories}, this expectation translates into equipping the corresponding $n$-category with \emph{homotopy fixed point} data for the emergent IR symmetry.
\end{myremark}

\begin{myremark}[label=rem:pivotal-ncat]{}
Alternatively, the emergent $\LSO(n)$-symmetry can be encoded in a \emph{pivotal structure} on the $n$-category.
Pivotal $n$-categories are expected to admit graphical calculus on oriented $n$-disks, in place of the framed $n$-cubes used above.
This reflects the idea that oriented manifolds are built by gluing oriented disks, just as framed manifolds are built from framed cubes, so the algebraic description of theories on oriented manifolds should reflect this local structure.
Indeed, graphical calculi on oriented $2$-disks were shown to describe pivotal bicategories~\cite{FSY2025stringnetmodelspivotalbicategories} (see also~\cite{Kumar2008planaralgebras,Carqueville2016orbifold-bicat}).
Pivotal tricategories are defined in~\cite{Schaumann2014pivotaltricategoriescategorificationinnerproduct}, where they are expected to describe the passage from framed to oriented $3$-dimensional theories.
To the best of author's knowledge, whether these two descriptions of the emergent symmetry, namely homotopy fixed point data and pivotal structures, are equivalent is still open (see e.g. \cite{ferrer2025daggerncategories} for recent discussion).
\end{myremark}

\subsection{Linear {$(d+1)$}-categories and gapped systems}

Consider a $(d+1)$-category $\mathbb{T}_{d+1}$ whose objects are $(d+1)$-dimensional \emph{non-chiral}, bosonic gapped RG-fixed point systems and $k$-morphisms are gapped (a.k.a. topological) interfaces of codimension $k$.
The composition of $k$-morphisms in $\mathbb{T}_{d+1}$ describes the operator product expansion (a.k.a. fusion) of codimension $k$ gapped interfaces.
The \emph{stacking of $(d+1)$-dimensional gapped systems} provides a tensor product
\begin{align}
    \boxtimes_{d+1} \colon \mathbb{T}_{d+1} \times \mathbb{T}_{d+1} \lto \mathbb{T}_{d+1}.
\end{align}
$\boxtimes_{d+1}$ makes $\mathbb{T}_{d+1}$ into a symmetric monoidal $(d+1)$-category, whose monoidal unit is the $(d+1)$-dimensional vacuum.
Let us now look for a definition of $\mathbb{T}_{d+1}$ which realizes this picture, by recursion on $d$.

In $(0+1)$ dimensions, the non-chiral gapped RG-fixed point systems are topological quantum mechanics.
Such a system is completely specified by its vector space of states, and therefore we set $\mathbb{T}_{0+1} \coloneqq \VEC{\mathbb{C}}$.

In higher dimensions, the main idea is to describe a system by its gapped boundaries, which we expect any non-chiral system to have.
Let us first see how this works in the familiar case of $(1+1)$ dimensions~\cite{MooreSegal2006Dbranes}.
Let $\tau$ be a $(1+1)$-dimensional system, and let $x,\, y$ be two of its gapped boundaries.
By putting $\tau$ on an interval bounded by $x$ and $y$, we obtain a $(0+1)$-dimensional system, i.e. a vector space of states, which we denote as $\underline{\inftyMap{\tau}}(x,\, y)$.
If we place two such intervals next to each other and remove the boundary $y$ between them, we obtain a linear map
\begin{align}
    \underline{\inftyMap{\tau}}(y,\, z) \otimes_{\mathbb{C}} \underline{\inftyMap{\tau}}(x,\, y) \lto \underline{\inftyMap{\tau}}(x,\, z).
\end{align}
This is nothing but the composition of morphisms in a category, whose objects are the gapped boundaries of $\tau$ and whose morphisms from $x$ to $y$ form the vector space $\underline{\inftyMap{\tau}}(x,\, y)$.
In other words, the gapped boundaries of $\tau$ form a $\mathbb{C}$-linear category, i.e. a category enriched over $\mathbb{T}_{0+1} = \VEC{\mathbb{C}}$.

The same consideration applies to a $(d+1)$-dimensional system $\tau$, if we replace the interval by a slab of finite thickness bounded by two gapped boundaries $x$ and $y$.
Since both the bulk and the boundaries are gapped, the slab looks like a $d$-dimensional gapped system at distances much larger than its thickness.
We again denote this system as $\underline{\inftyMap{\tau}}(x,\, y)$.
Now the $d$-dimensional systems are what the objects of $\mathbb{T}_{d}$ are supposed to describe, and in the recursion we assume that $\mathbb{T}_{d}$ is already defined.
We therefore expect $\underline{\inftyMap{\tau}}(x,\, y)$ to be an object of $\mathbb{T}_{d}$, in the same way as it was a vector space, i.e. an object of $\mathbb{T}_{0+1}$, for $d=1$.
Removing the boundary between two adjacent slabs provides the composition as before, which is now an interface between $d$-dimensional systems, i.e. a 1-morphism of $\mathbb{T}_{d}$.
In this way, the gapped boundaries of $\tau$ form a category enriched over $\mathbb{T}_{d}$.

So far we have only described a structure which a system $\tau$ has.
We now make the basic assumption of this section: \emph{the bulk system $\tau$ can be reconstructed from its gapped boundaries}.
Namely, we assume that $\tau$ is determined by the $\mathbb{T}_{d}$-enriched category of its gapped boundaries, so that no information is lost in passing to it, and from now on we identify the two.
This does not follow from the discussion above.
It is rather a part of what we mean by a non-chiral system: a chiral system, for example a $(2+1)$-dimensional system with a nonzero chiral central charge, has no gapped boundary at all, and cannot be described in this way.

This assumption is closely related to assuming a tensor product structure of the space of states of the systems we want to describe.
Suppose that $\tau$ is realized by a lattice model whose space of states is a tensor product over the sites and whose Hamiltonian is a sum of commuting projectors, as will be the case for the models in this paper.
Then we can cut the system along a codimension-$1$ surface, simply by removing the terms of the Hamiltonian which act across it.
Since the space of states is a tensor product, the two sides are completely decoupled, and since the remaining terms still commute with each other, the gap does not close.
Therefore the cut gives gapped boundaries of $\tau$.\footnote{The cut can leave some degrees of freedom along it unconstrained, in which case we need to add further local terms there to fix them. We assume that this is possible.} 
Continuing in this way we arrive at decoupled cells, and we recover the original system by putting the removed terms back, i.e. by gluing the cells along their gapped boundaries.
In this sense, a system with such a lattice realization is built from its gapped boundaries.
For a chiral system the argument fails, since cutting it necessarily produces gapless modes along the cut; see also \remref{rem:chiral}.
In \remref{rem:tensor-product-states} we will see the same cutting procedure in terms of the definition of $\mathbb{T}_{d+1}$ given below.

After having established that to describe gapped systems we need to work with enriched categories, it remains to specify which ones we allow.
Physically, there are two natural operations on the boundaries of $\tau$.
First, we can stack a decoupled $d$-dimensional system $a \in \Obj{\mathbb{T}_{d}}$ on a boundary $x$ to obtain a new boundary $a \otimes_{\mathbb{C}} x$.
Second, we can form direct sums of boundaries, and more generally we can glue boundaries together, which is mathematically a \emph{colimit}.\footnote{The colimits also include the boundaries obtained by the condensations, which we will introduce in Section~\ref{subsec:condensations}.} 
A category with these two operations, compatible with each other, is a module over $\mathbb{T}_{d}$, and this leads us to define the $(d+1)$-category $\mathbb{T}_{d+1}$ as
\begin{align}
    \label{eq:nPrC}
    \mathbb{T}_{d+1} \coloneqq \Mod_{\mathbb{T}_{d}} (\PrL)
\end{align}
where $\PrL$ is the $(\infty,\, 1)$-category of presentable $(\infty,\, 1)$-categories and colimit-preserving functors~\cite[\href{https://kerodon.net/tag/06PF}{Tag 06PF}]{kerodon}
\footnote{More precisely, the 1-morphisms of $\PrL$ preserves small colimits.}
\footnote{Since $\mathbb{T}_d$ is symmetric monoidal, there is no distinction between left and right $\mathbb{T}_d$-modules.}
\footnote{Strictly speaking, there is a set-theoretic size issue for $d \ge 2$, since $\mathbb{T}_{d}$ itself is not presentable. We implicitly use its resolution given in~\cite{stefanich2020presentableinftyncategories,Aoki2025nPr}.}.
In words, an object of $\mathbb{T}_{d+1}$ is a category $\tau$ which has all the small colimits and on which $\mathbb{T}_{d}$ acts by the stacking $a \otimes_{\mathbb{C}} x$, and a 1-morphism $\tau_1 \lto \tau_2$ is a functor which preserves both structures.
Physically, a 1-morphism is an interface between $\tau_1$ and $\tau_2$, and the functor sends a boundary of $\tau_1$ to the boundary of $\tau_2$ obtained by fusing the interface with it.
The $(d+1)$-dimensional vacuum is $\mathbb{T}_{d} \in \Obj{\mathbb{T}_{d+1}}$, on which $\mathbb{T}_{d}$ acts by its own stacking $\boxtimes_{d}$.
This matches with the expectation from above, since a boundary of the vacuum is simply a decoupled $d$-dimensional system.
More generally, a 1-morphism from the vacuum $\mathbb{T}_{d}$ to $\tau$ is determined by the image of the unit object of $\mathbb{T}_{d}$, so that the gapped boundaries of $\tau$ are exactly the objects of $\tau$.
In this way our assumption is built into the definition.

Notice that the definition~\eqref{eq:nPrC} involves only the stacking of $\mathbb{T}_{d}$ on the boundaries and their colimits, and not the slabs $\underline{\inftyMap{\tau}}(x,\, y)$ with which we started.
Nothing from the argument above is lost, though. The slabs are determined by the action of $\mathbb{T}_{d}$, and vice versa; see~\cite{Heine2023equivalenceenrichedinftycategoriesinftycategories} and~\cite[Theorem~3.4]{Aoki2025nPr}.
In this sense, \eqref{eq:nPrC} encodes our assumption, together with the existence of colimits, and nothing more.
We note that $\mathbb{T}_{d+1}$ is large: since all the colimits are allowed, it contains systems and boundaries with infinitely many ground states, such as an infinite-dimensional vector space in $\mathbb{T}_{0+1}$.
The systems for which we construct lattice models are much smaller, and we will single them out in \remref{rem:Karoubi-completeness}.

The following two remarks explain the definition~\eqref{eq:nPrC} further, from a mathematical and from a physical point of view, respectively.
\remref{rem:module-enriched} constructs the slab $\underline{\inftyMap{\tau}}(x,\, y)$ from the action of $\mathbb{T}_{d}$.
\remref{rem:tensor-product-states} shows that, by using the definition recursively, we can cut a system into small cells, and that this leads to the tensor product structure of the space of states of a lattice model.

\begin{myremark}[label=rem:module-enriched]{Mathematical motivation: modules and enrichment}
    The definition \eqref{eq:nPrC} is motivated by the definition of $\nPrC{d}$ introduced in~\cite{Aoki2025nPr,Scholze2026Gestalten}. 
    Although it involves only the action of $\mathbb{T}_{d}$, we can regard $\mathbb{T}_{d+1}$ as a $(d+1)$-category of $\mathbb{C}$-linear $d$-categories, from the following naive consideration:
    an object $\tau \in \Obj{\nPrC{d}}$ is a presentable $(\infty,\, 1)$-category $\tau \in \Obj{\PrL}$ with a $\mathbb{T}_{d}$-module action
    \begin{align}
        \otimes_{\mathbb{C}} \colon \mathbb{T}_d \times \tau \lto \tau,
    \end{align}
    which preserves small colimits in each variable.
    Then the adjoint functor theorem~\cite[\href{https://kerodon.net/tag/06Q5}{Tag 06Q5}]{kerodon} applies to the colimit-preserving functor $(\mhyphen)\otimes_{\mathbb{C}} x \colon \mathbb{T}_d \lto \tau$ for each $x \in \Obj{\tau}$ and there exists a right adjoint
    \begin{align}
        \underline{\inftyMap{\tau}}(x,\, \mhyphen) \colon \tau \lto \mathbb{T}_d.
    \end{align}
    This functor provides us with a $\mathbb{T}_d$-enriched mapping space $\underline{\inftyMap{\tau}}(x,\, y) \in \Obj{\mathbb{T}_d}$ of $\tau$ for each $x,\, y \in \Obj{\tau}$, which is characterized by
    \begin{align}
        \inftyMap{\mathbb{T}_{d}} \bigl( a,\, \underline{\inftyMap{\tau}}(x,\, y) \bigr) \simeq \inftyMap{\tau} (a \otimes_{\mathbb{C}} x,\, y)
    \end{align}
    for each $a \in \Obj{\mathbb{T}_{d}}$.
    This is the slab bounded by the boundaries $x$ and $y$ which we discussed above.
    Conversely, the same formula determines the action $a \otimes_{\mathbb{C}} x$ from the enriched mapping spaces.
    In this sense, the objects of $\mathbb{T}_{d+1}$ are $(\infty,\, 1)$-categories enriched over the $(\infty,\, 1)$-category of $\mathbb{C}$-linear $(d-1)$-categories, i.e. $\mathbb{C}$-linear $d$-categories.
    
    The $(d+1)$-category structure of $\mathbb{T}_{d+1}$ comes from the fact that $\mathbb{T}_{d+1} \in \Obj{\mathbb{T}_{d+2}}$.
    In particular, $\mathbb{T}_{d+1}$ is enriched over itself: the codimension 1 interfaces between $\tau_1,\, \tau_2 \in \Obj{\mathbb{T}_{d+1}}$ form an object of $\mathbb{T}_{d+1}$.
    For more details, see~\cite{Heine2023equivalenceenrichedinftycategoriesinftycategories,stefanich2020presentableinftyncategories}.
\end{myremark}

\begin{myremark}[label=rem:tensor-product-states]{Physical motivation: tensor product Hilbert spaces}
    The definition~\eqref{eq:nPrC} implies the spaces of states of our lattice models are tensor products over the sites.
    The idea is to cut a system along its gapped boundaries, one direction at a time.
    Let $\sigma \in \Obj{\mathbb{T}_{m+1}}$.
    An object $x \in \Obj{\sigma}$ is the same as a $1$-morphism $(\mhyphen) \otimes_{\mathbb{C}} x \colon \mathbb{T}_m \lto \sigma$, i.e. a gapped boundary of $\sigma$, and the mapping object $\underline{\inftyMap{\sigma}}(x,\, y) \in \Obj{\mathbb{T}_m}$ is the $m$-dimensional system obtained by putting $\sigma$ on a slab bounded by $x$ and $y$.
    We consider only the boundaries $x$ for which $(\mhyphen) \otimes_{\mathbb{C}} x$ has a right adjoint in $\mathbb{T}_{m+1}$ (Definition~\ref{def:adjunction}), which is a finiteness condition on $x$.
    Since the action is associative, $(a \boxtimes_m b) \otimes_{\mathbb{C}} x \simeq a \otimes_{\mathbb{C}} (b \otimes_{\mathbb{C}} x)$, the composition of mapping objects is a $1$-morphism of $\mathbb{T}_m$
    \begin{align}
        \underline{\inftyMap{\sigma}}(y,\, z) \boxtimes_m \underline{\inftyMap{\sigma}}(x,\, y) \lto \underline{\inftyMap{\sigma}}(x,\, z).
        \label{eq:slab-composition}
    \end{align}
    Its source is the stacking of two adjacent slabs, which are decoupled as long as the boundary $y$ between them is present, and the map removes $y$:
    \begin{align}
        \mathfig[]{./tikz/2d/out/slab-two.pdf} \;\lto\; \mathfig[]{./tikz/2d/out/slab-one.pdf} .
    \end{align}
    Here a red line is a boundary $(\mhyphen) \otimes_{\mathbb{C}} w$ and a blue line is $\underline{\inftyMap{\sigma}}(w,\, \mhyphen)$.
    Moreover, a slab of a stack is the stack of the slabs,
    \begin{align}
        \underline{\inftyMap{\sigma^{\boxtimes M}}}\bigl(x^{\boxtimes M},\, x^{\boxtimes M}\bigr) \simeq \underline{\inftyMap{\sigma}}(x,\, x)^{\boxtimes M},
        \label{eq:slab-stack}
    \end{align}
    since the stacking $\boxtimes_{m+1}$ preserves adjunctions.

    Now let $\tau \in \Obj{\mathbb{T}_{d+1}}$ and choose boundaries recursively: $x_1 \in \Obj{\tau}$ and $x_{k+1} \in \Obj{V_k}$, where $V_0 \coloneqq \tau$ and $V_k \coloneqq \underline{\inftyMap{V_{k-1}}}(x_k,\, x_k) \in \Obj{\mathbb{T}_{d+1-k}}$, each with the right adjoint assumed above.
    We cut space one direction at a time.
    Suppose that after cutting the first $k$ directions we have $M_k \coloneqq N_1 \cdots N_k$ decoupled pieces, i.e. the object $V_k^{\boxtimes M_k} \in \Obj{\mathbb{T}_{d+1-k}}$, with $M_0 \coloneqq 1$.
    We cut all of them at once, $N_{k+1}$ times along the boundary $x_{k+1}^{\boxtimes M_k}$.
    By~\eqref{eq:slab-stack} each slab is $V_{k+1}^{\boxtimes M_k}$, and by~\eqref{eq:slab-composition}, now in $\mathbb{T}_{d-k}$, the $N_{k+1}$ decoupled slabs form $V_{k+1}^{\boxtimes M_{k+1}}$.
    After all $d$ spatial directions are cut, only the time direction is left, and we arrive in $\mathbb{T}_{0+1} = \VEC{\mathbb{C}}$, where $\boxtimes$ is $\otimes_{\mathbb{C}}$.
    The result is $V_d^{\otimes N_1 \cdots N_d}$: one copy of the vector space $V_d$ for each cell, i.e. $V_d$ is the Hilbert space of a single lattice site.
    For $d = 2$ and $N_1 = N_2 = 3$:
    \begin{align}
        \mathfig[]{./tikz/2d/out/cut-bulk.pdf}
        \;\leadsto\;
        \underset{\textstyle V_1^{\boxtimes N_1}}{\mathfig[]{./tikz/2d/out/cut-strips.pdf}}
        \;\leadsto\;
        \underset{\textstyle V_2^{\otimes N_1 N_2}}{\mathfig[]{./tikz/2d/out/cut-cells.pdf}}
    \end{align}
    This is the space of states with all boundaries present, i.e. before the cells are coupled; the couplings, which remove the boundaries, are the subject of the following sections.
\end{myremark}

Now fix a $(d+1)$-dimensional gapped nonchiral system $\tau \in \Obj{\mathbb{T}_{d+1}}$. 

\begin{mydef}[label=def:codim-k-operators]{Codimension $k$ operators~\cite{Theo2022}}
    The \emph{$(d+1-k)$-category of codimension $k$ operators in $\tau$}, denoted as $\Omega^k_{\tau}(\mathbb{T}_{d+1})$, is the mapping $(d+1-k)$ category from the identity $(k-1)$-morphism $\underbrace{\Id_{\Id_{\dots \Id_{\tau}}}}_{(k-1)\text{-times}}$ to itself.
    i.e.
    \begin{align}
        \Omega_{\tau}(\mathbb{T}_{d+1}) &\coloneqq \End_{\mathbb{T}_{d+1}}(\tau),\\ 
        \Omega^2_{\tau}(\mathbb{T}_{d+1}) &\coloneqq \End_{\Omega_{\tau}(\mathbb{T}_{d+1})} (\Id_\tau),\\ 
        \Omega^3_{\tau}(\mathbb{T}_{d+1}) &\coloneqq \End_{\Omega^2_{\tau}(\mathbb{T}_{d+1})} (\Id_{\Id_\tau}),
    \end{align}
    and so on.
\end{mydef}

A graphical calculus of the $(d+1)$-category $\mathbb{T}_{d+1}$ supports the Definition~\ref{def:codim-k-operators}. 
For example, an object of the 2-category $\Omega_{\tau}(\mathbb{T}_{2+1}) \in \Obj{\mathbb{T}_{3}}$ corresponds to a diagram of a 1-morphism in $\mathbb{T}_{2+1}$:
\begin{align}
    \mathfig[width=.25\linewidth]{./tikz/3d/out/surface.pdf},
\end{align}
and physically such an extended operator is called a \emph{surface operator} in $\tau$.
An object of the 1-category $\Omega^2_{\tau}(\mathbb{T}_{2+1}) \in \Obj{\mathbb{T}_{2}}$ corresponds to a diagram of a 2-morphism in $\mathbb{T}_{2+1}$:
\begin{align}
    \mathfig[width=.25\linewidth]{./tikz/3d/out/line.pdf},
\end{align}
and physically such an extended operator is called a \emph{line operator} in $\tau$.
An object of the 0-category $\Omega^3_{\tau}(\mathbb{T}_{2+1}) \in \Obj{\mathbb{T}_{1}}$ corresponds to a diagram of a 3-morphism in $\mathbb{T}_{2+1}$:
\begin{align}
    \mathfig[width=.25\linewidth]{./tikz/3d/out/point.pdf},
\end{align}
and physically such an extended operator is called a \emph{point operator} in $\tau$.

A graphical calculus also suggests that the $\mathbb{C}$-linear $(d+1-k)$-category $\Omega^k_{\tau}(\mathbb{T}_{d+1})$ should be an $\mathbb{E}_k$-algebra object in $\mathbb{T}_{d+2-k}$.
For example, $\Omega_{\tau}(\mathbb{T}_{2+1}) \in \Obj{\mathbb{T}_3}$ becomes a \emph{$\mathbb{C}$-linear monoidal 2-category}, i.e. an $\mathbb{E}_1$-algebra object in the 3-category of $\mathbb{C}$-linear 2-categories $\mathbb{T}_3$,
whose multiplication map is the composition of 1-morphisms functor 
\begin{align}
    \square \colon \End_{\mathbb{T}_3} (\tau) \times \End_{\mathbb{T}_3} (\tau) \lto \End_{\mathbb{T}_3} (\tau)
\end{align}
of $\mathbb{T}_3$.  
The monoidal unit is the identity 1-morphism $\Id_\tau \in \Obj{\End_{\mathbb{T}_3} (\tau)}$.

$\Omega^2_{\tau}(\mathbb{T}_{2+1}) \in \Obj{\mathbb{T}_2}$ becomes an $\mathbb{E}_1$ algebra object in the 2-category $\mathbb{T}_{2}$.
The multiplication map is the composition of 2-morphisms functor 
\begin{align}
    \odot \colon \End_{\End_{\mathbb{T}_3} (\tau)} (\Id_\tau) \times \End_{\End_{\mathbb{T}_3} (\tau)} (\Id_\tau) \lto \End_{\End_{\mathbb{T}_3} (\tau)} (\Id_\tau)
\end{align}
and the monoidal unit is the identity 2-morphism $\Id_{\Id_\tau} \in \Obj{\End_{\End_{\mathbb{T}_3} (\tau)} (\Id_\tau)}$.
However, this is not the only way to multiply line operators, since we can also fuse them along the 1st direction.
Indeed, $\Id_\tau \square \Id_\tau \simeq \Id_\tau$ implies that the functor $\square$ above restricts to a second multiplication map
\begin{align}
    \square \colon \End_{\End_{\mathbb{T}_3} (\tau)} (\Id_\tau) \times \End_{\End_{\mathbb{T}_3} (\tau)} (\Id_\tau) \lto \End_{\End_{\mathbb{T}_3} (\tau)} (\Id_\tau)
\end{align}
with the same monoidal unit $\Id_{\Id_\tau}$.
The two multiplications are compatible with each other: since $\square$ is a functor of 2-categories, it preserves the composition $\odot$, i.e. we have the interchange law
\begin{align}
    (\phi \square \psi) \odot (\phi' \square \psi') \simeq (\phi \odot \phi') \square (\psi \odot \psi').
\end{align}
In other words, $\square$ is a morphism of $\mathbb{E}_1$-algebras with respect to $\odot$, and therefore $\Omega^2_{\tau}(\mathbb{T}_{2+1})$ is an $\mathbb{E}_1$-algebra object in the category $\Alg_{\mathbb{E}_1}(\mathbb{T}_2)$ of $\mathbb{E}_1$-algebras.
By the Dunn additivity theorem~\cite[Theorem 5.1.2.2]{Lurie2017HA}, we have $\Alg_{\mathbb{E}_1} \bigl( \Alg_{\mathbb{E}_1}(\mathbb{T}_2) \bigr) \simeq \Alg_{\mathbb{E}_2} (\mathbb{T}_2)$, so that $\Omega^2_{\tau}(\mathbb{T}_{2+1})$ is an $\mathbb{E}_2$-algebra object in $\mathbb{T}_2$, i.e. a \emph{$\mathbb{C}$-linear braided monoidal 1-category}.
The braiding $\phi \odot \psi \simeq \psi \odot \phi$ is induced by the interchange law, a.k.a. the tensorator of the 3-category $\mathbb{T}_3$: graphically, we use the two transverse directions to move one line around the other.

Similarly, $\Omega^3_{\tau}(\mathbb{T}_{2+1}) \in \Obj{\mathbb{T}_1}$ becomes an $\mathbb{E}_3$-algebra in $\VEC{\mathbb{C}}$, i.e. a commutative algebra over $\mathbb{C}$.

\begin{mylem}[label=lem:monoidal-str]{{$\mathbb{E}_k$}-algebra structure of {$\Omega^k(\tau)$}}
    The $\mathbb{C}$-linear $(d+1-k)$-category $\Omega^k_{\tau}(\mathbb{T}_{d+1})$ is an $\mathbb{E}_k$-algebra object in $\mathbb{T}_{d+2-k}$.
\end{mylem}

\begin{proof}
    Apply ~\cite[Corollary 6.3.11.]{GepnerHaugseng2013enriched} or \cite[Lemma 3.30.]{CalaqueScheimbauer2015cobordisms}.
\end{proof}

A similar argument holds when we start from an $m$-morphism of $\mathbb{T}_{d+1}$. 
Physically, the Lemma~\ref{lem:monoidal-str-m} refers to the OPE structure of the extended operators internal to a codimension $m$ gapped interface, which is itself internal to $(d+1)$-dimensional gapped systems.
Inside the interface, a codimension $k$ operator has $k$ transverse directions, and the fusion along them provides the $\mathbb{E}_k$-algebra structure; for $m=0$ we recover Lemma~\ref{lem:monoidal-str}.
The case $m=k=1$ will be important later: the codimension $1$ operators on a gapped boundary form a monoidal $(d-1)$-category, which is the non-invertible symmetry of Section~\ref{subsec:gauging-viewpoint}.

\begin{mylem}[label=lem:monoidal-str-m]{}
    Fix $0 \le m < d+1$ and $1 \le k \le d + 1 - m$. 
    For arbitrary $m$-morphism $f \colon x \lto y$ in $\mathbb{T}_{d+1}$, the mapping $(d + 1 - m - k)$-category from the identity $(m+k-1)$-morphism $\underbrace{\Id_{\Id_{\dots \Id_f}}}_{(k-1)\text{-times}}$ to itself is an $\mathbb{E}_{k}$-algebra object in $\mathbb{T}_{d+2 - m - k}$.
\end{mylem}

\begin{proof}
    Apply Lemma~\ref{lem:monoidal-str} to the $(d + 1 - m)$-category $\inftyMap{\inftyMap{\dots \inftyMap{\mathbb{T}_{d+1}}(\tau_1,\, \tau_2)}}(x,\, y)$ and its object $f$.
\end{proof}

Finally, let us consider the interfaces from the $(d+1)$-dimensional vacuum to itself.
Since there is nothing on either side, such an interface is simply a decoupled $d$-dimensional system, and conversely we can place any $d$-dimensional system inside the vacuum.
Therefore, we expect that the $d$-category of these interfaces is the $d$-category $\mathbb{T}_d$ of all the $d$-dimensional systems.

\begin{mylem}[label=lem:StRing-Pr]{}
    There is an equivalence of $d$-categories 
    \begin{align}
        \Omega_{\mathbb{T}_d}(\mathbb{T}_{d+1}) \simeq \mathbb{T}_{d}
    \end{align}
\end{mylem}

\begin{proof}
    Since we define $\mathbb{T}_{d+1}$ as the $(d+1)$-category of $\mathbb{T}_d$-modules, a kind of Eilenberg-Watts argument applies.
    The equivalence is given by
    \begin{align}
        I^{(d)} \colon \End_{\mathbb{T}_{d+1}} (\mathbb{T}_d) &\lto \mathbb{T}_d, \\
        f &\lmto f(1_{\mathbb{T}_{d}}),
    \end{align}
    whose inverse is
    \begin{align}
        J^{(d)} \colon \mathbb{T}_d &\lto \End_{\mathbb{T}_{d+1}} (\mathbb{T}_d), \\
        \tau &\lmto \tau \boxtimes_{d} (\mhyphen).
    \end{align}
    For more details, see~\cite{Scholze2026Gestalten}.
\end{proof}

Under this equivalence, the composition of interfaces becomes the stacking $\boxtimes_{d}$ of $d$-dimensional systems.
By applying Lemma~\ref{lem:StRing-Pr} repeatedly, we also obtain $\Omega^{k}_{\mathbb{T}_{d}}(\mathbb{T}_{d+1}) \simeq \mathbb{T}_{d+1-k}$ for $1 \le k \le d$, and in particular $\Omega^{d}_{\mathbb{T}_{d}}(\mathbb{T}_{d+1}) \simeq \VEC{\mathbb{C}}$.
This is how a higher-categorical diagram in the vacuum can eventually be read as a vector space, which we will use to define the spaces of states of our lattice models.

\begin{myremark}[label=rem:iso-vs-phase]{Isomorphism classes of systems and phases}
    We stress that an object of $\mathbb{T}_{d+1}$ is a single RG-fixed point system, and not a gapped \emph{phase}.
    Two systems are isomorphic if there is an invertible topological interface between them, whereas they are in the same phase if they can be connected by a continuous path of gapped systems.
    A phase is therefore a \emph{deformation class}, and to define it we need to equip the moduli space of systems with a continuous topology.

    The definition of $\mathbb{T}_{d+1}$ does not involve such a topology, and this is reflected in the fact that $\mathbb{T}_{d+1}$ is a \emph{weak $(d+1)$-category}, rather than a more general $(\infty,\, d+1)$-category.
    Indeed, the definition~\eqref{eq:nPrC} starts from the ordinary category $\mathbb{T}_{0+1} = \VEC{\mathbb{C}}$, whose morphisms form mere sets, and therefore the $(d+1)$-morphisms of $\mathbb{T}_{d+1}$ form mere sets as well.
    In terms of Definition~\ref{def:codim-k-operators}, the point operators $\Omega^{d+1}_{\tau}(\mathbb{T}_{d+1})$ form a $0$-category: two point operators are either equal or different, and it makes no sense to ask for a path from one to the other.
    In other words, $\mathbb{C}$ is given the discrete topology, as in~\cite[Section~2.2]{FreedHopkins_2021}.
    If we instead kept track of continuous families, a path of systems would give an isomorphism, a path of $(d+1)$-morphisms would give an invertible $(d+2)$-morphism, a path of such paths would give an invertible $(d+3)$-morphism, and so on.
    The result would be an $(\infty,\, d+1)$-category, whose isomorphism classes of objects are the phases.
\end{myremark}

\begin{myremark}[label=rem:chiral]{}
    There are some attempts for extending the definition of the $(d+1)$-category $\mathbb{T}_{d+1}$ to contain \emph{chiral} gapped systems~\cite{henriques2017chernsimonstheoryassignspoint,BDH2019conformalnetsvdualizability,Kong2019gapless2d-part1,Kong2019gapless2d-part2,FST2026fullylocalreshetikhinturaevtheories}. It is important to note that such constructions describe systems which explicitly break the tensor product Hilbert space assumption (\remref{rem:tensor-product-states}).
\end{myremark}

\begin{myremark}[]{}
    The sequence $(\mathbb{T}_{0+1},\, \mathbb{T}_{1+1},\, \dots)$ is a \emph{Stefanich ring} in the context of gestalten theory~\cite{Scholze2026Gestalten}.
\end{myremark}

\subsection{Condensations and their graphical calculus}
\label{subsec:condensations}

The $(d+1)$-category $\mathbb{T}_{d+1}$ tells us which systems and which interfaces there are, but not how to construct one system from another.
The operation which does this is called a \emph{condensation}, and all the systems for which we construct lattice models in this paper are obtained from the vacuum in this way.
We first explain the idea in low dimensions, without assuming any familiarity with it.
We then use it to motivate a further assumption on $\mathbb{T}_{d+1}$ which we make in the rest of the paper (\remref{rem:Karoubi-completeness}), and finally we review the precise definitions.

We start with the simplest case of $(0+1)$ dimensions, where a system is a vector space $V \in \Obj{\mathbb{T}_{0+1}}$.
A projector $P \colon V \lto V$ with $P^2 = P$ selects a smaller system $W \coloneqq \im P$; for example, $P$ can be the projector onto the ground states of a Hamiltonian acting on $V$.
The relation between $V$ and $W$ is described by the projection $r \colon V \lto W$ and the inclusion $i \colon W \lto V$, which satisfy
\begin{align}
    r \circ i = \Id_W,
    \qquad
    i \circ r = P.
    \label{eq:projector-splitting}
\end{align}
We say that $W$ is obtained from $V$ by \emph{condensing} $P$.
The important point is that $P$ is an operator of the original system $V$, and that it determines the new system $W$ completely.

Let us next consider two systems $x,\, y$ in $(1+1)$ dimensions, and gapped interfaces $r \colon x \lto y$ and $i \colon y \lto x$ between them.
Most naively, one would again require $r \circ i = \Id_y$.
Since $r \circ i$ is a thin strip of $x$ inserted in $y$, this would mean that such a strip can be removed without any effect, which is too strong.
For example, let $x$ be the vacuum and let $y$ be the direct sum of two copies of it, i.e. the system with two degenerate vacua.
Across a strip of $x$ the vacuum of $y$ can change from one to the other, while across $\Id_y$ it cannot, and therefore $r \circ i$ is never $\Id_y$.
What we should require instead is that $r \circ i$ \emph{contains} $\Id_y$, in the same sense as $V$ contains $W$ above.
Namely, there are topological junctions $\epsilon \colon r \circ i \Longrightarrow \Id_y$ and $\gamma \colon \Id_y \Longrightarrow r \circ i$ which satisfy $\epsilon \circ \gamma = \Id_{\Id_y}$.

This condition has a simple graphical meaning: we can open a hole of $x$ inside $y$ by $\gamma$ and close it again by $\epsilon$, without changing anything.
We can then punch as many holes as we like and enlarge them, until $y$ is reduced to a thin network:
\begin{align}
    \mathfig[]{./tikz/2d/out/cond-network-y.pdf}
    \;=\;
    \mathfig[]{./tikz/2d/out/cond-network-holes.pdf}
    \;\simeq\;
    \mathfig[]{./tikz/2d/out/cond-network-A.pdf}.
    \label{fig:cond-network}
\end{align}
In the last picture we are left with the original system $x$, filled with a network of its line operator $A \coloneqq i \circ r$.
The precise shape of the network does not matter, since we can freely add and remove holes.
Thus $y$ is what we obtain when $A$ proliferates in $x$, hence the name condensation.
The line operator $A$ plays the role of the projector $P$: it is an operator of the original system $x$ and, together with its junctions, it determines the new system $y$.

This procedure is familiar in physics.
When $A = \bigoplus_{g \in G} g$ is the sum of the lines which implement a non-anomalous finite symmetry $G$ of $x$, the network of $A$ is a sum over flat $G$ gauge fields, and $y$ is the system obtained by \emph{gauging} $G$~\cite{Frohlich2009orbifold,BhardwajTachikawa2017gauging2d}.
The condensation of bosonic anyons in $(2+1)$ dimensions~\cite{kong2014anyon} is of the same kind.

The pattern continues to higher dimensions.
An $n$-condensation of $x$ onto $y$, denoted as $x \lcond y$, consists of $r$ and $i$ as above, together with an $(n-1)$-condensation $r \circ i \lcond \Id_y$.
The recursion ends with an equality, as in~\eqref{eq:projector-splitting}.

Let us now phrase this in the general weak $n$-category theory.
Fix an $n$-category $\Cat{C}$.
Mathematically, an \emph{$n$-condensation} $x \lcond y$ in $\Cat{C}$, as introduced in~\cite{gaiotto2025condensationshighercategories}, is a categorified \emph{split surjection}.
A \emph{condensation monad} on $\tau \in \Obj{\Cat{C}}$ is a categorified \emph{idempotent} $A \in \Obj{\End_{\Cat{C}}(\tau)}$ in an $n$-category $\Cat{C}$, and an \emph{$n$-condensate} of a condensation monad $A \in \Obj{\End_{\Cat{C}} (\tau)}$ is its splitting $\tau \lcond \tau_{/A}$.
The ambient $n$-category $\Cat{C}$ is called \emph{Karoubi complete} iff all its mapping $(n-1)$-categories are Karoubi complete\footnote{An $n$-category $\Cat{C}$ is called \emph{locally Karoubi complete} iff it satisfies this condition.} and all its condensation monads have their condensates.
A Karoubi complete 1-category is a 1-category all of whose idempotents split.

Physical meaning of an $n$-condensation is clear when we take $n=d+1$ and $\Cat{C} = \mathbb{T}_{d+1}$.
In the $(d+1)$-category $\mathbb{T}_{d+1}$, a condensation monad $A \in \Obj{\Omega_{\tau}(\mathbb{T}_{d+1})}$, is called a \emph{condensable algebra} of the $(d+1)$-dimensional gapped system $\tau \in \Obj{\mathbb{T}_{d+1}}$, and its splitting $\tau_{/A} \in \Obj{\mathbb{T}_{d+1}}$ is a new $(d+1)$-dimensional gapped system obtained by the \emph{gauging} procedure of $\tau$ along the condensable algebra $A$.
We can also consider a condensation monad $A \in \Obj{\End(f)}$ on a $k$-morphism $f$ and its condensate $f \lcond f_{/A}$ in mapping $(d+1-k)$-categories of $\mathbb{T}_{d+1}$.  In such a context, the new codimension $k$ topological interface $f_{/A}$ is called a \emph{condensation defect}.
We overview this perspective in the next subsection.

Let us finally turn to lattice models.
A commuting projector model starts from decoupled degrees of freedom, i.e. from a trivial system, and turns on local projectors which lead to a nontrivial one.
From the viewpoint above, this is a condensation from the vacuum.
For this reason, we only consider systems $\tau \in \Obj{\mathbb{T}_{d+1}}$ which come with a $(d+1)$-condensation from the $(d+1)$-dimensional vacuum onto $\tau$, and we do not need to know about the other objects of $\mathbb{T}_{d+1}$.
The 1-morphism $r$ of such a condensation is a gapped boundary of $\tau$, which is in line with our restriction to non-chiral systems.
Conversely, it was argued in~\cite[Theorem 2.4.4.]{gaiotto2025condensationshighercategories} that every system which can be condensed from the vacuum admits a commuting projector Hamiltonian.
Restricting ourselves to the systems condensed from the vacuum is also what allows us to make the following assumption on $\mathbb{T}_{d+1}$.

\begin{myremark}[label=rem:Karoubi-completeness]{The small, Karoubi-complete setting}
    The image of a projector on a finite-dimensional vector space is again finite dimensional.
    Thus we can carry out the condensation~\eqref{eq:projector-splitting} entirely within $\VEC{\mathbb{C}}^{\FD}$.
    In higher dimensions we ask for the same closure under gauging, both for systems and for their interfaces of every codimension.

    For our lattice models we use small $\mathbb{C}$-linear $d$-categories.
    Starting with $\Cat{V}=\VEC{\mathbb{C}}$, we form $\nCatC{d}=d\mathrm{Cat}(\Cat{V})$ by iterated weak enrichment~\cite{GepnerHaugseng2013enriched}.
    Thus $\nCatC{0}=\Cat{V}$ and an object of $\nCatC{d}$ for $d\geq 1$ is a small category enriched in $\nCatC{(d-1)}$.
    Following Gaiotto and Johnson-Freyd (GJF)~\cite{gaiotto2025condensationshighercategories} and Johnson-Freyd~\cite{Theo2022}, we write $\nKarCatC{d}$ for the full subcategory of additive Karoubi complete objects.
    GJF describe how to complete a linear $d$-category $\Cat{C}$ starting with its mapping categories.
    Once these are additive and Karoubi complete, one adjoins finite direct sums of objects and then splits condensation monads, obtaining $\Kar(\MAT(\Cat{C}))$.
    The universal property in the GJF description says that every linear functor from $\Cat{C}$ to an additive Karoubi complete target extends to this completion uniquely up to contractible choice~\cite[Theorem~2.3.11, Remark~2.3.12 and Theorem~4.3.4]{gaiotto2025condensationshighercategories}.

    Zetto gives a recursive construction using enriched Cauchy completion~\cite[Definition~III.4.24]{Zetto2026thesis}.
    Writing $\mathrm{Cat}_+(\Cat{W})$ for the category of small Cauchy complete $\Cat{W}$-enriched categories, he sets
    \begin{align*}
        0\mathrm{Cat}_+(\Cat{V}) &= \Cat{V}, &
        d\mathrm{Cat}_+(\Cat{V}) &= \mathrm{Cat}_+\bigl((d-1)\mathrm{Cat}_+(\Cat{V})\bigr).
    \end{align*}
    As in the GJF construction, one first completes the mapping categories.
    For $d\geq 2$, imposing Cauchy completeness just at the last step, with enrichment in $(d-1)\mathrm{Cat}(\Cat{V})$, would detect only ordinary idempotent completeness of the underlying $(\infty,1)$-category~\cite[Proposition~III.3.100]{Zetto2026thesis}.

    For every $d$, the full inclusion $d\mathrm{Cat}_+(\Cat{V})\hookrightarrow d\mathrm{Cat}(\Cat{V})$ admits a symmetric monoidal left adjoint, the \emph{full Cauchy completion} $\Cat{C}\mapsto\widehat{\Cat{C}}$.
    In particular, stacking two completed systems amounts to stacking them in $\nCatC{d}$ and completing the result.
    The tensor product and its unit are given by
    \begin{align*}
        \tau\widehat{\boxtimes}_{d+1}\sigma
        &\simeq \widehat{\tau\boxtimes_{d+1}\sigma}, &
        1_{d\mathrm{Cat}_+(\Cat{V})}
        &\simeq \widehat{\deloop{}^{d}1_{\Cat{V}}},
    \end{align*}
    where $\deloop{}^d$ denotes $d$ successive deloopings~\cite[Proposition~III.4.25 and Definition~III.4.26]{Zetto2026thesis}.
    The self-enrichments of $d\mathrm{Cat}(\Cat{V})$ and $d\mathrm{Cat}_+(\Cat{V})$ make the latter a full sub-$(d+1)$-category of the former~\cite[Observation~III.4.28]{Zetto2026thesis}.

    \emph{We use the small setting for the lattice construction and the presentable setting of~\eqref{eq:nPrC} for reconstruction by module categories.}
    We write $\nVecC{d}$ for the vacuum in either setting (see \remref{rem:KarCat-unit}).
    For example, in $(1+1)$ dimensions the two vacua are $\VEC{\mathbb{C}}^{\FD}$ and $\VEC{\mathbb{C}}$, respectively.
    Passing to linear presheaves on the first gives the second.
    More generally, the enriched presheaf functor identifies $\mathrm{Cat}_+(\Cat{V})$ with the category of atomically generated presentable $\Cat{V}$-modules and internally left adjoint functors~\cite[Corollary~III.3.6 and Proposition~III.3.112]{Zetto2026thesis}.

\end{myremark}

\begin{myremark}[label=rem:nKarCat]{What is known about {$\nKarCatC{d}$}}
    In this remark, we summarize to what extent the definition of $\nKarCatC{d}$ and its symmetric monoidal structure are mathematically established.
    Readers mainly interested in physics can skip it.

    There are two natural ways to define $\nKarCatC{d}$.
    The first one is what we used in \remref{rem:Karoubi-completeness}: we require that finite direct sums exist and that all the condensation monads have their condensates, at every categorical level~\cite{gaiotto2025condensationshighercategories,Theo2022}.
    This is the definition with a direct physical meaning.
    The second one is recursive in $d$, in the same spirit as~\eqref{eq:nPrC}.
    We start from $\nKarCatC{0} \coloneqq \VEC{\mathbb{C}}$, and define the objects of $\nKarCatC{d}$ as the small categories enriched over $\nKarCatC{(d-1)}$ which are \emph{Cauchy complete}, i.e. which have all the colimits that are preserved by every enriched functor.
    The advantage of the second definition is that the symmetric monoidal structure is available for all $d$, by applying~\cite[Corollary 5.56.]{Heine2024higheralgebraweightedcolimits} repeatedly.
    The question is then whether the two definitions agree.
    \begin{itemize}
        \item
        For $d=1$ they agree, since a $\mathbb{C}$-linear category is Cauchy complete if and only if it has finite direct sums and all its idempotents split~\cite{BDSV2015modular}.
        The symmetric monoidal 2-category $\nKarCatC{1}$ appears in the literature under various names: $\widehat{\mathbb{C}\mhyphen\mathrm{CAT}}$ in~\cite[Appendix]{tillmann1998sstructuresklinearcategoriesdefinition}, $2\bm{\mathrm{Vect}}_{\mathbb{C}}$ in~\cite{BDSV2015modular}, and $\mathrm{\bm{CauchLin}}$ in~\cite{Baez2023schurfunctorscategorifiedplethysm}.
        \item
        For $d=2$, it was proved in~\cite{kammermeier2026bicategoricalidempotentcompletion} that the Karoubi completion and the Cauchy completion agree for the bicategories whose mapping categories are idempotent complete.
        In the $\mathbb{C}$-linear setting, the tensor product $\widehat{\boxtimes_{3}}$ of two objects of $\nKarCatC{2}$ was constructed in~\cite{Decoppet2024Deligne} by its universal property.
        On the finite semisimple 2-categories, it is known to provide a symmetric monoidal 3-category~\cite{Decoppet2024dualizability}.
        This is sufficient for our purpose, since all the $(2+1)$-dimensional systems condensed from the vacuum are of this type.
        \item
        For $d=3$, closely related constructions are the Morita 3-category of separable algebras in a fusion 2-category~\cite{Decoppet2023Morita}, and the orbifold completion of 3-categories~\cite{CarquevilleMuller2025orbifold}.
        The latter is a variant of the Karoubi completion for 3-categories with duals, which is suitable for oriented systems.
        \item
        For arbitrary $d$, Zetto proves that a small $\mathbb{C}$-linear $d$-category belongs to $d\mathrm{Cat}_+(\VEC{\mathbb{C}})$ if and only if its underlying $d$-category is additive and $d$-idempotent complete in his sense~\cite[Theorem~III.6.22(4) and Observation~III.6.23]{Zetto2026thesis}.
        To compare this result with GJF, recall that a $d$-condensation $x\lcond y$ exhibits $y$ as a $d$-retract of $x$ in Zetto's terminology~\cite[Definition~III.5.10]{Zetto2026thesis}.
        Zetto defines $\mathrm{Idem}_d$ as the full subcategory of the walking $d$-retraction $\mathrm{Retr}_d$ on its source $x$.
        A $d$-idempotent in $\Cat{C}$ is a functor $\mathrm{Idem}_d\to\Cat{C}$, and a splitting is an extension to $\mathrm{Retr}_d$~\cite[Definition~III.5.49]{Zetto2026thesis}.
        If $\Cat{C}$ is locally $(d-1)$-idempotent complete, the space of splittings is empty or contractible, and $\Cat{C}$ is $d$-idempotent complete precisely when every $d$-idempotent splits~\cite[Proposition~III.5.62 and Theorem~III.5.64]{Zetto2026thesis}.

        GJF specify a condensation monad by commuting condensation cubes, as in Definition~\ref{def:cond-monad} below.
        The assertion that these cubes present the full subcategory of the walking condensation on its source is Conjecture~2.2.2 of~\cite{gaiotto2025condensationshighercategories}.
        Zetto's theorem does not establish this presentation.
        In general dimension, when we use the GJF description of the full Cauchy completion, we assume that it realizes the same universal property in the chosen model of higher categories (see also~\cite[Remark~1.0.1]{gaiotto2025condensationshighercategories}).

        The convention concerning $\mathbb{T}_{d+1}$ in \remref{rem:Karoubi-completeness} involves a separate assumption.
        We assume that the chosen sequences of condensations correspond in the small and presentable settings and induce isomorphisms of the local state spaces that intertwine the projectors.
        This comparison does not require an equivalence of the ambient $(d+1)$-categories.
    \end{itemize}
\end{myremark}

\begin{myremark}[label=rem:KarCat-unit]{}
    The monoidal unit of the replaced tensor product $\widehat{\boxtimes_{d+1}}$ of $\nKarCatC{d}$ is expected to be a fully-dualizable $d$-category $\nVecC{d} \coloneqq \Sigma^{d-1}(\VEC{\mathbb{C}}^{\FD}) \in \Obj{\nKarCatC{d}}$, where $\Sigma(\mhyphen) \coloneqq \Kar\bigl(\deloop{(\mhyphen)}\bigr)$~\cite[Sec.II.B.]{Theo2022}. The operation $\deloop{(\mhyphen)}$ is called a \emph{delooping}, which maps a monoidal $n$-category $\Cat{C}$ to a one-object $(n+1)$-category $\deloop{\Cat{C}}$.
    Physically, $\nVecC{d}$ is a Karoubi complete $\mathbb{C}$-linear $d$-category whose $k$-morphisms are all the codimension $k$ condensation defects derive from iterated gauging in the trivial vaccume $\VEC{\mathbb{C}}^{\FD}$.
    The universal property of the Karoubi completion leads us to an equivalence
    \begin{align}
        \label{eq:StRing-KarCat}
        \Omega_{\nVecC{d}}(\nKarCatC{d}) \simeq \nVecC{d},
    \end{align}
    which is a version of the Lemma~\ref{lem:StRing-Pr} available in $\nKarCatC{d}$.  Physical meaning of the equivalence \eqref{eq:StRing-KarCat} is that ``a self-interface of a $(d+1)$-dimensional vaccume $\nVecC{d}$ itself constitutes a vaccume''.
    
    We can check this fact for $d=1,\, 2$.  
    Since $\nVecC{1} \coloneqq \VEC{\mathbb{C}}^{\FD}$, there is an equivalence of 1-categories:
    \begin{align}
        I^{(1)} \colon \End_{\nKarCatC{1}}(\nVecC{1}) &\lto \nVecC{1}, \\
        F &\lmto F(\mathbb{C}).
    \end{align}
    The inverse of $I^{(1)}$ is $J^{(1)} \colon V \lmto V \boxtimes (\mhyphen)$.
    Since $\nVecC{2}$ is a 2-category of finite semisimple $\mathbb{C}$-linear 1-categories, the 3-universal property of the Karoubi completion~\cite[Definition 1.2.1.]{Decoppet2020Multifus} induces an equivalence
    \begin{align}
        I^{(2)} \colon \End_{\nKarCatC{2}}(\nVecC{2}) &\lto \nVecC{2}, \\
        F &\lmto F(\nVecC{1}).
    \end{align}
    The inverse of $I^{(2)}$ is given by $J^{(2)} \colon \Cat{C} \lmto \Cat{C} \boxtimes (\mhyphen)$.
\end{myremark}

\begin{myremark}[label=rem:condensable-alg]{}
    Several related algebraic notions which deserves the name \emph{condensable algebra} have appeared in the literature, with different additional structures and assumptions.

    Historically, this kind of notion originates from the subfactor theory~\cite{Longo1994duality,LongoRehren1995subfactor,Mueger2002subfactor},
    and rational conformal field theories~\cite{FRS2002RCFT}.
    The name \emph{condensable algebra} was first introduced in the literature of \emph{anyon condensation}~\cite{kong2014anyon}.

    We use the definition given by~\cite{gaiotto2025condensationshighercategories}, which is only applicable for a gauging of framed submanifolds. We do not require unit and counit of the algebra.
    However, a gauging of oriented submanifolds is often the case of interest.
    The condensable algebra involving the gauging of the orientale submanifolds is called an \emph{orbifold datum} which was introduced in the literature of defect TQFTs~\cite{Frohlich2009orbifold,Carqueville2016orbifold-bicat}, and generalized to arbitrary dimensions in~\cite{CRS2017orbifold-ndim}.
    We compare an orbifold datum and a condensation later in the Appendix~\ref{subsec:orbifold}.
    In general, we should consider the notion of a condensable algebra compatible with some homotopy fixed point data of $\mathbb{T}_{d+1}$, with respect to the tangential structure of the submanifold we try to gauge (e.g. orientation, spin structure, unorientable submanifolds, etc.). For more details, see for example~\cite{CarquevilleLueders2025orbifold}.
\end{myremark}

Form now on, we review the definition of an $n$-condensation and an $n$-condensation monad.
Note that a $0$-category $\Cat{C}$ is a set\footnote{That is, $\Cat{C}$ consists of a set $\Obj{\Cat{C}}$ of objects (0-morphisms) only.}.

\begin{mydef}[label=def:0-cond]{0-condensation~\cite[Definition 2.1.1.]{gaiotto2025condensationshighercategories}}
    Let $\Cat{C}$ be a $0$-category.
    A \emph{$0$-condensation} on $\Cat{C}$ is an equality between elements of a set $\Cat{C}$.
\end{mydef}

From this, we can define $n$-condensations by induction on $n$.

\begin{mydef}[label=def:n-cond]{{$n$}-condensation~\cite[Definition 2.1.1.]{gaiotto2025condensationshighercategories}}
    Fix $n \ge 1$.
    Let $\Cat{C}$ be an $n$-category, and let $x,\, y \in \Obj{\Cat{C}}$ be objects of $\Cat{C}$.
    An \emph{$n$-condensation} of $x$ onto $y$ in $\Cat{C}$ consists of three data:
    \begin{itemize}
        \item A 1-morphism $r \in \Obj{\inftyMap{\Cat{C}} (x,\, y)}$.
        \item A 1-morphism $i \in \Obj{\inftyMap{\Cat{C}} (y,\, x)}$.
        \item An $(n-1)$-condensation of $r \circ i$ onto $\Id_y$ in the $(n-1)$-category $\inftyMap{\Cat{C}} (y,\, y)$.
    \end{itemize}
\end{mydef}

For convenience, we unpack the Definition~\ref{def:n-cond} for lower dimensions.

\begin{myexample}[label=def:1-cond]{1-condensation}
    Let $\Cat{C}$ be a $1$-category (i.e. an ordinary category).
    A \textbf{1-condensation} of $x$ onto $y$ in $\Cat{C}$ consists of these data:
    \begin{itemize}
        \item A 1-morphism $r \in \Hom{\Cat{C}} (x,\, y)$
        \item A 1-morphism $i \in \Hom{\Cat{C}} (y,\, x)$
        \item A 0-condensation $r \circ i \lcond \Id_y$ in a $0$-category $\Hom{\Cat{C}} (y,\, y)$. 
        i.e. $r \circ i = \Id_y$.
    \end{itemize}
    In the context of $1$-categories, such $y$ is called a \textbf{retract of $\bm{x}$}.
\end{myexample}

\begin{myexample}[label=def:2-cond]{2-condensation}
    Let $\Cat{C}$ be a $2$-category.
    By \exref{def:1-cond}, a \textbf{2-condensation} of $x$ onto $y$ in $\Cat{C}$ consists of these data:
    \begin{itemize}
        \item A 1-morphism $f \in \Obj{\inftyMap{\Cat{C}} (x,\, y)}$
        \item A 1-morphism $g \in \Obj{\inftyMap{\Cat{C}} (y,\, x)}$
        \item A 2-morphism $\epsilon \in  \Hom{\End_{\Cat{C}} (y)}(f \odot g,\, \Id_y)$
        \item A 2-morphism $\gamma \in \Hom{\End_{\Cat{C}} (y)}(\Id_y,\, f \odot g)$
        \item An equality $\epsilon \circ \gamma = \Id_{\Id_y}$
    \end{itemize}
    A graphical calculus of a 2-condensation $x \lcond y$ is as follows:
    \begin{align}
        f = &\mathfig[]{./tikz/2d/out/2cond-f.pdf},
        \quad
        g = \mathfig[]{./tikz/2d/out/2cond-g.pdf}, \\
        \quad
        \epsilon = &\mathfig[]{./tikz/2d/out/2cond-ret.pdf},
        \quad
        \gamma = \mathfig[]{./tikz/2d/out/2cond-sec.pdf}, \\
        &\mathfig[]{./tikz/2d/out/2cond-punchHole.pdf}  
        =
        \mathfig[]{./tikz/2d/out/2cond-id.pdf} \label{eq:2cond-punchHole}.
    \end{align}
\end{myexample}

\begin{myexample}[label=def:3-cond]{3-condensation}
    Let $\Cat{C}$ be a $3$-category.
    By \exref{def:2-cond},
    a \textbf{3-condensation} of $x$ onto $y$ in $\Cat{C}$ consists of these data:
    \begin{itemize}
        \item A 1-morphism $f \in \Obj{\inftyMap{\Cat{C}} (x,\, y)}$
        \item A 1-morphism $g \in \Obj{\inftyMap{\Cat{C}} (y,\, x)}$
        \item A 2-morphism $\epsilon \in  \Obj{\inftyMap{\End_{\Cat{C}}(y)}(f \square g,\, \Id_y)}$
        \item A 2-morphism $\gamma \in \Obj{\inftyMap{\End_{\Cat{C}}(y)}(\Id_y,\, f \square g)}$
        \item A 3-morphism $r \in \Hom{\End_{\End_{\Cat{C}}(y)}(\Id_y)}(\epsilon \odot \gamma,\, \Id_{\Id_y})$
        \item A 3-morphism $i \in \Hom{\End_{\End_{\Cat{C}}(y)}(\Id_y)}(\Id_{\Id_y},\, \epsilon \odot \gamma)$
        \item An equiality $r \circ i = \Id_{\Id_{\Id_y}}$.
    \end{itemize}
    A 3-condensation $x \lcond y$ consists of the following diagrams:
    The 1-morphisms are
    \begin{align}
        f = &\mathfig[width=.3\linewidth]{tikz/3d/out/3cond-f.pdf},
        \qquad
        g = \mathfig[width=.3\linewidth]{tikz/3d/out/3cond-g.pdf}.
    \end{align}
    The 2-morphisms are
    \begin{align}
        \epsilon = &
        \mathfig[width=.3\linewidth]{tikz/3d/out/3cond-epsilon.pdf} 
        \colon f \square g \Longrightarrow \Id_y, 
        \\
        \gamma = &
        \mathfig[width=.3\linewidth]{tikz/3d/out/3cond-gamma.pdf} 
        \colon \Id_y \Longrightarrow f \square g.
    \end{align}
    The 3-morphisms are
    \begin{align}
        r &\coloneqq 
        \mathfig[width=.3\linewidth]{./tikz/3d/out/3cond-r.pdf}
        \colon \epsilon \odot \gamma \Rrightarrow \Id_{\Id_{y}}
        \label{fig:3cond-3ret}
        \\
        i &\coloneqq
        \mathfig[width=.3\linewidth]{./tikz/3d/out/3cond-i.pdf}
        \colon \Id_{\Id_{y}} \Rrightarrow \epsilon \odot \gamma.
        \label{fig:3cond-3sec}
    \end{align}
    The 0-condensation is
    \begin{align}
        \mathfig[width=.3\linewidth]{./tikz/3d/out/3cond-punchHole.pdf}
        =
        \mathfig[width=.3\linewidth]{./tikz/3d/out/3cond-id.pdf} \label{eq:3cond-punchHole}.
    \end{align}
\end{myexample}

\begin{myremark}[label=rem:punchHole]{A condensation punches a hole}
    As is suggested in \exref{def:2-cond} and \exref{def:3-cond}, an $n$-condensation $x \lcond y$ in an $n$-category enables us to freely punch an $x$-colored $n$-disk in the $y$-colored $\mathbb{R}^n$, at the position of a codimension $n$ strata colored by $\Id_{\Id_{\dots \Id_y}}$.
    Such a geometric operation is called a \emph{spherical blow-up} or an \emph{unzip} of a deepest stratum~\cite{AFT2014stratified}.
\end{myremark}

\begin{mydef}[label=def:cond-monad,breakable]{condensation algebra / monad~\cite[Definition 2.2.1.]{gaiotto2025condensationshighercategories}}
    Let $n \ge 0$ and
    let $\Cat{V}^{\otimes}$ be a \underline{monoidal} $n$-category
    \footnote{\textbf{Monoidal $\bm{0}$-category} is a set $\Cat{V}$ with a map $\otimes \colon \Cat{V} \times \Cat{V} \lto \Cat{V}$ and a distinguished element $1 \in \Cat{V}$, which makes up of a monoid in $\SETS = \nCat{0}$.}. 
    An \textbf{$n$ condensation algebra} in $\Cat{V}^{\otimes}$ is a sequence of ``commuting condensation cubes":
    \begin{align}
        &A \in \Obj{\Cat{V}^{\otimes}},
        \quad
        A \otimes A \lcond A,
        \quad
        \begin{tikzcd}[
            baseline={([yshift=-.5ex]current bounding box.center)},
            ampersand replacement=\&
        ]
            A^{\otimes 3} \arrow[r,cond] \arrow[d,cond] \& A^{\otimes 2} \arrow[d,cond] \\
            A^{\otimes 2} \arrow[r,cond]                   \& A                  
        \end{tikzcd},
        \\
        &
        \begin{tikzcd}[
            baseline={([yshift=-.5ex]current bounding box.center)},
            ampersand replacement=\&
        ]
            A^{\otimes 4} \arrow[cond,rr] \arrow[cond,rd] \arrow[cond,dd] \&                                     \& A^{\otimes 3} \arrow[cond,rd] \arrow[cond,dd] \&                          \\
                                                        \& A^{\otimes 3} \arrow[cond,rr,crossing over] \&                                     \& A^{\otimes 2} \arrow[cond,dd] \\
            A^{\otimes 3} \arrow[cond,rd] \arrow[cond,rr]            \&                                     \& A^{\otimes 2} \arrow[cond,rd]            \&                          \\
                                                        \& A^{\otimes 2} \arrow[cond,rr] \arrow[cond,from=uu,crossing over]           \&                                     \& A                       
        \end{tikzcd},
        \quad \cdots
    \end{align}
    in which the faces of the $k$-dimensional cube are either whiskerings of lower-dimensional cubes or are identities.

    \tcblower

    Let $\Cat{C}$ be an $n$-category\footnote{Not necessarily monoidal.}. 
    An \textbf{$n$-condensation monad} in $\Cat{C}$ is a pair of an object $x \in \Obj{\Cat{C}}$ 
    and an $(n-1)$-condensation algebra in the monoidal $(n-1)$-category $\End_{\Cat{C}} (x)$, 
    whose monoidal structure is given by the composition of 1-morphisms
    \begin{align}
        \circ_1 \colon \End_{\Cat{C}}(x) \times \End_{\Cat{C}}(x) \lto \End_{\Cat{C}}(x)
    \end{align}
    of $\Cat{C}$.
\end{mydef}

\begin{myremark}[]{}
    The above definition of a condensation algebra is not necessarily unital and counital.
\end{myremark}

\begin{myprop}[label=prop:cond-condmonad]{A condensation gives a condensation monad}
    Given an \hyperref[def:n-cond]{$n$-condensation} $f \colon x \lcond y \opcolon g$, the endo-1-morphism $A \coloneqq g \circ_1 f \in \Obj{\End_{\Cat{C}}(x)}$ extends to an \hyperref[def:cond-monad]{$n$-condensation monad} on $x \in \Obj{\Cat{C}}$.

    Its 1-dimensional \hyperref[def:cond-monad]{commuting condensation cube} $A \circ_1 A \lcond A$ contains the following 2-morphisms:
    \begin{itemize}
        \item A multiplication 2-morphism $\mu_A \colon A \circ_1 A \Longrightarrow A$ given by the following composition:
        \begin{align}
            (g \circ_1 f) \circ_1 (g \circ_1 f) \overset{\simeq}{\Longrightarrow} g \circ_1 (f \circ_1 g) \circ_1 f \overset{\Id_g \circ_1 \epsilon \circ_1 \Id_f}{\Longrightarrow} g \circ_1 f.
        \end{align}
        \item A comultiplication 2-morphism $\Delta_A \colon A \Longrightarrow A \circ_1 A$ given by the following composition:
        \begin{align}
            g \circ_1 f \overset{\Id_g \circ_1 \gamma \circ_1 \Id_f}{\Longrightarrow} g \circ_1 (f \circ_1 g) \circ_1 f \overset{\simeq}{\Longrightarrow} (g \circ_1 f) \circ_1 (g \circ_1 f).
        \end{align}
    \end{itemize}
    The 2-morphisms $\epsilon \colon f \circ_1 g \Longrightarrow \Id_y$ and $\gamma \colon \Id_y \Longrightarrow f \circ_1 g$ are parts of the data of the given $n$-condensation $x \lcond y$.
\end{myprop}

\begin{proof}
    Let us first explain the idea.
    The $(k+1)$-fold composition of $A$ consists of $k+1$ strips of $y$, separated by $k$ strips of $x$, each of which is $f \circ_1 g$.
    The $n$-condensation contains the data to fill such a strip of $x$ by $y$.
    Since the $k$ strips are at different positions in the 1st direction, we can fill them independently of each other, and this gives the $k$-dimensional commuting condensation cube.

    To write this down, let $\spadesuit_{m}$ be the $m$-category freely generated by a single $m$-condensation $\mathsf{s} \lcond \mathsf{t}$.
    By definition, an $m$-condensation in an $m$-category $\Cat{V}$ is a functor $\spadesuit_m \lto \Cat{V}$, and a $k$-dimensional commuting condensation cube in $\Cat{V}$ is a functor $\spadesuit_m^{\times k} \lto \Cat{V}$.
    The $(n-1)$-condensation $f \circ_1 g \lcond \Id_y$ contained in the given $n$-condensation is therefore a functor
    \begin{align}
        c \colon \spadesuit_{n-1} \lto \End_{\Cat{C}}(y),
        \qquad
        c(\mathsf{s}) = f \circ_1 g,
        \qquad
        c(\mathsf{t}) = \Id_y.
    \end{align}
    For each $k \ge 0$, we define
    \begin{align}
        \label{eq:cond-cube}
        \begin{aligned}
            c_k \colon \spadesuit_{n-1}^{\times k} &\lto \End_{\Cat{C}}(x), \\
            (z_1,\, \dots,\, z_k) &\lmto g \circ_1 c(z_1) \circ_1 \cdots \circ_1 c(z_k) \circ_1 f.
        \end{aligned}
    \end{align}
    This is a functor, since the composition $\circ_1$ of 1-morphisms is a functor of $(n-1)$-categories.
    We have $c_0 = A$, and $c_1$ is an $(n-1)$-condensation $A \circ_1 A \lcond A$ which contains $\mu_A$ and $\Delta_A$ above.
    In general, if $m$ of the $z_j$ are $\mathsf{s}$ and the others are $\mathsf{t}$, the value of $c_k$ is $g \circ_1 (f \circ_1 g)^{\circ_1 m} \circ_1 f \simeq A^{\circ_1 (m+1)}$, so that $c_k$ is a $k$-dimensional cube which starts from $A^{\circ_1 (k+1)}$ and ends at $A$.

    It remains to check the faces of the cubes, which are obtained by setting one of the $z_j$ to $\mathsf{t}$ or to $\mathsf{s}$.
    We find
    \begin{align}
        c_k(\dots,\, z_{j-1},\, \mathsf{t},\, z_{j+1},\, \dots) &\simeq c_{k-1}(\dots,\, z_{j-1},\, z_{j+1},\, \dots),
        \label{eq:cond-cube-face-t} \\
        c_k(\dots,\, z_{j-1},\, \mathsf{s},\, z_{j+1},\, \dots) &\simeq c_{j-1}(\dots,\, z_{j-1}) \circ_1 c_{k-j}(z_{j+1},\, \dots).
        \label{eq:cond-cube-face-s}
    \end{align}
    The first one is the unitality of $\circ_1$, and the second one is its associativity, since the factor $c(\mathsf{s}) = f \circ_1 g$ splits the composition into two.
    These are the faces required in Definition~\ref{def:cond-monad}: \eqref{eq:cond-cube-face-t} is a lower-dimensional cube, and \eqref{eq:cond-cube-face-s} is a composition of two lower-dimensional cubes, which is a whiskering by $A = c_0$ for $j = 1$ and $j = k$.

    Since $\Cat{C}$ is a weak $n$-category, we also have to make sure that the equivalences \eqref{eq:cond-cube-face-t} and \eqref{eq:cond-cube-face-s} are compatible with each other, when we set several of the $z_j$ to $\mathsf{s}$ or $\mathsf{t}$.
    To see this, recall that $\Cat{C}$ is an $(\infty,\, 1)$-category enriched over the weak $(n-1)$-categories.
    By the rectification theorem~\cite[Theorem 1.1.]{Haugseng2013rectification}, we can replace it by an equivalent category which is \emph{strictly} enriched over a model category of weak $(n-1)$-categories, for which we can take the one in~\cite{Rezk2010cartesian}.
    Now $\circ_1$ is strictly associative and unital, and we can also choose $c$ so that $c(\mathsf{s})$ and $c(\mathsf{t})$ are strictly equal to $f \circ_1 g$ and $\Id_y$
    \footnote{
        This is because the inclusion $\{ \mathsf{s},\, \mathsf{t} \} \hookrightarrow \spadesuit_{n-1}$ is a cofibration, so that equivalences can be lifted along it.
        For $n=1$, we take $\spadesuit_0$ to be the contractible groupoid with two objects $\mathsf{s}$ and $\mathsf{t}$.
    }.
    Then \eqref{eq:cond-cube-face-t} and \eqref{eq:cond-cube-face-s} are strict equalities, and there is nothing more to check.
\end{proof}

The inverse direction of this procedure is the definition of the \emph{condensate} of a \hyperref[def:cond-monad]{condensation monad} $A \in \End_{\Cat{C}}(x)$.

\begin{mydef}[label=def:condensate]{A condensate of a condensation monad (informal)}
    The \emph{condensate} of a condensation monad $A \in \End_{\Cat{C}}(x)$ is an \hyperref[def:n-cond]{$n$-condensation} $f \colon x \lcond y \opcolon g$ which satisfies $A \simeq g \circ_1 f$ as condensation monads
    \footnote{For $n=1$, it recovers the definition of a \emph{split idempotent}. For $n=2$, see~\cite[Definition 1.1.4.]{Decoppet2020Multifus} and~\cite[Definition 3.2.]{kammermeier2026bicategoricalidempotentcompletion}.
    For arbitrary $n$, a detailed sketch of the definition is introduced in~\cite[Definition 2.3.1.]{gaiotto2025condensationshighercategories}.}.
\end{mydef}

In order to grasp a graphical intuition of Proposition~\ref{prop:cond-condmonad}, let us consider the $n=2$ case. 
Given a \hyperref[def:2-cond]{$2$-condensation} $f \colon x \lcond y \opcolon g$ in a 2-category $\Cat{C}$, the graphical calculus of the condensation monad $A \coloneqq g \odot f$ looks as follows:
\begin{align}
    A        \coloneqq g \odot f &= \mathfig[]{./tikz/2d/out/2condmonad-A.pdf},\\
    \mu_A    \coloneqq \Id_g \odot \epsilon \odot \Id_f &= \mathfig[]{./tikz/2d/out/2condmonad-mult.pdf},\\
    \Delta_A \coloneqq \Id_g \odot \gamma \odot \Id_f &= \mathfig[]{./tikz/2d/out/2condmonad-comult.pdf}.
\end{align}

In this case, we can check the cubes $c_1$ and $c_2$ of~\eqref{eq:cond-cube} directly by the defect-preserving deformation.
First, we obtain
\begin{align}
    \mu_A \circ \Delta_A 
    &= \mathfig[]{./tikz/2d/out/2condmonad-special-1.pdf}
    \\
    &= \mathfig[]{./tikz/2d/out/2condmonad-special-2.pdf}
    \\
    &= \mathfig[]{./tikz/2d/out/2condmonad-special-3.pdf}
    \\
    &= \mathfig[]{./tikz/2d/out/2condmonad-special-4.pdf}
    \\
    &= \Id_A
\end{align}
by using the interchanging law of the ambient 2-category $\Cat{C}$ and the equation \eqref{eq:2cond-punchHole}, i.e. we have a 1-dimensional \hyperref[def:cond-monad]{commuting condensation cube}\footnote{A 1-dimensional commuting condensation cube is merely a \hyperref[def:1-cond]{1-condensation}.} $\mu_A \colon A \odot A \lcond A \opcolon \Delta_A$.
Similarly, we obtain
\begin{align}
    \mu_A \circ (\mu_A \odot \Id_A) 
    &
    = \mathfig[]{./tikz/2d/out/2condmonad-assoc-1.pdf}
    = \mathfig[]{./tikz/2d/out/2condmonad-assoc-2.pdf}
    \\
    &= \mathfig[]{./tikz/2d/out/2condmonad-assoc-3.pdf}
    = \mathfig[]{./tikz/2d/out/2condmonad-assoc-4.pdf}
    \\
    &= \mathfig[]{./tikz/2d/out/2condmonad-assoc-5.pdf}
    = \mathfig[]{./tikz/2d/out/2condmonad-assoc-6.pdf}
    = \mu_A \circ (\Id_A \odot \mu_A),
\end{align}
\begin{align}
    (\Delta_A \odot \Id_A) \circ \Delta_A
    &
    = \mathfig[]{./tikz/2d/out/2condmonad-coassoc-1.pdf}
    = \mathfig[]{./tikz/2d/out/2condmonad-coassoc-2.pdf}
    \\
    &= \mathfig[]{./tikz/2d/out/2condmonad-coassoc-3.pdf}
    = \mathfig[]{./tikz/2d/out/2condmonad-coassoc-4.pdf}
    \\
    &= \mathfig[]{./tikz/2d/out/2condmonad-coassoc-5.pdf}
    = \mathfig[]{./tikz/2d/out/2condmonad-coassoc-6.pdf}
    = (\Id_A \odot \Delta_A) \circ \Delta_A,
\end{align}
\begin{align}
    (\mu_A \odot \Id_A) \circ (\Id_A \odot \Delta_A)
    &
    = \mathfig[]{./tikz/2d/out/2condmonad-FrobL-1.pdf}
    = \mathfig[]{./tikz/2d/out/2condmonad-FrobL-2.pdf}
    \\
    &
    = \mathfig[]{./tikz/2d/out/2condmonad-FrobL-3.pdf}
    = \mathfig[]{./tikz/2d/out/2condmonad-FrobL-4.pdf}
    \\
    &= \mathfig[]{./tikz/2d/out/2condmonad-Frob-5.pdf}
    = \Delta_A \circ \mu_A \\
    &
    = \mathfig[]{./tikz/2d/out/2condmonad-FrobR-4.pdf}
    = \mathfig[]{./tikz/2d/out/2condmonad-FrobR-3.pdf}
    \\
    &
    = \mathfig[]{./tikz/2d/out/2condmonad-FrobR-2.pdf}
    = \mathfig[]{./tikz/2d/out/2condmonad-FrobR-1.pdf} 
    \\
    &= (\Id_A \odot \mu_A) \circ (\Delta_A \odot \Id_A).
\end{align}
i.e. $A$ is a \emph{(possibly non-unital) accosiative and coassociative special Frobenius algebra} in a monoidal 1-category $\End_{\Cat{C}}(x)$.
A sequence of these equalities builds up a 2-dimensional commuting condensation cube
\begin{align}
    \begin{tikzcd}[
            baseline={([yshift=-.5ex]current bounding box.center)},
            ampersand replacement=\&
        ]
            A^{\otimes 3} \arrow[r,cond] \arrow[d,cond] \& A^{\otimes 2} \arrow[d,cond] \\
            A^{\otimes 2} \arrow[r,cond]                   \& A                  
    \end{tikzcd}.
\end{align}
Since $\End_{\Cat{C}}(x)$ is a 1-category, all the $k \ge 3$-dimensional commuting condensation cube collapses.
Therefore $A$ and $\mu_A,\, \Delta_A$ constitutes a \hyperref[def:cond-monad]{condensation monad}.

\begin{myremark}[label=rem:dim-reduction]{}
    Physically, Proposition~\ref{prop:cond-condmonad} is a \emph{dimensional reduction} of the $n$-dimensional gapped system $y \in \Obj{\Cat{C}}$ to obtain a \hyperref[def:codim-k-operators]{codimension 1 operator} in a gapped system $x \in \Obj{\Cat{C}}$, called a \emph{condensable algebra}.
    For example, the $n=2$ case looks like a shirinking of the $y$-colored 2-dimensional regions\footnote{The arrows of $A$-lines are assigned so as to be compatible with the global framing.}:
    \begin{align} 
        \mathfig[]{./tikz/2d/out/2condmonad-A.pdf} 
        &\simeq \mathfig[]{./tikz/2d/out/shrinked-A.pdf},
        \\
        \mathfig[]{./tikz/2d/out/2condmonad-mult.pdf} 
        &\simeq \mathfig[]{./tikz/2d/out/shrinked-mult.pdf},
        \\
        \mathfig[]{./tikz/2d/out/2condmonad-comult.pdf} 
        &\simeq \mathfig[]{./tikz/2d/out/shrinked-comult.pdf}
    \end{align}
    and the resulting \hyperref[def:codim-k-operators]{line operator} $A \in \Obj{\Omega_{x}(\Cat{C})}$ automatically becomes a special Frobenius algebra.
    However, the possibility of the inverse direction, which is a ``thickening'' operation of each \hyperref[def:cond-monad]{condensation monads}, is highly dependent of the ambient $n$-category $\Cat{C}$.
\end{myremark}

\begin{mydef}[label=def:Karoubi-completeness]{Karoubi completeness}
    \begin{itemize}
        \item A $1$-category is \emph{Karoubi complete} iff all its idempotents split.
        \item An $n$-category is \emph{Karoubi complete} iff its all the mapping $(n-1)$-categories are Karoubi complete and all its \hyperref[def:cond-monad]{condensation monads} have their \hyperref[def:condensate]{condensates}.
        \item An $n$-category is \emph{locally Karoubi complete} iff its all the mapping $(n-1)$-categories are Karoubi complete.
    \end{itemize}
\end{mydef}

\begin{myremark}[label=rem:condensate-unique]{}
    Given an \hyperref[def:cond-monad]{$n$-condensation monad}, the space of candidates of its \hyperref[def:condensate]{condensate} is either empty or contractible in a \hyperref[def:Karoubi-completeness]{locally Karoubi complete} $n$-category~\cite[Theorem 2.3.2.]{gaiotto2025condensationshighercategories}.
\end{myremark}

\subsection{Tannakian reconstruction and gauging}
\label{subsec:gauging-viewpoint}

Let us now return to $\mathbb{T}_{d+1}$, and to the condensations from the vacuum onto a system $\tau$, which are the ones we need for lattice models.
We denote the vacuum by $\nVecC{d} \coloneqq 1_{\mathbb{T}_{d+1}}$; it has no color in the graphical calculus.
As discussed in Proposition~\ref{prop:cond-condmonad} and \remref{rem:condensate-unique}, a condensation $\nVecC{d} \lcond \tau$ exhibits $\tau$ as the unique condensate of an operator of the vacuum, namely its condensation monad.
To understand this operator, recall that the condensation contains a 1-morphism from the vacuum to $\tau$, i.e. a gapped boundary of $\tau$.
This is the boundary along which the lattice model is cut into decoupled pieces in \remref{rem:tensor-product-states}.
The system $\tau$ does not determine it, since $\tau$ is the category of all its boundaries and none of them is preferred.
It is therefore a part of the input of a lattice model, and we call it the \emph{Dirichlet boundary}.
In the simplest situation, the condensation monad is the algebra of the operators on the Dirichlet boundary, and the fact that $\tau$ can be recovered from this algebra is what is called Tannakian reconstruction.
Let us review this.

A boundary of $\tau$ is an object $g_F \in \Obj{\tau}$, or equivalently the 1-morphism
\footnote{Conversely, each 1-morphism $F \in \Obj{\inftyMap{\mathbb{T}_{d+1}}(\nVecC{d},\, \tau)}$ determines a boundary of $\tau$; the object $g_F \in \Obj{\tau}$ is nothing but $F(1_{{\nVecC{d}}}) \in \Obj{\tau}$, and the $\mathbb{T}_d$-linearity recovers the entire $F$ as $F \simeq (\mhyphen) \otimes_{\mathbb{C}} g_F$.}
\begin{align}
    F \coloneqq (\mhyphen) \otimes_{\mathbb{C}} g_F \colon \nVecC{d} \lto \tau.
    \label{eq:boundary-F}
\end{align}
The codimension-$1$ operators on it form the algebra
\begin{align}
    \Cat{A}_F
    \coloneqq \Omega_F \bigl( \inftyMap{\mathbb{T}_{d+1}}(\nVecC{d},\, \tau) \bigr)
    \simeq \underline{\inftyMap{\tau}}(g_F,\, g_F)
    \in \Obj{\Alg_{\mathbb{E}_1}(\mathbb{T}_{d})},
    \label{eq:AF}
\end{align}
which is a monoidal $(d-1)$-category by Lemma~\ref{lem:monoidal-str-m} with $m=k=1$; the equivalence is the evaluation at $1_{\nVecC{d}}$~\cite[Theorem 4.8.4.1.]{Lurie2017HA}.
For $d=1$ it is the algebra $\End_{\tau}(g_F)$ of the point operators on the boundary.
For $d=2$ it is a monoidal category, whose objects are the line operators $x$ on the boundary, whose morphisms are their junctions $\alpha \colon x \otimes y \lto z$, and whose tensor product is the fusion of two parallel lines:\footnote{For readability, we rotated the diagrams.}
\begin{align}
    F = \mathfig[width=.23\linewidth]{./tikz/3d/out/quiche.pdf},
    \quad
    x = \mathfig[width=.23\linewidth]{./tikz/3d/out/symTFT-line.pdf},
    \quad
    \alpha = \mathfig[width=.23\linewidth]{./tikz/3d/out/symTFT-junction.pdf}.
\end{align}
For another boundary $y \in \Obj{\tau}$, which is again a 1-morphism $(\mhyphen) \otimes_{\mathbb{C}} y \colon \nVecC{d} \lto \tau$, the object $\underline{\inftyMap{\tau}}(g_F,\, y) \in \Obj{\mathbb{T}_{d}}$ of \remref{rem:module-enriched} is a right $\Cat{A}_F$-module by the composition, and we obtain a functor
\begin{align}
    \Phi_F \colon \tau \lto \RMod_{\Cat{A}_F}(\mathbb{T}_{d}),
    \qquad
    y \lmto \underline{\inftyMap{\tau}}(g_F,\, y).
    \label{eq:Phi-F}
\end{align}
The \emph{Tannakian reconstruction} is the statement that $\Phi_F$ is an equivalence: the system $\tau$ is reconstructed from the operators on its Dirichlet boundary, which itself becomes the regular module $\Phi_F(g_F) = \Cat{A}_F$.
The classical example is $d=1$, where $\tau$ is the category of representations of a finite group $G$, i.e. the $(1+1)$-dimensional $G$ gauge theory, and $g_F$ is the regular representation, i.e. the boundary on which the gauge field is fixed to be trivial.
Then $\Cat{A}_F = \mathbb{C}[G]$, and $\Phi_F$ is an equivalence.

However, this reconstruction does not hold for an arbitrary boundary.
Indeed, if $\Phi_F$ is an equivalence in $\mathbb{T}_{d+1}$, then $g_F$ has to have the two basic properties of a regular module.
First, the functor
\begin{align}
    \Right{F} \coloneqq \underline{\inftyMap{\tau}}(g_F,\, \mhyphen) \colon \tau \lto \mathbb{T}_{d} = \nVecC{d},
    \label{eq:fiber-functor}
\end{align}
which is the right adjoint of $F$ (\remref{rem:module-enriched}) and is called the \emph{fiber functor}, corresponds to the forgetful functor of modules, and therefore preserves the colimits and the action of $\mathbb{T}_{d}$.
Second, every module is a colimit of free modules $a \otimes_{\mathbb{C}} \Cat{A}_F$, and therefore every boundary of $\tau$ is built from $g_F$ by stacking decoupled $d$-dimensional systems and by taking colimits. Therefore, we are led to consider the following definition.

\begin{mydef}[label=def:atomic-generator]{Atomic generator~\cite{reutter2025enrichedinftycategoriesmarkedmodule}}
    In the presentable setting of~\eqref{eq:nPrC}, let $\tau \in \Obj{\mathbb{T}_{d+1}}$ and $g_F \in \Obj{\tau}$.
    The functors $F$ and $\Right{F}$ of~\eqref{eq:boundary-F} and~\eqref{eq:fiber-functor} form an adjunction $F \dashv \Right{F}$ between the underlying categories.
    \begin{enumerate}
        \item
        $g_F$ is \emph{atomic} if $\Right{F}$ preserves all small colimits and is $\mathbb{T}_d$-linear.
        Linearity means that the canonical map
        \begin{align*}
            a \boxtimes_d \Right{F}(y) \lto \Right{F}(a \otimes_{\mathbb{C}} y)
        \end{align*}
        is an equivalence for every $a \in \Obj{\mathbb{T}_d}$ and $y \in \Obj{\tau}$.
        \item
        $g_F$ is a \emph{generator} if the smallest full subcategory of $\tau$ containing $g_F$ and closed under small colimits and tensoring with objects of $\mathbb{T}_d$ is $\tau$ itself.
        \item
        We call $g_F$ an \emph{atomic generator} if it satisfies both conditions.
    \end{enumerate}
\end{mydef}

By the discussion above, $g_F$ has to be an atomic generator for the reconstruction to hold.
The main result of Tannakian reconstruction is that this is also sufficient.

\begin{mytheo}[label=thm:Tannakian]{Tannakian reconstruction}
    \begin{enumerate}
        \item
        Let $\Cat{A} \in \Obj{\Alg_{\mathbb{E}_1}(\mathbb{T}_{d})}$.
        Then the regular module $\Cat{A}_{\Cat{A}}$ is an atomic generator of $\RMod_{\Cat{A}}(\mathbb{T}_{d})$, and the algebra \eqref{eq:AF} of the corresponding boundary $F_{\Cat{A}} \coloneqq (\mhyphen) \otimes_{\mathbb{C}} \Cat{A}$ is $\Cat{A}$ itself.
        \item
        Let $g_F$ be an atomic generator of $\tau \in \Obj{\mathbb{T}_{d+1}}$.
        Then $\Phi_F$ is an equivalence $\tau \simeq \RMod_{\Cat{A}_F}(\mathbb{T}_{d})$, which sends $g_F$ to the regular module.
    \end{enumerate}
\end{mytheo}

\begin{proof}
    See~\cite[Theorem 4.8.5.11, Remark 4.8.5.12]{Lurie2017HA} and~\cite[Theorem 4.7.]{reutter2025enrichedinftycategoriesmarkedmodule} for (1), and~\cite[Theorem 4.12, Corollary 5.13.]{reutter2025enrichedinftycategoriesmarkedmodule} for (2).
    We translate these references into our notation in \remref{rem:Tannakian}.
\end{proof}

In other words, a system in $\mathbb{T}_{d+1}$ together with an atomic generator is the same thing as an algebra in $\mathbb{T}_{d}$.
From now on, a Dirichlet boundary of $\tau$ means the boundary $F$ of an atomic generator, in agreement with~\cite{freed2024topologicalsymmetryquantumfield}.
Note that a single Dirichlet boundary is enough to reconstruct $\tau$, whereas in~\eqref{eq:nPrC} we used all the boundaries.

Let us explain what the two conditions of Definition~\ref{def:atomic-generator} mean, starting with atomicity.
In the framed graphical calculus, the 1-morphism $F \colon \nVecC{d} \lto \tau$ is a wall which has the vacuum on one side and $\tau$ on the other side.
A slab of $\tau$ is bounded by two walls, and the second one has to be of the opposite kind, i.e. a 1-morphism from $\tau$ to the vacuum.
The fiber functor $\Right{F}$ goes in this direction, but it is a 1-morphism of $\mathbb{T}_{d+1}$ only when it preserves the colimits and the action of $\mathbb{T}_{d}$.
Thus $g_F$ is atomic precisely when $\Right{F}$ is a wall.
In this case $F \dashv \Right{F}$ is an adjunction in $\mathbb{T}_{d+1}$ in the sense of Definition~\ref{def:adjunction}, i.e. $\Right{F}$ is the wall $F$ folded back.
This is the assumption which we made in \remref{rem:tensor-product-states}.
Atomicity is a finiteness condition on the boundary. For instance, for $d=1$, a module over an algebra is atomic if and only if it is finitely generated and projective.

For an atomic object, the algebra $\Cat{A}_F$ and its modules have a simple graphical meaning.
Under the equivalence of Lemma~\ref{lem:StRing-Pr}, $\Cat{A}_F = \Right{F}(g_F)$ corresponds to the composite $\Right{F} \circ F$, i.e. to the slab bounded by $F$ and $\Right{F}$, which is the object $V_1$ of \remref{rem:tensor-product-states}.
Similarly, the module $\Phi_F(y) = \Right{F}(y)$ is the slab bounded by $\Right{F}$ and by the boundary $y$.
When two slabs are adjacent, the walls $\Right{F}$ and $F$ between them can be removed by the counit of the adjunction,
\begin{align}
    \epsilon \colon F \circ \Right{F} \Longrightarrow \Id_{\tau},
    \qquad
    \epsilon_y \colon \underline{\inftyMap{\tau}}(g_F,\, y) \otimes_{\mathbb{C}} g_F \lto y,
    \label{eq:F-counit}
\end{align}
as in \eqref{eq:slab-composition}.
This gives the multiplication of $\Cat{A}_F$ and its action on $\Phi_F(y)$.

A generator is a boundary which is large enough, in the sense that every other boundary of $\tau$ can be built from it.
For an atomic object, this is equivalent to the fiber functor being conservative, i.e. a morphism of $\tau$ is an equivalence whenever $\Right{F}$ sends it to an equivalence~\cite[Theorem 4.12.]{reutter2025enrichedinftycategoriesmarkedmodule}.
In particular, $\Right{F}(y)$ cannot vanish for a nonzero boundary $y$.

Finally, Definition~\ref{def:atomic-generator} refers to the presentable setting of the definition~\eqref{eq:nPrC}, whereas our lattice models live in the small, Karoubi complete setting of \remref{rem:Karoubi-completeness}.
There the colimits are replaced by the finite direct sums and the condensates: $g_F$ is a generator if every boundary of $\tau$ is the condensate of a condensation monad on $g_F^{\oplus m}$ for some $m$ (\remref{rem:Tannakian-KarCat}).
For instance, every object of a finite semisimple category is atomic, and it is a generator if and only if it contains every simple object.
Such an object is called a \emph{progenerator}; see Definition~\ref{def:C-projective} and Proposition~\ref{prop:fin-ss-separable}.

Let us now return to the condensations from the vacuum.
An atomic generator allows us to cut $\tau$ into slabs and to merge them by $\epsilon$.
The local terms of a lattice model also have to open a region of the vacuum inside $\tau$, by a 2-morphism $\gamma \colon \Id_{\tau} \Longrightarrow F \circ \Right{F}$, in such a way that opening a hole and filling it again does nothing (\remref{rem:punchHole}).
This means that $\epsilon$ extends to a $d$-condensation $F \circ \Right{F} \lcond \Id_{\tau}$; for $d=1$, that $\epsilon \circ \gamma = \Id_{\Id_{\tau}}$.
Adjunctions whose counit can be extended in this way are called separable, and the condensations which they provide are called unital.

\begin{mydef}[label=def:separable-adjunction]{Separable adjunction and unital condensation~\cite{gaiotto2025condensationshighercategories}}
    Let $\Cat{C}$ be an $n$-category with $n \geq 2$, and let $F \colon x \lto y$ and $G \colon y \lto x$ be 1-morphisms of $\Cat{C}$.
    \begin{enumerate}
        \item
        An adjunction $F \dashv G$ is \emph{separable} if its counit $\epsilon \colon F \circ G \Longrightarrow \Id_{y}$ extends to an $(n-1)$-condensation $\epsilon \colon F \circ G \lcond \Id_y$ in the $(n-1)$-category $\End_{\Cat{C}} (y)$.
        \item
        An $n$-condensation $F \colon x \lcond y \opcolon G$ is \emph{unital} if the 2-morphism $\epsilon \colon F \circ G \Longrightarrow \Id_{y}$ of its $(n-1)$-condensation $F \circ G \lcond \Id_y$ is the counit of an adjunction $F \dashv G$.
    \end{enumerate}
\end{mydef}

Thus a unital condensation is a separable adjunction together with a choice of the $(n-1)$-condensation which extends its counit (Definition~\ref{def:n-cond}), whereas for a separable adjunction only the existence of the extension is required~\cite[Remark 3.1.3.]{gaiotto2025condensationshighercategories}.

\begin{myprop}[label=prop:atomic-unital]{Atomic generators and unital condensations}
    Let $\tau \in \Obj{\mathbb{T}_{d+1}}$.
    \begin{enumerate}
        \item
        Let $g_F \in \Obj{\tau}$ be an atomic object such that the adjunction $F \dashv \Right{F}$ is separable, and choose a $d$-condensation $F \circ \Right{F} \lcond \Id_{\tau}$ which extends its counit \eqref{eq:F-counit}.
        Then
        \begin{align}
            F \colon \nVecC{d} \lcond \tau \opcolon \Right{F}
            \label{eq:F-condensation}
        \end{align}
        is a unital $(d+1)$-condensation, its condensation monad is the algebra $\Cat{A}_F$, and $g_F$ is a generator.
        \item
        Every unital $(d+1)$-condensation from $\nVecC{d}$ onto $\tau$ is of this form.
    \end{enumerate}
\end{myprop}

\begin{proof}
    \begin{description}
        \item[\textbf{(1)}]
        By Definition~\ref{def:n-cond}, the 1-morphisms $F$ and $\Right{F}$ together with the $d$-condensation $F \circ \Right{F} \lcond \Id_{\tau}$ constitute a $(d+1)$-condensation, which is unital by construction.
        By Proposition~\ref{prop:cond-condmonad}, its condensation monad is $\Right{F} \circ F$ with the multiplication $\Id_{\Right{F}} \circ \epsilon \circ \Id_{F}$, which is the algebra $\Cat{A}_F$ of \eqref{eq:AF}.
        Evaluating $F \circ \Right{F} \lcond \Id_{\tau}$ at an object $y \in \Obj{\tau}$, we obtain a $d$-condensation $\Right{F}(y) \otimes_{\mathbb{C}} g_F \lcond y$ in $\tau$.
        Thus every boundary is a condensate of $g_F$ stacked with a decoupled system.
        Since condensates are colimits\footnote{
            For $d=1$ a condensate is a retract, i.e. the colimit of an idempotent.
            In general, condensates are absolute colimits~\cite[Theorem 4.2.2.]{gaiotto2025condensationshighercategories}; here we rely on the identification of the two settings discussed in \remref{rem:Karoubi-completeness}.
        }, $g_F$ is a generator.
        \item[\textbf{(2)}]
        Let $f \colon \nVecC{d} \lcond \tau \opcolon g$ be a unital condensation, and put $g_F \coloneqq f(1_{\nVecC{d}})$.
        Then $f \simeq F$, and $g \simeq \Right{F}$ since $g$ is a right adjoint of $F$.
        As $g$ is a 1-morphism of $\mathbb{T}_{d+1}$, the object $g_F$ is atomic, and the 2-morphism $\epsilon$ of the condensation is the counit \eqref{eq:F-counit}.
    \end{description}
\end{proof}

Thus \emph{a unital condensation from the vacuum onto $\tau$ is an atomic generator whose adjunction is separable, together with a choice of the section $\gamma$}, and by Theorem~\ref{thm:Tannakian} the system obtained from the vacuum by condensing $\Cat{A}_F$ is the category $\RMod_{\Cat{A}_F}(\mathbb{T}_{d})$ of its modules.\footnote{
    In the small setting, the category of all modules is replaced by its Cauchy complete version; see \remref{rem:Tannakian-KarCat}.
}
The section is an additional datum.
The system $\tau$ does not depend on it, but the lattice model does, since it provides the comultiplication of $\Cat{A}_F$ and hence the projectors.

To arrive at a lattice model, we repeat the choice in every dimension.
Forgetting its multiplication, $V_1 \coloneqq \Cat{A}_F$ is an object of $\mathbb{T}_{d}$, in which we choose an atomic generator $g_2$, and so on.
Starting from $V_0 \coloneqq \tau$ and $g_1 \coloneqq g_F$, we obtain
\begin{align}
    g_k \in \Obj{V_{k-1}},
    \qquad
    V_k \coloneqq \underline{\inftyMap{V_{k-1}}}(g_k,\, g_k) \in \Obj{\Alg_{\mathbb{E}_1}(\mathbb{T}_{d+1-k})},
    \qquad
    1 \le k \le d,
    \label{eq:tannaka-tower}
\end{align}
which are the objects of \remref{rem:tensor-product-states} for $x_k = g_k$.
When the adjunctions are separable, Proposition~\ref{prop:atomic-unital} turns them into the sequence of unital condensations which we use as the algebraic input of our lattice models.
For $d=2$, for example, it consists of a monoidal category $V_1$ and an algebra $V_2$, and the Levin--Wen model and the quantum double model correspond to different choices of $g_2$, as we will show in Sections~\ref{sec:Levin-Wen} and~\ref{sec:quantum-double-condensations}.

\begin{myremark}[label=rem:nonunital-condensations]{Non-unital condensations}
    The Tannakian reconstruction discussed so far concerns unital algebras. Here $\Cat{A}_F$ has always a unit, namely the identity operator on $F$, and by Proposition~\ref{prop:atomic-unital} the atomic generators correspond to the \emph{unital} condensations under separability conditions.
    A general condensation $f \colon \nVecC{d} \lcond \tau \opcolon g$ need not be unital, since $g$ need not be the right adjoint of $f$, i.e. the two walls of a slab need not come from the same boundary condition.
    Then the condensation monad $g \circ f$ need not have a unit, and Theorem~\ref{thm:Tannakian} does not apply to it, although the lattice model is defined equally well.
    The system $\tau$ can still be recovered in two ways: by replacing $g$ by the right adjoint of $f$ when it exists, which gives a unital condensation with the same condensate but a different lattice model~\cite[Section~3.1]{gaiotto2025condensationshighercategories}, or from $g \circ f$ itself with an appropriate notion of modules.
    We work out the latter for $d=1$ in Section~\ref{sec:1+1d}, where $\tau$ turns out to be the category of the \emph{firm} modules. %
\end{myremark}

Let us finally change the Dirichlet boundary.
If $g_F$ and $g_{F'}$ are two atomic generators of the same $\tau$, Theorem~\ref{thm:Tannakian} gives
\begin{align}
    \RMod_{\Cat{A}_F}(\mathbb{T}_{d}) \simeq \tau \simeq \RMod_{\Cat{A}_{F'}}(\mathbb{T}_{d}),
    \label{eq:gauging-Morita}
\end{align}
i.e. the algebras $\Cat{A}_F$ and $\Cat{A}_{F'}$ are in general different, but \emph{Morita equivalent}.
Accordingly, the two lattice models are different, but they have the same RG fixed point $\tau$.
We therefore expect them to be in the same gapped phase, although the phases are not visible in our framework (\remref{rem:iso-vs-phase}).

The two boundaries are related by a condensation on the boundary.
Namely, we apply Section~\ref{subsec:condensations} to the object $F$ in the $d$-category $\inftyMap{\mathbb{T}_{d+1}}(\nVecC{d},\, \tau) \simeq \tau$ of the boundaries of $\tau$, instead of the vacuum in $\mathbb{T}_{d+1}$.
A \hyperref[def:cond-monad]{$d$-condensation monad} $A \in \Obj{\Cat{A}_F}$ on $F$ has a \hyperref[def:condensate]{condensate}
\begin{align}
    F \lcond F_{/A}
    \label{eq:gauging-condensate}
\end{align}
by the \hyperref[def:Karoubi-completeness]{Karoubi completeness}, which is another boundary of the same $\tau$.
This is called the \emph{gauging} of $A$.
The name comes from regarding $\Cat{A}_F$ as a \emph{non-invertible symmetry}: it acts on the $d$-dimensional theory obtained by putting $\tau$ on a slab between $\Right{F}$ and an arbitrary boundary of $\tau$, not necessarily gapped.
In this context $\tau$ is called the \emph{symmetry TFT} (\emph{sym-TFT}), $F$ is called a \emph{quiche}~\cite{GaiottoKulp2021orbifold,ABGHS2023symTFT,freed2024topologicalsymmetryquantumfield}, and $\Cat{A}_{F_{/A}}$ is called the gauged or the dual symmetry (\remref{rem:dual-sym}).\footnote{
    As operators of the $d$-dimensional system $F$, the objects of $\Cat{A}_F$ have codimension 1. As interfaces of the $(d+1)$-dimensional bulk $\tau$, they have codimension 2.
}
Graphically, the gauging is the insertion of a network of $A$ on $F$~\cite{Frohlich2009orbifold,BhardwajTachikawa2017gauging2d,BBST2023non-invertible},\footnote{
    $A$-colored defects have exactly codimension 1 on $F$, and therefore codimension 2 in the graphical calculus of the ambient $(d+1)$-category $\mathbb{T}_{d+1}$.
    Structure $k$-morphisms of the condensation monad $A$ with $k > 1$ are consistently assigned to codimension $k$ intersections of multiple $A$-defects.
    We hope that the assignment of structure morphisms should be compatible with the local framing data of the network,
    which we regard as at least a solidly $(d+1)$-framed conically smooth stratified space of dimension $d-1$~\cite{ayala2020factorizationhomologyihigher}.
}
by the argument of \eqref{fig:cond-network} read from the right to the left:
\begin{align}
    \mathfig[width=.29\linewidth]{./tikz/3d/out/A-network.pdf}
    \simeq
    \mathfig[width=.29\linewidth]{./tikz/3d/out/A-network-gauging.pdf}
    \simeq
    \mathfig[width=.29\linewidth]{./tikz/3d/out/A-network-gauged.pdf}.
    \label{fig:gauging-network}
\end{align}
Here $d=2$: the condensate thickens the $A$-lines into strips of $F_{/A}$, which is the inverse of the shrinking in \remref{rem:dim-reduction}, and the remaining disks of $F$ are removed by \remref{rem:punchHole}.

In the Karoubi complete setting, $g_F$ being a generator means precisely that every boundary of $\tau$, and in particular every other atomic generator, is obtained in this way from a direct sum of copies of $F$.
Conversely, $F_{/A}$ is again a Dirichlet boundary exactly when it is a generator.
For example, in the $(2+1)$-dimensional $G$ gauge theory the boundary on which the gauge field is fixed to be trivial has $\Cat{A}_F = \VecG{G}$, and gauging $A = \bigoplus_{g \in G} g$ gives the Neumann boundary, with $\Cat{A}_{F_{/A}} \simeq \REP{G}$~\cite{BhardwajTachikawa2017gauging2d}.
Both are Dirichlet boundaries in our sense, and they give two different lattice model descriptions of the same gauge theory.

The remaining remarks contain the more technical points: the precise form of Theorem~\ref{thm:Tannakian}, its relation to the higher Morita categories, the formula for the gauged symmetry, and the reconstruction in the Karoubi complete setting.

\begin{myremark}[label=rem:Tannakian]{Tannakian reconstruction as an adjunction}
    In this remark, we take $\mathbb{T}_{d+1} \coloneqq \Mod_{\mathbb{T}_d}(\PrL)$.\footnote{
        For $d \ge 2$, the set-theoretic size issue mentioned below \eqref{eq:nPrC} applies here as well.
    }
    We use right modules and endomorphism algebras with multiplication given by ordinary composition; this is the opposite-algebra convention of~\cite{reutter2025enrichedinftycategoriesmarkedmodule}.

    A system together with a boundary, $\nVecC{d} \xrightarrow{F} \tau$, is an object of the coslice category $\mathbb{T}_{d+1}{}_{\; \nVecC{d}/}$, and \eqref{eq:AF} determines a functor on its underlying $(\infty,\, 1)$-category:
    \begin{align}
        \underline{\End} \colon \mathbb{T}_{d+1}{}_{\; \nVecC{d}/} &\lto \Alg_{\mathbb{E}_1}(\mathbb{T}_d), \\
        (\nVecC{d} \xrightarrow{F} \tau) &\lmto \Cat{A}_F \simeq \underline{\End}_\tau^{\mathbb{T}_d} \bigl(F(1_{\nVecC{d}})\bigr).
    \end{align}
    In the opposite direction, we have the \emph{Eilenberg-Moore functor}~\cite[Observation 4.3.]{reutter2025enrichedinftycategoriesmarkedmodule}
    \begin{align}
        \mathrm{EM} \colon \Alg_{\mathbb{E}_1}(\mathbb{T}_d) &\lto \mathbb{T}_{d+1}{}_{\; \nVecC{d}/}, \\
        \Cat{A} &\lmto \bigl( \nVecC{d} \xrightarrow{F_{\Cat{A}} \,=\, (\mhyphen) \otimes_{\mathbb{C}} \Cat{A}} \RMod_{\Cat{A}}(\mathbb{T}_d) \bigr), \label{def:EM}
    \end{align}
    for which $\mathrm{EM}(\Cat{A})(1_{\nVecC{d}})$ is the regular right $\Cat{A}$-module $\Cat{A}_{\Cat{A}} \in \Obj{\RMod_{\Cat{A}} (\mathbb{T}_d)}$.
    It was proved in~\cite[Theorem 4.8.5.11, Remark 4.8.5.12]{Lurie2017HA} and~\cite[Theorem 4.7.]{reutter2025enrichedinftycategoriesmarkedmodule} that these two functors constitute an adjunction
    \begin{center}
        \begin{tikzcd}[ampersand replacement=\&]
            \Alg_{\mathbb{E}_1}(\mathbb{T}_d) \arrow[r, phantom, "\dashv"{rotate=-90}]\arrow[r, bend left, shift left,hook,"\mathrm{EM}"] \& {\mathbb{T}_{d+1}}_{\;\nVecC{d}/} \arrow[l, bend left, shift left, "\underline{\End}"]
        \end{tikzcd}
    \end{center}
    on the underlying $(\infty,\, 1)$-categories, and that the functor $\mathrm{EM}$ is fully faithful.
    The latter means that the unit $\Cat{A} \lto \underline{\End} \circ \mathrm{EM}(\Cat{A}) = \underline{\End}_{\RMod_{\Cat{A}}(\mathbb{T}_d)}^{\mathbb{T}_d}(\Cat{A}_{\Cat{A}})$ is an equivalence, which is the part (1) of Theorem~\ref{thm:Tannakian}.

    The part (2) is the description of the essential image of $\mathrm{EM}$.
    By~\cite[Theorem 4.12, Corollary 5.13.]{reutter2025enrichedinftycategoriesmarkedmodule}, it is spanned by those $F$ for which $g_F \coloneqq F(1_{\nVecC{d}})$ is an atomic generator of $\tau$ in the sense of Definition~\ref{def:atomic-generator}.
    For such an $F$, the counit of the adjunction is an equivalence
    \begin{align}
        \RMod_{\Cat{A}_F} (\mathbb{T}_d) \xrightarrow{\simeq} \tau,
        \qquad
        M \lmto M \otimes_{\Cat{A}_F} g_F,
    \end{align}
    whose inverse is the functor $\Phi_F$ of \eqref{eq:Phi-F}.
\end{myremark}

\begin{myremark}[label=rem:Morita]{Relation to higher Morita categories}
    In this remark, we again take $\mathbb{T}_{d+1} \coloneqq \Mod_{\mathbb{T}_d}(\PrL)$.
    For each $\Cat{A},\, \Cat{B} \in \Obj{\Alg_{\mathbb{E}_1}(\mathbb{T}_d)}$, the Eilenberg-Watts argument~\cite[Theorem 4.8.4.1.]{Lurie2017HA} guarantees the equivalence of $(\infty,\, 1)$-categories
    \begin{align}
        {}_{\Cat{A}}\BMod_{\Cat{B}} (\mathbb{T}_d) &\xrightarrow{\simeq} \FUN_{\mathbb{T}_d}^{\text{L}} \bigl( \RMod_{\Cat{A}}(\mathbb{T}_d),\, \RMod_{\Cat{B}}(\mathbb{T}_d) \bigr), \\
        {}_{\Cat{A}}\Cat{M}_{\Cat{B}} &\lmto (\mhyphen) \otimes_{\Cat{A}} {}_{\Cat{A}}\Cat{M}_{\Cat{B}}.
    \end{align}
    Here $\otimes_{\Cat{A}}$ is the relative tensor product between right and left $\Cat{A}$-modules in $\mathbb{T}_d$.
    Physically, an interface between two systems which are both reconstructed from their boundaries is a $d$-dimensional system on which both of the symmetries act.
    In particular, \eqref{eq:gauging-Morita} corresponds to an invertible bimodule.

    Since this equivalence is furthermore $\mathbb{T}_d$-linear,~\cite[Theorem 1.1.2]{stefanich2020presentableinftyncategories} applies.
    We expect that this equivalence of $(\infty,\, 1)$-categories extends to an equivalence of mapping $(\infty,\, d)$-categories
    \begin{align}
        \inftyMap{\Mor_{\mathbb{E}_1} (\mathbb{T}_d)} (\Cat{A},\, \Cat{B}) \simeq \inftyMap{\mathbb{T}_{d+1}} \bigl( \RMod_{\Cat{A}}(\mathbb{T}_d),\, \RMod_{\Cat{B}}(\mathbb{T}_d) \bigr).
    \end{align}
    Here $\Mor_{\mathbb{E}_1} (\mathbb{T}_d)$ is the strong Morita $(\infty,\, d+1)$-category of $\mathbb{E}_1$-algebras in $\mathbb{T}_d$, constructed in~\cite{JFS2015oplax}.
    If this holds, by forgetting the boundary $F_{\Cat{A}}$, the Eilenberg-Moore functor \eqref{def:EM} extends to a fully faithful functor of $(\infty,\, d+1)$-categories
    \begin{align}
        \widetilde{\mathrm{EM}} \colon \Mor_{\mathbb{E}_1} (\mathbb{T}_d) \hookrightarrow \mathbb{T}_{d+1}.
    \end{align}
    This is one of the reasons why we can think of the $(\infty,\, d+1)$-category $\Mor_{\mathbb{E}_1}(\mathbb{T}_d)$ itself as a candidate of $\mathbb{T}_{d+1}$.
\end{myremark}

\begin{myremark}[label=rem:dual-sym]{Computation of the dual symmetry}
    By the Tannakian reconstruction, we can describe the gauging entirely in terms of the algebra $\Cat{A} \coloneqq \Cat{A}_F$.
    We take $\tau = \RMod_{\Cat{A}}(\mathbb{T}_{d})$ and $F = F_{\Cat{A}}$, so that the boundaries of $\tau$ are the right $\Cat{A}$-modules in $\mathbb{T}_{d}$ and $F$ is the regular one.
    An object $A \in \Obj{\Cat{A}}$ acts on the regular module by $A \otimes_{\Cat{A}} (\mhyphen)$, where $\otimes_{\Cat{A}}$ denotes the tensor product of $\Cat{A}$, and this commutes with the right action of $\Cat{A}$.

    Let $A$ be a unital condensation monad.
    In this situation, we always have an Eilenberg-Moore adjunction
    \begin{center}
        \begin{tikzcd}[ampersand replacement=\&]
            \Cat{A} \arrow[r, phantom, "\dashv"{rotate=-90}]\arrow[r, bend left, shift left,"A \otimes_{\Cat{A}} (\mhyphen)"] \& \LMod_{A}(\Cat{A}) \arrow[l, bend left, shift left, "\text{Forget}"]
        \end{tikzcd}
    \end{center}
    internal to $\RMod_{\Cat{A}} (\mathbb{T}_d)$, where the linear $(d-1)$-category $\LMod_{A}(\Cat{A}) \in \Obj{\mathbb{T}_d}$ has a natural right $\Cat{A}$-action by the tensor product $\otimes_{\Cat{A}}$.
    Due to the separability of $A$, we conjecture that this adjunction extends to the condensate of $A$ in the $d$-category $\RMod_{\Cat{A}} (\mathbb{T}_d)$, and therefore that the gauged quiche is
    \begin{align}
        F_{/A} \simeq \bigl(\nVecC{d} \xrightarrow{(\mhyphen) \otimes_{\mathbb{C}} \LMod_{A}(\Cat{A})} \RMod_{\Cat{A}}(\mathbb{T}_d) \bigr).
    \end{align}
    For $d=2$, this statement is proved by~\cite[Proposition 1.1.14]{Ramzi2024thesis}.
    The Eilenberg-Watts argument~\cite[Theorem 4.8.4.1.]{Lurie2017HA} then computes the gauged symmetry:
    \begin{align}
        \Cat{A}_{F_{/A}}
        \simeq \underline{\End}^{\mathbb{T}_d}_{\RMod_{\Cat{A}}(\mathbb{T}_d)} \bigl( \LMod_{A}(\Cat{A}) \bigr)
        \simeq {}_A\BMod_A (\Cat{A}).
    \end{align}
    This recovers the physical result~\cite{BhardwajTachikawa2017gauging2d,BBST2023non-invertible} for $d=2$, and matches the conjecture for arbitrary $d$ given by~\cite{BBST2023non-invertible}.
\end{myremark}

\begin{myremark}[label=rem:Tannakian-KarCat]{Tannakian reconstruction in small setting}
    The small analogue of Theorem~\ref{thm:Tannakian} and \remref{rem:Tannakian} uses Cauchy completion in place of the category of all modules.
    We use the convention $\nKarCatC{0}\coloneqq\VEC{\mathbb{C}}$.
    We work in the additive condensation-completion framework of~\cite{gaiotto2025condensationshighercategories}.
    In general dimension, the statements below assume that its constructions and universal properties are implemented in the chosen model of higher categories; see~\cite[Remark 1.0.1]{gaiotto2025condensationshighercategories}.
    The $d=1$ construction is in~\cite[Appendix, pp.~19--20]{tillmann1998sstructuresklinearcategoriesdefinition}, and the bicategorical completion is established in~\cite[Definition 1.2.1, Definition 1.2.4, Proposition 1.2.5]{Decoppet2020Multifus}.

    For a small, locally additive, and locally Karoubi complete linear $d$-category $\Cat{C}$, write
    \begin{align}
        \Cau(\Cat{C})\coloneqq\Kar\bigl(\MAT(\Cat{C})\bigr),
    \end{align}
    where $\MAT$ adjoins finite direct sums of objects~\cite[Theorem 2.3.11, Theorem 4.3.4]{gaiotto2025condensationshighercategories}.
    Its universal property is that restriction along $\Cat{C}\hookrightarrow\Cau(\Cat{C})$ induces an equivalence between the mapping spaces of linear functors $\Cau(\Cat{C})\to\tau$ and $\Cat{C}\to\tau$ for every $\tau\in\Obj{\nKarCatC{d}}$.
    Thus each linear functor to a Cauchy complete target extends, together with its specified restriction, uniquely up to contractible choice.
    The local completeness assumption ensures that the canonical inclusion is fully faithful; arbitrary inputs require local completion as well~\cite[Remark 2.3.12]{gaiotto2025condensationshighercategories}.

    The standard generating object $1_{\nVecC{d}}$ is $\mathbb{C}$ for $d=1$, and for $d\geq2$ it is the image of the unique object of $\deloop{\nVecC{(d-1)}}$ under completion.
    The free Cauchy complete linear $d$-category on one object is $\nVecC{d}$, so, for $\tau\in\Obj{\nKarCatC{d}}$, evaluation at $1_{\nVecC{d}}$ identifies a quiche $F\colon\nVecC{d}\to\tau$ with a specified object $g_F\coloneqq F(1_{\nVecC{d}})$.
    The functors $\Sigma_{\mathrm{Cau}}$ and $\underline{\End}$, and their adjunction below, are understood on underlying $(\infty,1)$-categories.

    For $\Cat{A}\in\Obj{\Alg_{\mathbb{E}_1}(\nKarCatC{(d-1)})}$, define
    \begin{align}
        \Sigma_{\mathrm{Cau}}(\Cat{A})
        &\coloneqq\bigl(\nVecC{d}\xrightarrow{F_{\Cat{A}}}\Cau(\deloop{\Cat{A}})\bigr),\\
        \underline{\End}(F)&\coloneqq\End_\tau(g_F),
    \end{align}
    where $F_{\Cat{A}}$ sends $1_{\nVecC{d}}$ to the image of the unique object $*$ of $\deloop{\Cat{A}}$, and multiplication on endomorphisms is ordinary composition.
    We also write $*$ for this object in $\Cau(\deloop{\Cat{A}})$.
    Delooping and the universal property of Cauchy completion give the adjunction~\cite[Example 2.3.13, Section 4.3]{gaiotto2025condensationshighercategories}
    \begin{center}
        \begin{tikzcd}[ampersand replacement=\&]
            \Alg_{\mathbb{E}_1}(\nKarCatC{(d-1)}) \arrow[r, phantom, "\dashv"{rotate=-90}]\arrow[r, bend left, shift left,hook,"\Sigma_{\mathrm{Cau}}"] \& {\nKarCatC{d}}_{\;\nVecC{d}/} \arrow[l, bend left, shift left, "\underline{\End}"]
        \end{tikzcd}
    \end{center}
    Since $\Cat{A}$ is already additive and Karoubi complete, the inclusion $\deloop{\Cat{A}}\hookrightarrow\Cau(\deloop{\Cat{A}})$ is fully faithful, and the unit is an equivalence of $\mathbb{E}_1$-algebras:
    \begin{align}
        \Cat{A}=\End_{\deloop{\Cat{A}}}(*)
        &\xrightarrow{\simeq}\End_{\Cau(\deloop{\Cat{A}})}(*)\\
        &=\underline{\End}\circ\Sigma_{\mathrm{Cau}}(\Cat{A}).
    \end{align}
    Hence $\Sigma_{\mathrm{Cau}}$ is fully faithful.

    Conversely, for a quiche $F\colon\nVecC{d}\to\tau$, put $\Cat{A}_F\coloneqq\End_\tau(g_F)$.
    The fully faithful functor
    \begin{align}
        j_F\colon\deloop{\Cat{A}_F}\hookrightarrow\tau,
        \qquad *\longmapsto g_F,
    \end{align}
    acts identically on $\Cat{A}_F$ and extends to the counit
    \begin{align}
        \varepsilon_F\colon\Cau(\deloop{\Cat{A}_F})&\lto\tau,
        \qquad\varepsilon_F\circ F_{\Cat{A}_F}\simeq F.
    \end{align}
    Both $\MAT$ and $\Kar$ preserve fully faithful functors: their Hom $(d-1)$-categories are, respectively, finite products of the original Homs arranged as matrices, and $(d-1)$-categories of condensation bimodules in those Homs.
    Since $\Cau(\tau)\simeq\tau$, the functor $\varepsilon_F$ identifies with $\Cau(j_F)$ under this equivalence and is fully faithful; see also~\cite[Lemma A.2.4 and its proof]{Decoppet2020Multifus} for $d=2$.
    Its essential image is the full subcategory generated by $g_F$ under finite direct sums and condensations.
    Consequently, $\varepsilon_F$ is an equivalence exactly when every $x\in\Obj{\tau}$ is, up to equivalence, the condensate of a $d$-condensation monad on $g_F^{\oplus m}$ for some $m\geq0$.
    Equivalently, a $d$-condensation $g_F^{\oplus m}\lcond x$ exists for every $x$, i.e. every boundary of $\tau$ can be obtained by gauging from copies of $F$.
    This is the notion of a generator in the small setting, which replaces Definition~\ref{def:atomic-generator}.
    For $d=2$, this criterion is~\cite[Lemma A.2.5]{Decoppet2020Multifus}.
    Under this generation condition we obtain the reconstruction
    \begin{align}
        \Cau\bigl(\deloop{\End_\tau(g_F)}\bigr)
        &\xrightarrow[\varepsilon_F]{\simeq}\tau.
    \end{align}

    For $d=1$, an object $A\in\Alg_{\mathbb{E}_1}(\nKarCatC{0})$ is a unital associative $\mathbb{C}$-algebra, and
    \begin{align}
        \Cau(\deloop{A})\simeq\RMod_A^{\mathrm{fg},\mathrm{proj}}(\VEC{\mathbb{C}}),
        \qquad *\longleftrightarrow A_A,
    \end{align}
    where the right-hand side is the essentially small category of finitely generated projective right $A$-modules, equivalently, retracts of $A^{\oplus m}$ for finite $m$~\cite[Appendix, pp.~19--20]{tillmann1998sstructuresklinearcategoriesdefinition}.
    The generation condition says that every object of $\tau$ is a retract of a finite direct sum of $g_F$.

    For $d=2$, if $\Cat{A}$ is a multifusion category, then $\Cau(\deloop{\Cat{A}})$ is equivalent to the $2$-category of finite semisimple right $\Cat{A}$-module categories, with the regular module category $\Cat{A}_{\Cat{A}}$ as its specified generator~\cite[Example 2.1.10]{Decoppet2020Multifus}.
    For general $\Cat{A}\in\Alg_{\mathbb{E}_1}(\nKarCatC{1})$, the completion $\Cau(\deloop{\Cat{A}})$ is the construction used here.
\end{myremark}

\providecommand{\trace}{\operatorname{tr}}
\providecommand{\ketbra}[2]{\lvert #1 \rangle\langle #2 \rvert}
\providecommand{\kket}[1]{\lvert #1 \rangle\!\rangle}
\providecommand{\bbra}[1]{\langle\!\langle #1 \rvert}

\section{Commuting Projector Models in {$(1+1)$}d}
\label{sec:1+1d}

So far we have collected the ingredients: a gapped system is the category of its gapped boundaries, it can be cut into decoupled cells along such boundaries (\remref{rem:tensor-product-states}), and a condensation from the vacuum lets us punch holes in it (\remref{rem:punchHole}).
Let us now assemble them into a commuting projector model.
We start with the simplest case $d=1$, which we treat in some detail before turning to $d=2$, for two instructive reasons.
\begin{itemize}
    \item First, the construction for $d=2$ will use the same moves, and the case $d=1$ reappears in it as the second step of the process.
    As an anticipation of Section~\ref{sec:2+1d}, unwrapping the first condensation data of $(2+1)$-dimensional systems leaves $(1+1)$-dimensional systems along the edges of the lattice, and the second condensation data, which are of the kind studied here, cut them in the same way.
    \item Second, for $d=1$ we can find all the condensations from the vacuum and solve all the resulting commuting projectors models.
    This allows us to see explicitly which features of a model belong intrinsically to the system and which to the choices made in putting it on a lattice, e.g. what happens when the condensation algebra has no unit.
\end{itemize}

Let us first sketch the whole construction.
The input is a system $\Cat{C} \in \Obj{\mathbb{T}_{1+1}}$ in $(1+1)$ dimensions, i.e. the linear category of its gapped boundaries, together with a \hyperref[def:2-cond]{2-condensation} from the vacuum onto it:
\begin{align}
    f \colon \nVecC{1} \lcond \Cat{C} \opcolon g.
\end{align}
For $d=1$ this is the whole sequence of condensations mentioned in the Introduction.
Let us recall what it consists of.
There are two walls: $f$ has the vacuum on its left and $\Cat{C}$ on its right, and $g$ has $\Cat{C}$ on its left and the vacuum on its right.
There are two junctions: $\gamma$ opens a strip of the vacuum inside $\Cat{C}$, and $\epsilon$ closes it.
They satisfy a single equation, $\epsilon \circ \gamma = \Id_{\Id_{\Cat{C}}}$, which says that a hole which is opened and then closed can be removed.
With these data, the lattice model is obtained in three moves.
In the diagrams, here and in the rest of this section, the first direction, drawn horizontally, is the space, and the second direction, drawn vertically, is the time, which runs upwards.
The $\Cat{C}$-colored regions are gray and the vacuum $\nVecC{1}$ has no color; the wall $f$ is red and the wall $g$ is blue.
\begin{description}
    \item[Cut.]
    We fill the spacetime $\mathbb{R}^2$ with $\Cat{C}$, and on the line $\mathbb{R}^1 \times \{0\}$, which is the space at time zero, we mark a discrete set of points, the \emph{vertices}.
    This is the geometric input.
    Reading the equation above backwards, we punch a hole of the vacuum at each vertex:
    \begin{align}
        \mathfig[scale=.85]{./tikz/2d/out/chain-stratified.pdf}
        =
        \mathfig[scale=.85]{./tikz/2d/out/chain-unzip.pdf}
    \end{align}
    We then stretch the holes along the time direction until they become strips:
    \begin{align}
        \mathfig[scale=.85]{./tikz/2d/out/chain-strips.pdf}
    \end{align}
    What is left of $\Cat{C}$ is one strip for each \emph{edge}, i.e. for each segment between two adjacent vertices, with the wall $f$ on its left and the wall $g$ on its right.
    \item[Shrink.]
    Such a strip is the system $\Cat{C}$ on an interval with the boundary conditions $f$ and $g$.
    From far away it looks like a $(0+1)$-dimensional system, i.e. a vector space, which we call $A$:
    \begin{align}
        \mathfig[]{./tikz/2d/out/chain-A.pdf}
        \simeq
        \mathfig[]{./tikz/2d/out/chain-A-shrinked.pdf}
    \end{align}
    Thus each edge has become a site with the space of states $A$.
    The sites are decoupled from each other, and the space of states of $N$ sites is $A^{\otimes N}$.
    \item[Glue.]
    The space $A^{\otimes N}$ describes $N$ independent intervals, and not yet the system $\Cat{C}$ on the whole line.
    To recover the latter, we keep the cuts but introduce a local term $B_v$ at each vertex $v$, which selects the states that look as if there were no cut at $v$.
    Closing the hole at $v$ by $\epsilon$ merges the two sites adjacent to $v$ into one, which is a linear map $\mu_A \colon A \otimes A \lto A$.
    Opening it again by $\gamma$ splits this site into two, which is a linear map $\Delta_A \colon A \lto A \otimes A$.
    The local term does one after the other, so that the number of sites does not change:
    \begin{align}
        B_v
        =
        \mathfig[scale=.85]{./tikz/2d/out/chain-Bv.pdf}
        \simeq
        \mathfig[scale=.85]{./tikz/2d/out/chain-Bv-shrinked.pdf}
    \end{align}
\end{description}

The operators $B_v$ are commuting projectors for geometric reasons.
In $B_v \circ B_v$ the hole at $v$ is opened by the first factor and closed by the second, and such a bubble can be removed, so that $B_v$ is an idempotent.
The holes at two different vertices are at different positions, so that they can be closed and opened in either order.
The Hamiltonian is $H_{\text{tot}} = \sum_v (1 - B_v)$, and its ground states are the states which are invariant under all the $B_v$.
Roughly speaking, these are the states which do not notice the cuts.
For example, we will see that on a chain with two ends they form the space $A$ of the states of a single uncut interval, whatever the number of sites is.

Note that the vertices are not the sites of the lattice model.
A vertex is a place where we cut, and it carries a local term, while the degrees of freedom are on the edges.
This is the arrangement of a lattice gauge theory, where the gauge field lives on the edges and the Gauss law is imposed at the vertices.
Indeed, the gauge theory of a finite group is a special case of our construction, see \exref{ex:1+1d-gauge}.

The model at which we arrive with the procedure sketched above and now go through is the fixed-point model of a special Frobenius algebra.
Its state-sum version goes back to~\cite{FHK1994lattice}, and its relation to matrix product states (MPS) was explained in~\cite{KTY2017MPS} for unital algebras.
In Sections~\ref{subsec:1+1d-input}--\ref{subsec:1+1d-local-term} we derive it from the unzip prescription, by carrying out with care the three moves for an arbitrary 2-condensation.
This derivation also leads us to two results.
First, in Section~\ref{subsec:1+1d-general} we are able to provide a complete classification of the 2-condensations from the vacuum onto $\Cat{C}$ (which exist exactly when $\Cat{C}$ is finite semisimple) and solve all the resulting models exactly, independently of any unitality assumption.
Second, in Section~\ref{subsec:1+1d-boundary} we discuss how a system can always be recovered from the corresponding algebra alone, extending the Tannakian reconstruction of Section~\ref{subsec:gauging-viewpoint} to the non-unital case by means of \emph{firm} modules.
Along the way we find that the same firm modules describe both the boundaries of the chain and its MPS.

\subsection{The algebraic input}
\label{subsec:1+1d-input}

The algebraic input we start from to build a commuting projectors model is a \hyperref[def:2-cond]{2-condensation}
\begin{align}
    \label{eq:1+1d-choice-2cond}
    f \colon \nVecC{1} \lcond \Cat{C} \opcolon g
\end{align}
in the 2-category $\mathbb{T}_{1+1}$.
It consists of two 1-morphisms $f,\, g$ and two 2-morphisms $\epsilon,\, \gamma$,
\begin{align}
    f &= \mathfig[]{./tikz/2d/out/chain-2cond-f.pdf},
    &
    g &= \mathfig[]{./tikz/2d/out/chain-2cond-g.pdf},
    \\
    \epsilon &= \mathfig[]{./tikz/2d/out/chain-2cond-epsilon.pdf} \colon f \odot g \Longrightarrow \Id_{\Cat{C}},
    &
    \gamma &= \mathfig[]{./tikz/2d/out/chain-2cond-gamma.pdf} \colon \Id_{\Cat{C}} \Longrightarrow f \odot g,
\end{align}
subject to the single equation $\epsilon \circ \gamma = \Id_{\Id_{\Cat{C}}}$.
Let us go through these data one by one.

The 1-morphism $f \colon \nVecC{1} \lto \Cat{C}$ is a wall which has the vacuum on its left, i.e. a boundary condition at the left end of $\Cat{C}$.
As a functor it is determined by the object $X \coloneqq f(\mathbb{C}) \in \Obj{\Cat{C}}$, in accordance with the fact that the objects of $\Cat{C}$ are its boundaries.
The 1-morphism $g \colon \Cat{C} \lto \nVecC{1}$ is a wall which has the vacuum on its right, i.e. a boundary condition at the right end.
As a functor it sends a boundary $Z \in \Obj{\Cat{C}}$ to the vector space $g(Z)$ of the states of $\Cat{C}$ on an interval which has $Z$ at its left end and the wall $g$ at its right end.
The composite $g \odot f$ is a strip of $\Cat{C}$ in the vacuum, and $f \odot g$ is a strip of the vacuum in $\Cat{C}$.
The 2-morphism $\gamma$ creates a strip of the vacuum, and $\epsilon$ ends it.

We stress that the two walls are independent data.
In a framed diagram a wall cannot be turned around, so that $f$ does not determine $g$.
The situation of Section~\ref{subsec:gauging-viewpoint} is the special case in which $g$ is the wall $f$ folded back, i.e. $g$ is the right adjoint of $f$ and $\epsilon$ is the counit of the adjunction (Definition~\ref{def:adjunction}).
In the notation used there, $f$ is the Dirichlet boundary $F$ with $g_F = X$, $g$ is the fiber functor $\Right{F}$, and the 2-condensation is unital.
We do not assume this, and one of the aims of this section is also to see what changes without it.

The equation $\epsilon \circ \gamma = \Id_{\Id_{\Cat{C}}}$ says that a strip of the vacuum which is created and then ended, i.e. a bubble of the vacuum, can be removed.
Read from the right to the left, it lets us punch a hole in the $\Cat{C}$-colored $\mathbb{R}^2$ wherever we like:
\begin{align}
    \mathfig[]{./tikz/2d/out/chain-punchHole-LHS.pdf}
    =
    \mathfig[]{./tikz/2d/out/chain-punchHole-RHS.pdf}.
    \label{fig:1+1d-punchHole}
\end{align}

Let us now turn to the composite $g \odot f \in \Obj{\End_{\mathbb{T}_{1+1}}(\nVecC{1})}$, the strip of $\Cat{C}$ in the vacuum.
Since it has the vacuum on both sides, it is a $(0+1)$-dimensional system, i.e. a vector space.
This is the content of the equivalence $I^{(1)} \colon \End_{\mathbb{T}_{1+1}}(\nVecC{1}) \xrightarrow{\simeq} \nVecC{1}$ of \remref{rem:KarCat-unit}, which evaluates a functor at $\mathbb{C}$.
Physically, the vector space $A \coloneqq g \odot f(\mathbb{C})$ is the space of states of $\Cat{C}$ on an interval with the boundary conditions $f$ and $g$.
By Proposition~\ref{prop:cond-condmonad}, $g \odot f$ extends to a \hyperref[def:cond-monad]{2-condensation monad} on $\nVecC{1}$, which under the equivalence $I^{(1)}$ becomes a \hyperref[def:cond-monad]{1-condensation algebra} in $\nVecC{1}$:
\begin{align}
    A &\coloneqq g \odot f(\mathbb{C}) & &= \mathfig[]{./tikz/2d/out/chain-A.pdf} & &\simeq \mathfig[]{./tikz/2d/out/chain-A-shrinked.pdf},
    \\
    \mu_A &\coloneqq (\Id_g \odot \epsilon \odot \Id_f)_{\mathbb{C}} & &= \mathfig[]{./tikz/2d/out/chain-mult.pdf} & &\simeq \mathfig[]{./tikz/2d/out/chain-mult-shrinked.pdf},
    \\
    \Delta_A &\coloneqq (\Id_g \odot \gamma \odot \Id_f)_{\mathbb{C}} & &= \mathfig[]{./tikz/2d/out/chain-comult.pdf} & &\simeq \mathfig[]{./tikz/2d/out/chain-comult-shrinked.pdf}.
\end{align}
The multiplication $\mu_A$ merges two adjacent intervals into one, by ending the strip of the vacuum between them, and the comultiplication $\Delta_A$ splits an interval into two, by creating a strip of the vacuum in its middle.
As in \remref{rem:dim-reduction}, the diagrams on the right are obtained by shrinking the $\Cat{C}$-colored regions; they are the graphical calculus of the one-object 2-category $\deloop{(\nVecC{1})} \subset \mathbb{T}_{1+1}$.
Explicitly, $A$ is a finite dimensional vector space with linear maps $\mu_A \colon A \otimes A \lto A$ and $\Delta_A \colon A \lto A \otimes A$
\footnote{We order the tensor factors from left to right along the first direction; for instance the left factor of $A \otimes A = (g \odot f) \odot (g \odot f)(\mathbb{C})$ is the left $\Cat{C}$-colored strip. Since $\nVecC{1}$ is symmetric monoidal this is harmless.}
which satisfy the associativity, coassociativity, and Frobenius laws and the specialness condition:
\begin{align}
    \label{eq:1+1d-cond-alg}
    \begin{aligned}
        \mu_A \circ (\mu_A \otimes \Id_A) &= \mu_A \circ (\Id_A \otimes \mu_A),
        \\
        (\Delta_A \otimes \Id_A) \circ \Delta_A &= (\Id_A \otimes \Delta_A) \circ \Delta_A,
        \\
        (\mu_A \otimes \Id_A) \circ (\Id_A \otimes \Delta_A) &= \Delta_A \circ \mu_A = (\Id_A \otimes \mu_A) \circ (\Delta_A \otimes \Id_A),
        \\
        \mu_A \circ \Delta_A &= \Id_A.
    \end{aligned}
\end{align}
These are the relations which we derived graphically in Section~\ref{subsec:condensations}.
The specialness is the removal of a bubble~\eqref{fig:1+1d-punchHole}, and the other three say that strips of the vacuum at different positions can be created and ended independently of each other.

We stress that neither a unit $\mathbb{C} \lto A$ nor a counit $A \lto \mathbb{C}$ is part of the data, and that in general neither exists.
The graphical reason is simple.
A unit would be a 2-morphism $\Id_{\nVecC{1}} \Longrightarrow g \odot f$ which creates a strip of $\Cat{C}$ out of the vacuum, and a counit would be one which ends such a strip.
A 2-condensation contains nothing of this kind: it lets us create and end strips of the vacuum inside $\Cat{C}$, but not strips of $\Cat{C}$ inside the vacuum.
We will see in Proposition~\ref{prop:1+1d-unit} when a unit and a counit exist.

\subsection{The space of states}
\label{subsec:1+1d-states}

We are now ready to define the space of states of the system. For this, the geometric input we need is a stratification of the \emph{2-framed} line $\mathbb{R}^1 = \mathbb{R}^1 \times \{0\} \subset \mathbb{R}^2$, i.e. a discrete set of points, which we call \emph{vertices}.
Here $\mathbb{R}^2$ is the spacetime, which is filled with $\Cat{C}$, and the line is the space at time zero.
Nothing is inserted at the vertices, i.e. each of them carries the identity $\Id_{\Id_{\Cat{C}}}$; they only mark the places where we are going to cut the system:
\begin{align}
    \mathfig[scale=1.1]{./tikz/2d/out/chain-stratified.pdf}
\end{align}
First, we punch a hole at each vertex by using the condensation identity \eqref{fig:1+1d-punchHole}.
This is the spherical blow-up, or the unzip, of the vertices (\remref{rem:punchHole}):
\begin{align}
    \mathfig[scale=1.1]{./tikz/2d/out/chain-stratified.pdf}
    =
    \mathfig[scale=1.1]{./tikz/2d/out/chain-unzip.pdf}
\end{align}
So far nothing has changed: this is an equality of 2-morphisms, and the diagram on the right is still the system $\Cat{C}$ evolving in time without any insertion.
Next, we push the semicircle-like 2-morphisms $\epsilon,\, \gamma$ away to $\mathbb{R}^1 \times \{\pm \infty\}$, so that each hole becomes a strip which extends over all times:
\begin{align}
    \mathfig[scale=1.1]{./tikz/2d/out/chain-unzip.pdf}
    \leadsto
    \mathfig[scale=1.1]{./tikz/2d/out/chain-strips.pdf}
    \label{fig:1+1d-unzip}
\end{align}
This step is not an equality, which is why we write $\leadsto$.
We keep the walls of the holes, which define the space of states, and set aside the junctions which open and close them.
The junctions will return in Section~\ref{subsec:1+1d-local-term} as the local terms of the Hamiltonian.

After this step each vertex $v$ has become a strip of the vacuum, and each edge between two adjacent vertices has become a $\Cat{C}$-colored strip bounded by $f$ on its left and by $g$ on its right.
Such a strip is the 1-morphism
\begin{align}
    g \odot f \in \Obj{\End_{\mathbb{T}_{1+1}}(\nVecC{1})},
    \label{fig:1+1d-state-space}
\end{align}
which we met in Section~\ref{subsec:1+1d-input}, and the strips are composed with each other along the first direction.
Under the equivalence $\End_{\mathbb{T}_{1+1}}(\nVecC{1}) \simeq \nVecC{1}$, we shrink the gray regions in \eqref{fig:1+1d-unzip} and obtain
\begin{align}
    \mathfig[scale=1.1]{./tikz/2d/out/chain-strips.pdf}
    \simeq
    \mathfig[scale=1.1]{./tikz/2d/out/chain-shrinked.pdf}
    \label{fig:1+1d-shrinked}
\end{align}
In the shrinked picture each black line is colored by the vector space $A = g \odot f(\mathbb{C})$.
Thus $A$ is the on-site vector space, and the sites of the lattice model are the \emph{edges} of the original stratification, not its vertices.
For definiteness, consider $N+1$ consecutive vertices $v_0,\, \dots,\, v_N$.
The part of the diagram between the vacuum strips of $v_0$ and $v_N$ is $(g \odot f)^{\odot N}$, and the space of states is
\begin{align}
    \mathcal{H}_N \coloneqq (g \odot f)^{\odot N} (\mathbb{C}) \cong A^{\otimes N}.
\end{align}
We call it the \emph{open chain} with $N$ sites.
Its two ends are the boundaries $f$ and $g$; more general boundaries are discussed in Section~\ref{subsec:1+1d-boundary}.
The space $\mathcal{H}_N$ describes $N$ decoupled intervals.
This is the cutting of \remref{rem:tensor-product-states} for $d=1$, except that the two walls of a cell are not assumed to be adjoint to each other; in the unital case $A \cong \End_{\Cat{C}}(X)$ is the vector space $V_1$ there.

The same prescription applies also to a circle.
Let $S^1$ carry the 2-framing whose first direction is tangent to the circle and the second direction understood as the time direction.
A stratification is now a set of $N \ge 1$ vertices $v_1,\, \dots,\, v_N$ in the cyclic order.
A neighbourhood of each vertex is the same as that of a vertex of $\mathbb{R}^1$, so that we can perform the unzip of all the vertices as before.
We obtain $N$ strips of the vacuum and $N$ $\Cat{C}$-colored strips on the cylinder.
To read off the space of states, we cut the cylinder along the second direction inside the vacuum strip of $v_N$:
\begin{align}
    \mathfig[scale=1.1]{./tikz/2d/out/chain-closed-strips.pdf}
    \simeq
    \mathfig[scale=1.1]{./tikz/2d/out/chain-closed-shrinked.pdf}
    \label{fig:1+1d-closed}
\end{align}
Here $N = 3$, the sites are numbered below the diagram, and the two vertical dashed lines are identified.
What we see is the diagram of the open chain with $N$ sites, whose two ends now bound the same strip of the vacuum.
Therefore the space of states is again
\begin{align}
    \mathcal{H}^{\circ}_N \coloneqq (g \odot f)^{\odot N} (\mathbb{C}) \cong A^{\otimes N},
\end{align}
where the $i$-th site lies between the vertices $v_{i-1}$ and $v_i$, with $v_0 \coloneqq v_N$.
We call it the \emph{closed chain} with $N$ sites.
Notice that the cut of $S^1$ we made does not need any additional datum. In fact, since $\End_{\mathbb{T}_{1+1}}(\nVecC{1}) \simeq \nVecC{1}$ the composition in the $S^1$ direction is the tensor product of vector spaces, which is symmetric, and cutting inside the vacuum strip of another vertex changes $A^{\otimes N}$ only by a cyclic permutation of the factors.

\subsection{The plaquette term}
\label{subsec:1+1d-local-term}

The space of states only uses the walls $f$ and $g$, and it describes decoupled intervals.
The remaining data $\epsilon$ and $\gamma$ of the 2-condensation provide the local terms of the Hamiltonian, which couple them.

Let $v$ be a vertex between two sites.
Most naively, one would like to undo the cut at $v$ by ending its strip of the vacuum, i.e. by $\Id_g \odot \epsilon \odot \Id_f$.
This is the multiplication $\mu_A \colon A \otimes A \lto A$, which is not an operator on the space of states, since it reduces the number of sites by one.
The way out is to create the strip again immediately afterwards.
We therefore define the local term at $v$ as ``the death and birth of a bubble'' of the vacuum:
\begin{align}
    B_v \coloneqq \Id_g \odot (\gamma \circ \epsilon) \odot \Id_f
    = \mathfig[]{./tikz/2d/out/chain-Bv.pdf}.
    \label{eq:1+1d-Bv}
\end{align}
It is a 2-endomorphism of $(g \odot f) \odot (g \odot f)$, which first connects the two $\Cat{C}$-colored strips adjacent to $v$ and then detaches them again.
In other words, $B_v$ is the idempotent $\gamma \circ \epsilon$ of Section~\ref{subsec:1+1d-input}, placed between the walls of the two neighbouring sites.

The $B_v$ are commuting idempotents, and both properties can be read off from the diagrams.
In $B_v \circ B_v$, the strip of the vacuum created by the first $B_v$ is ended by the second one, and this bubble is removed by \eqref{fig:1+1d-punchHole}:
\begin{align}
    B_v \circ B_v
    = \mathfig[width=.2\linewidth]{./tikz/2d/out/chain-Bv-squared.pdf}
    = \mathfig[width=.2\linewidth]{./tikz/2d/out/chain-Bv.pdf}
    = B_v.
\end{align}
For two adjacent vertices $v$ and $v+1$, the caps and cups at $v$ and those at $v+1$ are separated in the first direction, so that we can slide them past each other in the second direction by the interchanging law of the ambient 2-category $\mathbb{T}_{1+1}$:
\begin{align}
    B_{v+1} \circ B_v
    &= \mathfig[width=.3\linewidth]{./tikz/2d/out/chain-BvBw-1.pdf}
    = \mathfig[width=.3\linewidth]{./tikz/2d/out/chain-BvBw-3.pdf}
    \\
    &= \mathfig[width=.3\linewidth]{./tikz/2d/out/chain-BvBw-2.pdf}
    = B_v \circ B_{v+1}.
    \label{eq:1+1d-commute}
\end{align}
The same argument applies to vertices which are not adjacent.
Summarizing,
\begin{align}
    (B_v)^2 = B_v,
    \qquad
    B_v \circ B_w = B_w \circ B_v
    \label{eq:1+1d-commuting-projectors}
\end{align}
for all vertices $v,\, w$.
Note that we only used the equation $\epsilon \circ \gamma = \Id_{\Id_{\Cat{C}}}$ and the functoriality of the composition $\odot$.
In particular, we needed neither a unit or a counit of $A$, nor an adjunction between $f$ and $g$.

After the dimensional reduction, $B_v$ merges two adjacent sites and splits them again.
Shrinking the gray regions of \eqref{eq:1+1d-Bv}, we obtain a linear map acting on two adjacent sites:
\begin{align}
    B_v
    = \mathfig[]{./tikz/2d/out/chain-Bv-shrinked.pdf}
    = \Delta_A \circ \mu_A \colon A \otimes A \lto A \otimes A.
    \label{eq:1+1d-Bv-shrinked}
\end{align}
In terms of the algebra $A$, the idempotence is the specialness $\mu_A \circ \Delta_A = \Id_A$, and the commutativity \eqref{eq:1+1d-commute} reads
\begin{align}
    (\Id_A \otimes \Delta_A \mu_A) \circ (\Delta_A \mu_A \otimes \Id_A)
    = \Delta_A^{(3)} \circ \mu_A^{(3)}
    = (\Delta_A \mu_A \otimes \Id_A) \circ (\Id_A \otimes \Delta_A \mu_A),
    \label{eq:1+1d-commute-alg}
\end{align}
where $\mu_A^{(k)} \colon A^{\otimes k} \lto A$ and $\Delta_A^{(k)} \colon A \lto A^{\otimes k}$ denote the iterated multiplication and comultiplication.
Both equalities follow from the Frobenius law, the associativity and the coassociativity in \eqref{eq:1+1d-cond-alg}.

The total hamiltonian is the summation over all the vertices:
\begin{equation}
    H_{\text{tot}} \coloneqq \sum_{v:\, \text{vertices}} (1 - B_v).
\end{equation}
Since the $B_v$ are commuting idempotents, they can be diagonalized simultaneously, with eigenvalues $0$ and $1$. The space of ground states, i.e. the eigenspace of the eigenvalue zero, is the common image of the local terms:
\begin{align}
    \Ker H_{\text{tot}} = \bigcap_{v} \im B_v = \im \Bigl( \prod_{v} B_v \Bigr).
    \label{eq:1+1d-ground-space}
\end{align}
The second equality holds because the product $P \coloneqq \prod_v B_v$ is an idempotent with $B_v \circ P = P$ for each $v$, and because $P$ fixes every vector which is fixed by all the $B_v$.
Thus the product of all the local terms is the idempotent onto the space of ground states. What is not automatic is that the local terms can be satisfied at the same time, i.e. that this space is nonzero, and how large it is.
On the open chain with $N$ sites the local terms are those of the vertices $v_1,\, \dots,\, v_{N-1}$, which lie between two sites of the chain, and the answer is as follows.

\begin{myprop}[label=prop:1+1d-ground]{Ground states of the open chain}
    On the open chain $\mathcal{H}_N = A^{\otimes N}$ with vertices $v_0,\, \dots,\, v_N$, the product of all the local terms is
    \begin{align}
        P_N \coloneqq \prod_{i=1}^{N-1} B_{v_i} = \Delta_A^{(N)} \circ \mu_A^{(N)},
        \label{eq:1+1d-PN}
    \end{align}
    and $\mu_A^{(N)}$ restricts to an isomorphism $\im P_N \xrightarrow{\cong} A$.
    In particular, by \eqref{eq:1+1d-ground-space}, the space of ground states of $H_{\text{tot}}$ is isomorphic to $A = g \odot f(\mathbb{C})$ for every $N \ge 1$.
\end{myprop}

\begin{proof}
    By the Frobenius law and the coassociativity, $(\Id_A^{\otimes (k-1)} \otimes \mu_A) \circ (\Delta_A^{(k)} \otimes \Id_A) = \Delta_A^{(k)} \circ \mu_A$ for each $k \ge 1$.
    The formula \eqref{eq:1+1d-PN} follows by induction on $N$:
    \begin{align}
        &(\Id_A^{\otimes (N-2)} \otimes \Delta_A \mu_A) \circ (\Delta_A^{(N-1)} \mu_A^{(N-1)} \otimes \Id_A) \\
        &\qquad = (\Id_A^{\otimes (N-2)} \otimes \Delta_A) \circ \Delta_A^{(N-1)} \circ \mu_A \circ (\mu_A^{(N-1)} \otimes \Id_A)
        = \Delta_A^{(N)} \circ \mu_A^{(N)}.
    \end{align}
    The specialness gives $\mu_A^{(N)} \circ \Delta_A^{(N)} = \Id_A$.
Hence $\mu_A^{(N)}$ is surjective, so that $\im P_N = \Delta_A^{(N)}(A)$, and $\Delta_A^{(N)} \colon A \lto \im P_N$ is a bijection whose inverse is the restriction of $\mu_A^{(N)}$.
\end{proof}

Graphically, the middle diagram of \eqref{eq:1+1d-commute} is $P_3$: all the vacuum strips are closed off, a single strip $g \odot f$ remains, and the vacuum strips are reopened.
In the shrinked picture,
\begin{align}
    P_3 = \mathfig[width=.2\linewidth]{./tikz/2d/out/chain-ground-shrinked.pdf}.
\end{align}
Physically, $A = g \odot f(\mathbb{C})$ is the space of states of the $(1+1)$-dimensional system $\Cat{C}$ on an interval whose two ends are the topological boundaries $f$ and $g$.
The Proposition~\ref{prop:1+1d-ground} says that the lattice model reproduces this space for any number of sites.
In this sense the ground states are the states which do not notice the cuts: they are the image of the states of the single uncut interval under $\Delta_A^{(N)}$, which opens all the holes at once.

On the closed chain $\mathcal{H}^{\circ}_N$ every vertex carries a local term, and $H_{\text{tot}} = \sum_{i=1}^{N} (1 - B_{v_i})$.
For $N \ge 2$ the terms $B_{v_1},\, \dots,\, B_{v_{N-1}}$ are those of the open chain.
The remaining vertex $v_N$ lies between the $N$-th site and the first one.
Cutting the cylinder inside the vacuum strip of another vertex, we see that $B_{v_N}$ is the same operator $\Delta_A \circ \mu_A$, acting on the $N$-th and the first factors in this order:
\begin{align}
    B_{v_N} \coloneqq c_N^{-1} \circ (\Delta_A \mu_A \otimes \Id_A^{\otimes (N-2)}) \circ c_N,
    \label{eq:1+1d-closing-term}
\end{align}
where $c_N (a_1 \otimes \dots \otimes a_N) \coloneqq a_N \otimes a_1 \otimes \dots \otimes a_{N-1}$ is the cyclic permutation of the sites.
As we will show in a moment, $B_{v_N}$ is again an idempotent which commutes with the other local terms.
Hence the space of ground states of the closed chain is again the image of the product of all the $N$ local terms, which we denote by $P^{\circ}_N$.
Graphically, the product of all the local terms now closes \emph{all} the strips of the vacuum, including the one which separates the two ends of the open chain.
It turns out that this idempotent of $A$ does not depend on $N$: it is the linear map
\begin{align}
    T_A \coloneqq \mu_A \circ \tau \circ \Delta_A
    = \mathfig[]{./tikz/2d/out/chain-closed-T.pdf}
    \colon A \lto A,
    \label{eq:1+1d-TA}
\end{align}
where $\tau (a \otimes b) \coloneqq b \otimes a$ is the symmetry of $\nVecC{1}$: we split a site into two, and merge the two halves on the other side of the circle.

\begin{myprop}[label=prop:1+1d-closed]{Ground states of the closed chain}
    Let $(A;\, \mu_A,\, \Delta_A)$ be a condensation algebra in $\nVecC{1}$.
    \begin{enumerate}
        \item The map $T_A$ of \eqref{eq:1+1d-TA} is an idempotent, and
        \begin{align}
            T_A \circ \mu_A \circ \tau = T_A \circ \mu_A,
            \qquad
            \tau \circ \Delta_A \circ T_A = \Delta_A \circ T_A.
            \label{eq:1+1d-TA-cyclic}
        \end{align}
        \item For $N \ge 2$, the local terms $B_{v_1},\, \dots,\, B_{v_N}$ of the closed chain are commuting idempotents, and their product is
        \begin{align}
            P^{\circ}_N \coloneqq \prod_{i=1}^{N} B_{v_i} = \Delta_A^{(N)} \circ T_A \circ \mu_A^{(N)}.
            \label{eq:1+1d-PN-closed}
        \end{align}
    \end{enumerate}
    Consequently $\mu_A^{(N)}$ restricts to an isomorphism $\im P^{\circ}_N \xrightarrow{\cong} \im T_A$, and the space of ground states of the closed chain is isomorphic to $\im T_A$ for every $N$.
\end{myprop}

\begin{proof}
    We write $a \cdot b \coloneqq \mu_A (a \otimes b)$ and use the Sweedler notation $\Delta_A^{(k)} (a) = a_{(1)} \otimes \dots \otimes a_{(k)}$, in which the summation is understood and which is unambiguous by the coassociativity.
    The Frobenius law reads
    \begin{align}
        \Delta_A (a \cdot b) = a_{(1)} \otimes a_{(2)} \cdot b = a \cdot b_{(1)} \otimes b_{(2)},
        \label{eq:1+1d-Frobenius-Sweedler}
    \end{align}
    and the specialness reads $a_{(1)} \cdot a_{(2)} = a$.
    Iterating the first equality of \eqref{eq:1+1d-Frobenius-Sweedler}, we find $\Delta_A^{(k)} (a \cdot b) = a_{(1)} \otimes \dots \otimes a_{(k-1)} \otimes a_{(k)} \cdot b$; this is the identity used in the proof of the Proposition~\ref{prop:1+1d-ground}.
    \begin{description}
        \item[\textbf{(1)}]
        Since $T_A (a) = a_{(2)} \cdot a_{(1)}$, the two forms of \eqref{eq:1+1d-Frobenius-Sweedler} give
        \begin{align}
            T_A (a \cdot b) &= a_{(2)} \cdot b \cdot a_{(1)} = T_A (b \cdot a),
            \\
            \Delta_A \bigl( T_A (a) \bigr) &= a_{(2)} \otimes a_{(3)} \cdot a_{(1)} = a_{(3)} \cdot a_{(1)} \otimes a_{(2)}.
            \label{eq:1+1d-Delta-TA}
        \end{align}
        These are the two equalities of \eqref{eq:1+1d-TA-cyclic}.
        Applying $\mu_A \circ \tau$ to \eqref{eq:1+1d-Delta-TA}, we obtain $T_A (T_A (a)) = a_{(3)} \cdot a_{(1)} \cdot a_{(2)} = a_{(2)} \cdot a_{(1)} = T_A (a)$ by the specialness.

        \item[\textbf{(2)}]
        Each $B_{v_i}$ is an idempotent by the specialness.
        Two local terms which do not share a site commute trivially, and two local terms which share exactly one site commute by \eqref{eq:1+1d-commute-alg}, applied after a cyclic permutation of the sites when $v_N$ is involved.
        This covers all the pairs for $N \ge 3$.
        By the Proposition~\ref{prop:1+1d-ground}, the product of $B_{v_1},\, \dots,\, B_{v_{N-1}}$ is $\Delta_A^{(N)} \circ \mu_A^{(N)}$.
        The term $B_{v_N}$ replaces the pair $(a_N,\, a_1)$ by the two factors of $\Delta_A (a_N \cdot a_1)$.
        Hence, by the second form of \eqref{eq:1+1d-Frobenius-Sweedler},
        \begin{align}
            B_{v_N} \bigl( \Delta_A^{(N)} (a) \bigr)
            &= a_{(2)} \otimes a_{(3)} \otimes \dots \otimes a_{(N)} \otimes a_{(N+1)} \cdot a_{(1)}
            \\
            &= \Delta_A^{(N)} (a_{(2)} \cdot a_{(1)})
            = \Delta_A^{(N)} \bigl( T_A (a) \bigr),
        \end{align}
        where the second equality is the iterated Frobenius law.
        This shows $B_{v_N} \circ \Delta_A^{(N)} \circ \mu_A^{(N)} = \Delta_A^{(N)} \circ T_A \circ \mu_A^{(N)}$, which is \eqref{eq:1+1d-PN-closed}.
        For $N = 2$ the two local terms $B_{v_1} = \Delta_A \mu_A$ and $B_{v_2} = \tau \Delta_A \mu_A \tau$ share both sites.
        We have just shown $B_{v_2} B_{v_1} = \Delta_A T_A \mu_A$, and $B_{v_1} B_{v_2} = \Delta_A \mu_A \tau \Delta_A \mu_A \tau = \Delta_A T_A \mu_A \tau = \Delta_A T_A \mu_A$ by (1).
    \end{description}
    Finally, $\mu_A^{(N)} \circ \Delta_A^{(N)} = \Id_A$ implies that $\mu_A^{(N)}$ is surjective and $\Delta_A^{(N)}$ is injective, so that $\im P^{\circ}_N = \Delta_A^{(N)} (\im T_A)$.
\end{proof}

Thus closing the chain replaces the space $A$ of the Proposition~\ref{prop:1+1d-ground} by the image of the idempotent $T_A$.
By \eqref{eq:1+1d-TA-cyclic}, the map $T_A \circ \mu_A^{(N)}$ is invariant under the cyclic permutation $c_N$ of the sites, as it should be.
Note that $T_A$ involves the symmetry $\tau$ of $\nVecC{1}$, which played no role on the open chain.
We will see in Section~\ref{subsec:1+1d-general} that $\im T_A$ is isomorphic to the space of 2-endomorphisms of $\Id_{\Cat{C}}$.
In particular its dimension does not depend on the choice of the 2-condensation, in contrast to that of $A$.

\subsection{Explicit 2-condensations data}
\label{subsec:1+1d-general}

So far the 2-condensation $(f,\, g;\, \epsilon,\, \gamma)$ was arbitrary.
Let us now find all of them.
In Section~\ref{subsec:gauging-viewpoint} we saw one way to obtain a 2-condensation, namely from a Dirichlet boundary, and in $d=2$ we will construct one in this way from a progenerator of a multifusion category.
Such 2-condensations are unital.
For $d=1$ we can afford to be completely general, and we will clearly see that the unital ones are only a part of the story.
We start with the simplest example.

\begin{myexample}[label=ex:1+1d-Vec]{The case $\Cat{C} = \nVecC{1}$}
    Let $X,\, Y$ be finite dimensional vector spaces and take
    \begin{align}
        f \coloneqq (\mhyphen) \otimes X,
        \qquad
        g \coloneqq \Hom{\mathbb{C}} (Y,\, \mhyphen) \cong Y^* \otimes (\mhyphen).
    \end{align}
    A natural transformation $\epsilon \colon f \odot g \Longrightarrow \Id$ is the same as a linear map $u \colon X \lto Y$, and a natural transformation $\gamma \colon \Id \Longrightarrow f \odot g$ is the same as a linear map $v \colon Y \lto X$:
    \begin{align}
        \epsilon_Z (\zeta \otimes x) = \zeta \bigl( u(x) \bigr),
        \qquad
        \gamma_Z (z) = \sum_k \ketbra{z}{\eta^k} \otimes v(y_k)
    \end{align}
    for $Z \in \Obj{\nVecC{1}}$, $\zeta \in \Hom{\mathbb{C}}(Y,\, Z)$, $x \in X$ and $z \in Z$, where $\{y_k\}$ is a basis of $Y$ and $\{\eta^k\}$ is its dual basis.
    We find $\epsilon_Z \circ \gamma_Z = \trace(u v)\, \Id_Z$, so that the data constitute a 2-condensation if and only if
    \begin{align}
        \trace (u \circ v) = 1.
    \end{align}
    The condensation algebra is $A = \Hom{\mathbb{C}}(Y,\, X) \cong X \otimes Y^*$, with
    \begin{align}
        \mu_A (\varphi \otimes \psi) = \varphi \circ u \circ \psi,
        \qquad
        \Delta_A \bigl( \ketbra{x}{\eta} \bigr) = \sum_k \ketbra{x}{\eta^k} \otimes \ketbra{v(y_k)}{\eta}.
    \end{align}
    Therefore a site carries two legs, $X$ and $Y^*$, and the local term
    \begin{align}
        B_v \bigl( \ketbra{x}{\eta} \otimes \ketbra{x'}{\eta'} \bigr)
        = \eta \bigl( u(x') \bigr)\, \sum_k \ketbra{x}{\eta^k} \otimes \ketbra{v(y_k)}{\eta'}
    \end{align}
    does not touch the outer legs $x$ and $\eta'$.
    On the two inner legs $Y^* \otimes X$ it is the rank-one projector $\kket{v} \bbra{u}$, where $\kket{v} \coloneqq \sum_k \eta^k \otimes v(y_k) \in Y^* \otimes X$ and $\bbra{u} (\eta \otimes x) \coloneqq \eta \bigl( u(x) \bigr)$.
    The ground state puts every bond into the state $\kket{v}$; the two dangling legs at the ends of the open chain span $X \otimes Y^* = A$, in accordance with the Proposition~\ref{prop:1+1d-ground}.
    This is the valence-bond picture of the trivial phase.
\end{myexample}

Let us now turn to the general case.
For objects $X,\, Y$ of a linear category $\Cat{C}$ with finite-dimensional Hom spaces, we use the 1-morphisms $G_X \coloneqq (\mhyphen) \otimes_{\mathbb{C}} X\colon \nVecC{1} \lto \Cat{C}$ and $F_Y \coloneqq \Hom{\Cat{C}}(Y,\, \mhyphen)\colon \Cat{C} \lto \nVecC{1}$, which generalize $f$ and $g$ of Example~\ref{ex:1+1d-Vec}.
For $X = Y$ they form the tensor-Hom adjunction $G_X \dashv F_X$, i.e. there are natural isomorphisms
\begin{align}
    \Hom{\Cat{C}} (V \otimes_{\mathbb{C}} X,\, Z)
    \cong \Hom{\mathbb{C}} \bigl( V,\, \Hom{\Cat{C}} (X,\, Z) \bigr)
    \label{eq:tensor-hom-adjunction}
\end{align}
for $V \in \Obj{\nVecC{1}}$ and $Z \in \Obj{\Cat{C}}$.
When $\Cat{C}$ is finite semisimple, we write $X_s \coloneqq \Hom{\Cat{C}}(s,\, X)$ for the multiplicity space of $s \in \Simp(\Cat{C})$ in $X$, so that $X \cong \bigoplus_{s} X_s \otimes_{\mathbb{C}} s$, and for $u \in \Hom{\Cat{C}}(X,\, Y)$ we write $u_s \colon X_s \lto Y_s$ for the post-composition with $u$.
By the Schur's lemma, $\Hom{\Cat{C}}(X,\, Y) \cong \bigoplus_s \Hom{\mathbb{C}}(X_s,\, Y_s)$.

\begin{myprop}[label=prop:1+1d-classification]{2-condensations from the vacuum}
    Let $\Cat{C} \in \Obj{\mathbb{T}_{1+1}}$.
    \begin{enumerate}
        \item If there exists a 2-condensation $f \colon \nVecC{1} \lcond \Cat{C} \opcolon g$ in $\mathbb{T}_{1+1}$, then $\Cat{C}$ is finite semisimple.
        \item Suppose that $\Cat{C}$ is finite semisimple.
        Then every pair of 1-morphisms $f \colon \nVecC{1} \lto \Cat{C}$, $g \colon \Cat{C} \lto \nVecC{1}$ is of the form $f \cong G_X$, $g \cong F_Y$ for objects $X,\, Y \in \Obj{\Cat{C}}$, unique up to isomorphisms, and there are isomorphisms of vector spaces
        \begin{align}
            \Hom{\Cat{C}} (X,\, Y) &\xrightarrow{\cong} \Hom{\End_{\mathbb{T}_{1+1}}(\Cat{C})} (G_X \odot F_Y,\, \Id_{\Cat{C}}),
            & u &\lmto \epsilon^u,
            \\
            \Hom{\Cat{C}} (Y,\, X) &\xrightarrow{\cong} \Hom{\End_{\mathbb{T}_{1+1}}(\Cat{C})} (\Id_{\Cat{C}},\, G_X \odot F_Y),
            & v &\lmto \gamma^v,
        \end{align}
        given explicitly in \eqref{eq:1+1d-eps-u} and \eqref{eq:1+1d-gamma-v} below.
        They satisfy
        \begin{align}
            \epsilon^u \circ \gamma^v = \Bigl\{\, \sum_{s \in \Simp(\Cat{C})} \trace (u_s \circ v_s)\, \pi^Z_s \,\Bigr\}_{Z \in \Obj{\Cat{C}}},
        \end{align}
        where $\pi^Z_s \in \End_{\Cat{C}}(Z)$ is the projector onto the $s$-isotypic component of $Z$.
        Consequently,
        \begin{align}
            G_X \colon \nVecC{1} \lcond \Cat{C} \opcolon F_Y
            \quad \text{with} \quad (\epsilon^u,\, \gamma^v)
        \end{align}
        is a 2-condensation if and only if
        \begin{align}
            \label{eq:1+1d-trace-condition}
            \trace (u_s \circ v_s) = 1 \qquad \text{for all } s \in \Simp(\Cat{C}).
        \end{align}
    \end{enumerate}
\end{myprop}

In particular, the condition \eqref{eq:1+1d-trace-condition} forces $X_s \neq 0 \neq Y_s$ for every simple object $s$: both $X$ and $Y$ are \hyperref[def:C-projective]{generators} of $\Cat{C}$.
The case $X = Y$, $u = \Id_X$ is the choice of the Proposition~\ref{prop:fin-ss-separable}.

\begin{proof}
    \begin{description}
        \item[\textbf{(1)}]
        Let $X \coloneqq f(\mathbb{C})$ and $E \coloneqq \End_{\Cat{C}}(X)$.
        Since $f$ is linear, $f(V) \cong V \otimes_{\mathbb{C}} X$ naturally in $V \in \Obj{\nVecC{1}}$.
        For each $Z \in \Obj{\Cat{C}}$, the morphisms $\gamma_Z$ and $\epsilon_Z$ exhibit $Z$ as a retract of $f \odot g(Z) \cong g(Z) \otimes_{\mathbb{C}} X$, which is a finite direct sum of copies of $X$.
        By the \remref{rem:Tannakian-KarCat} for $d=1$, $\Cat{C}$ is therefore equivalent to the category of finitely generated projective right $E$-modules.
        It remains to show that $E$ is finite dimensional and separable.

        Choose a basis $\{\alpha_i\}$ of the finite dimensional vector space $g(X)$ and write the components of $\gamma_X \colon X \lto g(X) \otimes_{\mathbb{C}} X$ and $\epsilon_X \colon g(X) \otimes_{\mathbb{C}} X \lto X$ as $\gamma_i,\, \epsilon_i \in E$.
        Then $\sum_i \epsilon_i \circ \gamma_i = \Id_X$.
        For $\phi \in E$, let $g(\phi)_{ij}$ be the matrix elements of $g(\phi)$.
        Since $f \odot g (\phi) = g(\phi) \otimes \Id_X$, the naturality of $\gamma$ and $\epsilon$ reads
        \begin{align}
            \gamma_i \circ \phi = \sum_j g(\phi)_{ij}\, \gamma_j,
            \qquad
            \phi \circ \epsilon_j = \sum_i g(\phi)_{ij}\, \epsilon_i.
        \end{align}
        Hence $\phi = \phi \circ \sum_j \epsilon_j \gamma_j = \sum_{i,j} g(\phi)_{ij}\, \epsilon_i \gamma_j$, so that $E$ is spanned by the finitely many elements $\epsilon_i \gamma_j$.
        Moreover, the element $p \coloneqq \sum_i \epsilon_i \otimes \gamma_i \in E \otimes E$ satisfies
        \begin{align}
            \phi \cdot p = \sum_{i,j} g(\phi)_{ij}\, \epsilon_i \otimes \gamma_j = p \cdot \phi
        \end{align}
        and is mapped to $\Id_X$ by the multiplication of $E$, i.e. it is a separability idempotent.
        Therefore $E$ is a finite dimensional separable algebra, hence semisimple, and $\Cat{C}$ is finite semisimple.

        \item[\textbf{(2)}]
        A linear functor out of $\nVecC{1}$ is determined by its value $X$ on $\mathbb{C}$, and a linear functor from a finite semisimple category to $\nVecC{1}$ is representable; the representing object is $Y \coloneqq \bigoplus_s g(s)^* \otimes_{\mathbb{C}} s$.
        By the tensor-Hom adjunction \eqref{eq:tensor-hom-adjunction} and the Yoneda lemma,
        \begin{align}
            \Hom{} (G_X \odot F_Y,\, \Id_{\Cat{C}})
            \cong \Hom{} \bigl( \Hom{\Cat{C}}(Y,\, \mhyphen),\, \Hom{\Cat{C}}(X,\, \mhyphen) \bigr)
            \cong \Hom{\Cat{C}} (X,\, Y).
        \end{align}
        Explicitly, $u \in \Hom{\Cat{C}}(X,\, Y)$ corresponds to
        \begin{align}
            \label{eq:1+1d-eps-u}
            \epsilon^u \coloneqq \Bigl\{\, \Hom{\Cat{C}}(Y,\, Z) \otimes_{\mathbb{C}} X \xrightarrow{(\mhyphen \circ u) \otimes \Id_X} \Hom{\Cat{C}}(X,\, Z) \otimes_{\mathbb{C}} X \xrightarrow{\Eval} Z \,\Bigr\}_{Z \in \Obj{\Cat{C}}},
        \end{align}
        where $\Eval$ is the counit of the tensor-Hom adjunction.
        A natural transformation between linear functors on a finite semisimple category is determined by its components on the simple objects, and
        \begin{align}
            \Hom{\Cat{C}} \bigl( s,\, \Hom{\Cat{C}}(Y,\, s) \otimes_{\mathbb{C}} X \bigr) \cong \Hom{\Cat{C}}(Y,\, s) \otimes_{\mathbb{C}} X_s \cong \Hom{\mathbb{C}} (Y_s,\, X_s),
        \end{align}
        so that $\Hom{}(\Id_{\Cat{C}},\, G_X \odot F_Y) \cong \bigoplus_s \Hom{\mathbb{C}}(Y_s,\, X_s) \cong \Hom{\Cat{C}}(Y,\, X)$.
        To write the correspondence explicitly, we choose for each $s \in \Simp(\Cat{C})$ and $Z \in \Obj{\Cat{C}}$ a basis $\{\, z_{s;\, \mu} \,\}_\mu$ of $\Hom{\Cat{C}}(s,\, Z)$ and its composition-dual basis $\{\, z^{s;\, \mu} \,\}_\mu$ of $\Hom{\Cat{C}}(Z,\, s)$, as in the proof of the Proposition~\ref{prop:fin-ss-separable}; we write $y_{s;\, k}$, $y^{s;\, k}$ for $Z = Y$.
        Then $v \in \Hom{\Cat{C}}(Y,\, X)$ corresponds to
        \begin{align}
            \label{eq:1+1d-gamma-v}
            \gamma^v \coloneqq \Bigl\{\, Z \xrightarrow{\sum_{s,\, \mu,\, k} (z_{s;\, \mu} \circ y^{s;\, k}) \otimes_{\mathbb{C}} (v \circ y_{s;\, k} \circ z^{s;\, \mu})} \Hom{\Cat{C}} (Y,\, Z) \otimes_{\mathbb{C}} X \,\Bigr\}_{Z \in \Obj{\Cat{C}}},
        \end{align}
        which is independent of the choices of the bases.
        Finally,
        \begin{align}
            (\epsilon^u \circ \gamma^v)_Z
            = \sum_{s,\, \mu} z_{s;\, \mu} \circ \Bigl( \sum_k y^{s;\, k} \circ u \circ v \circ y_{s;\, k} \Bigr) \circ z^{s;\, \mu}
            = \sum_s \trace (u_s \circ v_s) \sum_\mu z_{s;\, \mu} \circ z^{s;\, \mu},
        \end{align}
        since $\sum_k y^{s;\, k} \circ (u \circ v) \circ y_{s;\, k} \in \End_{\Cat{C}}(s) \cong \mathbb{C}$ is the trace of the action of $u \circ v$ on $Y_s$, and $\sum_\mu z_{s;\, \mu} \circ z^{s;\, \mu} = \pi^Z_s$.
    \end{description}
\end{proof}

From now on we fix $(X,\, Y,\, u,\, v)$ as in the Proposition~\ref{prop:1+1d-classification}-(2) satisfying \eqref{eq:1+1d-trace-condition}.
Applying $F_Y$ to $\epsilon^u_X$ and $\gamma^v_X$, we obtain the condensation algebra:
\begin{align}
    A &= F_Y \odot G_X (\mathbb{C}) = \Hom{\Cat{C}} (Y,\, X) \cong \bigoplus_{s \in \Simp(\Cat{C})} X_s \otimes Y_s^*,
    \label{eq:1+1d-A-general}
    \\
    \mu_A (\varphi \otimes \psi) &= \varphi \circ u \circ \psi,
    \label{eq:1+1d-mu-general}
    \\
    \Delta_A (\psi) &= \sum_{s,\, \mu,\, k} (x_{s;\, \mu} \circ y^{s;\, k}) \otimes (v \circ y_{s;\, k} \circ x^{s;\, \mu} \circ \psi).
    \label{eq:1+1d-Delta-general}
\end{align}
Thus $A$ is the space of morphisms $Y \lto X$, multiplied by inserting $u$ in the middle.
In each simple block $s$ the structure maps are those of the \exref{ex:1+1d-Vec} with $(X_s,\, Y_s,\, u_s,\, v_s)$, and $\mu_A$ vanishes between different blocks.
Hence the local term is
\begin{align}
    B_v = \bigoplus_{s \in \Simp(\Cat{C})} \Id_{X_s} \otimes \kket{v_s} \bbra{u_s} \otimes \Id_{Y_s^*}
    \label{eq:1+1d-Bv-general}
\end{align}
on $\bigoplus_s (X_s \otimes Y_s^*) \otimes (X_s \otimes Y_s^*) \subset A \otimes A$, and zero on the summands of $A \otimes A$ whose two factors belong to different simple objects.
The following statements are then immediate:
\begin{itemize}
    \item On the open chain, a ground state has all the sites in the same block $s$ and all the bonds in the state $\kket{v_s}$; the dangling legs span $\bigoplus_s X_s \otimes Y_s^* = A$.
    \item On the closed chain, the Proposition~\ref{prop:1+1d-closed} reduces the problem to the idempotent $T_A$ of \eqref{eq:1+1d-TA}.
    From \eqref{eq:1+1d-mu-general} and \eqref{eq:1+1d-Delta-general} we find
    \begin{align}
        T_A (\psi) = \sum_{s \in \Simp(\Cat{C})} \trace (u_s \circ \psi_s)\; v \circ \pi^Y_s,
        \label{eq:1+1d-TA-general}
    \end{align}
    where $\pi^Y_s$ is the projector onto the $s$-components of $Y$, so that $v \circ \pi^Y_s \in A$ is the block $v_s$ of $v$.
    In the valence-bond picture this is $\kket{v_s} \bbra{u_s}$ acting on the two legs of one and the same site, i.e. the local term of the closed chain with $N = 1$.
    Hence $\im T_A$ is spanned by the blocks of $v$, and the space of ground states of the closed chain has the basis
    \begin{align}
        \lvert \Omega_s \rangle \coloneqq \Delta_A^{(N)} (v \circ \pi^Y_s) = \sum_{k_1,\, \dots,\, k_N} \bigotimes_{i=1}^{N} \ketbra{v_s (y_{k_{i-1}})}{\eta^{k_i}},
        \qquad k_0 \coloneqq k_N,
        \label{eq:1+1d-Omega}
    \end{align}
    where $\{y_k\}$ is a basis of $Y_s$ and $\{\eta^k\}$ is its dual basis: all the sites are in the block $s$, and all the $N$ bonds are in the state $\kket{v_s}$.
    Its dimension is $\lvert \Simp(\Cat{C}) \rvert$ for every $N$ and for every choice of $(X,\, Y,\, u,\, v)$.
    The dual basis consists of the linear forms
    \begin{align}
        \langle \Omega^s \rvert (a_1 \otimes \dots \otimes a_N)
        &\coloneqq \trace \bigl( u_s \circ (a_1 \cdots a_N)_s \bigr)
        \\
        &= \trace (u_s \circ a_{1,s} \circ u_s \circ a_{2,s} \circ \dots \circ u_s \circ a_{N,s}),
        \label{eq:1+1d-Omega-dual}
    \end{align}
    where $a_{i,s}$ is the block $s$ of $a_i$, and \eqref{eq:1+1d-PN-closed} becomes $P^{\circ}_N = \sum_s \lvert \Omega_s \rangle \langle \Omega^s \rvert$.
\end{itemize}
The space $\im T_A$ can be described without reference to the lattice.
Under the isomorphism $\psi \lmto \gamma^{\psi}$ of the Proposition~\ref{prop:1+1d-classification}, which identifies $A = \Hom{\Cat{C}}(Y,\, X)$ with the space of 2-morphisms $\Id_{\Cat{C}} \Longrightarrow G_X \odot F_Y$, the idempotent \eqref{eq:1+1d-TA-general} is the composition with $\gamma^v \circ \epsilon^u$:
\begin{align}
    \gamma^{T_A (\psi)} = \gamma^v \circ \epsilon^u \circ \gamma^{\psi}.
\end{align}
Therefore $\im T_A$ corresponds to $\{\, \gamma^v \circ c \mid c \in \End (\Id_{\Cat{C}}) \,\}$, and $c \lmto \gamma^v \circ c$ is a linear isomorphism from the space $\End (\Id_{\Cat{C}}) \cong \mathbb{C}^{\Simp(\Cat{C})}$ of 2-endomorphisms of $\Id_{\Cat{C}}$ onto it, with the inverse $\epsilon^u \circ (\mhyphen)$.

\begin{myremark}[label=rem:1+1d-no-operator-state]{Lack of operator-state correspondence}
    The isomorphism $c \lmto \gamma^v \circ c$ is \emph{not} an operator-state correspondence.
    The topological point operators $c = (c_s)_s$ multiply $\lvert \Omega_s \rangle$ by $c_s$, so that the ground states form a free module of rank one over them, and the isomorphism is the action on one generator, $\sum_s \lvert \Omega_s \rangle$.
    A correspondence would need a canonical one, the state of the identity operator: in an oriented theory it is created by a disk and is the unit of the algebra, but here the circle bounds no disk compatible with the framing and $A$ has in general no unit (\remref{rem:1+1d-twisted-centre}).
    What the lattice does single out are the lines $\mathbb{C} \lvert \Omega_s \rangle$, spanned by the MPS of the simple boundaries (\remref{rem:1+1d-boundary-states}).
\end{myremark}

Physically, the model is a direct sum of $\lvert \Simp(\Cat{C}) \rvert$ copies of the trivial phase, one for each vacuum, which is the expected answer for a $(1+1)$-dimensional gapped system without symmetry.
The choice of $(X,\, Y,\, u,\, v)$ only affects the lattice realization: the dimension $\lvert \Simp(\Cat{C}) \rvert$ of the space of ground states of the closed chain is an invariant of $\Cat{C}$ alone, unlike that of the space $A$ of the open chain, which depends on the boundaries $f$ and $g$.

\begin{myprop}[label=prop:1+1d-unit]{Units and counits}
    Let $A$ be the condensation algebra \eqref{eq:1+1d-A-general}.
    \begin{enumerate}
        \item $A$ has a unit if and only if $u \colon X \lto Y$ is an isomorphism.
        In this case the unit is $u^{-1}$, and $\varphi \lmto \varphi \circ u$ is an isomorphism of algebras from $A$ to $\End_{\Cat{C}}(X)$ with the composition as the multiplication.
        Moreover, $u$ is an isomorphism if and only if $\epsilon^u$ is the counit of an adjunction $G_X \dashv F_Y$, i.e. if and only if the 2-condensation is a \hyperref[def:separable-adjunction]{separable adjunction}.
        \item $A$ has a counit if and only if $v \colon Y \lto X$ is an isomorphism.
        In this case the counit is $\psi \lmto \trace (v^{-1} \circ \psi)$, the trace being taken over $\bigoplus_s Y_s$.
    \end{enumerate}
\end{myprop}

\begin{proof}
    \begin{description}
        \item[\textbf{(1)}]
        If $u$ is invertible, $u^{-1} \circ u \circ \psi = \psi = \psi \circ u \circ u^{-1}$.
        Conversely, let $e \in A$ be a unit.
        Then $e_s \circ u_s \circ \psi = \psi$ for all $\psi \in \Hom{\mathbb{C}}(Y_s,\, X_s)$, and since $Y_s \neq 0$ this implies $e_s \circ u_s = \Id_{X_s}$.
        Similarly $\varphi \circ u_s \circ e_s = \varphi$ for all $\varphi$ and $X_s \neq 0$ imply $u_s \circ e_s = \Id_{Y_s}$.

        \hspace{2ex} If $u$ is an isomorphism, the precomposition with $u$ identifies $F_Y$ with $F_X$ and $\epsilon^u$ with the counit $\Eval$ of the tensor-Hom adjunction $G_X \dashv F_X$.
        Conversely, if $\epsilon^u$ is the counit of an adjunction $G_X \dashv F_Y$, the uniqueness of the right adjoint gives an isomorphism $F_Y \cong F_X$ compatible with the counits.
        By the Yoneda lemma it is the precomposition with an isomorphism $X \lto Y$, and by \eqref{eq:1+1d-eps-u} this isomorphism is $u$.
        \item[\textbf{(2)}]
        By \eqref{eq:1+1d-Delta-general}, a linear form $\varepsilon$ on $A$ is a counit if and only if in each block
        \begin{align}
            \sum_k \varepsilon \bigl( \ketbra{x}{\eta^k} \bigr)\, v_s(y_k) = x,
            \qquad
            \sum_k \varepsilon \bigl( \ketbra{v_s(y_k)}{\eta} \bigr)\, \eta^k = \eta
        \end{align}
        for all $x \in X_s$ and $\eta \in Y_s^*$.
        Writing $\varepsilon (\psi) = \trace (c_s \circ \psi)$ with $c_s \colon X_s \lto Y_s$, the two conditions read $v_s \circ c_s = \Id_{X_s}$ and $c_s \circ v_s = \Id_{Y_s}$.
    \end{description}
\end{proof}

Since \eqref{eq:1+1d-trace-condition} is the only constraint on $u$ and $v$, all the four combinations occur.

\begin{myexample}[label=ex:1+1d-unital]{The matrix algebra example}
    Take $X = Y$ and $u = \Id_X$, so that $A = \End_{\Cat{C}}(X)$ is a finite dimensional semisimple algebra.
    The remaining datum is $v \in \End_{\Cat{C}}(X)$ with $\trace(v_s) = 1$ for each $s$.
    The choice $v_s = \frac{1}{\dim X_s} \Id_{X_s}$ gives the counital special Frobenius structure
    \begin{align}
        \Delta_A (E^{s}_{\mu \nu}) = \frac{1}{\dim X_s} \sum_{\kappa} E^{s}_{\mu \kappa} \otimes E^{s}_{\kappa \nu}
    \end{align}
    on the matrix units.
    This is the familiar matrix algebra example, and $\lvert \Omega_s \rangle$ is the valence-bond state built from maximally entangled pairs.
    In the language we will use in a moment in Section~\ref{subsec:1+1d-boundary}, it is the MPS of the simple object $s$ with the bond space $X_s^*$ (\remref{rem:1+1d-boundary-states}); this is the setting in which the relation between the state sums of~\cite{FHK1994lattice} and MPS was explained in~\cite{KTY2017MPS}.
\end{myexample}

\begin{myexample}[label=ex:1+1d-gauge]{The $(1+1)$-dimensional gauge theory}
    Let $G$ be a finite group and let $\Cat{C} \coloneqq \RMod_{\mathbb{C}[G]}(\nVecC{1})$ be the category of its finite dimensional representations, i.e. the $(1+1)$-dimensional $G$ gauge theory of Section~\ref{subsec:gauging-viewpoint}.
    We take $X = Y$ to be the regular representation $\mathbb{C}[G]$, which is the Dirichlet boundary on which the gauge field is fixed to be trivial, $u = \Id_X$, and $v_s = \frac{1}{\dim X_s} \Id_{X_s}$ as in \exref{ex:1+1d-unital}.
    Then $A = \End_{\Cat{C}}(X) \cong \mathbb{C}[G]$, acting on $X$ by the left multiplication, and in the basis of the group elements
    \begin{align}
        \mu_A (g \otimes g') = g g',
        \qquad
        \Delta_A (g) = \frac{1}{\lvert G \rvert} \sum_{k \in G} g k^{-1} \otimes k.
    \end{align}
    Therefore a site carries a group element, which we regard as the holonomy of the gauge field along the corresponding edge, and the local term is
    \begin{align}
        B_v (g \otimes g') = \frac{1}{\lvert G \rvert} \sum_{k \in G} g k^{-1} \otimes k g'.
        \label{eq:1+1d-gauss}
    \end{align}
    This is the average over the gauge transformations at the vertex $v$, i.e. the projector which imposes the Gauss law there.
    The model is the lattice gauge theory in one dimension, with the degrees of freedom on the edges and the constraints on the vertices.

    On the open chain a state is invariant under all the local terms if and only if its coefficients depend only on the total holonomy $g_1 \cdots g_N$.
    Such states form a space isomorphic to $\mathbb{C}[G] = A$, in accordance with the Proposition~\ref{prop:1+1d-ground}.
    On the closed chain the local term at $v_N$ conjugates the total holonomy, so that the ground states are the class functions; indeed
    \begin{align}
        T_A (g) = \frac{1}{\lvert G \rvert} \sum_{k \in G} k g k^{-1}.
    \end{align}
    Their number is that of the irreducible representations of $G$, i.e. $\lvert \Simp(\Cat{C}) \rvert$, and the basis \eqref{eq:1+1d-Omega} consists of the characters of the total holonomy:
    \begin{align}
        \lvert \Omega_s \rangle = \frac{1}{\lvert G \rvert^{N}} \sum_{g_1,\, \dots,\, g_N \in G} \chi_s \bigl( (g_1 \cdots g_N)^{-1} \bigr)\; g_1 \otimes \dots \otimes g_N,
    \end{align}
    where $\chi_s$ is the character of $s$.
    Here $v_s \circ u_s$ is a scalar, so that the space of ground states of the closed chain is the centre of $A$ (\remref{rem:1+1d-twisted-centre}).

    The same 2-condensation, with a semisimple Hopf algebra $H$ in place of $\mathbb{C}[G]$, is the one which we use for the quantum double model in Section~\ref{sec:quantum-double-condensations}; there $\Delta_A$ is the coproduct $\Delta_{\mathrm{sep}}$ built from the integral of $H$, and \eqref{eq:1+1d-gauss} is the one-dimensional version of the vertex term of that model.
\end{myexample}

\begin{myexample}[label=ex:1+1d-nonunital]{The smallest example without unit}
    Take $\Cat{C} = \nVecC{1}$, $X = \mathbb{C}^2$, $Y = \mathbb{C}$, $u = (1 \;\; 0)$ and $v = (1 \;\; 0)^{\mathsf{T}}$.
    Then $A = \mathbb{C}^2$ with the standard basis $e_1,\, e_2$ and
    \begin{align}
        a \cdot b = b_1\, a,
        \qquad
        \Delta_A (a) = a \otimes e_1.
    \end{align}
    Every $e$ with $e_1 = 1$ is a right unit, but there is no left unit since $A \cdot e_2 = 0$; there is no counit either.
    The local term is $B_v (a \otimes b) = b_1\, a \otimes e_1$.
    It projects the right site onto $e_1$ along $e_2$ and does nothing on the left site: the model is a product state on a redundant two-dimensional site.
\end{myexample}

\begin{myremark}[label=rem:1+1d-unitalization]{}
    Different choices of $(X,\, Y,\, u,\, v)$ for the same $\Cat{C}$ give different condensation algebras with the same condensate.
    In particular every condensation algebra in $\nVecC{1}$ shares its condensate with a unital one, for example with $\End_{\Cat{C}}(X)$ of \exref{ex:1+1d-unital}; this is the $d=1$ instance of the unitalization~\cite[Theorems 3.1.7 and 3.3.3]{gaiotto2025condensationshighercategories} mentioned in the \remref{rem:dualizable}.
\end{myremark}

\begin{myremark}[label=rem:1+1d-twisted-centre]{The closed chain and the center algebra}
    The space $\im T_A$ of ground states of the closed chain is in general \emph{not} the centre of the algebra $A$.
    To compare the two, suppose that $u$ and $v$ are isomorphisms.
    By the Proposition~\ref{prop:1+1d-unit}, $A$ is then a Frobenius algebra in the usual sense, with the unit $u^{-1}$ and the counit $\varepsilon (\psi) = \trace (v^{-1} \circ \psi)$.
    Its Nakayama automorphism $\mathcal{N}$, defined by $\varepsilon (a \cdot b) = \varepsilon (\mathcal{N}(b) \cdot a)$, is
    \begin{align}
        \mathcal{N} (b) = (v \circ u) \circ b \circ (u \circ v)^{-1}.
    \end{align}
    Under the isomorphism $\varphi \lmto \varphi \circ u$ from $A$ to $\End_{\Cat{C}}(X)$, it is the conjugation by $w \coloneqq v \circ u$, and \eqref{eq:1+1d-TA-general} shows
    \begin{align}
        \im T_A = \{\, z \in A \mid z \cdot b = \mathcal{N}(b) \cdot z \ \text{ for all } b \in A \,\},
    \end{align}
    since both sides correspond to $w$ times the centre of $\End_{\Cat{C}}(X)$.
    This is the centre twisted by $\mathcal{N}$, which coincides with the actual centre if and only if $v_s \circ u_s$ is a scalar for every $s$, i.e. if and only if the counit $\varepsilon$ is symmetric.
    This is the case in \exref{ex:1+1d-unital}.
    If instead $X = Y$, $u = \Id_X$ and each $v_s$ is a rank-one idempotent, there is no counit for $\dim X_s > 1$, and $\im T_A$ is spanned by the idempotents $v_s$, which are not central.

This should be compared with the oriented state-sum models of~\cite{FHK1994lattice}, where the space of states on a circle is the centre of the algebra.
In an oriented theory the circle bounds a disk, and the unit of the algebra is the state created by the disk.
The circle of the closed chain carries the tangential framing, which does not extend over a disk, and correspondingly the closed chain never uses a unit or a counit: $T_A$ and the Proposition~\ref{prop:1+1d-closed} make sense for every condensation algebra.
\end{myremark}

\subsection{Boundaries and non-unital MPS}
\label{subsec:1+1d-boundary}

So far the two ends of the open chain were the boundaries $f$ and $g$ of the chosen 2-condensation.
Let us now allow a general boundary.
A boundary can be placed in space, where it is an end of the chain, or in time, where it defines a state of the chain, which will turn out to be an MPS.
We discuss the two in turn, and then show that they carry the same data, also without a unit.
Throughout this subsection $(A;\, \mu_A,\, \Delta_A)$ is a condensation algebra in $\nVecC{1}$, i.e. it satisfies \eqref{eq:1+1d-cond-alg}; no unit or counit is assumed.
We abbreviate $\Id_A$ and $\Id_M$ by $1$ when no confusion arises.

\subsubsection{Space boundaries and condensation modules}

A topological boundary condition of $\Cat{C}$ on the left is a 1-morphism $b \colon \nVecC{1} \lto \Cat{C}$ in $\mathbb{T}_{1+1}$.
In the graphical calculus it is a line extended in the second direction.
Performing the unzip of the vertices as before, we obtain
\begin{align}
    \mathfig[]{./tikz/2d/out/chain-bdy-strips.pdf}
\end{align}
so that the leftmost site carries the vector space
\begin{align}
    M \coloneqq g \odot b (\mathbb{C}),
\end{align}
and the local term at the first vertex is
\begin{align}
    \Id_g \odot (\gamma \circ \epsilon) \odot \Id_b
    &= \mathfig[]{./tikz/2d/out/chain-bdy-term.pdf}
    = \mathfig[]{./tikz/2d/out/chain-bdy-term-shrinked.pdf}
    \\
    &= \delta_M \circ \rho_M,
    \label{eq:1+1d-bdy-term}
\end{align}
where
\begin{align}
    \rho_M \coloneqq (\Id_g \odot \epsilon \odot \Id_b)_{\mathbb{C}} \colon M \otimes A \lto M,
    \qquad
    \delta_M \coloneqq (\Id_g \odot \gamma \odot \Id_b)_{\mathbb{C}} \colon M \lto M \otimes A.
\end{align}
The same graphical moves which we used for $A$ in Section~\ref{subsec:condensations} show that $(M;\, \rho_M,\, \delta_M)$ is a condensation module in the following sense.

\begin{mydef}[label=def:1+1d-cond-module]{Condensation module}
    A \emph{right condensation module} over a condensation algebra $A$ in $\nVecC{1}$ is a vector space $M \in \Obj{\nVecC{1}}$ with linear maps $\rho \colon M \otimes A \lto M$ and $\delta \colon M \lto M \otimes A$ such that
    \begin{enumerate}
        \item $\rho \circ (\rho \otimes 1) = \rho \circ (1 \otimes \mu_A)$,
        \item $(\delta \otimes 1) \circ \delta = (1 \otimes \Delta_A) \circ \delta$,
        \item $(\rho \otimes 1) \circ (1 \otimes \Delta_A) = \delta \circ \rho = (1 \otimes \mu_A) \circ (\delta \otimes 1)$,
        \item $\rho \circ \delta = \Id_M$.
    \end{enumerate}
    A \emph{right $A$-module} is a pair $(M;\, \rho)$ satisfying (1), and a \emph{right $A$-comodule} is a pair $(M;\, \delta)$ satisfying (2).
    Morphisms of modules, comodules and condensation modules are linear maps commuting with the structure maps.
    Left condensation modules are defined similarly.
\end{mydef}

This is the 1-categorical case of a condensation bimodule~\cite[Definition 2.3.3.]{gaiotto2025condensationshighercategories} between the trivial condensation monad and $A$: (4) says that $\rho \colon M \otimes A \lcond M \opcolon \delta$ is a \hyperref[def:1-cond]{1-condensation}, and (1)--(3) say that the square formed with $\mu_A \colon A \otimes A \lcond A \opcolon \Delta_A$ commutes for all the choices of the directions.
For example, $A$ itself and more generally $V \otimes A$ with $\rho = 1 \otimes \mu_A$ and $\delta = 1 \otimes \Delta_A$ are condensation modules for each $V \in \Obj{\nVecC{1}}$.
By (3), (4) and the relations \eqref{eq:1+1d-cond-alg} of $A$, the boundary term \eqref{eq:1+1d-bdy-term} is an idempotent which commutes with the local terms $B_v$ of the bulk.

\subsubsection{Time boundaries and MPS}

A boundary can also be placed in time: its line then cuts across all the sites, instead of being an end of the chain.
Such a boundary is a state of the closed chain: a ket if the system lies after it, and a bra, i.e. a linear form on the states, if the system lies before it.
Hence, to describe the boundaries in time, we need to describe states, and in $(1+1)$ dimensions the ground states of gapped Hamiltonians are well described by matrix product states (MPS); see~\cite{Cirac2020MPS} for a review.

An MPS on $N$ sites is a state whose coefficients are traces of products of $N$ matrices, one for each site, acting on an auxiliary vector space, the bond space~\cite{FNW1992finitely,PGVWC2007MPS}.
For a boundary in time, the bond space is the vector space $M$ carried by its line, and the matrices are given by an action, or a coaction, of $A$ on $M$.
For a semisimple algebra with a unit, this is the relation between fixed-point MPS and state-sum models explained in~\cite{KTY2017MPS}; see also~\cite{ShiozakiRyu2017MPS}.

Thus a boundary in time needs less data than a boundary in space: an action of $A$ alone, or a coaction alone, instead of the compatible action and coaction of a condensation module.
In the rest of this subsubsection we construct the states and make this difference precise.
In Section~\ref{subsubsec:1+1d-firm} we will then show that the two kinds of boundaries are nevertheless equivalent, also when $A$ has no unit.

Let $(M;\, \rho)$ be a right $A$-module and write $\rho_a \coloneqq \rho(\mhyphen \otimes a) \in \End_{\mathbb{C}}(M)$ for $a \in A$.
The bra matrix product state with bond space $M$ on $N$ sites is the linear form
\begin{align}
    \langle M \rvert_N \colon A^{\otimes N} &\lto \mathbb{C},
    \\
    a_1 \otimes \dots \otimes a_N &\lmto \trace_M (\rho_{a_N} \circ \dots \circ \rho_{a_1})
    = \mathfig[]{./tikz/2d/out/chain-MPS-bra.pdf}.
    \label{eq:1+1d-bra-MPS}
\end{align}
The associativity of the action, i.e. the condition (1) of the Definition~\ref{def:1+1d-cond-module}, says $\rho_b \circ \rho_a = \rho_{a \cdot b}$, so that the state is a fixed point of the coarse-graining by $\mu_A$:
\begin{align}
    \langle M \rvert_{N} = \langle M \rvert_{N-1} \circ (1^{\otimes (i-1)} \otimes \mu_A \otimes 1^{\otimes (N-i-1)}),
    \qquad \text{hence} \qquad
    \langle M \rvert_N \circ B_v = \langle M \rvert_N
\end{align}
by the specialness.
By the cyclicity of the trace, $\langle M \rvert_N$ is invariant under the cyclic permutation of the sites.
Hence it is also fixed by the closing term \eqref{eq:1+1d-closing-term}: it is a linear form on the closed chain $\mathcal{H}^{\circ}_N$ with $\langle M \rvert_N \circ P^{\circ}_N = \langle M \rvert_N$.
Dually, a right $A$-comodule $(W;\, \delta)$ defines a ket
\begin{align}
    \lvert W \rangle_N \coloneqq (\trace_W \otimes 1^{\otimes N}) (\delta^{(N)})
    = \mathfig[]{./tikz/2d/out/chain-MPS-ket.pdf} \in A^{\otimes N},
    \label{eq:1+1d-ket-MPS}
\end{align}
where $\delta^{(N)} \colon W \lto W \otimes A^{\otimes N}$ is the iterated coaction; it satisfies $B_v \lvert W \rangle_N = \lvert W \rangle_N$ by the coassociativity of $\delta$, i.e. the condition (2) of the Definition~\ref{def:1+1d-cond-module}, and the specialness.
Like the bra, it is invariant under the cyclic permutation of the sites, and it is a ground state of the closed chain.
Thus a bra only needs an action and a ket only needs a coaction, and neither needs the two to be compatible.

In the framed graphical calculus the difference between the two kinds of boundaries is visible.
In \eqref{eq:1+1d-bdy-term} the line $M$ is parallel to the second direction, and it alternately absorbs and emits $A$-lines.
In \eqref{eq:1+1d-bra-MPS} the line $M$ cuts across all the sites, and it only absorbs.
Since every direction of a framed diagram has a different meaning, there is no a priori reason for the two to carry the same data.
The natural question is therefore the following: \emph{when does an $A$-module admit a coaction which makes it into a condensation module?}

If $A$ has a unit $\eta \colon \mathbb{C} \lto A$ and $M$ is a unital module, the answer is always: one sets $\delta \coloneqq (\rho \otimes 1) \circ (1 \otimes \Delta_A) \circ (1 \otimes \eta)$.
Without a unit this formula is not available.
Most naively, one would guess that it suffices to discard the part of $M$ which is never reached by the action, i.e. to require that $\rho$ is surjective.
After all, in $\langle M \rvert_N$ only the image $M \cdot A$ of $\rho$ participates.
This is not quite right.

\begin{myexample}[label=ex:1+1d-not-firm]{A surjective action with no coaction}
    Take $\Cat{C} = \nVecC{1}$, $X = \mathbb{C}$, $Y = \mathbb{C}^2$, $u = (1 \;\; 0)^{\mathsf{T}}$ and $v = (1 \;\; 0)$; this is the mirror image of \exref{ex:1+1d-nonunital}.
    Then $A = \mathbb{C}^2$ with
    \begin{align}
        a \cdot b = a_1\, b,
        \qquad
        \Delta_A (a) = e_1 \otimes a.
    \end{align}
    Let $M \coloneqq \mathbb{C}$ with the action $m \cdot a \coloneqq a_1\, m$.
    This is a right $A$-module and $M \cdot A = M$.
    However, the condition (3) of the Definition~\ref{def:1+1d-cond-module} would require
    \begin{align}
        \delta \circ \rho = (\rho \otimes 1) \circ (1 \otimes \Delta_A) = \Id_{M \otimes A},
    \end{align}
    which is impossible since the left hand side factors through the one-dimensional space $M$ and $M \otimes A$ is two-dimensional.
    Hence $M$ admits no coaction.
\end{myexample}

\subsubsection{Firm modules}
\label{subsubsec:1+1d-firm}

The way out is the notion of a firm module, introduced by Quillen for modules over rings without unit~\cite{Quillen1996nonunital}.
We will show that a module is firm if and only if it admits a coaction which makes it into a condensation module, and that this coaction is unique (Theorem~\ref{thm:1+1d-firm}).
Moreover every module can be replaced by a firm one without changing its MPS (Proposition~\ref{prop:1+1d-MPS-firm}).
Hence the boundaries in time and the boundaries in space carry the same data, also when $A$ has no unit.

For a right $A$-module $(M;\, \rho)$ let
\begin{align}
    M \otimes_A A \coloneqq \Coker \bigl( \rho \otimes 1 - 1 \otimes \mu_A \colon M \otimes A \otimes A \lto M \otimes A \bigr),
\end{align}
and let $\overline{\rho} \colon M \otimes_A A \lto M$ be the linear map induced by $\rho$.

\begin{mydef}[label=def:1+1d-firm]{Firm module}
    A right $A$-module $(M;\, \rho)$ is \emph{firm} if $\overline{\rho} \colon M \otimes_A A \lto M$ is an isomorphism.
\end{mydef}

If $A$ has a unit, a module is firm if and only if it is unital.
In general the surjectivity of $\overline{\rho}$ is the condition $M \cdot A = M$, and the injectivity is an additional condition: in \exref{ex:1+1d-not-firm} we have $M \otimes_A A = M \otimes A \cong \mathbb{C}^2$.
The key point is that for a condensation algebra the quotient $M \otimes_A A$ can be realized as the image of an idempotent, built from the action of $M$ and the comultiplication of $A$ only:
\begin{align}
    f_M \coloneqq (\rho \otimes 1) \circ (1 \otimes \Delta_A)
    = \mathfig[]{./tikz/2d/out/chain-module-term-shrinked.pdf}
    \colon M \otimes A \lto M \otimes A.
    \label{eq:1+1d-fM}
\end{align}

\begin{mylem}[label=lem:1+1d-firm-cover]{The firm cover}
    Let $(M;\, \rho)$ be a right $A$-module and let $f_M$ be as in \eqref{eq:1+1d-fM}.
    \begin{enumerate}
        \item $f_M \circ f_M = f_M$ and $\rho \circ f_M = \rho$.
        \item $f_M \circ (\rho \otimes 1) = f_M \circ (1 \otimes \mu_A)$.
        \item $(1 \otimes \mu_A) \circ (f_M \otimes 1) = f_M \circ (1 \otimes \mu_A)$ and $(f_M \otimes 1) \circ (1 \otimes \Delta_A) = (1 \otimes \Delta_A) \circ f_M$.
    \end{enumerate}
    Let $f_M = e_M \circ p_M$ be the splitting of the idempotent through its image, $p_M \circ e_M = \Id_{\im f_M}$.
    Then
    \begin{enumerate}
        \setcounter{enumi}{3}
        \item $p_M \colon M \otimes A \lto \im f_M$ is a cokernel of $\rho \otimes 1 - 1 \otimes \mu_A$.
        That is, $M \otimes_A A \cong \im f_M$, and under this identification $\overline{\rho} = \rho \circ e_M$.
        \item $\im f_M$ is a right condensation module with $\rho_{\im f_M} \coloneqq p_M \circ (1 \otimes \mu_A) \circ (e_M \otimes 1)$ and $\delta_{\im f_M} \coloneqq (p_M \otimes 1) \circ (1 \otimes \Delta_A) \circ e_M$, and $\overline{\rho} \colon \im f_M \lto M$ is a morphism of modules.
    \end{enumerate}
\end{mylem}

\begin{proof}
    We write $\mu = \mu_A$, $\Delta = \Delta_A$ and $f = f_M$.
    \begin{description}
        \item[\textbf{(1)}]
        By the associativity of the action, the coassociativity and the specialness of $A$,
        \begin{align}
            f \circ f
            &= \bigl( \rho (\rho \otimes 1) \otimes 1 \bigr) \circ (1 \otimes 1 \otimes \Delta) \circ (1 \otimes \Delta)
            \\
            &= (\rho \otimes 1) \circ \bigl( 1 \otimes (\mu \otimes 1)(\Delta \otimes 1) \Delta \bigr)
            = f,
        \end{align}
        and $\rho \circ f = \rho \circ (1 \otimes \mu \Delta) = \rho$.
        \item[\textbf{(2)}]
        By the associativity of the action and the Frobenius law, $f \circ (\rho \otimes 1) = (\rho \otimes 1) \circ \bigl(1 \otimes (\mu \otimes 1)(1 \otimes \Delta) \bigr) = (\rho \otimes 1) \circ (1 \otimes \Delta \mu) = f \circ (1 \otimes \mu)$.
        \item[\textbf{(3)}]
        The first equality is the other half of the Frobenius law, $(1 \otimes \mu)(\Delta \otimes 1) = \Delta \mu$, and the second is the coassociativity.
        \item[\textbf{(4)}]
        By (2), $p_M \circ (\rho \otimes 1) = p_M \circ (1 \otimes \mu)$.
        Suppose that $q \colon M \otimes A \lto Q$ satisfies $q \circ (\rho \otimes 1) = q \circ (1 \otimes \mu)$.
        Then
        \begin{align}
            q = q \circ (1 \otimes \mu) \circ (1 \otimes \Delta) = q \circ (\rho \otimes 1) \circ (1 \otimes \Delta) = q \circ f = (q \circ e_M) \circ p_M,
        \end{align}
        so that $q$ factors through $p_M$, uniquely since $p_M$ is surjective.
        Applying this to $q = \rho$ gives $\overline{\rho} = \rho \circ e_M$.
        \item[\textbf{(5)}]
        The free condensation module $(M \otimes A;\, 1 \otimes \mu,\, 1 \otimes \Delta)$ satisfies the conditions (1)--(4) of the Definition~\ref{def:1+1d-cond-module}, and by (3) the idempotent $f$ is an endomorphism of it.
        The conditions therefore pass to the image of $f$.
        Finally $\overline{\rho} \circ \rho_{\im f} = \rho \circ f \circ (1 \otimes \mu) \circ (e_M \otimes 1) = \rho \circ (\rho \otimes 1) \circ (e_M \otimes 1) = \rho \circ (\overline{\rho} \otimes 1)$.
    \end{description}
\end{proof}

We call $M \otimes_A A \cong \im f_M$ the \emph{firm cover} of $M$.
Note that (4) does not use any exactness property of the tensor product, the cokernel is split.

\begin{mytheo}[label=thm:1+1d-firm]{Firm modules are condensation modules}
    Let $A$ be a condensation algebra in $\nVecC{1}$ and let $(M;\, \rho)$ be a right $A$-module.
    The following are equivalent:
    \begin{enumerate}
        \item $(M;\, \rho)$ is firm.
        \item There exists $\delta \colon M \lto M \otimes A$ such that $(M;\, \rho,\, \delta)$ is a condensation module.
    \end{enumerate}
    In this case the coaction is unique.
    It is the composition
    \begin{align}
        \delta = e_M \circ \overline{\rho}^{-1} \colon M \xrightarrow{\cong} M \otimes_A A \cong \im f_M \hookrightarrow M \otimes A,
        \label{eq:1+1d-canonical-coaction}
    \end{align}
    and it is characterized by $\delta \circ \rho = f_M$.
    Moreover, every morphism of modules between condensation modules is a morphism of comodules.
    Consequently, the forgetful functor from the category of right condensation modules to the category of right $A$-modules is fully faithful, and its image consists of the firm modules.
\end{mytheo}

\begin{proof}
    \begin{description}
        \item[\textbf{(2)$\bm{\Longrightarrow}$(1)}]
        Let $q \colon M \otimes A \lto Q$ satisfy $q \circ (\rho \otimes 1) = q \circ (1 \otimes \mu_A)$.
        By the condition (3) of the Definition~\ref{def:1+1d-cond-module},
        $q = q \circ (1 \otimes \mu_A)(1 \otimes \Delta_A) = q \circ (\rho \otimes 1)(1 \otimes \Delta_A) = (q \circ \delta) \circ \rho$,
        and $\rho$ is surjective by (4).
        Hence $\rho$ is a cokernel of $\rho \otimes 1 - 1 \otimes \mu_A$, i.e. $\overline{\rho}$ is an isomorphism.

        \item[\textbf{(1)$\bm{\Longrightarrow}$(2)}]
        By Lemma~\ref{lem:1+1d-firm-cover}-(5), $\overline{\rho} \colon \im f_M \lto M$ is an isomorphism of modules from a condensation module.
        We transport the coaction along it:
        \begin{align}
            \delta &\coloneqq (\overline{\rho} \otimes 1) \circ \delta_{\im f_M} \circ \overline{\rho}^{-1}
            = (\rho \otimes 1) \circ (f_M \otimes 1) \circ (1 \otimes \Delta_A) \circ e_M \circ \overline{\rho}^{-1}
            \\
            &= f_M \circ e_M \circ \overline{\rho}^{-1}
            = e_M \circ \overline{\rho}^{-1},
        \end{align}
        where we used $\rho \circ f_M = \rho$.
        Since $\rho = \overline{\rho} \circ p_M$, we obtain $\delta \circ \rho = e_M \circ p_M = f_M$.

        \item[\textbf{Uniqueness}]
        Let $\delta'$ be another coaction.
        The condition (3) gives $\delta' \circ \rho = f_M$, so that $\delta' = \delta' \circ \rho \circ \delta' = f_M \circ \delta' = e_M \circ (p_M \circ \delta')$.
        Since $\overline{\rho} \circ (p_M \circ \delta') = \rho \circ f_M \circ \delta' = \rho \circ \delta' = \Id_M$, we conclude $p_M \circ \delta' = \overline{\rho}^{-1}$.

        \item[\textbf{Morphisms}]
        Let $\phi \colon M \lto M'$ be a morphism of modules between condensation modules.
        Then $f_{M'} \circ (\phi \otimes 1) = (\phi \otimes 1) \circ f_M$, and
        \begin{align}
            \delta' \circ \phi
            = \delta' \circ \phi \circ \rho \circ \delta
            = \delta' \circ \rho' \circ (\phi \otimes 1) \circ \delta
            = (\phi \otimes 1) \circ f_M \circ \delta
            = (\phi \otimes 1) \circ \delta,
        \end{align}
        where the last equality is $f_M \circ \delta = \delta \circ \rho \circ \delta = \delta$.
    \end{description}
\end{proof}

Summarizing, we have an isomorphism of categories
\begin{align}
    \label{eq:1+1d-firm-cond}
    \RMod^{\text{cond}}_A (\nVecC{1}) \cong \RMod^{\text{firm}}_A (\nVecC{1})
\end{align}
between the right condensation modules and the firm right modules.
In the unital case this reduces to the statement that a module over a separable algebra is a condensation module in a unique way.

A few remarks are in order about what is known.
The uniqueness of the extension of a module structure to a condensation module structure is~\cite[Lemma 3.3.1.]{gaiotto2025condensationshighercategories}, in arbitrary categorical dimension.
For Frobenius algebras which have a counit but no unit, the isomorphism between the categories of firm modules and of comodules was established in~\cite{BGT2013firm}, in particular when the comultiplication splits the multiplication; a framework without units and counits is developed in~\cite{Wisbauer2016weak}.

It remains to discuss the boundaries in time whose module $M$ is not firm: they do not give new states, since the MPS depends only on the firm cover of $M$.

\begin{myprop}[label=prop:1+1d-MPS-firm]{MPS only see the firm cover}
    Let $(M;\, \rho)$ be a right $A$-module.
    Then $\langle M \rvert_N = \langle M \otimes_A A \rvert_N$ for every $N \ge 1$.
\end{myprop}

\begin{proof}
    For $a \in A$ let $\sigma_a \coloneqq p_M (\mhyphen \otimes a) \colon M \lto \im f_M$.
    Then $\overline{\rho} \circ \sigma_a = \rho_a$ since $\overline{\rho} \circ p_M = \rho$, and $\sigma_a \circ \overline{\rho}$ is the action of $a$ on $\im f_M$ by Lemma~\ref{lem:1+1d-firm-cover}-(2).
    The cyclicity of the trace gives
    $\trace_M (\overline{\rho} \sigma_{a_N} \cdots \overline{\rho} \sigma_{a_1}) = \trace_{\im f_M} (\sigma_{a_N} \overline{\rho} \cdots \sigma_{a_1} \overline{\rho})$.
\end{proof}

Therefore we can replace the bond space of a fixed-point MPS by its firm cover without changing the state, and by Theorem~\ref{thm:1+1d-firm} the firm cover carries a unique coaction.
In \exref{ex:1+1d-not-firm}, the one-dimensional module $M = \mathbb{C}$ and its two-dimensional firm cover $M \otimes A$ both give the product state $\langle M \rvert_N (a_1 \otimes \dots \otimes a_N) = \prod_i (a_i)_1$, but only the latter is a condensation module.
Similarly, the idempotent $f_M \otimes 1^{\otimes (N-1)}$ on $M \otimes A^{\otimes N}$ commutes with the local terms of the bulk by Lemma~\ref{lem:1+1d-firm-cover}-(3), and its image is the leftmost part of the chain with the boundary site $M \otimes_A A$.

\begin{myremark}[label=rem:1+1d-rotation]{Emergent rotational symmetry}
In the framed graphical calculus, a module (a boundary in time) and a condensation module (a boundary in space) are different data.
    Theorem~\ref{thm:1+1d-firm} and Proposition~\ref{prop:1+1d-MPS-firm} say that after passing to the firm cover they are the same.
    We regard \eqref{eq:1+1d-firm-cond} as the manifestation, at the level of boundary conditions, of the emergent Euclidean rotational symmetry discussed in the \remref{rem:htpy-fixed-point}.
    It would be interesting to make this intuition more precise, for example one might conjecture this relates to the existence of a canonical $\mathrm{SO}(2)$-homotopy fixed point structure of $\Cat{C} \in \Obj{\nVecC{2}}$.
\end{myremark}

\begin{myremark}[label=rem:1+1d-cofirm]{Kets and cofirm comodules}
    The axioms \eqref{eq:1+1d-cond-alg} of a condensation algebra and the Definition~\ref{def:1+1d-cond-module} are invariant under reversing the direction of all the 2-morphisms, which exchanges $\mu_A$ with $\Delta_A$ and modules with comodules.
    Therefore everything above dualizes.
    For a right $A$-comodule $(W;\, \delta)$ let $W \square_A A \coloneqq \Ker (\delta \otimes 1 - 1 \otimes \Delta_A)$ be the cotensor product, and call $W$ \emph{cofirm} if the map $W \lto W \square_A A$ induced by $\delta$ is an isomorphism.
    Then a comodule admits an action which makes it into a condensation module if and only if it is cofirm, the action is unique, and
    \begin{align}
        \RMod^{\text{firm}}_A (\nVecC{1}) \cong \RMod^{\text{cond}}_A (\nVecC{1}) \cong \bm{\mathrm{RComod}}^{\text{cofirm}}_A (\nVecC{1}).
    \end{align}
    In this sense, the fixed-point kets are described by cofirm comodules.
\end{myremark}

\subsubsection{Reconstruction of {$\Cat{C}$} without units}

We can now state the form of the Tannakian reconstruction of the \remref{rem:Tannakian-KarCat} which applies to an arbitrary 2-condensation from the vacuum.

\begin{mytheo}[label=thm:1+1d-reconstruction]{Reconstruction from a condensation algebra}
    Let $f \colon \nVecC{1} \lcond \Cat{C} \opcolon g$ be a 2-condensation in $\mathbb{T}_{1+1}$ and let $A = g \odot f(\mathbb{C})$ be its condensation algebra.
    Then the functor
    \begin{align}
        \Cat{C} \lto \RMod^{\text{firm}}_A (\nVecC{1}),
        \qquad
        Z \lmto \bigl( g(Z);\, g(\epsilon_Z) \bigr)
    \end{align}
    is an equivalence of linear categories.
\end{mytheo}

\begin{proof}
    Let $X \coloneqq f(\mathbb{C})$.
    Since $f$ and $g$ are linear, $f(V) \cong V \otimes_{\mathbb{C}} X$ and $g(V \otimes_{\mathbb{C}} Z) \cong V \otimes g(Z)$ naturally in $V \in \Obj{\nVecC{1}}$ and $Z \in \Obj{\Cat{C}}$.
    In particular $g \odot f (V) \cong V \otimes A$ and $g \odot f \odot g (Z) \cong g(Z) \otimes A$, and under these identifications we put
    \begin{align}
        \rho_Z \coloneqq g(\epsilon_Z) \colon g(Z) \otimes A \lto g(Z),
        \qquad
        \delta_Z \coloneqq g(\gamma_Z) \colon g(Z) \lto g(Z) \otimes A,
    \end{align}
    and $\Phi(Z) \coloneqq \bigl( g(Z);\, \rho_Z,\, \delta_Z \bigr)$.
    \begin{description}
        \item[\textbf{$\bm{\Phi}$ is well defined}]
        $\Phi(Z)$ is the boundary module $g \odot b(\mathbb{C})$ of \eqref{eq:1+1d-bdy-term} for the left boundary $b \coloneqq (\mhyphen) \otimes_{\mathbb{C}} Z$, so it is a condensation module, hence firm by Theorem~\ref{thm:1+1d-firm}.
        For $\varphi \in \Hom{\Cat{C}}(Z,\, Z')$, the naturality of $\epsilon$ says that $g(\varphi)$ is a morphism of modules.

        \item[\textbf{$\bm{\Phi}$ is fully faithful}]
        By the naturality of $\epsilon$ and $\epsilon_Z \circ \gamma_Z = \Id_Z$,
        \begin{align}
            \varphi = \varphi \circ \epsilon_Z \circ \gamma_Z = \epsilon_{Z'} \circ f \bigl( g(\varphi) \bigr) \circ \gamma_Z,
        \end{align}
        so that $\varphi$ is determined by $g(\varphi)$.
        Conversely, let $\psi \colon g(Z) \lto g(Z')$ be a morphism of modules and put $\varphi \coloneqq \epsilon_{Z'} \circ f(\psi) \circ \gamma_Z$.
        Since $g \odot f (\psi) = \psi \otimes \Id_A$,
        \begin{align}
            g(\varphi) = \rho_{Z'} \circ (\psi \otimes \Id_A) \circ \delta_Z = \psi \circ \rho_Z \circ \delta_Z = \psi.
        \end{align}

        \item[\textbf{$\bm{\Phi}$ is essentially surjective}]
        Let $(M;\, \rho)$ be a firm module and let $\delta$ be its coaction (Theorem~\ref{thm:1+1d-firm}).
        Since $\epsilon_{f(V)} = \Id_V \otimes \epsilon_X$, the module $\Phi \bigl( f(M) \bigr)$ is the free module $(M \otimes A;\, \Id_M \otimes \mu_A)$.
        By the condition (3) of the Definition~\ref{def:1+1d-cond-module}, both $\rho \colon M \otimes A \lto M$ and $\delta \colon M \lto M \otimes A$ are morphisms of modules, so that $\delta \circ \rho$ is an idempotent endomorphism of $\Phi \bigl( f(M) \bigr)$ which splits through $M$.
        By the full faithfulness, $\delta \circ \rho = \Phi(e)$ for an idempotent $e \in \End_{\Cat{C}} \bigl( f(M) \bigr)$.
        Since $\Cat{C}$ is Karoubi complete, $e$ splits through some $Z \in \Obj{\Cat{C}}$, and then $\Phi(Z)$ is another splitting of $\delta \circ \rho$.
        Two splittings of the same idempotent are isomorphic, hence $\Phi(Z) \cong M$.
    \end{description}
\end{proof}

In the parametrization of the Proposition~\ref{prop:1+1d-classification}, the equivalence sends $Z$ to $\Hom{\Cat{C}}(Y,\, Z) \cong \bigoplus_s Z_s \otimes Y_s^*$ with the action $\zeta \cdot \varphi = \zeta \circ u \circ \varphi$.
When $u = \Id_X$ this is the equivalence $\Cat{C} \simeq \RMod_{\End_{\Cat{C}}(X)}^{\mathrm{fg},\mathrm{proj}}(\VEC{\mathbb{C}})$ of the \remref{rem:Tannakian-KarCat}.
In general $A$ is not unital, the regular module $A_A$ still corresponds to the object $X = f(\mathbb{C})$, and firmness replaces unitality.

\begin{myremark}[label=rem:1+1d-multipliers]{The left and right multiplier algebras}
    Although $A$ need not have a unit, there are two closely related unital algebras: the \emph{left multiplier algebra} $L(A)$ of the endomorphisms of the right module $A_A$, and the \emph{right multiplier algebra} $R(A)$ of the opposite endomorphisms of the left module ${}_A A$.
    By definition, $A$ itself is a (unital) $L(A)$-$R(A)$ bimodule.
    For $A = \Hom{\Cat{C}}(Y,\, X)$ they are
    \begin{align}
        L(A) \cong \End_{\Cat{C}}(X),
        \qquad
        R(A) \cong \End_{\Cat{C}}(Y),
        \label{eq:1+1d-multipliers}
    \end{align}
    acting by the composition $\varphi \lmto x \circ \varphi \circ y$.
    The first isomorphism is Theorem~\ref{thm:1+1d-reconstruction} applied to the object $X$, which corresponds to $A_A$, and the second is its mirror image.
    Since $X$ and $Y$ are generators, $A$ is an invertible $L(A)$-$R(A)$-bimodule, whose inverse is $A^{-1} \coloneqq \Hom{\Cat{C}}(X,\, Y)$.
    Thus a 2-condensation from the vacuum consists of two unital algebras, an invertible bimodule $A$ between them, and elements $u \in A^{-1}$ and $v \in A$ subject to \eqref{eq:1+1d-trace-condition}; it is $u$ that turns the bimodule $A$ into an algebra.

    The three algebras are Morita equivalent, if we use firm modules for $A$, and $L(A)$ is the unital algebra $\End_{\Cat{C}}(X)$ in the \remref{rem:1+1d-unitalization}.
    This is a case of~\cite[Theorem~3.1.7 and Remark~3.2.1]{gaiotto2025condensationshighercategories}, where the algebra of the endomorphisms of $A$ as a one-sided module is called the multiplier algebra of $A$.
    Indeed, $\varphi \lmto \varphi \circ u$ and $\varphi \lmto u \circ \varphi$ are homomorphisms of algebras from $A$ to $L(A)$ and to $R(A)$, and the functors
    \begin{align}
        \RMod_{L(A)} (\nVecC{1}) \xrightarrow{(\mhyphen) \otimes_{L(A)} A} \RMod^{\text{firm}}_A (\nVecC{1}) \xleftarrow{\text{restriction}} \RMod_{R(A)} (\nVecC{1})
    \end{align}
    are equivalences: they send $\Hom{\Cat{C}}(X,\, Z)$ and $\Hom{\Cat{C}}(Y,\, Z)$, respectively, to the firm module $\Hom{\Cat{C}}(Y,\, Z)$.
    In each simple block, $A$ consists of the rectangular matrices $\Hom{\mathbb{C}}(Y_s,\, X_s)$ between the two matrix algebras $\End_{\mathbb{C}}(X_s)$ and $\End_{\mathbb{C}}(Y_s)$, whose sizes are in general different.
    When $u$ is invertible, i.e. when $A$ is unital, the two homomorphisms are isomorphisms and the three algebras coincide.
\end{myremark}

\begin{myremark}[label=rem:1+1d-boundary-states]{MPS on the closed chain}
    With this parametrization we can evaluate the matrix product states \eqref{eq:1+1d-bra-MPS}.
    For the firm module $\Hom{\Cat{C}}(Y,\, Z)$, the map $\rho_{a_N} \circ \dots \circ \rho_{a_1}$ is the precomposition with $u \circ a_1 \circ u \circ a_2 \circ \dots \circ u \circ a_N \in \End_{\Cat{C}}(Y)$.
    Taking the trace on $\bigoplus_s Z_s \otimes Y_s^*$, we find
    \begin{align}
        \langle \Hom{\Cat{C}}(Y,\, Z) \rvert_N = \sum_{s \in \Simp(\Cat{C})} \dim (Z_s)\, \langle \Omega^s \rvert
    \end{align}
    in terms of the linear forms \eqref{eq:1+1d-Omega-dual} on the closed chain.
    By the Proposition~\ref{prop:1+1d-MPS-firm} and Theorem~\ref{thm:1+1d-reconstruction}, the matrix product state of an arbitrary right $A$-module $M$ is of this form, where $Z$ is the object of $\Cat{C}$ which corresponds to the firm cover of $M$.
    Dually, the coaction of this module is $\zeta \lmto \gamma^v_Z \circ \zeta$, and its ket \eqref{eq:1+1d-ket-MPS} is $\sum_s \dim (Z_s)\, \lvert \Omega_s \rangle$; for $Z = s$ the trace of the iterated coaction is \eqref{eq:1+1d-Omega}.
    Thus a boundary placed in the time direction gives a state of the closed chain which only remembers the class of $Z$ in the Grothendieck group $K_0 (\Cat{C})$, and the bases $\lvert \Omega_s \rangle$ and $\langle \Omega^s \rvert$ consist of the matrix product states of the simple objects, with the bond spaces $Y_s^*$.
    In this sense the space of ground states of the closed chain is $K_0 (\Cat{C}) \otimes_{\mathbb{Z}} \mathbb{C}$, spanned by the states of the boundaries, rather than the space of the point operators of $\Cat{C}$.
\end{myremark}

\begin{myremark}[label=rem:1+1d-essentially-injective]{Essentially injective MPS}
    Let us look at the matrices of the MPS of a simple object $s$.
    On the bond space $\Hom{\Cat{C}}(Y,\, s) \cong Y_s^*$, the matrix $\rho_a$ is the transpose of $u_s \circ a_s \in \End_{\mathbb{C}}(Y_s)$, whose image is contained in $\im u_s$.
    If we choose a complement $Y_s = \im u_s \oplus W$, the matrices are therefore of the form
    \begin{align}
        \rho_a =
        \begin{pmatrix}
            \tilde{\rho}_a & 0 \\
            \sigma_a & 0
        \end{pmatrix}
        \qquad \text{on } Y_s^* \cong (\im u_s)^* \oplus W^*,
        \label{eq:1+1d-essentially-injective}
    \end{align}
    and $\tilde{\rho}_a$ takes all the values in $\End_{\mathbb{C}}((\im u_s)^*)$ as $a$ runs over $A$.
    Hence the MPS is injective in the usual sense if and only if $u_s$ is surjective, and in general it is \emph{essentially injective} in the sense of~\cite{OhyamaRyu2023higher}, with the \emph{essential rank} $\operatorname{rk} u_s$; see also~\cite{SQSHPB2026classifying}.

    The block $\sigma_a$ does not contribute to the MPS, but it is needed for a boundary in space: without it we are left with the module $(\im u_s)^*$, which is not firm unless $u_s$ is surjective, and whose firm cover is $\Hom{\Cat{C}}(Y,\, s)$ (cf.\ \exref{ex:1+1d-not-firm}).
\end{myremark}

\begin{myremark}[label=rem:1+1d-families]{Families of invertible phases}
    For a single system, a condensation algebra can always be replaced by one with a unit (\remref{rem:1+1d-multipliers}).
    For families of MPS, however, algebras without units are unavoidable.

    Consider a family of invertible systems with parameters $\theta \in \Theta$, so that $\Cat{C} \simeq \nVecC{1}$ for each $\theta$.
    Such families are expected to be classified by $H^3(\Theta;\, \mathbb{Z})$, since the invertible objects and morphisms of $\mathbb{T}_{1+1}$ form the space $K(\mathbb{Z},\, 3)$, if we give $\mathbb{C}^{\times}$ its usual topology instead of the discrete one (\remref{rem:iso-vs-phase}).
    
    Let us realize them by fixed-point MPS.
    We fix inner products on $X_{\theta}$ and $Y_{\theta}$ and take $u_{\theta} = v_{\theta}^{\dagger}$, so that the local terms are orthogonal projectors.
    In the MPS every bond is in the state $\kket{v_{\theta}}$, and the bond dimension is the rank of $v_{\theta}$ (\exref{ex:1+1d-Vec}).
    If the algebra $A_{\theta}$ has a unit for every $\theta$, then $u_{\theta}$ and hence $v_{\theta}$ are invertible (Proposition~\ref{prop:1+1d-unit}).
    The bond dimension is then locally constant, and the class in $H^3(\Theta;\, \mathbb{Z})$ is torsion~\cite{OhyamaRyu2023higher}.
    For the other classes the bond dimension has to jump somewhere on $\Theta$, and there $A_{\theta}$ cannot have a unit, if it depends continuously on $\theta$.
    The essentially injective matrices were introduced in~\cite{OhyamaRyu2023higher} for this purpose, and as we saw in the \remref{rem:1+1d-essentially-injective}, the MPS of condensation algebras are of this form.
    
    As an example, let us describe in our language the family of spin chains over $S^3$ introduced in~\cite{WQBMPSVH2023flow}, whose ground states were written as MPS in~\cite{QSWSPBH2025charting,OhyamaRyu2025connection}.
    We glue $S^3$ from two balls $\lvert \vec{r} \rvert \le 1$ in $\mathbb{R}^3$, and let $v_{\vec{r}} \in \End_{\mathbb{C}}(\mathbb{C}^2)$ be proportional to $1 + \vec{r} \cdot \vec{\sigma}$, with $\trace(v_{\vec{r}}^{\dagger} v_{\vec{r}}) = 1$.
    On the first ball we take $X_1 = Y_1 = \mathbb{C}^2$ and $v_1 = v_{\vec{r}}$.
    The algebra $A_1 = \End_{\mathbb{C}}(\mathbb{C}^2)$, with the product $a \cdot b = a \circ u_1 \circ b$, has a unit for $\lvert \vec{r} \rvert < 1$, where the bond dimension is two, but not for $\lvert \vec{r} \rvert = 1$, where it is one.
    On the second ball we take $X_2 = \End_{\mathbb{C}}(\mathbb{C}^2)$, $Y_2 = \mathbb{C}$ and $v_2(1) = v_{\vec{r}}$, so that the bond dimension is one everywhere.
    On the common boundary $S^2$ the algebras $A_1$ and $A_2$ are different, but their MPS are the same.

    The two halves are glued along $S^2$ by invertible bimodules between $A_1$ and $A_2$.
    These are of the form $\Hom{\mathbb{C}}(Y_2,\, X_1) \otimes L$ with a line $L$, and the equality of the MPS determines $L$: it is the line of the linear maps between the two bond spaces that intertwine the matrices of the two MPS, after the block $\sigma_a$ of \eqref{eq:1+1d-essentially-injective} is removed.
    The bond space of the first MPS is then $(\im v_{\vec{r}})^*$, and that of the second is $\mathbb{C}$, so that $L = \im v_{\vec{r}} \subset \mathbb{C}^2$.
    Thus $L$ forms a line subbundle of the trivial bundle of rank two over $S^2$, which can be nontrivial; here its Chern number is $\pm 1$, and this gives a generator of $H^3(S^3;\, \mathbb{Z})$.
    If the two algebras had units on $S^2$, both bond spaces would be a constant $\mathbb{C}^n$, and the Chern number would be zero.
\end{myremark}

\subsubsection{The interval with two boundaries}

Finally, let us put boundaries on both ends.
A left condensation module $(M';\, \rho_{M'},\, \delta_{M'})$ consists of $\rho_{M'} \colon A \otimes M' \lto M'$ and $\delta_{M'} \colon M' \lto A \otimes M'$ satisfying the mirror images of the conditions of the Definition~\ref{def:1+1d-cond-module}:
\begin{align}
    \begin{aligned}
        \rho_{M'} \circ (1 \otimes \rho_{M'}) &= \rho_{M'} \circ (\mu_A \otimes 1),
        \\
        (\Delta_A \otimes 1) \circ \delta_{M'} &= (1 \otimes \delta_{M'}) \circ \delta_{M'},
        \\
        (\mu_A \otimes 1) \circ (1 \otimes \delta_{M'}) &= \delta_{M'} \circ \rho_{M'} = (1 \otimes \rho_{M'}) \circ (\Delta_A \otimes 1),
        \\
        \rho_{M'} \circ \delta_{M'} &= \Id_{M'}.
    \end{aligned}
    \label{eq:1+1d-left-cond-module}
\end{align}
For a right boundary $b' \colon \Cat{C} \lto \nVecC{1}$, the space $M' \coloneqq b' \odot f(\mathbb{C})$ with $\rho_{M'} \coloneqq (\Id_{b'} \odot \epsilon \odot \Id_f)_{\mathbb{C}}$ and $\delta_{M'} \coloneqq (\Id_{b'} \odot \gamma \odot \Id_f)_{\mathbb{C}}$ is an example, for the same reason as in \eqref{eq:1+1d-bdy-term}.

\begin{myprop}[label=prop:1+1d-interval]{The interval with two boundaries}
    Let $(M;\, \rho_M,\, \delta_M)$ be a right and $(M';\, \rho_{M'},\, \delta_{M'})$ a left condensation module over $A$.
    \begin{enumerate}
        \item The two linear maps $M \otimes M' \lto M \otimes M'$
        \begin{align}
            (\rho_M \otimes 1) \circ (1 \otimes \delta_{M'})
            \quad \text{and} \quad
            (1 \otimes \rho_{M'}) \circ (\delta_M \otimes 1)
        \end{align}
        coincide, and their common value $P_{M,\, M'}$ is an idempotent.
        \item The surjection $M \otimes M' \lto \im P_{M,\, M'}$ is a coequalizer of $\rho_M \otimes 1$ and $1 \otimes \rho_{M'} \colon M \otimes A \otimes M' \lto M \otimes M'$, and the inclusion $\im P_{M,\, M'} \hookrightarrow M \otimes M'$ is an equalizer of $\delta_M \otimes 1$ and $1 \otimes \delta_{M'} \colon M \otimes M' \lto M \otimes A \otimes M'$.
        In particular,
        \begin{align}
            M \otimes_A M' \cong \im P_{M,\, M'} \cong M \square_A M'.
        \end{align}
        \item If $M = g \odot b(\mathbb{C})$ and $M' = b' \odot f(\mathbb{C})$ for boundaries $b \colon \nVecC{1} \lto \Cat{C}$ and $b' \colon \Cat{C} \lto \nVecC{1}$, then
        \begin{align}
            P_{M,\, M'} = \bigl( \Id_{b'} \odot (\gamma \circ \epsilon) \odot \Id_b \bigr)_{\mathbb{C}}
            = \mathfig[]{./tikz/2d/out/chain-interval-term.pdf},
            \label{eq:1+1d-interval-term}
        \end{align}
        and $M \otimes_A M' \cong b' \odot b(\mathbb{C})$.
        \item Let $N \ge 1$ and consider the chain $M \otimes A^{\otimes N} \otimes M'$ with the local terms $\delta_M \circ \rho_M$ on $M \otimes A$, $B_v = \Delta_A \circ \mu_A$ on each pair of adjacent factors $A \otimes A$, and $\delta_{M'} \circ \rho_{M'}$ on $A \otimes M'$.
        These local terms are commuting idempotents, and their product is
        \begin{align}
            (\delta_M^{(N)} \otimes 1) \circ P_{M,\, M'} \circ (\rho_M^{(N)} \otimes 1),
            \label{eq:1+1d-interval-N}
        \end{align}
        where $\rho_M^{(N)} \colon M \otimes A^{\otimes N} \lto M$ and $\delta_M^{(N)} \colon M \lto M \otimes A^{\otimes N}$ are the iterated action and coaction.
        In particular the common image of the local terms is isomorphic to $M \otimes_A M'$ for every $N$.
    \end{enumerate}
\end{myprop}

\begin{proof}
    We write $\rho = \rho_M$, $\delta = \delta_M$, $\rho' = \rho_{M'}$, $\delta' = \delta_{M'}$, $\mu = \mu_A$, $\Delta = \Delta_A$, and $P_1$, $P_2$ for the two maps in (1).
    \begin{description}
        \item[\textbf{(1)}]
        By \eqref{eq:1+1d-left-cond-module}, the interchanging law and the condition (3) of the Definition~\ref{def:1+1d-cond-module},
        \begin{align}
            P_1
            = (\rho \otimes 1) \circ \bigl( 1 \otimes \delta' \rho' \delta' \bigr)
            &= (\rho \otimes 1) \circ \bigl( 1 \otimes (1 \otimes \rho')(\Delta \otimes 1) \delta' \bigr)
            \\
            &= (1 \otimes \rho') \circ \bigl( (\rho \otimes 1)(1 \otimes \Delta) \otimes 1 \bigr) \circ (1 \otimes \delta')
            = P_2 \circ P_1.
        \end{align}
        On the other hand, by the condition (3), the associativity of $\rho'$, and $\rho' \delta' = \Id_{M'}$,
        \begin{align}
            P_2 \circ P_1
            &= (1 \otimes \rho') \circ \bigl( (1 \otimes \mu)(\delta \otimes 1) \otimes 1 \bigr) \circ (1 \otimes \delta')
            \\
            &= (1 \otimes \rho') \circ (\delta \otimes 1) \circ (1 \otimes \rho' \delta')
            = P_2.
        \end{align}
        Hence $P_1 = P_2 \eqqcolon P$, and $P \circ P = P_2 \circ P_1 = P$.

        \item[\textbf{(2)}]
        The same manipulation as in the second equation gives $P \circ (\rho \otimes 1) = P \circ (1 \otimes \rho')$.
        If $q \colon M \otimes M' \lto Q$ satisfies $q \circ (\rho \otimes 1) = q \circ (1 \otimes \rho')$, then
        $q \circ P = q \circ (1 \otimes \rho') \circ (\delta \otimes 1) = q \circ (\rho \delta \otimes 1) = q$,
        so that $q$ factors uniquely through $M \otimes M' \lto \im P$.
        Dually, $(\delta \otimes 1) \circ P = (1 \otimes \mu \otimes 1) \circ (1 \otimes 1 \otimes \delta') \circ (\delta \otimes 1) = (1 \otimes \delta') \circ P$, and if $x \colon Q \lto M \otimes M'$ satisfies $(\delta \otimes 1) \circ x = (1 \otimes \delta') \circ x$, then $P \circ x = (\rho \otimes 1) \circ (\delta \otimes 1) \circ x = x$.

        \item[\textbf{(3)}]
        The map $(\rho \otimes 1) \circ (1 \otimes \delta')$ first creates a bubble of the vacuum between $b'$ and the existing strip $g \odot f$ by $\gamma$, and then closes the existing strip by $\epsilon$.
        Since the two 2-morphisms act on disjoint parts of the diagram, the interchanging law moves $\epsilon$ below $\gamma$, which gives \eqref{eq:1+1d-interval-term}.
        The idempotent \eqref{eq:1+1d-interval-term} splits through $b' \odot b(\mathbb{C})$ by $(\Id_{b'} \odot \epsilon \odot \Id_b)_{\mathbb{C}}$ and $(\Id_{b'} \odot \gamma \odot \Id_b)_{\mathbb{C}}$, because $\epsilon \circ \gamma = \Id_{\Id_{\Cat{C}}}$.

        \item[\textbf{(4)}]
        Each local term is an idempotent by the specialness and by the condition (4) of the Definition~\ref{def:1+1d-cond-module} and its mirror image.
        Two local terms which do not share a factor commute trivially.
        Two adjacent local terms in the bulk, or at one end, commute by the same graphical argument as in \eqref{eq:1+1d-commute}.
        For $N = 1$, the two boundary terms share the factor $A$, and we compute
        \begin{align}
            (\delta \rho \otimes 1) \circ (1 \otimes \delta' \rho') = (\delta \otimes 1) \circ P \circ (1 \otimes \rho') = (\delta \otimes 1) \circ P \circ (\rho \otimes 1),
            \\
            (1 \otimes \delta' \rho') \circ (\delta \rho \otimes 1) = (1 \otimes \delta') \circ P \circ (\rho \otimes 1) = (\delta \otimes 1) \circ P \circ (\rho \otimes 1),
        \end{align}
        by (1) and (2); this is \eqref{eq:1+1d-interval-N} for $N = 1$.
        For general $N$, the coassociativity of $\delta$ gives $\delta^{(k)} = (1 \otimes \Delta_A^{(k)}) \circ \delta$, and the condition (3) together with the iterated Frobenius law of the proof of the Proposition~\ref{prop:1+1d-ground} gives $(1 \otimes \mu)(\delta^{(k)} \otimes 1) = \delta^{(k)} \circ \rho$.
        By induction on $k$ as in that proof, the product of the local terms on $M \otimes A^{\otimes N}$ is $\delta^{(N)} \circ \rho^{(N)}$.
        Finally, $\rho^{(N)} = \rho \circ (\rho^{(N-1)} \otimes 1)$, the interchanging law and (2) give $(\rho^{(N)} \otimes 1) \circ (1 \otimes \delta' \rho') = P \circ (\rho^{(N)} \otimes 1)$, which yields \eqref{eq:1+1d-interval-N}.
        Since $\rho^{(N)} \circ \delta^{(N)} = \Id_M$, the map $\rho^{(N)} \otimes 1$ is surjective and $\delta^{(N)} \otimes 1$ is injective, so the image of \eqref{eq:1+1d-interval-N} is isomorphic to $\im P \cong M \otimes_A M'$.
    \end{description}
\end{proof}

For instance, taking $b = (\mhyphen) \otimes_{\mathbb{C}} Z$ and $b' = \Hom{\Cat{C}}(W,\, \mhyphen)$ in the parametrization of the Proposition~\ref{prop:1+1d-classification}, we obtain
\begin{align}
    \Hom{\Cat{C}}(Y,\, Z) \otimes_A \Hom{\Cat{C}}(W,\, X) \cong \Hom{\Cat{C}}(W,\, Z)
\end{align}
for $Z,\, W \in \Obj{\Cat{C}}$.
Physically, the space of states of $\Cat{C}$ on an interval with the boundary conditions $b$ and $b'$ is $b' \odot b(\mathbb{C})$, and by (4) the lattice model computes it for any number of sites in between.
This generalizes the Proposition~\ref{prop:1+1d-ground}, which is essentially the case $b = f$ and $b' = g$.

\section{Commuting Projector Models in {$(2+1)$}d}
\label{sec:2+1d}

Let us now turn to $d=2$.
The idea is the same as in Section~\ref{sec:1+1d}: we cut the system $\Cat{C}$ by punching holes of the vacuum in it, we shrink what is left, and we glue the pieces back by the local terms of the Hamiltonian.
The new feature is that cutting once is not enough.
For $d=1$ the pieces which are left are intervals, and they shrink to vector spaces.
For $d=2$ we punch holes in a plane, so that what is left is a network of strips, and each strip shrinks to a $(1+1)$-dimensional system.
To arrive at vector spaces we have to cut these strips once more, thus repeating the construction of Section~\ref{sec:1+1d}.

Accordingly, the input is a system $\Cat{C} \in \Obj{\mathbb{T}_{2+1}}$ in $(2+1)$ dimensions together with two condensations, one for each step.
The first one is a \hyperref[def:3-cond]{3-condensation} from the vacuum onto $\Cat{C}$:
\begin{align}
    f \colon \nVecC{2} \lcond \Cat{C} \opcolon g.
\end{align}
As for $d=1$, it contains two walls $f$ and $g$ between the vacuum and $\Cat{C}$, and two junctions $\gamma$ and $\epsilon$, which open and close a strip of the vacuum.
Since the space is now a plane, a strip which is opened and then closed along the second direction is a hole in the space.
The remaining data are $i$, which creates such a hole at some time, and $r$, which removes it.
They satisfy a single equation, $r \circ i = \Id_{\Id_{\Id_{\Cat{C}}}}$, which says that a hole which is created and then removed does nothing.
The second condensation is a \hyperref[def:2-cond]{2-condensation} from the $(1+1)$-dimensional vacuum onto the strip $g \square f$ of $\Cat{C}$, which is what the first step leaves:
\begin{align}
    G \colon \Id_{\nVecC{2}} \lcond g \square f \opcolon F.
\end{align}
It is the same kind of data we studied in Section~\ref{sec:1+1d}, with the strip in the role of the system.

With these data, the lattice model is obtained by the moves of Section~\ref{sec:1+1d}, the first two of which are now performed twice.
In the diagrams the first two directions are the space, and the third one, which runs upwards, is the time.
The colors are the same as before: the $\Cat{C}$-colored regions are gray, the vacuum has no color, the wall $f$ is red and the wall $g$ is blue.
\begin{description}
    \item[Cut.]
    We fill the spacetime $\mathbb{R}^3$ with $\Cat{C}$, and we choose a triangulation of the plane $\mathbb{R}^2 \times \{0\}$, which is the space at time zero.
    We punch a hole of the vacuum at each vertex of the triangulation, and we stretch the holes along the time direction until they become cylinders:
    \begin{align}
        \mathfig[width=.27\linewidth]{./tikz/3d/out/triangulated-plane.pdf}
        =
        \mathfig[width=.27\linewidth]{./tikz/3d/out/unzip3-plane.pdf}
        \leadsto
        \mathfig[width=.27\linewidth]{./tikz/3d/out/infty-plane-colored.pdf}
    \end{align}
    \item[Shrink.]
    Between two neighbouring holes there is a strip of $\Cat{C}$, with the wall $f$ on one side and the wall $g$ on the other.
    From far away it looks like a $(1+1)$-dimensional system, which we call $\Cat{A}$.
    Around a single hole, the picture is
    \begin{align}
        \mathfig[width=.33\linewidth]{./tikz/3d/out/thick-hexagon.pdf}
        \simeq
        \mathfig[width=.30\linewidth]{./tikz/3d/out/shrinked-hexagon.pdf}
    \end{align}
    What is left is a honeycomb lattice: the holes are its plaquettes, the strips are its edges, and three strips meet at each of its vertices, i.e. in each triangle of the triangulation.
    \item[Cut and shrink again.]
    Since $\Cat{A}$ is a $(1+1)$-dimensional system, we can cut it as in Section~\ref{sec:1+1d}.
    By using the second condensation we punch a hole in each strip, at the place where an edge of the triangulation crosses it, and we stretch and shrink as before:
    \begin{align}
        \mathfig[width=.33\linewidth]{./tikz/3d/out/hopfish-hexagon.pdf}
        \simeq
        \mathfig[width=.33\linewidth]{./tikz/3d/out/shrinked-hexagon-unzip2.pdf}
    \end{align}
    The network falls apart into one piece for each vertex of the honeycomb lattice.
    Each piece is now a vector space, and these are the sites of the lattice model.
    \item[Glue.]
    The sites are independent of each other, and they do not yet describe the system $\Cat{C}$ on the whole plane.
    To recover the latter, we keep the cuts but introduce a local term $B_p$ at each plaquette $p$, which selects the states that look as if there were no hole at $p$.
    It joins the six sites around $p$ along their common edges, closes the hole at $p$ by $r$, opens it again by $i$, and finally detaches the sites.
    If we omit the cuts along the edges, it looks as follows:
    \begin{align}
        B_p
        =
        \mathfig[width=.33\linewidth]{./tikz/3d/out/plaquette.pdf}
        \simeq
        \mathfig[width=.24\linewidth]{./tikz/3d/out/shrinked-plaquette.pdf}
    \end{align}
\end{description}

The operators $B_p$ are commuting projectors for the same reasons as for $d=1$: a hole which is opened and then closed can be removed, both at the plaquettes and on the edges, and the holes at two different plaquettes can be closed and opened in either order.
The Hamiltonian is $H_{\text{tot}} = \sum_p (1 - B_p)$, and its ground states are the states which are invariant under all the $B_p$.

As for $d=1$, the local terms are at the places where we cut, i.e. at the vertices of the triangulation, which is the arrangement of a lattice gauge theory.
Indeed, if $\Cat{C}$ is the gauge theory of a finite group $G$ and both walls are its Dirichlet boundary, then $\Cat{A} = \VecG{G}$: the vacua of a strip are labelled by the holonomy of the gauge field along the edge of the triangulation which crosses it, and the local terms impose the Gauss law at the vertices.

In Sections~\ref{subsec:2+1d-input}--\ref{subsec:2+1d-plaquette} we derive the model by carrying out these moves with care for an arbitrary choice of the two condensations.
As for $d=1$, neither units nor counits are needed.
In Section~\ref{sec:Bp-general} we then write the plaquette term explicitly in terms of $\Cat{A}$.
It is a composition of eight elementary steps: a bubble is created inside the plaquette, it is extended across the six sites one after the other, and it is finally annihilated.
Each extension is performed by the associator of $\Cat{A}$ or by one of its relatives, namely the coassociator and the Frobeniusators, so that the matrix elements of $B_p$ are built from \emph{generalized $F$-symbols}.

Two familiar models are special cases of this construction: the Levin--Wen model~\cite{LevinWen2004} and Kitaev's quantum double model~\cite{Kitaev2003,Meusburger2017kitaev}.
In both cases the first condensation is unital, so that $\Cat{A}$ is a multifusion category, and the second one comes from the choice of a generator of $\Cat{A}$.
For the Levin--Wen model, $\Cat{A}$ is a fusion category and the generator is the direct sum of all its simple objects; the generalized $F$-symbols then reduce to the ordinary ones, and we find a framed version of the model (Section~\ref{sec:Levin-Wen}).
For the quantum double model, $\Cat{A}$ is the representation category of a semisimple Hopf algebra and the generator is the regular representation (Section~\ref{sec:quantum-double-condensations}).
In general, different generators of the same $\Cat{A}$ give different lattice models for the same system.

Let us also comment on general $d$, where the same procedure has $d$ steps.
The algebraic input is a sequence of \hyperref[def:n-cond]{$k$-condensation}s for $2 \le k \le d+1$:
\begin{align}
    f^{(d+1)} \colon \nVecC{d} &\lcond \Cat{C} \opcolon g^{(d+1)}, \\
    f^{(d)} \colon \Id_{\nVecC{d}} &\lcond g^{(d+1)} \circ_1 f^{(d+1)} \opcolon g^{(d)}, \\
    f^{(d-1)} \colon \Id_{\Id_{\nVecC{d}}} &\lcond g^{(d)} \circ_2 f^{(d)} \opcolon g^{(d-1)}, \\
    &\vdots \\
    f^{(2)} \colon \Id_{\Id_{\dots \Id_{\nVecC{d}}}} &\lcond g^{(3)} \circ_{d-1} f^{(3)} \opcolon g^{(2)}.
\end{align}
The first one goes from the vacuum onto $\Cat{C}$, and each of the others goes from the $k$-dimensional vacuum onto the $k$-dimensional system $g^{(k+1)} \circ_{d+1-k} f^{(k+1)}$ left by the previous step.
The geometric input is a stratification of the $(d+1)$-framed $\mathbb{R}^{d}$, which should have local framing data compatible with the global framing.
We start from the $\Cat{C}$-colored $\mathbb{R}^{d+1}$ with this stratification, all of whose strata are colored by identity morphisms, and we use the $k$-condensation to \emph{unzip} the strata of codimension $k$, for $k = d+1,\, d,\, \dots,\, 2$ in this order.
By Lemma~\ref{lem:StRing-Pr} and \remref{rem:KarCat-unit}, each connected component of the resulting diagram is an object of $\Omega^{d}_{\nVecC{d}}(\mathbb{T}_{d+1}) \simeq \nVecC{1}$, i.e. a vector space.
The local terms are again the ``death and birth of bubbles'', which first connect the disconnected components and then detach them, and they should be commuting projectors for the same geometric reasons as above.

Thus nothing in the algebraic input is special to low dimensions, and we expect the construction to work in the same way for every $d$.
What we do not control in general is the geometric input, namely the combinatorial problem of finding stratifications with compatible framings.
For $d=1$ and $d=2$ it is enough to take a set of points on the line and a triangulation of the plane, which is part of the reason why in this paper we restrict ourselves to these two cases.

\subsection{The algebraic input}
\label{subsec:2+1d-input}

As already discussed, for our construction we first need to choose a \hyperref[def:3-cond]{$3$-condensation}
\begin{align}
    \label{eq:choice-3cond}
    f \colon \nVecC{2} \lcond \Cat{C} \opcolon g
\end{align}
in the 3-category $\mathbb{T}_{2+1}$. Physically, $\Cat{C}$ is obtained by the gauging of the $(2+1)$-dimensional vaccume $\nVecC{2} \in \Obj{\mathbb{T}_{d+1}}$ along the condensation monad $g \square f \in \Obj{\End_{\mathbb{T}_{2+1}}(\nVecC{2})}$.
Graphical calculi of the structure morphisms of the 3-condensation $\nVecC{2} \lcond \Cat{C}$ are as follows:
\begin{align}
    f &= \mathfig[width=.2\linewidth]{./tikz/3d/out/3cond-1ret.pdf}, 
    \quad
    g = \mathfig[width=.2\linewidth]{./tikz/3d/out/3cond-1sec.pdf},
\end{align}
\begin{align}
    \epsilon &= \mathfig[width=.2\linewidth]{./tikz/3d/out/3cond-2ret.pdf} \colon f \square g \Longrightarrow \Id_{\Cat{C}}, \\
    \gamma &= \mathfig[width=.2\linewidth]{./tikz/3d/out/3cond-2sec.pdf} \colon \Id_{\Cat{C}} \Longrightarrow f \square g,
\end{align}
\begin{align}
    r &= \mathfig[width=.2\linewidth]{./tikz/3d/out/3cond-3ret.pdf} \colon \epsilon \odot \gamma \Rrightarrow \Id_{\Id_{\Cat{C}}},\label{eq:3cond-3ret} \\
    i &= \mathfig[width=.2\linewidth]{./tikz/3d/out/3cond-3sec.pdf} \colon \Id_{\Id_{\Cat{C}}} \Rrightarrow \epsilon \odot \gamma.\label{eq:3cond-3sec}
\end{align}
As mentioned in the \remref{rem:punchHole}, we can punch a hole on $\Cat{C}$-colored $\mathbb{R}^3$:
\begin{align}
    \mathfig[width=.3\linewidth]{./tikz/3d/out/3cond-punchHole-LHS.pdf}
    =
    \mathfig[width=.3\linewidth]{./tikz/3d/out/3cond-punchHole-RHS.pdf}.\label{fig:3cond-punchHole}
\end{align}

Second, we choose a \hyperref[def:2-cond]{$2$-condensation}
\begin{align}
    \label{eq:choice-2cond}
    G \colon \Id_{\nVecC{2}} \lcond g \square f \opcolon F
\end{align}
in the 2-category $\End_{\mathbb{T}_3}(\nVecC{2}) \simeq \nVecC{2}$. 
Physically, we consider the situation where the codimension-1 defect\footnote{This is itself a condensable algebra in the vaccum $\nVecC{2}$.} $g \square f \in \Obj{\End_{\mathbb{T}_{2+1}} (\nVecC{2})}$ internal to the vaccum $\nVecC{2}$ is obtained by the gauging of the codimension 1 vacuum $\Id_{\nVecC{2}}$ along the condensation monad $F \odot G \in \Obj{\End_{\End_{\mathbb{T}_{3}}(\nVecC{2})}(\Id_{\nVecC{2}})}$.
Graphical calculi of the structure morphisms of the 2-condensation $\Id_{\nVecC{2}} \lcond g \square f$ are as follows:
\begin{align}
    G &= \mathfig[width=.2\linewidth]{./tikz/3d/out/2cond-2sec.pdf} \colon \Id_{\nVecC{2}} \Longrightarrow g \square f, \\
    F &= \mathfig[width=.2\linewidth]{./tikz/3d/out/2cond-2ret.pdf} \colon g \square f \Longrightarrow \Id_{\nVecC{2}},
\end{align}
\begin{align}
    p &= \mathfig[width=.3\linewidth]{./tikz/3d/out/2cond-3ret.pdf} \colon G \odot F \Rrightarrow \Id_{g \square f},\label{eq:2cond-3ret} \\
    s &= \mathfig[width=.3\linewidth]{./tikz/3d/out/2cond-3sec.pdf} \colon \Id_{g \square f} \Rrightarrow G \odot F.\label{eq:2cond-3sec}
\end{align}
As mentioned in the \remref{rem:punchHole}, we can punch a hole on the thin slab $[0,\, 1] \times \mathbb{R}^2$ colored by $g \square f \in \Obj{\End{\mathbb{T}_3}(\nVecC{2})}$:
\begin{align}
    \mathfig[width=.3\linewidth]{./tikz/3d/out/2cond-punchHole-LHS.pdf}
    =
    \mathfig[width=.3\linewidth]{./tikz/3d/out/2cond-punchHole-RHS.pdf}.\label{fig:2cond-punchHole}
\end{align}

\begin{myremark}[label=rem:dualizable]{}
    By Proposition~\ref{prop:cond-condmonad}, the composition $g \square f \in \Obj{\End_{\mathbb{T}_{3}}(\nVecC{2})}$ extends to a \hyperref[def:cond-monad]{$3$-condensation monad} on $\nVecC{2} \in \Obj{\mathbb{T}_3}$.
    Under the equivalence $\End_{\mathbb{T}_{3}}(\nVecC{2}) \simeq \nVecC{2}$ of Lemma~\ref{lem:StRing-Pr} and \remref{rem:KarCat-unit}, which is the evaluation at $\nVecC{1}$, it becomes a \hyperref[def:cond-monad]{$2$-condensation algebra} $\Cat{A} \coloneqq g \square f (\nVecC{1})$ in the symmetric monoidal 2-category $\nVecC{2}$.
    In general $\Cat{A}$ has no unit, but it is expected to share its condensate $\Cat{C}$ with a multifusion category \cite[Conjecture 3.3.5]{gaiotto2025condensationshighercategories}.
    In this sense, $\Cat{A}$ deserves the name of a ``\emph{non-unital multifusion category}''.

    The following argument supports this. We regard $\Cat{A}$ as a $3$-condensation monad in the one-object 3-category $\deloop{(\nVecC{2})}$, i.e. as an object of $\Kar \bigl( \deloop{(\nVecC{2})} \bigr) = \nVecC{3}$~\cite[Theorem 2.3.11.]{gaiotto2025condensationshighercategories}, where it is isomorphic to its condensate $\Cat{C}$.
    Every object of $\nVecC{3}$ is fully dualizable, and all the 1- and 2-morphisms of $\nVecC{3}$ have adjoints~\cite[Theorem 4.1.2.]{gaiotto2025condensationshighercategories}.
    In particular $f$ has a right adjoint $\Right{f}$, and by replacing $g$ with it we obtain a unital condensation with the same condensate~\cite[Theorem 3.1.7.]{gaiotto2025condensationshighercategories}.
    Its condensation algebra is $\Cat{A}' \coloneqq \Right{f} \square f (\nVecC{1}) \simeq \End (f)$.
    It is finite semisimple as an object of $\nVecC{2}$, and it is rigid: its objects are the 2-morphisms $f \Longrightarrow f$, its tensor product is their composition, and therefore their adjoints are the duals.
    Hence $\Cat{A}'$ is a multifusion category, and as such it is also fully dualizable in the Morita 3-category of finite tensor categories~\cite{DSPS2013dualizable}.

    The same holds one dimension lower: $(F \odot G)_{\nVecC{1}} (\mathbb{C}) \in \Obj{\nVecC{1}}$ is a $1$-condensation algebra of the kind studied in Section~\ref{sec:1+1d}, whose condensate is $\Cat{A}$.
    By \remref{rem:1+1d-unitalization}, it shares this condensate with the finite dimensional semisimple algebra $\End_{\Cat{A}} (X)$, where $X \coloneqq G_{\nVecC{1}} (\mathbb{C}) \in \Obj{\Cat{A}}$.

\end{myremark}

\subsection{The space of states}
\label{subsec:2+1d-states}

With the algebraic data above, we are ready to define the space of states of our model. To do this, we need also to provide a geometric input, as we did for $d=1$. In this case, we choose the original stratification of a \emph{3-framed} $\mathbb{R}^2$ as a triangulation of the 2-dimensional surface $\mathbb{R}^2 \times \{0\}$. On each vertex, we assign $\Id_{\Id_{\Id_{\Cat{C}}}}$:
\begin{align}
    \mathfig[width=.6\linewidth]{./tikz/3d/out/triangulated-plane.pdf}
\end{align}
To begin with, we perform spherical blow-ups for all the vertices by using \eqref{fig:3cond-punchHole}:
\begin{align}
    \mathfig[width=.4\linewidth]{./tikz/3d/out/triangulated-plane.pdf}
    =
    \mathfig[width=.4\linewidth]{./tikz/3d/out/unzip3-plane.pdf}
\end{align}
Then push the hemisphere-like 3-morphisms~\eqref{eq:3cond-3ret},~\eqref{eq:3cond-3sec} away to the $\mathbb{R}^2 \times \{\pm \infty\}$:
\begin{align}
    \mathfig[width=.4\linewidth]{./tikz/3d/out/unzip3-plane.pdf}
    \leadsto
    \mathfig[width=.4\linewidth]{./tikz/3d/out/infty-plane-colored.pdf}
    \label{fig:unzip3}
\end{align}
The colored hexagonal region of the resulting diagram forms a plaquette of our honeycomb lattice.
A plaquette consists of a 2-morphism in $\mathbb{T}_3$
\footnote{The intermediate cyan surface has no meaning in the graphical calculus.}
\begin{align}
    &\mathfig[width=0.6\linewidth]{./tikz/3d/out/thick-hexagon-cutted.pdf} \\
    &\qquad \in \Obj{\End_{\End_{\mathbb{T}_3}(\nVecC{2})}\bigl((g \square f)^{\square 3}\bigr)},
    \label{fig:state-space-Unzip1}
\end{align}
which is iteratively composed in both $x$ and $y$ directions.
Under the equivalence $\End_{\mathbb{T}_3}(\nVecC{2}) \simeq \nVecC{2}$, this 2-morphism can be regarded as a linear functor between linear categories.
Graphically, such identification is a shrinking of the 3-dimensional $\Cat{C}$-colored regions:
\begin{align}
    \mathfig[width=0.4\linewidth]{./tikz/3d/out/thick-hexagon.pdf}
    \simeq
    \mathfig[width=0.4\linewidth]{./tikz/3d/out/shrinked-hexagon.pdf} 
\end{align}
In the shrinked picture, each blue codimension 2-strata is colored by the \hyperref[def:cond-monad]{$2$-condensation algebra} $\Cat{A} \coloneqq g \square f(\nVecC{1})$ in the symmetric monoidal 2-category $\nVecC{2}$
\footnote{If the 3-condensation $f \colon \nVecC{2} \lcond \Cat{C} \opcolon g$ is a \hyperref[def:separable-adjunction]{separable adjunction}, then $\Cat{A}$ has a monoidal unit and becomes a \emph{multifusion category}.  We treat such cases in Section \ref{sec:Levin-Wen}.}.

Since the neighbourhood of the remaining edges\footnote{Depicted as dashed lines.} in the diagram \eqref{fig:state-space-Unzip1} is exactly the right-hand-side of the equality \eqref{fig:2cond-punchHole},
we can also perform the unzip along these edges by using \eqref{fig:2cond-punchHole}.
After taking the unzip, we push the saddle-like 3-morphisms~\eqref{eq:2cond-3ret},~\eqref{eq:2cond-3sec} away to the $\mathbb{R}^2 \times \{\pm \infty\}$ and obtain a 2-morphisms
\begin{align}
    &\mathfig[width=0.6\linewidth]{./tikz/3d/out/hopfish-hexagon.pdf} \\
    &\qquad \in \End_{\End_{\mathbb{T}_3}(\nVecC{2})}(\Id_{\nVecC{2}})
    \label{fig:state-space-Unzip2}
\end{align}
which is iteratively composed in both $x$ and $y$ directions.
Under the equivalence $\End_{\mathbb{T}_3}(\nVecC{2}) \simeq \nVecC{2}$, we can shrink the gray regions in \eqref{fig:state-space-Unzip2} and obtain
\begin{align}
    &\mathfig[width=0.6\linewidth]{./tikz/3d/out/shrinked-hexagon-unzip2.pdf} \in \End_{\nVecC{2}}(\nVecC{1}^{\boxtimes 3})
    \label{fig:shrinked-hexagon-unzip2}.
\end{align}
Further applying the equivalence $\End_{\nVecC{2}} (\nVecC{1}) \simeq \nVecC{1}$, which is the evaluation at the monoidal unit $\mathbb{C} \in \Obj{\nVecC{1}}$, this endo-2-morphism can be identified as a tensor product of each connected component vector spaces.
In this sense, each connected component is the on-site vector space on a vertex of a honeycomb lattice.

\begin{myremark}[label=rem:2-condalg]{The Morita-like realization of a 2-condensation algebra structure}
    The \hyperref[def:cond-monad]{1-condensation algebra} $A \coloneqq (F \odot G)_{\nVecC{1}}(\mathbb{C}) \in \nVec{1}_{\mathbb{C}} \simeq \End_{\End_{\mathbb{T}_3}(\nVecC{2})}(\Id_{\nVecC{2}})$,
    i.e. an object of $\Sigma \nVecC{1} \eqqcolon \nVecC{2}$, also have the structure of a 2-condensation algebra in the 2-category $\nVecC{2}$, i.e. an object of $\Sigma \nVecC{2} \eqqcolon \nVecC{3}$.
    Each connected component of \eqref{fig:state-space-Unzip2} is either the multiplication $T$ or comultiplication $\bar{T}$ condensation $A$-bimodules, and actually the coherence data of the $\mathbb{T}_{2+1}$ provides the associator, coassociator, and Frobeniusators.
    Here, by construction of $\Kar(\mhyphen)$, the composition of 1-morphisms $T,\, \bar{T}$ in $\Sigma\nVecC{1}$ is given by the relative tensor product of the condensation bimodules~\cite[Theorem 2.3.11.]{gaiotto2025condensationshighercategories}.
    Moreover, the 3-condensation $f \colon \nVecC{2} \lcond \Cat{C} \opcolon g$ also provides a 1-codnensation $\bar{T} \otimes_{A \otimes A} T \lcond {}_A A_A$, and in this sence the tuple $(A,\, T \colon A^{\otimes 2} \lcond A \opcolon \bar{T})$ constitutes a 2-condensation algebra in $\nVecC{2}$.
    We compare this structure with an orbifold datum in detail at the Subsection~\ref{subsec:orbifold}.
\end{myremark}

\subsection{The plaquette term}
\label{subsec:2+1d-plaquette}

We can construct the plaquette term at the level of the endo-3-morphism in $\mathbb{T}_{2+1}$.
The plaquette term which acts on the $\Unzip_1$-state space~\eqref{fig:state-space-Unzip1}
is defined as ``the death and birth of bubbles":
\begin{align}
    B_p &\coloneqq \mathfig[width=0.8\linewidth]{./tikz/3d/out/plaquette.pdf}.
\end{align}
By definition and the filling-hole identity \eqref{fig:3cond-punchHole}, $(B_p)^2 = B_p$ and $B_p \circ B_q = B_q \circ B_p$ for each $p \neq q$.
Dimensional reduction looks like ``filling a plaquette" movement:
\begin{align}
    \mathfig[width=0.4\linewidth]{./tikz/3d/out/plaquette.pdf} 
    &=
    \mathfig[width=0.4\linewidth]{./tikz/3d/out/shrinked-plaquette.pdf}.
\end{align}
More precisely,
\begin{align}
    B_p 
    &= 
    \mathfig[width=0.4\linewidth]{./tikz/3d/out/shrinked-plaquette-step8.pdf} 
    \circ
    \mathfig[width=0.4\linewidth]{./tikz/3d/out/shrinked-plaquette-step7.pdf} 
    \\
    &\quad \circ
    \mathfig[width=0.4\linewidth]{./tikz/3d/out/shrinked-plaquette-step6.pdf} 
    \circ
    \mathfig[width=0.4\linewidth]{./tikz/3d/out/shrinked-plaquette-step5.pdf} 
    \\
    &\quad \circ
    \mathfig[width=0.4\linewidth]{./tikz/3d/out/shrinked-plaquette-step4.pdf} 
    \circ
    \mathfig[width=0.4\linewidth]{./tikz/3d/out/shrinked-plaquette-step3.pdf} 
    \\
    &\quad \circ
    \mathfig[width=0.4\linewidth]{./tikz/3d/out/shrinked-plaquette-step2.pdf} 
    \circ
    \mathfig[width=0.4\linewidth]{./tikz/3d/out/shrinked-plaquette-step1.pdf}
    .\label{eq:shrinked-plaquette}
\end{align}
Note that each codimension 3 stratum of the plaquette term \eqref{eq:shrinked-plaquette} describes a data of the commuting condensation cubes of the \hyperref[def:cond-monad]{2-condensation algebra}
\footnote{Equivalently, 3-condensation monad in the one-object 3-category $\deloop{(\nVecC{2})}$.} $\Cat{A} \coloneqq g \square f (\nVecC{1}) \in \Obj{\nVecC{2}}$.
In particular, the black dots describe the 2-morphism
\footnote{2-morphisms in $\nVecC{2}$. Equivalently, we can regard them as 3-morphisms in the one-object 3-category $\deloop{(\nVecC{2})} \subset \mathbb{T}_{2+1}$.} 
part of the 1-dimensional condensation cube $\otimes_{\Cat{A}} \colon \Cat{A} \boxtimes \Cat{A} \lcond \Cat{A} \opcolon \Delta_{\Cat{A}}$, which characterizes the \emph{categorified specialness}
of the 2-condensation algebra $\Cat{A}$.

\begin{myremark}[]{}
    For a 1-condensation algebra $\mu_A \colon A \otimes A \lcond A \opcolon \Delta_A$ in a monoidal 1-category, its specialness is the equality $\mu_A \circ \Delta_A = \Id_A$.
    When categorifing this notion, we interpret this equality as a \hyperref[def:0-cond]{\emph{0-condensation}}, not an 0-isomorphism.
    That is, the categorified specialness here is not an invertible 2-morphism $\otimes_{\Cat{A}} \odot \Delta_{\Cat{A}} \overset{\simeq}{\Longrightarrow} \Id_{\Cat{A}}$, but a \hyperref[def:1-cond]{1-condensation} $\epsilon^{\Cat{A}} \colon \otimes_{\Cat{A}} \odot \Delta_{\Cat{A}} \lcond \Id_{\Cat{A}} \opcolon \gamma^{\Cat{A}}$.
\end{myremark}

On the other hand, the white squares describe the invertible coherence 2-morphisms of the 2-dimensional commuting condensation cube
\begin{align}
    \begin{tikzcd}[
        baseline={([yshift=-.5ex]current bounding box.center)},
        ampersand replacement=\&
    ]
        \Cat{A}^{\otimes 3} \arrow[r,cond] \arrow[d,cond] \& \Cat{A}^{\otimes 2} \arrow[d,cond] \\
        \Cat{A}^{\otimes 2} \arrow[r,cond]                   \& \Cat{A}                 
    \end{tikzcd},
\end{align}
which characterizes the categorified associativity, coassociativity, and Frobenius law of the 2-condensation algebra $\Cat{A}$.

In order to obtain a linear operator acting on the vector spaces \eqref{fig:state-space-Unzip2}, we perform additional unzip by using the 2-condensation\eqref{fig:2cond-punchHole}. Such an operation looks like the ``bridging and unbridging''  between disconnected components.
The resulting diagram is as follows:
\begin{align}
    B_p &=
    \mathfig[width=0.8\linewidth]{./tikz/3d/out/hopfish-plaquette.pdf}.
\end{align}
The total Hamiltonian is the summation over all the plaquettes indicated in \eqref{fig:unzip3}:
\begin{align}
    H_{\text{tot}} \coloneqq \sum_{p:\, \text{plaquettes}} (1 - B_p).
\end{align}
More precisely, the plaquette term $B_p$ can be decomposed as follows:
\begin{align}
    B_p
    &=
    \mathfig[width=0.6\linewidth]{./tikz/3d/out/hopfish-plaquette-step3.pdf} \\
    &\circ
    \mathfig[width=0.6\linewidth]{./tikz/3d/out/hopfish-plaquette-step2.pdf} \\
    &\circ
    \mathfig[width=0.6\linewidth]{./tikz/3d/out/hopfish-plaquette-step1.pdf}.\label{eq:plaquette-unzip2}
\end{align}
After the dimensional reduction $\End_{\mathbb{T}_{2+1}} (\nVecC{2}) \xrightarrow{\simeq} \nVecC{2}$, the graphical calculus in the one-object 3-category $\deloop{(\nVecC{2})}$ looks as follows:
\begin{align}
    B_p
    &= \mathfig[width=0.38\linewidth]{./tikz/3d/out/shrinked-plaquette-unzip2.pdf}
    \;\leadsto\;
    \mathfig[width=0.45\linewidth]{./tikz/3d/out/shrinked-plaquette-unzip2-flat-steps.pdf}.\label{eq:shrinked-plaquette-unzip2}
\end{align}
On the right we forgot about the framing and straightened the surface in the middle, so that the structure of $B_p$ is easier to see.
The numbers refer to the eight steps of Section~\ref{sec:Bp-general}, which we will introduce in a moment to fully spell out the data defining the plaquette operator.

If we additionaly apply the 2-dimensional punching-hole identity\eqref{fig:2cond-punchHole} on the surface internal to the hexagonal cylinder, we obtain the composition of ``generalized $F$-symbols'':
\begin{align}
    B_p 
    &=
    \mathfig[width=0.4\linewidth]{./tikz/3d/out/shrinked-Bp-unzip2-step8.pdf} 
    \circ
    \mathfig[width=0.4\linewidth]{./tikz/3d/out/shrinked-Bp-unzip2-step7.pdf} 
    \\
    &\quad \circ
    \mathfig[width=0.4\linewidth]{./tikz/3d/out/shrinked-Bp-unzip2-step6.pdf} 
    \circ
    \mathfig[width=0.4\linewidth]{./tikz/3d/out/shrinked-Bp-unzip2-step5.pdf} 
    \\
    &\quad \circ
    \mathfig[width=0.4\linewidth]{./tikz/3d/out/shrinked-Bp-unzip2-step4.pdf} 
    \circ
    \mathfig[width=0.4\linewidth]{./tikz/3d/out/shrinked-Bp-unzip2-step3.pdf} 
    \\
    &\quad \circ
    \mathfig[width=0.4\linewidth]{./tikz/3d/out/shrinked-Bp-unzip2-step2.pdf} 
    \circ
    \mathfig[width=0.4\linewidth]{./tikz/3d/out/shrinked-Bp-unzip2-step1.pdf}
    .\label{eq:shrinked-Bp-unzip2}
\end{align}

As we will see in the upcoming examples, some specific choices of the 2-condensation $G \colon \nVecC{1} \lcond \Cat{A} \opcolon F$ recover literally the $F$-symbols of the tensor category $\Cat{A}$.

\subsection{Explicit formula of the plaquette term}
\label{sec:Bp-general}

The computation tends to become simpler after performing the dimensional reduction $\End_{\mathbb{T}_3}(\nVecC{2}) \simeq \nVecC{2}$.
We explicitly compute the $B_p$ through the eight steps as shown in the equation \eqref{eq:shrinked-Bp-unzip2}.
In this subsection, every graphical calculus is that of the one-object 3-category $\deloop{(\nVecC{2})}$, unless otherwise specified.

\subsubsection{Step 1: bubble creation}

We compute the 3-morphism
\begin{align}
    \mathfig[width=0.27\linewidth]{./tikz/3d/out/shrinked-Bp-unzip2-step1.pdf}.
\end{align}
This splits into
{\allowdisplaybreaks
\begin{align}
    &\mathfig[width=0.17\linewidth]{./tikz/Bp/out/Bp-step1-dom.pdf}
    \quad \overset{p}{\Rrightarrow}\quad
    \mathfig[width=0.17\linewidth]{./tikz/Bp/out/Bp-step1-mid1.pdf}
    \\
    &\overset{\gamma^{\Cat{A}}}{\Rrightarrow}\quad
    \mathfig[width=0.17\linewidth]{./tikz/Bp/out/Bp-step1-mid2.pdf}
    \quad \overset{s \boxtimes s}{\Rrightarrow}\quad
    \mathfig[width=0.17\linewidth]{./tikz/Bp/out/Bp-step1-codom.pdf}.
    \label{eq:Bp-step1}
\end{align}
}

\subsubsection{Step 2: coassociator}

We compute the 3-morphism
\begin{align}
    \mathfig[width=0.3\linewidth]{./tikz/3d/out/shrinked-Bp-unzip2-step2.pdf}.
\end{align}
This splits into
{\allowdisplaybreaks
\begin{align}
    &\mathfig[width=0.2\linewidth]{./tikz/Bp/out/Bp-step2-dom.pdf}
    \quad \overset{\text{coassoc.}^{-1}}{\Rrightarrow}\quad
    \mathfig[width=0.2\linewidth]{./tikz/Bp/out/Bp-step2-mid1.pdf}
    \\
    &\overset{s}{\Rrightarrow}\quad
    \mathfig[width=0.2\linewidth]{./tikz/Bp/out/Bp-step2-codom.pdf}.
    \label{eq:Bp-step2}
\end{align}}
The connected component of the coassociator deserves a name \emph{co-$F$-symbol}.
In the following, recall that as in Section~\ref{sec:1+1d}, we read the tensor product $\boxtimes$ from left to right along the first direction.
Since the 1-morphism $f$ in the composition $g \square f$ is drawn on the left, this means that $x \boxtimes y = y \square x$ under the equivalence $\End_{\mathbb{T}_{3}}(\nVecC{2}) \simeq \nVecC{2}$.%
\footnote{With the opposite choice $x \boxtimes y = x \square y$, the algebra $\Cat{A}$ is replaced by its opposite, i.e. by the same category with the tensor product $(a,\, b) \lmto b \otimes_{\Cat{A}} a$.}

\begin{mydef}[label=def:co-F-symbol]{Generalized co-{$F$}-symbol}
    Given a \hyperref[def:cond-monad]{2-condensation algebra} $\Cat{A}$ in the symmetric monoidal 2-category $\nVecC{2}$ and a \hyperref[def:n-cond]{2-condensation} $G \colon \nVecC{1} \lcond \Cat{A} \opcolon F$ in $\nVecC{2}$,
    the \emph{generalized co-$F$-symbol} of $\Cat{A}$ and $G \colon \nVecC{1} \lcond \Cat{A} \opcolon F$ is defined as the whiskering of the coassociator\footnote{The coassociator of $\Cat{A}$ is a coherence invertible 2-morphism of a \hyperref[def:cond-monad]{commuting condensation 2-cube}.} $c^{\Cat{A}} \colon (\Id_{\Cat{A}} \boxtimes \Delta_{\Cat{A}}) \odot \Delta_{\Cat{A}} \Longrightarrow (\Delta_{\Cat{A}} \boxtimes \Id_{\Cat{A}}) \odot \Delta_{\Cat{A}}$ of $\Cat{A}$, namely
    \begin{align}
        (\Id_F^{\boxtimes 3}) \odot c^{\Cat{A}} \odot \Id_G 
        &\colon (F^{\boxtimes 3})\odot (\Id_{\Cat{A}} \boxtimes \Delta_{\Cat{A}}) \odot \Delta_{\Cat{A}} \odot G \\
        &\qquad \Longrightarrow (F^{\boxtimes 3}) \odot (\Delta_{\Cat{A}} \boxtimes \Id_{\Cat{A}}) \odot \Delta_{\Cat{A}} \odot G.
    \end{align}
\end{mydef}

The graphical calculus of the \hyperref[def:co-F-symbol]{generalized co-$F$-symbol} looks as follows:
\begin{align}
    \mathfig[width=.6\linewidth]{./tikz/3d/out/coF.pdf}
    \label{fig:coF}
\end{align}
Under the equivalence $\End_{\nVecC{2}}(\nVecC{1}) \simeq \nVecC{1}$, the generalized co-$F$-symbol gives us an isomorphism of vector spaces:
\begin{align}
    F^{\boxtimes 3} (c^{\Cat{A}}_{G(\mathbb{C})}) \colon  F^{\boxtimes 3}\biggl(\Id_{\Cat{A}} \boxtimes \Delta_{\Cat{A}}\Bigl(\Delta_{\Cat{A}} \bigl( G(\mathbb{C}) \bigr) \Bigr)\biggr)
    \xrightarrow{\simeq} F^{\boxtimes 3}\biggl(\Delta_{\Cat{A}} \boxtimes \Id_{\Cat{A}}\Bigl(\Delta_{\Cat{A}} \bigl( G(\mathbb{C}) \bigr) \Bigr)\biggr).
\end{align}
For example, let $\Cat{A}$ be a multifusion category with the right adjoint $\Delta_{\Cat{A}}$ of $\otimes_{\Cat{A}}$, so that $c^{\Cat{A}}$ is the mate \eqref{eq:coassoc-multifus} of the associator $a^{\Cat{A}}$.
We take $G(\mathbb{C}) = g$ and $F = \Hom{\Cat{A}}(g,\, \mhyphen)$, where $g$ is the direct sum of all the simple objects.
By the adjunction, the co-$F$-symbol becomes the pre-composition with the associator:
\begin{align}
    &\bigoplus_{a,\, b,\, c,\, d \in \Simp(\Cat{A})} \Hom{\Cat{A}} \bigl(b \otimes (c \otimes d),\, a\bigr)
    \\
    &\quad \xrightarrow{\bigoplus (\mhyphen) \circ a^{\Cat{A}}_{b,c,d}}
    \bigoplus_{a,\, b,\, c,\, d \in \Simp(\Cat{A})} \Hom{\Cat{A}} \bigl((b \otimes c) \otimes d,\, a\bigr).
\end{align}
The ordinary $F$-symbol is the post-composition with the same associator, on the spaces $\Hom{\Cat{A}} \bigl(a,\, (b \otimes c) \otimes d\bigr)$.
Therefore, in dual bases with respect to the composition, the matrix of the co-$F$-symbol is the transpose of that of the ordinary $F$-symbol.
We do not need any pivotal structure here.
The explicit form in terms of $\Delta_{\Cat{A}}$ is given in Section~\ref{subsec:LW-generalized-symbols}.

\subsubsection{Step 3: associator}

We compute the 3-morphism
\begin{align}
    \mathfig[width=0.35\linewidth]{./tikz/3d/out/shrinked-Bp-unzip2-step3.pdf}.
\end{align}
This splits into
{\allowdisplaybreaks
\begin{align}
    &\mathfig[width=0.2\linewidth]{./tikz/Bp/out/Bp-step3-dom.pdf}
    \quad \overset{\text{assoc.}^{-1}}{\Rrightarrow}\quad
    \mathfig[width=0.2\linewidth]{./tikz/Bp/out/Bp-step3-mid1.pdf}
    \\
    &\overset{s}{\Rrightarrow}\quad
    \mathfig[width=0.2\linewidth]{./tikz/Bp/out/Bp-step3-codom.pdf}.
    \label{eq:Bp-step3}
\end{align}
}
\begin{mydef}[label=def:F-symbol]{Generalized {$F$}-symbol}
    Given a \hyperref[def:cond-monad]{2-condensation algebra} $\Cat{A}$ in the symmetric monoidal 2-category $\nVecC{2}$ and a \hyperref[def:n-cond]{2-condensation} $G \colon \nVecC{1} \lcond \Cat{A} \opcolon F$ in $\nVecC{2}$,
    the \emph{generalized $F$-symbol} of $\Cat{A}$ and $G \colon \nVecC{1} \lcond \Cat{A} \opcolon F$ is defined as the whiskering of the associator\footnote{The associator of $\Cat{A}$ is a coherence invertible 2-morphism of its \hyperref[def:cond-monad]{commuting condensation 2-cube}.} $a^{\Cat{A}} \colon \otimes_{\Cat{A}} \odot (\otimes_{\Cat{A}} \boxtimes \Id_{\Cat{A}}) \Longrightarrow \otimes_{\Cat{A}} \odot (\Id_{\Cat{A}} \boxtimes \otimes_{\Cat{A}})$ of $\Cat{A}$, namely 
    \begin{align}
        \Id_F \odot a^{\Cat{A}} \odot (\Id_G^{\boxtimes 3})
        &\colon 
        F \odot \otimes_{\Cat{A}} \odot (\otimes_{\Cat{A}} \boxtimes \Id_{\Cat{A}}) \odot (G^{\boxtimes 3}) 
        \\
        &\qquad \Longrightarrow F \odot \otimes_{\Cat{A}} \odot (\Id_{\Cat{A}} \boxtimes \otimes_{\Cat{A}}) \odot (G^{\boxtimes 3}).
    \end{align}
\end{mydef}

The graphical calculus of the generalized $F$-symbol looks as follows:
\begin{align}
    \mathfig[width=.6\linewidth]{./tikz/3d/out/F.pdf}
    \label{fig:F}
\end{align}
Under the equivalence $\End_{\nVecC{2}}(\nVecC{1}) \simeq \nVecC{1}$, the \hyperref[def:F-symbol]{generalized $F$-symbol} gives us an isomorphism of vector spaces:
\begin{align}
    F (a^{\Cat{A}}_{G(\mathbb{C})^{\boxtimes 3}}) \colon  F \Bigl( \bigl( G(\mathbb{C}) \otimes_{\Cat{A}}  G(\mathbb{C}) \bigr) \otimes_{\Cat{A}} G(\mathbb{C}) \Bigr)
    \xrightarrow{\simeq} F \Bigl( G(\mathbb{C}) \otimes_{\Cat{A}} \bigl( G(\mathbb{C}) \otimes_{\Cat{A}} G(\mathbb{C}) \bigr) \Bigr) 
\end{align}
Under the special choice of the 2-condensation $\nVecC{1} \lcond \Cat{A}$, its matrix element recovers the ordinary $F$-symbol of the tensor category $\Cat{A}$:
\begin{align}
    &\bigoplus_{a,\, b,\, c,\, d \in \Simp(\Cat{A})} \Hom{\Cat{A}} \bigl(a,\, (b \otimes c) \otimes d\bigr)
    \\
    &\quad \xrightarrow{\sum_{b,c,d} \iota_{b,c,d} \circ (a^{\Cat{A}}_{b,c,d})_* \circ \pi_{b,c,d}}
    \bigoplus_{a,\, b,\, c,\, d \in \Simp(\Cat{A})} \Hom{\Cat{A}} \bigl(a,\, b \otimes (c \otimes d)\bigr),
\end{align}
where $(a^{\Cat{A}}_{b,c,d})_*$ is the post-composition of the associator $a^{\Cat{A}}_{b,c,d} \colon (b \otimes c) \otimes d \xrightarrow{\cong} b \otimes (c \otimes d)$.

\subsubsection{Step 4: Frobeniusator}

We compute the 3-morphism
\begin{align}
    \mathfig[width=0.35\linewidth]{./tikz/3d/out/shrinked-Bp-unzip2-step4.pdf}.
\end{align}
This splits into
{\allowdisplaybreaks
\begin{align}
    &\mathfig[width=0.2\linewidth]{./tikz/Bp/out/Bp-step4-dom.pdf}
    \quad \overset{p}{\Rrightarrow}\quad
    \mathfig[width=0.2\linewidth]{./tikz/Bp/out/Bp-step4-mid1.pdf}
    \\
    &\overset{\text{Frob.}}{\Rrightarrow}\quad
    \mathfig[width=0.2\linewidth]{./tikz/Bp/out/Bp-step4-mid2.pdf}
    \quad \overset{s}{\Rrightarrow}\quad
    \mathfig[width=0.2\linewidth]{./tikz/Bp/out/Bp-step4-codom.pdf}.
    \label{eq:Bp-step4}
\end{align}
}

\begin{mydef}[label=def:Frob-symbol]{Right Frobenius symbol}
    Given a \hyperref[def:cond-monad]{2-condensation algebra} $\Cat{A}$ in the symmetric monoidal 2-category $\nVecC{2}$ and a \hyperref[def:n-cond]{2-condensation} $G \colon \nVecC{1} \lcond \Cat{A} \opcolon F$ in $\nVecC{2}$,
    the \emph{generalized right Frobenius symbol} of $\Cat{A}$ and $G \colon \nVecC{1} \lcond \Cat{A} \opcolon F$ is defined as the whiskering of the right Frobeniusator\footnote{The right Frobeniusator of $\Cat{A}$ is a coherence invertible 2-morphism of its \hyperref[def:cond-monad]{commuting condensation 2-cube}~\cite[Definition 3.7.]{BDSV2015modular}.} $\phi^{\Cat{A}} \colon (\Id_{\Cat{A}} \boxtimes \otimes_{\Cat{A}}) \odot (\Delta_{\Cat{A}} \boxtimes \Id_{\Cat{A}}) \Longrightarrow \Delta_{\Cat{A}} \odot \otimes_{\Cat{A}}$ of $\Cat{A}$, namely
    \begin{align}
        (\Id_F^{\boxtimes 2}) \odot \phi^{\Cat{A}} \odot (\Id_G^{\boxtimes 2})
        &\colon 
        (F^{\boxtimes 2}) \odot (\Id_{\Cat{A}} \boxtimes \otimes_{\Cat{A}}) \odot (\Delta_{\Cat{A}} \boxtimes \Id_{\Cat{A}}) \odot (G^{\boxtimes 2}) 
        \\
        &\qquad \Longrightarrow (F^{\boxtimes 2}) \odot \Delta_{\Cat{A}} \odot \otimes_{\Cat{A}} \odot (G^{\boxtimes 2}).
    \end{align}
\end{mydef}
The graphical calculus of the generalized right Frobenius symbol looks as follows:
\begin{align}
    \mathfig[width=.6\linewidth]{./tikz/3d/out/Frob-r.pdf}
    \label{fig:Frob-r}
\end{align}
Under the equivalence $\End_{\nVecC{2}}(\nVecC{1}) \simeq \nVecC{1}$, the \hyperref[def:F-symbol]{generalized right Frobenius symbol} gives us an isomorphism of vector spaces:
\begin{align}
    F^{\boxtimes 2} (\phi^{\Cat{A}}_{G(\mathbb{C})^{\boxtimes 2}}) \colon  F^{\boxtimes 2} \biggl(\Id_{\Cat{A}} \boxtimes \otimes_{\Cat{A}}\Bigl( \Delta_{\Cat{A}}\bigl( G(\mathbb{C}) \bigr) \boxtimes  G(\mathbb{C}) \bigr) \biggr)
    \xrightarrow{\simeq} F^{\boxtimes 2} \biggl(\Delta_{\Cat{A}} \bigl( G(\mathbb{C}) \otimes_{\Cat{A}} G(\mathbb{C}) \bigr)\biggr)
\end{align}

\subsubsection{Step 5: Frobeniusator}

We compute the 3-morphism
\begin{align}
    \mathfig[width=0.35\linewidth]{./tikz/3d/out/shrinked-Bp-unzip2-step5.pdf}.
\end{align}
This splits into
\begin{align}
    &\mathfig[width=0.2\linewidth]{./tikz/Bp/out/Bp-step5-dom.pdf}
    \quad \overset{p}{\Rrightarrow}\quad
    \mathfig[width=0.2\linewidth]{./tikz/Bp/out/Bp-step5-mid1.pdf}
    \\
    &\overset{\text{Frob.}^{-1}}{\Rrightarrow}\quad
    \mathfig[width=0.2\linewidth]{./tikz/Bp/out/Bp-step5-mid2.pdf}
    \quad \overset{s}{\Rrightarrow}\quad
    \mathfig[width=0.2\linewidth]{./tikz/Bp/out/Bp-step5-codom.pdf}.
    \label{eq:Bp-step5}
\end{align}

\subsubsection{Step 6: coassociator}

We compute the 3-morphism
\begin{align}
    \mathfig[width=0.35\linewidth]{./tikz/3d/out/shrinked-Bp-unzip2-step6.pdf}.
\end{align}
This splits into
\begin{align}
    &\mathfig[width=0.2\linewidth]{./tikz/Bp/out/Bp-step6-dom.pdf}
    \quad \overset{p}{\Rrightarrow}\quad
    \mathfig[width=0.2\linewidth]{./tikz/Bp/out/Bp-step6-mid1.pdf}
    \\
    &\overset{\text{coassoc.}}{\Rrightarrow}\quad
    \mathfig[width=0.2\linewidth]{./tikz/Bp/out/Bp-step6-codom.pdf}.
    \label{eq:Bp-step6}
\end{align}

\subsubsection{Step 7: associator}

We compute the 3-morphism
\begin{align}
    \mathfig[width=0.35\linewidth]{./tikz/3d/out/shrinked-Bp-unzip2-step7.pdf}.
\end{align}
This splits into
\begin{align}
    &\mathfig[width=0.2\linewidth]{./tikz/Bp/out/Bp-step7-dom.pdf}
    \quad \overset{p}{\Rrightarrow}\quad
    \mathfig[width=0.2\linewidth]{./tikz/Bp/out/Bp-step7-mid1.pdf}
    \\
    &\overset{\text{assoc.}}{\Rrightarrow}\quad
    \mathfig[width=0.2\linewidth]{./tikz/Bp/out/Bp-step7-codom.pdf}.
    \label{eq:Bp-step7}
\end{align}

\subsubsection{Step 8: bubble annihilation}

We compute the 3-morphism
\begin{align}
    \mathfig[width=0.35\linewidth]{./tikz/3d/out/shrinked-Bp-unzip2-step8.pdf}.
\end{align}
This splits into
\begin{align}
    &\mathfig[width=0.2\linewidth]{./tikz/Bp/out/Bp-step8-dom.pdf}
    \quad \overset{p \boxtimes p}{\Rrightarrow}\quad
    \mathfig[width=0.2\linewidth]{./tikz/Bp/out/Bp-step8-mid1.pdf}
    \\
    &\overset{\epsilon^{\Cat{A}}}{\Rrightarrow}\quad
    \mathfig[width=0.2\linewidth]{./tikz/Bp/out/Bp-step8-mid2.pdf}
    \quad \overset{s}{\Rrightarrow}\quad
    \mathfig[width=0.2\linewidth]{./tikz/Bp/out/Bp-step8-codom.pdf}.
    \label{eq:Bp-step8}
\end{align}

\subsection{Boundaries on a closed disk}
\label{subsec:2+1d-boundary}

Let us sketch the construction on a closed 2-disk $\mathbb{D}^2$ in the 3-framed plane. %
Each horizontal slice of $\mathbb{D}^2$ is an interval with two boundaries $L$ and $R$, as in Proposition~\ref{prop:1+1d-interval}.
As we move in the positive $y$-direction, the interval opens at the lower pole and closes at the upper one.
This gives a natural \emph{globular} choice of boundary data consisting of two 1-morphisms and two 2-morphisms,
\begin{align}
    L &\colon \nVecC{2} \lto \Cat{C},
    & R &\colon \Cat{C} \lto \nVecC{2}, \\
    b &\colon \Id_{\nVecC{2}} \Longrightarrow R \square L,
    & n &\colon R \square L \Longrightarrow \Id_{\nVecC{2}}.
\end{align}
Here $b$ and $n$ are the \emph{boundary condition changing operators} at the poles.
Their composite gives the vector space $V_{\mathbb{D}^2} \coloneqq (n \odot b)_{\nVecC{1}}(\mathbb{C})$ of the uncut disk.

Any morphisms in $\mathbb{T}_{2+1}$ of the indicated types define a \emph{topological boundary}.
A \emph{gluing boundary} must itself be part of a condensation, since we must be able to undo the cut that produced it.
For instance, the walls $f$ and $g$ of a bulk hole come with the junctions $\gamma,\epsilon$ and the maps $i,r$ that allow us to create and remove the hole.

We perform the first unzip at the interior $\Id_{\Id_{\Id_{\Cat{C}}}}$-colored vertices, keeping the two boundary arcs and the poles fixed.
The squares at the boundary are colored by either $\Id_{\Id_L}$ or $\Id_{\Id_R}$ and mark the cuts on the boundary for the second unzip.
\begin{align}
    \mathfig[width=.90\linewidth]{./tikz/3d/out/globular-disk-unzip1.pdf}
\end{align}

\begin{myremark}[]{}
    For the unzip picture to work, the geometric input have to satisfy some \emph{collar compatibility condition}.
\end{myremark}

Between holes we find a 3-condensation monad $\Cat{A} \coloneqq g \square f$ as before.
On the left we find $M \coloneqq g \square L$ and on the right $N \coloneqq R \square f$.
Since $X \boxtimes Y = Y \square X$, $M$ is a right condensation $\Cat{A}$-module and $N$ a left condensation $\Cat{A}$-module~\cite[Definition 2.3.3.]{gaiotto2025condensationshighercategories}.
Besides \eqref{eq:choice-2cond} on $\Cat{A}$, we choose a 2-condensation on each side independently,
\begin{align}
    G_M \colon \Id_{\nVecC{2}} \lcond M \opcolon F_M,
    \qquad
    G_N \colon \Id_{\nVecC{2}} \lcond N \opcolon F_N.
\end{align}
The upper row below shows a cut in $M$ along the left arc and the lower row a cut in $N$ along the right arc.
Each occurs five times in the disk above.
The dashed line marks the cut at $z=0$, where we insert the pair of saddles
\begin{align}
    s_X \colon \Id_X \Rrightarrow G_X \odot F_X,
    \qquad
    p_X \colon G_X \odot F_X \Rrightarrow \Id_X,
    \qquad X \in \{M,N\}.
\end{align}
The equality in each row expresses $p_X \circ s_X = \Id_{\Id_X}$.
We then perform the second unzip by pushing $s_X$ to $z=-\infty$ and $p_X$ to $z=+\infty$.
\begin{align}
    \mathfig[width=.98\linewidth]{./tikz/3d/out/globular-disk-boundary-2cond.pdf}
\end{align}
Reading the last column in the positive $y$-direction gives $X \xRightarrow{F_X} \Id_{\nVecC{2}} \xRightarrow{G_X} X$.
Thus the dotted ends of each site carry $G_X$ on incoming strips and $F_X$ on outgoing strips.

Including the bulk cuts with $G_{\Cat{A}}=G$ and $F_{\Cat{A}}=F$, we obtain the following sites.
\begin{align}
    \mathfig[width=.70\linewidth]{./tikz/3d/out/globular-disk-unzip2.pdf}
\end{align}
Each of the eighteen components contributes one local vector space to the tensor product $\mathcal{H}_{\mathbb{D}^2}$.
On the two arcs the actions $\rho_M,\rho_N$ and coactions $\delta_M,\delta_N$ replace $\mu$ and $\Delta$.
At the poles we compose $b$ and $n$ with the adjacent seams,
\begin{align}
    b_1 = (\Id_R \square \gamma \square \Id_L) \odot b,
    \qquad
    n_1 = n \odot (\Id_R \square \epsilon \square \Id_L).
\end{align}
We construct the boundary plaquette projector in the same way as \eqref{eq:plaquette-unzip2}; join the sites along the dotted ends, close and reopen the hole, and detach the sites as in the bulk. 

Let $i_{\mathbb{D}^2} \colon V_{\mathbb{D}^2} \lto \mathcal{H}_{\mathbb{D}^2}$ perform both unzips and $r_{\mathbb{D}^2}$ glue the pieces back in reverse order.
Using $p_X \circ s_X = \Id_{\Id_X}$ and $r \circ i = \Id_{\Id_{\Id_{\Cat{C}}}}$ to cancel successive cuts and gluings, we obtain
\begin{align}
    r_{\mathbb{D}^2} \circ i_{\mathbb{D}^2} = \Id_{V_{\mathbb{D}^2}},
    \qquad
    P_{\mathbb{D}^2} \coloneqq \prod_p B_p = i_{\mathbb{D}^2} \circ r_{\mathbb{D}^2},
\end{align}
where the product includes the boundary plaquettes.
Since the condensate of an idempotent in $\nVecC{1}$ is its image~\eqref{eq:projector-splitting}, the ground state space is that of the uncut disk,
\begin{align}
    \im P_{\mathbb{D}^2} \cong V_{\mathbb{D}^2},
    \qquad
    \mathrm{GSD}(\mathbb{D}^2) = \dim_{\mathbb{C}} (n \odot b)_{\nVecC{1}}(\mathbb{C}).
    \label{eq:2+1d-disk-gsd}
\end{align}

For a multifusion category $\Cat{A}$, take the Levin--Wen 3-condensation~\eqref{eq:3cond-framed}.
The \emph{Dirichlet boundary} uses the bulk walls $L=f$ and $R=g$.
In the free-forgetful ambidextrous adjunction $f \dashv g \dashv f$, the unit of $f \dashv g$ is $(\mhyphen) \otimes_{\mathbb{C}} 1_{\Cat{A}}$ and the counit of $g \dashv f$ is $\Hom{\Cat{A}}(1_{\Cat{A}},\mhyphen)$.
Indeed, the unit constraints for $\otimes_{\Cat{A}}$ give the counit constraints for $\Delta_{\Cat{A}}$ by adjunction (Lemma~\ref{lem:biadj-multifus}).
Then \eqref{eq:2+1d-disk-gsd} gives $V_{\mathbb{D}^2} \cong \End_{\Cat{A}}(1_{\Cat{A}})$. If $\Cat{A}$ is fusion, then the ground state degeneracy is $1$.

\documentclass[../main]{subfiles}

\ifSubfilesClassLoaded{%
    \usepackage{xr}
    \externaldocument[main-][nocite]{../out/main}[../../out/main.pdf]
    \newcommand{\maindocref}[1]{\ref{main-#1}}
    \newcommand{\maindoceqref}[1]{\eqref{main-#1}}
}{}

\begin{document}

\providecommand{\maindocref}[1]{\ref{#1}}
\providecommand{\maindoceqref}[1]{\eqref{#1}}

\section{%
Condensations data of the Levin--Wen Model}
\label{sec:Levin-Wen}

In Section~\maindocref{sec:2+1d} we constructed a lattice model from two condensations, and we expressed its plaquette term $B_p$ through the generalized $F$-symbols of the condensation algebra $\Cat{A}$.
There the two condensations were arbitrary.
In this section we make them explicit for the most familiar class of examples, in which $\Cat{A}$ is a multifusion category, and we compute $B_p$ as a linear map.
The result is a version of the Levin--Wen model~\cite{LevinWen2004} which does not need any pivotal structure, and which agrees with the usual one when $\Cat{A}$ is pivotal.

Let us fix a multifusion category $\Cat{A}$ over $\mathbb{C}$, i.e. a finite semisimple rigid linear monoidal category.%
\footnote{
    This is an $\mathbb{E}_1$-algebra object in $\nVecC{2} \coloneqq \Sigma \VEC{\mathbb{C}}^{\text{fin}}$.
    Those who prefer the presentable setting may take the Ind-completion of $\Cat{A}$ to obtain $\Ind(\Cat{A}) \in \Obj{\Alg_{\mathbb{E}_1} (\nPrC{1})}$.
}
The input of the construction consists of the two condensations
\begin{align}
    \nVecC{2} \lcond \RMod_{\Cat{A}} (\nVecC{2})
    \qquad \text{and} \qquad
    \nVecC{1} \lcond \Cat{A}.
\end{align}
The first one is built from the tensor product of $\Cat{A}$ and from its right adjoint, which is the comultiplication $\Delta_{\Cat{A}}$.
The second one is the choice of a generator $g$ of $\Cat{A}$, i.e. of an object which contains every simple object at least once.
Both condensations are unital in the sense of Definition~\maindocref{def:separable-adjunction}, and they are the case $d=2$ of the sequence of generators described in Section~\maindocref{subsec:gauging-viewpoint}.

We proceed in three steps.
In Sections~\ref{subsec:LW-algebra}-\ref{subsec:LW-2cond} we write down all the data of the two condensations.
In particular, the coassociator and the Frobeniusators of $\Cat{A}$ are obtained from its associator.
We then insert these data into the eight steps of Section~\maindocref{sec:Bp-general}.
This gives the generalized $F$-symbols (Section~\ref{subsec:LW-generalized-symbols}) and the plaquette term for an arbitrary generator $g$ (Section~\ref{subsec:Bp-fusion}).
The latter looks complicated at first, but in Section~\ref{subsec:LW-loop-insertion} we bring it to a familiar form: $B_p$ inserts a loop labelled by a simple object $b$ into the plaquette, fuses it with the six edges around $p$, and sums over $b$ with the weight $d_b^+ / \dim (\Cat{A})$ (Theorem~\ref{thm:Bp-multifus-simple}).

Finally, we choose $g$ to be the direct sum of all the simple objects.
The matrix elements of $B_p$ are then given by six ordinary $F$-symbols, together with two coefficients which keep track of the duals; this is the framed Levin--Wen model of Section~\ref{subsec:LevinWen}.
In Section~\ref{sec:LW-pivotal-comparison} we compare it with the usual Levin--Wen model, and we show that for a pivotal $\Cat{A}$ the two plaquette terms agree site by site (Theorem~\ref{thm:LW-sitewise-intertwiner}).

\subsection{Multifusion category as a unital condensation algebra}
\label{subsec:LW-algebra}

A multifusion category $\Cat{A}$ is a unital \hyperref[def:cond-monad]{2-condensation algebra} in $\mathbb{T}_{2}$, and its condensate is a \hyperref[def:separable-adjunction]{separable adjunction}.
In this subsection, we identify the concrete data of commuting condensation cubes of $\Cat{A}$.

Since $\Cat{A}$ is rigid and finite semisimple, the tensor product $\otimes_{\Cat{A}} \colon \Cat{A} \boxtimes \Cat{A} \lto \Cat{A}$ has an $\Cat{A}$-bilinear right adjoint
\footnote{
    $\btr \colon \Cat{A} \boxtimes (\Cat{A} \boxtimes \Cat{A})\lto \Cat{A} \boxtimes \Cat{A},\, x \boxtimes (a \boxtimes b) \lmto (x \otimes a) \boxtimes b$ 
    and
    $\btl \colon (\Cat{A} \boxtimes \Cat{A}) \boxtimes \Cat{A} \lto \Cat{A} \boxtimes \Cat{A},\, (a \boxtimes b) \boxtimes y \lmto a \boxtimes (b \otimes y)$.
    Note that $\btr = \otimes_{\Cat{A}} \boxtimes \Id_{\Cat{A}}$ and $\btl = \Id_{\Cat{A}} \boxtimes \otimes_{\Cat{A}}$.
}
\begin{align}
    \Delta_{\Cat{A}} \colon \Cat{A} &\lto \Cat{A} \boxtimes \Cat{A}, \\
    x &\lmto x \btr \iHom{\Cat{A}} (1_{\Cat{A}},\, 1_{\Cat{A}}). \label{def:Delta-A}
\end{align}
Indeed, by definition of the canonical algebra, $\Delta_{\Cat{A}} (x) \simeq \iHom{\Cat{A}} (1_{\Cat{A}},\, x) \simeq \iHom{\Cat{A}} (1_{\Cat{A}},\, 1_{\Cat{A}}) \btl x \simeq \Delta_{\Cat{A}} (1_{\Cat{A}}) \btl x$ holds. i.e. $\Delta_{\Cat{A}}$ is $\Cat{A}$-bilinear.
More explicitly, we can compute
\begin{align}
    \Delta_{\Cat{A}} (x) = \bigoplus_{a \in \Simp(\Cat{A})} (x \otimes a^*) \boxtimes a
\end{align}
by the coend formula of the canonical algebra $\iHom{\Cat{A}}(1_{\Cat{A}},\, 1_{\Cat{A}})$.

The counit of adjunction $\epsilon^{\Cat{A}} \colon \otimes_{\Cat{A}} \odot \Delta_{\Cat{A}} \Longrightarrow \Id_{\Cat{A}}$ is given by
\begin{align}
    \epsilon^{\Cat{A}} 
    = \left\{\, \bigoplus_{a \in \Simp(\Cat{A})} x \otimes a^* \otimes a \xrightarrow{\sum_a (\Id_x \otimes \lev_a) \circ \pi_a} x \,\right\}_{x \in \Obj{\Cat{A}}}.
    \label{def:epsilon-A}
\end{align}
The unit of adjunction $\eta_{\Cat{A}} \colon \Id_{\Cat{A} \boxtimes \Cat{A}} \Longrightarrow \Delta_{\Cat{A}} \odot \otimes_{\Cat{A}}$ is given by
\begin{align}
    \eta^{\Cat{A}} 
    = \left\{\, x \boxtimes a \xrightarrow{\Id_x \otimes \lcoev_{a} \boxtimes \Id_a} x \otimes a \otimes a^* \boxtimes a \overset{\iota_a}{\hookrightarrow} \bigoplus_{b \in \Simp(\Cat{A})} x \otimes a \otimes b^* \boxtimes b \,\right\}_{x \in \Obj{\Cat{A}},\, a \in \Simp(\Cat{A})}. \label{def:eta-A}
\end{align}
The general form of the unit is given by the canonical injection $\iota^y_{a;\, \mu} \in \Hom{\Cat{A}} (a,\, y)$ and projection $\pi^y_{a;\, \mu} \in \Hom{\Cat{A}} (y,\, a)$ of the direct sum $y \cong \bigoplus_{a \in \Simp(\Cat{A})} \Hom{\Cat{A}} (a,\, y) \otimes_{\mathbb{C}} a$:
\begin{align}
    \label{eq:unit-general}
    \eta^{\Cat{A}}_{x \boxtimes y} 
    &= \sum_{a \in \Simp(\Cat{A})} \sum_{\mu = 1}^{\dim_{\mathbb{C}} \Hom{\Cat{A}} (a,\, y)} \\ 
    &\qquad \iota_a \circ \Bigl(\bigl((\Id_x \otimes_{\Cat{A}} \iota^y_{a;\, \mu} \otimes_{\Cat{A}} \Id_{a^*}) \circ (\Id_x \otimes_{\Cat{A}} \lcoev_a)\bigr) \boxtimes \pi^y_{a;\, \mu} \Bigr).
\end{align}
Here $\iota_a \colon (x \otimes_{\Cat{A}} y) \otimes_{\Cat{A}} a^* \boxtimes a \hookrightarrow \bigoplus_{b} (x \otimes_{\Cat{A}} y) \otimes_{\Cat{A}} b^* \boxtimes b$ is the canonical injection into the $a$-factor.
We abbreviated the associators and unitors for simplicity.

The graphical calculus of the counit and unit are ``cap'' and ``saddle'' like diagrams:
\begin{align}
    \mathfig[width=.25\linewidth]{./tikz/Bp/out/epsilon.pdf},
    \quad
    \mathfig[width=.4\linewidth]{./tikz/Bp/out/eta.pdf}
\end{align}
They satisfy the zig-zag identities:
\begin{align}
    (\Id_{\Delta_{\Cat{A}}} \odot \epsilon^{\Cat{A}}) \circ (\eta^{\Cat{A}} \odot \Id_{\Delta_{\Cat{A}}}) 
    &
    = \mathfig[width=.3\linewidth]{./tikz/Bp/out/zigzag-r.pdf} 
    = \mathfig[width=.2\linewidth]{./tikz/Bp/out/id_Delta.pdf} \\
    &= \Id_{\Delta_{\Cat{A}}}, \label{eq:zigzag-r}
    \\
    (\epsilon^{\Cat{A}} \odot \Id_{\otimes_{\Cat{A}}}) \circ (\Id_{\otimes_{\Cat{A}}} \odot \eta^{\Cat{A}}) 
    &
    = \mathfig[width=.3\linewidth]{./tikz/Bp/out/zigzag-l.pdf} 
    = \mathfig[width=.2\linewidth]{./tikz/Bp/out/id_otimes.pdf} \\
    &= \Id_{\otimes_{\Cat{A}}}. \label{eq:zigzag-l}
\end{align}

Since $\mathbb{C}$ has characteristic $0$, the adjunction $\otimes_{\Cat{A}} \dashv \Delta_{\Cat{A}}$ is a \hyperref[def:separable-adjunction]{separable adjunction}.
In other words, there exists a \hyperref[def:cond-monad]{1-dimensional commuting condensation cube}
\begin{align}
    \otimes_{\Cat{A}} \colon \Cat{A} \boxtimes \Cat{A} \lcond \Cat{A} \opcolon \Delta_{\Cat{A}}.
\end{align}
We can show what the concrete data of this 2-condensation is.
Since $\Cat{A}$ is locally finite and semisimple, there exists an isomorphism $\psi_x \colon x \xrightarrow{\cong} x^{**}$ for each $x \in \Obj{\Cat{A}}$~\cite[Proposition 4.8.1.]{etingof2015tensor}.
If $\Cat{A}$ is fusion\footnote{\emph{Not necessarily pivotal}.}, 
the section $\gamma^{\Cat{A}} \colon \Id_{\Cat{A}} \Longrightarrow \otimes_{\Cat{A}} \odot \Delta_{\Cat{A}}$ is given as follows:
\begin{align}
    \label{constr:3cond-2sec}
    \gamma^{\Cat{A}}{}_x \coloneqq \frac{1}{\dim(\Cat{A})} \sum_{a \in \Simp(\Cat{A})} d^+_a\, \iota_a \circ \Bigl(\Id_x \otimes \bigl( (\Id_{a^*} \otimes \psi_a^{-1}) \circ \lcoev_{a^*} \bigr)\Bigr)
\end{align}
for each $x \in \Obj{\Cat{A}}$, where
\begin{align}
    \label{eq:normalization-factor-of-gamma}
    d^+_a \coloneqq \lev_{a^*} \circ (\psi_a \otimes \Id_{a^{*}}) \circ \lcoev_a \in \End_{\Cat{A}} (1_{\Cat{A}}) \cong \mathbb{C}.
\end{align}
Here $\dim(\Cat{A}) \coloneqq \sum_{a \in \Simp(\Cat{A})} d^+_a d^-_a$ with
$d^-_a \coloneqq \lev_a \circ (\Id_{a^*} \otimes \psi_a^{-1}) \circ \lcoev_{a^*}$ is the global dimension,
which is non-zero because $\mathbb{C}$ has characteristic $0$~\cite[Theorem~2.3]{EtingofNikschychOstrik2002}.
The equation \eqref{constr:3cond-2sec} is independent of the choice of isomorphisms $\bigl\{\, \psi_a \colon a \xrightarrow{\cong} a^{**} \,\bigr\}_{a \in \Simp(\Cat{A})}$.

Actually, 
\begin{align}
    &(\epsilon^{\Cat{A}} \circ \gamma^{\Cat{A}})_x \\
    &= \frac{1}{\dim(\Cat{A})} \sum_{a,\, b \in \Simp(\Cat{A})} d^+_b \, (\Id_x \otimes \lev_a) \circ (\pi_a \circ \iota_b) \circ \Bigl(\Id_x \otimes \bigl( (\Id_{b^*} \otimes \psi_b^{-1}) \circ \lcoev_{b^*} \bigr)\Bigr) \\
    &= \frac{1}{\dim(\Cat{A})} \sum_{a \in \Simp(\Cat{A})} d^+_a\, (\Id_x \otimes \lev_a) \circ \Bigl(\Id_x \otimes \bigl( (\Id_{a^*} \otimes \psi_a^{-1}) \circ \lcoev_{a^*} \bigr)\Bigr) \\
    &= \Id_x \otimes \left(\frac{1}{\dim(\Cat{A})} \sum_{a \in \Simp(\Cat{A})} d^+_a\, \bigl( \lev_a \circ (\Id_{a^*} \otimes \psi_a^{-1}) \circ \lcoev_{a^*} \bigr) \right) \\
    &= \Id_x
\end{align}
holds for each $x \in \Obj{\Cat{A}}$.
Moreover, $\gamma^{\Cat{A}}$ is an $\Cat{A}$-bilinear natural transformation.
It is straightforward to extend the construction \eqref{constr:3cond-2sec} for $\Cat{A}$ multifusion; see Corollary~\ref{col:LW-cond-bilinear} and~\ref{col:LW-cond-multifus} below.

\begin{myremark}[label=rem:spherical-factor]{}
    If $\Cat{A}$ is spherical fusion, we can canonically choose $\psi_a$ as its pivotal structure. In this case, the normalization factor \eqref{eq:normalization-factor-of-gamma} is nothing more than a quantum dimension $d_a$.
\end{myremark}

The right adjoint $\Delta_{\Cat{A}}$ satisfies a categorified coassociativity:
\begin{align}
    c^{\Cat{A}} \colon (\Id_{\Cat{A}} \boxtimes \Delta_{\Cat{A}}) \odot \Delta_{\Cat{A}} \xrightarrow{\simeq} (\Delta_{\Cat{A}} \boxtimes \Id_{\Cat{A}}) \odot \Delta_{\Cat{A}}.
\end{align}

\begin{mylem}[label=lem:coassoc-adjunction]{}
    There exists right adjoints
    \begin{align}
        \otimes_{\Cat{A}} \odot (\otimes_{\Cat{A}} \boxtimes \Id_{\Cat{A}}) &\dashv (\Delta_{\Cat{A}} \boxtimes \Id_{\Cat{A}}) \odot \Delta_{\Cat{A}}, \\
        \otimes_{\Cat{A}} \odot (\Id_{\Cat{A}} \boxtimes \otimes_{\Cat{A}}) &\dashv (\Id_{\Cat{A}} \boxtimes \Delta_{\Cat{A}}) \odot \Delta_{\Cat{A}}.
    \end{align}
\end{mylem}

\begin{proof}
    The counit of the adjunction $\otimes_{\Cat{A}} \odot (\otimes_{\Cat{A}} \boxtimes \Id_{\Cat{A}}) \dashv (\Delta_{\Cat{A}} \boxtimes \Id_{\Cat{A}}) \odot \Delta_{\Cat{A}}$ is given by
    \begin{align}
        \epsilon_1
        &\coloneqq \epsilon^{\Cat{A}} \circ \bigl(\Id_{\otimes_{\Cat{A}}} \odot (\epsilon^{\Cat{A}} \boxtimes \Id_{\Cat{A}})\odot \Id_{\Delta_{\Cat{A}}}\bigr) 
        \\
        &= \mathfig[width=.4\linewidth]{./tikz/Bp/out/epsilon_1.pdf} \\
        &\colon \otimes_{\Cat{A}} \odot (\otimes_{\Cat{A}} \boxtimes \Id_{\Cat{A}}) \odot (\Delta_{\Cat{A}} \boxtimes \Id_{\Cat{A}}) \odot \Delta_{\Cat{A}} 
        \Longrightarrow \Id_{\Cat{A}}.
        \label{eq:epsilon_1}
    \end{align}
    The unit is
    \begin{align}
        \eta_1
        &\coloneqq \bigl( (\Id_{\Delta_{\Cat{A}}} \boxtimes \Id_{\Id_{\Cat{A}}}) \odot \eta^{\Cat{A}} \odot (\Id_{\otimes_{\Cat{A}}} \boxtimes \Id_{\Id_{\Cat{A}}})\bigr) \circ (\eta^{\Cat{A}} \boxtimes \Id_{\Id_{\Cat{A}}})
        \\
        &= \mathfig[width=.4\linewidth]{./tikz/Bp/out/eta_1.pdf} \\
        &\colon \Id_{\Cat{A}^{\boxtimes 3}} \Longrightarrow (\Delta_{\Cat{A}} \boxtimes \Id_{\Cat{A}}) \odot \Delta_{\Cat{A}} \odot \otimes_{\Cat{A}} \odot (\otimes_{\Cat{A}} \boxtimes \Id_{\Cat{A}}).
        \label{eq:eta_1}
    \end{align}
    By the zigzag identities \eqref{eq:zigzag-r}, \eqref{eq:zigzag-l} of the adjunction $\otimes_{\Cat{A}} \dashv \Delta_{\Cat{A}}$, $\epsilon_1$ and $\eta_1$ themselves satisfy the zigzag identity.

    The counit and unit of the adjunction $\otimes_{\Cat{A}} \odot (\Id_{\Cat{A}} \boxtimes \otimes_{\Cat{A}}) \dashv (\Id_{\Cat{A}} \boxtimes \Delta_{\Cat{A}}) \odot \Delta_{\Cat{A}}$ are similarly obtained by flipping the $x$-direction:
    \begin{align}
        \epsilon_2
        &\coloneqq \epsilon^{\Cat{A}} \circ \bigl(\Id_{\otimes_{\Cat{A}}} \odot (\Id_{\Cat{A}} \boxtimes \epsilon^{\Cat{A}})\odot \Id_{\Delta_{\Cat{A}}}\bigr) 
        \\
        &\colon \otimes_{\Cat{A}} \odot (\Id_{\Cat{A}} \boxtimes \otimes_{\Cat{A}}) \odot (\Id_{\Cat{A}} \boxtimes \Delta_{\Cat{A}}) \odot \Delta_{\Cat{A}} 
        \Longrightarrow \Id_{\Cat{A}}.\label{eq:epsilon_2}
        ,
        \\
        \eta_2
        &\coloneqq \bigl( (\Id_{\Id_{\Cat{A}}} \boxtimes \Id_{\Delta_{\Cat{A}}}) \odot \eta^{\Cat{A}} \odot (\Id_{\Id_{\Cat{A}}}) \boxtimes \Id_{\otimes_{\Cat{A}}}\bigr) \circ (\Id_{\Id_{\Cat{A}}} \boxtimes \eta^{\Cat{A}}) \\
        &\colon \Id_{\Cat{A}^{\boxtimes 3}} \Longrightarrow(\Id_{\Cat{A}} \boxtimes \Delta_{\Cat{A}}) \odot \Delta_{\Cat{A}} \odot \otimes_{\Cat{A}} \odot (\Id_{\Cat{A}} \boxtimes \otimes_{\Cat{A}}).\label{eq:eta_2}
    \end{align}
\end{proof}

The natural isomorphism $c^{\Cat{A}}$ is explicitly given by the mate construction of the associator $a^{\Cat{A}} \colon \otimes_{\Cat{A}} \odot (\otimes_{\Cat{A}} \boxtimes \Id_{\Cat{A}}) \Longrightarrow \otimes_{\Cat{A}} \odot (\Id_{\Cat{A}} \boxtimes \otimes_{\Cat{A}})$:
\begin{align}
    \label{eq:coassoc-multifus}
    c^{\Cat{A}} \colon &(\Id_{\Cat{A}} \boxtimes \Delta_{\Cat{A}}) \odot \Delta_{\Cat{A}} 
    \\
    &\overset{\eta_1 \odot \Id}{\Longrightarrow} 
    (\Delta_{\Cat{A}} \boxtimes \Id_{\Cat{A}}) \odot \Delta_{\Cat{A}} \odot \bigl(\otimes_{\Cat{A}} \odot (\otimes_{\Cat{A}} \boxtimes \Id_{\Cat{A}}) \bigr) \odot (\Id_{\Cat{A}} \boxtimes \Delta_{\Cat{A}}) \odot \Delta_{\Cat{A}} 
    \\
    &\overset{\Id \odot a^{\Cat{A}} \odot \Id}{\Longrightarrow}
    (\Delta_{\Cat{A}} \boxtimes \Id_{\Cat{A}}) \odot \Delta_{\Cat{A}} \odot \bigl(\otimes_{\Cat{A}} \odot (\Id_{\Cat{A}} \boxtimes \otimes_{\Cat{A}}) \odot (\Id_{\Cat{A}} \boxtimes \Delta_{\Cat{A}}) \odot \Delta_{\Cat{A}} \bigr)
    \\
    &\overset{\Id \odot \epsilon_2}{\Longrightarrow}
    (\Delta_{\Cat{A}} \boxtimes \Id_{\Cat{A}}) \odot \Delta_{\Cat{A}}.
\end{align}
The inverse of $c^{\Cat{A}}$ is given by
\begin{align}
    \label{eq:cinv-multifus}
    (c^{\Cat{A}})^{-1} \colon
    &(\Delta_{\Cat{A}} \boxtimes \Id_{\Cat{A}}) \odot \Delta_{\Cat{A}} 
    \\
    &\overset{\eta_2 \odot \Id}{\Longrightarrow} 
    (\Id_{\Cat{A}} \boxtimes \Delta_{\Cat{A}}) \odot \Delta_{\Cat{A}} \odot \bigl(\otimes_{\Cat{A}} \odot (\Id_{\Cat{A}} \boxtimes \otimes_{\Cat{A}}) \bigr) \odot (\Delta_{\Cat{A}} \boxtimes \Id_{\Cat{A}}) \odot \Delta_{\Cat{A}} 
    \\
    &\overset{\Id \odot (a^{\Cat{A}})^{-1} \odot \Id}{\Longrightarrow}
    (\Id_{\Cat{A}} \boxtimes \Delta_{\Cat{A}}) \odot \Delta_{\Cat{A}} \odot \bigl(\otimes_{\Cat{A}} \odot (\otimes_{\Cat{A}} \boxtimes \Id_{\Cat{A}}) \odot (\Delta_{\Cat{A}} \boxtimes \Id_{\Cat{A}}) \odot \Delta_{\Cat{A}} \bigr)
    \\
    &\overset{\Id \odot \epsilon_1}{\Longrightarrow}
    (\Id_{\Cat{A}} \boxtimes \Delta_{\Cat{A}}) \odot \Delta_{\Cat{A}}.
\end{align}

Note that the right $\Cat{A}$-linearity of the right adjoint $\Delta_{\Cat{A}}$ provides a natural isomorphism
\begin{align}
    \phi^{\Cat{A}}_r \colon (\Id_{\Cat{A}} \boxtimes \otimes_{\Cat{A}}) \odot (\Delta_{\Cat{A}} \boxtimes \Id_{\Cat{A}}) \overset{\simeq}{\Longrightarrow} \Delta_{\Cat{A}} \odot \otimes_{\Cat{A}},
\end{align}
and the left $\Cat{A}$-linearity gives a natural isomorphism
\begin{align}
    \phi^{\Cat{A}}_l \colon (\otimes_{\Cat{A}} \boxtimes \Id_{\Cat{A}}) \odot (\Id_{\Cat{A}} \boxtimes \Delta_{\Cat{A}}) \overset{\simeq}{\Longrightarrow} \Delta_{\Cat{A}} \odot \otimes_{\Cat{A}}.
\end{align}
The invertible 2-morphisms $\phi_r,\, \phi_l$ are exactly categorified Frobenius laws of $\Cat{A}$, which are called \emph{right} and \emph{left Frobeniusator}, respectively~\cite[Definition 3.7.]{BDSV2015modular}.
The right Frobeniusator is explicitly given by the mate construction of the associator:
\begin{align}
    \label{eq:rFrob-multifus}
    \phi^{\Cat{A}}_r
    &\colon 
    (\Id_{\Cat{A}} \boxtimes \otimes_{\Cat{A}}) \odot (\Delta_{\Cat{A}} \boxtimes \Id_{\Cat{A}}) \\
    &\overset{\eta^{\Cat{A}} \odot \Id}{\Longrightarrow}
    \Delta_{\Cat{A}} \odot \bigl(\otimes_{\Cat{A}} \odot (\Id_{\Cat{A}} \boxtimes \otimes_{\Cat{A}})\bigr) \odot (\Delta_{\Cat{A}} \boxtimes \Id_{\Cat{A}}) 
    \\
    &\overset{\Id_{\Delta_{\Cat{A}}} \odot (a^{\Cat{A}})^{-1} \odot \Id_{\Delta_{\Cat{A}} \boxtimes \Id_{\Cat{A}}}}{\Longrightarrow}
    \Delta_{\Cat{A}} \odot \otimes_{\Cat{A}} \odot \bigl((\otimes_{\Cat{A}} \boxtimes \Id_{\Cat{A}}) \odot (\Delta_{\Cat{A}} \boxtimes \Id_{\Cat{A}})\bigr) 
    \\
    &\overset{\Id_{\Delta_{\Cat{A}} \odot \otimes_{\Cat{A}}} \odot (\epsilon^{\Cat{A}} \boxtimes \Id_{\Id_{\Cat{A}}})}{\Longrightarrow}
    \Delta_{\Cat{A}} \odot \otimes_{\Cat{A}}.
\end{align}
Since $\Cat{A}$ is rigid, $\phi^{\Cat{A}}_r$ admits the inverse.
For each $y \in \Obj{\Cat{A}}$, we define right evaluation and coevaluation by using the isomorphism $\psi_y \colon y \xrightarrow{\simeq} y^{**}$:
\begin{align}
    \rev_y &\colon y \otimes_{\Cat{A}} y^* \xrightarrow{\psi_y \otimes \Id_{y^*}} y^{**} \otimes y^* \xrightarrow{\lev_{y^*}} 1_{\Cat{A}}, \\
    \rcoev_y &\colon 1_{\Cat{A}} \xrightarrow{\lcoev_{y^*}} y^* \otimes_{\Cat{A}} y^{**} \xrightarrow{\Id_{y^*} \otimes \psi_y^{-1}} y^* \otimes y
\end{align}
Under these notations, the inverse of $\phi^{\Cat{A}}_r$ is explicitly given by
\begin{align}
    (\phi^{\Cat{A}}_r)^{-1}_{x,\, y}
    \colon \Delta_{\Cat{A}} (x \otimes_{\Cat{A}} y)&
    \\
    \xrightarrow{(\Id_{\Cat{A}} \boxtimes \otimes_{\Cat{A}})(\Id_{\Delta_{\Cat{A}} (x \otimes y)} \boxtimes \rcoev_y)}
    &\Id_{\Cat{A}} \boxtimes \otimes_{\Cat{A}} \Bigl( \Id_{\Cat{A}^{\boxtimes 2}} \boxtimes \otimes_{\Cat{A}} \bigl(\Delta_{\Cat{A}}(x \otimes_{\Cat{A}} y) \boxtimes y^* \boxtimes y \bigr) \Bigr)
    \\
    \xrightarrow{\Id_{\Id_{\Cat{A}}} \boxtimes (a^{\Cat{A}})^{-1}}
    &
    \Id_{\Cat{A}} \boxtimes \otimes_{\Cat{A}} \Bigl( \Id_{\Cat{A}} \boxtimes \otimes_{\Cat{A}} \boxtimes \Id_{\Cat{A}} \bigl(\Delta_{\Cat{A}} \boxtimes \Id_{\Cat{A}} \boxtimes \Id_{\Cat{A}} ((x \otimes_{\Cat{A}} y) \boxtimes y^* \boxtimes y) \bigr) \Bigr)
    \\
    \xrightarrow{(\Id_{\Cat{A}} \boxtimes \otimes_{\Cat{A}})\bigl((\phi^{\Cat{A}}_r)_{x \otimes y,\, y^*} \boxtimes \Id_y\bigr)}
    &\Id_{\Cat{A}} \boxtimes \otimes_{\Cat{A}} \Bigl( \Delta_{\Cat{A}}\bigl((x \otimes_{\Cat{A}} y) \otimes_{\Cat{A}} y^* \bigr) \boxtimes y \Bigr)
    \\
    \xrightarrow{(\Id_{\Cat{A}} \boxtimes \otimes_{\Cat{A}})\bigl(\Delta_{\Cat{A}}(a^{\Cat{A}}_{x,y,y^*}) \boxtimes \Id_y\bigr)}
    &\Id_{\Cat{A}} \boxtimes \otimes_{\Cat{A}} \Bigl( \Delta_{\Cat{A}}\bigl(x \otimes_{\Cat{A}} (y \otimes_{\Cat{A}} y^*) \bigr) \boxtimes y \Bigr)
    \\
    \xrightarrow{(\Id_{\Cat{A}} \boxtimes \otimes_{\Cat{A}})\bigl(\Delta_{\Cat{A}}(\Id_x \otimes_{\Cat{A}} \rev_y) \boxtimes \Id_y\bigr)}
    &\Id_{\Cat{A}} \boxtimes \otimes_{\Cat{A}} \bigl( \Delta_{\Cat{A}}(x) \boxtimes y \bigr)
    \\
    &= \Id_{\Cat{A}} \boxtimes \otimes_{\Cat{A}} \bigl( \Delta_{\Cat{A}} \boxtimes \Id_{\Cat{A}} (x \boxtimes y) \bigr).
    \label{eq:rFinv-multifus}
\end{align}
These natural isomorphisms constitutes the 2-dimensional commuting condensation cube.

Since the ambient category $\mathbb{T}_2$ is a 2-category, the 3-dimensional condensation cube is just a commutativity (i.e. equiality) of the diagram 
and all the $k > 3$-dimensional cubes collapse.
The 3-dimensional cube is exactly the pentagon identities of the associator $a^{\Cat{A}}$, coassociator $c^{\Cat{A}}$, and right / left Frobeniusators $\phi^{\Cat{A}}_r,\, \phi^{\Cat{A}}_l$.

\subsection{The 3-condensation}

Under the equivalence $\nVecC{2} \simeq \End_{\mathbb{T}_3} (\nVecC{2})$, we can regard the unital 2-condensation algebra $\Cat{A}$ in $\nVecC{2}$ as a \hyperref[def:cond-monad]{condensation monad} $\Cat{A} \in \Obj{\End_{\mathbb{T}_{3}} (\nVecC{2})}$ in $\mathbb{T}_3$.
We can split this condensation monad into a unital 3-condensation in $\nVecC{3}$
\begin{align}
    \Left{U} \colon \nVecC{2} \lcond \RMod_{\Cat{A}} (\nVecC{2}) \opcolon U,
\end{align}
which derives from a free-forgetful adjunction $\Left{U} \dashv U$.
The free module functor $\Left{U} \coloneqq (\mhyphen) \boxtimes \Cat{A}$ is the image of the Eilenberg-Moore functor $\mathrm{EM}(\Cat{A})$; see Remark~\ref{rem:Tannakian}.
If you choose $\mathbb{T}_3$ as $\nKarCatC{2}$, the you should use $\Sigma_{\text{Cau}}(\Cat{A})$ instead of $\mathrm{EM}(\Cat{A})$; see Remark~\ref{rem:Tannakian-KarCat}.

Explicitly, we obtain each data of the 3-condensation as follows:
\begin{itemize}
    \item The counit of free-forgetful adjunction
    \begin{align}
        \epsilon 
        &\coloneqq \Bigl\{ \Cat{M} \boxtimes \Cat{A} \xrightarrow{\btl_{\Cat{M}}} \Cat{M} \Bigr\}_{(\Cat{M};\, \btl_{\Cat{M}}) \in \Obj{\RMod_{\Cat{A}} (\nVecC{2})}} \\
        &\qquad \colon \Left{U} \square U \Longrightarrow \Id_{\RMod_{\Cat{A}}(\nVecC{2})}.
    \end{align}
    \item A 2-morphism in $\mathbb{T}_3$;
    \begin{align}
        \gamma 
        &\coloneqq \footnotesize \Bigl\{ \Cat{M} \xrightarrow{\Id_{\Cat{M}} \boxtimes 1_{\Cat{A}}} \Cat{M} \boxtimes \Cat{A} \xrightarrow{\Id_{\Cat{M}} \boxtimes \Delta_{\Cat{A}}} \Cat{M} \boxtimes \Cat{A}^{\boxtimes 2} \xrightarrow{\btl_{\mathcal{M}} \boxtimes \Id_{\Cat{A}}} \Cat{M} \boxtimes \Cat{A}  \Bigr\}_{(\Cat{M};\,\btl_{\mathcal{M}})}
        \\
        &\qquad \colon \Id_{\RMod_{\Cat{A}}(\nVecC{2})} \Longrightarrow \Left{U} \square U.
    \end{align}
    \item A 3-morphism in $\mathbb{T}_3$;
    \begin{align}
        r 
        &\coloneqq \left\{ \mathfig[width=.75\linewidth]{./tikz/multifus/out/3cond-r.pdf} \right\}_{(\mathcal{M};\, \btl_{\Cat{M}})}
        \\
        &\qquad \colon \epsilon \odot \gamma \Rrightarrow \Id_{\Id_{\RMod_{\Cat{A}}(\nVecC{2})}}.
    \end{align}
    Here, the natural isomorphisms $\btl \odot (\Id_{\Cat{M}} \boxtimes 1_{\Cat{A}}) \overset{\simeq}{\Rightarrow} \Id_{\Cat{M}}$ and $\btl \odot (\btl \boxtimes \Id_{\mathcal{A}}) \overset{\simeq}{\Rightarrow} \btl \odot (\Id_{\Cat{M}} \boxtimes \otimes_{\Cat{A}})$ are coherence data of the right $\Cat{A}$-module category $(\Cat{M};\, \btl)$.
    \item A 3-morphism in $\mathbb{T}_3$;
    \begin{align}
        i
        &\coloneqq \left\{ \mathfig[width=.75\linewidth]{./tikz/multifus/out/3cond-i.pdf} \right\}_{(\mathcal{M};\, \btl_{\Cat{M}})}
        \\
        &\qquad \colon \Id_{\Id_{\RMod_{\Cat{A}}(\nVecC{2})}} \Rrightarrow \epsilon \odot \gamma.
    \end{align}
    \item A 0-condensation $r \circ i = \Id_{\Id_{\Id_{\RMod_{\Cat{A}}(\nVecC{2})}}}$.
\end{itemize}

\subsection{The 2-condensation}
\label{subsec:LW-2cond}

In this subsection, we distinguish $\nPrC{d}$ and $\nKarCatC{d}$.
We denote the monoidal unit of $\nKarCatC{d}$ as $\nVecC{d} \coloneqq \Sigma^{d-1}\VEC{\mathbb{C}}^{\FD}$ and distiguish from the monoidal unit $1_{\nPrC{d}} = \nPrC{(d-1)}$ of $\nPrC{d}$.

\begin{mydef}[label=def:C-projective]{{$\Cat{C}$-projective generator}}
    Let $\Cat{C} \in \Obj{\Alg_{\mathbb{E}_1} (\nKarCatC{1})}$ and $(\Cat{M};\, \btl) \in \Obj{\RMod_{\Cat{C}}(\nKarCatC{1})}$.

    Let $p \in \Obj{\Cat{M}}$ be an object such that
    the functor
    \begin{align}
        p \btl (\mhyphen) \colon \Cat{C} \lto \Cat{M}
    \end{align}
    admits a right adjoint
    $\iHom{\Cat{M}}(p,\,\mhyphen)$ in $\nKarCatC{1}$.
    \begin{enumerate}
        \item The object $p$ is called $\Cat{C}$\emph{-projective} if the functor
            $\iHom{\Cat{M}}(p,\, \mhyphen) \colon \Cat{M} \lto \Cat{C}$ is colimit preserving.
            ~\cite[Definition 2.21.]{DSPS2014balanced}.
        \item The object $p$ is called $\Cat{C}$\emph{-linear projective} if the functor
            $\iHom{\Cat{M}}(p,\, \mhyphen) \colon \Cat{M} \lto \Cat{C}$ is $\Cat{C}$-projective and $\Cat{C}$-linear\footnote{i.e. a right $\Cat{C}$-module functor}, 
            and hence a 1-morphism in $\nPr{1}_{\Cat{C}}$.
        \item The object $p$ is called $\Cat{C}$\emph{-generator} if the functor
            $\iHom{\Cat{M}}(p,\, \mhyphen) \colon \Cat{M} \lto \Cat{C}$ is faithful
            ~\cite[Definition 2.21.]{DSPS2014balanced}.
    \end{enumerate}
\end{mydef}

Since $\nVecC{1} \in \Obj{\operatorname{CAlg}(\nKarCatC{1})}$ is the monoidal unit of $\nKarCatC{1}$, the right unitor gives a right action $\otimes_{\mathbb{C}} \colon \Cat{M} \;\widehat{\boxtimes}\; \nVecC{1} \lto \Cat{M}$ for each $\Cat{M} \in \Obj{\nKarCatC{1}}$.  In this sence, we call a $\nVecC{1}$-projective $\nVecC{1}$-generator as \emph{projective generator} or \emph{progenerator}.

\begin{myprop}[label=prop:fin-ss-separable]{Finite semisimplicity and separability}
    Let $\Cat{M} \in \Obj{\nKarCatC{1}}$ and
    let $g \in \Obj{\Cat{M}}$ be its \hyperref[def:C-projective]{generator}. 
    Write the adjunction $(\mhyphen)\otimes_{\mathbb{C}} g \dashv \Hom{\Cat{M}}(g,\, \mhyphen)$ as $G_g \dashv F_g$.
    Then the followings are equivalent:
    \begin{enumerate}
        \item $\Cat{M}$ is finite semisimple
        \item The adjunction $G_g \dashv F_g$ is separable, i.e. extends to a 2-condensation in $\nKarCatC{1}$:
        \begin{align}
            G_g \colon \nVec{1}_{\mathbb{C}} \lcond \Cat{M} \opcolon F_g
        \end{align}
    \end{enumerate}
\end{myprop}

\begin{proof}
    \begin{description}
        \item[\textbf{(1)$\bm{\Longrightarrow}$(2)}]
        
        Since $g$ is a generator, the linear map
        \begin{align}
            \Hom{\Cat{M}}(x,\, y) \lto \Hom{\nVec{1}_{\mathbb{C}}} \bigl( \Hom{\Cat{M}}(g,\, x),\, \Hom{\Cat{M}}(g,\, y) \bigr)
        \end{align}
        induced by precompositions has trivial kernel for each $x,\, y \in \Obj{\Cat{M}}$.
        If $\Hom{\Cat{M}}(g,\, a) = 0$ for some $a \in \Simp(\Cat{M})$, it contradicts to this fact. Therefore $\Hom{\Cat{M}}(g,\, a) \neq 0$ for each $a \in \Simp(\Cat{M})$.
        We can choose $p_a \in \Hom{\Cat{M}}(g,\, a)$ and $i_a \in \Hom{\Cat{M}}(a,\, g)$ for each $a \in \Simp(\Cat{M})$, so that $p_a \circ i_a = \Id_a$.
        
        \hspace{2ex} Since $\Cat{M}$ is finite semisimple, we can choose a basis $\{\, f^x_{a;\, \nu} \,\}_{\nu=1}^{\dim \Hom{\Cat{M}}(a,\, x)}$ of $\Hom{\Cat{M}} (a,\, x)$ and its composition-dual basis $\{\, f_x^{a;\, \mu} \,\}_{\mu=1}^{\dim \Hom{\Cat{M}}(x,\, a)}$ of $\Hom{\Cat{M}} (x,\, a)$ for each $a \in \Simp(\Cat{M})$ and $x \in \Obj{\Cat{M}}$ such that $f_x^{a;\, \mu} \circ f^x_{b;\, \nu} = \delta^{a}_{b} \delta^{\mu}_{\nu} \Id_a$.
        The universal property of direct sum $x \cong \bigoplus_a \Hom{\Cat{M}} (a,\, x) \otimes_{\mathbb{C}} a$ implies
        \begin{align}
            \sum_{a;\, \mu} f^x_{a;\, \mu} \circ f_x^{a;\, \mu} = \Id_x.
        \end{align}
        After picking these basis, we define the section of the counit $p \colon G_g \odot F_g \Longrightarrow \Id_{\Cat{M}}$ as follows:
        \begin{align}
            s \coloneqq 
            \left\{\, x \xrightarrow{\sum_{a,\, \mu} \bigl( (f^x_{a;\mu} \circ p_a) \otimes_{\mathbb{C}} (i_a \circ f_x^{a;\, \mu}) \bigr)} \Hom{\Cat{M}} (g,\, x) \otimes_{\mathbb{C}} g \,\right\}_{x \in \Obj{\Cat{M}}}.
        \end{align}
        Indeed, 
        \begin{align}
            (p \circ s)_x
            &= \sum_{a,\, \mu} (f^x_{a;\mu} \circ p_a) \circ (i_a \circ f_x^{a;\, \mu}) \\
            &= \Id_x
        \end{align}
        holds.

        \item[\textbf{(2)$\bm{\Longrightarrow}$(1)}] 
        
        Let $p \colon G_g \odot F_g \lcond \Id_{\Cat{M}} \opcolon s$ be a 1-condensation in a 1-category $\End_{\nKarCatC{1}}(\Cat{M})$. 
        Let $A \coloneqq F_g \odot G_g(\mathbb{C}) \in \Mor_{\mathbb{E}_1}(\nVec{1}_{\mathbb{C}})$, whose multiplication map is $\mu_A \coloneqq (\Id_{F_g} \odot p \odot \Id_{G_g})_{\mathbb{C}} = F_g(p_{g}) \colon A \otimes_{\mathbb{C}} A \lto A$.
        Note that $\mu_A$ has an $A$-bilinear section $\Delta_A \coloneqq (\Id_{F_g} \odot s \odot \Id_{G_g})_{\mathbb{C}} = F_g (s_g) \colon A \lto A \otimes_{\mathbb{C}} A$.
        Therefore, by Proposition~\ref{prop:cond-condmonad}, $(A;\, \mu_A,\, \Delta_A)$ constitutes a condensation algebra in $\nVec{1}_{\mathbb{C}}$.  
        This condensation algebra induces a condensation monad $(\mhyphen) \otimes_{\mathbb{C}} A = F_g \odot G_g \in \End_{\nVecC{2}}(\nVec{1}_{\mathbb{C}})$, which has two condensate $\nVec{1}_{\mathbb{C}} \lcond \Cat{M}$ and $\nVecC{1} \lcond \RMod_{A}(\nVec{1}_{\mathbb{C}})$.
        By the Karoubi completeness of $\nKarCat{1}$, the uniqueness of the condensate~\cite[Theorem 2.3.2.]{gaiotto2025condensationshighercategories} applies to argue $\Cat{M} \simeq \RMod_A(\nVec{1}_{\mathbb{C}})$.
        Since $A$ is a finite dimensional separable algebra, $\Cat{M}$ is a finite semisimple $\mathbb{C}$-linear category.
    \end{description}
\end{proof}

Fix a \hyperref[def:C-projective]{progenerator} $g$ of the multifusion category $\Cat{A}$.
Since multifusion categories are finite semisimple by definition, Proposition~\ref{prop:fin-ss-separable} applies.
We choose the resulting 2-condensation
\begin{align}
    \label{eq:2cond-multifus}
    G_g \colon \nVecC{1} \lcond \Cat{A} \opcolon F_g
\end{align}
as the second algebraic input.

\begin{myremark}[label=rem:atomic-progenerator]{}
    Since $\Cat{A}$ is locally finite, its progenerator $g$ becomes an atomic generator in the Ind-completion $\Ind(\Cat{A}) \in \Obj{\Alg_{\mathbb{E}_1}(\nPrC{1})}$. 
    In this sence, the choice \eqref{eq:2cond-multifus} also fits into the presentable Tannakian reconstruction of the Remark~\ref{rem:Tannakian}.
\end{myremark}

\subsection{The generalized {$F$}-symbols of a multifusion category}
\label{subsec:LW-generalized-symbols}

From the explicit forms \eqref{eq:coassoc-multifus}, \eqref{eq:cinv-multifus},
\eqref{eq:rFrob-multifus}, and \eqref{eq:rFinv-multifus} of the coassociator,
right Frobeniusator, and their inverses, we obtain the generalized symbols of
Definitions~\maindocref{def:co-F-symbol} and~\maindocref{def:Frob-symbol}.
We record the final expressions below; the computations are given in
Appendix~\maindocref{app:multifusion-symbols}.

Fix a progenerator $g$ and the 2-condensation of
Proposition~\ref{prop:fin-ss-separable}.
The labels $\iota_{a;\mu}$ and $\pi_{a;\mu}$ denote injections and
composition-dual projections onto simple summands.
Their mates and left duals follow the conventions
\maindoceqref{eq:iota-mate}, \maindoceqref{eq:iota-mate-dual},
\maindoceqref{eq:pi-mate}, and \maindoceqref{eq:iota-dual}.
We use the canonical identification $(x\otimes y)^*\cong y^*\otimes x^*$.

\subsubsection{Co-{$F$}-symbol and its inverse}

The co-$F$-symbol defines an isomorphism
\begin{align}
    &\bigoplus_{a,b\in\Simp(\Cat{A})}
    \Hom{\Cat{A}}(g,\,g\otimes a^*)
    \\
    &\qquad\otimes_{\mathbb C}\Hom{\Cat{A}}(g,\,a\otimes b^*)
    \otimes_{\mathbb C}\Hom{\Cat{A}}(g,\,b)
    \\
    &\xrightarrow{\cong}
    \bigoplus_{b,c\in\Simp(\Cat{A})}
    \Hom{\Cat{A}}\bigl(g,\,(g\otimes b^*)\otimes c^*\bigr)
    \\
    &\qquad\otimes_{\mathbb C}\Hom{\Cat{A}}(g,\,c)
    \otimes_{\mathbb C}\Hom{\Cat{A}}(g,\,b).
\end{align}
By Corollary~\maindocref{col:cF}, its action on the $(a,b)$-summand is
\begin{align}
    &\varphi\otimes_{\mathbb C}\psi\otimes_{\mathbb C}\phi
    \\
    &\lmto
    \sum_{c\in\Simp(\Cat{A})}
    \sum_{\mu=1}^{\dim_{\mathbb C}\Hom{\Cat{A}}(c,\,a\otimes b^*)}
    \mathfig[width=.60\linewidth]{./tikz/multifus/out/coF-output-reduced.pdf}.
    \label{eq:LW-coF-symbol}
\end{align}
Here $\iota_{c;\mu}\colon c\lto a\otimes b^*$ and
$\pi_{c;\mu}\colon a\otimes b^*\lto c$.

By Corollary~\maindocref{col:cFinv}, the inverse acts on the
$(b,c)$-summand of the target by
\begin{align}
    &\varphi\otimes_{\mathbb C}\psi\otimes_{\mathbb C}\phi
    \\
    &\lmto
    \sum_{a\in\Simp(\Cat{A})}
    \sum_{\mu=1}^{\dim_{\mathbb C}\Hom{\Cat{A}}(a,\,c\otimes b)}
    \mathfig[width=.60\linewidth]{./tikz/multifus/out/coFinv-output-reduced.pdf}.
    \label{eq:LW-coFinv-symbol}
\end{align}
Here $\iota_{a;\mu}\colon a\lto c\otimes b$ and
$\pi_{a;\mu}\colon c\otimes b\lto a$.

\subsubsection{Right Frobenius symbol and its inverse}

The right Frobenius symbol defines an isomorphism
\begin{align}
    &\bigoplus_{a\in\Simp(\Cat{A})}
    \Hom{\Cat{A}}(g,\,g\otimes a^*)
    \otimes_{\mathbb C}\Hom{\Cat{A}}(g,\,a\otimes g)
    \\
    &\xrightarrow{\cong}
    \bigoplus_{b\in\Simp(\Cat{A})}
    \Hom{\Cat{A}}\bigl(g,\,(g\otimes g)\otimes b^*\bigr)
    \otimes_{\mathbb C}\Hom{\Cat{A}}(g,\,b).
\end{align}
By Corollary~\maindocref{col:rF}, its action on the $a$-summand is
\begin{align}
    &\varphi\otimes_{\mathbb C}\psi
    \\
    &\lmto
    \sum_{b\in\Simp(\Cat{A})}
    \sum_{\mu=1}^{\dim_{\mathbb C}\Hom{\Cat{A}}(b,\,a\otimes g)}
    \mathfig[width=.60\linewidth]{./tikz/multifus/out/rF-output-reduced.pdf}.
    \label{eq:LW-rF-symbol}
\end{align}
Here $\iota_{b;\mu}\colon b\lto a\otimes g$ and
$\pi_{b;\mu}\colon a\otimes g\lto b$.

Choose $\psi_g\colon g\xrightarrow{\cong}g^{**}$ as in
\eqref{eq:rFinv-multifus}.
For $\varphi\colon g\lto(g\otimes g)\otimes a^*$ and
$\psi\colon g\lto a$, Corollary~\maindocref{col:rFinv} gives the inverse as
\begin{align}
    &\varphi\otimes_{\mathbb C}\psi
    \\
    &\lmto
    \sum_{b\in\Simp(\Cat{A})}
    \sum_{\mu=1}^{\dim_{\mathbb C}\Hom{\Cat{A}}(b,\,a\otimes g^*)}
    \mathfig[width=.60\linewidth]{./tikz/multifus/out/rFinv-output-reduced.pdf}.
    \label{eq:LW-rFinv-symbol}
\end{align}
Here $\iota_{b;\mu}\colon b\lto a\otimes g^*$ and
$\pi_{b;\mu}\colon a\otimes g^*\lto b$;
the two output factors belong to
$\Hom{\Cat{A}}(g,\,g\otimes b^*)$ and
$\Hom{\Cat{A}}(g,\,b\otimes g)$, respectively.
The resulting map is independent of the choice of $\psi_g$.

\subsection{The plaquette term for a fusion category}
\label{subsec:Bp-fusion}
In this subsection, we fix a fusion category $\Cat{A}$ over $\mathbb{C}$ and its \hyperref[def:C-projective]{progenerator} $g \in \Obj{\Cat{A}}$.
We also fix a non-canonical isomorphism $\psi_x \colon x \xrightarrow{\simeq} x^{**}$ for each $x \in \Obj{\Cat{A}}$.

We use the following indices of the vertices of a plaquette:
\begin{align}
    \label{fig:hexagon-vertices}
    \mathfig[width=.3\linewidth]{./tikz/Bp/out/hexagon-vertices.pdf}.
\end{align}
At an odd site we assign a vector space
\begin{align}
    \label{eq:H-cond-odd}
    \Hom{\Cat{A}} (g,\, g \otimes_{\Cat{A}} g),
\end{align}
and at an even site we assign
\begin{align}
    \label{eq:H-cond-even}
    \bigoplus_{a \in \Simp(\Cat{A})} \Hom{\Cat{A}} (g,\, g \otimes_{\Cat{A}} a^*) \otimes_{\mathbb{C}} \Hom{\Cat{A}} (g,\, a).
\end{align}

We choose and fix $p_a \in \Hom{\Cat{A}}(g,\, a)$ and $i_a \in \Hom{\Cat{A}}(a,\, g)$ for each $a \in \Simp(\Cat{A})$, so that they satisfy $p_a \circ i_a = \Id_a$.
In the diagramatics, we depict $p_a$ and $i_a$ as follows:
\begin{align}
    p_a 
    &\eqqcolon
    \quad
    \mathfig[]{./tikz/Bp/out/pa.pdf},
    &
    i_a
    &\eqqcolon
    \quad
    \mathfig[]{./tikz/Bp/out/ia.pdf}.
\end{align}
We also choose and fix a basis $\{\, f^x_{a;\, \nu} \,\}_{\nu=1}^{\dim \Hom{\Cat{C}}(a,\, x)}$ of $\Hom{\Cat{C}} (a,\, x)$ and its composition-dual basis $\{\, f_x^{a;\, \mu} \,\}_{\mu=1}^{\dim \Hom{\Cat{C}}(x,\, a)}$ of $\Hom{\Cat{C}} (x,\, a)$ for each $a \in \Simp(\Cat{C})$ and $x \in \Obj{\Cat{C}}$, such that $f_x^{a;\, \mu} \circ f^x_{b;\, \nu} = \delta^{a}_{b} \delta^{\mu}_{\nu} \Id_a$.
In the graphical calculus, we abbreviate the index $x$ for $f^x_{a;\, \mu}$ and $f_x^{a;\, \mu}$
\footnote{Furthermore, we sometimes abbreviate the $a$-index and write only the multiplicity index $\mu$ in the graphical calculus, since we can read the index $a$ from the shape of the coupon and its incident strands.}:
\begin{align}
    f^x_{a;\, \mu} 
    &\eqqcolon 
    \mathfig[]{./tikz/Bp/out/basis.pdf},
    &
    f_x^{a;\, \mu}
    &\eqqcolon 
    \mathfig[]{./tikz/Bp/out/dualbasis.pdf}.
\end{align}
The universal property of the direct sum $x \cong \bigoplus_{a \in \Simp(\Cat{A})} \Hom{\Cat{A}}(a,\, x) \otimes_{\mathbb{C}} a$ implies the identity of completeness:
\begin{align}
    \sum_{a \in \Simp(\Cat{A})} \sum_{\mu = 1}^{\dim_{\mathbb{C}} \Hom{\Cat{A}} (a,\, x)}
    \mathfig[]{./tikz/Bp/out/basis-completeness.pdf}
    \quad = \quad 
    \mathfig[]{./tikz/Bp/out/id_x.pdf}.
    \label{eq:dualbasis-completeness}
\end{align}

Under these notations and the results in the subsection~\ref{subsec:LW-generalized-symbols}, the plaquette term $B_p$ is computed straightforwardly from its definition given in the subsection~\ref{sec:Bp-general}:
\begin{align}
    &B_p \left(
        \underbrace{\mathfig[width=.1\linewidth]{./tikz/Bp/out/Bp-site1-input.pdf}}_{\text{site 1}}
        \otimes_{\mathbb{C}} 
        \underbrace{\mathfig[width=.25\linewidth]{./tikz/Bp/out/Bp-site2-input.pdf}}_{\text{site 2}}
        \otimes_{\mathbb{C}} 
        \underbrace{\mathfig[width=.1\linewidth]{./tikz/Bp/out/Bp-site3-input.pdf}}_{\text{site 3}}
    \right.\\
        &\left.\quad \otimes_{\mathbb{C}} 
        \underbrace{\mathfig[width=.25\linewidth]{./tikz/Bp/out/Bp-site4-input.pdf}}_{\text{site 4}}
        \otimes_{\mathbb{C}} 
        \underbrace{\mathfig[width=.1\linewidth]{./tikz/Bp/out/Bp-site5-input.pdf}}_{\text{site 5}}
        \otimes_{\mathbb{C}} 
        \underbrace{\mathfig[width=.25\linewidth]{./tikz/Bp/out/Bp-site6-input.pdf}}_{\text{site 6}}
    \right) 
    \\
    &=
    \frac{1}{\dim(\Cat{A})} 
    \sum_b d^{+}_b 
    \sum_{\substack{c;\, \mu, \\ d;\, \nu, \\ e;\, \rho, \\ y;\, \delta, \\ w;\, \eta, \\ p;\, \alpha}}
    \underbrace{\mathfig[width=.2\linewidth]{./tikz/Bp/out/Bp-site1.pdf}}_{\text{site 1}}
    \otimes_{\mathbb{C}} 
    \underbrace{\mathfig[width=.25\linewidth]{./tikz/Bp/out/Bp-site2.pdf}}_{\text{site 2}}
    \otimes_{\mathbb{C}} 
    \underbrace{\mathfig[width=.1\linewidth]{./tikz/Bp/out/Bp-site3.pdf}}_{\text{site 3}}
    \\
    &\qquad 
    \otimes_{\mathbb{C}} 
    \underbrace{\mathfig[width=.2\linewidth]{./tikz/Bp/out/Bp-site4.pdf}}_{\text{site 4}}
    \otimes_{\mathbb{C}} 
    \underbrace{\mathfig[width=.1\linewidth]{./tikz/Bp/out/Bp-site5.pdf}}_{\text{site 5}}
    \otimes_{\mathbb{C}} 
    \underbrace{\mathfig[width=.2\linewidth]{./tikz/Bp/out/Bp-site6.pdf}}_{\text{site 6}}.
    \label{eq:Bp-multifus}
\end{align}
Here $b,\, c,\, d,\, e,\, y,\, w,\, p$ are simple objects of $\Cat{A}$, and the factor $d_b^+$ is defined by \eqref{eq:normalization-factor-of-gamma}:
\begin{align}
    d_b^+ \coloneqq \lev_{b^*} \circ (\psi_b \otimes \Id_{b^*}) \circ \lcoev_b \in \Hom{\Cat{A}}
\end{align}
We present the detailed computation in Appendix.~\ref{app:detailedComputation}.

\subsection{The formula of loop insertion}
\label{subsec:LW-loop-insertion}

After applying the isomorphism
\begin{align}
    I \colon \bigoplus_a\Hom{\Cat{A}}(g,g\otimes a^*)
      \otimes_{\mathbb C}\Hom{\Cat{A}}(g,a)
    &\xrightarrow{\ \simeq\ }\Hom{\Cat{A}}(g\otimes g,g),\notag\\
    \phi \otimes \psi&\longmapsto
      (\Id_g\otimes\lev_a)\circ(\phi \otimes \psi),
    \label{eq:LW-even-evaluation}
\end{align}
at every even sites, the complicated formula \eqref{eq:Bp-multifus} becomes quite simple, and compatible with the shape of the honeycomb lattice.  

\begin{mylem}[label=lem:transport-dualbasis]{Morphism transport along the dual basis}
    Let $\Cat{A}$ be a finite semisimple linear category over $\mathbb{C}$ and $\{f^x_{a;\mu}\},\; \{f_x^{a;\mu}\}$ be composition-dual basis defined in the subsection~\ref{subsec:Bp-fusion}.
    Then the following identity holds for each $f \in \Hom{\Cat{A}}(x,\, y)$:
    \begin{align}
        \mathfig[width=.4\linewidth]{./tikz/LW/Lemma/out/lw-p5-01.pdf}
        &=
        \mathfig[width=.4\linewidth]{./tikz/LW/Lemma/out/lw-p5-06.pdf}.
    \end{align}
\end{mylem}

\begin{proof}
    \begingroup
    \allowdisplaybreaks[4]
    Since $\Cat{A}$ is finite semisimple over $\mathbb{C}$, the Schur's lemma applies to claim $\Hom{\Cat{A}}(a,\, b) \cong \mathbb{C} \delta_{ab}$ for each $a,\, b \in \Simp(\Cat{A})$.
    Therefore, we can define a schalar $\lambda_{f;\, \mu\nu}$ as follows:
    \begin{align}
        \mathfig[width=.4\linewidth]{./tikz/LW/Lemma/out/lw-p5-04.pdf}.
    \end{align}
    By the completeness of the basis, we obtain
    \begin{align}
        \mathfig[width=.4\linewidth]{./tikz/LW/Lemma/out/lw-p5-01.pdf} =
        &
        \mathfig[width=.4\linewidth]{./tikz/LW/Lemma/out/lw-p5-02.pdf}
        \\
        =
        \mathfig[width=.4\linewidth]{./tikz/LW/Lemma/out/lw-p5-03.pdf}
        &=
        \mathfig[width=.4\linewidth]{./tikz/LW/Lemma/out/lw-p5-05.pdf}
        \\
        =
        \mathfig[width=.4\linewidth]{./tikz/LW/Lemma/out/lw-p5-06.pdf}.
        &
    \end{align}
    \endgroup
\end{proof}

\begin{figure}[H]
    \centering
    \includegraphics[width=0.4\linewidth]{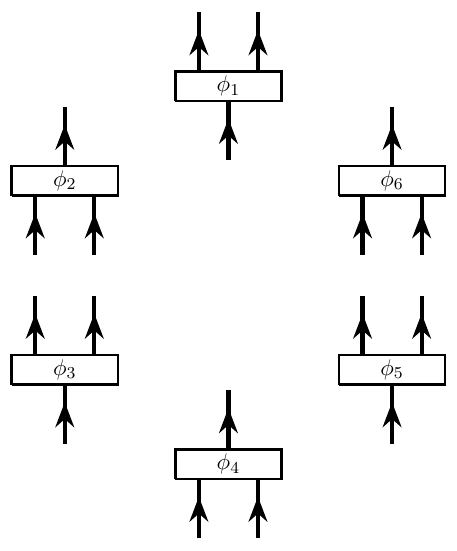}
    \caption{The input $\bigotimes_{i=1}^6 \phi_i$ of the Theorem~\ref{thm:Bp-multifus-simple}.}
    \label{fig:Bp-multifus-input}
\end{figure}

    At the even sites, use the isomorphism \eqref{eq:LW-even-evaluation}, so that
    $\phi_i\colon g\to g\otimes g$ for odd $i$ and
    $\phi_i\colon g\otimes g\to g$ for even $i$ (Figure~\ref{fig:Bp-multifus-input}).
    Following \eqref{eq:Bp-multifus}, write
    $f_{c_{ij};\mu_{ij}}\colon c_{ij}\to U_{ij}$ and
    $f^{c_{ij};\mu_{ij}}\colon U_{ij}\to c_{ij}$ for $ij=23,34,56,61$,
    and retain $\iota_{ij;\mu_{ij}},\pi_{ij;\mu_{ij}}$ for $ij=12,45$,
    with the same respective types. Here
    \begin{align*}
        U_{12}&\coloneqq g\otimes b^*, & U_{61}&\coloneqq b\otimes g,\\
        U_{23}\coloneqq U_{34}&\coloneqq g\otimes b^*, &
        U_{45}\coloneqq U_{56}&\coloneqq b\otimes g.
    \end{align*}

\begingroup
\allowdisplaybreaks[4]
\begin{mytheo}[label=thm:Bp-multifus-simple,breakable]{The loop insertion formula of {$B_p$}}
    Let $\phi_i$ be as shown in the Figure~\ref{fig:Bp-multifus-input}. then,
    \begin{align}
        &I B_p I^{-1} \left(\bigotimes_{i=1}^6 \phi_i\right)
        = \frac{1}{\dim(\Cat{A})}\sum_{\textcolor{red}{b}} d_b^+
          \sum_{\substack{\textcolor{DarkGreen}{c_{ij}};\\ \mu_{ij}}}\notag\\*
        &\quad\mathfig[width=.94\linewidth,height=.78\textheight,keepaspectratio]{./tikz/LW/Theorem/out/lw-p18-labelled.pdf}.
    \end{align}
\end{mytheo}
\endgroup

\newpage
\begin{proof}
    \begingroup
    \allowdisplaybreaks[4]
    Let $\xi$ denote the input of \eqref{eq:Bp-multifus}.
    By the bicategorical pasting theorem, we suppress associators and unitors in the intermediate computation.
    We abbreviate the bases derive from the $2$-condensation data as $f_{ij}$ and the bases derive from the 3-condensation data as $\pi_{ij},\iota_{ij}$, with ambient objects determined by the incident strands, and omit multiplicity indices.
    Applying Lemma~\ref{lem:transport-dualbasis} at the marked regions gives
    \[
    \begin{aligned}
        I B_p(\xi)
        &= \frac{1}{\dim(\Cat{A})}\sum_{\textcolor{red}{b}} d_b^+
          \sum_{\substack{\textcolor{DarkGreen}{c_{ij}};\\ \text{indices}}}\\[2pt]
        &\quad\mathfig[width=.94\linewidth,height=.70\textheight,keepaspectratio]{./tikz/LW/Theorem/out/lw-p13-overview.pdf}
    \end{aligned}
    \]
    \newpage
    \[
    \begin{aligned}
        &= \frac{1}{\dim(\Cat{A})}\sum_{\textcolor{red}{b}} d_b^+
          \sum_{\substack{\textcolor{DarkGreen}{c_{ij}};\\ \text{indices}}}\\[2pt]
        &\quad\mathfig[width=.94\linewidth,height=.82\textheight,keepaspectratio]{./tikz/LW/Theorem/out/lw-p14-overview.pdf}
    \end{aligned}
    \]
    \newpage
    \[
    \begin{aligned}
        &= \frac{1}{\dim(\Cat{A})}\sum_{\textcolor{red}{b}} d_b^+
          \sum_{\substack{\textcolor{DarkGreen}{c_{ij}};\\ \text{indices}}}\\[2pt]
        &\quad\mathfig[width=.94\linewidth,height=.82\textheight,keepaspectratio]{./tikz/LW/Theorem/out/lw-p15-overview.pdf}
    \end{aligned}
    \]
    \newpage
    \[
    \begin{aligned}
        &= \frac{1}{\dim(\Cat{A})}\sum_{\textcolor{red}{b}} d_b^+
          \sum_{\substack{\textcolor{DarkGreen}{c_{ij}};\\ \text{indices}}}\\[2pt]
        &\quad\mathfig[width=.94\linewidth,height=.82\textheight,keepaspectratio]{./tikz/LW/Theorem/out/lw-p16-overview.pdf}.
    \end{aligned}
    \]
    \newpage
    Substitute $I^{-1} \left( \bigotimes_{i=1}^6 \phi_i \right)$ into the input $\xi$ and recovering the associators, the right-hand-side reads
    \begin{align}
        &\frac{1}{\dim(\Cat{A})}\sum_{\textcolor{red}{b}} d_b^+
          \sum_{\substack{\textcolor{DarkGreen}{c_{ij}};\\ \text{indices}}}\notag\\*
        &\quad\mathfig[width=.94\linewidth,height=.78\textheight,keepaspectratio]{./tikz/LW/Theorem/out/lw-p17-overview.pdf}.
    \end{align}
    \newpage
    Finally, apply Lemma~\ref{lem:transport-dualbasis} at the cut $12$ to move the upper zigzag at site $2$ to site $1$.
    The zigzag identity and $p_b i_b=\Id_b$ give
    \[
        \mathfig[width=.82\linewidth,height=.29\textheight,keepaspectratio]{./tikz/LW/Theorem/out/lw-p18-cup-cancellation.pdf}.
    \]
    With composition-dual bases of $g\otimes b^*$ at this cut, the first two site factors therefore become
    \[
        \mathfig[width=.85\linewidth,height=.43\textheight,keepaspectratio]{./tikz/LW/Theorem/out/lw-p18-sites12-overview.pdf}.
    \]
    Restoring associators by the bicategorical pasting theorem gives the stated formula.
    \endgroup
\end{proof}

\newpage
Let us denote
\begin{align}
    B_p^{\mathrm{cond}}\coloneqq I B_p I^{-1}.
    \label{eq:Bp-cond-evaluated}
\end{align}
We compare the resulting formula of Theorem~\ref{thm:Bp-multifus-simple} with the loop insertion picture
of the ordinary Levin--Wen model in Section~\ref{sec:LW-pivotal-comparison}.

\subsection{The framed Levin-Wen model}
\label{subsec:LevinWen}
We continue with a fusion category $\Cat{A}$.
We choose a progenerator of $\Cat{A}$ as
\begin{align}
    g \coloneqq \bigoplus_{a \in \Simp(\Cat{A})} a \in \Obj{\Cat{A}}.
\end{align}
for the Levin-Wen model.
In this case, we can choose $p_a \in \Hom{\Cat{A}} (g,\, a)$ and $i_a \in \Hom{\Cat{A}} (a,\, g)$ as the canonical projection and the canonical projection of the direct sum $\bigoplus_a a$, respectively, so that
\begin{align}
    \label{eq:LW-completeness}
    \sum_{a \in \Simp(\Cat{A})} i_a \circ p_a = \Id_g
\end{align}
holds.

For each $a,\, x,\, y \in \Simp(\Cat{A})$, we choose the basis of fusion trees as follows:
\begin{itemize}
    \item The basis of the fusion tree $\Hom{\Cat{A}} (a,\, x \otimes y)$ is the canonical injections $\iota^{xy}_{a;\, \mu}$ of the direct sum $x \otimes y \cong \bigoplus_{b \in \Simp(\Cat{A})} b^{\oplus N_{xy}^b}$, where $N_{xy}^b \coloneqq \dim_{\Cat{C}} \Hom{\Cat{A}} (b,\, x \otimes y) = \dim_{\Cat{C}} \Hom{\Cat{A}} (x \otimes y,\, b)$.
    The multiplicity index $\mu$ runs from $1$ to $N_{xy}^a$.
    \item The basis of the fusion tree $\Hom{\Cat{A}} (x \otimes y,\, a)$ is the canonical projections $\pi^{xy}_{a;\, \mu}$ of the direct sum $x \otimes y \cong \bigoplus_{b \in \Simp(\Cat{A})} b^{\oplus N_{xy}^b}$.  The multiplicity index $\mu$ runs from $1$ to $N_{xy}^a$.
    This choice is dual to the basis $\bigl\{\, \iota^{xy}_{a;\mu} \,\bigr\}_{\mu = 1}^{N_{xy}^a}$, since
    \begin{align}
        \pi^{xy}_{a;\, \mu} \circ \iota^{xy}_{b;\, \nu} = \delta_{ab} \delta_{\mu\nu}
    \end{align}
    holds by definition of the direct sum.  
    Moreover, the identity of completeness holds:
    \begin{align}
        \sum_{a;\, \mu} \iota^{xy}_{a;\, \mu} \circ \pi^{xy}_{a;\, \mu} = \Id_{x \otimes y}.
    \end{align}
\end{itemize}
Under the above choice of basis, the \emph{ordinary $F$-symbol}s are defined as the metrix element of the associator $a^{\Cat{A}}$:
\begin{align}
    \mathfig[]{./tikz/Bp/out/F-symbol-LHS.pdf}
    &\eqqcolon
    \sum_{\textcolor{red}{\bar{a}} \in \Simp(\Cat{A})} 
    \sum_{\textcolor{red}{\bar{\mu}}=1}^{N_{yz}^{\textcolor{red}{\bar{a}}}}
    \sum_{\textcolor{red}{\bar{\nu}}=1}^{N_{x \textcolor{red}{\bar{a}}}^{w}}
    (F^{xyz}_w)_{(\textcolor{red}{\bar{a}};\textcolor{red}{\bar{\mu}\bar{\nu}}),(a;\mu\nu)}
    \mathfig[]{./tikz/Bp/out/F-symbol-RHS.pdf}
    \label{def:ordinary-F}.
\end{align}
In terms of the dual basis, the ordinary $F$-symbol satisfies
\begin{align}
    \mathfig[]{./tikz/Bp/out/F-symbol-LHS-pi.pdf}
    &=
    \sum_{\textcolor{red}{\bar{a}} \in \Simp(\Cat{A})} 
    \sum_{\textcolor{red}{\bar{\mu}}=1}^{N_{xy}^{\textcolor{red}{\bar{a}}}}
    \sum_{\textcolor{red}{\bar{\nu}}=1}^{N_{\textcolor{red}{\bar{a}}z}^{w}}
    (F^{xyz}_w)_{(a;\mu\nu),(\textcolor{red}{\bar{a}};\textcolor{red}{\bar{\mu}\bar{\nu}})}
    \mathfig[]{./tikz/Bp/out/F-symbol-RHS-pi.pdf}
    \label{def:ordinary-F-dual}.
\end{align}
\newpage
For the six internal edge labels $a_{ij}$ and the external labels $t_i$,
write the matching input basis tensors
\footnote{If you turn the string diagrams upside down and arrange the $\phi_i$ at the site $i$ of the lattice shown in the Figure~\ref{fig:LW-plaquette-directed}, these labelings match the shape of the lattice.} 
as
\begin{align}
    \phi_1(\boldsymbol a;\boldsymbol\lambda)
    &\coloneqq\mathfig[height=11.5em]{./tikz/LW/F-symbol-local/out/phi1-input.pdf},
    &\phi_2(\boldsymbol a;\boldsymbol\lambda)
    &\coloneqq\mathfig[height=11.5em]{./tikz/LW/F-symbol-local/out/phi2-input.pdf},\notag\\[1ex]
    \phi_3(\boldsymbol a;\boldsymbol\lambda)
    &\coloneqq\mathfig[height=11.5em]{./tikz/LW/F-symbol-local/out/phi3-input.pdf},
    &\phi_4(\boldsymbol a;\boldsymbol\lambda)
    &\coloneqq\mathfig[height=11.5em]{./tikz/LW/F-symbol-local/out/phi4-input.pdf},\notag\\[1ex]
    \phi_5(\boldsymbol a;\boldsymbol\lambda)
    &\coloneqq\mathfig[height=11.5em]{./tikz/LW/F-symbol-local/out/phi5-input.pdf},
    &\phi_6(\boldsymbol a;\boldsymbol\lambda)
    &\coloneqq\mathfig[height=11.5em]{./tikz/LW/F-symbol-local/out/phi6-input.pdf}.
    \label{eq:LW-fusion-basis}
\end{align}

\newpage
Here $\boldsymbol a=(a_{12},a_{23},a_{34},a_{45},a_{56},a_{61})$
and $\boldsymbol\lambda=(\lambda_1,\ldots,\lambda_6)$; the external
labels $t_i$ remain fixed.
The output basis $\phi_i(\boldsymbol c;\boldsymbol\omega)$ is defined
by the same diagrams with $a_{ij},\lambda_i$ replaced by
$c_{ij},\omega_i$.
Theorem~\ref{thm:Bp-multifus-simple} gives the following ordinary
$F$-symbol expression for $B_p^{\mathrm{cond}}=I B_p I^{-1}$:
\begin{align}
    &B_p^{\mathrm{cond}}\left(
        \bigotimes_{i=1}^6\phi_i(\boldsymbol a;\boldsymbol\lambda)
      \right)\notag\\
    &=\frac{1}{\dim(\Cat{A})}
      \sum_b d_b^+
      \sum_{\substack{c_{ij},\rho_{ij}\\\boldsymbol\omega,\gamma,\nu}}
      \left(F_{t_1}^{c_{12}b a_{61}}\right)_{
        (c_{61};\rho_{61}\omega_1),(a_{12};\gamma\lambda_1)}
      Q^{c_{12}b}_{a_{12};\gamma\rho_{12}}
      \notag\\
    &\quad\times
      \left(F_{c_{23}}^{t_2a_{12}b^*}\right)^{-1}_{
        (a_{23};\lambda_2\rho_{23}),(c_{12};\rho_{12}\omega_2)}
      \left(F_{c_{23}}^{t_3a_{34}b^*}\right)_{
        (c_{34};\rho_{34}\omega_3),(a_{23};\lambda_3\rho_{23})}
      \notag\\
    &\quad\times
      \left(F_{t_4}^{a_{34}b^*c_{45}}\right)_{
        (a_{45};\nu\lambda_4),(c_{34};\rho_{34}\omega_4)}
      J^{b a_{45}}_{c_{45};\rho_{45}\nu}
      \notag\\
    &\quad\times
      \left(F_{c_{56}}^{b a_{45}t_5}\right)^{-1}_{
        (c_{45};\rho_{45}\omega_5),(a_{56};\lambda_5\rho_{56})}
      \left(F_{c_{56}}^{b a_{61}t_6}\right)_{
        (a_{56};\lambda_6\rho_{56}),(c_{61};\rho_{61}\omega_6)}
      \notag\\
    &\quad\times\bigotimes_{i=1}^6\phi_i(\boldsymbol c;\boldsymbol\omega).
    \label{eq:Bp-LevinWen}
\end{align}
The simple labels and multiplicities run over the admissible fusion
channels. In these evaluated bases, the cup- and cap-mate coefficients
are defined by the following formulas; unitors are suppressed:
\begin{align}
    Q^{xy}_{z;\mu\nu}\Id_z
    &\coloneqq \pi^{xy}_{z;\mu}
      \circ(\Id_x\otimes\psi_y^{-1})
      \circ\bigl(\pi^{z y^*}_{x;\nu}\bigr)^\vee,
    \label{def:LW-Q}\\
    J^{xy}_{z;\rho\nu}\Id_y
    &\coloneqq
      \bigl(\iota^{xy}_{z;\rho}\bigr)^\vee
      \circ\iota^{x^*z}_{y;\nu}.
    \label{def:LW-J}
\end{align}
Graphically,
\[
\begin{aligned}
    Q^{xy}_{z;\mu\nu}\Id_z
    &=\mathfig[height=13em]{./tikz/LW/F-symbol-local/out/Q-definition-expanded.pdf},
    &J^{xy}_{z;\rho\nu}\Id_y
    &=\mathfig[height=13em]{./tikz/LW/F-symbol-local/out/J-cap-definition-right.pdf}.
\end{aligned}
\]

Here $\bigl(\pi^{z y^*}_{x;\nu}\bigr)^\vee\colon z\to x\otimes y^{**}$,
and $\bigl(\iota^{xy}_{z;\rho}\bigr)^\vee\colon x^*\otimes z\to y$
bends the first tensor factor, as displayed above.
On basis tensors whose two half-edge labels disagree at any cut,
$B_p^{\mathrm{cond}}$ is zero, since $p_ai_{a'}=\delta_{aa'}\Id_a$.
Thus \eqref{eq:Bp-LevinWen}, together with this vanishing rule, specifies
the operator on the full tensor product.
The sitewise graphical computation is given in
Appendix~\maindocref{app:LW-detailed-computation}, Theorem~\maindocref{prop:LW}.

\subsection{Comparison with the ordinary Levin-Wen model}
\label{sec:LW-pivotal-comparison}

Let $\Cat{A}$ be a pivotal fusion category, and take the isomorphisms
$\psi_x\colon x\xrightarrow{\simeq}x^{**}$ to be its pivotal structure.
We retain $g\coloneqq\bigoplus_{a\in\Simp(\Cat{A})}a$ and its canonical
inclusions $i_a$ and projections $p_a$ from the preceding subsection.
We use $B_p^{\mathrm{cond}}$ from \eqref{eq:Bp-cond-evaluated}, whose local formula is given by Theorem~\ref{thm:Bp-multifus-simple}.
We compare it with the pivotal string-net projector
of~\cite{Runkel2020nonspherical}, using counterclockwise vertex orders
and top-to-bottom lattice diagrams as
in~\cite[Definition~2.1 and Remark~2.2]{kirillov2011stringnetmodelturaevviroinvariants}.
The translation reflects Runkel's graphical conventions vertically,
including the duality diagrams; it preserves the order of tensor factors.
The local coupon diagrams below retain the bottom-to-top convention
used in \eqref{eq:Bp-multifus}.

\begin{figure}[H]
    \centering
    \includegraphics[width=0.6\linewidth]{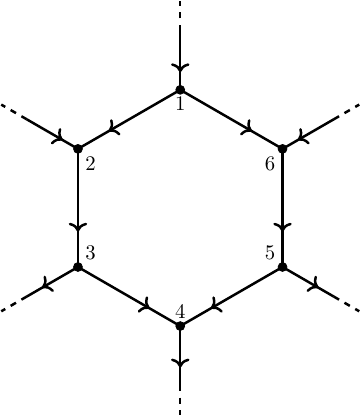}
    \caption{One plaquette of the directed honeycomb lattice.}
    \label{fig:LW-plaquette-directed}
\end{figure}

\begin{figure}[H]
    \centering
    \includegraphics[width=0.3\linewidth]{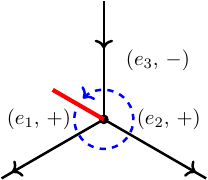}
    \caption{The counterclockwise order and signs at an odd vertex.}
    \label{fig:LW-cilliation-sign}
\end{figure}

Consider the directed honeycomb lattice shown in the Figure~\ref{fig:LW-plaquette-directed}.
Equip each vertex with the cilium shown below:
\begin{align}
    \mathfig[width=.4\linewidth]{./tikz/LW/out/plaquette-cilliated.pdf}.
    \label{fig:LW-plaquette-cilliated}
\end{align}
For a vertex $v$, list its incident half-edges counterclockwise from the
cilium as $E_v=(e_1,\ldots,e_{m_v})$.
Set $\epsilon_e\coloneqq+$ for an outgoing half-edge and
$\epsilon_e\coloneqq-$ for an incoming one, and write $a^+\coloneqq a$
and $a^-\coloneqq a^*$.
We retain these total orders, including when some labels coincide;
we do not impose invariance under cyclic permutation of a vertex vector
\cite[footnote~3]{Runkel2020nonspherical}.
For example, an odd vertex of the cilliated graph \eqref{fig:LW-plaquette-cilliated} has the total ordering and signs shown in the Figure~\ref{fig:LW-cilliation-sign}.

The extended string-net space at $v$ is
\begin{align}
    \mathcal H_v^{\mathrm{LW}}
    \coloneqq
    \bigoplus_{a:E_v\to\Simp(\Cat{A})}
    \Hom{\Cat{A}}\!\left(
      1_{\Cat{A}},\,
      a(e_1)^{\epsilon_{e_1}}\otimes\cdots\otimes
      a(e_{m_v})^{\epsilon_{e_{m_v}}}\right).
    \label{eq:LW-local-space}
\end{align}
Thus the odd and even site spaces are
\begin{align}
    \mathcal H_{\mathrm{odd}}^{\mathrm{LW}}
    &\coloneqq\bigoplus_{a_1,a_2,a_3\in\Simp(\Cat{A})}
      \Hom{\Cat{A}}(1_{\Cat{A}},\,a_1\otimes a_2\otimes a_3^*),\notag\\
    \mathcal H_{\mathrm{even}}^{\mathrm{LW}}
    &\coloneqq\bigoplus_{a_1,a_2,a_3\in\Simp(\Cat{A})}
      \Hom{\Cat{A}}(1_{\Cat{A}},\,a_1\otimes a_2^*\otimes a_3^*).
    \label{eq:LW-odd-even-spaces}
\end{align}
After applying \eqref{eq:LW-even-evaluation} at the even sites,
the condensation site spaces are
\begin{align}
    \mathcal H_{\mathrm{odd}}^{\mathrm{cond}}
    &\coloneqq\Hom{\Cat{A}}(g,\,g\otimes g),\notag\\
    \mathcal H_{\mathrm{even}}^{\mathrm{cond}}
    &\coloneqq\Hom{\Cat{A}}(g\otimes g,\,g).
    \label{eq:LW-cond-site-spaces}
\end{align}
For the six-site neighborhood of $p$, put
\begin{align}
    \mathcal H_p^{\mathrm{cond}}
    &\coloneqq
    (\mathcal H_{\mathrm{odd}}^{\mathrm{cond}}
      \otimes_{\mathbb C}\mathcal H_{\mathrm{even}}^{\mathrm{cond}})^{\otimes3},
    \notag\\
    \mathcal H_p^{\mathrm{LW}}
    &\coloneqq
    (\mathcal H_{\mathrm{odd}}^{\mathrm{LW}}
      \otimes_{\mathbb C}\mathcal H_{\mathrm{even}}^{\mathrm{LW}})^{\otimes3}.
    \label{eq:LW-plaquette-spaces}
\end{align}

Define the odd-site map by
\begin{align}
    J_{\mathrm{odd}}\colon
    \mathcal H_{\mathrm{odd}}^{\mathrm{cond}}
    &\longrightarrow\mathcal H_{\mathrm{odd}}^{\mathrm{LW}},\notag\\
    \mathfig[width=.15\linewidth]{./tikz/LW/out/H-cond-odd.pdf}
    &\longmapsto\sum_{a_1,a_2,a_3}
      \mathfig[width=.2\linewidth]{./tikz/LW/out/LW-J-odd.pdf}.
    \label{eq:LW-J-odd-diagram}
\end{align}
In components, with associators and unitors suppressed, this is
\begin{align}
    J_{\mathrm{odd}}(f)_{a_1,a_2,a_3}
    \coloneqq
    \Bigl(((p_{a_1}\otimes p_{a_2})\circ f\circ i_{a_3})
      \otimes\Id_{a_3^*}\Bigr)\circ\lcoev_{a_3}.
    \label{eq:LW-J-odd}
\end{align}
The even-site map bends the two inputs in reverse order:
\begin{align}
    J_{\mathrm{even}}\colon
    \mathcal H_{\mathrm{even}}^{\mathrm{cond}}
    &\longrightarrow\mathcal H_{\mathrm{even}}^{\mathrm{LW}},\notag\\
    \mathfig[width=.13\linewidth]{./tikz/LW/out/H-cond-even-evaluated.pdf}
    &\longmapsto\sum_{a_1,a_2,a_3}
      \mathfig[width=.30\linewidth]{./tikz/LW/out/LW-J-even-evaluated.pdf}.
    \label{eq:LW-J-even-diagram}
\end{align}
For $\phi\in\Hom{\Cat{A}}(g\otimes g,g)$, its component formula is
\begin{align}
    J_{\mathrm{even}}(\phi)_{a_1,a_2,a_3}
    &\coloneqq
      \Bigl((p_{a_1}\circ\phi\circ(i_{a_3}\otimes i_{a_2}))
        \otimes\Id_{a_2^*\otimes a_3^*}\Bigr)\notag\\
    &\qquad\circ
      (\Id_{a_3}\otimes\lcoev_{a_2}\otimes\Id_{a_3^*})
      \circ\lcoev_{a_3}.
    \label{eq:LW-J-even}
\end{align}
Here associators and unitors are suppressed, as in \eqref{eq:LW-J-odd}.

\newpage
\begin{mylem}[label=lem:LW-local-isomorphisms]{The sitewise isomorphisms}
    The maps $J_{\mathrm{odd}}$ and $J_{\mathrm{even}}$ are linear isomorphisms.
    Consequently,
    \begin{align}
        J_p\coloneqq
        (J_{\mathrm{odd}}\otimes_{\mathbb C}J_{\mathrm{even}})^{\otimes3}
        \colon\mathcal H_p^{\mathrm{cond}}
        \xrightarrow{\ \cong\ }\mathcal H_p^{\mathrm{LW}}
        \label{eq:LW-sitewise-isomorphism}
    \end{align}
    is an isomorphism preserving each site.
\end{mylem}

\begin{proof}
For $\phi=(\phi_{a_1,a_2,a_3})$, the inverses are
\begin{align}
    J_{\mathrm{odd}}^{-1}(\phi)
    &=\sum_{a_1,a_2,a_3}
      (i_{a_1}\otimes i_{a_2})
      (\Id_{a_1\otimes a_2}\otimes\lev_{a_3})
      (\phi_{a_1,a_2,a_3}\otimes\Id_{a_3})p_{a_3},\notag\\
    J_{\mathrm{even}}^{-1}(\phi)
    &=\sum_{a_1,a_2,a_3}
      i_{a_1}(\Id_{a_1}\otimes\lev_{a_2})
      (\Id_{a_1\otimes a_2^*}\otimes\lev_{a_3}\otimes\Id_{a_2})\notag\\
    &\qquad\circ
      (\phi_{a_1,a_2,a_3}\otimes\Id_{a_3\otimes a_2})
      (p_{a_3}\otimes p_{a_2}).
    \label{eq:LW-local-inverses}
\end{align}
Both inverse identities follow from the zigzag identities and
\begin{align*}
    p_ai_b=\delta_{ab}\Id_a,
    \qquad\sum_ai_ap_a=\Id_g.
\end{align*}
Tensoring proves \eqref{eq:LW-sitewise-isomorphism}.
\end{proof}

Let $e_{ij}$ denote the boundary edge with endpoints $v_i,v_j$, and let
$y_i$ denote the exterior edge at site $i$.
The orders used in \eqref{eq:LW-J-odd}, \eqref{eq:LW-J-even} are placed
on the lattice as follows:
\begin{center}
\begin{tabular}{ccc}
    \toprule
    Site & Counterclockwise half-edge order & Signs \\
    \midrule
    $1$ & $(e_{12},e_{16},y_1)$ & $(+,+,-)$ \\
    $2$ & $(e_{23},e_{12},y_2)$ & $(+,-,-)$ \\
    $3$ & $(y_3,e_{34},e_{23})$ & $(+,+,-)$ \\
    $4$ & $(y_4,e_{45},e_{34})$ & $(+,-,-)$ \\
    $5$ & $(e_{45},y_5,e_{56})$ & $(+,+,-)$ \\
    $6$ & $(e_{56},y_6,e_{16})$ & $(+,-,-)$ \\
    \bottomrule
\end{tabular}
\end{center}
Here $e_{45}$ is directed from $v_5$ to $v_4$, and $e_{56}$ from $v_6$ to $v_5$,
as shown in Figure~\ref{fig:LW-plaquette-directed}.

The two half-edge labels on an internal edge are independent in
$\mathcal H_p^{\mathrm{LW}}$.
For an edge $e$ joining $v$ and $w$, define its matching projector on the
summand with half-edge labelings $a_v,a_w$ by
\begin{align}
    A_e\coloneqq\delta_{a_v(e),a_w(e)}\Id,
    \qquad
    A_p\coloneqq\prod_{e\subset\partial p}A_e.
    \label{eq:LW-edge-projectors}
\end{align}
The $A_e$ are commuting idempotents.
Their common image is the usual edge-labeled graph space:
\begin{align}
    \operatorname{Im}A_p
    \cong
    \bigoplus_{a:E(\Gamma_p)\to\Simp(\Cat{A})}
    \bigotimes_{i=1}^6
    \Hom{\Cat{A}}\!\left(
      1_{\Cat{A}},\,
      \bigotimes_{e\in E_{v_i}}a(e)^{\epsilon_e}\right),
    \label{eq:LW-matched-space}
\end{align}
where $\Gamma_p$ is the six-site neighborhood with its six exterior legs, depicted in \eqref{fig:LW-plaquette-cilliated};
the tensor products follow the table.
The map $J_p$ preserves these labels, so it restricts to an isomorphism
from the matching subspace of $\mathcal H_p^{\mathrm{cond}}$ onto
\eqref{eq:LW-matched-space}.

To define the plaquette projector on this image, realize $\Gamma_p$ as a
spine of a punctured neighborhood of $p$.
For a colored graph $\Gamma$, let $\Gamma[b]$ be the graph obtained by
inserting a $b$-loop around that puncture, clockwise on the page
\footnote{In our top-to-bottom convention of string diagrams, this is the same as the anticlockwise loop of~\cite{Runkel2020nonspherical}.}
.
Define
\begin{align}
    B_p^{\mathrm{LW}}\left(
        \left[\mathfig[width=.2\linewidth]{./tikz/LW/out/plaquette-directed.pdf}\right] 
    \right)
    &\coloneqq
    \frac{1}{\dim(\Cat{A})}
    \sum_{b\in\Simp(\Cat{A})}d_b^+
    \left[ \mathfig[width=.2\linewidth]{./tikz/LW/out/LW-Bp.pdf} \right]
    \label{eq:LW-loop-projector}
\end{align}
Return the graph to the fixed lattice using associators, duality, and
the composition-dual completeness relation
\eqref{eq:dualbasis-completeness}.
In particular, the contractible clockwise page loop evaluates to
$\lev_b\circ\rcoev_b$.
Thus \eqref{eq:LW-loop-projector} is precisely the projector
of~\cite[(4.16)]{Runkel2020nonspherical} in our conventions.
Extend it by zero on $\Ker A_p$. Then
\begin{align}
    A_pB_p^{\mathrm{LW}}=B_p^{\mathrm{LW}}
    =B_p^{\mathrm{LW}}A_p.
    \label{eq:LW-projector-identities}
\end{align}
The matching space is the fixed-graph presentation before filling the
puncture; its plaquette image gives the string-net space after filling it
\cite[Theorem~4.3]{Runkel2020nonspherical}.

\begin{mytheo}[label=thm:LW-sitewise-intertwiner]{The sitewise plaquette comparison}
    The isomorphism \eqref{eq:LW-sitewise-isomorphism} intertwines the
    two plaquette projectors:
    \begin{align}
        J_pB_p^{\mathrm{cond}}=B_p^{\mathrm{LW}}J_p.
        \label{eq:LW-sitewise-intertwiner}
    \end{align}
\end{mytheo}

\begin{proof}
\begingroup
\allowdisplaybreaks[4]
Let $\xi=\bigotimes_{i=1}^6\phi_i$.
Choose the composition-dual bases in Theorem~\ref{thm:Bp-multifus-simple}
compatibly with $g=\bigoplus_a a$:
\begin{align*}
    f^{g\otimes b^*}_{c;(a,\mu)}
    &\coloneqq (i_a\otimes\Id_{b^*})\iota^{a b^*}_{c;\mu},
    &f_{g\otimes b^*}^{c;(a,\mu)}
    &\coloneqq \pi^{a b^*}_{c;\mu}(p_a\otimes\Id_{b^*}),\\
    f^{b\otimes g}_{c;(a,\mu)}
    &\coloneqq (\Id_b\otimes i_a)\iota^{b a}_{c;\mu},
    &f_{b\otimes g}^{c;(a,\mu)}
    &\coloneqq \pi^{b a}_{c;\mu}(\Id_b\otimes p_a).
\end{align*}
At cuts $12,45$ we denote these inclusions and projections by
$\iota,\pi$, as in that theorem.
The common index $a$ at each cut and $p_ai_{a'}=\delta_{aa'}\Id_a$
show that $B_p^{\mathrm{cond}}$ vanishes on mismatched half-edge labels.
So does $B_p^{\mathrm{LW}}J_p$ by \eqref{eq:LW-projector-identities};
it suffices to consider matching inputs.

For each $b$, expand Runkel's loop insertion
\eqref{eq:LW-loop-projector} by \eqref{eq:dualbasis-completeness}
at the six boundary edges:
\[
    \sum_{\substack{\textcolor{DarkGreen}{c_{ij}};\\ \text{indices}}}
    \mathfig[width=.50\linewidth]{./tikz/LW/out/LW-Bp-fused.pdf}.
\]
The black vertices carry the components of $J_p(\xi)$; the starred
coupons are the left duals of the inclusions.
Unbend the vertex vectors using \eqref{eq:LW-local-inverses}, and sum
the canonical inclusions and projections by \eqref{eq:LW-completeness}.
The loop has cup
$\rcoev_b=(\Id_{b^*}\otimes\psi_b^{-1})\lcoev_{b^*}$ at site $1$
and cap $\lev_b$ at site $4$.

\newpage
The six local outputs are therefore
\begin{align}
    &J_p^{-1}B_p^{\mathrm{LW}}J_p(\xi)
    =\frac{1}{\dim(\Cat{A})}\sum_{\textcolor{red}{b}}d_b^+
      \sum_{\substack{\textcolor{DarkGreen}{c_{ij}};\\\mu_{ij}}}\notag\\*
    &\quad\mathfig[width=.94\linewidth,height=.72\textheight,keepaspectratio]{./tikz/LW/Theorem/out/lw-p18-overview.pdf}.
    \label{eq:LW-Bp}
\end{align}
By Theorem~\ref{thm:Bp-multifus-simple}, \eqref{eq:LW-Bp} equals
$B_p^{\mathrm{cond}}(\xi)$. Cancelling the isomorphism $J_p$ proves
\eqref{eq:LW-sitewise-intertwiner}.
\endgroup
\end{proof}

\begin{myremark}[label=rem:LW-idempotence]{Idempotence}
    The idempotence $(B_p^{\mathrm{cond}})^2=B_p^{\mathrm{cond}}$
    is already immediate from the general graphical calculus and the
    filling-hole identity~\maindoceqref{fig:3cond-punchHole}.
\end{myremark}

\end{document}

\documentclass[../main]{subfiles}

\ifSubfilesClassLoaded{%
    \usepackage{xr}
    \externaldocument[main-][nocite]{../out/main}[../../out/main.pdf]
    \newcommand{\maindocref}[1]{\ref{main-#1}}
    \newcommand{\maindoceqref}[1]{\eqref{main-#1}}
}{}

\begin{document}

\providecommand{\maindocref}[1]{\ref{#1}}
\providecommand{\maindoceqref}[1]{\eqref{#1}}

\section{%
Condensations data of the Quantum Double Model}
\label{sec:quantum-double-condensations}

In Section~\ref{sec:Levin-Wen} we obtained the Levin--Wen model by choosing the direct sum of the simple objects as the generator of $\Cat{A}$.
In this section we make another choice, which leads to Kitaev's quantum double model~\cite{Kitaev2003} in its generalization to Hopf algebras~\cite{BMCA2013hierarchy,Meusburger2017kitaev}.
We take $\Cat{A}$ to be the category of modules of a finite-dimensional Hopf algebra $H$, for example the group algebra of a finite group, and we choose the regular module $g = H_H$ as its generator.
For this to define a 2-condensation, $H$ has to be semisimple (Section~\ref{subsec:qd-2cond}).
As in Section~\ref{sec:Levin-Wen}, the first condensation is built from the tensor product of $\Cat{A}$ and its right adjoint; what changes is the second condensation.

The steps are also the same.
After recalling some facts about Hopf algebras, we write down the two condensations in Sections~\ref{subsec:qd-2cond}--\ref{subsec:qd-3cond}.
This time we do not decompose anything into simple objects: all the data are expressed through the structure maps of $H$ and its integrals.
In particular, the condensation algebra of the second condensation is $H$ itself with its product, whereas the Hopf coproduct $\Delta_H$ enters through the tensor product of $\Cat{A}$.
We then evaluate the eight steps of $B_p$ (Section~\ref{subsec:qd-plaquette}) and compare the result with Kitaev's model (Section~\ref{subsec:qd-comparison}).
Since we have cut each edge of the honeycomb lattice into two halves, the comparison takes place on the honeycomb lattice with each edge subdivided once.
There our space of states is the subspace on which the Gauss law holds at the trivalent vertices, and our $B_p$ is Kitaev's plaquette operator multiplied by the Gauss law projectors at the six bivalent vertices around $p$ (Theorem~\ref{thm:qd-sitewise-intertwiner}).

Let now $(H;\, \mu_H,\, \Delta_H,\, \eta_H,\, \varepsilon_H,\, S)$ be a finite-dimensional Hopf algebra over $\mathbb{C}$, and put $\Cat{A} \coloneqq \RMod_H(\nVecC{1})$.
Here we denote the Hopf comultiplication, unit, counit, and antipode as $\Delta_H,\, \eta_H,\, \varepsilon_H,\, S$, respectively. For simplicity, we abbreviate the structure maps of a Hopf algebra $H$ unless otherwise specified.
All modules and vector spaces in this section are finite-dimensional.
We use the Sweedler notation for the Hopf coproduct, i.e. $\Delta_H(h)=\sum h_{(1)}\otimes h_{(2)}$.
$\Cat{A}$ equipped with the tensor product $\otimes_{\Cat{A}} \colon \Cat{A}^{\boxtimes 2} \lto \Cat{A}$ given by the Hopf comultiplication $\Delta_H$.
The right $H$-action of the tensor product of two right $H$-modules $(M,\, \btl_M),\, (N,\, \btl_N) \in \Obj{\Cat{A}}$ is given by the Hopf coproduct:
\begin{align}
    (m \otimes_{\mathbb{C}} n) \btl h
    &= \sum (m \btl_M h_{(1)})\otimes_{\mathbb{C}} (n \btl_N h_{(2)}).
\end{align}
The monoical unit of $\Cat{A}$ is the trivial $H$-representation $\mathbb{C}_H$.

The left dual $(M^*,\, \btl_{M^*})$ of $(M,\, \btl_M) \in \Obj{\Cat{A}}$ has the underlying vector space $M^* \coloneqq \Hom{\nVecC{1}} (M,\, \mathbb{C})$, and the dual right $H$-action on $M^*$ is given by the antipode $S$:
\begin{align}
    (f \btl_{M^*} h)(m) \coloneqq f \bigl(m \btl_M S^{-1}(h)\bigr).
\end{align}
The left evaluation and coevaluation maps are given by
\begin{align}
    &\lev_M \colon M^* \otimes_{\Cat{A}} M \lto \mathbb{C}_H, 
    &f \otimes m &\lmto f(m), \\
    &\lcoev_M \colon \mathbb{C}_H \lto M \otimes_{\Cat{A}} M^*,
    &1_{\mathbb{C}} &\lmto \sum_\mu m_\mu \otimes_{\mathbb{C}} m^\mu,
\end{align}
respectively. The right dual $(\rdual{M},\, \btl_{\rdual{M}})$ is given by $(f \btl_{\rdual{M}} h)(m) \coloneqq f \bigl( m \btl_M S(h) \bigr)$. The right evaluation and coevaluation are similarly defined.

If $H$ is additionally semisimple, then Larson-Radford theorem~\cite[Theorem 2.5]{larson1988cosemisimple} applies to claim $S^2 = \Id_H$. 
In this case, for each $M \in \Obj{\Cat{A}}$, the canonical map $\psi_M \colon M \to M^{**},\; m \lmto \bigl(f \mapsto f(m)\bigr)$ becomes $H$-linear and gives the pivotal structure on $\Cat{A}$.
The dual right action is $(\xi \btl h)(v)=\xi(v \btl S(h))$; evaluations and coevaluations are the usual linear ones.

Fix the normalized two-sided integrals $\Lambda\in H$ and $\lambda\in H^*$:
\begin{align}
    \varepsilon_H(\Lambda)=1,
    \qquad \lambda(1_H)=1,
    \qquad \lambda(\Lambda)=\frac{1}{\dim_{\mathbb{C}}(H)}.
    \label{eq:qd-haar-normalizations}
\end{align}
By~\cite[Proposition 3]{larson1969associative}~\cite[Theorem 2.5]{larson1988cosemisimple}, such normalized integrals exists iff $H$ is semisimple.
We use the identities
\begin{align}
    h\Lambda=\Lambda h=\varepsilon_H(h)\Lambda,
    \qquad
    \sum h_{(1)}\lambda(h_{(2)})
    =\sum\lambda(h_{(1)})h_{(2)}=\lambda(h)1_H.
\end{align}
$\lambda\circ S=\lambda$, and
$\lambda(ab)=\lambda(ba)$.

\subsection{The 2-condensation from the regular module}
\label{subsec:qd-2cond}

Choose the generator $g=H_H$, the right regular module.
The adjunction $G\dashv F$ is given by
\begin{align}
    G\colon\nVecC{1}&\longrightarrow\Cat{A}, \\
    V &\lmto V \otimes_{\mathbb{C}} H
\end{align}
and 
\begin{align}
    F\colon\Cat{A}&\longrightarrow\nVecC{1},\\
    M &\lmto \Hom{H}(H,M),
\end{align}
where the right $H$-action on $G(V)$ is given by $(v \otimes_{\mathbb{C}} x) \btl h \coloneqq v\otimes_{\mathbb{C}} xh$ for each $v \in V$ and $x,\, h \in H$.
Evaluation at $1_H$ gives a natural isomorphism $\mathrm{ev}_{1_H}$ between $F$ and the forgetful functor $\Cat{A} \lto \nVecC{1}$:
\begin{align}
    \mathrm{ev}_{1_H}
    \coloneqq \bigl\{ F(M) \xrightarrow{\cong} M,\; f \lmto f(1_H) \bigr\}_{(M,\, \btl) \in \Obj{\Cat{A}}}
    \label{eq:qd-regular-evaluation}
\end{align}
Under this identification, the unit and counit of the adjunction $G \dashv F$ are given by
\begin{align}
    \eta_V \colon 
    V &\lto F\bigl(G(V)\bigr) \cong V \otimes_{\mathbb{C}} H, \\
    v &\lmto v \otimes_{\mathbb{C}} 1_H
\end{align}
and
\begin{align}
    p_M \colon
    G\bigl(F(M)\bigr) \cong M \otimes_{\mathbb{C}} H &\lto M, \\
    m \otimes_{\mathbb{C}} h &\lmto m \btl_M h,
    \label{eq:qd-lower-counit}
\end{align}
respectively.

By Proposition~\maindocref{prop:fin-ss-separable}, the adjunction $G \dashv F$ extends to a separable adjunction (Definition~\maindocref{def:separable-adjunction}) if and only if $(H;\, \mu_H,\, \eta_H)$ is a semisimple algebra.
In this case, we can explicitly construct a section of the counit $p \colon G \odot F \Longrightarrow \Id_{\Cat{A}}$ as follows:
\begin{align}
    s_M\colon M&\longrightarrow G\bigl(F(M)\bigr),\\
    m &\lmto \sum (m \btl_M \Lambda_{(1)})\otimes_{\mathbb{C}} S(\Lambda_{(2)}).
    \label{eq:qd-lower-section}
\end{align}
Indeed, by definition of a right $H$-module and the antipode axiom,
\begin{align}
    (p \circ s)_M (m)
    &= \sum (m \btl_M \Lambda_{(1)}) \btl_M S(\Lambda_{(2)}) \\
    &= \sum m \btl_M \bigl(\Lambda_{(1)} S(\Lambda_{(2)})\bigr) \\
    &= m \btl_M \bigl(\mu_H \circ (\Id_H \otimes_{\mathbb{C}} S) \circ \Delta_H(\Lambda) \bigr) \\
    &= m \btl_M \bigl(\eta_H \circ \varepsilon_H (\Lambda) \bigr) \\
    &= \varepsilon_H (\Lambda)\, m \\
    &= m
\end{align}
holds, i.e. $p \circ s = \Id_{\Id_{\Cat{A}}}$ and therefore constitutes a 2-condensation $G \colon \nVec{1} \lcond \Cat{A} \opcolon F$.
The normalization $\varepsilon_H (\Lambda) = 1$ exists thanks to the semisimplicity assumption on $H$.

The underlying vector space of the induced unital condensation algebra $FG(\mathbb{C}) \in \Obj{\nVecC{1}}$ is $H$, with structure maps
\begin{align}
    \mu_{\mathrm{sep}}(a\otimes b)&=ab,
    &\Delta_{\mathrm{sep}}(h)&=\sum h\Lambda_{(1)}\otimes S(\Lambda_{(2)}).
\end{align}
Indeed, $\End_H(H_H)\cong H$ by $a\mapsto(h\mapsto ah)$.
The coproduct $\Delta_{\mathrm{sep}}$ is the separability coproduct, whereas $\Delta_H$ is the Hopf coproduct.
If a Frobenius counit is included, its normalization is $\dim_{\mathbb{C}}(H) \lambda$.

The choice \eqref{eq:qd-lower-section} averages all copies of each simple module in
$H_H\cong\bigoplus_a a^{\oplus d_a}$.
In matrix units for $H\cong\bigoplus_a\operatorname{Mat}_{d_a}(\mathbb{C})$, it is given by
\begin{align}
    e=\sum_a\frac{1}{d_a}\sum_{r,s=1}^{d_a}E^a_{rs}\otimes E^a_{sr}.
\end{align}
Thus this section generally differs from the one we constructed in the proof of the Proposition~\maindocref{prop:fin-ss-separable}.

\subsection{Tensor product and coinduction}

The external tensor product induces an equivalence
\begin{align}
    \Phi\colon\Cat{A}\boxtimes\Cat{A}
    &\xrightarrow{\simeq}\RMod_{H \otimes_{\mathbb{C}} H} (\nVecC{1}), 
    \\
    M \boxtimes N &\lmto M \otimes_{\mathbb{C}} N,
    \label{eq:qd-deligne-equivalence}
\end{align}
where the right $H \otimes_{\mathbb{C}} H$-action is defined as $(m \otimes n)\btl (h \otimes_{\mathbb{C}} k) \coloneqq (m \btl_M h)\otimes_{\mathbb{C}}(n \btl_N k)$.
Under the equivalence \eqref{eq:qd-deligne-equivalence}, the tensor product functor is restriction along the Hopf comultiplication $\Delta_H$:
\begin{align}
    \otimes_{\Cat{A}} = \operatorname{Res}_{\Delta_H} \colon \RMod_{H \otimes_{\mathbb{C}} H} (\nVecC{1}) \lto \Cat{A}.
\end{align}
Its right adjoint is known as the \emph{coinduction}:
\begin{align}
    \Delta_{\Cat{A}}\coloneqq \operatorname{Coind}_{\Delta_H}
    \colon \Cat{A} &\lto \RMod_{H \otimes_{\mathbb{C}} H} (\nVecC{1}),
    \\
    M &\lmto \Hom{H}(H\otimes_{\mathbb{C}} H,\, M).
    \label{eq:qd-coinduction}
\end{align}
Here the right $H$-action on $H \otimes_{\mathbb{C}} H$ is
$(a\otimes_{\mathbb{C}} b)\btl h \coloneqq \sum ah_{(1)}\otimes_{\mathbb{C}} bh_{(2)}$, and the right $H\otimes_{\mathbb{C}} H$-action on $\Delta_{\Cat{A}}(M)$ is
\begin{align}
    \bigl(f\btl (h\otimes_{\mathbb{C}} k)\bigr)(a \otimes_{\mathbb{C}} b)
    \coloneqq f(ha \otimes_{\mathbb{C}} kb).
\end{align}
The unit and counit of the adjunction $\otimes_{\Cat{A}} \dashv \Delta_{\Cat{A}}$ are given by
\begin{align}
    \eta^{\Cat{A}}
    &\coloneqq 
    \Bigl\{\, 
        \substack{M \lto \Hom{H} \bigl(H \otimes_{\mathbb{C}} H,\, \operatorname{Res}_{\Delta_H}(M)\bigr),\\ 
        m \lmto \bigl( a\otimes_{\mathbb{C}} b \mapsto m \btl_M (a \otimes_{\mathbb{C}} b) \bigr)} 
    \,\Bigr\}_{(M;\btr_M) \in \Obj{\RMod_{H \otimes_{\mathbb{C}} H} (\nVecC{1})}} \\
    &\quad \colon \Id_{\RMod_{H \otimes_{\mathbb{C}} H} (\nVecC{1})} \Longrightarrow \Delta_{\Cat{A}} \otimes_{\Cat{A}}
\end{align}
and 
\begin{align}
    \epsilon^{\Cat{A}}
    &\coloneqq 
    \bigl\{\, 
        \substack{\operatorname{Res}_{\Delta_H}\bigl(\Hom{H} (H \otimes_{\mathbb{C}} H,\, M)\bigr) \lto M,\\ 
        f \lmto f(1_H \otimes_{\mathbb{C}} 1_H)} 
    \,\bigr\}_{M \in \Obj{\Cat{A}}} \\
    &\quad \colon \otimes_{\Cat{A}} \Delta_{\Cat{A}} \Longrightarrow \Id_{\Cat{A}}.
    \label{eq:qd-upper-adjunction}
\end{align}

\subsection{The unital condensation and the 3-condensation}
\label{subsec:qd-3cond}

The counit 
\eqref{eq:qd-upper-adjunction} has the section
\begin{align}
    \gamma^{\Cat{A}}_M \colon m \lmto \Bigl( a \otimes_{\mathbb{C}} b \mapsto \sum\lambda \bigl(aS(b_{(1)})\bigr)\,m \btl_M b_{(2)} \Bigr).
    \label{eq:qd-upper-section}
\end{align}
Indeed,
\begin{align}
    \epsilon^{\Cat{A}}_M\gamma^{\Cat{A}}_M(m) = \lambda(1_H)m = m.
\end{align}

\subsubsection{The coassociator}
\label{sec:qd-coassociator}

Since the Hopf comultiplication $\Delta_H$ is strictly coassociative, the associator of $\Cat{A} \coloneqq \RMod_H(\nVecC{1})$ becomes trivial: $a^{\Cat{A}}=\Id$.
The source and target of the coassociator $c^{\Cat{A}} \colon (\Id_{\Cat{A}} \boxtimes \Delta_{\Cat{A}}) \odot \Delta_{\Cat{A}} \Longrightarrow (\Delta_{\Cat{A}} \boxtimes \Id_{\Cat{A}}) \odot \Delta_{\Cat{A}}$ have the nested Hom description
\begin{align}
    \Hom{H^{\otimes_{\mathbb{C}} 2}}\!\left(H^{\otimes_{\mathbb{C}} 3},\,
        \Hom{H}(H^{\otimes_{\mathbb{C}} 2},M)\right) \in \Obj{\RMod_{H^{\otimes_{\mathbb{C}} 3}} (\nVecC{1})},
\end{align}
for each $M \in \Obj{\Cat{A}}$.
The right $H^{\otimes_{\mathbb{C}} 2}$-action on $H^{\otimes_{\mathbb{C}} 3}$ is right multiplication through
$\Id_H\otimes_{\mathbb{C}}\Delta_H$ for the source
$(\Id_{\Cat{A}}\boxtimes\Delta_{\Cat{A}})\Delta_{\Cat{A}}(M)$, and through
$\Delta_H\otimes_{\mathbb{C}}\Id_H$ for the target
$(\Delta_{\Cat{A}}\boxtimes\Id_{\Cat{A}})\Delta_{\Cat{A}}(M)$.
The inner Hom $\Hom{H}(H^{\otimes_{\mathbb{C}} 2},M)$ has the right $H^{\otimes_{\mathbb{C}} 2}$-action defined in \eqref{eq:qd-coinduction}, and the right $H^{\otimes3}$-action on the outer Hom is $(f\btl z)(w)=f(zw)$.
Substituting \eqref{eq:qd-upper-adjunction} into \maindoceqref{eq:coassoc-multifus} and \maindoceqref{eq:cinv-multifus} gives
\begin{align}
    &\bigl(c^{\Cat{A}}_M(f)\bigr)
        (a\otimes_{\mathbb{C}}b\otimes_{\mathbb{C}}d)
        (r\otimes_{\mathbb{C}}s)\notag\\
    &\quad=\sum f\bigl(ar_{(1)}\otimes_{\mathbb{C}}br_{(2)}
        \otimes_{\mathbb{C}}ds\bigr)(1_H\otimes_{\mathbb{C}}1_H),
    \label{eq:qd-coassociator-coinduction}\\
    &\bigl((c^{\Cat{A}}_M)^{-1}(g)\bigr)
        (a\otimes_{\mathbb{C}}b\otimes_{\mathbb{C}}d)
        (r\otimes_{\mathbb{C}}s)\notag\\
    &\quad=\sum g\bigl(ar\otimes_{\mathbb{C}}bs_{(1)}
        \otimes_{\mathbb{C}}ds_{(2)}\bigr)(1_H\otimes_{\mathbb{C}}1_H).
    \label{eq:qd-inverse-coassociator-coinduction}
\end{align}
Coinduction transitivity gives the common model $\Hom{H}(H^{\otimes3},M)$ via
\begin{align}
    f\longmapsto\bigl[z\longmapsto f(z)(1_H\otimes_{\mathbb{C}}1_H)\bigr],
    \label{eq:qd-coinduction-transitivity}
\end{align}
Here the entire inner Hom is evaluated by the adjunction counit $\epsilon^{\Cat{A}}_M$.
The right $H$-action on $H^{\otimes3}$ is through
$(\Id_H\otimes_{\mathbb{C}}\Delta_H)\Delta_H
=(\Delta_H\otimes_{\mathbb{C}}\Id_H)\Delta_H$.
Under these identifications, both $c^{\Cat{A}}_M$ and its inverse are the identity on $\Hom{H}(H^{\otimes3},M)$.

\subsubsection{The right Frobeniusator}

In the original Res/Coind model, the right Frobeniusator is
\begin{align}
    (\phi_r^{\Cat{A}})_{M,N}\colon
    (\Id_{\Cat{A}}\boxtimes\otimes_{\Cat{A}})
        (\Delta_{\Cat{A}}(M)\boxtimes N)
    \xrightarrow{\simeq}\Delta_{\Cat{A}}(M\otimes_{\Cat{A}}N).
\end{align}
The source has underlying vector space $\Delta_{\Cat{A}}(M)\otimes_{\mathbb{C}}N$, with action
\begin{align}
    (f\otimes_{\mathbb{C}}n)\btl(a\otimes_{\mathbb{C}}b)
    =\sum\bigl(f\btl(a\otimes_{\mathbb{C}}b_{(1)})\bigr)
        \otimes_{\mathbb{C}}(n\btl_N b_{(2)}).
\end{align}
For $f\in\Delta_{\Cat{A}}(M)$ and $n\in N$, substitution into \maindoceqref{eq:rFrob-multifus} gives
\begin{align}
    &\bigl((\phi_r^{\Cat{A}})_{M,N}(f\otimes_{\mathbb{C}}n)\bigr)
        (a\otimes_{\mathbb{C}}b)\notag\\
    &\quad=(\epsilon^{\Cat{A}}_M\otimes_{\mathbb{C}}\Id_N)
        \Bigl(\sum\bigl(f\btl(a\otimes_{\mathbb{C}}b_{(1)})\bigr)
            \otimes_{\mathbb{C}}(n\btl_N b_{(2)})\Bigr)
    \label{eq:qd-right-frobeniusator-mate}\\
    &\quad=\sum f(a\otimes_{\mathbb{C}}b_{(1)})
        \otimes_{\mathbb{C}}(n\btl_N b_{(2)}).
    \label{eq:qd-right-frobeniusator-coinduction}
\end{align}

\subsubsection{The inverse right Frobeniusator}

Its inverse in the same Res/Coind model is
\begin{align}
    (\phi_r^{\Cat{A}})^{-1}_{M,N}\colon
    \Delta_{\Cat{A}}(M\otimes_{\Cat{A}}N)
    \xrightarrow{\simeq}
    (\Id_{\Cat{A}}\boxtimes\otimes_{\Cat{A}})
        (\Delta_{\Cat{A}}(M)\boxtimes N).
\end{align}
For dual bases $\{n_\mu\}$ and $\{n^\mu\}$ of $N$ and $N^*$, substitute
$\rcoev_N(1_{\mathbb{C}})=\sum_\mu n^\mu\otimes_{\mathbb{C}}n_\mu$ and
$\rev_N(n\otimes_{\mathbb{C}}\xi)=\xi(n)$ into \maindoceqref{eq:rFinv-multifus}.
For $f\in\Delta_{\Cat{A}}(M\otimes_{\Cat{A}}N)$, this yields
\begin{align}
    &\bigl((\phi_r^{\Cat{A}})_{M,N}^{-1}(f)\bigr)
        (a\otimes_{\mathbb{C}}b)\notag\\
    &\quad=\sum_\mu(\Id_M\otimes_{\mathbb{C}}\rev_N)
        \Bigl(\sum f(a\otimes_{\mathbb{C}}b_{(1)})
            \otimes_{\mathbb{C}}(n^\mu\btl_{N^*}b_{(2)})\Bigr)
        \otimes_{\mathbb{C}}n_\mu\notag\\
    &\quad=\sum(\Id_M\otimes_{\mathbb{C}}\btl_N)
        \bigl(f(a\otimes_{\mathbb{C}}b_{(1)})
            \otimes_{\mathbb{C}}S(b_{(2)})\bigr),
    \label{eq:qd-inverse-right-frobeniusator-coinduction}
\end{align}
using $(n^\mu\btl_{N^*}b)(n)=n^\mu(n\btl_N S(b))$ and $S^{-1}=S$.

\subsubsection{Bilinearity and the splitting}

The above $\otimes_{\Cat{A}},\Delta_{\Cat{A}},\epsilon^{\Cat{A}},\gamma^{\Cat{A}}$ and these coherence maps give the unital condensation algebra $\Cat{A}$.
Its algebra unit is the functor $\nVecC{1}\to\Cat{A}$ sending $V$ to $V\otimes_{\mathbb{C}}\mathbb{C}_H$, with the standard unitors.
The higher coherence identities follow by taking mates of the associator identities.
This algebra splits into the free--forgetful unital 3-condensation
\begin{align}
    \Left{U}\colon\nVecC{2}
    \lcond\RMod_{\Cat{A}}(\nVecC{2})\opcolon U,
    \qquad \Left{U}(\Cat{V})=\Cat{V} \boxtimes \Cat{A}.
\end{align}
For a right $\Cat{A}$-module category $(\Cat{M},\btl_{\Cat{M}})$, the retraction and section functors are
\begin{align}
    \epsilon_{\Cat{M}}&=\btl_{\Cat{M}},\\
    \gamma_{\Cat{M}}&=(\btl_{\Cat{M}} \boxtimes \Id_{\Cat{A}})
        (\mhyphen \boxtimes \Delta_{\Cat{A}}(\mathbb{C}_H)).
\end{align}
The module-functor structure of $\gamma_{\Cat{M}}$ is induced by
\begin{align}
    &(\phi_r^{\Cat{A}})_{\mathbb{C}_H,M}^{-1}
        \circ(\phi_l^{\Cat{A}})_{M,\mathbb{C}_H}\colon\notag\\
    &\quad(\otimes_{\Cat{A}}\boxtimes\Id_{\Cat{A}})
        (M\boxtimes\Delta_{\Cat{A}}(\mathbb{C}_H))\notag\\
    &\qquad\longrightarrow(\Id_{\Cat{A}}\boxtimes\otimes_{\Cat{A}})
        (\Delta_{\Cat{A}}(\mathbb{C}_H)\boxtimes M),
\end{align}
where the unitors are understood.
The free--forgetful adjunction unit inserts $\mathbb{C}_H$.
Under the natural identification
\begin{align}
    \epsilon_{\Cat{M}}\gamma_{\Cat{M}}
    \cong
        (\mhyphen) \btl_{\Cat{M}} \bigl(\otimes_{\Cat{A}}\Delta_{\Cat{A}}(\mathbb{C}_H)\bigr),
\end{align}
the top retraction and section are
\begin{align}
    r_{\Cat{M}}&=\;\btl_{\Cat{M}}
        (\Id_{\Cat{M}} \boxtimes \epsilon^{\Cat{A}}_{\mathbb{C}_H}),\\
    i_{\Cat{M}}&=\;\btl_{\Cat{M}}
        (\Id_{\Cat{M}} \boxtimes \gamma^{\Cat{A}}_{\mathbb{C}_H}).
\end{align}
They are module natural transformations by the bilinearity of $\epsilon^{\Cat{A}}$ and $\gamma^{\Cat{A}}$.
Moreover, $r_{\Cat{M}}i_{\Cat{M}}=\Id$, since under $\Hom{H}(H\otimes_{\mathbb{C}}H,\mathbb{C}_H)\cong\Hom{\mathbb{C}}(H,\mathbb{C}_H)$, $f\mapsto f(\mhyphen\otimes 1_H)$, the underlying maps are
\begin{align}
    \Hom{\mathbb{C}}(H,\mathbb{C}_H)&\longrightarrow\mathbb{C}_H,
    &f&\longmapsto f(1_H),\\
    \mathbb{C}_H&\longrightarrow\Hom{\mathbb{C}}(H,\mathbb{C}_H),
    &z&\longmapsto[h\mapsto\lambda(h)z],
\end{align}
and $\lambda(1_H)=1$.

\subsection{The plaquette term}
\label{subsec:qd-plaquette}

For this choice of data, the eight steps defining $B_p$ can be evaluated directly using
$p,s,\gamma^{\Cat{A}},\epsilon^{\Cat{A}},\eta^{\Cat{A}}$.
We use the indices \maindoceqref{fig:hexagon-vertices} for each hexagonal plaquette:
\begin{align}
    \mathfig[width=.3\linewidth]{./tikz/Bp/out/hexagon-vertices.pdf}.
\end{align}
At an odd site we assign a vector space
\begin{align}
    H \otimes_{\mathbb{C}} H,
\end{align}
and at an even site we assign
\begin{align}
    \Hom{H}(H \otimes_{\mathbb{C}} H,\, H).
\end{align}
We implicitly apply the natural isomorphism \eqref{eq:qd-regular-evaluation}.

We fix a basis $\{\, h_\mu \in H \,\}_{\mu=1}^{\dim_{\mathbb{C}} H}$ of the underlying vector space $H$ and its dual basis $\{\, h^\mu \in H^* \,\}$.
The operator $B_p$ can be computed through the defining eight steps given by the subsection~\maindocref{sec:Bp-general}.
The result is as follows:
\begin{align}
    &B_p \left(
        \mathfig[width=.3\linewidth]{./tikz/Bp/out/QD-input.pdf}
    \right)
    = \sum
        \mathfig[width=.4\linewidth]{./tikz/Bp/out/QD-output.pdf}
    ,
\end{align}
where the even sites of the output are given by the following maps:
\begin{align}
    f^{\lambda\delta} (a \otimes_{\mathbb{C}} b)
    \coloneqq \sum
    &h^\lambda \bigl( S(\Lambda^6_{(3)}) \bigr) \\
    &h^{\delta} \bigl( S(\Lambda^2_{(3)}) f_2 (a \otimes_{\mathbb{C}} \Lambda^6_{(1)} b_{(1)})_{(2)} S (b_{(2)}) S(\Lambda^6_{(2)}) \bigr) \\
    &\times S(\Lambda^4_{(3)}) f_2 (a \otimes_{\mathbb{C}} \Lambda^6_{(1)} b_{(1)})_{(1)}
\end{align}
and
\begin{align}
    E_\mu{}^\nu (c \otimes_{\mathbb{C}} d)
    \coloneqq \sum
    &h^\nu \bigl( c S(d_{(1)}) \bigr) \\
    &\times h_\mu d_{(2)}
\end{align}
and
\begin{align}
    g_{\nu\delta}{}^{\mu\rho\sigma} (e \otimes_{\mathbb{C}} f)
    \coloneqq \sum
    &\lambda \Bigl(
        \begin{aligned}
            &\Lambda^1_{(1)} h_\nu S(\Lambda^3_{(1)}) S(e_{(1)}) S(\Lambda^7_{(1)})\\[-2pt]
            &\qquad\cdot S(h_1{}_{(2)}) S(h_\delta{}_{(1)}) S(\Lambda^2_{(1)})
        \end{aligned}
    \Bigr) \\
    &h^\mu \Biggl(
        f_4 \Biggl(
            \begin{aligned}
                &k_3 \Lambda^2_{(2)} h_\delta{}_{(2)} h_1{}_{(3)} \Lambda^7_{(2)} e_{(2)}\\[-2pt]
                &\quad\otimes_{\mathbb{C}} h_5\, f_6(k_1 \Lambda^7_{(3)} e_{(3)} \otimes_{\mathbb{C}} f)_{(1)}
            \end{aligned}
        \Biggr) \Lambda^3_{(2)}
    \Biggr) \\
    &h^\rho \bigl( S(\Lambda^3_{(3)}) \Lambda^5_{(1)} \bigr) \\
    &h^\sigma \bigl( k_5\, f_6(k_1 \Lambda^7_{(3)} e_{(3)} \otimes_{\mathbb{C}} f)_{(2)}\, \Lambda^5_{(2)} \bigr)  \\
    &\times S(\Lambda^5_{(3)}).
\end{align}
There are seven independent copies $\Lambda^i$ of the normalized integral $\Lambda \in H$.
All Sweedler sums below are taken jointly across the tensor factors and coefficient formulas.
Likewise, repeated occurrences of an evaluated $f_2$ or $f_6$ with different Sweedler indices denote components of the same evaluated element.

\begin{samepage}
We now evaluate the even output sites at $a\otimes_{\mathbb{C}}b$, $c\otimes_{\mathbb{C}}d$, and $e\otimes_{\mathbb{C}}f$, respectively, leaving the odd output sites unchanged.
Contracting the dual basis indices gives the following expression in $H^{\otimes_{\mathbb{C}}9}$, with its factors grouped by site:
\begin{align}
\begin{aligned}
    &B_p\left(
        \mathfig[width=.3\linewidth]{./tikz/Bp/out/QD-input.pdf}
    \right)
    (\underbrace{a\otimes_{\mathbb{C}}b}_{\text{site 2}};\,
    \underbrace{c\otimes_{\mathbb{C}}d}_{\text{site 4}};\,
    \underbrace{e\otimes_{\mathbb{C}}f}_{\text{site 6}})\\
    &=\sum\lambda\Biggl(
        \begin{aligned}
            &\Lambda^1_{(1)}c\,S(d_{(1)})S(\Lambda^3_{(1)})
                S(e_{(1)})S(\Lambda^7_{(1)})S(h_1{}_{(2)})\\[-2pt]
            &\qquad\cdot\Lambda^6_{(3)}b_{(3)}
                S\!\left(f_2(a\otimes_{\mathbb{C}}\Lambda^6_{(1)}b_{(1)})_{(2)}\right)
        \end{aligned}
    \Biggr)\\
    &\qquad
    \mathfig[width=.7\linewidth]{./tikz/Bp/out/QD-output-detailed.pdf}
    .
\end{aligned}
\label{eq:qd-plaquette-evaluated}
\end{align}
\end{samepage}
The sum in \eqref{eq:qd-plaquette-evaluated} involves the six independent copies
$\Lambda^1,\Lambda^3,\Lambda^4,\Lambda^5,\Lambda^6,\Lambda^7$.
The copy $\Lambda^2$ has disappeared by the identity
\begin{align}
    \sum\Lambda^2_{(4)}S(\Lambda^2_{(1)})
        \otimes_{\mathbb{C}}\Lambda^2_{(2)}S(\Lambda^2_{(3)})
    =1_H\otimes_{\mathbb{C}}1_H.
\end{align}
The three $f_2$-components and the two $f_6$-components in \eqref{eq:qd-plaquette-evaluated} belong to their respective shared coproducts.
The factor $\Lambda^3_{(2)}d_{(2)}$ multiplies the output of $f_4$ on the right by $H$-linearity.

The detailed computation is given in Appendix~\maindocref{app:qd-detailed-computation}.

\subsection{Comparison with Kitaev's quantum double model}
\label{subsec:qd-comparison}

\begin{figure}[H]
    \centering
    \includegraphics[width=0.5\linewidth]{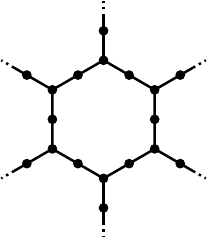}
    \caption{A honeycomb lattice all of whose edges are stratified by exactly one point}
    \label{fig:hexagon-split}
\end{figure}%

To compare \eqref{eq:qd-plaquette-evaluated} with Kitaev's quantum double model of a Hopf algebra~\cite{Meusburger2017kitaev}, we use the subdivided honeycomb lattice in Figure~\ref{fig:hexagon-split}.
We distinguish the Gauss constraints at its original trivalent vertices from those at the inserted bivalent vertices.

\subsubsection{Kitaev's quantum double model}
\label{sec:qd-kitaev-model}

We retain the semisimplicity assumption on $H$ and the normalization \eqref{eq:qd-haar-normalizations}.
We use the operator conventions of~\cite[Definitions 3.1--3.2]{Meusburger2017kitaev}, with some changes compatible with the right $H$-module structures; all tensor products below are over $\mathbb C$.
For a finite oriented lattice $\Gamma$, its state space is
\begin{align}
    \mathcal H_\Gamma\coloneqq\bigotimes_{e\in E(\Gamma)}H,
\end{align}
with one copy of $H$ on each edge.
The neighborhood of one plaquette in Figure~\ref{fig:hexagon-split} is
\begin{align}
    \label{fig:QD-plaquette}
    \mathfig[]{./tikz/QD/out/plaquette-split.pdf}
\end{align}
It contains twelve boundary edges and six exterior edges, and hence describes $H^{\otimes18}$.
The six additional boundary vertices are bivalent.

On a single edge, define
\begin{align}
    R_+^h(x)&\coloneqq xh,
    &R_-^h(x)&\coloneqq hx,\notag\\
    T_+^\alpha(x)&\coloneqq\sum\alpha(x_{(1)})x_{(2)},
    &T_-^\alpha(x)&\coloneqq\sum\alpha(x_{(2)})x_{(1)},
    \label{eq:qd-kitaev-triangle-operators}
\end{align}
for $h,x\in H$ and $\alpha\in H^*$.
Operators supported on specified edges act as the identity on all other factors.

\subsubsection{The vertex operator}

At a vertex $v$, choose an initial incident edge and list the incident edges
$e_1,\ldots,e_d$ counterclockwise from it.
Suppose all the edges are directed.  
The vertex operator is defined for each $h \in H$:
\begin{align}
    A_v^h\coloneqq\sum\bigotimes_{i=1}^d
    \begin{cases}
        R_+^{h_{(i)}},&e_i\text{ is incoming at }v,\\
        R_-^{S(h_{(i)})},&e_i\text{ is outgoing at }v.
    \end{cases}
    \label{eq:qd-kitaev-vertex-operator}
\end{align}
Thus an incoming edge carries $x\mapsto xh_{(i)}$, while an outgoing edge carries
$x\mapsto S(h_{(i)})x$.
The choice of initial edge is a cilium and fixes the order of the coproduct legs.

For instance, direct the edges of the lattice in Figure~\ref{fig:hexagon-split} as follows:
\begin{align}
    \label{fig:plaquette-directed}
    \mathfig[]{./tikz/QD/out/plaquette-split-directed.pdf}.
\end{align}
There are three types of vertices in the directed lattice \eqref{fig:plaquette-directed}.
On a bivalent vertex $v$, $A_v^h$ acts as follows:
\begin{align}
    A_v^h \left(\quad
        \mathfig[]{./tikz/QD/out/bivalent-A-input.pdf} 
        \quad\right) 
    &= \sum 
        \mathfig[]{./tikz/QD/out/bivalent-A-output.pdf}.
\end{align}
On a trivalent vertex $v$, $A_v^h$ acts as follows:
\begin{align}
    A_v^h \left( 
        \mathfig[]{./tikz/QD/out/trivalent1-A-input.pdf}
    \right) 
    &= \sum
        \mathfig[]{./tikz/QD/out/trivalent1-A-output.pdf}, \\
    A_v^h \left( 
        \mathfig[]{./tikz/QD/out/trivalent2-A-input.pdf}
    \right) 
    &= \sum
        \mathfig[]{./tikz/QD/out/trivalent2-A-output.pdf}.
\end{align}

\subsubsection{The plaquette operator}

For a plaquette $p$, choose a basepoint and write its counterclockwise boundary path as
\begin{align}
    \partial p=e_1^{\epsilon_1}\circ\cdots\circ e_m^{\epsilon_m},
    \qquad \epsilon_i\in\{+1,-1\}.
\end{align}
Here paths are composed from right to left: the edge $e_m^{\epsilon_m}$ is traversed first.
The sign is positive when the traversal agrees with the edge orientation.
For example, the sign of the directed lattice \eqref{fig:plaquette-directed} is as follows when we choose a basepint as the top vertex:
\begin{align}
    \mathfig[]{./tikz/QD/out/plaquette-bdy-sign.pdf}.
\end{align}
With this written order, the face operator uses the opposite coproduct of $H^*$.
Equivalently, using the usual Sweedler notation for $\Delta_{H^*}^{(m-1)}(\alpha)$, we assign its legs to the edges in reverse order:
\begin{align}
    B_p^\alpha\coloneqq\sum\bigotimes_{i=1}^m
    \begin{cases}
        T_+^{\alpha_{(m+1-i)}},&\epsilon_i=+1,\\
        T_-^{\alpha_{(m+1-i)}\circ S},&\epsilon_i=-1.
    \end{cases}
    \label{eq:qd-kitaev-face-operator}
\end{align}
Here the coproduct of $H^*$ is dual to multiplication in $H$:
under the canonical identification
$H^*\otimes_{\mathbb C}H^*\cong(H\otimes_{\mathbb C}H)^*$,
the map $\Delta_{H^*}\colon H^*\longrightarrow H^*\otimes_{\mathbb C}H^*$
is defined by\footnote{We implicitly use the isomorphism $H^* \otimes_{\mathbb{C}} H^* \cong (H\otimes_{\mathbb{C}} H)^*$.}
\begin{align}
    \Delta_{H^*}(\alpha)(x \otimes_{\mathbb{C}} y)
        \coloneqq\alpha(xy)
\end{align}
for all $\alpha\in H^*$ and $x,y\in H$.
Thus, in Sweedler notation,
\begin{align}
    \Delta_{H^*}(\alpha)&\eqqcolon\sum\alpha_{(1)}\otimes_{\mathbb C}\alpha_{(2)},\\
    \sum\alpha_{(1)}(x)\alpha_{(2)}(y)&=\alpha(xy),\\
    \sum\alpha_{(1)}(x_1)\cdots\alpha_{(m)}(x_m)&=\alpha(x_1\cdots x_m).
\end{align}
For example, we can compute $B_p^\alpha$ on the directed lattice \eqref{fig:plaquette-directed} as follows:
\begin{align}
    \label{eq:qd-kitaev-plaquette-explicit}
    &B_p^{\alpha} \left(  
        \mathfig[width=.4\linewidth]{./tikz/QD/out/B-input.pdf}
    \right) 
    \\
    &= \sum \alpha \bigl(S(x_{12}{}_{(2)}) \cdots S(x_7{}_{(2)}) x_6{}_{(1)} \cdots x_1{}_{(1)}\bigr)
        \mathfig[width=.4\linewidth]{./tikz/QD/out/B-output.pdf}.
\end{align}

We denote the normalized local terms as
\begin{align}
    A_v\coloneqq A_v^\Lambda,
    \qquad B_p^{\mathrm{Kit}}\coloneqq B_p^\lambda.
    \label{eq:qd-kitaev-local-terms}
\end{align}
For a fixed cilium, these operators satisfy
\begin{align}
    A_v^h\circ A_v^k=A_v^{kh},
    \qquad B_p^\alpha\circ B_p^\beta=B_p^{\beta * \alpha},
\end{align}
where $*$ is convolution in $H^*$, defined by $\alpha * \beta \coloneqq \mu_{\mathbb{C}} \circ (\alpha \otimes_{\mathbb{C}} \beta)\circ \Delta_H$~\cite[Lemma 3.3]{Meusburger2017kitaev}.
Since $\Lambda^2=\Lambda$ and $\lambda*\lambda=\lambda$, this gives
\begin{align}
    A_v^2=A_v,\qquad (B_p^{\mathrm{Kit}})^2=B_p^{\mathrm{Kit}}.
\end{align}
The integral-valued operators are independent of the cilia and obey
\begin{align}
    [A_v,A_w]=0,\qquad
    [B_p^{\mathrm{Kit}},B_q^{\mathrm{Kit}}]=0,\qquad
    [A_v,B_p^{\mathrm{Kit}}]=0
    \label{eq:qd-kitaev-commuting-projectors}
\end{align}
for all vertices and plaquettes~\cite[Lemma 3.5]{Meusburger2017kitaev}.

Both types of vertices in \eqref{fig:QD-plaquette} carry a Gauss projector.
For a bivalent vertex with incoming factor $x$ followed by outgoing factor $y$ in its chosen order,
\begin{align}
    A_v(x\otimes y)=\sum x\Lambda_{(1)}\otimes S(\Lambda_{(2)})y.
    \label{eq:qd-kitaev-bivalent-vertex}
\end{align}
At a trivalent vertex the same rule uses three coproduct legs and includes its exterior edge.
Consequently, imposing only the six trivalent Gauss constraints on this neighborhood
must be distinguished from imposing the constraints at all twelve vertices.

On the full lattice the commuting local terms define
\begin{align}
    H^{\mathrm{Kit}}\coloneqq
    \sum_v(\Id-A_v)+\sum_p(\Id-B_p^{\mathrm{Kit}}),
\end{align}
with its ground state subspace
\begin{align}
    \mathcal H_0
    &\coloneqq\Ker(H^{\mathrm Kit})\notag\\
    &=\operatorname{Im}\left(\prod_v A_v\prod_p B_p^{\mathrm{Kit}}\right).
    \label{eq:qd-kitaev-protected-space}
\end{align}
The factors $A_v$ impose gauge invariance and the factors $B_p^{\mathrm{Kit}}$ impose flatness.
For $H=\mathbb C[G]$, the normalizations become
\begin{align}
    \Lambda\coloneqq\frac{1}{|G|}\sum_{g\in G}g,
    \qquad \lambda(g)\coloneqq\delta_{g,1_G}.
\end{align}
Then $A_v$ averages the transformations $x\mapsto xg$ on incoming edges and
$x\mapsto g^{-1}x$ on outgoing edges, while
\eqref{eq:qd-kitaev-plaquette-explicit} keeps precisely the configurations with
$x_{12}^{-1}\cdots x_7^{-1}x_6\cdots x_1=1_G$.

\subsubsection{The sitewise comparison of the plaquette projectors}
\label{sec:qd-sitewise-comparison}

We denote the operator computed in \eqref{eq:qd-plaquette-evaluated} by
$B_p^{\mathrm{cond}}$. Its domain vector space form
\begin{align}
    \mathcal{H}^{\text{cond}}_p\coloneqq
    \bigl(H^{\otimes2}\otimes\Hom{H}(H^{\otimes2},H)\bigr)^{\otimes3}.
\end{align}
The edge state space of the same neighborhood is $H^{\otimes18}$.
We order its factors as $x_1,\ldots,x_{12},y_1,\ldots,y_6$, where
$y_i$ is the exterior edge incident to site $i$.
The labels $x_i$ are those in \eqref{eq:qd-kitaev-plaquette-explicit}.

To begin with, we define a map
\begin{align}
    J_p \colon \mathcal{H}^{\text{cond}}_p &\lto H^{\otimes 18},
\end{align}
whose image agrees with the image of the product of six Gauss law projectors on six trivalent vertices.
Number the six original trivalent vertices $v_1,\ldots,v_6$ by site index $i$.
Put $N\coloneqq\dim_{\mathbb C}H$. Using the normalized integrals
\eqref{eq:qd-haar-normalizations}, define the local maps of odd sites by
\begin{align}
    J_{\mathrm{odd}} \colon H^{\otimes 2} 
    &\lto H^{\otimes 3}, 
    \\
    h \otimes k 
    &\lmto \sum S(\Lambda_{(1)})\otimes h\Lambda_{(2)} \otimes k\Lambda_{(3)},
    \label{eq:qd-local-kernels-odd}
\end{align}
and for even sites,
\begin{align}
        J_{\mathrm{even}} \colon \Hom{H} (H^{\otimes 2},\, H)
    &\lto H^{\otimes 3},
    \\
    f 
    &\lmto N\sum f(\Lambda_{(1)}\otimes\Lambda'_{(1)}) \otimes S(\Lambda'_{(2)})\otimes S(\Lambda_{(2)}).
    \label{eq:qd-local-kernels-even}
\end{align}
Here $\Lambda$ and $\Lambda'$ in the even formula are independent copies;
all copies used at distinct sites are independent as well.
The three factors in each formula are linearly ordered counterclockwise from
the same cilium as in \eqref{eq:qd-kitaev-vertex-operator} and its
local examples. In the formula of even sites, the dual factor for the second
input of $f$ precedes the dual factor for its first input.
Place the factors on the incident edges as follows:
\begin{center}
\begin{tabular}{ccl}
    \toprule
    Site &Local output & Fixed counterclockwise edge order \\
    \midrule
    $1$ & $J_{\mathrm{odd}}(h_1\otimes k_1)$ & $(y_1,x_{12},x_1)$ \\
    $2$ & $J_{\mathrm{even}}(f_2)$ & $(x_{10},x_{11},y_2)$ \\
    $3$ & $J_{\mathrm{odd}}(h_3\otimes k_3)$ & $(x_9,y_3,x_8)$ \\
    $4$ & $J_{\mathrm{even}}(f_4)$ & $(y_4,x_6,x_7)$ \\
    $5$ & $J_{\mathrm{odd}}(h_5\otimes k_5)$ & $(x_4,x_5,y_5)$ \\
    $6$ & $J_{\mathrm{even}}(f_6)$ & $(x_3,y_6,x_2)$ \\
    \bottomrule
\end{tabular}
\end{center}
The tensor product of these six maps, regrouped into the stated edge
order, defines $J_p\colon\mathcal{H}^{\text{cond}}_p\longrightarrow H^{\otimes18}$.
Each site supplies exactly the three half-edges incident to that same
vertex. In particular, no vertex is permuted in this definition.

\begin{mylem}[label=lem:qd-trivalent-gauss-image]{The trivalent Gauss image}
    The map $J_p$ is an injective linear map from $\mathcal{H}^{\text{cond}}_p$
    onto the common image of the six trivalent Gauss law projectors:
    \begin{align}
        \operatorname{Im}J_p
        =\operatorname{Im}\left(\prod_{i=1}^6 A_{v_i}\right)
        =\bigcap_{i=1}^6\operatorname{Im}A_{v_i}.
        \label{eq:qd-trivalent-gauss-image}
    \end{align}
\end{mylem}

\begin{proof}
In the local calculations below, write only the three edge factors
incident to $v_i$, in the fixed counterclockwise order of the table.
The Frobenius identities are
\begin{equation}
 N\sum\Lambda_{(1)}\lambda(S(\Lambda_{(2)})a)
 =a
 =N\sum\lambda(a\Lambda_{(1)})S(\Lambda_{(2)}).
 \label{eq:qd-frobenius-identities}
\end{equation}

For $i=1,3,5$, consider the linear automorphism on $H^{\otimes 3}$
\begin{align*}
    \Phi\colon t\otimes h\otimes k
    &\longmapsto\sum S(t_{(1)})\otimes ht_{(2)}\otimes kt_{(3)},
\end{align*}
whose inverse is given by
\begin{align}
    \Phi^{-1}\colon u\otimes v\otimes w
    &\longmapsto\sum S(u_{(3)})\otimes vu_{(1)}\otimes wu_{(2)}.
\end{align}
They are inverse by the antipode axioms and $S^2=\Id_H$.
By \eqref{eq:qd-kitaev-vertex-operator} and
$t\Lambda=\varepsilon_H(t)\Lambda$,
\begin{align}
    A_{v_i}\!\left( \Phi(t \otimes h \otimes k) \right)
    &= \sum S(\Lambda_{(1)})S(t_{(1)})\otimes ht_{(2)}\Lambda_{(2)} \otimes kt_{(3)}\Lambda_{(3)} \\
    &= \sum S \bigl(\{t\Lambda\}_{(1)}\bigr) \otimes h \{t\Lambda\}_{(2)} \otimes k \{t\Lambda\}_{(3)} \\
    &= \varepsilon_H(t)J_{\mathrm{odd}}(h\otimes k)
\end{align}
holds for each $t,\, h,\, k \in H$.
Since $\Phi$ is surjective, it shows that $\operatorname{Im} A_{v_i} \subset \operatorname{Im} J_{\text{odd}}$.
Taking $t=\Lambda$ shows that $\operatorname{Im} A_{v_i} \supset \operatorname{Im} J_{\text{odd}}$ and therefore $\operatorname{Im} A_{v_i} = \operatorname{Im} J_{\text{odd}}$.
Moreover, $J_{\mathrm{odd}}$ is injective, since $\Phi$ is an
isomorphism and $\Lambda\ne0$. 

For $i=2,4,6$, the formula \eqref{eq:qd-local-kernels-even} extends
to a linear isomorphism
\begin{align}
    \Psi \colon 
    \Hom{\mathbb C}(H^{\otimes2},H) &\lto H^{\otimes 3}, \\
    f &\lmto N\sum f(\Lambda_{(1)}\otimes\Lambda'_{(1)}) \otimes S(\Lambda'_{(2)})\otimes S(\Lambda_{(2)}).
\end{align}
By \eqref{eq:qd-frobenius-identities}, its inverse is
\begin{align}
    \Psi^{-1}\colon
    u\otimes v\otimes w
    \longmapsto
    \left[a\otimes b\longmapsto Nu\lambda(wa)\lambda(vb)\right].
\end{align}
Under this identification, and using \eqref{eq:qd-frobenius-identities} and $\lambda(ab) = \lambda(ba)$, \eqref{eq:qd-kitaev-vertex-operator} gives
\begin{align}
    \Psi^{-1}A_{v_i}\Psi
    \colon \Hom{\mathbb{C}} (H^{\otimes 2},\, H) &\lto \Hom{\mathbb{C}} (H^{\otimes 2},\, H), \\
    f &\lmto \left[ a \otimes b \mapsto \sum f\bigl(a S(\Lambda_{(3)}) \otimes b S(\Lambda_{(2)})\bigr) \Lambda_{(1)} \right].
\end{align}
For each $f \in \Hom{\mathbb{C}} (H^{\otimes 2},\, H)$,
\begin{align}
    &\Psi^{-1}A_{v_i}\Psi(f) \bigl( (a \otimes b) \btl h \bigr)
    \\
    &= \sum f \bigl(ah_{(1)} S(\Lambda_{(3)}) \otimes bh_{(2)} S(\Lambda_{(2)}) \bigr) \Lambda_{(1)}
    \\
    &= \sum f \Bigl(a \bigl\{ h S(\Lambda_{(2)}) \bigr\}_{(1)} \otimes b \bigl\{ h S(\Lambda_{(2)}) \bigr\}_{(2)} \Bigr) \Lambda_{(1)}.
\end{align}
By using $h \Lambda = \Lambda h = \varepsilon_H(h) \Lambda$, the counit and antipode axioms, and $S^2=\Id_H$, we obtain
\begin{align}
    &\sum h S(\Lambda_{(2)}) \otimes \Lambda_{(1)} \\
    &= (\mu_H \otimes \Id_H) \Bigl(h \otimes \bigl((S \otimes \Id_H) \circ \OP{\Delta}_H(\Lambda)\bigr) \Bigr) \\
    &= (\mu_H \otimes \Id_H) \Bigl( \bigl((\Id_H \otimes \varepsilon_H) \circ \OP{\Delta}_H(h)\bigr) \otimes \bigl((S \otimes \Id_H) \circ \OP{\Delta}_H(\Lambda)\bigr) \Bigr) \\
    &= \sum (\mu_H \otimes \Id_H) \circ (\Id_H \otimes S \otimes \Id_H) \bigl(h_{(2)} \otimes \varepsilon_H(h_{(1)}) \OP{\Delta}_H(\Lambda)\bigr) \\
    &= \sum h_{(2)} S \bigl( \{ \Lambda h_{(1)} \}_{(2)} \bigr) \otimes \{ \Lambda h_{(1)} \}_{(1)} \\
    &= \sum h_{(3)} S (\Lambda_{(2)} h_{(2)}) \otimes \Lambda_{(1)} h_{(1)} \\
    &= \sum h_{(3)} S (h_{(2)}) S(\Lambda_{(2)}) \otimes \Lambda_{(1)} h_{(1)} \\
    &= \sum S(\Lambda_{(2)}) \otimes \Lambda_{(1)} h.
\end{align}
Hence,
\begin{align}
    \Psi^{-1}A_{v_i}\Psi(f) \bigl( (a \otimes b) \btl h \bigr)
    &= \sum f \bigl(aS(\Lambda_{(3)}) \otimes bS(\Lambda_{(2)}) \bigr) \Lambda_{(1)} h \\
    &= \bigl(\Psi^{-1}A_{v_i}\Psi(f)(a \otimes b)\bigr) \btl h.
\end{align}
i.e. $\operatorname{Im} \Psi^{-1}A_{v_i}\Psi \subset \Hom{H}(H^{\otimes 2},\, H)$
and shows $\operatorname{Im} A_{v_i} \subset \operatorname{Im} J_{\text{even}}$, because $J_{\text{even}} = \Psi|_{\Hom{H}(H^{\otimes 2},\, H)}$.
Conversely, if $f \in \Hom{H}(H^{\otimes 2},\, H)$, then
\begin{align}
    &\Psi^{-1}A_{v_i}\Psi(f)(a \otimes b)
    \\
    &= \sum f\bigl(a S(\Lambda_{(3)}) \otimes b S(\Lambda_{(2)})\bigr) \Lambda_{(1)} \\
    &= \sum f (a \otimes b) S(\Lambda_{(2)}) \Lambda_{(1)} \\
    &= f(a \otimes b).
\end{align}
Hence the restriction $\Psi^{-1}A_{v_i}\Psi|_{\Hom{H}(H^{\otimes 2},\, H)}$ is an identity onto its image. 
Therefore $\Psi \circ (\Psi^{-1} A_{v_i} \Psi)|_{\Hom{H}(H^{\otimes 2},\, H)} = J_{\text{even}}$ holds and shows $\operatorname{Im} A_{v_i} \supset \operatorname{Im} J_{\text{even}}$.
Moreover, $J_{\mathrm{even}}$ is injective as a restriction of the isomorphism $\Psi$.

The six triples in the table partition all eighteen edge factors.
After regrouping, $J_p$ is the tensor product of the six injective local
maps, and each $A_{v_i}$ acts only on the corresponding triple.
Thus $J_p$ is injective, and the local image equalities, together with
the commutativity of the six projectors, give
\begin{align}
    \operatorname{Im}J_p
    =\operatorname{Im}\left(\prod_{i=1}^6A_{v_i}\right)
    =\bigcap_{i=1}^6\operatorname{Im}A_{v_i}.
\end{align}
All these images are subspaces of the same $H^{\otimes18}$, proving
\eqref{eq:qd-trivalent-gauss-image} as an equality of subspaces.
\end{proof}

As was suggested from the graphical calculus, the operator $B_p^{\text{cond}}$ can be regarded as an operator on $\operatorname{Im} J_p = \bigcap_{i=1}^6 \operatorname{Im} A_{v_i}$.
Physically, at the trivalent vertices, $B_p^{\text{cond}}$ locally acts only on the gauge invariant subspace of the entire vector space $H^{\otimes 3}$ of the ordinary quantum double model.

\begin{mytheo}[label=thm:qd-sitewise-intertwiner]{The sitewise plaquette comparison}
    \begin{align}
        J_p B_p^{\mathrm{cond}}= \left( \prod_{\substack{w \in \partial p, \\ \text{bivalent}}} A_w \right)  B_p^{\mathrm{Kit}}J_p.
        \label{eq:qd-sitewise-intertwiner}
    \end{align}
    Consequently, $B_p^{\mathrm{cond}}$ is idempotent. 
\end{mytheo}

\begin{proof}
Straightforward calculation.
All outputs below are grouped by site in the fixed local orders of the table.
In the bivalent projectors, use
\[
\begin{array}{c|cccccc}
 &\Lambda^1&\Lambda^3&\Lambda^4&\Lambda^5&\Lambda^6&\Lambda^7\\
 (x_{\mathrm{in}},x_{\mathrm{out}})
 &(x_7,x_8)&(x_6,x_5)&(x_9,x_{10})&(x_4,x_3)&(x_{11},x_{12})&(x_2,x_1).
\end{array}
\]
The copies $\Lambda^8,\ldots,\Lambda^{16}$ occur in $J_p$ in site order;
all coproducts are shared.
On
\[
 (h_1\otimes k_1)\otimes f_2\otimes(h_3\otimes k_3)
 \otimes f_4\otimes(h_5\otimes k_5)\otimes f_6,
\]
\eqref{eq:qd-plaquette-evaluated} and
\eqref{eq:qd-local-kernels-odd}, \eqref{eq:qd-local-kernels-even}
give the left-hand side as
\begin{equation}
\begin{aligned}
 &N^3\sum\lambda\Biggl(\begin{aligned}
 &\Lambda^1_{(1)}\Lambda^{12}_{(1)}
  S(\Lambda^{13}_{(1)})S(\Lambda^3_{(1)})
  S(\Lambda^{15}_{(1)})S(\Lambda^7_{(1)})S(h_1{}_{(2)})\\[-2pt]
 &\qquad\cdot\Lambda^6_{(3)}\Lambda^{10}_{(3)}
  S\!\left(f_2(\Lambda^9_{(1)}
      \otimes\Lambda^6_{(1)}\Lambda^{10}_{(1)})_{(2)}\right)
 \end{aligned}\Biggr)\\[2pt]
 &\qquad\cdot\Bigl(S(\Lambda^8_{(1)})
    \otimes S(\Lambda^6_{(4)})h_1{}_{(1)}\Lambda^8_{(2)}
    \otimes S(\Lambda^7_{(4)})\Lambda^8_{(3)}\Bigr)\\[3pt]
 &\qquad\otimes\Bigl(
    S(\Lambda^4_{(3)})
    f_2(\Lambda^9_{(1)}
        \otimes\Lambda^6_{(1)}\Lambda^{10}_{(1)})_{(1)}
    \otimes S(\Lambda^{10}_{(4)})
    \otimes S(\Lambda^9_{(2)})\Bigr)\\[3pt]
 &\qquad\otimes\Bigl(S(\Lambda^{11}_{(1)})
    \otimes h_3\Lambda^4_{(1)}\Lambda^{11}_{(2)}
    \otimes S(\Lambda^1_{(2)})\Lambda^4_{(2)}\Lambda^{11}_{(3)}\Bigr)\\[3pt]
 &\qquad\otimes\Biggl(\begin{aligned}
 &f_4\!\left(\begin{aligned}
 &k_3 f_2(\Lambda^9_{(1)}
     \otimes\Lambda^6_{(1)}\Lambda^{10}_{(1)})_{(3)}
    S(\Lambda^{10}_{(2)})S(\Lambda^6_{(2)})\\[-2pt]
 &\qquad\cdot h_1{}_{(3)}\Lambda^7_{(2)}\Lambda^{15}_{(2)}\\[-2pt]
 &\quad\otimes h_5
     f_6(k_1\Lambda^7_{(3)}\Lambda^{15}_{(3)}
          \otimes\Lambda^{16}_{(1)})_{(1)}
 \end{aligned}\right)\Lambda^3_{(2)}\Lambda^{13}_{(2)}\\[-2pt]
 &\qquad\otimes S(\Lambda^{13}_{(3)})
    \otimes S(\Lambda^{12}_{(2)})
 \end{aligned}\Biggr)\\[3pt]
 &\qquad\otimes\Biggl(\begin{aligned}
 &S(\Lambda^{14}_{(1)})
    \otimes S(\Lambda^3_{(3)})\Lambda^5_{(1)}\Lambda^{14}_{(2)}\\[-2pt]
 &\qquad\otimes k_5
    f_6(k_1\Lambda^7_{(3)}\Lambda^{15}_{(3)}
          \otimes\Lambda^{16}_{(1)})_{(2)}
      \Lambda^5_{(2)}\Lambda^{14}_{(3)}
 \end{aligned}\Biggr)\\[3pt]
 &\qquad\otimes\Bigl(S(\Lambda^5_{(3)})
    \otimes S(\Lambda^{16}_{(2)})
    \otimes S(\Lambda^{15}_{(4)})\Bigr).
\end{aligned}
\label{eq:qd-sitewise-left-evaluated}
\end{equation}

By \eqref{eq:qd-kitaev-vertex-operator},
\eqref{eq:qd-kitaev-plaquette-explicit}, and the definitions of $J_p$,
the right-hand side is
\begin{equation}
\begin{aligned}
&N^3\sum\lambda\Biggl(\begin{aligned}
 &S(\Lambda^8_{(3)})S(h_1{}_{(2)})\Lambda^{10}_{(2)}
   S\!\left(f_2(\Lambda^9_{(1)}\otimes\Lambda^{10}_{(1)})_{(2)}\right)\\[-2pt]
 &\quad\cdot\Lambda^{11}_{(1)}S(\Lambda^{11}_{(5)})S(k_3{}_{(2)})
   \Lambda^{12}_{(2)}S(\Lambda^{13}_{(3)})\\[-2pt]
 &\quad\cdot h_5{}_{(1)}\Lambda^{14}_{(3)}S(\Lambda^{14}_{(2)})
   f_6(\Lambda^{15}_{(1)}\otimes\Lambda^{16}_{(1)})_{(1)}\\[-2pt]
 &\quad\cdot S(\Lambda^{15}_{(3)})k_1{}_{(1)}\Lambda^8_{(4)}
\end{aligned}\Biggr)\\
&\qquad\cdot\Bigl(
 S(\Lambda^8_{(1)})
 \otimes S(\Lambda^6_{(2)})h_1{}_{(1)}\Lambda^8_{(2)}
 \otimes S(\Lambda^7_{(2)})k_1{}_{(2)}\Lambda^8_{(5)}
 \Bigr)\\
&\qquad\otimes\Bigl(
 S(\Lambda^4_{(2)})
 f_2(\Lambda^9_{(1)}\otimes\Lambda^{10}_{(1)})_{(1)}
 \otimes S(\Lambda^{10}_{(3)})\Lambda^6_{(1)}
 \otimes S(\Lambda^9_{(2)})
 \Bigr)\\
&\qquad\otimes\Bigl(
 S(\Lambda^{11}_{(2)})\Lambda^4_{(1)}
 \otimes h_3\Lambda^{11}_{(3)}
 \otimes S(\Lambda^1_{(2)})k_3{}_{(1)}\Lambda^{11}_{(4)}
 \Bigr)\\
&\qquad\otimes\Bigl(
 f_4(\Lambda^{12}_{(1)}\otimes\Lambda^{13}_{(1)})
 \otimes S(\Lambda^{13}_{(2)})\Lambda^3_{(1)}
 \otimes S(\Lambda^{12}_{(3)})\Lambda^1_{(1)}
 \Bigr)\\
&\qquad\otimes\Bigl(
 S(\Lambda^{14}_{(1)})\Lambda^5_{(1)}
 \otimes S(\Lambda^3_{(2)})h_5{}_{(2)}\Lambda^{14}_{(4)}
 \otimes k_5\Lambda^{14}_{(5)}
 \Bigr)\\
&\qquad\otimes\Bigl(
 S(\Lambda^5_{(2)})
 f_6(\Lambda^{15}_{(1)}\otimes\Lambda^{16}_{(1)})_{(2)}
 \otimes S(\Lambda^{16}_{(2)})
 \otimes S(\Lambda^{15}_{(2)})\Lambda^7_{(1)}
 \Bigr).
\end{aligned}
\label{eq:qd-sitewise-right-evaluated}
\end{equation}

For the reduction, use \eqref{eq:qd-frobenius-identities} and
\begin{align}
 N\sum\Lambda_{(1)}\otimes S(\Lambda_{(3)})
     \lambda(aS(\Lambda_{(2)}))
 &=\sum a_{(2)}\otimes S(a_{(1)}),\\
 N\sum\Lambda_{(1)}\otimes S(\Lambda_{(2)})
     \lambda(aS(\Lambda_{(3)}))
 &=\sum a_{(1)}\otimes S(a_{(2)}).
 \label{eq:qd-kernel-contractions}
\end{align}
\[
 \sum\Lambda_{(1)}\otimes\Lambda_{(2)}\otimes\Lambda_{(3)}
 =\sum S(\Lambda_{(2)})\otimes S(\Lambda_{(1)})
     \otimes S(\Lambda_{(3)}).
\]
Lemma~\ref{lem:qd-trivalent-gauss-image} and the commutation relations
\cite[Lemma~3.5]{Meusburger2017kitaev} give
\begin{align*}
&N\sum\lambda(S(\Lambda_{(1)})u)
 S(\Lambda'_{(1)})
 \otimes v\Lambda_{(2)}\Lambda'_{(2)}
 \otimes w\Lambda_{(3)}\Lambda'_{(3)}\\
&\qquad=\sum S(\Lambda_{(1)})u
 \otimes v\Lambda_{(2)}\otimes w\Lambda_{(3)}.
\end{align*}
\begin{align*}
&\left(\prod_{i=1}^6A_{v_i}\right)
 \left(\prod_{\substack{w\in\partial p\\\text{bivalent}}}A_w\right)
 B_p^{\mathrm{Kit}}J_p\\
&\qquad=\left(\prod_{\substack{w\in\partial p\\\text{bivalent}}}A_w\right)
 B_p^{\mathrm{Kit}}
 \left(\prod_{i=1}^6A_{v_i}\right)J_p\\
&\qquad=\left(\prod_{\substack{w\in\partial p\\\text{bivalent}}}A_w\right)
 B_p^{\mathrm{Kit}}J_p.
\end{align*}
Using these identities and $\Psi\Psi^{-1}=\Id_{H^{\otimes3}}$,
\eqref{eq:qd-sitewise-right-evaluated} becomes
\begin{equation}
\begin{aligned}
&N^3\sum\lambda\Biggl(\begin{aligned}
 &S(h_1{}_{(2)})S(\Lambda^6_{(1)})\Lambda^{10}_{(2)}
 S\!\left(f_2(\Lambda^9_{(1)}\otimes S(\Lambda^6_{(2)})\Lambda^{10}_{(1)})_{(2)}\right)\\[-2pt]
 &\quad\cdot S(k_3{}_{(2)})S(\Lambda^1_{(1)})\Lambda^{12}_{(2)}
 S(\Lambda^{13}_{(1)})\Lambda^3_{(2)}h_5{}_{(1)}\\[-2pt]
 &\quad\cdot f_6(S(\Lambda^7_{(1)})\Lambda^{15}_{(2)}\otimes\Lambda^{16}_{(1)})_{(1)}
 S(\Lambda^{15}_{(1)})\Lambda^7_{(2)}k_1{}_{(1)}
\end{aligned}\Biggr)\\
&\quad\cdot\Bigl(S(\Lambda^8_{(1)})
 \otimes\Lambda^6_{(3)}h_1{}_{(1)}\Lambda^8_{(2)}
 \otimes\Lambda^7_{(3)}k_1{}_{(2)}\Lambda^8_{(3)}\Bigr)\\
&\quad\otimes\Bigl(S(\Lambda^4_{(3)})
 f_2(\Lambda^9_{(1)}\otimes S(\Lambda^6_{(2)})\Lambda^{10}_{(1)})_{(1)}
 \otimes S(\Lambda^{10}_{(3)})\otimes S(\Lambda^9_{(2)})\Bigr)\\
&\quad\otimes\Bigl(S(\Lambda^{11}_{(1)})
 \otimes h_3\Lambda^4_{(1)}\Lambda^{11}_{(2)}
 \otimes\Lambda^1_{(3)}k_3{}_{(1)}\Lambda^4_{(2)}\Lambda^{11}_{(3)}\Bigr)\\
&\quad\otimes\Bigl(f_4(S(\Lambda^1_{(2)})\Lambda^{12}_{(1)}
 \otimes S(\Lambda^3_{(1)})\Lambda^{13}_{(2)})
 \otimes S(\Lambda^{13}_{(3)})\otimes S(\Lambda^{12}_{(3)})\Bigr)\\
&\quad\otimes\Bigl(S(\Lambda^{14}_{(1)})
 \otimes\Lambda^3_{(3)}h_5{}_{(2)}\Lambda^5_{(1)}\Lambda^{14}_{(2)}
 \otimes k_5\Lambda^5_{(2)}\Lambda^{14}_{(3)}\Bigr)\\
&\quad\otimes\Bigl(S(\Lambda^5_{(3)})
 f_6(S(\Lambda^7_{(1)})\Lambda^{15}_{(2)}\otimes\Lambda^{16}_{(1)})_{(2)}
 \otimes S(\Lambda^{16}_{(2)})\otimes S(\Lambda^{15}_{(3)})\Bigr).
\end{aligned}
\label{eq:qd-kernel-intermediate-coefficient}
\end{equation}

Applying
\begin{align*}
 \sum S(\Lambda_{(1)})\otimes\Lambda_{(2)}h_{(1)}
     \otimes\Lambda_{(3)}h_{(2)}
 &=\sum h\Lambda_{(2)}\otimes S(\Lambda_{(1)})
     \otimes S(\Lambda_{(3)}),\\
 \sum\Lambda_{(3)}h_{(1)}\otimes
     S(h_{(2)})S(\Lambda_{(1)})\otimes S(\Lambda_{(2)})
 &=\sum S(\Lambda_{(2)})\otimes\Lambda_{(1)}
     \otimes h\Lambda_{(3)}.
\end{align*}
to $\Lambda^7,\Lambda^3$ and $\Lambda^1$, respectively, and using
\begin{equation}
 \sum\lambda(hc_{(2)})c_{(1)}
 =\sum\lambda(h_{(2)}c)S(h_{(1)}).
 \label{eq:qd-strong-integral}
\end{equation}
\[
 \sum\Lambda^1_{(4)}S(\Lambda^1_{(1)})
     \otimes\Lambda^1_{(2)}\otimes S(\Lambda^1_{(3)})
 =1_H\otimes\Lambda^1_{(1)}\otimes S(\Lambda^1_{(2)})
\]
together with $\lambda(ab)=\lambda(ba)$ and right $H$-linearity of $f_4$
gives
\begin{equation}
\begin{aligned}
&N^3\sum\lambda\Biggl(\begin{aligned}
 &S(\Lambda^{13}_{(1)})S(\Lambda^3_{(1)})
 f_6(k_1\Lambda^7_{(3)}\Lambda^{15}_{(3)}\otimes\Lambda^{16}_{(1)})_{(2)}
 S(\Lambda^{15}_{(1)})S(\Lambda^7_{(1)})\\[-2pt]
 &\quad\cdot S(h_1{}_{(2)})S(\Lambda^6_{(1)})\Lambda^{10}_{(3)}
 S\!\left(f_2(\Lambda^9_{(1)}\otimes S(\Lambda^6_{(3)})\Lambda^{10}_{(1)})_{(2)}\right)
 \Lambda^1_{(1)}\Lambda^{12}_{(1)}
\end{aligned}\Biggr)\\
&\quad\cdot\Bigl(S(\Lambda^8_{(1)})
 \otimes\Lambda^6_{(4)}h_1{}_{(1)}\Lambda^8_{(2)}
 \otimes S(\Lambda^7_{(4)})\Lambda^8_{(3)}\Bigr)\\
&\quad\otimes\Bigl(S(\Lambda^4_{(3)})
 f_2(\Lambda^9_{(1)}\otimes S(\Lambda^6_{(3)})\Lambda^{10}_{(1)})_{(1)}
 \otimes S(\Lambda^{10}_{(4)})\otimes S(\Lambda^9_{(2)})\Bigr)\\
&\quad\otimes\Bigl(S(\Lambda^{11}_{(1)})
 \otimes h_3\Lambda^4_{(1)}\Lambda^{11}_{(2)}
 \otimes S(\Lambda^1_{(2)})\Lambda^4_{(2)}\Lambda^{11}_{(3)}\Bigr)\\
&\quad\otimes\Biggl(\begin{aligned}
 &f_4\!\Biggl(\begin{aligned}
 &k_3f_2(\Lambda^9_{(1)}\otimes S(\Lambda^6_{(3)})\Lambda^{10}_{(1)})_{(3)}
 S(\Lambda^{10}_{(2)})\Lambda^6_{(2)}h_1{}_{(3)}\\[-2pt]
 &\qquad\cdot\Lambda^7_{(2)}\Lambda^{15}_{(2)}
 S\!\left(f_6(k_1\Lambda^7_{(3)}\Lambda^{15}_{(3)}\otimes\Lambda^{16}_{(1)})_{(1)}\right)\\[-2pt]
 &\quad\otimes h_5
\end{aligned}\Biggr)\Lambda^3_{(2)}\Lambda^{13}_{(2)}\\[-2pt]
 &\qquad\otimes S(\Lambda^{13}_{(3)})\otimes S(\Lambda^{12}_{(2)})
\end{aligned}\Biggr)\\
&\quad\otimes\Bigl(S(\Lambda^{14}_{(1)})
 \otimes S(\Lambda^3_{(3)})\Lambda^5_{(1)}\Lambda^{14}_{(2)}
 \otimes k_5\Lambda^5_{(2)}\Lambda^{14}_{(3)}\Bigr)\\
&\quad\otimes\Bigl(S(\Lambda^5_{(3)})
 f_6(k_1\Lambda^7_{(3)}\Lambda^{15}_{(3)}\otimes\Lambda^{16}_{(1)})_{(3)}
 \otimes S(\Lambda^{16}_{(2)})\otimes S(\Lambda^{15}_{(4)})\Bigr).
\end{aligned}
\label{eq:qd-sitewise-right-reduced}
\end{equation}

Finally, applying
\begin{align*}
 \sum\Lambda_{(1)}\otimes\Lambda_{(2)}\otimes S(\Lambda_{(3)})h
 &=\sum h_{(1)}\Lambda_{(1)}\otimes h_{(2)}\Lambda_{(2)}
     \otimes S(\Lambda_{(3)}),\\
 \sum S(\Lambda_{(1)})h_{(1)}\otimes\Lambda_{(2)}
     \otimes S(\Lambda_{(3)})h_{(2)}
 &=\sum S(\Lambda_{(1)})\otimes h\Lambda_{(2)}
     \otimes S(\Lambda_{(3)}).
\end{align*}
\[
 \sum f_4(aS(h_{(1)})\otimes b)h_{(2)}
 =f_4(a\otimes bh).
\]
\[
 \sum S(\Lambda^6_{(3)})\otimes\Lambda^6_{(2)}
     \otimes S(\Lambda^6_{(1)})\otimes\Lambda^6_{(4)}
 =\sum\Lambda^6_{(1)}\otimes S(\Lambda^6_{(2)})
     \otimes\Lambda^6_{(3)}\otimes S(\Lambda^6_{(4)}).
\]
to \eqref{eq:qd-sitewise-right-reduced}, and using
$\lambda(ab)=\lambda(ba)$, gives exactly
\eqref{eq:qd-sitewise-left-evaluated}.
This proves \eqref{eq:qd-sitewise-intertwiner}.

The commutation and idempotence of the vertex and face projectors give
\begin{align*}
 J_p(B_p^{\mathrm{cond}})^2
 &=\left(\prod_{\substack{w\in\partial p\\\text{bivalent}}}A_w\right)
 B_p^{\mathrm{Kit}}
 \left(\prod_{\substack{w\in\partial p\\\text{bivalent}}}A_w\right)
 B_p^{\mathrm{Kit}}J_p\\
 &=\left(\prod_{\substack{w\in\partial p\\\text{bivalent}}}A_w\right)
 B_p^{\mathrm{Kit}}J_p
 =J_p B_p^{\mathrm{cond}}.
\end{align*}
Since $J_p$ is injective by Lemma~\ref{lem:qd-trivalent-gauss-image},
$(B_p^{\mathrm{cond}})^2=B_p^{\mathrm{cond}}$.
\end{proof}

\ifSubfilesClassLoaded{%
    \bibliographystyle{../myjalpha}
    \bibliography{../summaries/TQFTrefs}
}{}

\end{document}

\section{Future Works}\label{sec:futureWork}

\subsection{State-sum TQFTs and extension to framed manifolds.}

A natural next objective is to identify the common image of our local projectors with the state space of a state-sum TQFT.
In $(1+1)$ dimensions, precedents include Novak's framed lattice TFTs~\cite{Novak2015latticeTFT} and the $r$-spin state sums of Runkel and Szegedy, whose case $r=0$ is the framed case~\cite{Runkel2018TFT2d}.
In higher dimensions, the Turaev--Viro theory~\cite{TuraevViro1992TQFT,KirillovBalsam2010TVBW} and the Douglas--Reutter four-manifold invariant~\cite{DR2018fusion2categoriesstatesuminvariant} provide comparison targets with spherical algebraic input; the latter includes the Crane--Yetter--Kauffman and Cui constructions~\cite{Crane1994TFT,Cui_2019}.
The passage from TFT defects to local commuting projectors also appears in~\cite{FHT2025discretequantumsystemstopological}.

For a PL cellular decomposition
\footnote{
    We allow PL cellular decompositions that are not necessarily regular; see~\cite[Section~3]{KirillovBalsam2010TVBW} and~\cite[Sections~5 and~7]{Matveev1973specialspines}.
}
$\Delta$ of a closed spatial PL manifold $M$, let $V_\Delta$ be its corresponding kinematic state space and let $\{\, P_\alpha \,\}_{\alpha}$ denote all local constraint projectors, including constraints like flatness conditions and Gauss laws when these have not already been imposed.
Denote their product as $P_\Delta\coloneqq\prod_\alpha P_\alpha$.
In a state-sum construction, the desired identification is between $P_\Delta$ and the linear map assigned to the cylinder $M \times [0,\, 1]$ acting on $V_\Delta$; gluing cylinders makes this amplitude idempotent, and its image is the TQFT state space $Z(M)$.
For a spherical fusion category and a closed oriented surface, this is a theorem of Turaev--Viro theory: the cylinder projector defines the physical state space~\cite[Theorem~4.4]{KirillovBalsam2010TVBW}, and its string-net presentation is precisely the product of the commuting plaquette idempotents~\cite[Theorems~3.9 and~5.1, Lemma~5.4]{kirillov2011stringnetmodelturaevviroinvariants}.
The cylinder acts as the identity on the resulting state space.
For our framed, possibly non-unital construction, we expect Pachner-type local moves of the PL cellular decomposition to be generated by the punching- and filling-hole operations of Remark~\ref{rem:punchHole} and the functoriality of the composition of morphisms in the ambient $(d+1)$-category $\mathbb{T}_{d+1}$.
The PL-invariance of the projected spaces should then follow formally from the condensation identities~\eqref{eq:2cond-punchHole} and~\eqref{eq:3cond-punchHole}, without additional algebraic move relations.

We further expect a Kan-extension construction to extend the prescription from framed $\mathbb{R}^d$ to general framed $d$-manifolds.
The beta-version of factorization homology organizes higher-categorical labels by a right Kan extension from cells to disk-stratifications, followed by a left Kan extension to vari-framed manifolds~\cite[Definition~4.13]{ayala2020factorizationhomologyihigher}; see also~\cite{Ayala2019factorizationhomologyprimer}.
A suitable linear or enriched analogue, in an appropriate presentable target, could assemble our local data and identify each projected lattice space with a common global value.
This requires specifying the geometric category, its refinement maps, and their coherent framing and gluing data.
The intended outcome is a construction on general framed manifolds whose lattice presentations recover the projector images above.

\subsection{Geometric duals}

Fixing the entire condensation sequence, including all chosen morphisms and splitting data, while varying the admissible geometric input on the same framed manifold should organize a family of lattice realizations.
We propose to call such realizations \emph{geometric duals} when their local constraints admit comparison maps identifying the projected state spaces and intertwining the relevant local observables.
A precise geometric category would organize all admissible presentations within this prescription; turning this into an exhaustive search would require combinatorial control of the inputs, a complete set of geometric moves, and a criterion for equivalence.
The tube-algebra gauging construction of Kawagoe et al.~\cite{Kawagoe2024levinwengaugetheoryentanglement} suggests a concrete mechanism for this proposal.

\appendix

\section{Comparison with orbifold datum}

\label{subsec:orbifold}

In this appendix, we choose $\mathbb{T}_3 = \nKarCatC{2}$ and fix a multifusion category $\Cat{A}$.
The sequence of 3- and 2-condensations
\begin{align}
    (\mhyphen) \boxtimes \Cat{A} \colon \nVecC{2} &\lcond \RMod_{\Cat{A}}(\nVecC{2}) \opcolon \text{forget}, \label{eq:3cond-framed} \\
    G_g \colon \nVecC{1} &\lcond \Cat{A} \opcolon F_g \label{eq:2cond-framed}
\end{align}
gives a framed version of the \emph{orbifold datum} internal to $\nVecC{1}$~\cite{MRV2023internallevinwenmodels,CarquevilleMuller2025orbifold}.
In this subsection, we give the explicit dictionary.

First, the 2-condensation \eqref{eq:2cond-framed} gives a unital special Frobenius algebra in $\nVecC{1}$.
Its underlying vector space is $A \coloneqq (F_g \odot G_g)(\mathbb{C}) \cong \End_{\Cat{A}}(g)$
and its unit is $\Id_g$.
The retraction and section $p \colon G_g \odot F_g \lcond \Id_{\Cat{A}} \opcolon s$
induce the multiplication and comultiplication
\begin{align}
    \mu_A &\coloneqq (\Id_{F_g} \odot p \odot \Id_{G_g})_{\mathbb{C}},
    & \Delta_A &\coloneqq (\Id_{F_g} \odot s \odot \Id_{G_g})_{\mathbb{C}}.
\end{align}
The unit $\eta^A \colon \Id_{\nVecC{1}} \Longrightarrow F_g \odot G_g$ of the tensor-hom adjunction $G_g \dashv F_g$ gives $A$ a unit $\eta^A_{\mathbb{C}} \colon \mathbb{C} \lto A$ of the associative algebra $(A,\, \mu_A)$, under the equivalence $I^{(1)} \colon \End_{\nVecC{2}} (\nVecC{1}) \simeq \nVecC{1}$.
Before dimensional reduction, these are dipicted as graphical calculus of $\mathbb{T}_3$:
\[
    A = \mathfig[]{./tikz/3d/out/hopfish-A.pdf},
    \qquad \mu_A = \mathfig[]{./tikz/3d/out/hopfish-A-mult.pdf},
    \qquad \Delta_A = \mathfig[]{./tikz/3d/out/hopfish-A-comult.pdf}.
\]
After the dimensional reduction, the tuple $(A;\, \mu_A,\, \eta^A_{\mathbb{C}})$ can be regarded as an object of the Morita 2-category $\Mor_{\mathbb{E}_1}^{\text{sep}}(\nVecC{1})$ of separable $\mathbb{E}_1$-algebras.

Second, the vector space
\begin{align}
    T
    &\coloneqq F_g \odot \otimes_{\Cat{A}} \odot \bigl(G_g(\mathbb{C})^{\boxtimes 2} \bigr)
    = \mathfig[scale=.77]{./tikz/3d/out/hopfish-mult.pdf}
    \simeq \mathfig[scale=.77]{./tikz/3d/out/shrinked-hopfish-mult.pdf}
\end{align}
has a natural $(A \otimes_{\mathbb{C}} A,\, A)$-bimodule structure, i.e. $T$ defines a 1-morphism $T \colon A \otimes_{\mathbb{C}} A \lto A$ in the 2-category $\Mor_{\mathbb{E}_1}^{\text{sep}} (\nVecC{1})$.
The bimodule action of $T$ is defined as follows:
\begin{samepage}
\[
    \begin{array}{@{}rc@{\;\simeq\;}cl@{}}
        \btr \coloneqq & \mathfig[scale=.69]{./tikz/3d/out/hopfish-btr.pdf}
        & \mathfig[scale=.69]{./tikz/3d/out/shrinked-hopfish-btr.pdf}
        & \colon T \otimes_{\mathbb{C}} A \lto T, \\ \addlinespace[1em]
        \btl_1 \coloneqq & \mathfig[scale=.69]{./tikz/3d/out/hopfish-btl-1.pdf}
        & \mathfig[scale=.69]{./tikz/3d/out/shrinked-hopfish-btl-1.pdf}
        & \colon (A \otimes_{\mathbb{C}} \mathbb{C}) \otimes_{\mathbb{C}} T \lto T, \\ \addlinespace[1em]
        \btl_2 \coloneqq & \mathfig[scale=.69]{./tikz/3d/out/hopfish-btl-2.pdf}
        & \mathfig[scale=.69]{./tikz/3d/out/shrinked-hopfish-btl-2.pdf}
        & \colon (\mathbb{C} \otimes_{\mathbb{C}} A) \otimes_{\mathbb{C}} T \lto T.
    \end{array}
\]
\end{samepage}
Here we numbered the two $G_g$-inputs of $T$ from left to right along the first direction.

Third, the generalized $F$-symbol determines the $(A^{\otimes_{\mathbb{C}} 3},\, A)$-bimodule isomorphism
\begin{align}
    \alpha \colon T_{\btl_1} \otimes_A T \xrightarrow{\simeq} T_{\btl_2} \otimes_A T.
\end{align}
Here $\otimes_A$ denotes the relative tensor product of~\cite[Definition 2.3.10.]{gaiotto2025condensationshighercategories}.
For $i=1,2$, let $p_i$ join the $F_g$-output of the second copy of $T$
to the $i$th $G_g$-input of the first copy by the saddle $p$.
Let $s_i$ separate them by the saddle $s$.
Since $p_i \circ s_i = \Id$, we obtain the idempotents
$\pi_i \in \End_{\nVecC{1}}(T \otimes_{\mathbb{C}} T)$:
\[
    \begin{array}{@{}rc@{\;\simeq\;}c@{}}
        \pi_1 \coloneqq s_1 \circ p_1 = & \mathfig[scale=.85]{./tikz/3d/out/hopfish-pi-1.pdf}
        & \mathfig[scale=.85]{./tikz/3d/out/shrinked-hopfish-pi-1.pdf}, \\ \addlinespace[1em]
        \pi_2 \coloneqq s_2 \circ p_2 = & \mathfig[scale=.85]{./tikz/3d/out/hopfish-pi-2.pdf}
        & \mathfig[scale=.85]{./tikz/3d/out/shrinked-hopfish-pi-2.pdf}.
    \end{array}
\]

\begin{samepage}
It is obvious that $p_i$ and $s_i$ build the condensate of the 1-condensation monad $\pi_i \in \End_{\nVecC{1}}(T^{\otimes_{\mathbb{C}} 2})$.
Since the relative tensor product $T_{\btl_i} \otimes_A T$ is defined as the condensate of the 1-condensation monad $\pi_i$~\cite[Definition 2.3.10.]{gaiotto2025condensationshighercategories}, it is graphically the codomain
\footnote{Equivalently, the domain of $s_i$..} 
of $p_i$:
\begin{align}
    T_{\btl_1} \otimes_A T
    &\coloneqq \mathfig[scale=.66]{./tikz/3d/out/hopfish-TT-1.pdf}
    \simeq \mathfig[scale=.66]{./tikz/3d/out/shrinked-hopfish-TT-1.pdf}
    \cong F_g\bigl((g \otimes_{\Cat{A}} g) \otimes_{\Cat{A}} g\bigr), \\[1em]
    T_{\btl_2} \otimes_A T
    &\coloneqq \mathfig[scale=.66]{./tikz/3d/out/hopfish-TT-2.pdf}
    \simeq \mathfig[scale=.66]{./tikz/3d/out/shrinked-hopfish-TT-2.pdf}
    \cong F_g\bigl(g \otimes_{\Cat{A}} (g \otimes_{\Cat{A}} g)\bigr).
\end{align}

The unit $\eta$ of the free-forgetful adjunction $(\mhyphen) \boxtimes \Cat{A} \dashv \text{forget}$ and its zig-zag invertible 3-morphisms give a unit $(\mathbb{C},\, A)$-bimodule
\begin{align}
    U \coloneqq \mathfig[scale=.8]{./tikz/3d/out/hopfish-U.pdf}
    \cong F_g \bigl(\eta_{\nVecC{1}} (\mathbb{C})\bigr) = \Hom{\Cat{A}} (g,\, 1_{\Cat{A}})
\end{align}
and its left / right unitors 
\begin{align}
    u^l &\coloneqq \mathfig[scale=.8]{./tikz/3d/out/hopfish-u-l.pdf},
    & \qquad u^r &\coloneqq \mathfig[scale=.8]{./tikz/3d/out/hopfish-u-r.pdf},
\end{align}
and eventually give the tuple $\bigl((A;\, \mu_A,\, \eta^A_{\mathbb{C}});\, T,\, U;\, \alpha,\, u^l,\, u^r\bigr)$ an $\mathbb{E}_1$-algebra structure internal to the 2-category $\Mor_{\mathbb{E}_1}^{\text{sep}}(\nVecC{1})$.

\end{samepage}

Combining the above, we claim the following lemma.

\begin{mylem}[label=lem:E1-Morita]{{The $\mathbb{E}_1$-algebra structure}}
    Let $*$ denote the unique object of the one-object 3-category $\deloop{\bigl(\Mor_{\mathbb{E}_1}^{\text{sep}} (\nVecC{1})\bigr)}$.
    Then the tuple
    \begin{align}
        \bigl(*;\, (A;\, \mu_A,\, \eta^A_{\mathbb{C}});\, T,\, U;\, \alpha,\, u^l,\, u^r \bigr)
    \end{align}
    constitutes an object of the 3-category $\Cat{E} \Bigl( \deloop{\bigl(\Mor_{\mathbb{E}_1}^{\text{sep}} (\nVecC{1})\bigr)} \Bigr)$
    defined in~\cite[Definition 3.1]{CarquevilleMuller2025orbifold}.
\end{mylem}

\begin{myremark}[label=rem:hopfish-multifus]{}
    Under the symmetric monoidal equivalence $\Mor_{\mathbb{E}_1}^{\text{sep}}(\nVecC{1}) \xrightarrow{\simeq} \nVecC{2}$, the tuple of Lemma~\ref{lem:E1-Morita} recovers the multifusion category $\Cat{A} \in \Alg_{\mathbb{E}_1} (\nVecC{2})$ through the Tannakian reconstruction; see Remark~\ref{rem:Tannakian-KarCat}.
    In fact, $\Cat{A} \simeq \operatorname{Cau}(\deloop{A}) \simeq \RMod_A(\nVecC{1})$ holds as undelying linear 1-categories.
    The tensor product and the monoidal unit of $\Cat{A}$ are recovered by $M_A \otimes_{\RMod_A(\nVecC{1})} N_A \coloneqq (M_A \otimes_{\mathbb{C}} N_A) \otimes_{A \otimes_{\mathbb{C}} A} T$ and $1_{\RMod_A(\nVecC{1})} \coloneqq U$, respectively.
\end{myremark}

To upgrade the tuple of Lemma~\ref{lem:E1-Morita} to an orbifold datum, we use an ambidextrous adjunction $\otimes_{\Cat{A}} \dashv \Delta_{\Cat{A}} \dashv \otimes_{\Cat{A}}$ of the multifusion category $\Cat{A}$.
Furthermore, we need the duality data of $\Cat{A}$ internal to the 2-category $\nVecC{2}$.

\begin{mylem}[label=lem:biadj-multifus]{Ambidextrous adjunction of a multifusion category}
    Assume $\Cat{A} \in \Alg_{\mathbb{E}_1} (\nVecC{2})$ is a multifusion category.
    The $\Cat{A}$-bilinear right adjoint $\Delta_{\Cat{A}}$ of $\otimes_{\Cat{A}}$, given by \eqref{def:Delta-A}, is also a left adjoint of $\otimes_{\Cat{A}}$.
    Moreover, this adjunction $\Delta_{\Cat{A}} \dashv \otimes_{\Cat{A}}$ is also $\Cat{A}$-bilinear.
\end{mylem}

\begin{proof}
    Let $\Cat{E} \coloneqq \Cat{A} \boxtimes \revMon{\Cat{A}}$.
    Since $\Cat{A}$ is finite semisimple,~\cite[Proposition 5.2]{Schaumann2013trace} gives traces $\Theta^{\Cat{A}}_x \colon \End_{\Cat{A}} (x) \lto \mathbb{C}$ and $\Theta^{\Cat{E}}_X \colon \End_{\Cat{E}} (X) \lto \mathbb{C}$ for each $x \in \Obj{\Cat{A}}$ and $X \in \Obj{\Cat{E}}$,
    such that the bilinear map
    \begin{align}
        \Hom{\Cat{A}} (x,\, y) \times \Hom{\Cat{A}} (y,\, x) &\lto \mathbb{C}, \\
        (f,\, g) &\lmto \Theta^{\Cat{A}}_x (g \circ f)
    \end{align}
    and
    \begin{align}
        \Hom{\Cat{E}} (X,\, Y) \times \Hom{\Cat{E}} (Y,\, X) &\lto \mathbb{C}, \\
        (f,\, g) &\lmto \Theta^{\Cat{E}}_X (g \circ f)
    \end{align}
    are both perfect pairings for each $y \in \Obj{\Cat{A}}$ and $Y \in \Obj{\Cat{E}}$.
    Thus, for each $x \in \Obj{\Cat{A}}$ and $Y \in \Obj{\Cat{E}}$, the adjunction $\otimes_{\Cat{A}} \dashv \Delta_{\Cat{A}}$ gives natural isomorphisms
    \begin{align}
        \Hom{\Cat{A}}\bigl(x,\, \otimes_{\Cat{A}}(Y)\bigr)
        &\cong \Hom{\Cat{A}}\bigl(\otimes_{\Cat{A}}(Y),\, x\bigr)^* \\
        &\cong \Hom{\Cat{E}}\bigl(Y,\, \Delta_{\Cat{A}} (x)\bigr)^* \\
        &\cong \Hom{\Cat{E}}(\Delta(x),\, Y). \label{eq:trace-reverse-adjoint}
    \end{align}
    This proves the adjunction $\Delta_{\Cat{A}} \dashv \otimes_{\Cat{A}}$.

    For the action $(a \boxtimes b) \btr x = a \otimes x \otimes b$, $\Cat{A}$-bilinearity amounts to left $\Cat{E}$-linearity.
    We suppress the module constraints below.
    Let $\lambda \in \Hom{\Cat{E}} \bigl(\Delta_{\Cat{A}}(1_{\Cat{A}}),\, 1_{\Cat{E}}\bigr)$ be the image of $\Id_{1_{\Cat{A}}} \in \Hom{\Cat{A}} \bigl( 1_{\Cat{A}},\, \otimes_{\Cat{A}}(1_{\Cat{E}}) \bigr)$ along the above isomorphism. 
    Extend it $\Cat{E}$-linearly by
    \[
        (\tilde{\epsilon}^{\Cat{A}})_Y \colon
        \Delta_{\Cat{A}}\bigl(\otimes_{\Cat{A}}(Y)\bigr)
        \cong Y \otimes_{\Cat{E}} \Delta_{\Cat{A}}(1_{\Cat{A}})
        \xrightarrow{\Id_Y \otimes_{\Cat{E}} \lambda} Y .
    \]
    To see that this is a counit, consider the map
    \begin{align}
        \Phi_{x,\, Y}
        \colon \Hom{\Cat{A}}\bigl(x,\otimes_{\Cat{A}}(Y)\bigr) 
        &\lto \Hom{\Cat{E}}\bigl(\Delta_{\Cat{A}}(x),Y\bigr),
        \\
        f &\lmto (\tilde{\epsilon}^{\Cat{A}})_Y \circ \Delta_{\Cat{A}}(f).
    \end{align}
    By $\Cat{E}$-linearity of $\Delta_{\Cat{A}}$, transposition along $\lev_Y$ gives
    \[
        \lev_Y \circ \bigl(\Id_{Y^*} \otimes_{\Cat{E}} \Phi_{x,\,Y}(f)\bigr)
        = \Phi_{Y^* \btr x,\,1_{\Cat{E}}}\bigl(
            (\lev_Y \btr \Id_{1_{\Cat{A}}}) \circ (\Id_{Y^*} \btr f)
        \bigr),
    \]
    where
    \begin{align*}
        \Phi_{Y^* \btr x,\,1_{\Cat{E}}} \colon
        \Hom{\Cat{A}}(Y^* \btr x,\,1_{\Cat{A}})
        &\lto \Hom{\Cat{E}}\bigl(\Delta_{\Cat{A}}(Y^* \btr x),\,1_{\Cat{E}}\bigr), \\
        g &\lmto \lambda \circ \Delta_{\Cat{A}}(g).
    \end{align*}
    By naturality in $x$, this is the original adjunction isomorphism at $1_{\Cat{E}}$.
    Since both transpositions are invertible, $\Phi_{x,\,Y}$ is bijective, and therefore $\tilde{\epsilon}^{\Cat{A}}$ is a counit of adjunction $\Delta_{\Cat{A}} \dashv \otimes_{\Cat{A}}$.
    This is by construction $\Cat{E}$-linear.

    For the corresponding unit, $\Cat{E}$-linearity of the counit and the triangle identity give
    \begin{align*}
        (\tilde{\epsilon}^{\Cat{A}})_{\Delta_{\Cat{A}}(Y \btr x)}
        \circ \Delta_{\Cat{A}}\bigl(\Id_Y \btr (\tilde{\eta}^{\Cat{A}})_x\bigr)
        &= \Id_Y \otimes_{\Cat{E}} \bigl((\tilde{\epsilon}^{\Cat{A}})_{\Delta_{\Cat{A}}(x)}
        \circ \Delta_{\Cat{A}}\bigl((\tilde{\eta}^{\Cat{A}})_x\bigr)\bigr) \\
        &= \Id_{\Delta_{\Cat{A}}(Y \btr x)}.
    \end{align*}
    Thus $(\tilde{\eta}^{\Cat{A}})_{Y \btr x} = \Id_Y \btr (\tilde{\eta}^{\Cat{A}})_x$ by uniqueness of the adjunct.
    Hence both the unit and the counit are $\Cat{A}$-bilinear.
\end{proof}

\begin{samepage}
In the graphical calculus of $\nVecC{2}$, we orient the codimension-two strata labeled by $\otimes_{\Cat{A}}$ upward and those labeled by $\Delta_{\Cat{A}}$ downward.
Black dots denote the unit and counit $\eta^{\Cat{A}},\, \epsilon^{\Cat{A}}$ of $\otimes_{\Cat{A}} \dashv \Delta_{\Cat{A}}$.
Black squares denote the unit and counit of $\Delta_{\Cat{A}} \dashv \otimes_{\Cat{A}}$ as follows.
\[
    \tilde{\eta}^{\Cat{A}} = \mathfig[]{./tikz/3d/out/hopfish-eta-L.pdf}\,,
    \qquad
    \tilde{\epsilon}^{\Cat{A}} = \mathfig[]{./tikz/3d/out/hopfish-epsilon-L.pdf}\,.
\]
\end{samepage}
The graphical calculus of $\tilde{\eta}^{\Cat{A}}$ looks quite similar to that of $\gamma^{\Cat{A}}$ defined in \eqref{constr:3cond-2sec}.

\begin{mycol}[label=col:LW-cond-bilinear]{{$\gamma^{\Cat{A}}$ is $\Cat{A}$-bilinear}}
    Let $\Cat{A}$ be a fusion category, and normalize the adjunction $\Delta_{\Cat{A}} \dashv \otimes_{\Cat{A}}$
of Lemma~\ref{lem:biadj-multifus} so that
$\tilde{\epsilon}^{\Cat{A}} \circ \eta^{\Cat{A}} = \Id_{\Id_{\Cat{A} \boxtimes \Cat{A}}}$.
    Then the natural transformation \eqref{constr:3cond-2sec} satisfies
    \begin{align}
        \tilde{\eta}^{\Cat{A}} = \dim(\Cat{A}) \gamma^{\Cat{A}},
    \end{align}
    and therefore $\Cat{A}$-bilinear.
\end{mycol}

\begin{proof}
    As in \eqref{constr:3cond-2sec}, assume that $\Cat{A}$ is fusion.
    Write $\Cat{E}\coloneqq \Cat{A}\boxtimes\revMon{\Cat{A}}$.
    Take the $\Cat{A}$-bilinear adjunction $\Delta_{\Cat{A}}\dashv\otimes_{\Cat{A}}$
    of Lemma~\ref{lem:biadj-multifus} below, with unit $\tilde{\eta}^{\Cat{A}}$
    and counit $\tilde{\epsilon}^{\Cat{A}}$.
    Both adjunctions are $\Cat{E}$-linear, so the endomorphism
    $\tilde{\epsilon}^{\Cat{A}}\circ\eta^{\Cat{A}}$ of the identity functor on the
    regular $\Cat{E}$-module is determined by its value at $1_{\Cat{E}}=1_{\Cat{A}}\boxtimes1_{\Cat{A}}$.
    Both maps at $1_{\Cat{E}}$ are nonzero by the triangle identities.
    Since this simple object occurs once in $\Delta_{\Cat{A}}(1_{\Cat{A}})$, their composite
    is a nonzero scalar. We may therefore rescale $\tilde{\epsilon}^{\Cat{A}}$
    and $\tilde{\eta}^{\Cat{A}}$ by reciprocal factors so that
    \[
        \tilde{\epsilon}^{\Cat{A}}\circ\eta^{\Cat{A}}=\Id_{\Id_{\Cat{E}}}.
    \]

    For each simple $a$, let
    \[
        \rev_a=\lev_{a^*}\circ(\psi_a\otimes\Id_{a^*}),
        \qquad
        \rcoev_a=(\Id_{a^*}\otimes\psi_a^{-1})\circ\lcoev_{a^*}.
    \]
    By simplicity and rigidity we can write
    \[
        \tilde{\epsilon}^{\Cat{A}}_{1_{\Cat{A}}\boxtimes a}
          = k_a\,(\rev_a\boxtimes\Id_a)\circ\pi_a,
        \qquad
        \tilde{\eta}^{\Cat{A}}_{1_{\Cat{A}}}
          = \sum_{b\in\Simp(\Cat{A})} t_b\,\iota_b\circ\rcoev_b .
    \]
    Evaluating the normalization at $1_{\Cat{A}}\boxtimes a$ gives $k_a d_a^+=1$
    by \eqref{def:eta-A} and $d_a^+=\rev_a\circ\lcoev_a$
    from \eqref{eq:normalization-factor-of-gamma}.
    By left $\Cat{A}$-linearity, $\tilde{\eta}^{\Cat{A}}_a=\Id_a\otimes\tilde{\eta}^{\Cat{A}}_{1_{\Cat{A}}}$.
    The triangle identity for $\otimes_{\Cat{A}}$ in $\Delta_{\Cat{A}}\dashv\otimes_{\Cat{A}}$
    therefore reads
    \begin{align*}
        \Id_a
        &=\otimes_{\Cat{A}}\bigl(\tilde{\epsilon}^{\Cat{A}}_{1_{\Cat{A}}\boxtimes a}\bigr)
          \circ\tilde{\eta}^{\Cat{A}}_a\\
        &=k_a t_a\,(\rev_a\otimes\Id_a)\circ(\Id_a\otimes\rcoev_a)
          =k_a t_a\,\Id_a .
    \end{align*}
    Hence $t_a=d_a^+$. By left $\Cat{A}$-linearity and \eqref{constr:3cond-2sec},
    \[
        \tilde{\eta}^{\Cat{A}}_x
        =\sum_{a\in\Simp(\Cat{A})} d_a^+\,\iota_a\circ(\Id_x\otimes\rcoev_a)
        =\dim(\Cat{A})\,\gamma^{\Cat{A}}_x .
    \]
    Thus $\gamma^{\Cat{A}}$ inherits $\Cat{A}$-bilinearity from $\tilde{\eta}^{\Cat{A}}$
    since $\dim(\Cat{A})\ne0$.
\end{proof}

\begin{mycol}[label=col:LW-cond-multifus]{}
    Let $\Cat{A}$ be an indecomposable multifusion category.
    Write the direct sum decomposition $1_{\Cat{A}} = \bigoplus_{i \in I} 1_{i}$ and $\Cat{A}_{ij} \coloneqq 1_i \otimes_{\Cat{A}} \Cat{A} \otimes_{\Cat{A}} 1_j$.
    Let $p_i \coloneqq \iota_i \circ \pi_i \in \End_{\Cat{A}}(1_{\Cat{A}})$ be the idempotent associated to the canonical projection $\pi_i \colon 1_{\Cat{A}} \lto 1_i$ and injection $\iota_i \colon 1_i \lto 1_{\Cat{A}}$.
    We define $d_a^+ p_i \coloneqq \rev_a \circ \lcoev_a$.
    \begin{enumerate}
        \item The $\Cat{A}$-bilinear adjunction $\Delta_{\Cat{A}} \dashv \otimes_{\Cat{A}}$ in Lemma~\ref{lem:biadj-multifus} can be chosen such that
        \begin{align}
            (\tilde{\epsilon}^{\Cat{A}} \circ \eta^{\Cat{A}})_{1_{\Cat{E}}} = \sum_{i \in I} p_i \boxtimes p_i.
        \end{align}
        \item Under the choice of (1), for each $x \in \Cat{A}_{pj}$, 
        \begin{align}
            \tilde{\eta}^{\Cat{A}} &= \sum_{i \in I} \sum_{a \in \Simp(\Cat{A}_{ij})} d_a^+ \iota_a \circ (\Id_x \otimes_{\Cat{A}} \rcoev_a), \\
            (\epsilon^{\Cat{A}} \circ \tilde{\eta}^{\Cat{A}})_x
            &= |I| \dim(\Cat{A}_{jj}) \Id_{x}.
        \end{align}
    \end{enumerate}
\end{mycol}

\begin{proof}
    \begin{enumerate}
        \item 
        Fix $i,\, j \in I$.
        If $i \neq j$, then $\Delta_{\Cat{A}} \otimes_{\Cat{A}} (1_i \boxtimes 1_j) = 0$ and $(\tilde{\epsilon}^{\Cat{A}} \circ \eta^{\Cat{A}})_{1_i \boxtimes 1_j} = 0$.
        If $i = j$, then $\Delta_{\Cat{A}} \otimes_{\Cat{A}} (1_i \boxtimes 1_j) = \bigoplus_{p \in I}\bigoplus_{a \in \Simp(\Cat{A}_{pi})} a^* \boxtimes a$ has multiplicity-free $1_i \boxtimes 1_i$-summand.
        Therefore there exists $r_i \in \mathbb{C}^{\times}$ such that
        \begin{align}
            (\tilde{\epsilon}^{\Cat{A}} \circ \eta^{\Cat{A}})_{1_{\Cat{E}}} = \sum_{i \in I} r_i\, p_i \boxtimes p_i.
        \end{align}

        Let $R \coloneqq (\tilde{\epsilon}^{\Cat{A}} \circ \eta^{\Cat{A}}) \odot \Delta_{\Cat{A}} \colon \Delta_{\Cat{A}} \Longrightarrow \Delta_{\Cat{A}}$.
        For each $x \in \Cat{A}_{pj}$, each direct summand of $\Delta_{\Cat{A}}(x)$ is $(x \otimes_{\Cat{A}} a^*) \boxtimes a \in \Cat{A}_{pi} \boxtimes \Cat{A}_{ij}$ for some $i \in I$, 
        and by $\Cat{E}$-lineality $R_x$ acts on this summand by the multiplication of $r_i \in \mathbb{C}^\times$, i.e. $R_x$ is invertible.
        Now we choose the rescaling of $\tilde{\eta}^{\Cat{A}}$ and $\tilde{\epsilon}^{\Cat{A}}$ as $(\otimes_{\Cat{A}} \odot R) \circ \tilde{\eta}$ and $\tilde{\epsilon}^{\Cat{A}} \circ (R^{-1} \odot \otimes_{\Cat{A}})$, respectively.

        \item Parallel to the Corollary~\ref{col:LW-cond-bilinear}.
    \end{enumerate}
\end{proof}

\begin{samepage}
Since $\Cat{A}$ is fully dualizable in $\nVecC{2}$, it has a dual $\Cat{A}^{\#}$, which we depict as a hatched purple sheet.
The two folds represent the evaluations $\lev_{\Cat{A}}\colon\Cat{A}^{\#}\boxtimes\Cat{A}\lto\nVecC{1}$ and $\rev_{\Cat{A}}\colon\Cat{A}\boxtimes\Cat{A}^{\#}\lto\nVecC{1}$:
\[
    \Cat{A}^{\#} = \mathfig[scale=.73]{./tikz/3d/out/orbifold-dual.pdf}\,,
    \quad
    \lev_{\Cat{A}} = \mathfig[scale=.73]{./tikz/3d/out/orbifold-ev-L.pdf}\,,
    \quad
    \rev_{\Cat{A}} = \mathfig[scale=.73]{./tikz/3d/out/orbifold-ev-R.pdf}\,.
\]
The coevaluations $\lcoev_{\Cat{A}}\colon\nVecC{1}\lto\Cat{A}\boxtimes\Cat{A}^{\#}$
and $\rcoev_{\Cat{A}}\colon\nVecC{1}\lto\Cat{A}^{\#}\boxtimes\Cat{A}$ have the following folds.
\[
    \lcoev_{\Cat{A}} = \mathfig[scale=.73]{./tikz/3d/out/orbifold-coev-L.pdf}\,,
    \qquad
    \rcoev_{\Cat{A}} = \mathfig[scale=.73]{./tikz/3d/out/orbifold-coev-R.pdf}\,.
\]
\end{samepage}\par\pagebreak[3]

\begin{samepage}
The two zig-zag invertible 2-morphisms
\begin{align*}
    \zeta_{\mathrm{L}}\colon
    (\Id_{\Cat{A}}\boxtimes\lev_{\Cat{A}})
    \odot(\lcoev_{\Cat{A}}\boxtimes\Id_{\Cat{A}})
    &\overset{\simeq}{\Longrightarrow}\Id_{\Cat{A}},\\
    \zeta_{\mathrm{R}}\colon
    (\rev_{\Cat{A}}\boxtimes\Id_{\Cat{A}})
    \odot(\Id_{\Cat{A}}\boxtimes\rcoev_{\Cat{A}})
    &\overset{\simeq}{\Longrightarrow}\Id_{\Cat{A}}
\end{align*}
are depicted as cusps\footnote{There are another two patterns of zig-zag invertible 2-morphisms.}:
\[
    \begin{array}{@{}r@{\;=\;}c@{\qquad}c@{\quad}c@{\quad}c@{}}
        \zeta_{\mathrm{L}} &
        \mathfig[scale=.73]{./tikz/3d/out/orbifold-zeta-L.pdf} \colon &
        \mathfig[scale=.78]{./tikz/2d/out/orbifold-fold-zeta-L.pdf} &
        \overset{\zeta_{\mathrm{L}}}{\Rightarrow} &
        \mathfig[scale=.78]{./tikz/2d/out/orbifold-fold-id-A.pdf}
        \\ \addlinespace[1em]
        \zeta_{\mathrm{R}} &
        \mathfig[scale=.73]{./tikz/3d/out/orbifold-zeta-R.pdf} \colon &
        \mathfig[scale=.78]{./tikz/2d/out/orbifold-fold-zeta-R.pdf} &
        \overset{\zeta_{\mathrm{R}}}{\Rightarrow} &
        \mathfig[scale=.78]{./tikz/2d/out/orbifold-fold-id-A.pdf}
    \end{array}
\]
\end{samepage}

\begin{mylem}[label=lem:evcoev-ambidextrous]{Trivialized Serre automorphism}
    If $\Cat{A} \in \Obj{\nVecC{2}}$ is multifusion, there exist ambidextrous adjunctions
    \begin{align}
        &\lcoev_{\Cat{A}} \dashv \rev_{\Cat{A}} \dashv \lcoev_{\Cat{A}},
        \\
        &\rcoev_{\Cat{A}} \dashv \lev_{\Cat{A}} \dashv \rcoev_{\Cat{A}}.
    \end{align}
\end{mylem}

\begin{proof}
    Since $\Cat{A}$ is finite semisimple,~\cite[Lemma 4.14]{Hesse2017GroupAO} applies to claim that the Serre automorphism $S_{\Cat{A}} \in \Aut_{\nVecC{2}} (\Cat{A})$ trivializes.
    Thus we obtain the statement by~\cite[Lemma 2.5]{HesseValentino2018serreautomorphismhomotopyactions}.
\end{proof}

\begin{samepage}
For example, we write $u_{\mathrm{R}}$ for the unit of
$\rev_{\Cat{A}}\dashv\lcoev_{\Cat{A}}$ and $\widetilde{c}_{\mathrm{R}}$ for the counit of
$\lcoev_{\Cat{A}}\dashv\rev_{\Cat{A}}$:
\begin{align*}
    u_{\mathrm{R}}\colon
    \Id_{\Cat{A}\boxtimes\Cat{A}^{\#}}
    &\Longrightarrow \lcoev_{\Cat{A}}\odot\rev_{\Cat{A}},\\
    \widetilde{c}_{\mathrm{R}}\colon
    \lcoev_{\Cat{A}}\odot\rev_{\Cat{A}}
    &\Longrightarrow \Id_{\Cat{A}\boxtimes\Cat{A}^{\#}}.
\end{align*}
\[
    \begin{array}{@{}r@{\;=\;}c@{\qquad}c@{\quad}c@{\quad}c@{}}
        u_{\mathrm{R}} &
        \mathfig[scale=.73]{./tikz/3d/out/orbifold-iota-R.pdf} \colon&
        \mathfig[scale=.78]{./tikz/2d/out/orbifold-fold-id-pair.pdf} &
        \overset{u_{\mathrm{R}}}{\Rrightarrow} &
        \mathfig[scale=.78]{./tikz/2d/out/orbifold-fold-ev-R-coev-L.pdf}
        \\ \addlinespace[1em]
        \widetilde{c}_{\mathrm{R}} &
        \mathfig[scale=.73]{./tikz/3d/out/orbifold-tilde-epsilon-R.pdf} \colon&
        \mathfig[scale=.78]{./tikz/2d/out/orbifold-fold-ev-R-coev-L.pdf} &
        \overset{\widetilde{c}_{\mathrm{R}}}{\Rrightarrow} &
        \mathfig[scale=.78]{./tikz/2d/out/orbifold-fold-id-pair.pdf}
    \end{array}
\]
From now on, we use the following notation of the units and counits of the two ambidextrous adjunctions in Lemma~\ref{lem:evcoev-ambidextrous};
\[
    \begin{array}{@{}c@{\quad}c@{\quad}c@{\qquad}c@{\quad}c@{\quad}c@{}}
        \text{Adjunction} & \text{Unit} & \text{Counit} &
        \text{Adjunction} & \text{Unit} & \text{Counit} \\[.3em]
        \rev_{\Cat{A}}\dashv\lcoev_{\Cat{A}} & u_{\mathrm R} & c_{\mathrm R} &
        \lev_{\Cat{A}}\dashv\rcoev_{\Cat{A}} & u_{\mathrm L} & c_{\mathrm L} \\[.3em]
        \lcoev_{\Cat{A}}\dashv\rev_{\Cat{A}} & \widetilde{u}_{\mathrm R} & \widetilde{c}_{\mathrm R} &
        \rcoev_{\Cat{A}}\dashv\lev_{\Cat{A}} & \widetilde{u}_{\mathrm L} & \widetilde{c}_{\mathrm L}
    \end{array}
\]
\end{samepage}\par\pagebreak[3]

\begin{samepage}
The dualizty data $\Cat{A}^{\#};\, \lev_{\Cat{A}},\, \lcoev_{\Cat{A}},\,  \rev_{\Cat{A}},\, \rcoev_{\Cat{A}};\, \dots$ provide mates of $\otimes_{\Cat{A}},\, \Delta_{\Cat{A}}$;
\begin{align*}
    \otimes_{\Cat{A},\mathrm{R}}
    &\coloneqq 
        (\otimes_{\Cat{A}}\boxtimes\Id_{\Cat{A}^{\#}})
        \odot (\Id_{\Cat{A}}\boxtimes\lcoev_{\Cat{A}})
    \colon \Cat{A} \lto \Cat{A}\boxtimes\Cat{A}^{\#},
    \\
    \Delta_{\Cat{A},\mathrm{R}}
    &\coloneqq (\Id_{\Cat{A}}\boxtimes\rev_{\Cat{A}})
        \odot(\Delta_{\Cat{A}}\boxtimes\Id_{\Cat{A}^{\#}})
    \colon \Cat{A}\boxtimes\Cat{A}^{\#} \lto \Cat{A}, 
    \\
    \otimes_{\Cat{A},\mathrm{L}}
    &\coloneqq 
        (\Id_{\Cat{A}^{\#}}\boxtimes\otimes_{\Cat{A}})
        \odot (\rcoev_{\Cat{A}}\boxtimes\Id_{\Cat{A}})
    \colon \Cat{A} \lto \Cat{A}^{\#}\boxtimes\Cat{A}.
    \\
    \Delta_{\Cat{A},\mathrm{L}}
    &\coloneqq (\lev_{\Cat{A}}\boxtimes\Id_{\Cat{A}})
        \odot(\Id_{\Cat{A}^{\#}}\boxtimes\Delta_{\Cat{A}})
    \colon \Cat{A}^{\#}\boxtimes\Cat{A} \lto \Cat{A}.
\end{align*}
\[
    \otimes_{\Cat{A},\mathrm{R}} = \mathfig[scale=.78]{./tikz/3d/out/orbifold-otimes-R.pdf}\,,
    \qquad
    \Delta_{\Cat{A},\mathrm{R}} = \mathfig[scale=.78]{./tikz/3d/out/orbifold-Delta-R.pdf}\,.
\]
\[
    \otimes_{\Cat{A},\mathrm{L}} = \mathfig[scale=.78]{./tikz/3d/out/orbifold-otimes-L.pdf}\,,
    \qquad
    \Delta_{\Cat{A},\mathrm{L}} = \mathfig[scale=.78]{./tikz/3d/out/orbifold-Delta-L.pdf}\,.
\]
The ambidextrous adjunction $\otimes_{\Cat{A}} \dashv \Delta_{\Cat{A}} \dashv \otimes_{\Cat{A}}$ in Lemma~\ref{lem:biadj-multifus} is transposed to
\begin{align}
    &\Delta_{\Cat{A},\mathrm{R}} \dashv \otimes_{\Cat{A},\mathrm{R}} \dashv \Delta_{\Cat{A},\mathrm{R}}, \\
    &\Delta_{\Cat{A},\mathrm{L}} \dashv \otimes_{\Cat{A},\mathrm{L}} \dashv \Delta_{\Cat{A},\mathrm{L}}.
\end{align}
We use the following notation for the units and counits of the original ambidextrous adjunction and its two transposes.
\[
    \begin{array}{@{}c@{\quad}c@{\quad}c@{\qquad}c@{\quad}c@{\quad}c@{}}
        \text{Adjunction} & \text{Unit} & \text{Counit} &
        \text{Adjunction} & \text{Unit} & \text{Counit} \\[.3em]
        \otimes_{\Cat{A}}\dashv\Delta_{\Cat{A}} &
        \eta^{\Cat{A}} & \epsilon^{\Cat{A}} &
        \Delta_{\Cat{A}}\dashv\otimes_{\Cat{A}} &
        \tilde{\eta}^{\Cat{A}} & \tilde{\epsilon}^{\Cat{A}} \\[.3em]
        \Delta_{\Cat{A},\mathrm R}\dashv\otimes_{\Cat{A},\mathrm R} &
        \eta^{\Cat{A}}_{\mathrm R} & \epsilon^{\Cat{A}}_{\mathrm R} &
        \otimes_{\Cat{A},\mathrm R}\dashv\Delta_{\Cat{A},\mathrm R} &
        \tilde{\eta}^{\Cat{A}}_{\mathrm R} & \tilde{\epsilon}^{\Cat{A}}_{\mathrm R} \\[.3em]
        \Delta_{\Cat{A},\mathrm L}\dashv\otimes_{\Cat{A},\mathrm L} &
        \eta^{\Cat{A}}_{\mathrm L} & \epsilon^{\Cat{A}}_{\mathrm L} &
        \otimes_{\Cat{A},\mathrm L}\dashv\Delta_{\Cat{A},\mathrm L} &
        \tilde{\eta}^{\Cat{A}}_{\mathrm L} & \tilde{\epsilon}^{\Cat{A}}_{\mathrm L}
    \end{array}
\]
Read the following diagrams from bottom to top.
The purple circles denote the units and counits of the biadjuntions in Lemma~\ref{lem:evcoev-ambidextrous}.
For $s=\mathrm R,\mathrm L$, the maps $u_s$ and $\widetilde{c}_s$ are saddles, while $\widetilde{u}_s$ creates a loop and $c_s$ removes it.
The coloured contours trace the source, intermediate and target time slices.
\end{samepage}\par\pagebreak[3]

\begin{samepage}
\noindent\textit{Right mates.}
\[
    \begin{array}{@{}c@{\qquad}c@{}}
        \multicolumn{2}{c}{\Delta_{\Cat{A},\mathrm R}\dashv\otimes_{\Cat{A},\mathrm R}} \\[.65em]
        \text{Unit}\quad \eta^{\Cat{A}}_{\mathrm R}\colon \Id_{\Cat{A}\boxtimes\Cat{A}^{\#}}
          \Longrightarrow \otimes_{\Cat{A},\mathrm R}\odot\Delta_{\Cat{A},\mathrm R}
        &
        \text{Counit}\quad \epsilon^{\Cat{A}}_{\mathrm R}\colon \Delta_{\Cat{A},\mathrm R}\odot\otimes_{\Cat{A},\mathrm R}
          \Longrightarrow \Id_{\Cat{A}}
        \\[.5em]
        \mathfig[scale=.89]{./tikz/3d/out/orbifold-transpose-R-Delta-unit.pdf} &
        \mathfig[scale=.89]{./tikz/3d/out/orbifold-transpose-R-Delta-counit.pdf}
        \\ \addlinespace[1.5em]
        \multicolumn{2}{c}{\otimes_{\Cat{A},\mathrm R}\dashv\Delta_{\Cat{A},\mathrm R}} \\[.65em]
        \text{Unit}\quad \tilde{\eta}^{\Cat{A}}_{\mathrm R}\colon \Id_{\Cat{A}}
          \Longrightarrow \Delta_{\Cat{A},\mathrm R}\odot\otimes_{\Cat{A},\mathrm R}
        &
        \text{Counit}\quad \tilde{\epsilon}^{\Cat{A}}_{\mathrm R}\colon \otimes_{\Cat{A},\mathrm R}\odot\Delta_{\Cat{A},\mathrm R}
          \Longrightarrow \Id_{\Cat{A}\boxtimes\Cat{A}^{\#}}
        \\[.5em]
        \mathfig[scale=.89]{./tikz/3d/out/orbifold-transpose-R-otimes-unit.pdf} &
        \mathfig[scale=.89]{./tikz/3d/out/orbifold-transpose-R-otimes-counit.pdf}
    \end{array}
\]
\end{samepage}\par\pagebreak[3]

\begin{samepage}
\noindent\textit{Left mates.}
\[
    \begin{array}{@{}c@{\qquad}c@{}}
        \multicolumn{2}{c}{\Delta_{\Cat{A},\mathrm L}\dashv\otimes_{\Cat{A},\mathrm L}} \\[.65em]
        \text{Unit}\quad \eta^{\Cat{A}}_{\mathrm L}\colon \Id_{\Cat{A}^{\#}\boxtimes\Cat{A}}
          \Longrightarrow \otimes_{\Cat{A},\mathrm L}\odot\Delta_{\Cat{A},\mathrm L}
        &
        \text{Counit}\quad \epsilon^{\Cat{A}}_{\mathrm L}\colon \Delta_{\Cat{A},\mathrm L}\odot\otimes_{\Cat{A},\mathrm L}
          \Longrightarrow \Id_{\Cat{A}}
        \\[.5em]
        \mathfig[scale=.89]{./tikz/3d/out/orbifold-transpose-L-Delta-unit.pdf} &
        \mathfig[scale=.89]{./tikz/3d/out/orbifold-transpose-L-Delta-counit.pdf}
        \\ \addlinespace[1.5em]
        \multicolumn{2}{c}{\otimes_{\Cat{A},\mathrm L}\dashv\Delta_{\Cat{A},\mathrm L}} \\[.65em]
        \text{Unit}\quad \tilde{\eta}^{\Cat{A}}_{\mathrm L}\colon \Id_{\Cat{A}}
          \Longrightarrow \Delta_{\Cat{A},\mathrm L}\odot\otimes_{\Cat{A},\mathrm L}
        &
        \text{Counit}\quad \tilde{\epsilon}^{\Cat{A}}_{\mathrm L}\colon \otimes_{\Cat{A},\mathrm L}\odot\Delta_{\Cat{A},\mathrm L}
          \Longrightarrow \Id_{\Cat{A}^{\#}\boxtimes\Cat{A}}
        \\[.5em]
        \mathfig[scale=.89]{./tikz/3d/out/orbifold-transpose-L-otimes-unit.pdf} &
        \mathfig[scale=.89]{./tikz/3d/out/orbifold-transpose-L-otimes-counit.pdf}
    \end{array}
\]
\end{samepage}\par\pagebreak[3]

\begin{samepage}
Now we are ready to expand the four mates as in~\cite[(4.1)]{CarquevilleMuller2025orbifold}, writing
$a^{\Cat{A}}$ for the associator from $(X\otimes Y)\otimes Z$ to $X\otimes(Y\otimes Z)$.
\footnote{This convention of $a^{\Cat{A}}$ is inverse to that of~\cite{CarquevilleMuller2025orbifold}}.
Each white square on the left abbreviates the composite on the right.
The purple circles mark the saddle points and cusps introduced above.
\[
    \begin{array}{@{}r@{\;=\;}c@{\;\coloneqq\;}c@{}}
        \alpha' &
        \mathfig[scale=.99]{./tikz/3d/out/orbifold-alpha-prime.pdf} &
        \mathfig[scale=.776]{./tikz/3d/out/orbifold-alpha-prime-expanded.pdf}
        \\ \addlinespace[1em]
        \bar{\alpha}' &
        \mathfig[scale=.99]{./tikz/3d/out/orbifold-bar-alpha-prime.pdf} &
        \mathfig[scale=.776]{./tikz/3d/out/orbifold-bar-alpha-prime-expanded.pdf}
    \end{array}
\]
\end{samepage}\par\pagebreak[3]

The two diagrams represent the natural transformations
\begin{align}
    \alpha' \colon \otimes_{\Cat{A}}\odot(\Id_{\Cat{A}}\boxtimes\Delta_{\Cat{A},\mathrm{L}})
        &\Longrightarrow \otimes_{\Cat{A}}\odot(\Delta_{\Cat{A},\mathrm{R}}\boxtimes\Id_{\Cat{A}}),
        \\
    \bar{\alpha}' \colon \otimes_{\Cat{A}}\odot(\Delta_{\Cat{A},\mathrm{R}}\boxtimes\Id_{\Cat{A}})
        &\Longrightarrow \otimes_{\Cat{A}}\odot(\Id_{\Cat{A}}\boxtimes\Delta_{\Cat{A},\mathrm{L}}).
\end{align}
\begin{samepage}
\noindent\textit{The five steps of $\alpha'$.}
Let $S_1,\ldots,S_6$ be the time slices of the expanded diagram of $\alpha'$, numbered from bottom to top.
Each diagram below shows one $3$-morphism from $S_i$ to $S_{i+1}$.
The blue and purple curves trace the initial and final time slices of each step.
\[
    \begin{array}{@{}c@{\quad}c@{\quad}c@{}}
        \mathfig[scale=.70]{./tikz/3d/out/orbifold-alpha-prime-step-1.pdf} &
        \mathfig[scale=.70]{./tikz/3d/out/orbifold-alpha-prime-step-2.pdf} &
        \mathfig[scale=.70]{./tikz/3d/out/orbifold-alpha-prime-step-3.pdf} \\[.25em]
        S_1\overset{\tilde{\eta}^{\Cat{A}}}{\Rrightarrow} S_2 &
        S_2\overset{u_{\mathrm R}}{\Rrightarrow} S_3 &
        S_3\overset{\zeta_{\mathrm L}}{\Rrightarrow} S_4 \\[1.2em]
        \multicolumn{3}{c}{%
            \begin{array}{@{}c@{\qquad}c@{}}
                \mathfig[scale=.70]{./tikz/3d/out/orbifold-alpha-prime-step-4.pdf} &
                \mathfig[scale=.70]{./tikz/3d/out/orbifold-alpha-prime-step-5.pdf} \\[.25em]
                S_4\overset{a^{\Cat{A}}}{\Rrightarrow} S_5 &
                S_5\overset{\epsilon^{\Cat{A}}}{\Rrightarrow} S_6
            \end{array}}
    \end{array}
\]

\begin{myremark}[label=rem:orbifold-alpha-prime]{}
    The composite $S_1 \Longrightarrow S_2 \Longrightarrow S_3$ is exactly the unit $\eta^{\Cat{A}}_{\mathrm{R}}$ of the adjunction $\Delta_{\Cat{A},\mathrm{R}} \dashv \otimes_{\Cat{A},\mathrm{R}}$.
\end{myremark}

\end{samepage}\par\pagebreak[3]

\begin{samepage}
\noindent\textit{The five steps of $\bar{\alpha}'$.}
For $\bar{\alpha}'$ the same time slices occur in reverse order.
We apply $\tilde{\eta}^{\Cat{A}}$ to the third input in $S_6$ and immediately reassociate the two joins in $S_5$ by $(a^{\Cat{A}})^{-1}$ to obtain $S_4$.
\[
    \begin{array}{@{}c@{\quad}c@{\quad}c@{}}
        \mathfig[scale=.70]{./tikz/3d/out/orbifold-bar-alpha-prime-step-1.pdf} &
        \mathfig[scale=.70]{./tikz/3d/out/orbifold-bar-alpha-prime-step-2.pdf} &
        \mathfig[scale=.70]{./tikz/3d/out/orbifold-bar-alpha-prime-step-3.pdf} \\[.25em]
        S_6\overset{\tilde{\eta}^{\Cat{A}}}{\Rrightarrow} S_5 &
        S_5\overset{(a^{\Cat{A}})^{-1}}{\Rrightarrow} S_4 &
        S_4\overset{\zeta_{\mathrm L}^{-1}}{\Rrightarrow} S_3 \\[1.2em]
        \multicolumn{3}{c}{%
            \begin{array}{@{}c@{\qquad}c@{}}
                \mathfig[scale=.70]{./tikz/3d/out/orbifold-bar-alpha-prime-step-4.pdf} &
                \mathfig[scale=.70]{./tikz/3d/out/orbifold-bar-alpha-prime-step-5.pdf} \\[.25em]
                S_3\overset{\widetilde{c}_{\mathrm R}}{\Rrightarrow} S_2 &
                S_2\overset{\epsilon^{\Cat{A}}}{\Rrightarrow} S_1
            \end{array}}
    \end{array}
\]

\begin{myremark}[label=rem:orbifold-alpha-bar-prime]{}
    The composite $S_3 \Longrightarrow S_2 \Longrightarrow S_1$ is exactly the counit $\tilde{\epsilon}^{\Cat{A}}_{\mathrm{R}}$ of the adjunction $\otimes_{\Cat{A},\mathrm{R}} \dashv \Delta_{\Cat{A},\mathrm{R}}$.
\end{myremark}

\end{samepage}\par\pagebreak[3]

\begin{samepage}
For the two remaining mates, the source and target are endofunctors of $\Cat{A}\boxtimes\Cat{A}$.
Omitting whiskering by identities in the labels, we obtain
\begin{align*}
    \alpha'' \colon \Delta_{\Cat{A}}\odot\otimes_{\Cat{A}}
    &\overset{\Id_{\Id_{\Cat{A}}}\boxtimes\tilde{\eta}^{\Cat{A}}}{\Longrightarrow}
        \Delta_{\Cat{A}}\odot\otimes_{\Cat{A}}\odot(\Id_{\Cat{A}}\boxtimes\otimes_{\Cat{A}})
        \odot(\Id_{\Cat{A}}\boxtimes\Delta_{\Cat{A}}) \\
    &\overset{(a^{\Cat{A}})^{-1}}{\Longrightarrow}
        \Delta_{\Cat{A}}\odot\otimes_{\Cat{A}}\odot(\otimes_{\Cat{A}}\boxtimes\Id_{\Cat{A}})
        \odot(\Id_{\Cat{A}}\boxtimes\Delta_{\Cat{A}}) \\
    &\overset{\tilde{\epsilon}^{\Cat{A}}}{\Longrightarrow}
        (\otimes_{\Cat{A}}\boxtimes\Id_{\Cat{A}})\odot(\Id_{\Cat{A}}\boxtimes\Delta_{\Cat{A}}).
\end{align*}
For $\bar{\alpha}''$ we start from the last functor, insert $\eta^{\Cat{A}}$ on the two outputs,
apply $a^{\Cat{A}}$ and remove the split and join on the second input with $\epsilon^{\Cat{A}}$.
The blue contours mark the four time slices $S''_1,\ldots,S''_4$ of $\alpha''$, which occur in reverse order for $\bar{\alpha}''$.
\[
    \begin{array}{@{}r@{\;=\;}c@{\;\coloneqq\;}c@{}}
        \alpha'' &
        \mathfig[scale=.90]{./tikz/3d/out/orbifold-alpha-double-prime.pdf} &
        \mathfig[scale=.76]{./tikz/3d/out/orbifold-alpha-double-prime-expanded.pdf}
        \\ \addlinespace[1em]
        \bar{\alpha}'' &
        \mathfig[scale=.90]{./tikz/3d/out/orbifold-bar-alpha-double-prime.pdf} &
        \mathfig[scale=.76]{./tikz/3d/out/orbifold-bar-alpha-double-prime-expanded.pdf}
    \end{array}
\]
\end{samepage}\par\pagebreak[3]

\begin{samepage}
The conditions (O4)--(O8) of~\cite[Definition~4.1, Figure~4.1]{CarquevilleMuller2025orbifold} take the following form.
(O4) reads $\alpha'\circ\bar{\alpha}'=\Id$ on
$\otimes_{\Cat{A}}\odot(\Delta_{\Cat{A},\mathrm{R}}\boxtimes\Id_{\Cat{A}})$ and
(O5) reads $\bar{\alpha}'\circ\alpha'=\Id$ on
$\otimes_{\Cat{A}}\odot(\Id_{\Cat{A}}\boxtimes\Delta_{\Cat{A},\mathrm{L}})$.
In (O8) the first bubble is $\epsilon^{\Cat{A}} \circ \tilde{\eta}^{\Cat{A}}$.
The other two bubbles use the mates of $\eta^{\Cat{A}}$ and $\tilde{\epsilon}^{\Cat{A}}$ obtained by bending the first leg in the second bubble and the second leg in the third.
\[
    \begin{array}{@{}c@{\enspace}l@{\quad}c@{\enspace}l@{}}
        \mathfig[scale=.57]{./tikz/3d/out/orbifold-O4-lhs.pdf}
        = \mathfig[scale=.57]{./tikz/3d/out/orbifold-O4-rhs.pdf}
        & \text{(O4)} &
        \mathfig[scale=.57]{./tikz/3d/out/orbifold-O5-lhs.pdf}
        = \mathfig[scale=.57]{./tikz/3d/out/orbifold-O5-rhs.pdf}
        & \text{(O5)} \\ \addlinespace[1em]
        \mathfig[scale=.57]{./tikz/3d/out/orbifold-O6-lhs.pdf}
        = \mathfig[scale=.57]{./tikz/3d/out/orbifold-O6-rhs.pdf}
        & \text{(O6)} &
        \mathfig[scale=.57]{./tikz/3d/out/orbifold-O7-lhs.pdf}
        = \mathfig[scale=.57]{./tikz/3d/out/orbifold-O7-rhs.pdf}
        & \text{(O7)} \\ \addlinespace[1em]
        \multicolumn{3}{@{}c@{\enspace}}{%
            \mathfig[scale=.87]{./tikz/3d/out/orbifold-O8-1.pdf}
            = \mathfig[scale=.87]{./tikz/3d/out/orbifold-O8-2.pdf}
            = \mathfig[scale=.87]{./tikz/3d/out/orbifold-O8-3.pdf}
            = \mathfig[scale=.87]{./tikz/3d/out/orbifold-O8-id.pdf}}
        & \text{(O8)}
    \end{array}
\]
\end{samepage}

\begin{myremark}[label=rem:lFrob]{}
    $\bar{\alpha}''$ is the left Frobeniusator $\phi_l$ of the multifusion category $\Cat{A}$.
    In other words, the orbifold axiom (O6) and (O7) are already included by the definition of unital 2-condensation monad $\Cat{A}$.
\end{myremark}

\begin{mylem}[label=lem:Frobeniusator]{The left Frobeniusator}
    If $\Cat{A}$ is a multifusion category, then (O6) and (O7) holds.
\end{mylem}

\begin{proof}
    \begin{samepage}
\definecolor{orbA}{HTML}{0084FF}
\definecolor{orbPurple}{HTML}{8D50B1}
\definecolor{orbInk}{HTML}{101214}
\definecolor{orbOriginal}{HTML}{125F9A}
\definecolor{orbGreen}{HTML}{0D7165}
\definecolor{orbTranspose}{HTML}{733494}
\newcommand{\orbPicture}[1]{%
  \mathord{\vcenter{\hbox{%
    \begin{tikzpicture}[line cap=round,line join=round,inner sep=0pt,text=orbInk]
      #1%
    \end{tikzpicture}%
  }}}%
}

\newcommand{\orbLeftMate}{\orbPicture{%
  \draw[orbPurple,line width=1.28pt] (-1.46,0) -- (-1.46,1.21);
  \draw[orbPurple,line width=1.28pt] (-0.82,1.73)
    .. controls (-1.17346,1.73) and (-1.46,1.49719) .. (-1.46,1.21);
  \draw[orbA,line width=1.28pt] (-0.82,1.73)
    .. controls (-0.46654,1.73) and (-0.18,1.49719) .. (-0.18,1.21);
  \draw[orbA,line width=1.28pt] (-0.18,0.81) -- (-0.18,1.21);
  \draw[orbA,line width=1.28pt] (0.23,0.45)
    .. controls (0.00356,0.45) and (-0.18,0.61118) .. (-0.18,0.81);
  \draw[orbA,line width=1.28pt] (0.23,0.45)
    .. controls (0.45644,0.45) and (0.64,0.61118) .. (0.64,0.81);
  \draw[orbA,line width=1.28pt] (0.23,0) -- (0.23,0.45);
  \draw[orbA,line width=1.28pt] (0.64,0.81) -- (0.64,2.1);
  \node[circle,draw=orbInk,fill=orbInk,line width=0.45pt,minimum size=4.5pt] at (0.23,0.45) {};
  \node[font=\footnotesize] at (-0.82,1.13) {$\mathrm{ev}^{\mathrm L}$};
  \node[font=\small] at (-1.46,-0.25) {$r$};
  \node[font=\small] at (0.23,-0.25) {$z$};
}}

\newcommand{\orbRightAction}{\orbPicture{%
  \draw[orbPurple,line width=1.28pt] (-1.46,0) -- (-1.46,1.21);
  \draw[orbPurple,line width=1.28pt] (-0.82,1.73)
    .. controls (-1.17346,1.73) and (-1.46,1.49719) .. (-1.46,1.21);
  \draw[orbA,line width=1.28pt] (-0.82,1.73)
    .. controls (-0.46654,1.73) and (-0.18,1.49719) .. (-0.18,1.21);
  \draw[orbA,line width=1.28pt] (-0.18,0.81) -- (-0.18,1.21);
  \draw[orbA,line width=1.28pt] (0.23,0.45)
    .. controls (0.00356,0.45) and (-0.18,0.61118) .. (-0.18,0.81);
  \draw[orbA,line width=1.28pt] (0.23,0.45)
    .. controls (0.45644,0.45) and (0.64,0.61118) .. (0.64,0.81);
  \draw[orbA,line width=1.28pt] (0.23,0) -- (0.23,0.45);
  \draw[orbA,line width=1.28pt] (0.64,0.81) -- (0.64,1.3);
  \draw[orbA,line width=1.28pt] (1.54,0) -- (1.54,1.3);
  \draw[orbA,line width=1.28pt] (1.09,1.68)
    .. controls (0.84147,1.68) and (0.64,1.50987) .. (0.64,1.3);
  \draw[orbA,line width=1.28pt] (1.09,1.68)
    .. controls (1.33853,1.68) and (1.54,1.50987) .. (1.54,1.3);
  \draw[orbA,line width=1.28pt] (1.09,1.68) -- (1.09,2.1);
  \node[circle,draw=orbInk,fill=orbInk,line width=0.45pt,minimum size=4.5pt] at (0.23,0.45) {};
  \node[circle,draw=orbInk,fill=white,line width=0.8pt,minimum size=5pt] at (0.23,0) {};
  \node[circle,draw=orbInk,fill=orbInk,line width=0.45pt,minimum size=4.5pt] at (1.09,1.68) {};
  \node[font=\footnotesize] at (-0.82,1.13) {$\mathrm{ev}^{\mathrm L}$};
  \node[font=\small] at (-1.46,-0.25) {$r$};
  \node[font=\small] at (0.70,0) {$1_{\Cat{A}}$};
  \node[font=\small] at (1.54,-0.25) {$z$};
}}

\newcommand{\orbPair}{\orbPicture{%
  \draw[orbPurple,line width=1.28pt] (1.05,0) -- (1.05,2.86);
  \draw[orbA,line width=1.28pt] (-0.68,0) -- (-0.68,2.86);
  \node[font=\small] at (-0.68,-0.26) {$x$};
  \node[font=\small] at (1.05,-0.26) {$r$};
}}

\newcommand{\orbSplitPair}{\orbPicture{%
  \draw[orbPurple,line width=1.28pt] (1.05,0) -- (1.05,2.86);
  \draw[orbA,line width=1.28pt] (-0.68,0) -- (-0.68,0.42);
  \draw[orbA,line width=1.28pt] (-0.68,0.42)
    .. controls (-0.9451,0.42) and (-1.16,0.59461) .. (-1.16,0.81);
  \draw[orbA,line width=1.28pt] (-0.68,0.42)
    .. controls (-0.4149,0.42) and (-0.2,0.59461) .. (-0.2,0.81);
  \draw[orbA,line width=1.28pt] (-1.16,0.81) -- (-1.16,2.05);
  \draw[orbA,line width=1.28pt] (-0.68,2.44)
    .. controls (-0.9451,2.44) and (-1.16,2.26539) .. (-1.16,2.05);
  \draw[orbA,line width=1.28pt] (-0.68,2.44)
    .. controls (-0.4149,2.44) and (-0.2,2.26539) .. (-0.2,2.05);
  \draw[orbA,line width=1.28pt] (-0.68,2.44) -- (-0.68,2.86);
  \draw[orbA,line width=1.28pt] (-0.2,0.81) -- (-0.2,2.05);
  \node[circle,draw=orbInk,fill=orbInk,line width=0.45pt,minimum size=4.5pt] at (-0.68,0.42) {};
  \node[circle,draw=orbInk,fill=orbInk,line width=0.45pt,minimum size=4.5pt] at (-0.68,2.44) {};
  \node[font=\small] at (-0.68,-0.26) {$x$};
  \node[font=\small] at (1.05,-0.26) {$r$};
}}

\newcommand{\orbFoldPair}{\orbPicture{%
  \draw[orbA,line width=1.28pt] (-0.68,0) -- (-0.68,0.42);
  \draw[orbA,line width=1.28pt] (-0.68,0.42)
    .. controls (-0.9451,0.42) and (-1.16,0.59461) .. (-1.16,0.81);
  \draw[orbA,line width=1.28pt] (-0.68,0.42)
    .. controls (-0.4149,0.42) and (-0.2,0.59461) .. (-0.2,0.81);
  \draw[orbA,line width=1.28pt] (-1.16,0.81) -- (-1.16,2.05);
  \draw[orbA,line width=1.28pt] (-0.68,2.44)
    .. controls (-0.9451,2.44) and (-1.16,2.26539) .. (-1.16,2.05);
  \draw[orbA,line width=1.28pt] (-0.68,2.44)
    .. controls (-0.4149,2.44) and (-0.2,2.26539) .. (-0.2,2.05);
  \draw[orbA,line width=1.28pt] (-0.68,2.44) -- (-0.68,2.86);
  \draw[orbA,line width=1.28pt] (-0.2,0.81) -- (-0.2,0.83);
  \draw[orbPurple,line width=1.28pt] (1.05,0) -- (1.05,0.83);
  \draw[orbA,line width=1.28pt] (0.425,1.25)
    .. controls (0.07982,1.25) and (-0.2,1.06196) .. (-0.2,0.83);
  \draw[orbPurple,line width=1.28pt] (0.425,1.25)
    .. controls (0.77018,1.25) and (1.05,1.06196) .. (1.05,0.83);
  \draw[orbA,line width=1.28pt] (-0.2,2.05) -- (-0.2,2.03);
  \draw[orbPurple,line width=1.28pt] (1.05,2.86) -- (1.05,2.03);
  \draw[orbA,line width=1.28pt] (0.425,1.61)
    .. controls (0.07982,1.61) and (-0.2,1.79804) .. (-0.2,2.03);
  \draw[orbPurple,line width=1.28pt] (0.425,1.61)
    .. controls (0.77018,1.61) and (1.05,1.79804) .. (1.05,2.03);
  \node[circle,draw=orbInk,fill=orbInk,line width=0.45pt,minimum size=4.5pt] at (-0.68,0.42) {};
  \node[circle,draw=orbInk,fill=orbInk,line width=0.45pt,minimum size=4.5pt] at (-0.68,2.44) {};
  \node[font=\small] at (-0.68,-0.26) {$x$};
  \node[font=\small] at (1.05,-0.26) {$r$};
  \node[font=\footnotesize] at (0.425,0.71) {$\mathrm{ev}^{\mathrm R}$};
  \node[font=\footnotesize] at (0.425,2.15) {$\mathrm{coev}^{\mathrm L}$};
}}

\newcommand{\orbRightTree}{\orbPicture{%
  \draw[orbA,line width=1.28pt] (1.14,0) -- (1.14,0.68);
  \draw[orbA,line width=1.28pt] (0,0) -- (0,0.68);
  \draw[orbA,line width=1.28pt] (0.57,1.09)
    .. controls (0.2552,1.09) and (0,0.90644) .. (0,0.68);
  \draw[orbA,line width=1.28pt] (0.57,1.09)
    .. controls (0.8848,1.09) and (1.14,0.90644) .. (1.14,0.68);
  \draw[orbA,line width=1.28pt] (0.57,1.09) -- (0.57,1.64);
  \draw[orbA,line width=1.28pt] (-1.14,0) -- (-1.14,1.64);
  \draw[orbA,line width=1.28pt] (-0.285,2.14)
    .. controls (-0.7572,2.14) and (-1.14,1.91614) .. (-1.14,1.64);
  \draw[orbA,line width=1.28pt] (-0.285,2.14)
    .. controls (0.1872,2.14) and (0.57,1.91614) .. (0.57,1.64);
  \draw[orbA,line width=1.28pt] (-0.285,2.14) -- (-0.285,2.6);
  \node[circle,draw=orbInk,fill=orbInk,line width=0.45pt,minimum size=4.5pt] at (0.57,1.09) {};
  \node[circle,draw=orbInk,fill=orbInk,line width=0.45pt,minimum size=4.5pt] at (-0.285,2.14) {};
  \node[font=\small] at (-1.14,-0.26) {$x$};
  \node[font=\small] at (0,-0.26) {$D(r)$};
  \node[font=\small] at (1.14,-0.26) {$z$};
}}

\newcommand{\orbRightTreeSplit}{\orbPicture{%
  \draw[orbA,line width=1.28pt] (-1.14,0) -- (-1.14,0.18);
  \draw[orbA,line width=1.28pt] (0,0) -- (0,0.18);
  \draw[orbA,line width=1.28pt] (-0.57,0.51)
    .. controls (-0.8848,0.51) and (-1.14,0.36225) .. (-1.14,0.18);
  \draw[orbA,line width=1.28pt] (-0.57,0.51)
    .. controls (-0.2552,0.51) and (0,0.36225) .. (0,0.18);
  \draw[orbA,line width=1.28pt] (-0.57,0.51) -- (-0.57,0.86);
  \draw[orbA,line width=1.28pt] (-0.57,0.86)
    .. controls (-0.81853,0.86) and (-1.02,1.00327) .. (-1.02,1.18);
  \draw[orbA,line width=1.28pt] (-0.57,0.86)
    .. controls (-0.32147,0.86) and (-0.12,1.00327) .. (-0.12,1.18);
  \draw[orbA,line width=1.28pt] (-0.12,1.18) -- (-0.12,1.33);
  \draw[orbA,line width=1.28pt] (1.14,0) -- (1.14,1.33);
  \draw[orbA,line width=1.28pt] (0.51,1.65)
    .. controls (0.16206,1.65) and (-0.12,1.50673) .. (-0.12,1.33);
  \draw[orbA,line width=1.28pt] (0.51,1.65)
    .. controls (0.85794,1.65) and (1.14,1.50673) .. (1.14,1.33);
  \draw[orbA,line width=1.28pt] (0.51,1.65) -- (0.51,1.86);
  \draw[orbA,line width=1.28pt] (-1.02,1.18) -- (-1.02,1.86);
  \draw[orbA,line width=1.28pt] (-0.255,2.25)
    .. controls (-0.6775,2.25) and (-1.02,2.07539) .. (-1.02,1.86);
  \draw[orbA,line width=1.28pt] (-0.255,2.25)
    .. controls (0.1675,2.25) and (0.51,2.07539) .. (0.51,1.86);
  \draw[orbA,line width=1.28pt] (-0.255,2.25) -- (-0.255,2.6);
  \node[circle,draw=orbInk,fill=orbInk,line width=0.45pt,minimum size=4.5pt] at (-0.57,0.51) {};
  \node[circle,draw=orbInk,fill=orbInk,line width=0.45pt,minimum size=4.5pt] at (-0.57,0.86) {};
  \node[circle,draw=orbInk,fill=orbInk,line width=0.45pt,minimum size=4.5pt] at (0.51,1.65) {};
  \node[circle,draw=orbInk,fill=orbInk,line width=0.45pt,minimum size=4.5pt] at (-0.255,2.25) {};
  \node[font=\small] at (-1.14,-0.26) {$x$};
  \node[font=\small] at (0,-0.26) {$D(r)$};
  \node[font=\small] at (1.14,-0.26) {$z$};
}}

\newcommand{\orbLeftTree}{\orbPicture{%
  \draw[orbA,line width=1.28pt] (-1.14,0) -- (-1.14,0.68);
  \draw[orbA,line width=1.28pt] (0,0) -- (0,0.68);
  \draw[orbA,line width=1.28pt] (-0.57,1.09)
    .. controls (-0.8848,1.09) and (-1.14,0.90644) .. (-1.14,0.68);
  \draw[orbA,line width=1.28pt] (-0.57,1.09)
    .. controls (-0.2552,1.09) and (0,0.90644) .. (0,0.68);
  \draw[orbA,line width=1.28pt] (-0.57,1.09) -- (-0.57,1.64);
  \draw[orbA,line width=1.28pt] (1.14,0) -- (1.14,1.64);
  \draw[orbA,line width=1.28pt] (0.285,2.14)
    .. controls (-0.1872,2.14) and (-0.57,1.91614) .. (-0.57,1.64);
  \draw[orbA,line width=1.28pt] (0.285,2.14)
    .. controls (0.7572,2.14) and (1.14,1.91614) .. (1.14,1.64);
  \draw[orbA,line width=1.28pt] (0.285,2.14) -- (0.285,2.6);
  \node[circle,draw=orbInk,fill=orbInk,line width=0.45pt,minimum size=4.5pt] at (-0.57,1.09) {};
  \node[circle,draw=orbInk,fill=orbInk,line width=0.45pt,minimum size=4.5pt] at (0.285,2.14) {};
  \node[font=\small] at (-1.14,-0.26) {$x$};
  \node[font=\small] at (0,-0.26) {$D(r)$};
  \node[font=\small] at (1.14,-0.26) {$z$};
}}

\newcommand{\orbLeftTreeSplit}{\orbPicture{%
  \draw[orbA,line width=1.28pt] (-1.14,0) -- (-1.14,0.18);
  \draw[orbA,line width=1.28pt] (0,0) -- (0,0.18);
  \draw[orbA,line width=1.28pt] (-0.57,0.51)
    .. controls (-0.8848,0.51) and (-1.14,0.36225) .. (-1.14,0.18);
  \draw[orbA,line width=1.28pt] (-0.57,0.51)
    .. controls (-0.2552,0.51) and (0,0.36225) .. (0,0.18);
  \draw[orbA,line width=1.28pt] (-0.57,0.51) -- (-0.57,0.86);
  \draw[orbA,line width=1.28pt] (-0.57,0.86)
    .. controls (-0.81853,0.86) and (-1.02,1.00327) .. (-1.02,1.18);
  \draw[orbA,line width=1.28pt] (-0.57,0.86)
    .. controls (-0.32147,0.86) and (-0.12,1.00327) .. (-0.12,1.18);
  \draw[orbA,line width=1.28pt] (-1.02,1.18) -- (-1.02,1.33);
  \draw[orbA,line width=1.28pt] (-0.12,1.18) -- (-0.12,1.33);
  \draw[orbA,line width=1.28pt] (-0.57,1.65)
    .. controls (-0.81853,1.65) and (-1.02,1.50673) .. (-1.02,1.33);
  \draw[orbA,line width=1.28pt] (-0.57,1.65)
    .. controls (-0.32147,1.65) and (-0.12,1.50673) .. (-0.12,1.33);
  \draw[orbA,line width=1.28pt] (-0.57,1.65) -- (-0.57,1.86);
  \draw[orbA,line width=1.28pt] (1.14,0) -- (1.14,1.86);
  \draw[orbA,line width=1.28pt] (0.285,2.25)
    .. controls (-0.1872,2.25) and (-0.57,2.07539) .. (-0.57,1.86);
  \draw[orbA,line width=1.28pt] (0.285,2.25)
    .. controls (0.7572,2.25) and (1.14,2.07539) .. (1.14,1.86);
  \draw[orbA,line width=1.28pt] (0.285,2.25) -- (0.285,2.6);
  \node[circle,draw=orbInk,fill=orbInk,line width=0.45pt,minimum size=4.5pt] at (-0.57,0.51) {};
  \node[circle,draw=orbInk,fill=orbInk,line width=0.45pt,minimum size=4.5pt] at (-0.57,0.86) {};
  \node[circle,draw=orbInk,fill=orbInk,line width=0.45pt,minimum size=4.5pt] at (-0.57,1.65) {};
  \node[circle,draw=orbInk,fill=orbInk,line width=0.45pt,minimum size=4.5pt] at (0.285,2.25) {};
  \node[font=\small] at (-1.14,-0.26) {$x$};
  \node[font=\small] at (0,-0.26) {$D(r)$};
  \node[font=\small] at (1.14,-0.26) {$z$};
}}

\newcommand{\orbWhiskeredCusp}{\orbPicture{%
  \draw[orbA,line width=1.28pt] (-2.03,0) -- (-2.03,2.05);
  \draw[orbA,line width=1.28pt] (2.03,0) -- (2.03,2.05);
  \draw[orbA,line width=1.28pt] (0.86,0) -- (0.86,0.38);
  \draw[orbA,line width=1.28pt] (0.86,0.38)
    .. controls (0.63909,0.38) and (0.46,0.52327) .. (0.46,0.7);
  \draw[orbA,line width=1.28pt] (0.86,0.38)
    .. controls (1.08091,0.38) and (1.26,0.52327) .. (1.26,0.7);
  \draw[orbA,line width=1.28pt] (1.26,0.7) -- (1.26,2.05);
  \draw[orbA,line width=1.28pt] (0.46,0.7) -- (0.46,1.46);
  \draw[orbA,line width=1.28pt] (0,1.85)
    .. controls (0.25405,1.85) and (0.46,1.67539) .. (0.46,1.46);
  \draw[orbPurple,line width=1.28pt] (0,1.85)
    .. controls (-0.25405,1.85) and (-0.46,1.67539) .. (-0.46,1.46);
  \draw[orbPurple,line width=1.28pt] (-0.46,1.46) -- (-0.46,1.17);
  \draw[orbPurple,line width=1.28pt] (-0.81,0.79)
    .. controls (-0.6167,0.79) and (-0.46,0.96013) .. (-0.46,1.17);
  \draw[orbA,line width=1.28pt] (-0.81,0.79)
    .. controls (-1.0033,0.79) and (-1.16,0.96013) .. (-1.16,1.17);
  \draw[orbA,line width=1.28pt] (-1.16,1.17) -- (-1.16,2.05);
  \draw[orbA,line width=1.28pt] (-1.595,2.4)
    .. controls (-1.83524,2.4) and (-2.03,2.2433) .. (-2.03,2.05);
  \draw[orbA,line width=1.28pt] (-1.595,2.4)
    .. controls (-1.35476,2.4) and (-1.16,2.2433) .. (-1.16,2.05);
  \draw[orbA,line width=1.28pt] (1.645,2.4)
    .. controls (1.43237,2.4) and (1.26,2.2433) .. (1.26,2.05);
  \draw[orbA,line width=1.28pt] (1.645,2.4)
    .. controls (1.85763,2.4) and (2.03,2.2433) .. (2.03,2.05);
  \draw[orbA,line width=1.28pt] (-1.595,2.4) -- (-1.595,2.68);
  \draw[orbA,line width=1.28pt] (1.645,2.4) -- (1.645,2.68);
  \node[circle,draw=orbInk,fill=white,line width=0.8pt,minimum size=5pt] at (0.86,0) {};
  \node[circle,draw=orbInk,fill=orbInk,line width=0.45pt,minimum size=4.5pt] at (0.86,0.38) {};
  \node[circle,draw=orbInk,fill=orbInk,line width=0.45pt,minimum size=4.5pt] at (-1.595,2.4) {};
  \node[circle,draw=orbInk,fill=orbInk,line width=0.45pt,minimum size=4.5pt] at (1.645,2.4) {};
  \draw[orbInk,line width=0.56pt,dashed] (-1.36,0.61) -- (-1.36,1.99) -- (0.63,1.99) -- (0.63,0.61) -- (-1.36,0.61);
  \node[font=\small] at (-2.03,-0.25) {$y$};
  \node[font=\small] at (2.03,-0.25) {$z$};
  \node[font=\small] at (1.32,0) {$1_{\Cat{A}}$};
}}

\newcommand{\orbDoubleAction}{\orbPicture{%
  \draw[orbA,line width=1.28pt] (0,0) -- (0,0.38);
  \draw[orbA,line width=1.28pt] (0,0.38)
    .. controls (-0.24853,0.38) and (-0.45,0.53222) .. (-0.45,0.72);
  \draw[orbA,line width=1.28pt] (0,0.38)
    .. controls (0.24853,0.38) and (0.45,0.53222) .. (0.45,0.72);
  \draw[orbA,line width=1.28pt] (-1.35,0) -- (-1.35,2.05);
  \draw[orbA,line width=1.28pt] (-0.45,0.72) -- (-0.45,2.05);
  \draw[orbA,line width=1.28pt] (-0.9,2.4)
    .. controls (-1.14853,2.4) and (-1.35,2.2433) .. (-1.35,2.05);
  \draw[orbA,line width=1.28pt] (-0.9,2.4)
    .. controls (-0.65147,2.4) and (-0.45,2.2433) .. (-0.45,2.05);
  \draw[orbA,line width=1.28pt] (-0.9,2.4) -- (-0.9,2.68);
  \draw[orbA,line width=1.28pt] (1.35,0) -- (1.35,2.05);
  \draw[orbA,line width=1.28pt] (0.45,0.72) -- (0.45,2.05);
  \draw[orbA,line width=1.28pt] (0.9,2.4)
    .. controls (0.65147,2.4) and (0.45,2.2433) .. (0.45,2.05);
  \draw[orbA,line width=1.28pt] (0.9,2.4)
    .. controls (1.14853,2.4) and (1.35,2.2433) .. (1.35,2.05);
  \draw[orbA,line width=1.28pt] (0.9,2.4) -- (0.9,2.68);
  \node[circle,draw=orbInk,fill=white,line width=0.8pt,minimum size=5pt] at (0,0) {};
  \node[circle,draw=orbInk,fill=orbInk,line width=0.45pt,minimum size=4.5pt] at (0,0.38) {};
  \node[circle,draw=orbInk,fill=orbInk,line width=0.45pt,minimum size=4.5pt] at (-0.9,2.4) {};
  \node[circle,draw=orbInk,fill=orbInk,line width=0.45pt,minimum size=4.5pt] at (0.9,2.4) {};
  \node[font=\small] at (0.46,0) {$1_{\Cat{A}}$};
  \node[font=\small] at (-1.35,-0.25) {$y$};
  \node[font=\small] at (1.35,-0.25) {$z$};
}}

\newcommand{\orbLoopLeft}{\orbPicture{%
  \draw[orbA,line width=1.28pt] (-0.81,0) -- (-0.81,0.41);
  \draw[orbA,line width=1.28pt] (-0.81,0.41)
    .. controls (-1.01987,0.41) and (-1.19,0.56222) .. (-1.19,0.75);
  \draw[orbA,line width=1.28pt] (-0.81,0.41)
    .. controls (-0.60013,0.41) and (-0.43,0.56222) .. (-0.43,0.75);
  \draw[orbA,line width=1.28pt] (-1.19,0.75) -- (-1.19,0.93);
  \draw[orbA,line width=1.28pt] (-0.43,0.75) -- (-0.43,0.93);
  \draw[orbA,line width=1.28pt] (-0.81,1.27)
    .. controls (-1.01987,1.27) and (-1.19,1.11778) .. (-1.19,0.93);
  \draw[orbA,line width=1.28pt] (-0.81,1.27)
    .. controls (-0.60013,1.27) and (-0.43,1.11778) .. (-0.43,0.93);
  \draw[orbA,line width=1.28pt] (-0.81,1.27) -- (-0.81,1.53);
  \draw[orbA,line width=1.28pt] (0.81,0) -- (0.81,1.53);
  \draw[orbA,line width=1.28pt] (0,1.93)
    .. controls (-0.44735,1.93) and (-0.81,1.75091) .. (-0.81,1.53);
  \draw[orbA,line width=1.28pt] (0,1.93)
    .. controls (0.44735,1.93) and (0.81,1.75091) .. (0.81,1.53);
  \draw[orbA,line width=1.28pt] (0,1.93) -- (0,2.27);
  \node[circle,draw=orbInk,fill=orbInk,line width=0.45pt,minimum size=4.5pt] at (-0.81,0.41) {};
  \node[circle,draw=orbInk,fill=orbInk,line width=0.45pt,minimum size=4.5pt] at (-0.81,1.27) {};
  \node[circle,draw=orbInk,fill=orbInk,line width=0.45pt,minimum size=4.5pt] at (0,1.93) {};
  \node[font=\small] at (-0.81,-0.23) {$\mathcal A$};
  \node[font=\small] at (0.81,-0.23) {$\mathcal A$};
}}

\newcommand{\orbActLeft}{\orbPicture{%
  \draw[orbA,line width=1.28pt] (-0.81,0) -- (-0.81,0.41);
  \draw[orbA,line width=1.28pt] (-0.81,0.41)
    .. controls (-1.01987,0.41) and (-1.19,0.56222) .. (-1.19,0.75);
  \draw[orbA,line width=1.28pt] (-0.81,0.41)
    .. controls (-0.60013,0.41) and (-0.43,0.56222) .. (-0.43,0.75);
  \draw[orbA,line width=1.28pt] (0.81,0) -- (0.81,0.93);
  \draw[orbA,line width=1.28pt] (-0.43,0.75) -- (-0.43,0.93);
  \draw[orbA,line width=1.28pt] (0.19,1.27)
    .. controls (-0.15242,1.27) and (-0.43,1.11778) .. (-0.43,0.93);
  \draw[orbA,line width=1.28pt] (0.19,1.27)
    .. controls (0.53242,1.27) and (0.81,1.11778) .. (0.81,0.93);
  \draw[orbA,line width=1.28pt] (0.19,1.27) -- (0.19,1.53);
  \draw[orbA,line width=1.28pt] (-1.19,0.75) -- (-1.19,1.53);
  \draw[orbA,line width=1.28pt] (-0.5,1.93)
    .. controls (-0.88108,1.93) and (-1.19,1.75091) .. (-1.19,1.53);
  \draw[orbA,line width=1.28pt] (-0.5,1.93)
    .. controls (-0.11892,1.93) and (0.19,1.75091) .. (0.19,1.53);
  \draw[orbA,line width=1.28pt] (-0.5,1.93) -- (-0.5,2.27);
  \node[circle,draw=orbInk,fill=orbInk,line width=0.45pt,minimum size=4.5pt] at (-0.81,0.41) {};
  \node[circle,draw=orbInk,fill=orbInk,line width=0.45pt,minimum size=4.5pt] at (0.19,1.27) {};
  \node[circle,draw=orbInk,fill=orbInk,line width=0.45pt,minimum size=4.5pt] at (-0.5,1.93) {};
  \node[font=\small] at (-0.81,-0.23) {$\mathcal A$};
  \node[font=\small] at (0.81,-0.23) {$\mathcal A$};
}}

\newcommand{\orbLoopRight}{\orbPicture{%
  \draw[orbA,line width=1.28pt] (0.81,0) -- (0.81,0.41);
  \draw[orbA,line width=1.28pt] (0.81,0.41)
    .. controls (0.60013,0.41) and (0.43,0.56222) .. (0.43,0.75);
  \draw[orbA,line width=1.28pt] (0.81,0.41)
    .. controls (1.01987,0.41) and (1.19,0.56222) .. (1.19,0.75);
  \draw[orbA,line width=1.28pt] (1.19,0.75) -- (1.19,0.93);
  \draw[orbA,line width=1.28pt] (0.43,0.75) -- (0.43,0.93);
  \draw[orbA,line width=1.28pt] (0.81,1.27)
    .. controls (0.60013,1.27) and (0.43,1.11778) .. (0.43,0.93);
  \draw[orbA,line width=1.28pt] (0.81,1.27)
    .. controls (1.01987,1.27) and (1.19,1.11778) .. (1.19,0.93);
  \draw[orbA,line width=1.28pt] (0.81,1.27) -- (0.81,1.53);
  \draw[orbA,line width=1.28pt] (-0.81,0) -- (-0.81,1.53);
  \draw[orbA,line width=1.28pt] (0,1.93)
    .. controls (-0.44735,1.93) and (-0.81,1.75091) .. (-0.81,1.53);
  \draw[orbA,line width=1.28pt] (0,1.93)
    .. controls (0.44735,1.93) and (0.81,1.75091) .. (0.81,1.53);
  \draw[orbA,line width=1.28pt] (0,1.93) -- (0,2.27);
  \node[circle,draw=orbInk,fill=orbInk,line width=0.45pt,minimum size=4.5pt] at (0.81,0.41) {};
  \node[circle,draw=orbInk,fill=orbInk,line width=0.45pt,minimum size=4.5pt] at (0.81,1.27) {};
  \node[circle,draw=orbInk,fill=orbInk,line width=0.45pt,minimum size=4.5pt] at (0,1.93) {};
  \node[font=\small] at (-0.81,-0.23) {$\mathcal A$};
  \node[font=\small] at (0.81,-0.23) {$\mathcal A$};
}}

\newcommand{\orbActRight}{\orbPicture{%
  \draw[orbA,line width=1.28pt] (0.81,0) -- (0.81,0.41);
  \draw[orbA,line width=1.28pt] (0.81,0.41)
    .. controls (0.60013,0.41) and (0.43,0.56222) .. (0.43,0.75);
  \draw[orbA,line width=1.28pt] (0.81,0.41)
    .. controls (1.01987,0.41) and (1.19,0.56222) .. (1.19,0.75);
  \draw[orbA,line width=1.28pt] (-0.81,0) -- (-0.81,0.93);
  \draw[orbA,line width=1.28pt] (0.43,0.75) -- (0.43,0.93);
  \draw[orbA,line width=1.28pt] (-0.19,1.27)
    .. controls (-0.53242,1.27) and (-0.81,1.11778) .. (-0.81,0.93);
  \draw[orbA,line width=1.28pt] (-0.19,1.27)
    .. controls (0.15242,1.27) and (0.43,1.11778) .. (0.43,0.93);
  \draw[orbA,line width=1.28pt] (-0.19,1.27) -- (-0.19,1.53);
  \draw[orbA,line width=1.28pt] (1.19,0.75) -- (1.19,1.53);
  \draw[orbA,line width=1.28pt] (0.5,1.93)
    .. controls (0.11892,1.93) and (-0.19,1.75091) .. (-0.19,1.53);
  \draw[orbA,line width=1.28pt] (0.5,1.93)
    .. controls (0.88108,1.93) and (1.19,1.75091) .. (1.19,1.53);
  \draw[orbA,line width=1.28pt] (0.5,1.93) -- (0.5,2.27);
  \node[circle,draw=orbInk,fill=orbInk,line width=0.45pt,minimum size=4.5pt] at (0.81,0.41) {};
  \node[circle,draw=orbInk,fill=orbInk,line width=0.45pt,minimum size=4.5pt] at (-0.19,1.27) {};
  \node[circle,draw=orbInk,fill=orbInk,line width=0.45pt,minimum size=4.5pt] at (0.5,1.93) {};
  \node[font=\small] at (-0.81,-0.23) {$\mathcal A$};
  \node[font=\small] at (0.81,-0.23) {$\mathcal A$};
}}

\newcommand{\orbLoopMiddle}{\orbPicture{%
  \draw[orbA,line width=1.28pt] (-0.81,0) -- (-0.81,0.21);
  \draw[orbA,line width=1.28pt] (0.81,0) -- (0.81,0.21);
  \draw[orbA,line width=1.28pt] (0,0.61)
    .. controls (-0.44735,0.61) and (-0.81,0.43091) .. (-0.81,0.21);
  \draw[orbA,line width=1.28pt] (0,0.61)
    .. controls (0.44735,0.61) and (0.81,0.43091) .. (0.81,0.21);
  \draw[orbA,line width=1.28pt] (0,0.61) -- (0,0.93);
  \draw[orbA,line width=1.28pt] (0,0.93)
    .. controls (-0.22644,0.93) and (-0.41,1.08222) .. (-0.41,1.27);
  \draw[orbA,line width=1.28pt] (0,0.93)
    .. controls (0.22644,0.93) and (0.41,1.08222) .. (0.41,1.27);
  \draw[orbA,line width=1.28pt] (-0.41,1.27) -- (-0.41,1.56);
  \draw[orbA,line width=1.28pt] (0.41,1.27) -- (0.41,1.56);
  \draw[orbA,line width=1.28pt] (0,1.9)
    .. controls (-0.22644,1.9) and (-0.41,1.74778) .. (-0.41,1.56);
  \draw[orbA,line width=1.28pt] (0,1.9)
    .. controls (0.22644,1.9) and (0.41,1.74778) .. (0.41,1.56);
  \draw[orbA,line width=1.28pt] (0,1.9) -- (0,2.27);
  \node[circle,draw=orbInk,fill=orbInk,line width=0.45pt,minimum size=4.5pt] at (0,0.61) {};
  \node[circle,draw=orbInk,fill=orbInk,line width=0.45pt,minimum size=4.5pt] at (0,0.93) {};
  \node[circle,draw=orbInk,fill=orbInk,line width=0.45pt,minimum size=4.5pt] at (0,1.9) {};
  \node[font=\small] at (-0.81,-0.23) {$\mathcal A$};
  \node[font=\small] at (0.81,-0.23) {$\mathcal A$};
}}

\newcommand{\orbProduct}{\orbPicture{%
  \draw[orbA,line width=1.28pt] (-0.81,0) -- (-0.81,0.21);
  \draw[orbA,line width=1.28pt] (0.81,0) -- (0.81,0.21);
  \draw[orbA,line width=1.28pt] (0,0.61)
    .. controls (-0.44735,0.61) and (-0.81,0.43091) .. (-0.81,0.21);
  \draw[orbA,line width=1.28pt] (0,0.61)
    .. controls (0.44735,0.61) and (0.81,0.43091) .. (0.81,0.21);
  \draw[orbA,line width=1.28pt] (0,0.61) -- (0,0.98);
  \node[circle,draw=orbInk,fill=orbInk,line width=0.45pt,minimum size=4.5pt] at (0,0.61) {};
  \node[font=\small] at (-0.81,-0.23) {$\mathcal A$};
  \node[font=\small] at (0.81,-0.23) {$\mathcal A$};
}}

\tikzset{
  orb wire/.style={draw=orbOriginal,line width=1.18pt},
  orb box/.style={draw=orbInk,fill=white,line width=.62pt,
    minimum width=1.55cm,minimum height=.62cm,inner xsep=3pt,font=\small},
  orb label/.style={font=\small,text=orbOriginal},
  orb region/.style={draw=orbInk,densely dashed,line width=.49pt}
}
\newcommand{\orbPrimeDirection}[1]{%
  \ifnum#1=1\relax
    \def\orbCupLabel{\eta^{\aCat}\boxtimes\Id}%
    \def\orbCapLeft{\epsilon^{\aCat}\boxtimes\Id}%
    \def\orbCapRight{\Id\boxtimes\epsilon^{\aCat}}%
    \def\orbPhiPair{(\phi_l^{\aCat})^{-1}\circ\phi_r^{\aCat}}%
    \def\orbAssoc{a^{\aCat}}\def\orbOtherAssoc{(a^{\aCat})^{-1}}%
    \def\orbRhoLabel{\rho^{-1}\boxtimes\Id}%
    \tikzset{orb vertex/.style={circle,fill=orbInk,minimum size=5pt}}%
  \else
    \def\orbCupLabel{\tilde\epsilon^{\aCat}\boxtimes\Id}%
    \def\orbCapLeft{\tilde\eta^{\aCat}\boxtimes\Id}%
    \def\orbCapRight{\Id\boxtimes\tilde\eta^{\aCat}}%
    \def\orbPhiPair{(\phi_r^{\aCat})^{-1}\circ\phi_l^{\aCat}}%
    \def\orbAssoc{(a^{\aCat})^{-1}}\def\orbOtherAssoc{a^{\aCat}}%
    \def\orbRhoLabel{\rho\boxtimes\Id}%
    \tikzset{orb vertex/.style={rectangle,fill=orbInk,minimum size=5pt}}%
  \fi
}
\newcommand{\orbPrimeBoundary}[2]{%
  \node[orb label,text=orbGreen] at (0,-.31) {$J\boxtimes\Id$};
  \node[orb label] at (#1,-.31) {$\Id\boxtimes\tensorA$};
  \node[orb label] at (4,-.31) {$\tensorA$};
  \node[orb label,text=orbTranspose] at (#2,6.16) {$\Delta_{\aCat,\mathrm R}\boxtimes\Id$};
  \node[orb label] at (4,6.16) {$\tensorA$};
}
\newcommand{\orbPrimeBends}[5]{%
  \draw[orb wire] (.62,#1) -- (.62,{#2+.45})
    .. controls +(0,-.60) and +(0,-.60) .. (2.32,{#2+.45})
    -- (2.32,{#3-.45}) .. controls +(0,.60) and +(0,.60) .. (3.12,{#3-.45}) -- (3.12,#4);
  \node[orb vertex] at (1.47,#2) {};
  \node[orb vertex] at (2.72,#3) {};
  \node[font=\small] at (1.47,{#2-.37}) {$\orbCupLabel$};
  \node[font=\small] at (2.72,{#3+.37}) {$#5$};
}
\newcommand{\orbPrimeExchange}[2]{\orbPicture{%
  \orbPrimeDirection{#1}%
  \begin{scope}[yscale=1.065*#1]
    \orbPrimeBoundary{2.94}{.31}
    \draw[orb wire,orbGreen] (0,0) -- (0,1.77);
    \draw[orb wire,orbTranspose] (.31,1.77) -- (.31,5.85);
    \draw[orb wire] (3.12,0) -- (3.12,3.98) (4,0) -- (4,5.85);
    \ifnum#2=1\relax
      \orbPrimeBends{1.77}{.64}{5.08}{3.98}{\orbCapRight}
      \node[orb box] at (2.65,2.9) {$\orbPhiPair$};
      \node[orb box] at (3.56,3.98) {$\orbAssoc$};
    \else
      \orbPrimeBends{1.77}{.64}{5.08}{3.98}{\orbCapLeft}
      \node[orb box] at (3.56,3.98) {$\orbOtherAssoc$};
      \node[orb label,left=3pt] at (2.32,2.99) {$\Delta_{\aCat}\boxtimes\Id$};
    \fi
    \node[orb box] at (.31,1.77) {$\orbRhoLabel$};
    \draw[orb region] (.58,2.31) rectangle (4.44,5.74);
  \end{scope}
}}
\newcommand{\orbPrimeSlide}[1]{\orbPicture{%
  \orbPrimeDirection{#1}%
  \begin{scope}[yscale=1.065*#1]
    \orbPrimeBoundary{2.94}{.31}
    \draw[orb wire,orbGreen] (0,0) -- (0,5.03);
    \draw[orb wire,orbTranspose] (.31,5.03) -- (.31,5.85);
    \draw[orb wire] (3.12,0) -- (3.12,.82) (4,0) -- (4,5.85);
    \orbPrimeBends{5.03}{1.98}{3.87}{.82}{\orbCapLeft}
    \node[orb box] at (3.56,.82) {$\orbOtherAssoc$};
    \node[orb box] at (.31,5.03) {$\orbRhoLabel$};
    \node[orb label,left=3pt] at (2.32,2.93) {$\Delta_{\aCat}\boxtimes\Id$};
  \end{scope}
}}
\newcommand{\orbPrimeReduced}[1]{\orbPicture{%
  \orbPrimeDirection{#1}%
  \begin{scope}[yscale=1.065*#1,x=.79cm]
    \orbPrimeBoundary{2.13}{1}
    \draw[orb wire,orbGreen] (0,0) -- (0,4.28);
    \draw[orb wire,orbTranspose] (1,4.28) -- (1,5.85);
    \draw[orb wire] (2,0) -- (2,4.28) (4,0) -- (4,5.85);
    \node[orb box,minimum width=2.08cm] at (3,1.57) {$\orbOtherAssoc$};
    \node[orb box,minimum width=2.08cm] at (1,4.28) {$\orbRhoLabel$};
    \node[orb label,right=3pt] at (2,2.93) {$\tensorA\boxtimes\Id$};
  \end{scope}
}}
\newcommand{\orbPrimeCalculation}[1]{%
  \orbPrimeExchange{#1}{1}%
  \;\overset{\phi,\,a}{=}\;\orbPrimeExchange{#1}{2}%
  \;\overset{\text{nat.}}{=}\;\orbPrimeSlide{#1}%
  \;\overset{\text{tri.}}{=}\;\orbPrimeReduced{#1}%
}

\newcommand{\orbPrimeCancel}[2]{\orbPicture{%
  \begin{scope}[x=1.2cm]
    \ifnum#1=4\relax
      \foreach \y in {-.32,4.52}{
        \node[orb label,text=orbTranspose] at (.5,\y) {$\Delta_{\aCat,\mathrm R}\boxtimes\Id$};
        \node[orb label] at (2.06,\y) {$\tensorA$};
      }
      \draw[orb wire] (2,0) -- (2,4.2);
      \ifnum#2=0\relax
        \draw[orb wire,orbTranspose] (.5,0) -- (.5,4.2);
      \else
        \draw[orb wire,orbTranspose] (.5,0) -- (.5,.6) (.5,3.6) -- (.5,4.2);
        \draw[orb wire,orbGreen] (0,.6) -- (0,3.6);
        \draw[orb wire] (1,.6) -- (1,3.6);
        \node[orb box] at (.5,.6) {$\rho\boxtimes\Id$};
        \node[orb box] at (.5,3.6) {$\rho^{-1}\boxtimes\Id$};
        \ifnum#2=2\relax
          \node[orb box] at (1.5,1.6) {$a^{\aCat}$};
          \node[orb box] at (1.5,2.6) {$(a^{\aCat})^{-1}$};
        \fi
      \fi
    \else
      \foreach \y in {-.32,4.52}{
        \node[orb label,text=orbGreen] at (-.075,\y) {$J\boxtimes\Id$};
        \node[orb label] at (1.10,\y) {$\Id\boxtimes\tensorA$};
        \node[orb label] at (2.06,\y) {$\tensorA$};
      }
      \draw[orb wire] (2,0) -- (2,4.2);
      \ifnum#2=2\relax
        \draw[orb wire,orbGreen] (0,0) -- (0,1.6) (0,2.6) -- (0,4.2);
        \draw[orb wire] (1,0) -- (1,1.6) (1,2.6) -- (1,4.2);
        \draw[orb wire,orbTranspose] (.5,1.6) -- (.5,2.6);
        \node[orb box] at (.5,1.6) {$\rho^{-1}\boxtimes\Id$};
        \node[orb box] at (.5,2.6) {$\rho\boxtimes\Id$};
      \else
        \draw[orb wire,orbGreen] (0,0) -- (0,4.2);
        \draw[orb wire] (1,0) -- (1,4.2);
      \fi
      \ifnum#2>0\relax
        \node[orb box] at (1.5,.6) {$(a^{\aCat})^{-1}$};
        \node[orb box] at (1.5,3.6) {$a^{\aCat}$};
      \fi
    \fi
  \end{scope}
}}
\newcommand{\orbPrimeCancellation}[1]{%
  \orbPrimeCancel{#1}{2}\;=\;\orbPrimeCancel{#1}{1}\;=\;\orbPrimeCancel{#1}{0}%
}

\newcommand{\orbBFromSections}{\orbPicture{%
  \draw[orbTranspose,line width=1.18pt] (-0.32,0) -- (-0.32,1.69);
  \draw[orbTranspose,line width=1.18pt] (0.32,0) -- (0.32,0.88);
  \draw[orbGreen,line width=1.18pt] (1.5,0) -- (1.5,0.88);
  \draw[orbGreen,line width=1.18pt] (-1.5,1.69) -- (-1.5,2.57);
  \draw[orbOriginal,line width=1.18pt] (-0.32,1.69) -- (-0.32,2.57);
  \draw[orbOriginal,line width=1.18pt] (0.91,0.88) -- (0.91,2.57);
  \node[rectangle,draw=orbInk,fill=white,line width=0.62pt,minimum width=41pt,minimum height=16pt] at (0.91,0.88) {};
  \node[rectangle,draw=orbInk,fill=white,line width=0.62pt,minimum width=41pt,minimum height=16pt] at (-0.91,1.69) {};
  \node[font=\small] at (0.91,0.88) {$\xi$};
  \node[font=\small] at (-0.91,1.69) {$\bar{\alpha}'_{-,1_{\mathcal A}}$};
  \node[text=orbTranspose,font=\small] at (-0.53,-0.31) {$\Delta_{\mathcal{A},\mathrm R}$};
  \node[text=orbTranspose,font=\small] at (0.55,-0.31) {$\otimes_{\mathcal{A},\mathrm R}$};
  \node[text=orbGreen,font=\small] at (1.5,-0.31) {$J$};
  \node[text=orbGreen,font=\small] at (-1.5,2.845) {$J$};
  \node[text=orbOriginal,font=\small] at (-0.32,2.845) {$\otimes_{\mathcal{A}}$};
  \node[text=orbOriginal,font=\small] at (0.91,2.845) {$\Delta_{\mathcal{A}}$};
}}

\newcommand{\orbBFromMates}{\orbPicture{%
  \draw[orbTranspose,line width=1.18pt] (-0.32,0) -- (-0.32,1.69);
  \draw[orbTranspose,line width=1.18pt] (0.32,0) -- (0.32,0.88);
  \draw[orbGreen,line width=1.18pt] (1.5,0) -- (1.5,0.88);
  \draw[orbGreen,line width=1.18pt] (-1.5,1.69) -- (-1.5,2.57);
  \draw[orbOriginal,line width=1.18pt] (-0.32,1.69) -- (-0.32,2.57);
  \draw[orbOriginal,line width=1.18pt] (0.91,0.88) -- (0.91,2.57);
  \node[rectangle,draw=orbInk,fill=white,line width=0.62pt,minimum width=41pt,minimum height=16pt] at (0.91,0.88) {};
  \node[rectangle,draw=orbInk,fill=white,line width=0.62pt,minimum width=41pt,minimum height=16pt] at (-0.91,1.69) {};
  \node[font=\small] at (0.91,0.88) {$\xi$};
  \node[font=\small] at (-0.91,1.69) {$\rho$};
  \node[text=orbTranspose,font=\small] at (-0.53,-0.31) {$\Delta_{\mathcal{A},\mathrm R}$};
  \node[text=orbTranspose,font=\small] at (0.55,-0.31) {$\otimes_{\mathcal{A},\mathrm R}$};
  \node[text=orbGreen,font=\small] at (1.5,-0.31) {$J$};
  \node[text=orbGreen,font=\small] at (-1.5,2.845) {$J$};
  \node[text=orbOriginal,font=\small] at (-0.32,2.845) {$\otimes_{\mathcal{A}}$};
  \node[text=orbOriginal,font=\small] at (0.91,2.845) {$\Delta_{\mathcal{A}}$};
}}

\newcommand{\orbBubble}{\orbPicture{%
  \draw[orbOriginal,line width=1.14pt] (0,0.23)
    .. controls (-0.33689,0.23) and (-0.61,0.46729) .. (-0.61,0.76);
  \draw[orbOriginal,line width=1.14pt] (-0.61,0.76) -- (-0.61,1.46);
  \draw[orbOriginal,line width=1.14pt] (0,1.99)
    .. controls (-0.33689,1.99) and (-0.61,1.75271) .. (-0.61,1.46);
  \draw[orbOriginal,line width=1.14pt] (0,0.23)
    .. controls (0.33689,0.23) and (0.61,0.46729) .. (0.61,0.76);
  \draw[orbOriginal,line width=1.14pt] (0.61,0.76) -- (0.61,1.46);
  \draw[orbOriginal,line width=1.14pt] (0,1.99)
    .. controls (0.33689,1.99) and (0.61,1.75271) .. (0.61,1.46);
  \node[rectangle,draw=orbInk,fill=orbInk,line width=0.45pt,minimum size=5pt] at (0,0.23) {};
  \node[circle,draw=orbInk,fill=orbInk,line width=0.45pt,minimum size=4.5pt] at (0,1.99) {};
  \node[text=orbOriginal,font=\small] at (-1.07,1.11) {$\otimes_{\mathcal{A}}$};
  \node[text=orbOriginal,font=\small] at (1.07,1.11) {$\Delta_{\mathcal{A}}$};
  \node[font=\small] at (0,-0.16) {$\tilde{\eta}^{\mathcal{A}}$};
  \node[font=\small] at (0,2.35) {$\epsilon^{\mathcal{A}}$};
}}

\newcommand{\orbBubbleL}{\orbPicture{%
  \draw[orbTranspose,line width=1.14pt] (0,0.23)
    .. controls (-0.33689,0.23) and (-0.61,0.46729) .. (-0.61,0.76);
  \draw[orbTranspose,line width=1.14pt] (-0.61,0.76) -- (-0.61,1.46);
  \draw[orbTranspose,line width=1.14pt] (0,1.99)
    .. controls (-0.33689,1.99) and (-0.61,1.75271) .. (-0.61,1.46);
  \draw[orbTranspose,line width=1.14pt] (0,0.23)
    .. controls (0.33689,0.23) and (0.61,0.46729) .. (0.61,0.76);
  \draw[orbTranspose,line width=1.14pt] (0.61,0.76) -- (0.61,1.46);
  \draw[orbTranspose,line width=1.14pt] (0,1.99)
    .. controls (0.33689,1.99) and (0.61,1.75271) .. (0.61,1.46);
  \node[rectangle,draw=orbInk,fill=orbInk,line width=0.45pt,minimum size=5pt] at (0,0.23) {};
  \node[circle,draw=orbInk,fill=orbInk,line width=0.45pt,minimum size=4.5pt] at (0,1.99) {};
  \node[text=orbTranspose,font=\small] at (-1.18,1.11) {$\otimes_{\mathcal{A},\mathrm L}$};
  \node[text=orbTranspose,font=\small] at (1.18,1.11) {$\Delta_{\mathcal{A},\mathrm L}$};
  \node[font=\small] at (0,-0.16) {$\tilde{\eta}^{\mathcal{A}}_{\mathrm L}$};
  \node[font=\small] at (0,2.35) {$\epsilon^{\mathcal{A}}_{\mathrm L}$};
}}

\newcommand{\orbBubbleR}{\orbPicture{%
  \draw[orbTranspose,line width=1.14pt] (0,0.23)
    .. controls (-0.33689,0.23) and (-0.61,0.46729) .. (-0.61,0.76);
  \draw[orbTranspose,line width=1.14pt] (-0.61,0.76) -- (-0.61,1.46);
  \draw[orbTranspose,line width=1.14pt] (0,1.99)
    .. controls (-0.33689,1.99) and (-0.61,1.75271) .. (-0.61,1.46);
  \draw[orbTranspose,line width=1.14pt] (0,0.23)
    .. controls (0.33689,0.23) and (0.61,0.46729) .. (0.61,0.76);
  \draw[orbTranspose,line width=1.14pt] (0.61,0.76) -- (0.61,1.46);
  \draw[orbTranspose,line width=1.14pt] (0,1.99)
    .. controls (0.33689,1.99) and (0.61,1.75271) .. (0.61,1.46);
  \node[rectangle,draw=orbInk,fill=orbInk,line width=0.45pt,minimum size=5pt] at (0,0.23) {};
  \node[circle,draw=orbInk,fill=orbInk,line width=0.45pt,minimum size=4.5pt] at (0,1.99) {};
  \node[text=orbTranspose,font=\small] at (-1.18,1.11) {$\otimes_{\mathcal{A},\mathrm R}$};
  \node[text=orbTranspose,font=\small] at (1.18,1.11) {$\Delta_{\mathcal{A},\mathrm R}$};
  \node[font=\small] at (0,-0.16) {$\tilde{\eta}^{\mathcal{A}}_{\mathrm R}$};
  \node[font=\small] at (0,2.35) {$\epsilon^{\mathcal{A}}_{\mathrm R}$};
}}

\newcommand{\orbProofPanels}{}%
\definecolor{orbCorrection}{HTML}{AA3728}
\tikzset{orb return/.style={postaction={decorate},
    decoration={markings,mark=at position .5 with {\arrow{>}}}}}
\newcommand{\orbProofSlice}[1]{%
  \begingroup\let\small\large\let\footnotesize\normalsize
    \scalebox{.52}{$#1$}%
  \endgroup}
\newcommand{\orbTimeDiagram}[1]{%
  \begin{tikzpicture}[
      text=orbInk,inner sep=0pt,outer sep=0pt,
      path arrow/.style={-{Latex[length=1.64mm,width=1.20mm]},line width=.53pt},
      expansion/.style={path arrow,draw=orbOriginal,text=orbOriginal},
      comparison/.style={path arrow,draw=orbCorrection,text=orbCorrection},
      lab/.style={midway,above=3pt},clause/.style={midway,fill=white,inner sep=2pt}]
    \foreach \i/\num in {1/One,2/Two,3/Three,4/Four,5/Five,6/Six}{
      \pgfmathsetmacro{\orbX}{2.84*(2.5+#1*(\i-3.5))}
      \node (T\i) at (\orbX,0) {\orbProofSlice{\csname orbSlice\num\endcsname}};
      \node at (\orbX,1.48) {$S_{\i}$};
      \node (B\i) at (\orbX,-3.48) {\orbProofSlice{\csname orbExpanded\num\endcsname}};
    }
    \ifnum#1=1\relax
      \node at (-.75,1.48) {$\alpha'\colon$};
      \def\orbArrows{1/2/\tilde{\eta}^{\aCat},2/3/u_{\mathrm R},3/4/\zeta_{\mathrm L}}
      \def\orbBlue{J\cdot\eta^{\aCat}_{\mathrm R}}
      \def\orbRed{\xi\cdot\Delta_{\aCat,\mathrm R}}
      \tikzset{orb side/.style={left=3pt},orb subpath/.style={}}
      \draw[path arrow] (9.62,0) -- node[lab] {$\scriptstyle a^{\aCat}$} (10.26,0);
      \draw[path arrow] (12.31,0) -- node[lab] {$\scriptstyle\epsilon^{\aCat}$} (13.25,0);
      \draw[comparison] (9.59,-3.48) -- node[lab] {$\scriptstyle\phi_l^{\aCat}$} (10.30,-3.48);
      \draw[comparison] (12.43,-3.48) -- node[lab] {$\scriptstyle\phi_r^{\aCat}$} (13.17,-3.48);
      \draw[comparison,rounded corners=3pt] (14.2,-2.24) -- (14.2,-1.74) --
          node[lab] {$\scriptstyle(\phi_l^{\aCat})^{-1}$} (9.02,-1.74) -- (9.02,-1.24);
    \else
      \node at (-.75,1.48) {$\bar\alpha'\colon$};
      \def\orbArrows{4/3/\zeta_{\mathrm L}^{-1},3/2/\widetilde c_{\mathrm R},2/1/\epsilon^{\aCat}}
      \def\orbBlue{J\cdot\tilde\epsilon^{\aCat}_{\mathrm R}}
      \def\orbRed{\xi^{-1}\cdot\Delta_{\aCat,\mathrm R}}
      \tikzset{orb side/.style={right=3pt},orb subpath/.style={{Latex[length=1.64mm,width=1.20mm]}-}}
      \draw[path arrow] (.96,0) -- node[lab] {$\scriptstyle\tilde\eta^{\aCat}$} (1.86,0);
      \draw[path arrow] (3.91,0) -- node[lab] {$\scriptstyle(a^{\aCat})^{-1}$} (4.60,0);
      \draw[comparison,rounded corners=3pt] (5.18,-1.24) -- (5.18,-1.74) --
          node[lab] {$\scriptstyle\phi_l^{\aCat}$} (0,-1.74) -- (0,-2.24);
      \draw[comparison] (1.02,-3.48) -- node[lab] {$\scriptstyle(\phi_r^{\aCat})^{-1}$} (1.78,-3.48);
      \draw[comparison] (3.92,-3.48) -- node[lab] {$\scriptstyle(\phi_l^{\aCat})^{-1}$} (4.62,-3.48);
    \fi
    \foreach \row in {T,B}{
      \foreach \u/\v/\morphism in \orbArrows{
        \draw[path arrow] ($(\row\u.center)+(1.04,0)$) --
            node[lab] {$\scriptstyle\morphism$} ($(\row\v.center)+(-1.04,0)$);
      }
    }
    \foreach \i in {1,2,3,4}{
      \draw[expansion] ($(T\i.center)+(0,-1.24)$) --
          node[midway,orb side] {$\scriptstyle(\phi_r^{\aCat})^{-1}$}
          ($(B\i.center)+(0,1.24)$);
    }
    \draw[expansion,orb subpath,rounded corners=3pt] ($(B1.center)+(0,-1.25)$) -- ++(0,-.45) --
        node[clause] {\small$(\orbBlue)\boxtimes\Id$}
        ($(B3.center)+({-.18*#1},-1.70)$) -- ++(0,.45);
    \draw[comparison,orb subpath,rounded corners=3pt] ($(B3.center)+({.18*#1},-1.25)$) -- ++(0,-.45) --
        node[clause] {\small$(\orbRed)\boxtimes\Id$}
        ($(B5.center)+(0,-1.70)$) -- ++(0,.45);
  \end{tikzpicture}%
}
\newcommand{\orbReduction}[4]{%
  \scalebox{.79}{$#1
    \quad\overset{\eqref{eq:orbifold-transposed-pair}}{=}\quad #2
    \quad\overset{\eqref{def:isom-b}}{=}\quad #3
    \qquad=\qquad #4$}}

    By definition, $\bar{\alpha}''=\phi_l^{\Cat{A}}$ is the mate of $a^{\Cat{A}}$
    under $\otimes_{\Cat{A}}\dashv\Delta_{\Cat{A}}$.
    Left $\Cat{A}$-linearity of $\tilde{\eta}^{\Cat{A}}$
    (Lemma~\ref{lem:biadj-multifus}) gives the commutative square
    \[
        \begin{array}{@{}c@{\;}c@{\;}c@{}}
            \orbActRight & \xLeftarrow{\;\textstyle (a^{\Cat{A}})^{-1}\;} & \orbLoopRight\\
            \noalign{\vskip .45em}
            \mathllap{\scriptstyle(\phi_l^{\Cat{A}})^{-1}\,}\Big\Uparrow &&
            \Big\Uparrow\mathrlap{\,\scriptstyle\Id\boxtimes\tilde\eta^{\Cat{A}}}\\
            \noalign{\vskip .45em}
            \orbLoopMiddle & \xLeftarrow{\;\textstyle\tilde\eta^{\Cat{A}}\;} & \orbProduct
        \end{array}
    \]
    Under $\Delta_{\Cat{A}}\dashv\otimes_{\Cat{A}}$, the path through the upper right corner
    transposes to $\alpha''$ by definition, and the path through the lower left corner
    to $(\phi_l^{\Cat{A}})^{-1}$ by the triangle identity.
    Thus $\alpha''=(\bar{\alpha}'')^{-1}$, proving (O6) and (O7).
    \end{samepage}
\end{proof}

\begin{myremark}[label=rem:special]{}
    When $\Cat{A}$ is multifusion, after the proper rescaling in the proof of Proposition~\ref{prop:orbifold}, the equation 
    \begin{align}
        \mathfig[scale=.87]{./tikz/3d/out/orbifold-O8-1.pdf}
        = \mathfig[scale=.87]{./tikz/3d/out/orbifold-O8-id.pdf}
    \end{align}
    holds by Corollary~\ref{col:LW-cond-multifus}.
    In this sence, the orbifold axiom (O8) overlaps with the definition of unital 2-condensation monad $\Cat{A}$.
\end{myremark}

For (O4) and (O5) we need a single comparison that identifies both adjunctions of the right transpose with the original adjunctions.
We first recall how the traces determine the reverse adjunction~\cite[Proposition~5.6 and Lemma~5.7]{CarquevilleMuller2025orbifold}.
Transposing the Hom isomorphism of an adjunction under the nondegenerate cyclic trace pairings gives its \emph{trace reverse}.
For $\otimes_{\Cat{A}}\dashv\Delta_{\Cat{A}}$, the counit of the trace reverse
$\Delta_{\Cat{A}}\dashv\otimes_{\Cat{A}}$ is characterized by the following identity
for every $h \in \Hom{\Cat{E}}\bigl(Y,\, \Delta_{\Cat{A}}\bigl(\otimes_{\Cat{A}}(Y)\bigr)\bigr)$;
\begin{align}\label{eq:orbifold-trace-reverse}
    \Theta^{\Cat{E}}_Y\bigl((\tilde{\epsilon}^{\Cat{A}})_Y\circ h\bigr)
    =\Theta^{\Cat{A}}_{\otimes_{\Cat{A}}(Y)}
      \bigl(\epsilon^{\Cat{A}}_{\otimes_{\Cat{A}}(Y)}\circ\otimes_{\Cat{A}}(h)\bigr).
\end{align}
Transposing twice recovers the original adjunction.
Since transposition reverses the order of composition of the Hom isomorphisms,
the trace reverse of a composite is the composite of the trace reverses in the opposite order.
The product trace gives the same rule after tensoring with an identity functor.
In particular, transporting an adjunction along trace-preserving equivalences transports its reverse as well, by cyclicity and nondegeneracy in \eqref{eq:orbifold-trace-reverse}.

\begin{mylem}[label=lem:orbifold-comparison]{Comparison of the original and transposed ambidextrous adjunctions}
    Let $\Cat{A}$ be a spherical multifusion category.
    In Lemma~\ref{lem:biadj-multifus} use the scalar spherical trace $\Theta^{\Cat{A}}=\omega\circ\operatorname{Tr}$,
    where $\omega$ sums the coefficients of the simple unit summands, and the product trace on $\Cat{E}\coloneqq \Cat{A}\boxtimes\revMon{\Cat{A}}$.
    Set
    \[
        D\coloneqq \Delta_{\Cat{A},\mathrm L}(\mhyphen,1_{\Cat{A}})\colon\Cat{A}^{\#}\lto\Cat{A},
        \qquad J\coloneqq \Id_{\Cat{A}}\boxtimes D.
    \]
    \begin{enumerate}
        \item $D$ is an equivalence and the cusp $\zeta_{\mathrm L}$ induces a natural isomorphism
        \footnote{This statement holds for $\Cat{A}$ multifusion, and is independent of the choice of $\Theta^{\Cat{A}}$.}
        \[
            \xi\colon J\odot\otimes_{\Cat{A},\mathrm R}\xRightarrow{\sim}\Delta_{\Cat{A}}.
        \]
        \item Equip $\Cat{A}^{\#}$ with the trace $D^*\Theta^{\Cat{A}}$ and use product traces for $\Cat{A} \boxtimes \Cat{A}^{\#}$ and $\Cat{A}^{\boxtimes 2}$.
        Then $J\colon\Cat{A}\boxtimes\Cat{A}^{\#}\xrightarrow{\sim}\Cat{A}^{\boxtimes 2}$
        is a pivotal equivalence.
        \item The adjunction $\Delta_{\Cat{A}} \dashv \otimes_{\Cat{A}}$ is the trace reverse of $\otimes_{\Cat{A}} \dashv \Delta_{\Cat{A}}$.
        \item One can choose the adjunctions in Lemma~\ref{lem:evcoev-ambidextrous}
        so that the following composite is invertible.%
        \footnote{In (4), we omit $\odot$ for horizontal composition and use $\cdot$ for whiskering.}
        \begin{align}
            \rho
            \colon &\Delta_{\Cat{A},\mathrm R}
            \xRightarrow{\tilde{\eta}^{\Cat{A}} \cdot \Delta_{\Cat{A},\mathrm R}}
            \otimes_{\Cat{A}}\Delta_{\Cat{A}}\Delta_{\Cat{A},\mathrm R}
            \\
            &\xRightarrow{\otimes_{\Cat{A}} \cdot \xi^{-1} \cdot \Delta_{\Cat{A},\mathrm R}}
            \otimes_{\Cat{A}} J \otimes_{\Cat{A},\mathrm R} \Delta_{\Cat{A},\mathrm R}
            \\
            &\xRightarrow{(\otimes_{\Cat{A}}J) \cdot \tilde{\epsilon}^{\Cat{A}}_{\mathrm{R}}}
            \otimes_{\Cat{A}}J
        \end{align}
        Its inverse is the left mate of $\xi$ with $J$ held fixed.
        Together, $\xi$ and $\rho$ identify both adjunctions along $J$.
        Explicitly, the comparison natural isomorphism
        \begin{align}
            \label{def:isom-b}
            b\coloneqq (\Delta_{\Cat{A}} \cdot \rho)\circ (\xi \cdot \Delta_{\Cat{A},\mathrm R})
            \colon J \otimes_{\Cat{A},\mathrm R} \Delta_{\Cat{A},\mathrm R}
            \xRightarrow{\sim}
            \Delta_{\Cat{A}} \otimes_{\Cat{A}} J
        \end{align}
        satisfies
        \begin{align}\label{eq:orbifold-transposed-pair}
            b \circ (J \cdot \eta^{\Cat{A}}_{\mathrm R}) =\eta^{\Cat{A}} \cdot J,
            \qquad
            J \cdot \tilde{\epsilon}^{\Cat{A}}_{\mathrm R}= (\tilde{\epsilon}^{\Cat{A}} \cdot J)\circ b.
        \end{align}
    \end{enumerate}
\end{mylem}

\begin{proof}[Proof.]
\definecolor{orbA}{HTML}{0084FF}
\definecolor{orbPurple}{HTML}{8D50B1}
\definecolor{orbInk}{HTML}{101214}
\definecolor{orbOriginal}{HTML}{125F9A}
\definecolor{orbTranspose}{HTML}{733494}
\definecolor{orbGreen}{HTML}{0D7165}
\definecolor{orbRight}{HTML}{AE5016}
\newcommand{\orbPicture}[1]{%
  \mathord{\vcenter{\hbox{%
    \begin{tikzpicture}[line cap=round,line join=round,inner sep=0pt,text=orbInk,
        orb return/.style={postaction={decorate},decoration={markings,mark=at position .5 with {\arrow{>}}}}]
      #1%
    \end{tikzpicture}%
  }}}%
}

\newcommand{\orbSnakeRight}{\orbPicture{%
  \draw[orbA,line width=1.28pt] (-0.49,0.06) -- (-0.49,0.56);
  \draw[orbA,line width=1.28pt] (-0.49,0.56)
    .. controls (-0.76062,0.56) and (-0.98,0.73461) .. (-0.98,0.95);
  \draw[orbA,line width=1.28pt] (-0.49,0.56)
    .. controls (-0.21938,0.56) and (0,0.73461) .. (0,0.95);
  \draw[orbA,line width=1.28pt] (-0.98,0.95) -- (-0.98,2.55);
  \draw[orbA,line width=1.28pt] (0,0.95) -- (0,1.61);
  \draw[orbA,line width=1.28pt] (0.98,0) -- (0.98,1.61);
  \draw[orbA,line width=1.28pt] (0.49,2)
    .. controls (0.21938,2) and (0,1.82539) .. (0,1.61);
  \draw[orbA,line width=1.28pt] (0.49,2)
    .. controls (0.76062,2) and (0.98,1.82539) .. (0.98,1.61);
  \draw[orbA,line width=1.28pt] (0.49,2) -- (0.49,2.5);
  \node[circle,draw=orbInk,fill=white,line width=0.8pt,minimum size=5pt] at (-0.49,0.06) {};
  \node[circle,draw=orbInk,fill=orbInk,line width=0.45pt,minimum size=4.5pt] at (-0.49,0.56) {};
  \node[circle,draw=orbInk,fill=orbInk,line width=0.45pt,minimum size=4.5pt] at (0.49,2) {};
  \node[circle,draw=orbInk,fill=white,line width=0.8pt,minimum size=5pt] at (0.49,2.5) {};
  \draw[orbInk,line width=0.56pt,dashed] (-1.18,0.32) -- (-1.18,2.22) -- (1.18,2.22) -- (1.18,0.32) -- (-1.18,0.32);
  \node[font=\small] at (-0.03,0.06) {$1_{\Cat{A}}$};
  \node[font=\small] at (-0.05,2.5) {$\Right{1_{\Cat{A}}}$};
}}

\newcommand{\orbSnakeRightProduct}{\orbPicture{%
  \draw[orbA,line width=1.28pt] (-0.49,0.46) -- (-0.49,0.68);
  \draw[orbA,line width=1.28pt] (0.49,0) -- (0.49,0.68);
  \draw[orbA,line width=1.28pt] (0,1.04)
    .. controls (-0.27062,1.04) and (-0.49,0.87882) .. (-0.49,0.68);
  \draw[orbA,line width=1.28pt] (0,1.04)
    .. controls (0.27062,1.04) and (0.49,0.87882) .. (0.49,0.68);
  \draw[orbA,line width=1.28pt] (0,1.04) -- (0,1.56);
  \draw[orbA,line width=1.28pt] (0,1.56)
    .. controls (-0.27062,1.56) and (-0.49,1.73461) .. (-0.49,1.95);
  \draw[orbA,line width=1.28pt] (0,1.56)
    .. controls (0.27062,1.56) and (0.49,1.73461) .. (0.49,1.95);
  \draw[orbA,line width=1.28pt] (-0.49,1.95) -- (-0.49,2.55);
  \draw[orbA,line width=1.28pt] (0.49,1.95) -- (0.49,2.5);
  \node[circle,draw=orbInk,fill=white,line width=0.8pt,minimum size=5pt] at (-0.49,0.46) {};
  \node[circle,draw=orbInk,fill=orbInk,line width=0.45pt,minimum size=4.5pt] at (0,1.04) {};
  \node[circle,draw=orbInk,fill=orbInk,line width=0.45pt,minimum size=4.5pt] at (0,1.56) {};
  \node[circle,draw=orbInk,fill=white,line width=0.8pt,minimum size=5pt] at (0.49,2.5) {};
  \draw[orbInk,line width=0.56pt,dashed] (-1.37,0.16) -- (-1.37,1.3) -- (0.74,1.3) -- (0.74,0.16) -- (-1.37,0.16);
  \node[font=\small] at (-0.95,0.46) {$1_{\Cat{A}}$};
  \node[font=\small] at (1.03,2.5) {$\Right{1_{\Cat{A}}}$};
}}

\newcommand{\orbSnakeRightUnit}{\orbPicture{%
  \draw[orbA,line width=1.28pt] (0,0) -- (0,0.93);
  \draw[orbA,line width=1.28pt] (0,0.93)
    .. controls (-0.27062,0.93) and (-0.49,1.11804) .. (-0.49,1.35);
  \draw[orbA,line width=1.28pt] (0,0.93)
    .. controls (0.27062,0.93) and (0.49,1.11804) .. (0.49,1.35);
  \draw[orbA,line width=1.28pt] (-0.49,1.35) -- (-0.49,2.55);
  \draw[orbA,line width=1.28pt] (0.49,1.35) -- (0.49,2.5);
  \node[circle,draw=orbInk,fill=orbInk,line width=0.45pt,minimum size=4.5pt] at (0,0.93) {};
  \node[circle,draw=orbInk,fill=white,line width=0.8pt,minimum size=5pt] at (0.49,2.5) {};
  \node[font=\small] at (1.03,2.5) {$\Right{1_{\Cat{A}}}$};
}}

\newcommand{\orbSnakeLeft}{\orbPicture{%
  \draw[orbA,line width=1.28pt] (0.49,0.06) -- (0.49,0.56);
  \draw[orbA,line width=1.28pt] (0.49,0.56)
    .. controls (0.21938,0.56) and (0,0.73461) .. (0,0.95);
  \draw[orbA,line width=1.28pt] (0.49,0.56)
    .. controls (0.76062,0.56) and (0.98,0.73461) .. (0.98,0.95);
  \draw[orbA,line width=1.28pt] (0.98,0.95) -- (0.98,2.55);
  \draw[orbA,line width=1.28pt] (0,0.95) -- (0,1.61);
  \draw[orbA,line width=1.28pt] (-0.98,0) -- (-0.98,1.61);
  \draw[orbA,line width=1.28pt] (-0.49,2)
    .. controls (-0.76062,2) and (-0.98,1.82539) .. (-0.98,1.61);
  \draw[orbA,line width=1.28pt] (-0.49,2)
    .. controls (-0.21938,2) and (0,1.82539) .. (0,1.61);
  \draw[orbA,line width=1.28pt] (-0.49,2) -- (-0.49,2.5);
  \node[circle,draw=orbInk,fill=white,line width=0.8pt,minimum size=5pt] at (0.49,0.06) {};
  \node[circle,draw=orbInk,fill=orbInk,line width=0.45pt,minimum size=4.5pt] at (0.49,0.56) {};
  \node[circle,draw=orbInk,fill=orbInk,line width=0.45pt,minimum size=4.5pt] at (-0.49,2) {};
  \node[circle,draw=orbInk,fill=white,line width=0.8pt,minimum size=5pt] at (-0.49,2.5) {};
  \draw[orbInk,line width=0.56pt,dashed] (-1.18,0.32) -- (-1.18,2.22) -- (1.18,2.22) -- (1.18,0.32) -- (-1.18,0.32);
  \node[font=\small] at (0.03,0.06) {$1_{\Cat{A}}$};
  \node[font=\small] at (0.05,2.5) {$\Right{1_{\Cat{A}}}$};
}}

\newcommand{\orbSnakeLeftProduct}{\orbPicture{%
  \draw[orbA,line width=1.28pt] (0.49,0.46) -- (0.49,0.68);
  \draw[orbA,line width=1.28pt] (-0.49,0) -- (-0.49,0.68);
  \draw[orbA,line width=1.28pt] (0,1.04)
    .. controls (-0.27062,1.04) and (-0.49,0.87882) .. (-0.49,0.68);
  \draw[orbA,line width=1.28pt] (0,1.04)
    .. controls (0.27062,1.04) and (0.49,0.87882) .. (0.49,0.68);
  \draw[orbA,line width=1.28pt] (0,1.04) -- (0,1.56);
  \draw[orbA,line width=1.28pt] (0,1.56)
    .. controls (-0.27062,1.56) and (-0.49,1.73461) .. (-0.49,1.95);
  \draw[orbA,line width=1.28pt] (0,1.56)
    .. controls (0.27062,1.56) and (0.49,1.73461) .. (0.49,1.95);
  \draw[orbA,line width=1.28pt] (0.49,1.95) -- (0.49,2.55);
  \draw[orbA,line width=1.28pt] (-0.49,1.95) -- (-0.49,2.5);
  \node[circle,draw=orbInk,fill=white,line width=0.8pt,minimum size=5pt] at (0.49,0.46) {};
  \node[circle,draw=orbInk,fill=orbInk,line width=0.45pt,minimum size=4.5pt] at (0,1.04) {};
  \node[circle,draw=orbInk,fill=orbInk,line width=0.45pt,minimum size=4.5pt] at (0,1.56) {};
  \node[circle,draw=orbInk,fill=white,line width=0.8pt,minimum size=5pt] at (-0.49,2.5) {};
  \draw[orbInk,line width=0.56pt,dashed] (-0.74,0.16) -- (-0.74,1.3) -- (1.37,1.3) -- (1.37,0.16) -- (-0.74,0.16);
  \node[font=\small] at (0.95,0.46) {$1_{\Cat{A}}$};
  \node[font=\small] at (-1.03,2.5) {$\Right{1_{\Cat{A}}}$};
}}

\newcommand{\orbSnakeLeftUnit}{\orbPicture{%
  \draw[orbA,line width=1.28pt] (0,0) -- (0,0.93);
  \draw[orbA,line width=1.28pt] (0,0.93)
    .. controls (-0.27062,0.93) and (-0.49,1.11804) .. (-0.49,1.35);
  \draw[orbA,line width=1.28pt] (0,0.93)
    .. controls (0.27062,0.93) and (0.49,1.11804) .. (0.49,1.35);
  \draw[orbA,line width=1.28pt] (0.49,1.35) -- (0.49,2.55);
  \draw[orbA,line width=1.28pt] (-0.49,1.35) -- (-0.49,2.5);
  \node[circle,draw=orbInk,fill=orbInk,line width=0.45pt,minimum size=4.5pt] at (0,0.93) {};
  \node[circle,draw=orbInk,fill=white,line width=0.8pt,minimum size=5pt] at (-0.49,2.5) {};
  \node[font=\small] at (-1.03,2.5) {$\Right{1_{\Cat{A}}}$};
}}

\newcommand{\orbIdentity}{\orbPicture{%
  \draw[orbA,line width=1.28pt] (0,0) -- (0,2.55);
}}

\newcommand{\orbDual}{\orbPicture{%
  \draw[orbA,line width=1.28pt] (0.5,0.02) -- (0.5,0.48);
  \draw[orbA,line width=1.28pt] (0.5,0.48)
    .. controls (0.22386,0.48) and (0,0.67252) .. (0,0.91);
  \draw[orbA,line width=1.28pt] (0.5,0.48)
    .. controls (0.77614,0.48) and (1,0.67252) .. (1,0.91);
  \draw[orbA,line width=1.28pt] (1,0.91) -- (1,2.55);
  \draw[orbA,line width=1.28pt] (0,0.91) -- (0,1.52);
  \draw[orbPurple,line width=1.28pt] (-1.3,0) -- (-1.3,1.52);
  \draw[orbPurple,line width=1.28pt] (-0.65,2.12)
    .. controls (-1.00899,2.12) and (-1.3,1.85137) .. (-1.3,1.52);
  \draw[orbA,line width=1.28pt] (-0.65,2.12)
    .. controls (-0.29101,2.12) and (0,1.85137) .. (0,1.52);
  \node[circle,draw=orbInk,fill=white,line width=0.8pt,minimum size=5pt] at (0.5,0.02) {};
  \node[circle,draw=orbInk,fill=orbInk,line width=0.45pt,minimum size=4.5pt] at (0.5,0.48) {};
  \node[font=\small] at (0.96,0.02) {$1_{\Cat{A}}$};
  \node[font=\footnotesize] at (-0.65,1.51) {$\mathrm{ev}^{\mathrm L}$};
  \node[font=\small] at (-1.3,-0.28) {$\mathcal{A}^{\#}$};
  \node[font=\small] at (1,2.83) {$\mathcal{A}$};
}}

\newcommand{\orbDualInverse}{\orbPicture{%
  \draw[orbA,line width=1.28pt] (-0.5,2.53) -- (-0.5,2.07);
  \draw[orbA,line width=1.28pt] (-0.5,2.07)
    .. controls (-0.77614,2.07) and (-1,1.87748) .. (-1,1.64);
  \draw[orbA,line width=1.28pt] (-0.5,2.07)
    .. controls (-0.22386,2.07) and (0,1.87748) .. (0,1.64);
  \draw[orbA,line width=1.28pt] (-1,1.64) -- (-1,0);
  \draw[orbA,line width=1.28pt] (0,1.64) -- (0,1.03);
  \draw[orbPurple,line width=1.28pt] (1.3,2.55) -- (1.3,1.03);
  \draw[orbPurple,line width=1.28pt] (0.65,0.43)
    .. controls (1.00899,0.43) and (1.3,0.69863) .. (1.3,1.03);
  \draw[orbA,line width=1.28pt] (0.65,0.43)
    .. controls (0.29101,0.43) and (0,0.69863) .. (0,1.03);
  \node[circle,draw=orbInk,fill=white,line width=0.8pt,minimum size=5pt] at (-0.5,2.53) {};
  \node[circle,draw=orbInk,fill=orbInk,line width=0.45pt,minimum size=4.5pt] at (-0.5,2.07) {};
  \node[font=\small] at (-1.04,2.53) {$\Right{1_{\Cat{A}}}$};
  \node[font=\footnotesize] at (0.65,1.04) {$\mathrm{coev}^{\mathrm L}$};
  \node[font=\small] at (1.3,2.83) {$\mathcal{A}^{\#}$};
  \node[font=\small] at (-1,-0.28) {$\mathcal{A}$};
}}

\newcommand{\orbXiSource}{\orbPicture{%
  \draw[orbA,line width=1.28pt] (-1.2322,0) -- (-1.2322,0.3139)
    .. controls (-1.2322,0.73319) and (-1.04454,1.0731) .. (-0.81305,1.0731);
  \draw[orbA,line width=1.28pt] (0.83325,1.11325) -- (0.83325,1.6936);
  \draw[orbA,line width=1.28pt] (-0.81305,1.0731) -- (-0.81305,2.64625);
  \draw[orbA,line width=1.28pt] (0.83325,1.6936)
    .. controls (1.05358,1.6936) and (1.2322,1.99755) .. (1.2322,2.3725) -- (1.2322,2.64625);
  \draw[orbA,line width=1.28pt] (0.83325,1.6936)
    .. controls (0.61575,1.6936) and (0.6821,2.2192) .. (0.4646,2.2192);
  \draw[orbPurple,line width=1.28pt] (-0.4141,0.47815)
    .. controls (0.06919,0.47815) and (-0.01869,2.2192) .. (0.4646,2.2192);
  \draw[orbA,line width=1.28pt] (-0.4141,0.47815)
    .. controls (-0.64948,0.47815) and (-0.57767,1.0731) .. (-0.81305,1.0731);
  \node[circle,draw=orbInk,fill=white,line width=0.8pt,minimum size=5pt] at (0.83325,1.11325) {};
  \node[circle,draw=orbInk,fill=orbInk,line width=0.45pt,minimum size=4.5pt] at (-0.81305,1.0731) {};
  \node[circle,draw=orbInk,fill=orbInk,line width=0.45pt,minimum size=4.5pt] at (0.83325,1.6936) {};
  \draw[orbInk,line width=0.56pt,dashed] (-0.63882,0.1752) -- (-0.63882,2.5258) -- (0.67417,2.5258) -- (0.67417,0.1752) -- (-0.63882,0.1752);
  \node[font=\small] at (1.25525,1.11325) {$1_{\Cat{A}}$};
  \node[font=\footnotesize] at (-0.19,2.0805) {$\mathrm{ev}^{\mathrm L}$};
  \node[font=\footnotesize] at (0.201,0.50005) {$\mathrm{coev}^{\mathrm L}$};
}}

\newcommand{\orbXiCusp}{\orbPicture{%
  \draw[orbA,line width=1.28pt] (-1.2322,0) -- (-1.2322,1.09135)
    .. controls (-1.2322,1.51064) and (-1.04454,1.85055) .. (-0.81305,1.85055);
  \draw[orbA,line width=1.28pt] (0.83325,0.3358) -- (0.83325,0.8906);
  \draw[orbA,line width=1.28pt] (-0.81305,1.85055) -- (-0.81305,2.64625);
  \draw[orbA,line width=1.28pt] (0.83325,0.8906)
    .. controls (1.05358,0.8906) and (1.2322,1.19455) .. (1.2322,1.5695) -- (1.2322,2.64625);
  \draw[orbA,line width=1.28pt] (0.83325,0.8906)
    .. controls (0.33113,0.8906) and (0.17061,1.13059) .. (0.0101,1.37057);
  \draw[orbA,line width=1.28pt] (0.0101,1.37057)
    .. controls (-0.15041,1.61056) and (-0.31093,1.85055) .. (-0.81305,1.85055);
  \node[circle,draw=orbInk,fill=white,line width=0.8pt,minimum size=5pt] at (0.83325,0.3358) {};
  \node[circle,draw=orbInk,fill=orbInk,line width=0.45pt,minimum size=4.5pt] at (-0.81305,1.85055) {};
  \node[circle,draw=orbInk,fill=orbInk,line width=0.45pt,minimum size=4.5pt] at (0.83325,0.8906) {};
  \draw[orbInk,line width=0.56pt,dashed] (-1.41905,0.5986) -- (-1.41905,2.2849) -- (1.41905,2.2849) -- (1.41905,0.5986) -- (-1.41905,0.5986);
  \node[font=\small] at (1.25525,0.3358) {$1_{\Cat{A}}$};
}}

\newcommand{\orbXiProduct}{\orbPicture{%
  \draw[orbA,line width=1.28pt] (-0.67165,0) -- (-0.67165,0.26645)
    .. controls (-0.67165,0.65752) and (-0.37094,0.97455) .. (0,0.97455);
  \draw[orbA,line width=1.28pt] (0.67165,0.36865)
    .. controls (0.67165,0.70328) and (0.37094,0.97455) .. (0,0.97455);
  \draw[orbA,line width=1.28pt] (0,1.8177)
    .. controls (-0.44904,1.8177) and (-0.81305,2.12165) .. (-0.81305,2.4966) -- (-0.81305,2.64625);
  \draw[orbA,line width=1.28pt] (0,1.8177)
    .. controls (0.44904,1.8177) and (0.81305,2.12165) .. (0.81305,2.4966) -- (0.81305,2.64625);
  \draw[orbA,line width=1.28pt] (0,0.97455) -- (0,1.8177);
  \node[circle,draw=orbInk,fill=white,line width=0.8pt,minimum size=5pt] at (0.67165,0.36865) {};
  \node[circle,draw=orbInk,fill=orbInk,line width=0.45pt,minimum size=4.5pt] at (0,0.97455) {};
  \node[circle,draw=orbInk,fill=orbInk,line width=0.45pt,minimum size=4.5pt] at (0,1.8177) {};
  \draw[orbInk,line width=0.56pt,dashed] (-0.89385,0.13505) -- (-0.89385,1.36145) -- (1.47965,1.36145) -- (1.47965,0.13505) -- (-0.89385,0.13505);
  \node[font=\small] at (1.09365,0.36865) {$1_{\Cat{A}}$};
}}

\newcommand{\orbXiTarget}{\orbPicture{%
  \draw[orbA,line width=1.28pt] (0,1.8177)
    .. controls (-0.44904,1.8177) and (-0.81305,2.10858) .. (-0.81305,2.4674) -- (-0.81305,2.64625);
  \draw[orbA,line width=1.28pt] (0,1.8177)
    .. controls (0.44904,1.8177) and (0.81305,2.10858) .. (0.81305,2.4674) -- (0.81305,2.64625);
  \draw[orbA,line width=1.28pt] (0,0) -- (0,0.97455);
  \draw[orbA,line width=1.28pt] (0,0.97455) -- (0,1.8177);
  \node[circle,draw=orbInk,fill=orbInk,line width=0.45pt,minimum size=4.5pt] at (0,1.8177) {};
}}

\newcommand{\orbJDimension}{\orbPicture{%
  \draw[orbTranspose,line width=1.18pt] (1.19,0) -- (1.19,2.25);
  \draw[orbGreen,line width=1.18pt] (-0.37,0.28)
    .. controls (-0.69806,0.28) and (-0.964,0.51281) .. (-0.964,0.8);
  \draw[orbGreen,line width=1.18pt] (-0.964,0.8) -- (-0.964,1.45);
  \draw[orbGreen,line width=1.18pt] (-0.37,1.97)
    .. controls (-0.69806,1.97) and (-0.964,1.73719) .. (-0.964,1.45);
  \draw[orbGreen,line width=1.18pt] (-0.37,0.28)
    .. controls (-0.04194,0.28) and (0.224,0.51281) .. (0.224,0.8);
  \draw[orbGreen,line width=1.18pt] (0.224,0.8) -- (0.224,1.45);
  \draw[orbGreen,line width=1.18pt] (-0.37,1.97)
    .. controls (-0.04194,1.97) and (0.224,1.73719) .. (0.224,1.45);
  \node[circle,draw=orbInk,fill=orbInk,line width=0.45pt,minimum size=4.5pt] at (-0.37,0.28) {};
  \node[rectangle,draw=orbInk,fill=orbInk,line width=0.45pt,minimum size=5pt] at (-0.37,1.97) {};
  \node[text=orbTranspose,font=\small] at (1.19,2.52) {$\Delta_{\mathcal{A},\mathrm R}$};
  \node[font=\small] at (-0.37,-0.07) {$\eta_J$};
  \node[font=\small] at (-0.37,2.365) {$\tilde{\epsilon}_J$};
  \node[text=orbGreen,font=\small] at (-1.22,1.125) {$J$};
  \node[text=orbGreen,font=\small] at (0.608,1.125) {$J^\vee$};
}}

\newcommand{\orbJCancel}{\orbPicture{%
  \draw[orbTranspose,line width=1.18pt] (0,0) -- (0,2.25);
  \node[text=orbTranspose,font=\small] at (0,2.52) {$\Delta_{\mathcal{A},\mathrm R}$};
}}

\newcommand{\orbTraceInput}{\orbPicture{%
  \draw[orbGreen,line width=1.06pt] (-0.59,-1.47) -- (-0.59,1.47);
  \draw[orbOriginal,line width=1.06pt] (0,-1.47) -- (0,1.47);
  \draw[orbRight,line width=1.06pt] (0.59,-1.47) -- (0.59,1.47);
  \node[rectangle,draw=orbInk,fill=white,line width=0.62pt,minimum width=49pt,minimum height=14.6pt] at (0,0) {};
  \node[text=orbGreen,font=\small] at (-0.81,0.56) {$a$};
  \node[text=orbOriginal,font=\small] at (-0.22,0.56) {$x$};
  \node[text=orbRight,font=\small] at (0.81,0.56) {$b$};
  \node[font=\small] at (0,0) {$f$};
}}

\newcommand{\orbTraceRegularInput}{\orbPicture{%
  \draw[orbGreen,line width=1.06pt] (-0.37,-1.1) -- (-0.37,1.1);
  \draw[orbTranspose,line width=1.06pt] (0.37,-1.1) -- (0.37,1.1);
  \node[rectangle,draw=orbInk,fill=white,line width=0.62pt,minimum width=35pt,minimum height=14.6pt] at (0,0) {};
  \node[text=orbGreen,font=\small] at (-0.63,0.5) {$Y$};
  \node[text=orbTranspose,font=\small] at (0.57,0.5) {$x$};
  \node[font=\small] at (0,0) {$f$};
}}

\newcommand{\orbTraceRegularPartial}{\orbPicture{%
  \draw[orbGreen,line width=1.06pt,orb return] (-0.37,0) -- (-0.37,0.6)
    .. controls (-0.37,0.77673) and (-0.51327,0.92) .. (-0.69,0.92) -- (-0.97,0.92)
    .. controls (-1.14673,0.92) and (-1.29,0.77673) .. (-1.29,0.6) -- (-1.29,-0.6)
    .. controls (-1.29,-0.77673) and (-1.14673,-0.92) .. (-0.97,-0.92) -- (-0.69,-0.92)
    .. controls (-0.51327,-0.92) and (-0.37,-0.77673) .. (-0.37,-0.6) -- (-0.37,0);
  \draw[orbTranspose,line width=1.06pt] (0.37,-1.1) -- (0.37,1.1);
  \node[rectangle,draw=orbInk,fill=white,line width=0.62pt,minimum width=35pt,minimum height=14.6pt] at (0,0) {};
  \node[text=orbGreen,font=\small] at (-0.63,0.5) {$Y$};
  \node[text=orbTranspose,font=\small] at (0.57,0.5) {$x$};
  \node[font=\small] at (0,0) {$f$};
}}

\newcommand{\orbTraceLeft}{\orbPicture{%
  \draw[orbGreen,line width=1.06pt,orb return] (-0.59,0) -- (-0.59,0.78)
    .. controls (-0.59,0.95673) and (-0.73327,1.1) .. (-0.91,1.1) -- (-1.07,1.1)
    .. controls (-1.24673,1.1) and (-1.39,0.95673) .. (-1.39,0.78) -- (-1.39,-0.78)
    .. controls (-1.39,-0.95673) and (-1.24673,-1.1) .. (-1.07,-1.1) -- (-0.91,-1.1)
    .. controls (-0.73327,-1.1) and (-0.59,-0.95673) .. (-0.59,-0.78) -- (-0.59,0);
  \draw[orbOriginal,line width=1.06pt,orb return] (0,0) -- (0,1.15)
    .. controls (0,1.32673) and (-0.14327,1.47) .. (-0.32,1.47) -- (-1.45,1.47)
    .. controls (-1.62673,1.47) and (-1.77,1.32673) .. (-1.77,1.15) -- (-1.77,-1.15)
    .. controls (-1.77,-1.32673) and (-1.62673,-1.47) .. (-1.45,-1.47) -- (-0.32,-1.47)
    .. controls (-0.14327,-1.47) and (0,-1.32673) .. (0,-1.15) -- (0,0);
  \draw[orbRight,line width=1.06pt,orb return] (0.59,0) -- (0.59,1.52)
    .. controls (0.59,1.69673) and (0.44673,1.84) .. (0.27,1.84) -- (-1.83,1.84)
    .. controls (-2.00673,1.84) and (-2.15,1.69673) .. (-2.15,1.52) -- (-2.15,-1.52)
    .. controls (-2.15,-1.69673) and (-2.00673,-1.84) .. (-1.83,-1.84) -- (0.27,-1.84)
    .. controls (0.44673,-1.84) and (0.59,-1.69673) .. (0.59,-1.52) -- (0.59,0);
  \node[rectangle,draw=orbInk,fill=white,line width=0.62pt,minimum width=49pt,minimum height=14.6pt] at (0,0) {};
  \node[text=orbGreen,font=\small] at (-0.81,0.56) {$a$};
  \node[text=orbOriginal,font=\small] at (-0.22,0.56) {$x$};
  \node[text=orbRight,font=\small] at (0.81,0.56) {$b$};
  \node[font=\small] at (0,0) {$f$};
}}

\newcommand{\orbTraceBoth}{\orbPicture{%
  \draw[orbGreen,line width=1.06pt,orb return] (-0.59,0) -- (-0.59,0.78)
    .. controls (-0.59,0.95673) and (-0.73327,1.1) .. (-0.91,1.1) -- (-1.07,1.1)
    .. controls (-1.24673,1.1) and (-1.39,0.95673) .. (-1.39,0.78) -- (-1.39,-0.78)
    .. controls (-1.39,-0.95673) and (-1.24673,-1.1) .. (-1.07,-1.1) -- (-0.91,-1.1)
    .. controls (-0.73327,-1.1) and (-0.59,-0.95673) .. (-0.59,-0.78) -- (-0.59,0);
  \draw[orbOriginal,line width=1.06pt,orb return] (0,0) -- (0,1.15)
    .. controls (0,1.32673) and (0.14327,1.47) .. (0.32,1.47) -- (1.45,1.47)
    .. controls (1.62673,1.47) and (1.77,1.32673) .. (1.77,1.15) -- (1.77,-1.15)
    .. controls (1.77,-1.32673) and (1.62673,-1.47) .. (1.45,-1.47) -- (0.32,-1.47)
    .. controls (0.14327,-1.47) and (0,-1.32673) .. (0,-1.15) -- (0,0);
  \draw[orbRight,line width=1.06pt,orb return] (0.59,0) -- (0.59,0.78)
    .. controls (0.59,0.95673) and (0.73327,1.1) .. (0.91,1.1) -- (1.07,1.1)
    .. controls (1.24673,1.1) and (1.39,0.95673) .. (1.39,0.78) -- (1.39,-0.78)
    .. controls (1.39,-0.95673) and (1.24673,-1.1) .. (1.07,-1.1) -- (0.91,-1.1)
    .. controls (0.73327,-1.1) and (0.59,-0.95673) .. (0.59,-0.78) -- (0.59,0);
  \node[rectangle,draw=orbInk,fill=white,line width=0.62pt,minimum width=49pt,minimum height=14.6pt] at (0,0) {};
  \node[text=orbGreen,font=\small] at (-0.81,0.56) {$a$};
  \node[text=orbOriginal,font=\small] at (-0.22,0.56) {$x$};
  \node[text=orbRight,font=\small] at (0.81,0.56) {$b$};
  \node[font=\small] at (0,0) {$f$};
}}

\newcommand{\orbTracePartial}{\orbPicture{%
  \draw[orbGreen,line width=1.06pt,orb return] (-0.59,0) -- (-0.59,0.78)
    .. controls (-0.59,0.95673) and (-0.73327,1.1) .. (-0.91,1.1) -- (-1.07,1.1)
    .. controls (-1.24673,1.1) and (-1.39,0.95673) .. (-1.39,0.78) -- (-1.39,-0.78)
    .. controls (-1.39,-0.95673) and (-1.24673,-1.1) .. (-1.07,-1.1) -- (-0.91,-1.1)
    .. controls (-0.73327,-1.1) and (-0.59,-0.95673) .. (-0.59,-0.78) -- (-0.59,0);
  \draw[orbOriginal,line width=1.06pt] (0,-1.47) -- (0,1.47);
  \draw[orbRight,line width=1.06pt,orb return] (0.59,0) -- (0.59,0.78)
    .. controls (0.59,0.95673) and (0.73327,1.1) .. (0.91,1.1) -- (1.07,1.1)
    .. controls (1.24673,1.1) and (1.39,0.95673) .. (1.39,0.78) -- (1.39,-0.78)
    .. controls (1.39,-0.95673) and (1.24673,-1.1) .. (1.07,-1.1) -- (0.91,-1.1)
    .. controls (0.73327,-1.1) and (0.59,-0.95673) .. (0.59,-0.78) -- (0.59,0);
  \node[rectangle,draw=orbInk,fill=white,line width=0.62pt,minimum width=49pt,minimum height=14.6pt] at (0,0) {};
  \node[text=orbGreen,font=\small] at (-0.81,0.56) {$a$};
  \node[text=orbOriginal,font=\small] at (-0.22,0.56) {$x$};
  \node[text=orbRight,font=\small] at (0.81,0.56) {$b$};
  \node[font=\small] at (0,0) {$f$};
}}

\newcommand{\orbTraceLambda}{\orbPicture{%
  \draw[orbGreen,line width=1.06pt,orb return] (-0.52,-0.46) -- (-0.52,0.23)
    .. controls (-0.52,0.77) and (-1.52,0.77) .. (-1.52,0.23) -- (-1.52,-0.6)
    .. controls (-1.52,-1.18) and (-0.52,-1.18) .. (-0.52,-0.6) -- (-0.52,-0.46);
  \draw[orbTranspose,line width=1.06pt] (0.6,-1.15) -- (0.6,1.15);
  \node[rectangle,draw=orbInk,fill=white,line width=0.62pt,minimum width=51pt,minimum height=16pt] at (0.04,-0.48) {};
  \node[rectangle,draw=orbInk,fill=white,line width=0.62pt,minimum width=21pt,minimum height=17pt] at (0.6,0.5) {};
  \node[text=orbTranspose,font=\footnotesize] at (0.81,-0.93) {$1$};
  \node[text=orbTranspose,font=\footnotesize] at (0.81,1.02) {$1$};
  \node[text=orbGreen,font=\small] at (-1.79,-0.04) {$Y$};
  \node[font=\small] at (0.04,-0.48) {$h$};
  \node[font=\small] at (0.6,0.5) {$\lambda$};
}}

\newcommand{\orbTraceAtUnit}{\orbPicture{%
  \draw[orbGreen,line width=1.06pt,orb return] (-0.52,-0.46) -- (-0.52,0.23)
    .. controls (-0.52,0.77) and (-1.52,0.77) .. (-1.52,0.23) -- (-1.52,-0.6)
    .. controls (-1.52,-1.18) and (-0.52,-1.18) .. (-0.52,-0.6) -- (-0.52,-0.46);
  \draw[orbOriginal,line width=1.06pt] (0.6,-1.15) -- (0.6,1.15);
  \node[rectangle,draw=orbInk,fill=white,line width=0.62pt,minimum width=51pt,minimum height=16pt] at (0.04,-0.48) {};
  \node[rectangle,draw=orbInk,fill=white,line width=0.62pt,minimum width=24pt,minimum height=17pt] at (0.6,0.5) {};
  \node[text=orbOriginal,font=\footnotesize] at (0.81,-0.93) {$1$};
  \node[text=orbOriginal,font=\footnotesize] at (0.81,1.02) {$1$};
  \node[text=orbGreen,font=\small] at (-1.79,-0.04) {$Y$};
  \node[font=\small] at (0.04,-0.48) {$\otimes_{\mathcal{A}}(h)$};
  \node[font=\small] at (0.6,0.5) {$\epsilon^{\mathcal{A}}_{1}$};
}}

\newcommand{\orbTraceAtAction}{\orbPicture{%
  \draw[orbGreen,line width=1.06pt,orb return] (-0.52,-0.46) -- (-0.52,1.04)
    .. controls (-0.52,1.58) and (-1.52,1.58) .. (-1.52,1.04) -- (-1.52,-0.6)
    .. controls (-1.52,-1.18) and (-0.52,-1.18) .. (-0.52,-0.6) -- (-0.52,-0.46);
  \draw[orbOriginal,line width=1.06pt] (0.6,-1.15) -- (0.6,1.15);
  \node[rectangle,draw=orbInk,fill=white,line width=0.62pt,minimum width=51pt,minimum height=16pt] at (0.04,-0.48) {};
  \node[rectangle,draw=orbInk,fill=white,line width=0.62pt,minimum width=51pt,minimum height=19pt] at (0.04,0.5) {};
  \node[text=orbOriginal,font=\footnotesize] at (0.81,-0.93) {$1$};
  \node[text=orbOriginal,font=\footnotesize] at (0.81,1.02) {$1$};
  \node[text=orbGreen,font=\small] at (-1.79,-0.04) {$Y$};
  \node[font=\small] at (0.04,-0.48) {$\otimes_{\mathcal{A}}(h)$};
  \node[font=\small] at (0.04,0.5) {$\epsilon^{\mathcal{A}}_{Y\,\blacktriangleright\,1}$};
}}

\newcommand{\orbXiMateLeft}{\orbPicture{%
  \draw[orbOriginal,line width=1.18pt] (1.8,0) -- (1.8,3.16);
  \draw[orbGreen,line width=1.18pt] (-1.2,0.37)
    .. controls (-2.19411,0.37) and (-3,0.81324) .. (-3,1.36);
  \draw[orbGreen,line width=1.18pt] (-1.2,0.37)
    .. controls (-0.20589,0.37) and (0.6,0.81324) .. (0.6,1.36);
  \draw[orbGreen,line width=1.18pt] (-3,1.36) -- (-3,4.42);
  \draw[orbGreen,line width=1.18pt] (0.6,1.36) -- (0.6,2.46);
  \draw[orbTranspose,line width=1.18pt] (-1.2,1.25)
    .. controls (-1.53137,1.25) and (-1.8,1.51415) .. (-1.8,1.84);
  \draw[orbTranspose,line width=1.18pt] (-1.2,1.25)
    .. controls (-0.86863,1.25) and (-0.6,1.51415) .. (-0.6,1.84);
  \draw[orbTranspose,line width=1.18pt] (-1.8,1.84) -- (-1.8,4.42);
  \draw[orbTranspose,line width=1.18pt] (-0.6,1.84) -- (-0.6,2.46);
  \draw[orbOriginal,line width=1.18pt] (0,2.46) -- (0,3.16);
  \draw[orbOriginal,line width=1.18pt] (0.9,3.83)
    .. controls (0.40294,3.83) and (0,3.53003) .. (0,3.16);
  \draw[orbOriginal,line width=1.18pt] (0.9,3.83)
    .. controls (1.39706,3.83) and (1.8,3.53003) .. (1.8,3.16);
  \node[rectangle,draw=orbInk,fill=orbInk,line width=0.45pt,minimum size=5pt] at (-1.2,0.37) {};
  \node[circle,draw=orbInk,fill=orbInk,line width=0.45pt,minimum size=4.5pt] at (-1.2,1.25) {};
  \node[circle,draw=orbInk,fill=orbInk,line width=0.45pt,minimum size=4.5pt] at (0.9,3.83) {};
  \node[rectangle,draw=orbInk,fill=white,line width=0.62pt,minimum width=40pt,minimum height=15.6pt] at (0,2.46) {};
  \node[font=\small] at (0,2.46) {$\xi$};
  \node[font=\small] at (-1.2,-0.035) {$\tilde{\eta}_J$};
  \node[font=\small] at (-1.2,0.87) {$\eta^{\mathcal{A}}_{\mathrm R}$};
  \node[font=\small] at (0.9,4.22) {$\epsilon^{\mathcal{A}}$};
  \node[text=orbOriginal,font=\small] at (1.8,-0.27) {$\otimes_{\mathcal{A}}$};
  \node[text=orbGreen,font=\small] at (-3,4.69) {$J^\vee$};
  \node[text=orbTranspose,font=\small] at (-1.8,4.69) {$\Delta_{\mathcal{A},\mathrm R}$};
  \node[text=orbTranspose,font=\small] at (-1.2,1.91) {$\otimes_{\mathcal{A},\mathrm R}$};
  \node[text=orbGreen,font=\small] at (0.88,1.91) {$J$};
  \node[text=orbOriginal,font=\small] at (0.54,3.06) {$\Delta_{\mathcal{A}}$};
}}

\newcommand{\orbXiMateRight}{\orbPicture{%
  \draw[orbOriginal,line width=1.18pt] (-1.8,0) -- (-1.8,3.16);
  \draw[orbTranspose,line width=1.18pt] (1.2,0.37)
    .. controls (2.19411,0.37) and (3,0.81324) .. (3,1.36);
  \draw[orbTranspose,line width=1.18pt] (1.2,0.37)
    .. controls (0.20589,0.37) and (-0.6,0.81324) .. (-0.6,1.36);
  \draw[orbTranspose,line width=1.18pt] (3,1.36) -- (3,4.42);
  \draw[orbTranspose,line width=1.18pt] (-0.6,1.36) -- (-0.6,2.46);
  \draw[orbGreen,line width=1.18pt] (1.2,1.25)
    .. controls (1.53137,1.25) and (1.8,1.51415) .. (1.8,1.84);
  \draw[orbGreen,line width=1.18pt] (1.2,1.25)
    .. controls (0.86863,1.25) and (0.6,1.51415) .. (0.6,1.84);
  \draw[orbGreen,line width=1.18pt] (1.8,1.84) -- (1.8,4.42);
  \draw[orbGreen,line width=1.18pt] (0.6,1.84) -- (0.6,2.46);
  \draw[orbOriginal,line width=1.18pt] (0,2.46) -- (0,3.16);
  \draw[orbOriginal,line width=1.18pt] (-0.9,3.83)
    .. controls (-0.40294,3.83) and (0,3.53003) .. (0,3.16);
  \draw[orbOriginal,line width=1.18pt] (-0.9,3.83)
    .. controls (-1.39706,3.83) and (-1.8,3.53003) .. (-1.8,3.16);
  \node[rectangle,draw=orbInk,fill=orbInk,line width=0.45pt,minimum size=5pt] at (1.2,0.37) {};
  \node[circle,draw=orbInk,fill=orbInk,line width=0.45pt,minimum size=4.5pt] at (1.2,1.25) {};
  \node[rectangle,draw=orbInk,fill=orbInk,line width=0.45pt,minimum size=5pt] at (-0.9,3.83) {};
  \node[rectangle,draw=orbInk,fill=white,line width=0.62pt,minimum width=40pt,minimum height=15.6pt] at (0,2.46) {};
  \node[font=\small] at (0,2.46) {$\xi$};
  \node[font=\small] at (1.2,-0.035) {$\tilde{\eta}^{\mathcal{A}}_{\mathrm R}$};
  \node[font=\small] at (1.2,0.87) {$\eta_J$};
  \node[font=\small] at (-0.9,4.22) {$\tilde{\epsilon}^{\mathcal{A}}$};
  \node[text=orbOriginal,font=\small] at (-1.8,-0.27) {$\otimes_{\mathcal{A}}$};
  \node[text=orbGreen,font=\small] at (1.8,4.69) {$J^\vee$};
  \node[text=orbTranspose,font=\small] at (3,4.69) {$\Delta_{\mathcal{A},\mathrm R}$};
  \node[text=orbTranspose,font=\small] at (-1.19,1.91) {$\otimes_{\mathcal{A},\mathrm R}$};
  \node[text=orbGreen,font=\small] at (1,1.91) {$J$};
  \node[text=orbOriginal,font=\small] at (-0.54,3.06) {$\Delta_{\mathcal{A}}$};
}}

\newcommand{\orbMateLeft}{\orbPicture{%
  \draw[orbGreen,line width=1.18pt] (0.6,0) -- (0.6,1.91);
  \draw[orbOriginal,line width=1.18pt] (1.8,0) -- (1.8,2.65);
  \draw[orbTranspose,line width=1.18pt] (-1.8,1.17) -- (-1.8,3.82);
  \draw[orbTranspose,line width=1.18pt] (-0.6,1.17) -- (-0.6,1.91);
  \draw[orbOriginal,line width=1.18pt] (0,1.91) -- (0,2.65);
  \draw[orbTranspose,line width=1.18pt] (-1.2,0.55)
    .. controls (-1.53137,0.55) and (-1.8,0.82758) .. (-1.8,1.17);
  \draw[orbTranspose,line width=1.18pt] (-1.2,0.55)
    .. controls (-0.86863,0.55) and (-0.6,0.82758) .. (-0.6,1.17);
  \draw[orbOriginal,line width=1.18pt] (0.9,3.27)
    .. controls (0.40294,3.27) and (0,2.99242) .. (0,2.65);
  \draw[orbOriginal,line width=1.18pt] (0.9,3.27)
    .. controls (1.39706,3.27) and (1.8,2.99242) .. (1.8,2.65);
  \node[circle,draw=orbInk,fill=orbInk,line width=0.45pt,minimum size=4.5pt] at (-1.2,0.55) {};
  \node[circle,draw=orbInk,fill=orbInk,line width=0.45pt,minimum size=4.5pt] at (0.9,3.27) {};
  \node[rectangle,draw=orbInk,fill=white,line width=0.62pt,minimum width=40pt,minimum height=15.6pt] at (0,1.91) {};
  \node[font=\small] at (-1.2,0.19) {$\eta^{\mathcal{A}}_{\mathrm R}$};
  \node[font=\small] at (0.9,3.63) {$\epsilon^{\mathcal{A}}$};
  \node[font=\small] at (0,1.91) {$\xi$};
  \node[text=orbGreen,font=\small] at (0.6,-0.27) {$J$};
  \node[text=orbOriginal,font=\small] at (1.8,-0.27) {$\otimes_{\mathcal{A}}$};
  \node[text=orbTranspose,font=\small] at (-1.8,4.09) {$\Delta_{\mathcal{A},\mathrm R}$};
  \node[text=orbTranspose,font=\small] at (-1.19,1.38) {$\otimes_{\mathcal{A},\mathrm R}$};
  \node[text=orbOriginal,font=\small] at (0.55,2.47) {$\Delta_{\mathcal{A}}$};
}}

\newcommand{\orbMateRight}{\orbPicture{%
  \draw[orbGreen,line width=1.18pt] (0.6,3.82) -- (0.6,1.91);
  \draw[orbOriginal,line width=1.18pt] (1.8,3.82) -- (1.8,1.17);
  \draw[orbTranspose,line width=1.18pt] (-1.8,2.65) -- (-1.8,0);
  \draw[orbTranspose,line width=1.18pt] (-0.6,2.65) -- (-0.6,1.91);
  \draw[orbOriginal,line width=1.18pt] (0,1.91) -- (0,1.17);
  \draw[orbTranspose,line width=1.18pt] (-1.2,3.27)
    .. controls (-1.53137,3.27) and (-1.8,2.99242) .. (-1.8,2.65);
  \draw[orbTranspose,line width=1.18pt] (-1.2,3.27)
    .. controls (-0.86863,3.27) and (-0.6,2.99242) .. (-0.6,2.65);
  \draw[orbOriginal,line width=1.18pt] (0.9,0.55)
    .. controls (0.40294,0.55) and (0,0.82758) .. (0,1.17);
  \draw[orbOriginal,line width=1.18pt] (0.9,0.55)
    .. controls (1.39706,0.55) and (1.8,0.82758) .. (1.8,1.17);
  \node[rectangle,draw=orbInk,fill=orbInk,line width=0.45pt,minimum size=5pt] at (-1.2,3.27) {};
  \node[rectangle,draw=orbInk,fill=orbInk,line width=0.45pt,minimum size=5pt] at (0.9,0.55) {};
  \node[rectangle,draw=orbInk,fill=white,line width=0.62pt,minimum width=40pt,minimum height=15.6pt] at (0,1.91) {};
  \node[font=\small] at (-1.2,3.63) {$\tilde{\epsilon}^{\mathcal{A}}_{\mathrm R}$};
  \node[font=\small] at (0.9,0.19) {$\tilde{\eta}^{\mathcal{A}}$};
  \node[font=\small] at (0,1.91) {$\xi^{-1}$};
  \node[text=orbGreen,font=\small] at (0.6,4.09) {$J$};
  \node[text=orbOriginal,font=\small] at (1.8,4.09) {$\otimes_{\mathcal{A}}$};
  \node[text=orbTranspose,font=\small] at (-1.8,-0.27) {$\Delta_{\mathcal{A},\mathrm R}$};
  \node[text=orbTranspose,font=\small] at (-1.19,2.44) {$\otimes_{\mathcal{A},\mathrm R}$};
  \node[text=orbOriginal,font=\small] at (0.55,1.35) {$\Delta_{\mathcal{A}}$};
}}

\newcommand{\orbUnitCompare}{\orbPicture{%
  \draw[orbTranspose,line width=1.18pt] (-0.292,0.49)
    .. controls (-0.61453,0.49) and (-0.876,0.73624) .. (-0.876,1.04);
  \draw[orbTranspose,line width=1.18pt] (-0.292,0.49)
    .. controls (0.03053,0.49) and (0.292,0.73624) .. (0.292,1.04);
  \draw[orbGreen,line width=1.18pt] (1.46,0) -- (1.46,1.405);
  \draw[orbTranspose,line width=1.18pt] (-0.876,1.04) -- (-0.876,2.155);
  \draw[orbTranspose,line width=1.18pt] (0.292,1.04) -- (0.292,1.405);
  \draw[orbGreen,line width=1.18pt] (-1.46,2.155) -- (-1.46,3.56);
  \draw[orbOriginal,line width=1.18pt] (-0.292,2.155) -- (-0.292,3.56);
  \draw[orbOriginal,line width=1.18pt] (0.876,1.405) -- (0.876,3.56);
  \node[circle,draw=orbInk,fill=orbInk,line width=0.45pt,minimum size=4.5pt] at (-0.292,0.49) {};
  \node[rectangle,draw=orbInk,fill=white,line width=0.62pt,minimum width=40pt,minimum height=15.6pt] at (0.876,1.405) {};
  \node[rectangle,draw=orbInk,fill=white,line width=0.62pt,minimum width=40pt,minimum height=15.6pt] at (-0.876,2.155) {};
  \node[text=orbGreen,font=\small] at (-1.46,3.845) {$J$};
  \node[text=orbOriginal,font=\small] at (-0.292,3.845) {$\otimes_{\mathcal{A}}$};
  \node[text=orbOriginal,font=\small] at (0.876,3.845) {$\Delta_{\mathcal{A}}$};
  \node[font=\small] at (-0.292,0.13) {$\eta^{\mathcal{A}}_{\mathrm R}$};
  \node[text=orbGreen,font=\small] at (1.46,-0.28) {$J$};
  \node[font=\small] at (0.876,1.405) {$\xi$};
  \node[font=\small] at (-0.876,2.155) {$\rho$};
}}

\newcommand{\orbUnitSlide}{\orbPicture{%
  \draw[orbOriginal,line width=1.18pt] (0.292,0.49)
    .. controls (-0.03053,0.49) and (-0.292,0.73624) .. (-0.292,1.04);
  \draw[orbOriginal,line width=1.18pt] (0.292,0.49)
    .. controls (0.61453,0.49) and (0.876,0.73624) .. (0.876,1.04);
  \draw[orbOriginal,line width=1.18pt] (0.876,1.04) -- (0.876,3.56);
  \draw[orbGreen,line width=1.18pt] (-1.46,0) -- (-1.46,1.46);
  \draw[orbGreen,line width=1.18pt] (-1.46,2.21) -- (-1.46,3.56);
  \draw[orbOriginal,line width=1.18pt] (-0.292,1.04) -- (-0.292,1.46);
  \draw[orbOriginal,line width=1.18pt] (-0.292,2.21) -- (-0.292,3.56);
  \draw[orbTranspose,line width=1.18pt] (-0.876,1.46) -- (-0.876,2.21);
  \node[circle,draw=orbInk,fill=orbInk,line width=0.45pt,minimum size=4.5pt] at (0.292,0.49) {};
  \node[rectangle,draw=orbInk,fill=white,line width=0.62pt,minimum width=40pt,minimum height=15.6pt] at (-0.876,1.46) {};
  \node[rectangle,draw=orbInk,fill=white,line width=0.62pt,minimum width=40pt,minimum height=15.6pt] at (-0.876,2.21) {};
  \node[text=orbGreen,font=\small] at (-1.46,3.845) {$J$};
  \node[text=orbOriginal,font=\small] at (-0.292,3.845) {$\otimes_{\mathcal{A}}$};
  \node[text=orbOriginal,font=\small] at (0.876,3.845) {$\Delta_{\mathcal{A}}$};
  \node[font=\small] at (0.292,0.13) {$\eta^{\mathcal{A}}$};
  \node[text=orbGreen,font=\small] at (-1.46,-0.28) {$J$};
  \node[font=\small] at (-0.876,1.46) {$\rho^{-1}$};
  \node[font=\small] at (-0.876,2.21) {$\rho$};
}}

\newcommand{\orbUnitCancel}{\orbPicture{%
  \draw[orbOriginal,line width=1.18pt] (0.292,0.49)
    .. controls (-0.03053,0.49) and (-0.292,0.73624) .. (-0.292,1.04);
  \draw[orbOriginal,line width=1.18pt] (0.292,0.49)
    .. controls (0.61453,0.49) and (0.876,0.73624) .. (0.876,1.04);
  \draw[orbGreen,line width=1.18pt] (-1.46,0) -- (-1.46,3.56);
  \draw[orbOriginal,line width=1.18pt] (-0.292,1.04) -- (-0.292,3.56);
  \draw[orbOriginal,line width=1.18pt] (0.876,1.04) -- (0.876,3.56);
  \node[circle,draw=orbInk,fill=orbInk,line width=0.45pt,minimum size=4.5pt] at (0.292,0.49) {};
  \node[text=orbGreen,font=\small] at (-1.46,3.845) {$J$};
  \node[text=orbOriginal,font=\small] at (-0.292,3.845) {$\otimes_{\mathcal{A}}$};
  \node[text=orbOriginal,font=\small] at (0.876,3.845) {$\Delta_{\mathcal{A}}$};
  \node[font=\small] at (0.292,0.13) {$\eta^{\mathcal{A}}$};
  \node[text=orbGreen,font=\small] at (-1.46,-0.28) {$J$};
}}

\newcommand{\orbCounitCompare}{\orbPicture{%
  \draw[orbOriginal,line width=1.18pt] (0.292,3.07)
    .. controls (-0.03053,3.07) and (-0.292,2.82376) .. (-0.292,2.52);
  \draw[orbOriginal,line width=1.18pt] (0.292,3.07)
    .. controls (0.61453,3.07) and (0.876,2.82376) .. (0.876,2.52);
  \draw[orbGreen,line width=1.18pt] (-1.46,3.56) -- (-1.46,2.155);
  \draw[orbOriginal,line width=1.18pt] (-0.292,2.52) -- (-0.292,2.155);
  \draw[orbOriginal,line width=1.18pt] (0.876,2.52) -- (0.876,1.405);
  \draw[orbTranspose,line width=1.18pt] (-0.876,2.155) -- (-0.876,0);
  \draw[orbTranspose,line width=1.18pt] (0.292,1.405) -- (0.292,0);
  \draw[orbGreen,line width=1.18pt] (1.46,1.405) -- (1.46,0);
  \node[rectangle,draw=orbInk,fill=orbInk,line width=0.45pt,minimum size=5pt] at (0.292,3.07) {};
  \node[rectangle,draw=orbInk,fill=white,line width=0.62pt,minimum width=40pt,minimum height=15.6pt] at (0.876,1.405) {};
  \node[rectangle,draw=orbInk,fill=white,line width=0.62pt,minimum width=40pt,minimum height=15.6pt] at (-0.876,2.155) {};
  \node[text=orbTranspose,font=\small] at (-0.876,-0.285) {$\Delta_{\mathcal{A},\mathrm R}$};
  \node[text=orbTranspose,font=\small] at (0.292,-0.285) {$\otimes_{\mathcal{A},\mathrm R}$};
  \node[text=orbGreen,font=\small] at (1.46,-0.285) {$J$};
  \node[font=\small] at (0.292,3.43) {$\tilde{\epsilon}^{\mathcal{A}}$};
  \node[text=orbGreen,font=\small] at (-1.46,3.84) {$J$};
  \node[font=\small] at (0.876,1.405) {$\xi$};
  \node[font=\small] at (-0.876,2.155) {$\rho$};
}}

\newcommand{\orbCounitSlide}{\orbPicture{%
  \draw[orbTranspose,line width=1.18pt] (-0.292,3.07)
    .. controls (-0.61453,3.07) and (-0.876,2.82376) .. (-0.876,2.52);
  \draw[orbTranspose,line width=1.18pt] (-0.292,3.07)
    .. controls (0.03053,3.07) and (0.292,2.82376) .. (0.292,2.52);
  \draw[orbTranspose,line width=1.18pt] (-0.876,2.52) -- (-0.876,0);
  \draw[orbGreen,line width=1.18pt] (1.46,3.56) -- (1.46,2.1);
  \draw[orbGreen,line width=1.18pt] (1.46,1.35) -- (1.46,0);
  \draw[orbTranspose,line width=1.18pt] (0.292,2.52) -- (0.292,2.1);
  \draw[orbTranspose,line width=1.18pt] (0.292,1.35) -- (0.292,0);
  \draw[orbOriginal,line width=1.18pt] (0.876,2.1) -- (0.876,1.35);
  \node[rectangle,draw=orbInk,fill=orbInk,line width=0.45pt,minimum size=5pt] at (-0.292,3.07) {};
  \node[rectangle,draw=orbInk,fill=white,line width=0.62pt,minimum width=40pt,minimum height=15.6pt] at (0.876,2.1) {};
  \node[rectangle,draw=orbInk,fill=white,line width=0.62pt,minimum width=40pt,minimum height=15.6pt] at (0.876,1.35) {};
  \node[text=orbTranspose,font=\small] at (-0.876,-0.285) {$\Delta_{\mathcal{A},\mathrm R}$};
  \node[text=orbTranspose,font=\small] at (0.292,-0.285) {$\otimes_{\mathcal{A},\mathrm R}$};
  \node[text=orbGreen,font=\small] at (1.46,-0.285) {$J$};
  \node[font=\small] at (-0.292,3.43) {$\tilde{\epsilon}^{\mathcal{A}}_{\mathrm R}$};
  \node[text=orbGreen,font=\small] at (1.46,3.84) {$J$};
  \node[font=\small] at (0.876,2.1) {$\xi^{-1}$};
  \node[font=\small] at (0.876,1.35) {$\xi$};
}}

\newcommand{\orbCounitCancel}{\orbPicture{%
  \draw[orbTranspose,line width=1.18pt] (-0.292,3.07)
    .. controls (-0.61453,3.07) and (-0.876,2.82376) .. (-0.876,2.52);
  \draw[orbTranspose,line width=1.18pt] (-0.292,3.07)
    .. controls (0.03053,3.07) and (0.292,2.82376) .. (0.292,2.52);
  \draw[orbGreen,line width=1.18pt] (1.46,3.56) -- (1.46,0);
  \draw[orbTranspose,line width=1.18pt] (-0.876,2.52) -- (-0.876,0);
  \draw[orbTranspose,line width=1.18pt] (0.292,2.52) -- (0.292,0);
  \node[rectangle,draw=orbInk,fill=orbInk,line width=0.45pt,minimum size=5pt] at (-0.292,3.07) {};
  \node[text=orbTranspose,font=\small] at (-0.876,-0.285) {$\Delta_{\mathcal{A},\mathrm R}$};
  \node[text=orbTranspose,font=\small] at (0.292,-0.285) {$\otimes_{\mathcal{A},\mathrm R}$};
  \node[text=orbGreen,font=\small] at (1.46,-0.285) {$J$};
  \node[font=\small] at (-0.292,3.43) {$\tilde{\epsilon}^{\mathcal{A}}_{\mathrm R}$};
  \node[text=orbGreen,font=\small] at (1.46,3.84) {$J$};
}}
    \textup{(1)} We first work with an arbitrary multifusion category $\Cat{A}$.
    We read $\boxtimes$ from left to right.
    The open circles denote the unit functor $1_{\Cat{A}}\colon\nVecC{1}\lto\Cat{A}$
    and its right adjoint $\Right{1_{\Cat{A}}}$.
    The pair
    \[
        C=\Delta_{\Cat{A}}\odot1_{\Cat{A}},
        \qquad E=\Right{1_{\Cat{A}}}\odot\otimes_{\Cat{A}}
    \]
    makes $\Cat{A}$ self-dual in the 2-category $\nVecC{2}$ by the two zig-zag identities.
    \[
        \begin{array}{@{}c@{\quad}c@{\quad}c@{\quad}c@{\quad}c@{\quad}c@{\quad}c@{}}
            \orbSnakeRight
            &\xRightarrow{\ \textstyle \;\phi_r^{\Cat{A}}\;\ }&
            \orbSnakeRightProduct
            &\xRightarrow{\ \textstyle \;\lambda^{\Cat{A}}\;\ }&
            \orbSnakeRightUnit
            &\xRightarrow{\ \textstyle ((\rho^{\Cat{A}})^R)^{-1}\ }&
            \orbIdentity
            \\
            \noalign{\vskip 1em}
            \orbSnakeLeft
            &\xRightarrow{\ \textstyle \;\phi_l^{\Cat{A}}\;\ }&
            \orbSnakeLeftProduct
            &\xRightarrow{\ \textstyle \;\rho^{\Cat{A}}\;\ }&
            \orbSnakeLeftUnit
            &\xRightarrow{\ \textstyle ((\lambda^{\Cat{A}})^R)^{-1}\ }&
            \orbIdentity
        \end{array}
    \]
    By uniqueness of duals, the following functors are inverse equivalences.
    \[
        D\coloneqq(\lev_{\Cat{A}}\boxtimes\Id)\odot(\Id\boxtimes C)
        =\orbDual ,
        \qquad
        D^{-1}\coloneqq\orbDualInverse .
    \]
    \begin{samepage}
    The cusp $\zeta_{\mathrm L}$ identifies $(\Id\boxtimes D)\odot\lcoev_{\Cat{A}}$ with $C$.
    We define $\xi$ by the following sequence of time slices.
    \[
        \xi\;\coloneqq\;
        \orbXiSource
        \xRightarrow{\ \textstyle\zeta_{\mathrm L}\ }
        \orbXiCusp
        \xRightarrow{\ \textstyle\phi_l^{\Cat{A}}\ }
        \orbXiProduct
        \xRightarrow{\ \textstyle\rho^{\Cat{A}}\ }
        \orbXiTarget .
    \]
    \end{samepage}

    \medskip
    \noindent\textup{(2)} For $y\in\Cat{A}^{\#}$ and $g\in\End_{\Cat{A}^{\#}}(y)$,
    the pullback trace is $\Theta^{\Cat{A}^{\#}}_y(g)=\Theta^{\Cat{A}}_{D(y)}(D(g))$.
    Thus for $x\in\Cat{A}$ and $f\in\End_{\Cat{A}}(x)$,
    \begin{align}
        \Theta^{\Cat{A}^{\boxtimes 2}}_{J(x \boxtimes y)} \bigl( J(f \boxtimes g) \bigr)
        &= \Theta^{\Cat{A}}_{x} (f) \Theta^{\Cat{A}}_{D(y)} \bigl( D(g) \bigr)
        = \Theta^{\Cat{A}}_{x} (f) \Theta^{\Cat{A}^{\#}}_{y} (g)
        = \Theta^{\Cat{A} \boxtimes \Cat{A}^{\#}}_{x \boxtimes y} (f \boxtimes g).
    \end{align}
    By linearity and additivity, $J$ preserves the trace on all endomorphisms.
    Its quasi-inverse does too, by cyclicity. Hence $J$ is a pivotal equivalence
    by~\cite[Lemma~5.8]{CarquevilleMuller2025orbifold}.

    \medskip
    \noindent\textup{(3)}
    By~\cite[Proposition~5.6 and Lemma~5.7, (5.6)]{CarquevilleMuller2025orbifold},
    it suffices to verify \eqref{eq:orbifold-trace-reverse} for the bilinear
    counit $\tilde{\epsilon}^{\Cat{A}}$ of Lemma~\ref{lem:biadj-multifus}.

    For $Y=a\boxtimes b \in \Obj{\Cat{E}}$ and $x\in\Obj{\Cat{A}}$, we have
    $Y\btr x=a\otimes x\otimes b$.
    For $f\in\End_{\Cat{A}}(Y\btr x)$, take the left trace of $f$,
    then use sphericity on $x\otimes b$ after closing $a$.
    \[
        \resizebox{\linewidth}{!}{$\displaystyle
            \Theta^{\Cat{A}}_{Y\btr x}\left(\orbTraceInput\right)
            \;=\;
            \omega\left(\orbTraceLeft\right)
            \;\overset{\mathrm{sph}}{=}\;
            \omega\left(\orbTraceBoth\right)
            \;=\;
            \Theta^{\Cat{A}}_x\left(\orbTracePartial\right).
        $}
    \]
    Since $\Cat{E}=\Cat{A}\boxtimes\revMon{\Cat{A}}$, closing $a$ on the left and $b$ on the right
    gives the partial trace $\operatorname{ptr}_Y(f)$ for the $\Cat{E}$-action.
    Thus $\Theta^{\Cat{A}}_{Y\btr x}(f)=\Theta^{\Cat{A}}_x(\operatorname{ptr}_Y(f))$.
    For $x \in \Obj{\Cat{E}}$ and the regular action $Y\btr x \coloneqq Y\otimes_{\Cat{E}}x$ on $\Cat{E}$,
    the product trace satisfies the same identity factor by factor.
    For $f\in\End_{\Cat{E}}(Y\btr x)$ this gives
    \[
        \Theta^{\Cat{E}}_{Y\btr x}\left(\orbTraceRegularInput\right)
        \;=\;
        \Theta^{\Cat{E}}_x\left(\orbTraceRegularPartial\right)
        \;=\;\Theta^{\Cat{E}}_x\bigl(\operatorname{ptr}_Y(f)\bigr).
    \]
    Both identities extend to all $Y \in \Obj{\Cat{E}}$ by additivity.

    For each $h \in \Hom{\Cat{E}} \bigl(Y,\, \Delta_{\Cat{A}} \bigl(\otimes_{\Cat{A}} (Y)\bigr)\bigr)$, use
    $\Delta_{\Cat{A}}\bigl(\otimes_{\Cat{A}}(Y)\bigr)
    \cong Y\otimes_{\Cat{E}}\Delta_{\Cat{A}}(1_{\Cat{A}})$
    to form $h^\circ\coloneqq\operatorname{ptr}_Y(h) \in \Hom{\Cat{E}}\bigl(1_{\Cat{E}},\, \Delta_{\Cat{A}}(1_{\Cat{A}})\bigr)$.
    By $\Cat{E}$-linearity of $\otimes_{\Cat{A}}$, we have
    $\otimes_{\Cat{A}}(h^\circ)=\operatorname{ptr}_Y\bigl(\otimes_{\Cat{A}}(h)\bigr)$.
    The partial trace identity and $\Cat{E}$-linearity of both counits show
    \begin{align}
        \Theta^{\Cat{E}}_Y \bigl( (\tilde{\epsilon}^{\Cat{A}})_Y \circ h \bigr)
        &= \Theta^{\Cat{E}}_{1_{\Cat{E}}} \bigl( \lambda \circ h^\circ \bigr) \\
        &= \Theta^{\Cat{A}}_{1_{\Cat{A}}}
            \bigl(\epsilon^{\Cat{A}}_{1_{\Cat{A}}}\circ\otimes_{\Cat{A}}(h^\circ)\bigr) \\
        &= \Theta^{\Cat{A}}_{1_{\Cat{A}}}
            \bigl(\epsilon^{\Cat{A}}_{1_{\Cat{A}}}\circ\operatorname{ptr}_Y\bigl(\otimes_{\Cat{A}}(h)\bigr)\bigr) \\
        &= \Theta^{\Cat{A}}_{\otimes_{\Cat{A}}(Y)}
            \bigl(\epsilon^{\Cat{A}}_{\otimes_{\Cat{A}}(Y)}\circ\otimes_{\Cat{A}}(h)\bigr).
    \end{align}
    The second identity holds by construction of $\lambda$; see \eqref{eq:trace-reverse-adjoint}. 
    Thus we conclude that $\Delta_{\Cat{A}} \dashv \otimes_{\Cat{A}}$ is the trace reverse of $\otimes_{\Cat{A}}\dashv\Delta_{\Cat{A}}$.

    \medskip
    \noindent\textup{(4)} With the traces of (2) and the ordinary trace of vector spaces on $\nVecC{1}$, choose
    $\lcoev_{\Cat{A}}\dashv\rev_{\Cat{A}}$ in Lemma~\ref{lem:evcoev-ambidextrous}
    as the trace reverse of $\rev_{\Cat{A}}\dashv\lcoev_{\Cat{A}}$,
    and similarly for $\rcoev_{\Cat{A}}\dashv\lev_{\Cat{A}}$.
    The adjunction $\Delta_{\Cat{A},\mathrm R}\dashv\otimes_{\Cat{A},\mathrm R}$
    is the composite of $\Delta_{\Cat{A}}\dashv\otimes_{\Cat{A}}$ and
    $\rev_{\Cat{A}}\dashv\lcoev_{\Cat{A}}$ tensored with identities.
    Since $\Delta_{\Cat{A}}\dashv\otimes_{\Cat{A}}$ is the trace reverse of
    $\otimes_{\Cat{A}}\dashv\Delta_{\Cat{A}}$, the trace reverse of this composite gives precisely the prescribed $\otimes_{\Cat{A},\mathrm R}\dashv\Delta_{\Cat{A},\mathrm R}$.

    \begin{samepage}
    In the following diagrams the strands are functors, acting from left to right%
    \footnote{
        This is the string diagram of the 2-category $\nVecC{2}$. The 2-dimensional regions are implicitly colored by the domain and codomain of the functors.
        Graphically, we obtain this kind of diagrams by projecting a 3-dimensional surface diagram onto $yz$-plane.
    }.
    Natural transformations compose upwards. Black dots mark $\eta,\epsilon$ and black squares mark their trace reverse
    $\tilde{\eta},\tilde{\epsilon}$. The green strands are $J$ and $J^\vee$.
    Write $\tilde{\eta}_J\colon\Id\Rightarrow JJ^\vee$ and $\eta_J\colon\Id\Rightarrow J^\vee J$
    for the units of $J^\vee\dashv J$ and $J\dashv J^\vee$, respectively.

    The original and transposed adjunctions use the same pivotal structure.
    By ~\cite[Definition~2.1 and Proposition~5.6]{CarquevilleMuller2025orbifold},
    the left and right mates of $\xi$ coincide as natural isomorphisms
    $\otimes_{\Cat{A}}\xRightarrow{\sim}\Delta_{\Cat{A},\mathrm R}J^\vee$:
    \[
        {}^\vee\!\xi\;=\;\orbXiMateLeft
        \qquad = \qquad
        \orbXiMateRight\;=\;\xi^\vee .
    \]
    The trace calculation ensures that this equality of mates holds for the
    specific $\tilde{\eta}^{\Cat{A}}$ and $\tilde{\epsilon}^{\Cat{A}}$ of Lemma~\ref{lem:biadj-multifus}.
    \end{samepage}

    \medskip
    \begin{samepage}
    \noindent Leaving the $J$-strand unbent, we obtain the left mate $\chi$ of $\xi$ and
    the right mate $\rho$ of $\xi^{-1}$.
    \[
        \chi\;\coloneqq\;\orbMateLeft
        \qquad\qquad
        \rho\;\coloneqq\;\orbMateRight .
    \]
    The diagram for $\chi$ reads
    \[
        \chi=(\epsilon^{\Cat{A}}\cdot\Delta_{\Cat{A},\mathrm R})
        \circ(\otimes_{\Cat{A}}\cdot\xi\cdot\Delta_{\Cat{A},\mathrm R})
        \circ\bigl((\otimes_{\Cat{A}}J)\cdot\eta^{\Cat{A}}_{\mathrm R}\bigr).
    \]
    Expanding the composite adjunctions and applying the triangle identities for $J$ gives
    \begin{align*}
        \chi&=(\Delta_{\Cat{A},\mathrm R}\cdot\tilde{\epsilon}_J)
                \circ({}^\vee\!\xi\cdot J),\\
        \rho&=\bigl((\xi^{-1})^\vee\cdot J\bigr)
                \circ(\Delta_{\Cat{A},\mathrm R}\cdot\eta_J).
    \end{align*}
    By the equality of mates above and contravariance,
    ${}^\vee\!\xi\circ(\xi^{-1})^\vee=\xi^\vee\circ(\xi^{-1})^\vee=\Id_{\Delta_{\Cat{A},\mathrm R}J^\vee}$.
    \end{samepage}

    \begin{samepage}
    This cancellation leaves a closed $J$-strand in $\chi\circ\rho$.
    Here we use the pivotality of $J$ from (2), which gives
    $\tilde{\epsilon}_J=\eta_J^{-1}$ by~\cite[Definition~2.2]{CarquevilleMuller2025orbifold}.
    \[
        \chi\circ\rho
        = \Delta_{\Cat{A},\mathrm R}\cdot(\tilde{\epsilon}_J\circ\eta_J)
        =\orbJDimension
        \;\overset{\textup{(2)}}{=}\;\orbJCancel
        =\Id_{\Delta_{\Cat{A},\mathrm R}} .
    \]
    Since both factors of $\rho$ are invertible, $\chi=\rho^{-1}$.
    \end{samepage}

    \begin{samepage}
    With the trace normalization, the mate identities now give
    \begin{align*}
        (\xi\cdot\Delta_{\Cat{A},\mathrm R})\circ(J\cdot\eta^{\Cat{A}}_{\mathrm R})
          &=(\Delta_{\Cat{A}}\cdot\rho^{-1})\circ(\eta^{\Cat{A}}\cdot J),\\
        (\tilde{\epsilon}^{\Cat{A}}\cdot J)\circ(\Delta_{\Cat{A}}\cdot\rho)
          &=(J\cdot\tilde{\epsilon}^{\Cat{A}}_{\mathrm R})\circ(\xi^{-1}\cdot\Delta_{\Cat{A},\mathrm R}).
    \end{align*}
    \end{samepage}
    \begin{samepage}
    Postcompose the first identity with $\Delta_{\Cat{A}}\cdot\rho$
    and precompose the second with $\xi\cdot\Delta_{\Cat{A},\mathrm R}$.
    \[
        \begin{array}{@{}c@{\quad}c@{\quad}c@{\quad}c@{\quad}c@{}}
            \orbUnitCompare & = & \orbUnitSlide & = & \orbUnitCancel \\
            \noalign{\vskip 1.4em}
            \orbCounitCompare & = & \orbCounitSlide & = & \orbCounitCancel .
        \end{array}
    \]
    Cancelling $\rho\circ\rho^{-1}$ and $\xi^{-1}\circ\xi$ gives
    \eqref{eq:orbifold-transposed-pair} by the definition of $b$ in \eqref{def:isom-b}.
    \end{samepage}
\end{proof}

\begin{myprop}[label=prop:orbifold]{Spherical multifusion category as an orbifold datum}
    Let $\Cat{A}$ be a spherical multifusion category.
    With the adjunctions of Lemma~\ref{lem:orbifold-comparison} normalized on each
    indecomposable summand as in the proof of \textup{(O8)} below, the tuple of
    Lemma~\ref{lem:E1-Morita} is an orbifold datum in the sense of
    \cite[Definition~4.1]{CarquevilleMuller2025orbifold}.
\end{myprop}

\begin{proof}[Proof of \textup{(O4)}, \textup{(O5)} and \textup{(O8)}.]
    Equip the category reconstructed in Remark~\ref{rem:hopfish-multifus} with the
    trace specified below. Transport the duality and adjunction data along the
    oriented Eilenberg--Watts equivalence~\cite[Proposition~5.9 and Remark~5.10]{CarquevilleMuller2025orbifold}.
    It suffices to check the identities in $\nVecC{2}$, since this equivalence
    is pivotal and locally faithful.

    \begingroup
    \newcommand{\aCat}{\Cat{A}}%
    \newcommand{\tensorA}{\otimes_{\aCat}}%
    \setlength{\abovedisplayskip}{.65em plus 2pt minus 2pt}%
    \setlength{\belowdisplayskip}{.65em plus 2pt minus 2pt}%
    \medskip
    \noindent\textit{(O4) and (O5).}
    At the first cut, right $\aCat$-linearity of $\Delta_{\aCat}$ gives, up to unitors,
    \[
        \Delta_{\aCat,\mathrm L}\cong\tensorA(D\boxtimes\Id),
        \qquad
        S_1\cong\tensorA(\Id\boxtimes\tensorA)(J\boxtimes\Id),
        \qquad
        S_6=\tensorA(\Delta_{\aCat,\mathrm R}\boxtimes\Id).
    \]
    
\begin{tikzpicture}[inner sep=0pt,outer sep=0pt,text=orbInk]
  \node[font=\large\bfseries,anchor=west] at (-11.8,8.35) {The composites for $\alpha'$ and $\bar{\alpha}'$};
  \node[anchor=east] at (11.8,8.35) {Read natural transformations from bottom to top.};
  \draw[orbLine,line width=.45pt] (-11.8,7.92) -- (11.8,7.92);
  \node at (0,7.30) {$
      S_1=\tensorA\odot(\Id\boxtimes\Delta_{\aCat,\mathrm L})
      \ \cong\ 
      \tensorA\odot(\Id\boxtimes\tensorA)\odot(J\boxtimes\Id),
      \qquad S_6=\tensorA\odot(\Delta_{\aCat,\mathrm R}\boxtimes\Id)
  $};
  \node[font=\large] at (-6,6.34) {$\alpha'\colon S_1\Longrightarrow S_6$};
  \node[font=\large] at ( 6,6.34) {$\bar{\alpha}'\colon S_6\Longrightarrow S_1$};
  \draw[orbLine,line width=.45pt] (0,6.65) -- (0,-5.77);
  \node at (-6,0) {$\orbAlphaPrimeString$};
  \node at ( 6,0) {$\orbBarAlphaPrimeString$};
\end{tikzpicture}
    \noindent Under this identification, the two paths through $S_3$ give
    \[
        \begin{array}{@{}c@{\qquad}c@{}}
            \alpha'\colon S_1\Longrightarrow S_6 &
            \bar\alpha'\colon S_6\Longrightarrow S_1\\[.55em]
            \scalebox{.72}{$\orbAlphaPrimeString$} &
            \scalebox{.72}{$\orbBarAlphaPrimeString$}
        \end{array}
    \]

    \noindent The next two diagrams commute by interchange and bimodule coherence.
    At $S_3$ we omit $\tensorA(\Id\boxtimes\tensorA)$
    (Remarks~\ref{rem:orbifold-alpha-prime}, \ref{rem:orbifold-alpha-bar-prime}
    and Lemma~\ref{lem:orbifold-comparison}\textup{(1), (4)}).

    \newcommand{\orbLandscapePath}[2]{%
        \noindent\begin{minipage}[c][.99\textheight][c]{\linewidth}
            \centering
            \resizebox{.98\linewidth}{!}{$%
                \begin{gathered}
                    \orbTimeDiagram{#1}\\[.6em]
                    #2
                \end{gathered}$}%
        \end{minipage}\par
    }%
    \begin{landscape}
        \begingroup
        
\begin{tikzpicture}[
    text=orbInk,inner sep=0pt,outer sep=0pt,
    path arrow/.style={-{Latex[length=2.5mm,width=1.72mm]},line width=.73pt},
    expand/.style={path arrow,draw=orbOriginal,text=orbOriginal},
    comparison/.style={path arrow,draw=orbCorrection,text=orbCorrection},
    arrow label/.style={midway,above=4pt,inner sep=1pt},
    heading/.style={anchor=west,font=\large\bfseries},
    remark/.style={anchor=east,font=\normalsize},
    divider/.style={draw=orbLine,line width=.45pt},
    clause/.style={inner sep=1.5pt,fill=white}
  ]
  \node[heading] at (-1.98,3.92) {The time slices of $\alpha'$};
  \node[remark] at (31.98,3.92)
    {$S_1=\tensorA\odot(\Id\boxtimes\Delta_{\aCat,\mathrm L}),\qquad
      S_6=\tensorA\odot(\coprodR\boxtimes\Id)$\qquad
      Unitors and identity whiskerings are suppressed.};
  \draw[divider] (-1.98,3.49) -- (31.98,3.49);
  \foreach \i/\num in {1/One,2/Two,3/Three,4/Four,5/Five,6/Six}{
    \node (T\i) at ({6*(\i-1)},0) {$\csname orbSlice\num\endcsname$};
    \node at ({6*(\i-1)},2.76) {$S_{\i}$};
    \node (B\i) at ({6*(\i-1)},-6.52) {$\csname orbExpanded\num\endcsname$};
  }
  \foreach \row in {T,B}{
    \draw[path arrow] ($(\row1.center)+(1.97,0)$) --
      node[arrow label] {$\tilde{\eta}^{\aCat}$} ($(\row2.center)+(-1.97,0)$);
    \draw[path arrow] ($(\row2.center)+(1.97,0)$) --
      node[arrow label] {$u_{\mathrm R}$} ($(\row3.center)+(-1.97,0)$);
    \draw[path arrow] ($(\row3.center)+(1.97,0)$) --
      node[arrow label] {$\zeta_{\mathrm L}$} ($(\row4.center)+(-1.97,0)$);
  }
  \draw[path arrow] ($(T4.center)+(1.97,0)$) --
      node[arrow label] {$a^{\aCat}$} ($(T5.center)+(-1.97,0)$);
  \draw[path arrow] ($(T5.center)+(1.97,0)$) --
      node[arrow label] {$\epsilon^{\aCat}$} ($(T6.center)+(-1.97,0)$);
  \foreach \i in {1,2,3,4}{
    \draw[expand] ($(T\i.center)+(0,-2.36)$) --
      node[midway,left=5pt] {$(\phir)^{-1}$} ($(B\i.center)+(0,2.36)$);
  }
  \draw[comparison] ($(B4.center)+(1.97,0)$) --
      node[arrow label] {$\phil$} ($(B5.center)+(-2.02,0)$);
  \draw[comparison] ($(B5.center)+(2.02,0)$) --
      node[arrow label] {$\phir$} ($(B6.center)+(-2.02,0)$);
  \draw[comparison,rounded corners=4pt]
      ($(B6.center)+(0,2.36)$) -- (30,-3.26) --
      node[midway,above=4pt] {$(\phil)^{-1}$} (18.90,-3.26) -- (18.90,-2.36);
  \begin{scope}[font=\footnotesize]
    \node at (0,-9.06) {$\outerProduct(J\boxtimes\Id)$};
    \node at (6,-9.06) {$\outerProduct\bigl(J(\tensorA\coprodA\boxtimes\Id)\boxtimes\Id\bigr)$};
    \node at (12,-9.06) {$\outerProduct\bigl(J\otimes_{\aCat,\mathrm R}\coprodR\boxtimes\Id\bigr)$};
    \node at (18,-9.06) {$\tensorA(\tensorA\boxtimes\tensorA)(\coprodR\boxtimes(\coprodA 1_{\aCat})\boxtimes\Id)$};
    \node at (24,-9.06) {$\outerProduct(\coprodA\coprodR\boxtimes\Id)$};
    \node at (30,-9.06) {$\tensorA\coprodA\tensorA(\coprodR\boxtimes\Id)$};
  \end{scope}
  \begin{scope}[yshift=-.73cm]
  \draw[expand,rounded corners=4pt] (0,-8.91) -- (0,-9.59) --
      node[midway,clause] {$\outerProduct\cdot\bigl((J\cdot\etatr)\boxtimes\Id\bigr)$}
      (11.68,-9.59) -- (11.68,-8.91);
  \draw[comparison,rounded corners=4pt] (12.32,-8.91) -- (12.32,-9.59) --
      node[midway,clause] {$\outerProduct\cdot\bigl((\xi\cdot\coprodR)\boxtimes\Id\bigr)$}
      (24,-9.59) -- (24,-8.91);
  \node[heading] at (-1.98,-10.82) {The comparison at $S_3$};
  \node[remark] at (31.98,-10.82)
      {Omit the final product and the right action.\qquad
       Read the functors from left to right and the natural transformations upwards.};
  \draw[divider] (-1.98,-11.25) -- (31.98,-11.25);
  \foreach \i/\pos/\num in {1/2.1/UnitAtRight,2/10.7/ComparisonInverse,3/19.3/ExpandInverse,4/27.9/CancelXi}{
    \node (C\i) at (\pos,-14.40) {$\csname orb\num\endcsname$};
  }
  \foreach \pos in {6.4,15,23.6} {
    \node[font=\Large] at (\pos,-14.40) {$=$};
  }
  \node[anchor=base] at (2.1,-17.75) {$(\xi\cdot\coprodR)\circ(J\cdot\etatr)$};
  \node[anchor=base] at (10.7,-17.75) {$(\xi\cdot\coprodR)\circ b^{-1}\circ(\eta^{\aCat}\cdot J)$};
  \node[anchor=base] at (19.3,-17.75) {$
    (\xi\cdot\coprodR)\circ
    \underbrace{(\xi^{-1}\cdot\coprodR)\circ(\coprodA\cdot\rho^{-1})}_{b^{-1}}
    \circ(\eta^{\aCat}\cdot J)$};
  \node[anchor=base] at (27.9,-17.75) {$(\coprodA\cdot\rho^{-1})\circ(\eta^{\aCat}\cdot J)$};
\end{scope}
\end{tikzpicture}
        \orbLandscapePath{1}{%
            \orbReduction{\orbUnitAtRight}{\orbComparisonInverse}{\orbExpandInverse}{\orbCancelXi}}
        \endgroup
        \newpage
        \begingroup
        
\begin{tikzpicture}[
    text=orbInk,inner sep=0pt,outer sep=0pt,
    path arrow/.style={-{Latex[length=2.5mm,width=1.72mm]},line width=.73pt},
    expand/.style={path arrow,draw=orbOriginal,text=orbOriginal},
    comparison/.style={path arrow,draw=orbCorrection,text=orbCorrection},
    arrow label/.style={midway,above=4pt,inner sep=1pt},
    heading/.style={anchor=west,font=\large\bfseries},
    remark/.style={anchor=east,font=\normalsize},
    divider/.style={draw=orbLine,line width=.45pt},
    clause/.style={inner sep=1.5pt,fill=white}
  ]
  \node[heading] at (-1.98,3.92) {The time slices of $\bar{\alpha}'$};
  \node[remark] at (31.98,3.92)
    {$S_1=\tensorA\odot(\Id\boxtimes\Delta_{\aCat,\mathrm L}),\qquad
      S_6=\tensorA\odot(\coprodR\boxtimes\Id)$\qquad
      Unitors and identity whiskerings are suppressed.};
  \draw[divider] (-1.98,3.49) -- (31.98,3.49);
  \foreach \i/\num in {1/One,2/Two,3/Three,4/Four,5/Five,6/Six}{
    \node (T\i) at ({6*(6-\i)},0) {$\csname orbSlice\num\endcsname$};
    \node at ({6*(6-\i)},2.76) {$S_{\i}$};
    \node (B\i) at ({6*(6-\i)},-6.52) {$\csname orbExpanded\num\endcsname$};
  }
  \draw[path arrow] ($(T6.center)+(1.97,0)$) --
      node[arrow label] {$\tilde{\eta}^{\aCat}$} ($(T5.center)+(-1.97,0)$);
  \draw[path arrow] ($(T5.center)+(1.97,0)$) --
      node[arrow label] {$(a^{\aCat})^{-1}$} ($(T4.center)+(-1.97,0)$);
  \foreach \row in {T,B}{
    \draw[path arrow] ($(\row4.center)+(1.97,0)$) --
      node[arrow label] {$\zeta_{\mathrm L}^{-1}$} ($(\row3.center)+(-1.97,0)$);
    \draw[path arrow] ($(\row3.center)+(1.97,0)$) --
      node[arrow label] {$\widetilde c_{\mathrm R}$} ($(\row2.center)+(-1.97,0)$);
    \draw[path arrow] ($(\row2.center)+(1.97,0)$) --
      node[arrow label] {$\epsilon^{\aCat}$} ($(\row1.center)+(-1.97,0)$);
  }
  \foreach \i in {4,3,2,1}{
    \draw[expand] ($(T\i.center)+(0,-2.36)$) --
      node[midway,right=5pt] {$(\phir)^{-1}$} ($(B\i.center)+(0,2.36)$);
  }
  \draw[comparison,rounded corners=4pt]
      (11.10,-2.36) -- (11.10,-3.26) --
      node[midway,above=4pt] {$\phil$} (0,-3.26) -- ($(B6.center)+(0,2.36)$);
  \draw[comparison] ($(B6.center)+(2.02,0)$) --
      node[arrow label] {$(\phir)^{-1}$} ($(B5.center)+(-2.02,0)$);
  \draw[comparison] ($(B5.center)+(2.02,0)$) --
      node[arrow label] {$(\phil)^{-1}$} ($(B4.center)+(-1.97,0)$);
  \begin{scope}[font=\footnotesize]
    \node at (0,-9.06) {$\tensorA\coprodA\tensorA(\coprodR\boxtimes\Id)$};
    \node at (6,-9.06) {$\outerProduct(\coprodA\coprodR\boxtimes\Id)$};
    \node at (12,-9.06) {$\tensorA(\tensorA\boxtimes\tensorA)(\coprodR\boxtimes(\coprodA 1_{\aCat})\boxtimes\Id)$};
    \node at (18,-9.06) {$\outerProduct\bigl(J\otimes_{\aCat,\mathrm R}\coprodR\boxtimes\Id\bigr)$};
    \node at (24,-9.06) {$\outerProduct\bigl(J(\tensorA\coprodA\boxtimes\Id)\boxtimes\Id\bigr)$};
    \node at (30,-9.06) {$\outerProduct(J\boxtimes\Id)$};
  \end{scope}
  \begin{scope}[yshift=-.73cm]
  \draw[comparison,rounded corners=4pt] (6,-8.91) -- (6,-9.59) --
      node[midway,clause] {$\outerProduct\cdot\bigl((\xi^{-1}\cdot\coprodR)\boxtimes\Id\bigr)$}
      (17.68,-9.59) -- (17.68,-8.91);
  \draw[expand,rounded corners=4pt] (18.32,-8.91) -- (18.32,-9.59) --
      node[midway,clause] {$\outerProduct\cdot\bigl((J\cdot\tepsR)\boxtimes\Id\bigr)$}
      (30,-9.59) -- (30,-8.91);
  \node[heading] at (-1.98,-10.82) {The comparison at $S_3$};
  \node[remark] at (31.98,-10.82)
      {Omit the final product and the right action.\qquad
       Read the functors from left to right and the natural transformations upwards.};
  \draw[divider] (-1.98,-11.25) -- (31.98,-11.25);
  \foreach \i/\pos/\num in {1/2.1/CounitAtRight,2/10.7/Comparison,3/19.3/ExpandComparison,4/27.9/CancelXi}{
    \node (C\i) at (\pos,-14.40) {$\csname orb\num\endcsname$};
  }
  \foreach \pos in {6.4,15,23.6} {
    \node[font=\Large] at (\pos,-14.40) {$=$};
  }
  \node[anchor=base] at (2.1,-17.75) {$(J\cdot\tepsR)\circ(\xi^{-1}\cdot\coprodR)$};
  \node[anchor=base] at (10.7,-17.75) {$(\teps\cdot J)\circ b\circ(\xi^{-1}\cdot\coprodR)$};
  \node[anchor=base] at (19.3,-17.75) {$
    (\teps\cdot J)\circ
    \underbrace{(\coprodA\cdot\rho)\circ(\xi\cdot\coprodR)}_{b}
    \circ(\xi^{-1}\cdot\coprodR)$};
  \node[anchor=base] at (27.9,-17.75) {$(\teps\cdot J)\circ(\coprodA\cdot\rho)$};
  \end{scope}
\end{tikzpicture}
        \orbLandscapePath{-1}{%
            \orbReduction{\orbCounitAtRight}{\orbComparison}{\orbExpandComparison}{\orbCancelXi}}
        \endgroup
    \end{landscape}

    \noindent By $\aCat$-bilinearity of $\epsilon^{\aCat}$ and
    $\tilde\eta^{\aCat}$ (Lemma~\ref{lem:biadj-multifus}),
    \[
        \begin{array}{@{}c@{\;}c@{\;}c@{\;}c@{\;}c@{}}
            \orbLoopLeft
              &\xrightarrow{\;a^{\aCat}\;}\;\orbActLeft\;\xrightarrow{\;\phi_r^{\aCat}\;}&
            \orbLoopMiddle
              &\xleftarrow{\;\phi_l^{\aCat}\;}\;\orbActRight\;\xleftarrow{\;(a^{\aCat})^{-1}\;}&
            \orbLoopRight\\[.25em]
            \scriptstyle
            \epsilon^{\aCat}\boxtimes\Id\,\Big\downarrow\,\Big\uparrow\,
            \tilde\eta^{\aCat}\boxtimes\Id
              &&\scriptstyle\epsilon^{\aCat}\,\Big\downarrow\,\Big\uparrow\,\tilde\eta^{\aCat}
              &&\scriptstyle\Id\boxtimes\epsilon^{\aCat}\,\Big\downarrow\,\Big\uparrow\,
              \Id\boxtimes\tilde\eta^{\aCat}\\[.45em]
            \orbProduct &=& \orbProduct &=& \orbProduct .
        \end{array}
    \]
    \medskip Thus, we compute $\alpha'$ and $\bar{\alpha}'$ as follows;
    \[
        \resizebox{.995\linewidth}{!}{$\displaystyle
          \begin{aligned}
            \alpha'     &=\orbPrimeCalculation{1}\\[1.7em]
            \bar\alpha' &=\orbPrimeCalculation{-1}
          \end{aligned}
        $}
    \]
    Now it is clear that $\alpha'$ and $\bar{\alpha}'$ are mutual inverse.
    \endgroup

    \medskip
    \noindent\textit{(O8).}
    We first compare the three bubbles with the unscaled traces of
    Lemma~\ref{lem:orbifold-comparison}. For $f\in\End_{\Cat{A}}(x)$, apply
    \eqref{eq:orbifold-trace-reverse} to $\Delta_{\Cat{A}}\dashv\otimes_{\Cat{A}}$
    with $h=(\tilde{\eta}^{\Cat{A}})_x\circ f$.
    Part (3) of the lemma and the triangle for $\Delta_{\Cat{A}}$ give
    \begin{align*}
        \Theta^{\Cat{A}}_x
        \bigl(\epsilon^{\Cat{A}}_x\circ(\tilde{\eta}^{\Cat{A}})_x\circ f\bigr)
        &=\Theta^{\Cat{A}^{\boxtimes 2}}_{\Delta_{\Cat{A}}(x)}
        \bigl((\tilde{\epsilon}^{\Cat{A}})_{\Delta_{\Cat{A}}(x)}
        \circ\Delta_{\Cat{A}}\bigl((\tilde{\eta}^{\Cat{A}})_x\bigr)
        \circ\Delta_{\Cat{A}}(f)\bigr)\\
        &=\Theta^{\Cat{A}^{\boxtimes 2}}_{\Delta_{\Cat{A}}(x)}
        \bigl(\Delta_{\Cat{A}}(f)\bigr).
    \end{align*}
    For the other two bubbles, part (4) uses mutually trace-reversed
    adjunctions on each transpose. The same calculation with
    $\otimes_{\Cat{A},s}\dashv\Delta_{\Cat{A},s}$ gives the product trace
    of $\otimes_{\Cat{A},s}(f)$ for $s=\mathrm L,\mathrm R$.
    Both traces equal the last expression above. Indeed,
    \[
        (D\boxtimes\Id)\otimes_{\Cat{A},\mathrm L}
        \ \cong\ \Delta_{\Cat{A}}
        \ \xleftarrow[\sim]{\ \xi\ }\ J\otimes_{\Cat{A},\mathrm R}.
    \]
    To obtain the left isomorphism, take right adjoints of
    $\Delta_{\Cat{A},\mathrm L}\cong\otimes_{\Cat{A}}(D\boxtimes\Id)$
    from the first cut and use that $D$ is an equivalence.
    Both $D\boxtimes\Id$ and $J$ preserve product traces by part (2).
    Cyclicity and nondegeneracy therefore give
    \[
        \orbBubble \qquad=\qquad \orbBubbleL \qquad=\qquad \orbBubbleR\, .
    \]

    Work on one indecomposable summand of $\Cat{A}$ at a time, writing
    $1_{\Cat{A}}=\bigoplus_{i\in I}1_i$ on that summand.
    By bilinearity of $\epsilon^{\Cat{A}}$ and $\tilde{\eta}^{\Cat{A}}$,
    the common bubble is a bimodule endomorphism of $\Id_{\Cat{A}}$,
    hence a scalar $c$ times the identity. Indeed, its values on $1_i$ and $1_j$
    act by the same scalar on each nonzero $x\in\Cat{A}_{ij}$, and indecomposability
    connects all the $1_i$.
    Evaluate the trace identity above at $x=1_{\Cat{A}}$ and $f=\Id$.
    Since $\Delta_{\Cat{A}}(1_{\Cat{A}})\cong\bigoplus_a a^*\boxtimes a$, we get
    \[
        |I|\,c=\sum_{a\in\Simp(\Cat{A})}d_a^2
          =\sum_{i,j\in I}\dim(\Cat{A}_{ij})
          =|I|^2\dim(\Cat{A}_{ii})\ne0 \qquad (i\in I).
    \]
    Here $d_a^2$ is the squared norm of $a$ by sphericity, and all blocks have
    the same dimension by~\cite[Theorem~2.3 and Proposition~2.17]{EtingofNikschychOstrik2002}.

    Finally replace $\Theta^{\Cat{A}}$ by $c^{-1}\Theta^{\Cat{A}}$ on this summand
    and use the corresponding product and pullback traces.
    The trace on $x$ scales by $c^{-1}$ and the product trace on $\Delta_{\Cat{A}}(x)$
    by $c^{-2}$. Thus each bubble scales by $c^{-1}$ and becomes $\Id_{\Id_{\Cat{A}}}$.
    Products between distinct summands vanish, so these choices are independent.

    Explicitly, keep $\eta^{\Cat{A}},\epsilon^{\Cat{A}}$ fixed. By
    \eqref{eq:orbifold-trace-reverse}, the new $\tilde{\eta}^{\Cat{A}}$
    and $\tilde{\epsilon}^{\Cat{A}}$ are the old ones multiplied by $c^{-1}$ and $c$,
    respectively. On the corresponding fold summands choose $c\,u_s$ in place
    of $u_s$, so $c_s$ scales by $c^{-1}$. The product trace on the source of
    the evaluation scales by $c^{-2}$, while the trace on $\nVecC{1}$ stays fixed.
    Hence \eqref{eq:orbifold-trace-reverse} multiplies $\widetilde c_s$ by $c$
    and the triangle multiplies $\widetilde u_s$ by $c^{-1}$.
    Consequently, 
    $\eta_s^{\mathcal A}$ and $\epsilon_s^{\mathcal A}$ remain unchanged, whereas $\widetilde\eta_s^{\mathcal A}$ and $\widetilde\epsilon_s^{\mathcal A}$ scale by $c^{-1}$ and $c$, respectively. 
    These factors cancel in the composite defining $\rho$, so that $\xi,\, \rho,\, b$ and both paths through $S_3$ remain unchanged.
    In $\alpha''$ the two factors cancel, and $\bar\alpha''$ uses only the
    original adjunction. This proves (O8) simultaneously with the other identities.
\end{proof}

\begin{myremark}[label=rem:orbifold-coproduct,breakable=false]{The two coproducts on the endomorphism algebra}
    In Lemma~\ref{lem:E1-Morita}, the object of the Morita $2$-category is the
    separable algebra $(A,\mu_A,\eta^A_{\mathbb C})$, where $A=\End_{\Cat{A}}(g)$.
    The choice of section $s$ determines the idempotents $s_i\circ p_i$ used
    to realize the relative tensor products. Changing $s$ leaves these products
    canonically isomorphic but can change the coproduct $\Delta_A=F_g(s_g)$.
    On the Calabi--Yau side of Proposition~\ref{prop:orbifold}, the orbifold
    conditions \textup{(O1)}--\textup{(O8)} apply to the $\mathbb{E}_1$-algebra
    in $\mathrm{CYcats}$.
    Transporting it back along the oriented Eilenberg--Watts equivalence
    need not recover the chosen $\Delta_A$.

    For example, let $g=\bigoplus_a a^{\oplus n_a}$. On a block with $n_a>1$,
    the section in the proof of Proposition~\ref{prop:fin-ss-separable} selects
    one copy of $a$. In matrix units adapted to this choice,
    $\Delta_A(E^a_{ij})=E^a_{i1}\otimes E^a_{1j}$.
    This coproduct has no counit by Proposition~\ref{prop:1+1d-unit}.
    Averaging over the $n_a$ copies as in \exref{ex:1+1d-unital} gives the
    $\Delta$-separable symmetric Frobenius structure
    \[
        \Delta'(E^a_{ij})=\frac{1}{n_a}\sum_{k=1}^{n_a}E^a_{ik}\otimes E^a_{kj},
        \qquad \epsilon'(E^a_{ij})=n_a\delta_{ij}.
    \]

    Now take $g=\bigoplus_{a\in\Simp(\Cat{A})}a$ as in the pivotal quasi-inverse
    of~\cite[Remark~5.10]{CarquevilleMuller2025orbifold}.
    Write $A=\bigoplus_a\mathbb C e_a$ and $t_a=\Theta^{\Cat{A}}_a(\Id_a)$.
    With the rescaling in \textup{(O8)}, $t_a=d_a/c$ on each indecomposable summand.
    On $\mathbb C e_a$ a Frobenius counit of weight $\lambda_a$ induces a
    Calabi--Yau trace of weight $\lambda_a^2$~\cite[Example~5.4]{CarquevilleMuller2025orbifold}.
    Thus the quasi-inverse uses
    \[
        \lambda_a^2=t_a,\qquad
        \epsilon_{\mathrm{or}}(e_a)=\lambda_a,\qquad
        \Delta_{\mathrm{or}}(e_a)=\lambda_a^{-1}e_a\otimes e_a.
    \]
    The equivalence $\Gamma$ of~\cite[Section~5.1.1]{CarquevilleMuller2025orbifold}
    records the window element $\omega=\mu_A\Delta_{\mathrm{or}}(1_A)
    =\sum_a\lambda_a^{-1}e_a$ as Euler data.
    The normalized maps
    \[
        \Delta_{\mathrm{or}}(e_a\omega^{-1})=e_a\otimes e_a,
        \qquad \epsilon_{\mathrm{or}}(e_a\omega)=1
    \]
    recover the coproduct of the condensation and its counit, as in \remref{rem:MRV}.
\end{myremark}

\begin{myremark}[label=rem:MRV,breakable=false]{The internal Levin--Wen construction}
    Let $\Cat{A}$ be a spherical fusion category with $g=\bigoplus_{a\in\Simp(\Cat{A})}a$.
    We express the orbifold datum of Proposition~\ref{prop:orbifold} from
    \eqref{eq:3cond-framed} and \eqref{eq:2cond-framed} in the notation of
    Mulevi\v{c}ius, Runkel and Vo\ss{} (MRV)~\cite[Sections 2.3 and 3.2.2]{MRV2023internallevinwenmodels}.
    In their notation, we take $\Cat{C}=\nVecC{1}$, $\Cat{S}=\Cat{A}$ and
    $\mathbb A_{\Cat{S}}=(A,T,\alpha_{\mathrm{MRV}},\bar\alpha_{\mathrm{MRV}},\psi,\phi)$.

    \smallskip
    \noindent\textit{Algebra and bimodule.}
    MRV's $1_a$ is the idempotent $e_a=i_a\circ p_a$ in $A$.
    The product is diagonal, with $\eta^A_{\mathbb C}(1)=\sum_a e_a$. We obtain
    \begin{align*}
        A &= \End_{\Cat{A}}(g)=\bigoplus_a\mathbb C e_a,
        & \Delta_A(e_a)&=e_a\otimes e_a,\qquad \epsilon_A(e_a)=1,\\
        T &= \Hom{\Cat{A}}(g,g\otimes g),
        & e_k\triangleright_0 t &= t\btr e_k,\qquad
          t\triangleleft_r e_i=e_i\btl_r t \quad (r=1,2).
    \end{align*}
    Thus $t\mapsto(p_i\otimes p_j)\circ t\circ i_k$ identifies
    $e_k\triangleright_0 T\triangleleft_1 e_i\triangleleft_2 e_j$ with
    $\Hom{\Cat{A}}(k,i\otimes j)$. Our $U$ and $u^l,u^r$ record the monoidal
    unit and unitors of $\Cat{S}$.

    \smallskip
    \noindent\textit{Euler weights.}
    Write $d_a$ for the spherical dimension of $a$ before the rescaling in
    \textup{(O8)}. MRV choose $\psi \in \Aut_{A|A}(A)$ and $\phi \in \mathbb{C}^\times$ satisfying
    \[
        \psi^2(e_a)=d_a e_a,\qquad
        \phi^2=\dim(\Cat{A})^{-1},\qquad c=\dim(\Cat{A})=\sum_a d_a^2 .
    \]
    For the unscaled adjunction, $\gamma^{\Cat{A}}=\phi^2\tilde{\eta}^{\Cat{A}}$
    by Corollary~\ref{col:LW-cond-bilinear}, with coefficient $\phi^2 d_a$
    in \eqref{constr:3cond-2sec}.

    \smallskip
    \noindent\textit{Associator.}
    Write $T\otimes_r T\coloneqq T_{\btl_r}\otimes_A T$ for $r=1,2$.
    MRV use $\psi_0(t)\coloneqq\psi(1_A)\triangleright_0 t$ and
    $\psi_r(t)\coloneqq t\triangleleft_r\psi(1_A)$. 
    
    In terms of our generalized $F$-symbol $\alpha$,
    \begin{align*}
        \alpha_{\mathrm{MRV}}
        &=(\psi_1^{-2}\otimes_1\Id_T)\circ\alpha^{-1}
        \colon T\otimes_2 T\longrightarrow T\otimes_1 T,\\
        \bar{\alpha}_{\mathrm{MRV}}
        &=(\psi_2^{-2}\otimes_2\Id_T)\circ\alpha
        \colon T\otimes_1 T\longrightarrow T\otimes_2 T.
    \end{align*}
    Indeed, the trace-dual of $\iota^{ij}_{k;\mu}$ in
    \cite[(3.19)--(3.22)]{MRV2023internallevinwenmodels} is $d_k^{-1}\pi^{ij}_{k;\mu}$.
    Closing the two trees cancels the factor for the outer label, leaving the
    reciprocal dimension of the intermediate label of the output tree.

    \smallskip
    \noindent\textit{Vertex spaces.}
    For the lattice model MRV take $\Lambda=A$ and $\gamma_{\mathrm{MRV}}=\psi$ on the regular left module.
    For $N\coloneqq\max_{i,j,k}N_{ij}^k$, they choose splittings
    \[
        \Hom{\Cat{A}}(k,i\otimes j)
        \xrightarrow{\ \iota_{ijk}\ }\mathbb C^N
        \xrightarrow{\ \pi_{ijk}\ }\Hom{\Cat{A}}(k,i\otimes j),
        \qquad \pi_{ijk}\circ\iota_{ijk}=\Id .
    \]
    Taking direct sums gives $T\xrightarrow{\iota}X=\bigoplus_{i,j,k}\mathbb C^N\xrightarrow{\pi}T$.
    Under the trace pairing, the images of $\iota\circ\pi$ and its dual are
    $T\cong\mathcal H_{\mathrm{odd}}^{\mathrm{cond}}$ and
    $T^*\cong\mathcal H_{\mathrm{even}}^{\mathrm{cond}}$ in \eqref{eq:LW-cond-site-spaces},
    respectively~\cite[(3.22)--(3.24), (5.10)]{MRV2023internallevinwenmodels}.

    \smallskip
    \noindent\textit{Local hamiltonian.}
    Under the above correspondence, our plaquette operator \eqref{eq:shrinked-plaquette-unzip2} can be directly related to~\cite[Figure 3.1]{MRV2023internallevinwenmodels}.
\end{myremark}

\documentclass[../main]{subfiles}

\ifSubfilesClassLoaded{%
    \usepackage{xr}
    \externaldocument[main-][nocite]{../out/main}[../../out/main.pdf]
    \newcommand{\maindocref}[1]{\ref{main-#1}}
    \newcommand{\maindoceqref}[1]{\eqref{main-#1}}
}{}

\begin{document}

\providecommand{\maindocref}[1]{\ref{#1}}
\providecommand{\maindoceqref}[1]{\eqref{#1}}

\section{Detailed computation of the {$B_p$} operators}
\label{app:detailedComputation}

\subsection{Generalized {$F$}-symbols of a multifusion category}
\label{app:multifusion-symbols}

We fix a multifusion category $\Cat{A}$ and a progenerator $g$ as in Proposition~\maindocref{prop:fin-ss-separable}.
For each object occurring below, we choose injections $\iota_{a;\mu}$ and composition-dual projections $\pi_{a;\mu}$ onto its simple summands.
We use the canonical identification $(x\otimes y)^*\cong y^*\otimes x^*$.

\subsubsection{Co-{$F$}-symbol}

\begin{myprop}[label=prop:cF]{co-{$F$}-symbol of a multifusion category}
    Under the choice of the 2-condensation in Proposition~\maindocref{prop:fin-ss-separable},
    the co-$F$-symbol of Definition~\maindocref{def:co-F-symbol} can be computed as follows:
    \begin{align}
        &\varphi \otimes_{\mathbb{C}} \psi \otimes_{\mathbb{C}} \phi
        \\
        &\lmto 
        \sum_{c \in \Simp(\Cat{A})} \sum_{\mu=1}^{\dim_{\mathbb{C}} \Hom{\Cat{A}} (c,\, a \otimes b^*)}
        \mathfig[width=.5\linewidth]{./tikz/multifus/out/coF-output.pdf},
    \end{align}
    which defines an isomorphism
    \begin{align}
        &\bigoplus_{a,\, b \in \Simp(\Cat{A})} \Hom{\Cat{A}} (g,\, g \otimes a^*) \otimes_{\mathbb{C}} \Hom{\Cat{A}} (g,\, a \otimes b^*) \otimes_{\mathbb{C}} \Hom{\Cat{A}} (g,\, b) \\
        &\xrightarrow{\cong} \bigoplus_{b,\, c \in \Simp(\Cat{A})} \Hom{\Cat{A}} \bigl(g,\, (g \otimes b^*) \otimes c^*\bigr) \otimes_{\mathbb{C}} \Hom{\Cat{A}} (g,\, c) \otimes_{\mathbb{C}} \Hom{\Cat{A}} (g,\, b).
    \end{align}
\end{myprop}

This is the whiskering of the mate formula \maindoceqref{eq:coassoc-multifus}.
Expanding the unit by \maindoceqref{eq:unit-general} gives the displayed sum.

\begin{proof}
    We evaluate the coassociator \maindoceqref{eq:coassoc-multifus} on $G_g(\mathbb{C}) = g \in \Obj{\Cat{A}}$, and then apply $F_g^{\boxtimes 3} \colon \Cat{A}^{\boxtimes 3} \lto \nVecC{1}^{\boxtimes 3}$.
    Note that the representable functor $F_g$ acts on 1-morphisms in $\Cat{A}$ as a post-composition.

    Decomposing $\eta_1 = \eta_{12} \circ \eta_{11}$ and $\epsilon_2 = \epsilon_{22} \circ \epsilon_{21}$ into two steps as was shown in \maindoceqref{eq:eta_1} and \maindoceqref{eq:epsilon_2}, we can compute
    \begin{align}
        &\mathfig[width=.5\linewidth]{./tikz/multifus/out/cof-p1-01.pdf}
        \\
        &\overset{F_g^{\boxtimes3}\bigl((\eta_{11} \odot \Id)_{G_g(\mathbb{C})}\bigr)}{\lmto}
        \sum_{c;\, \mu}\mathfig[width=.5\linewidth]{./tikz/multifus/out/cof-p1-02.pdf}
        \\
        &\overset{F_g^{\boxtimes3}\bigl((\eta_{12} \odot \Id)_{G_g(\mathbb{C})}\bigr)}{\lmto}
        \sum_{c;\, \mu}\mathfig[width=.5\linewidth]{./tikz/multifus/out/cof-p1-03.pdf}
        \\
        &\overset{F_g^{\boxtimes3}\bigl((\Id \odot a^{\Cat{A}}\odot \Id)_{G_g(\mathbb{C})}\bigr)}{\lmto}
        \sum_{c;\, \mu}\mathfig[width=.5\linewidth]{./tikz/multifus/out/cof-p2-01.pdf}
        \\
        &\overset{F_g^{\boxtimes3}\bigl((\Id \odot \epsilon_{21})_{G_g(\mathbb{C})}\bigr)}{\lmto}
        \sum_{c;\, \mu}\mathfig[width=.5\linewidth]{./tikz/multifus/out/cof-p2-02.pdf}
        \\
        &\overset{F_g^{\boxtimes3}\bigl((\Id \odot \epsilon_{22})_{G_g(\mathbb{C})}\bigr)}{\lmto}
        \sum_{c;\, \mu}\mathfig[width=.5\linewidth]{./tikz/multifus/out/cof-p2-03.pdf}.
    \end{align}
    Here we abbreviate the unitors.
    At the second step, we use the naturality of the associator.
\end{proof}

\begin{mycol}[label=col:cF]{co-{$F$}-symbol of a multifusion category}
    The isomorphism in Proposition~\ref{prop:cF} equals the following:
    \begin{align}
        &\varphi \otimes_{\mathbb{C}} \psi \otimes_{\mathbb{C}} \phi
        \\
        &\lmto \sum_{c \in \Simp(\Cat{A})} \sum_{\mu=1}^{\dim_{\mathbb{C}} \Hom{\Cat{A}} (c,\, a \otimes b^*)}
        \mathfig[width=.5\linewidth]{./tikz/multifus/out/coF-output-reduced.pdf}.
    \end{align}
\end{mycol}

The mate notation in the reduced diagrams is fixed by the following formulas.
For the canonical injection $\iota_{c;\, \mu} \colon c\lto a\otimes b^*$ 
, we write the mate of it as
\begin{align}
    \label{eq:iota-mate}
    \mathfig[]{./tikz/multifus/out/iota-mate.pdf}.
\end{align}
The 1-morphism $(\iota_{c;\, \mu})^{\vee *}$ is the left dual of $(\iota_{c;\, \mu})^\vee$ and computed as
\begin{align}
    \mathfig[]{./tikz/multifus/out/iota-mate-dual.pdf}.\label{eq:iota-mate-dual}
\end{align}
The unitors are suppressed in these two formulas.
These rotations use only the duality maps of the adjunction; no pivotal structure is required.

\begin{proof}
    Straightforward computation by using the naturality of the associator, the pentagon identity of the associator, the triangle identities of the unitors, and the zigzag identity of evaluation and coevaluation maps.
    \begin{align}
        \mathfig[width=.6\linewidth]{./tikz/multifus/out/cof-bare-marked.pdf}
    \end{align}
    Firstly we reduce the marked region above as follows:
    \begin{align}
        &
        \mathfig[width=.35\linewidth]{./tikz/multifus/out/cof-reduction-p5-01.pdf} 
        \overset{\text{P.}}{=} 
        \mathfig[width=.35\linewidth]{./tikz/multifus/out/cof-reduction-p5-02.pdf} 
        \\
        &\overset{\text{nat.}}{=}
        \mathfig[width=.35\linewidth]{./tikz/multifus/out/cof-reduction-p6-01.pdf} 
        \overset{\text{nat. \& T.}}{=}
        \mathfig[width=.35\linewidth]{./tikz/multifus/out/cof-reduction-p6-02.pdf} 
        \\
        &\overset{\text{P.}}{=}
        \mathfig[width=.35\linewidth]{./tikz/multifus/out/cof-reduction-p6-03.pdf} 
        \overset{\text{nat. \& T.}}{=} 
        \mathfig[width=.35\linewidth]{./tikz/multifus/out/cof-reduction-p6-04.pdf} 
        \\
        &\overset{\text{nat. \& T.}}{=} 
        \mathfig[width=.35\linewidth]{./tikz/multifus/out/cof-reduction-p7-01.pdf} 
        \overset{\text{Z.}}{=}  (a^{\Cat{A}}_{g \otimes a^*,\, a,\, b^*})^{-1}.
    \end{align}
    Here we abbreviate the use of the pentagon identity as P., the triangle identity as T., the naturality of $a^{\Cat{A}}$ as nat., and the zigzag identity as Z.
    Therefore, the result of the Proposition~\ref{prop:cF} reduces to
    \begin{align}
        &\mathfig[width=.6\linewidth]{./tikz/multifus/out/cof-reduction-p7-02.pdf} 
        \\
        &\lmto \sum_{c;\, \mu}
        \mathfig[width=.6\linewidth]{./tikz/multifus/out/cof-reduction-p7-03.pdf}.
    \end{align}
    We can apply further reduction as follows:
    \begin{align}
        &
        \mathfig[width=.25\linewidth]{./tikz/multifus/out/cof-reduction-p8-01.pdf} 
        \overset{\text{P.}}{=} 
        \mathfig[width=.25\linewidth]{./tikz/multifus/out/cof-reduction-p8-02.pdf} 
        \\
        &\overset{\text{nat. \& T.}}{=}
        \mathfig[width=.25\linewidth]{./tikz/multifus/out/cof-reduction-p8-03.pdf} 
        \overset{\text{P.}}{=}
        \mathfig[width=.25\linewidth]{./tikz/multifus/out/cof-reduction-p8-04.pdf} 
        \\
        &\overset{\text{nat.}}{=}
        \mathfig[width=.25\linewidth]{./tikz/multifus/out/cof-reduction-p8-05.pdf} 
        \overset{\text{nat. \& T.}}{=} 
        \mathfig[width=.25\linewidth]{./tikz/multifus/out/cof-reduction-p9-01.pdf} 
        \\
        &\overset{\text{nat.}}{=} 
        \mathfig[width=.25\linewidth]{./tikz/multifus/out/cof-reduction-p9-02.pdf} 
        =  
        \mathfig[width=.25\linewidth]{./tikz/multifus/out/cof-reduction-p9-03.pdf}.
    \end{align}
\end{proof}

\subsubsection{The inverse of the co-{$F$}-symbol}

\begin{myprop}[label=prop:cFinv]{The inverse co-{$F$}-symbol of a multifusion category}
    Under the same choice of the 2-condensation, the inverse co-$F$-symbol is computed by
    \begin{align}
        &\varphi\otimes_{\mathbb C}\psi\otimes_{\mathbb C}\phi
        \\
        &\lmto
        \sum_{a\in\Simp(\Cat{A})}
        \sum_{\mu=1}^{\dim_{\mathbb C}\Hom{\Cat{A}}(a,\,c\otimes b)}
        \mathfig[width=.5\linewidth]{./tikz/multifus/out/coFinv-output.pdf}.
    \end{align}
    It defines an isomorphism
    \begin{align}
        &\bigoplus_{b,c\in\Simp(\Cat{A})}
        \Hom{\Cat{A}}\bigl(g,\,(g\otimes b^*)\otimes c^*\bigr)
        \\
        &\qquad\otimes_{\mathbb C}\Hom{\Cat{A}}(g,\,c)
        \otimes_{\mathbb C}\Hom{\Cat{A}}(g,\,b)
        \\
        &\xrightarrow{\cong}
        \bigoplus_{a,b\in\Simp(\Cat{A})}
        \Hom{\Cat{A}}(g,\,g\otimes a^*)
        \\
        &\qquad\otimes_{\mathbb C}\Hom{\Cat{A}}(g,\,a\otimes b^*)
        \otimes_{\mathbb C}\Hom{\Cat{A}}(g,\,b),
    \end{align}
    inverse to the isomorphism in Proposition~\ref{prop:cF}.
    Here $\iota_{a;\mu}\colon a\lto c\otimes b$ and
    $\pi_{a;\mu}\colon c\otimes b\lto a$ are composition-dual.
\end{myprop}

This is the whiskering of the mate formula \maindoceqref{eq:cinv-multifus}.
Expanding the unit by \maindoceqref{eq:unit-general} gives the displayed sum.

\begin{proof}
    Similar compuation to the Proposition~\ref{prop:cF}:
    \begin{align}
        &\mathfig[width=.5\linewidth]{./tikz/multifus/out/cofinv-p3-01.pdf}
        \\
        &\overset{F_g^{\boxtimes3}\bigl((\Id \odot \eta_{21})_{G_g(\mathbb{C})}\bigr)}{\lmto}
        \mathfig[width=.5\linewidth]{./tikz/multifus/out/cofinv-p3-02.pdf}
        \\
        &\overset{F_g^{\boxtimes3}\bigl((\Id \odot \eta_{22})_{G_g(\mathbb{C})}\bigr)}{\lmto}
        \sum_{c;\, \mu}\mathfig[width=.5\linewidth]{./tikz/multifus/out/cofinv-p3-03.pdf}
        \\
        &\overset{F_g^{\boxtimes3}\bigl((\Id \odot (a^{\Cat{A}})^{-1} \odot \Id)_{G_g(\mathbb{C})}\bigr)}{\lmto}
        \sum_{c;\, \mu}\mathfig[width=.5\linewidth]{./tikz/multifus/out/cofinv-p3-04.pdf}
        \\
        &\overset{F_g^{\boxtimes3}\bigl((\epsilon_{11} \odot \Id)_{G_g(\mathbb{C})}\bigr)}{\lmto}
        \sum_{c;\, \mu}\mathfig[width=.5\linewidth]{./tikz/multifus/out/cofinv-p3-05.pdf}
        \\
        &\overset{F_g^{\boxtimes3}\bigl((\epsilon_{12} \odot \Id)_{G_g(\mathbb{C})}\bigr)}{\lmto}
        \sum_{c;\, \mu}\mathfig[width=.5\linewidth]{./tikz/multifus/out/cofinv-p3-06.pdf}.
    \end{align}
\end{proof}

\begin{mycol}[label=col:cFinv]{The inverse co-{$F$}-symbol}
    The isomorphism in Proposition~\ref{prop:cFinv} equals the following:
    \begin{align}
        &\varphi\otimes_{\mathbb C}\psi\otimes_{\mathbb C}\phi
        \\
        &\lmto
        \sum_{a\in\Simp(\Cat{A})}
        \sum_{\mu=1}^{\dim_{\mathbb C}\Hom{\Cat{A}}(a,\,c\otimes b)}
        \mathfig[width=.5\linewidth]{./tikz/multifus/out/coFinv-output-reduced.pdf}.
    \end{align}
\end{mycol}

The reduction uses naturality of the associator and the triangle identities.

The mate notation in the reduced diagrams is fixed by the following formulas.
For the canonical projection $\pi_{a;\, \mu} \colon c\otimes b \lto a$, we write the mate of it as
\begin{align}
    \label{eq:pi-mate}
    \mathfig[]{./tikz/multifus/out/pi-mate.pdf}.
\end{align}
The 1-morphism $(\iota_{a;\, \mu})^{*}$ is the left dual of $\iota_{a;\, \mu} \colon a \lto c \otimes b$ defined by
\begin{align}
    \label{eq:iota-dual}
    \mathfig[]{./tikz/multifus/out/iota-dual.pdf}.
\end{align}
The unitors are suppressed in these two formulas.

\begin{proof}
    Similar to the proof of Corollary~\ref{col:cF}:
\end{proof}

\subsubsection{Right Frobenius symbol}

\begin{myprop}[label=prop:rF]{Right Frobenius symbol of a multifusion category}
    Under the same choice of the 2-condensation, the right Frobenius symbol
    of Definition~\maindocref{def:Frob-symbol} is computed by
    \begin{align}
        &\varphi\otimes_{\mathbb C}\psi
        \\
        &\lmto
        \sum_{b\in\Simp(\Cat{A})}
        \sum_{\mu=1}^{\dim_{\mathbb C}\Hom{\Cat{A}}(b,\,a\otimes g)}
        \mathfig[width=.5\linewidth]{./tikz/multifus/out/rF-output.pdf}.
    \end{align}
    It defines an isomorphism
    \begin{align}
        &\bigoplus_{a\in\Simp(\Cat{A})}
        \Hom{\Cat{A}}(g,\,g\otimes a^*)
        \otimes_{\mathbb C}\Hom{\Cat{A}}(g,\,a\otimes g)
        \\
        &\xrightarrow{\cong}
        \bigoplus_{b\in\Simp(\Cat{A})}
        \Hom{\Cat{A}}\bigl(g,\,(g\otimes g)\otimes b^*\bigr)
        \otimes_{\mathbb C}\Hom{\Cat{A}}(g,\,b).
    \end{align}
    Here $\iota_{b;\mu}\colon b\lto a\otimes g$ and
    $\pi_{b;\mu}\colon a\otimes g\lto b$ are composition-dual.
\end{myprop}

The formula follows by whiskering \maindoceqref{eq:rFrob-multifus} and expanding
the unit using \maindoceqref{eq:unit-general}.

\begin{proof}
    Similar compuation to the Proposition~\ref{prop:cF}:
    \begin{align}
        &\mathfig[width=.5\linewidth]{./tikz/multifus/out/rf-p15-01.pdf}
        \\
        &\overset{F_g^{\boxtimes2}\bigl((\eta^{\Cat{A}} \odot \Id)_{G_g(\mathbb{C})^{\boxtimes 2}}\bigr)}{\lmto}
        \sum_{b;\, \mu}\mathfig[width=.5\linewidth]{./tikz/multifus/out/rf-p15-02.pdf}
        \\
        &\overset{F_g^{\boxtimes2}\bigl((\Id \odot (a^{\Cat{A}})^{-1} \odot \Id)_{G_g(\mathbb{C})^{\boxtimes 2}}\bigr)}{\lmto}
        \sum_{b;\, \mu}\mathfig[width=.5\linewidth]{./tikz/multifus/out/rf-p15-03.pdf}
        \\
        &\overset{F_g^{\boxtimes2}\bigl((\Id \odot \otimes_{\Cat{A}} \odot (\epsilon^{\Cat{A}} \boxtimes \Id))_{G_g(\mathbb{C})^{\boxtimes 2}}\bigr)}{\lmto}
        \sum_{b;\, \mu}\mathfig[width=.5\linewidth]{./tikz/multifus/out/rf-p16-01.pdf}
    \end{align}
\end{proof}

\begin{mycol}[label=col:rF]{Right Frobenius symbol of a multifusion category}
    The isomorphism in Proposition~\ref{prop:rF} equals the following:
    \begin{align}
        &\varphi\otimes_{\mathbb C}\psi
        \\
        &\lmto
        \sum_{b\in\Simp(\Cat{A})}
        \sum_{\mu=1}^{\dim_{\mathbb C}\Hom{\Cat{A}}(b,\,a\otimes g)}
        \mathfig[width=.5\linewidth]{./tikz/multifus/out/rF-output-reduced.pdf}.
    \end{align}
\end{mycol}

The rotated injection is
$(\iota_{b;\mu})^{\vee *}\colon a^*\lto g\otimes b^*$,
with the same convention as \eqref{eq:iota-mate-dual}.
The two maps therefore have targets $(g\otimes g)\otimes b^*$ and $b$, respectively.

\begin{proof}
    Similar to the proof of Corollary~\ref{col:cF}:
\end{proof}

\subsubsection{The inverse of the right Frobenius symbol}

\begin{myprop}[label=prop:rFinv]{The inverse right Frobenius symbol of a multifusion category}
    Choose an isomorphism $\psi_g\colon g\xrightarrow{\cong}g^{**}$ as in
    \maindoceqref{eq:rFinv-multifus}.
    Under the same choice of the 2-condensation, the inverse right Frobenius symbol is computed by
    \begin{align}
        &\varphi\otimes_{\mathbb C}\psi
        \\
        &\lmto
        \sum_{b\in\Simp(\Cat{A})}
        \sum_{\mu=1}^{\dim_{\mathbb C}\Hom{\Cat{A}}(b,\,a\otimes g^*)}
        \mathfig[width=.6\linewidth]{./tikz/multifus/out/rFinv-output.pdf}.
    \end{align}
    The diagram sums over the simple summands of $a\otimes g^*$,
    with $b\in\Simp(\Cat{A})$ and
    $1\leq\mu\leq\dim_{\mathbb C}\Hom{\Cat{A}}(b,\,a\otimes g^*)$.
    It defines an isomorphism
    \begin{align}
        &\bigoplus_{a\in\Simp(\Cat{A})}
        \Hom{\Cat{A}}\bigl(g,\,(g\otimes g)\otimes a^*\bigr)
        \otimes_{\mathbb C}\Hom{\Cat{A}}(g,\,a)
        \\
        &\xrightarrow{\cong}
        \bigoplus_{b\in\Simp(\Cat{A})}
        \Hom{\Cat{A}}(g,\,g\otimes b^*)
        \otimes_{\mathbb C}\Hom{\Cat{A}}(g,\,b\otimes g),
    \end{align}
    inverse to the isomorphism in Proposition~\ref{prop:rF}.
    Here $\iota_{b;\mu}\colon b\lto a\otimes g^*$ and
    $\pi_{b;\mu}\colon a\otimes g^*\lto b$ are composition-dual.
\end{myprop}

We obtain the displayed expression by substituting the mate formula
\maindoceqref{eq:rFrob-multifus} into \maindoceqref{eq:rFinv-multifus}.
The right evaluation and coevaluation used there are
\begin{align}
    \rev_g&\coloneqq\lev_{g^*}\circ(\psi_g\otimes\Id_{g^*}),
    &\rcoev_g&\coloneqq(\Id_{g^*}\otimes\psi_g^{-1})\circ\lcoev_{g^*}.
\end{align}

\begin{proof}
    Similar compuation to the Proposition~\ref{prop:cF}:
    \begin{align}
        &\mathfig[width=.5\linewidth]{./tikz/multifus/out/rfinv-p19-01.pdf}
        \\
        &\lmto
        \mathfig[width=.5\linewidth]{./tikz/multifus/out/rfinv-p19-02.pdf}
        \\
        &\lmto
        \mathfig[width=.5\linewidth]{./tikz/multifus/out/rfinv-p19-03.pdf}
        \\
        &\lmto
        \sum_{b;\, \mu}\mathfig[width=.5\linewidth]{./tikz/multifus/out/rfinv-p19-04.pdf}
        \\
        &\lmto
        \sum_{b;\, \mu}\mathfig[width=.5\linewidth]{./tikz/multifus/out/rfinv-p20-01.pdf}.
    \end{align}
\end{proof}

\begin{mycol}[label=col:rFinv]{The inverse right Frobenius symbol}
    The isomorphism in Proposition~\ref{prop:rFinv} equals the following:
    \begin{align}
        &\varphi\otimes_{\mathbb C}\psi
        \\
        &\lmto
        \sum_{b\in\Simp(\Cat{A})}
        \sum_{\mu=1}^{\dim_{\mathbb C}\Hom{\Cat{A}}(b,\,a\otimes g^*)}
        \mathfig[width=.5\linewidth]{./tikz/multifus/out/rFinv-output-reduced.pdf}.
    \end{align}
\end{mycol}

Here $\iota_{b;\mu}^*\colon g^{**}\otimes a^*\lto b^*$ and
$(\pi_{b;\mu})^\vee\colon a\lto b\otimes g^{**}$, so the outputs have the required targets
$g\otimes b^*$ and $b\otimes g$.
The reduction again uses the triangle identities.
Although this expression uses $\psi_g$, the resulting isomorphism is independent of that choice:
it is the inverse of the right Frobenius symbol in Proposition~\ref{prop:rF}.

\begin{proof}
    Similar to the proof of Corollary~\ref{col:cF}:
\end{proof}

\subsection{{$B_p$} for fusion categories: an arbitrary generator}

Applying Corollaries~\ref{col:cF}, \ref{col:cFinv}, \ref{col:rF}, and \ref{col:rFinv}, we compute the composition of the eight 2-morphisms.

\begin{mytheo}[label=thm:Bp-multifus,breakable]{The main formula of {$B_p$}}
    Under the same choice as Corollaries~\ref{col:cF}, \ref{col:cFinv}, \ref{col:rF}, and \ref{col:rFinv},
    the composition \maindoceqref{eq:shrinked-Bp-unzip2} results in the following map:
    \begin{align}
        &B_p\left(
        \begin{aligned}
            &\underbrace{\mathfig[height=5em]{./tikz/Bp/out/Bp-site1-input.pdf}}_{\text{site 1}}
            \otimes_{\mathbb C}
            \underbrace{\mathfig[height=5em]{./tikz/Bp/out/Bp-site2-input.pdf}}_{\text{site 2}}
            \\[1.5ex]
            &\quad\otimes_{\mathbb C}
            \underbrace{\mathfig[height=5em]{./tikz/Bp/out/Bp-site3-input.pdf}}_{\text{site 3}}
            \otimes_{\mathbb C}
            \underbrace{\mathfig[height=5em]{./tikz/Bp/out/Bp-site4-input.pdf}}_{\text{site 4}}
            \\[1.5ex]
            &\quad\otimes_{\mathbb C}
            \underbrace{\mathfig[height=5em]{./tikz/Bp/out/Bp-site5-input.pdf}}_{\text{site 5}}
            \otimes_{\mathbb C}
            \underbrace{\mathfig[height=5em]{./tikz/Bp/out/Bp-site6-input.pdf}}_{\text{site 6}}
        \end{aligned}
        \right)
    \end{align}
    \begin{align}
        &=
        \frac{1}{\dim(\Cat{A})}
        \sum_b d^{+}_b
        \sum_{\substack{c;\,\mu,\ d;\,\nu,\ e;\,\rho,\ x;\,\sigma,\\ y;\,\delta,\ w;\,\eta,\ v;\,\epsilon,\ p;\,\alpha}}
        \\*[1ex]
        &\qquad
        \underbrace{\mathfig[width=.45\linewidth]{./tikz/multifus/out/Bp-bare-site1.pdf}}_{\text{site 1}}
    \end{align}
    \begin{align}
        &\qquad\otimes_{\mathbb C}
        \underbrace{\mathfig[width=.70\linewidth]{./tikz/multifus/out/Bp-bare-site2.pdf}}_{\text{site 2}}
    \end{align}
    \begin{align}
        &\qquad\otimes_{\mathbb C}
        \underbrace{\mathfig[height=4em]{./tikz/multifus/out/Bp-bare-site3.pdf}}_{\text{site 3}}
        \otimes_{\mathbb C}
        \underbrace{\mathfig[height=4em]{./tikz/multifus/out/Bp-bare-site4.pdf}}_{\text{site 4}}
        \\[2ex]
        &\qquad\otimes_{\mathbb C}
        \underbrace{\mathfig[height=4em]{./tikz/multifus/out/Bp-bare-site5.pdf}}_{\text{site 5}}
        \otimes_{\mathbb C}
        \underbrace{\mathfig[height=4em]{./tikz/multifus/out/Bp-bare-site6.pdf}}_{\text{site 6}}.
    \end{align}
\end{mytheo}

\begin{proof}
    We compute the eight 2-morphisms depicted in \maindoceqref{eq:shrinked-Bp-unzip2}.
    Throughout the proof, we abbreviate unitors of $\Cat{A}$.
    \begin{description}
        \item[\textbf{STEP 1: bubble creation}] 
        This 2-morphism acts on the site 3 and 4:
        \begin{align}
            \mathfig[width=.3\linewidth]{./tikz/multifus/step1/out/bp-step1-01.pdf}
            &\overset{p}{\lmto}
            \mathfig[width=.3\linewidth]{./tikz/multifus/step1/out/bp-step1-02.pdf}
            \\
            &\overset{\gamma^{\Cat{A}}}{\lmto}
            \mathfig[width=.3\linewidth]{./tikz/multifus/step1/out/bp-step1-03.pdf}
            \\
            &\overset{s \boxtimes s}{\lmto}
            \mathfig[width=.5\linewidth]{./tikz/multifus/step1/out/bp-step1-04.pdf}.
        \end{align}
        In the output, the first tensor factor is an element of $F_g \bigl( g \otimes (g \otimes g) \bigr)$, and the remaining part is an element of $F_g^{\boxtimes 3}\bigl( (\Delta_{\Cat{A}} \boxtimes \Id_{\Cat{A}}) \Delta_{\Cat{A}}(g) \bigr)$.

        \item[\textbf{STEP 2: coassociator inverse}] 
        This 2-morphism acts on the second factor of the \textsf{\textbf{STEP 1}}.
        Applying the Corollary~\ref{col:cFinv}, we compute
        \begin{align}
            \mathfig[width=.4\linewidth]{./tikz/multifus/step2/out/bp-step2-01.pdf}
            &\overset{(c^{\Cat{A}})^{-1}}{\lmto}
            \mathfig[width=.4\linewidth]{./tikz/multifus/step2/out/bp-step2-02.pdf}
            \\
            &\overset{s}{\lmto}
            \mathfig[width=.4\linewidth]{./tikz/multifus/step2/out/bp-step2-03.pdf}.
        \end{align}
        In the output, the first two tensor factors constitutes an element of the site 4 of the final result.
        
        \item[\textbf{STEP 3: associator inverse}] 
        This 2-morphism acts on the first factor of the \textsf{\textbf{STEP 1}}.
        The natural isomorphism $(a^{\Cat{A}})^{-1}$ is post-composed:
        \begin{align}
            \mathfig[width=.4\linewidth]{./tikz/multifus/step3/out/bp-step3-01.pdf}
            &\overset{(a^{\Cat{A}})^{-1}}{\lmto}
            \mathfig[width=.4\linewidth]{./tikz/multifus/step3/out/bp-step3-02.pdf}
            \\
            &\overset{s}{\lmto}
            \mathfig[width=.4\linewidth]{./tikz/multifus/step3/out/bp-step3-03.pdf}.
        \end{align}
        In the output, the first tensor factor is an element of the site 3 of the final result.
        
        \item[\textbf{STEP 4: right Frobeniusator}] 
        This 2-morphism acts on the last two factors of the \textsf{\textbf{STEP 2}} and the site 5 of the input.
        Applying the Corollary~\ref{col:rF}, we compute
        \begin{align}
            \mathfig[width=.4\linewidth]{./tikz/multifus/step4/out/bp-step4-01.pdf}
            &\overset{p}{\lmto}
            \mathfig[width=.4\linewidth]{./tikz/multifus/step4/out/bp-step4-02.pdf}
            \\
            &\overset{\phi_r}{\lmto}
            \mathfig[width=.4\linewidth]{./tikz/multifus/step4/out/bp-step4-03.pdf}
            \\
            &\overset{s}{\lmto}
            \mathfig[width=.4\linewidth]{./tikz/multifus/step4/out/bp-step4-04.pdf}.
        \end{align}
        In the output, the first tensor factor is an element of the site 5 of the final result.
        \item[\textbf{STEP 5: right Frobeniusator inverse}]
        \begin{samepage}
        This 2-morphism acts on the last factor of the \textsf{\textbf{STEP 3}} and the site 2 of the input.
        We denote the former by $T\in\Hom{\Cat{A}}(g,\,g\otimes g)$ in the intermediate diagrams.
        Applying Corollary~\ref{col:rFinv}, we compute
        \begin{align}
            \mathfig[width=.4\linewidth]{./tikz/multifus/step5/out/bp-step5-01.pdf}
            &\overset{p}{\lmto}
            \mathfig[width=.4\linewidth]{./tikz/multifus/step5/out/bp-step5-02.pdf}
            \\
            &\overset{(\phi_r)^{-1}}{\lmto}
            \mathfig[width=.4\linewidth]{./tikz/multifus/step5/out/bp-step5-03.pdf}
        \end{align}
        \end{samepage}
        \begin{align}
            &\overset{s}{\lmto}
            \mathfig[width=.55\linewidth]{./tikz/multifus/step5/out/bp-step5-04.pdf}.
        \end{align}
        In the output, the first two tensor factors constitute the site 2 of the final result.
        The last tensor factor is retained for the \textsf{\textbf{STEP 7}}.

        \item[\textbf{STEP 6: coassociator}]
        \begin{samepage}
        This 2-morphism acts on the last two factors of the \textsf{\textbf{STEP 4}} and the site 6 of the input.
        Applying Corollary~\ref{col:cF}, we compute
        \begin{align}
            \mathfig[width=.4\linewidth]{./tikz/multifus/step6/out/bp-step6-01.pdf}
            &\overset{p}{\lmto}
            \mathfig[width=.4\linewidth]{./tikz/multifus/step6/out/bp-step6-02.pdf}
        \end{align}
        \end{samepage}
        \begin{align}
            &\overset{c^{\Cat{A}}}{\lmto}
            \mathfig[width=.55\linewidth]{./tikz/multifus/step6/out/bp-step6-03.pdf}.
        \end{align}
        The first two output factors are used in the \textsf{\textbf{STEP 8}}.
        The last factor is the unchanged map $\psi_6\colon g\lto u$.

        \item[\textbf{STEP 7: associator}]
        \begin{samepage}
        This 2-morphism acts on the last factor of the \textsf{\textbf{STEP 5}} and the site 1 of the input.
        The natural isomorphism $a^{\Cat{A}}$ is post-composed:
        \begin{align}
            \mathfig[width=.4\linewidth]{./tikz/multifus/step7/out/bp-step7-01.pdf}
            &\overset{p}{\lmto}
            \mathfig[width=.4\linewidth]{./tikz/multifus/step7/out/bp-step7-02.pdf}
            \\
            &\overset{a^{\Cat{A}}}{\lmto}
            \mathfig[width=.4\linewidth]{./tikz/multifus/step7/out/bp-step7-03.pdf}.
        \end{align}
        \end{samepage}
        The output is an element of $F_g\bigl(g\otimes(g\otimes g)\bigr)$, which is used in the \textsf{\textbf{STEP 8}}.

        \item[\textbf{STEP 8: bubble annihilation}]
        \begin{samepage}
        This 2-morphism acts on the output of the \textsf{\textbf{STEP 7}} and the first two factors of the \textsf{\textbf{STEP 6}}.
        Keeping $\psi_6$ unchanged, we compute
        \begin{align}
            &\mathfig[width=.65\linewidth]{./tikz/multifus/step8/out/bp-step8-01.pdf}
        \end{align}
        \end{samepage}
        \pagebreak[0]
        \begin{align}
            &\overset{p\boxtimes p}{\lmto}
            \mathfig[width=.65\linewidth]{./tikz/multifus/step8/out/bp-step8-02.pdf}
        \end{align}
        \begin{align}
            &\overset{\epsilon^{\Cat{A}}}{\lmto}
            \mathfig[width=.65\linewidth]{./tikz/multifus/step8/out/bp-step8-03.pdf}
        \end{align}
        \begin{align}
            &\overset{s}{\lmto}
            \mathfig[width=.65\linewidth]{./tikz/multifus/step8/out/bp-step8-04.pdf}.
        \end{align}
        The counit contracts the $v^*\otimes v$ pair, and the final section decomposes the $g\otimes u^*$ factor over $(p;\alpha)$.
        In the output, the first tensor factor is the site 1 of the final result, and the last two tensor factors constitute its site 6.
    \end{description}
    Collecting these outputs with the untouched factors gives the six sites in the stated order.
    The scalar prefactor $d_b^+/\dim(\Cat{A})$ is introduced by $\gamma^{\Cat{A}}$ in the \textsf{\textbf{STEP 1}}, and all basis indices are summed.
\end{proof}

\begin{mycol}[label=col:Bp-multifus]{The main formula of {$B_p$}}
    The formula in Theorem~\ref{thm:Bp-multifus} equals to \maindoceqref{eq:Bp-multifus}.
\end{mycol}

\begin{proof}
    We reduce the site 1 of Theorem~\ref{thm:Bp-multifus}.
    \begingroup
    \allowdisplaybreaks[1]
    \interlinepenalty=10000

    First, we apply pentagon identities:
    \begin{align}
        &\mathfig[width=.78\linewidth,height=.86\textheight,keepaspectratio]{./tikz/multifus/site1-reduction/out/vertex1-p37-01.pdf}
        \\
        &\overset{\text{P.}}{=}
        \mathfig[width=.78\linewidth,height=.86\textheight,keepaspectratio]{./tikz/multifus/site1-reduction/out/vertex1-p37-02.pdf}
        \\
        &\overset{\text{P.}}{=}
        \mathfig[width=.78\linewidth,height=.86\textheight,keepaspectratio]{./tikz/multifus/site1-reduction/out/vertex1-p38-01.pdf}.
        \label{eq:vertex1-reduction-01}
    \end{align}
    By expanding the definition \eqref{eq:iota-mate-dual}, the marked region in \eqref{eq:vertex1-reduction-01} can be computed as follows:
    \begin{align}
        &\mathfig[width=.72\linewidth]{./tikz/multifus/site1-reduction/out/vertex1-p38-aux01.pdf}
        \\
        &\overset{\text{Z. \& Z.}}{=}
        \mathfig[width=.42\linewidth]{./tikz/multifus/site1-reduction/out/vertex1-p38-aux02.pdf}
    \end{align}
    Substituting this deformation, we obtain
    \begin{align}
        &\mathfig[width=.78\linewidth,height=.86\textheight,keepaspectratio]{./tikz/multifus/site1-reduction/out/vertex1-p38-02.pdf}
        \\
        &\overset{\text{nat.}}{=}
        \mathfig[width=.78\linewidth,height=.86\textheight,keepaspectratio]{./tikz/multifus/site1-reduction/out/vertex1-p39-01.pdf}
        \label{eq:vertex1-reduction-02}.
    \end{align}
    By expanding the definition \eqref{eq:pi-mate} and \eqref{eq:iota-mate-dual}, the marked region in \eqref{eq:vertex1-reduction-02} can be computed as follows:
    \begin{align}
        &\mathfig[width=.80\linewidth]{./tikz/multifus/site1-reduction/out/vertex1-p39-aux01.pdf}
        \\
        &\overset{\text{Z. \& Z.}}{=}
        \mathfig[width=.60\linewidth]{./tikz/multifus/site1-reduction/out/vertex1-p39-aux03.pdf}
    \end{align}
    Substituting this deformation, we obtain
    \begin{align}
        \mathfig[width=.78\linewidth,height=.86\textheight,keepaspectratio]{./tikz/multifus/site1-reduction/out/vertex1-p39-02.pdf}
    \end{align}
    We can vanish the sum $(x;\sigma)$ and $(v;\epsilon)$, arise in the \textsf{\textbf{STEP 4}} and \textsf{\textbf{STEP 6}} respectively, by applying the equation \maindoceqref{eq:dualbasis-completeness}:
    \begin{align}
        &\sum_{x;\, \sigma,\; v;\, \epsilon}
        \mathfig[width=.78\linewidth,height=.86\textheight,keepaspectratio]{./tikz/multifus/site1-reduction/out/vertex1-p39-02.pdf}
        \\
        &= \mathfig[width=.78\linewidth,height=.86\textheight,keepaspectratio]{./tikz/Bp/out/Bp-site1.pdf}
    \end{align}
    This recovers the reduced formula \maindoceqref{eq:Bp-multifus}.
    \endgroup
\end{proof}

\subsection{The Levin-Wen}
\label{app:LW-detailed-computation}

Take $g\coloneqq\bigoplus_{a\in\Simp(\Cat{A})}a$, with the canonical
inclusions and projections of its simple summands and the composition-dual
fusion-tree bases of \maindoceqref{def:ordinary-F},
\maindoceqref{def:ordinary-F-dual}.

\begin{mytheo}[label=prop:LW]{The framed Levin-Wen model}
    In the bases \maindoceqref{eq:LW-fusion-basis},
    Theorem~\maindocref{thm:Bp-multifus-simple} gives
    \maindoceqref{eq:Bp-LevinWen}.
\end{mytheo}

\begin{proof}
\begingroup
\allowdisplaybreaks[1]
Take the canonical direct-sum components of the bases in
Theorem~\maindocref{thm:Bp-multifus-simple}.
Suppress the external $i,p$ and unitors, and display only
multiplicities on the fusion-tree coupons. The associators are shown
explicitly. Using \maindoceqref{def:ordinary-F},
\maindoceqref{def:ordinary-F-dual}, \maindoceqref{def:LW-Q}, and
\maindoceqref{def:LW-J}:

\begin{description}
\item[\textbf{Site 1.}]
Insert the identity of completeness on $c_{12}\otimes b$ after
$\Id_{c_{12}}\otimes\psi_b^{-1}$:
\begin{gather}
    \mathfig[height=13em]{./tikz/LW/F-symbol-local/out/site1-expanded.pdf}
    =\sum_{u,\gamma}
      \mathfig[height=13em]{./tikz/LW/F-symbol-local/out/site1-Q-completeness.pdf}
      \notag\\
    \overset{\text{Schur},\,\maindoceqref{def:LW-Q}}{=}
      \sum_\gamma Q^{c_{12}b}_{a_{12};\gamma\rho_{12}}
      \mathfig[height=8em]{./tikz/LW/F-symbol-local/out/site1-recoup.pdf}
      \notag\\
    {}=\sum_{\gamma,\omega_1}
      \left(F_{t_1}^{c_{12}b a_{61}}\right)_{
        (c_{61};\rho_{61}\omega_1),(a_{12};\gamma\lambda_1)}
      Q^{c_{12}b}_{a_{12};\gamma\rho_{12}}
      \mathfig[height=4.5em]{./tikz/LW/F-symbol-local/out/site1-basis.pdf}.
    \label{eq:LW-site1-reduced}
\end{gather}

\newpage
\item[\textbf{Site 2.}]
\begin{align}
    \mathfig[height=13em]{./tikz/LW/F-symbol-local/out/site2-expanded.pdf}
    &=\sum_{\omega_2}
      \left(F_{c_{23}}^{t_2a_{12}b^*}\right)^{-1}_{
        (a_{23};\lambda_2\rho_{23}),(c_{12};\rho_{12}\omega_2)}
      \mathfig[height=6em]{./tikz/LW/F-symbol-local/out/site2-basis.pdf}.
    \label{eq:LW-site2-reduced}
\end{align}

\item[\textbf{Site 3.}]
\begin{align}
    \mathfig[height=13em]{./tikz/LW/F-symbol-local/out/site3-expanded.pdf}
    &=\sum_{\omega_3}
      \left(F_{c_{23}}^{t_3a_{34}b^*}\right)_{
        (c_{34};\rho_{34}\omega_3),(a_{23};\lambda_3\rho_{23})}
      \mathfig[height=6em]{./tikz/LW/F-symbol-local/out/site3-basis.pdf}.
    \label{eq:lw-site3}
\end{align}

\newpage
\item[\textbf{Site 4.}]
The mate at cut $45$ has type
$\bigl(\iota_{\rho_{45}}\bigr)^\vee\colon b^*\otimes c_{45}\to a_{45}$.
Insert completeness immediately before this mate:
\begin{gather}
    \mathfig[height=15em]{./tikz/LW/F-symbol-local/out/site4-expanded.pdf}
    =\sum_{u,\nu}
      \mathfig[height=18em]{./tikz/LW/F-symbol-local/out/site4-right-completeness.pdf}
      \notag\\
    \overset{\text{Schur},\,\maindoceqref{def:LW-J}}{=}
      \sum_\nu J^{b a_{45}}_{c_{45};\rho_{45}\nu}
      \mathfig[height=13em]{./tikz/LW/F-symbol-local/out/site4-right-recoup.pdf}
      \notag\\
    {}=\sum_{\nu,\omega_4}
      \left(F_{t_4}^{a_{34}b^*c_{45}}\right)_{
        (a_{45};\nu\lambda_4),(c_{34};\rho_{34}\omega_4)}
      J^{b a_{45}}_{c_{45};\rho_{45}\nu}
      \mathfig[height=6em]{./tikz/LW/F-symbol-local/out/site4-basis.pdf}.
    \label{eq:lw-site4}
\end{gather}

\newpage
\item[\textbf{Site 5.}]
\begin{align}
    \mathfig[height=13em]{./tikz/LW/F-symbol-local/out/site5-expanded.pdf}
    &=\sum_{\omega_5}
      \left(F_{c_{56}}^{b a_{45}t_5}\right)^{-1}_{
        (c_{45};\rho_{45}\omega_5),(a_{56};\lambda_5\rho_{56})}
      \mathfig[height=6em]{./tikz/LW/F-symbol-local/out/site5-basis.pdf}.
    \label{eq:lw-site5}
\end{align}

\item[\textbf{Site 6.}]
\begin{align}
    \mathfig[height=13em]{./tikz/LW/F-symbol-local/out/site6-expanded.pdf}
    &=\sum_{\omega_6}
      \left(F_{c_{56}}^{b a_{61}t_6}\right)_{
        (a_{56};\lambda_6\rho_{56}),(c_{61};\rho_{61}\omega_6)}
      \mathfig[height=6em]{./tikz/LW/F-symbol-local/out/site6-basis.pdf}.
    \label{eq:lw-site6}
\end{align}
\end{description}
Multiplying the six site factors and the weight
$d_b^+/\dim(\Cat{A})$ gives \maindoceqref{eq:Bp-LevinWen}.
For mismatched input labels, $p_ai_{a'}=0$ at the corresponding cut.
\endgroup
\end{proof}

\subsection{The quantum double}

\begingroup
\allowdisplaybreaks[1]
\label{app:qd-detailed-computation}

Let $H$ be a finite-dimensional semisimple Hopf algebra over $\mathbb C$.
We evaluate the eight steps of Section~\maindocref{sec:Bp-general} using the regular generator $H_H$ and the Res/Coind condensation data of Section~\maindocref{sec:quantum-double-condensations}.
Throughout this subsection, all tensor products are over $\mathbb C$, and we abbreviate $H^{\otimes r}$ in the domains of the Hom spaces.
Put
\begin{align}
    \mathcal H_2 \coloneqq \Hom{H}(H^{\otimes2},H),
    \qquad
    (f\btl(a\otimes b))(x\otimes y)\coloneqq f(ax\otimes by).
\end{align}
The right $H$-action on the source of an element of $\mathcal H_2$ is diagonal:
\begin{align}
    (x\otimes y)\btl h\coloneqq\sum xh_{(1)}\otimes yh_{(2)}.
\end{align}
Thus every $f\in\mathcal H_2$ satisfies
\begin{align}
    \sum f(xh_{(1)}\otimes yh_{(2)})=f(x\otimes y)h.
    \label{eq:dc-qd-H-linearity}
\end{align}
We identify $\Hom{H}(H,M)$ with the underlying vector space of $M$ by the regular-module evaluation \maindoceqref{eq:qd-regular-evaluation}.
The local input is
\begin{align}
    &(h_1\otimes k_1)\otimes f_2\otimes(h_3\otimes k_3)
      \otimes f_4\otimes(h_5\otimes k_5)\otimes f_6,
    \label{eq:dc-qd-input}
\end{align}
in the site order $1,2,3,4,5,6$ of \maindoceqref{fig:hexagon-vertices}.
In particular, the pair at the lower-right site is denoted by $h_5\otimes k_5$ throughout the calculation.

Choose dual bases $\{h_\mu\}$ of $H$ and $\{h^\mu\}$ of $H^*$.
We use the integral normalization \maindoceqref{eq:qd-haar-normalizations}, in particular $\varepsilon(\Lambda)=\lambda(1_H)=1$.
The seven symbols $\Lambda^1,\ldots,\Lambda^7$ denote independent copies of $\Lambda$ introduced by the successive sections.
All occurrences of a fixed copy, of $h_1$, or of an evaluated $f_2$ or $f_6$ are components of one shared coproduct.
The Sweedler sums in different tensor factors are therefore taken jointly.
We use
\begin{align}
    \Delta(xy)&=\sum x_{(1)}y_{(1)}\otimes x_{(2)}y_{(2)},\notag\\
    \Delta(S(x))&=\sum S(x_{(2)})\otimes S(x_{(1)}),
    \label{eq:dc-qd-coproduct-rules}
\end{align}
as well as $S^2=\Id_H$.

The maps used at the eight steps are the lower counit and section
\maindoceqref{eq:qd-lower-counit}, \maindoceqref{eq:qd-lower-section},
the upper adjunction data \maindoceqref{eq:qd-upper-adjunction}, and its section
\maindoceqref{eq:qd-upper-section}:
\begin{align}
    p_M(m\otimes h)&\coloneqq m\btl h,\\
    s_M(m)&\coloneqq\sum(m\btl\Lambda_{(1)})\otimes S(\Lambda_{(2)}),\\
    \epsilon^{\Cat A}_M(f)&\coloneqq f(1_H\otimes1_H),\\
    \eta^{\Cat A}_N(n)(a\otimes b)&\coloneqq n\btl(a\otimes b),\\
    \gamma^{\Cat A}_M(m)(a\otimes b)
      &\coloneqq\sum\lambda(aS(b_{(1)}))\,m\btl b_{(2)}.
    \label{eq:dc-qd-structure-maps}
\end{align}
For the unit, $N$ is a right $H^{\otimes2}$-module; the other components are taken at right $H$-modules.
We apply the explicit mate formulas in the original nested Hom spaces.
In particular, the right Frobeniusator and its inverse
\maindoceqref{eq:qd-right-frobeniusator-coinduction},
\maindoceqref{eq:qd-inverse-right-frobeniusator-coinduction},
obtained from \maindoceqref{eq:rFrob-multifus} and \maindoceqref{eq:rFinv-multifus}, are
\begin{align}
    \bigl(\phi_r^{\Cat A}(f\otimes v)\bigr)(a\otimes b)
      &=\sum f(a\otimes b_{(1)})\otimes(v\btl b_{(2)}),
    \label{eq:dc-qd-right-Frobeniusator}\\
    \bigl((\phi_r^{\Cat A})^{-1}q\bigr)(a\otimes b)
      &=\sum(\Id\otimes\btl)
          \bigl(q(a\otimes b_{(1)})\otimes S(b_{(2)})\bigr).
    \label{eq:dc-qd-inverse-right-Frobeniusator}
\end{align}
In the second formula, the target is viewed as a space of vector-valued functions by evaluation on its coinduction factor.

\subsubsection{Step 1: bubble creation}

We first evaluate the local operation \maindoceqref{eq:Bp-step1}.
The local input is $(h_3\otimes k_3)\otimes f_4$.
Under regular-module evaluation, the first application of $p$ is
\begin{align}
    (h_3\otimes k_3)\otimes f_4
    &\longmapsto h_3\otimes\widetilde f_4,\\
    \widetilde f_4(a\otimes b)
    &\coloneqq f_4(k_3a\otimes b).
    \label{eq:qd-app-step1-p}
\end{align}
Thus $\widetilde f_4=f_4\btl(k_3\otimes1_H)$.

We next apply $(\gamma^{\Cat A}\boxtimes\Id)_{\Delta_{\Cat A}(H_H)}$, using \maindoceqref{eq:qd-upper-section}.
Its codomain is the restriction, along $\Delta_H\otimes\Id_H$, of
\begin{align}
    \Hom{H^{\otimes2}}(H^{\otimes3},\mathcal H_2),
\end{align}
where the right $H^{\otimes2}$-action on the first argument is
\begin{align}
    (a\otimes b\otimes c)\btl(h\otimes k)
    \coloneqq\sum ah_{(1)}\otimes bh_{(2)}\otimes ck.
    \label{eq:qd-app-left-nested-action}
\end{align}
Substituting the formula for $\gamma^{\Cat A}$ gives the nested function
\begin{align}
    F_{\widetilde f_4}(a\otimes b\otimes c)(x\otimes y)
    &\coloneqq\sum\lambda\bigl(aS(b_{(1)})\bigr)
        \widetilde f_4(b_{(2)}x\otimes cy)\\
    &=\sum\lambda\bigl(aS(b_{(1)})\bigr)
        f_4(k_3b_{(2)}x\otimes cy).
    \label{eq:qd-app-step1-gamma}
\end{align}
This is an element of the stated nested Hom space.  For example, its outer
$H^{\otimes2}$-linearity follows from
\begin{align}
    &\sum F_{\widetilde f_4}
        (ah_{(1)}\otimes bh_{(2)}\otimes ck)(x\otimes y)\\
    &\quad=\sum\lambda\bigl(ah_{(1)}S(h_{(2)})S(b_{(1)})\bigr)
        \widetilde f_4(b_{(2)}h_{(3)}x\otimes cky)\\
    &\quad=F_{\widetilde f_4}(a\otimes b\otimes c)
        (hx\otimes ky).
\end{align}
Its inner $H$-linearity follows directly from that of $\widetilde f_4$.

The outer $H^{\otimes3}$-action is left precomposition:
\begin{align}
    \bigl(F\btl(r\otimes s\otimes t)\bigr)
        (a\otimes b\otimes c)\coloneqq F(ra\otimes sb\otimes tc).
\end{align}
The two applications of $s$ therefore insert $\Lambda^1$ and $\Lambda^2$
in its first two ports.  Before expanding the coproduct of
$\Lambda^2_{(1)}b$, their coefficient is
\begin{align}
    &F_{\widetilde f_4}
        (\Lambda^1_{(1)}a\otimes\Lambda^2_{(1)}b\otimes c)
        (x\otimes y),
\end{align}
and the two newly exposed factors are
$S(\Lambda^1_{(2)})$ and $S(\Lambda^2_{(2)})$.
Explicitly, the coefficient before expanding these integral legs is
\begin{align}
    &F_{\widetilde f_4}
        (\Lambda^1_{(1)}a\otimes\Lambda^2_{(1)}b\otimes c)
        (x\otimes y)\\
    &\quad=\sum\lambda\Bigl(\Lambda^1_{(1)}a
        S\bigl((\Lambda^2_{(1)}b)_{(1)}\bigr)\Bigr)
        f_4\bigl(k_3(\Lambda^2_{(1)}b)_{(2)}x\otimes cy\bigr).
\end{align}
Using the bialgebra identity and the anti-multiplicativity of $S$,
\begin{align}
    \Delta_H(uv)&=\sum u_{(1)}v_{(1)}\otimes u_{(2)}v_{(2)},\\
    S(uv)&=S(v)S(u),
\end{align}
we obtain the Step 1 output
\begin{align}
    \sum\bigl(h_3\otimes S(\Lambda^1_{(2)})
        \otimes S(\Lambda^2_{(3)})\bigr)\otimes f^{(1)},
    \label{eq:qd-app-step1-output}
\end{align}
where
\begin{align}
    &f^{(1)}(a\otimes b\otimes c)(x\otimes y)\\
    &\quad\coloneqq\sum\lambda\bigl(
        \Lambda^1_{(1)}aS(b_{(1)})S(\Lambda^2_{(1)})\bigr)
        f_4(k_3\Lambda^2_{(2)}b_{(2)}x\otimes cy).
    \label{eq:qd-app-step1-coefficient}
\end{align}
In particular, its common flattened coinduction representative is
$f^{(1)}(a\otimes b\otimes c)(1_H\otimes1_H)$.

\subsubsection{Step 2: the inverse coassociator}

For the operation \maindoceqref{eq:Bp-step2}, we use the inverse coassociator
\maindoceqref{eq:qd-inverse-coassociator-coinduction}, obtained from the mate
\maindoceqref{eq:cinv-multifus}.
It changes the outer restriction from
$\Delta_H\otimes\Id_H$ to $\Id_H\otimes\Delta_H$.
The latter gives the right action
\begin{align}
    (a\otimes b\otimes c)\btl(h\otimes k)
    \coloneqq\sum ah\otimes bk_{(1)}\otimes ck_{(2)}.
    \label{eq:qd-app-right-nested-action}
\end{align}
By the original coinduction formula for $(c^{\Cat A})^{-1}$,
\begin{align}
    &\bigl((c^{\Cat A})^{-1}f^{(1)}\bigr)
        (a\otimes b\otimes c)(x\otimes y)\\
    &\quad=\sum f^{(1)}
        (ax\otimes by_{(1)}\otimes cy_{(2)})(1_H\otimes1_H).
    \label{eq:qd-app-step2-cinv}
\end{align}
Coinduction transitivity \maindoceqref{eq:qd-coinduction-transitivity} evaluates the entire inner Hom at $1_H\otimes1_H$.

The remaining section acts on the second port of $\mathcal H_2$:
\begin{align}
    s_2(f)\coloneqq\sum
        \bigl(f\btl(1_H\otimes\Lambda^3_{(1)})\bigr)
        \otimes S(\Lambda^3_{(2)}).
    \label{eq:qd-app-step2-section}
\end{align}
Its codomain is $\mathcal H_2\otimes H$ with action
\begin{align}
    (f\otimes r)\btl(h\otimes k)
    \coloneqq\bigl(f\btl(h\otimes1_H)\bigr)\otimes rk.
    \label{eq:qd-app-step2-section-target-action}
\end{align}
Accordingly, the outer Hom after this section is
\begin{align}
    \Hom{H^{\otimes2}}\!\left(
        \operatorname{Res}_{\Id_H\otimes\Delta_H}(H^{\otimes3}),\,
        \operatorname{Res}_{h\mapsto h\otimes1_H}(\mathcal H_2)
            \otimes H\right),
\end{align}
where the codomain is regarded as an external $H^{\otimes2}$-module,
as specified in \eqref{eq:qd-app-step2-section-target-action}.
Consequently, after applying this section, the nested function is
\begin{align}
    &F(a\otimes b\otimes c)(x\otimes y)\\
    &\quad\coloneqq\sum\bigl((c^{\Cat A})^{-1}f^{(1)}\bigr)
        (a\otimes b\otimes c)(x\otimes\Lambda^3_{(1)}y)
        \otimes S(\Lambda^3_{(2)})\\
    &\quad=\sum f^{(1)}
        (ax\otimes b\Lambda^3_{(1)}y_{(1)}
            \otimes c\Lambda^3_{(2)}y_{(2)})(1_H\otimes1_H)
        \otimes S(\Lambda^3_{(3)}).
    \label{eq:qd-app-step2-after-section}
\end{align}
The splitting of $\Lambda^3_{(1)}y$ into its two coproduct components
explains the three integral legs in this formula.

We now identify this outer Hom with
\begin{align}
    \Hom{H}(H^{\otimes2},\operatorname{Forg}(\mathcal H_2)\otimes H)
    \cong\operatorname{Forg}(\mathcal H_2)\otimes\mathcal H_2.
    \label{eq:qd-app-step2-spectator-isomorphism}
\end{align}
The first map is $F\mapsto[(a,b)\mapsto F(1_H,a,b)]$.
Indeed, outer $H^{\otimes2}$-linearity gives
\begin{align}
    F(a\otimes b\otimes c)
    &=F(1_H\otimes b\otimes c)\btl(a\otimes1_H),\\
    \sum F(1_H\otimes bh_{(1)}\otimes ch_{(2)})
    &=F(1_H\otimes b\otimes c)\btl(1_H\otimes h).
\end{align}
The first identity recovers the omitted spectator coordinate, and the
second proves $H$-linearity in $(b,c)$, with $H$ acting only on the final
$H$-factor of the codomain.  On a pure tensor $f\otimes g$, the inverse of
the combined isomorphism is
\begin{align}
    (a\otimes b\otimes c)\longmapsto
        \bigl[(x\otimes y)\longmapsto f(ax\otimes y)\otimes g(b\otimes c)\bigr].
\end{align}
Thus the Step 2 output has joint evaluation
\begin{align}
    &\sum f^{(1)}
        (x\otimes a\Lambda^3_{(1)}y_{(1)}
            \otimes b\Lambda^3_{(2)}y_{(2)})(1_H\otimes1_H)
        \otimes S(\Lambda^3_{(3)}).
    \label{eq:qd-app-step2-joint-evaluation}
\end{align}

To express it as an actual sum of pure tensors, use the basis
\begin{align}
    E_\mu{}^\nu(x\otimes y)
    &\coloneqq\sum h^\nu\bigl(xS(y_{(1)})\bigr)h_\mu y_{(2)},\\
    E^\mu{}_{\nu}(f)
    &\coloneqq h^\mu\bigl(f(h_\nu\otimes1_H)\bigr).
    \label{eq:qd-app-H2-basis}
\end{align}
The second line denotes the dual basis functional, rather than another
element of $\mathcal H_2$.
The identities
\begin{align}
    E_\mu{}^\nu(h_\alpha\otimes1_H)&=\delta^\nu_\alpha h_\mu,\\
    f(x\otimes y)&=\sum f(xS(y_{(1)})\otimes1_H)y_{(2)}
        =\sum_{\mu,\nu}E^\mu{}_{\nu}(f)E_\mu{}^\nu(x\otimes y)
\end{align}
prove that these bases are dual and complete.
Applying the dual basis functional to the first tensor factor in
\eqref{eq:qd-app-step2-joint-evaluation} gives
\begin{align}
    \sum_{\mu,\nu}E_\mu{}^\nu\otimes f^{(2)}_{\mu\nu},
    \label{eq:qd-app-step2-output}
\end{align}
where
\begin{align}
    f^{(2)}_{\mu\nu}(a\otimes b)
    \coloneqq\sum h^\mu\Bigl(
        f^{(1)}(h_\nu\otimes a\Lambda^3_{(1)}
            \otimes b\Lambda^3_{(2)})(1_H\otimes1_H)
        \Bigr)S(\Lambda^3_{(3)}).
\end{align}
Substitution of \eqref{eq:qd-app-step1-coefficient} first yields
\begin{align}
    &f^{(2)}_{\mu\nu}(a\otimes b)\\
    &\quad=\sum\lambda\Bigl(
        \Lambda^1_{(1)}h_\nu S\bigl((a\Lambda^3_{(1)})_{(1)}\bigr)
        S(\Lambda^2_{(1)})\Bigr)\\
    &\qquad\cdot h^\mu\Bigl(f_4\bigl(
        k_3\Lambda^2_{(2)}(a\Lambda^3_{(1)})_{(2)}
            \otimes b\Lambda^3_{(2)}\bigr)\Bigr)
        S(\Lambda^3_{(3)}).
\end{align}
Expanding $\Delta_H(a\Lambda^3_{(1)})$ and reversing the antipode gives
the fully evaluated coefficient
\begin{align}
    &f^{(2)}_{\mu\nu}(a\otimes b)\\
    &\quad=\sum\lambda\bigl(
        \Lambda^1_{(1)}h_\nu S(\Lambda^3_{(1)})S(a_{(1)})
            S(\Lambda^2_{(1)})\bigr)\\
    &\qquad\cdot h^\mu\Bigl(f_4\bigl(
        k_3\Lambda^2_{(2)}a_{(2)}\Lambda^3_{(2)}
            \otimes b\Lambda^3_{(3)}\bigr)\Bigr)
        S(\Lambda^3_{(4)}).
    \label{eq:qd-app-step2-coefficient}
\end{align}
The four legs of $\Lambda^3$ here, rather than the three in
\eqref{eq:qd-app-step2-joint-evaluation}, arise from the additional
coproduct inside $f^{(1)}$.
The coefficient functions lie in $\mathcal H_2$ by the preceding
isomorphism.  Explicitly, the required covariance is also a consequence of
\begin{align}
    \sum h_{(1)}\Lambda^3_{(1)}\otimes h_{(2)}\Lambda^3_{(2)}
        \otimes S(\Lambda^3_{(3)})
    =\sum\Lambda^3_{(1)}\otimes\Lambda^3_{(2)}
        \otimes S(\Lambda^3_{(3)})h,
\end{align}
which follows by applying $\Delta_H\otimes\Id_H$ to the centrality of the
separability element.  In subsequent steps we suppress $\mu,\nu$ on
$f^{(2)}_{\mu\nu}$ when the corresponding basis factors remain displayed.

\subsubsection{Step 3: the inverse associator}
\label{app:qd-step3}

The inverse associator in \maindoceqref{eq:Bp-step3} is the canonical
rebracketing
\begin{align}
    u\otimes(v\otimes w)
    &\longmapsto (u\otimes v)\otimes w.
\end{align}
Its triviality in the Hopf case is explained in Section~\maindocref{sec:qd-coassociator}.
The intermediate module $H\otimes_{\Cat A}H$ has the diagonal right
$H$-action.  Its section is therefore
\begin{align}
    s_{H\otimes_{\Cat A}H}(u\otimes v)
    &=\sum(u\Lambda^4_{(1)}\otimes v\Lambda^4_{(2)})
        \otimes S(\Lambda^4_{(3)}).
    \label{eq:qd-app-step3-section}
\end{align}
Applying this section to the upper triple from Step~1 gives
\begin{align}
    &h_3\otimes S(\Lambda^1_{(2)})
        \otimes S(\Lambda^2_{(3)})\notag\\
    &\quad\longmapsto\sum
        \underbrace{\bigl(h_3\Lambda^4_{(1)}
            \otimes S(\Lambda^1_{(2)})\Lambda^4_{(2)}\bigr)}
            _{\text{lower multiplication component}}
        \otimes
        \underbrace{\bigl(S(\Lambda^4_{(3)})
            \otimes S(\Lambda^2_{(3)})\bigr)}
            _{\text{upper multiplication component}}.
    \label{eq:qd-app-step3-output}
\end{align}
The two coinduction components from Step~2 are unchanged.  The integral
factors in this display and those in the other components remain under
one total Sweedler sum.

\subsubsection{Step 4: the right Frobeniusator}
\label{app:qd-step4}

We evaluate \maindoceqref{eq:Bp-step4} with the right Frobeniusator \maindoceqref{eq:qd-right-frobeniusator-coinduction}.
The relevant input is
\begin{align}
    f^{(2)}_{\mu\nu}\otimes
        (h_5\otimes k_5)
    \in\mathcal H_2\otimes H^{\otimes2}.
\end{align}
Write $f^{(2)}\coloneqq f^{(2)}_{\mu\nu}$ when its indices are suppressed.
The counit $p$ first acts on the second output of the coinduction module:
\begin{align}
    f^{(2)}\otimes h_5\otimes k_5
    &\longmapsto
        \bigl(f^{(2)}\btl(1_H\otimes h_5)\bigr)
            \otimes k_5,\\
    \bigl(f^{(2)}\btl(1_H\otimes h_5)\bigr)
        (a\otimes b)
    &=f^{(2)}(a\otimes h_5b).
\end{align}
The right Frobeniusator
\eqref{eq:dc-qd-right-Frobeniusator} then produces
\begin{align}
    q_4\colon H^{\otimes2}&\longrightarrow H^{\otimes2},\\
    q_4(a\otimes b)
    &\coloneqq\sum f^{(2)}(a\otimes h_5b_{(1)})
        \otimes k_5b_{(2)}.
    \label{eq:qd-app-step4-frobeniusator}
\end{align}
This belongs to
$\Delta_{\Cat A}(H\otimes_{\Cat A}H)
=\Hom{H}(H^{\otimes2},H^{\otimes2})$.
Applying $\Delta_{\Cat A}(s_{H\otimes_{\Cat A}H})$ makes the new cut:
\begin{align}
    g_4(a\otimes b)
    &\coloneqq s_{H\otimes_{\Cat A}H}
        \bigl(q_4(a\otimes b)\bigr)\notag\\
    &=\sum
        f^{(2)}(a\otimes h_5b_{(1)})\Lambda^5_{(1)}
        \otimes k_5b_{(2)}\Lambda^5_{(2)}
        \otimes S(\Lambda^5_{(3)}).
    \label{eq:qd-app-step4-section}
\end{align}
The first two output factors are now forgotten as $H$-modules, and the
last factor carries the right regular action.  Thus
\begin{align}
    g_4\in
    \Hom{H}\!\left(H^{\otimes2},
        \operatorname{Forg}(H^{\otimes2})\otimes H\right)
    \cong H^{\otimes2}\otimes\mathcal H_2.
\end{align}

To make this identification explicit, take
\begin{align}
    E_{\rho\sigma}&\coloneqq h_\rho\otimes h_\sigma,
    &E^{\rho\sigma}&\coloneqq h^\rho\otimes h^\sigma.
\end{align}
The corresponding splitting is
\begin{align}
    q&\longmapsto\sum_{\rho,\sigma}E_{\rho\sigma}
        \otimes
        \bigl[(a\otimes b)\longmapsto
            (E^{\rho\sigma}\otimes\Id_H)
                q(a\otimes b)\bigr].
    \label{eq:qd-app-step4-basis-splitting}
\end{align}
Consequently, the Step~4 output is
\begin{align}
    \sum_{\rho,\sigma}
        (h_\rho\otimes h_\sigma)
        \otimes f^{(4)}_{\mu\nu}{}^{\rho\sigma},
\end{align}
where the full coefficient is
\begin{align}
    &f^{(4)}_{\mu\nu}{}^{\rho\sigma}
        (a\otimes b)\notag\\
    &\quad\coloneqq\sum
        h^\rho\!\left(
            f^{(2)}_{\mu\nu}(a\otimes h_5b_{(1)})
                \Lambda^5_{(1)}\right)
        h^\sigma(k_5b_{(2)}\Lambda^5_{(2)})S(\Lambda^5_{(3)})\notag\\
    &\quad=\sum
        \lambda\!\left(
            \Lambda^1_{(1)}h_\nu
            S(\Lambda^3_{(1)})S(a_{(1)})S(\Lambda^2_{(1)})
        \right)\notag\\
    &\qquad\cdot h^\mu\!\left(
        f_4\bigl(
            k_3\Lambda^2_{(2)}a_{(2)}\Lambda^3_{(2)}
            \otimes h_5b_{(1)}\Lambda^3_{(3)}
        \bigr)\right)\notag\\
    &\qquad\cdot
        h^\rho\!\left(S(\Lambda^3_{(4)})\Lambda^5_{(1)}\right)
        h^\sigma(k_5b_{(2)}\Lambda^5_{(2)})
        S(\Lambda^5_{(3)}).
    \label{eq:qd-app-step4-coefficient}
\end{align}
The second equality substitutes
\eqref{eq:qd-app-step2-coefficient} and uses
$S(a_{(1)}\Lambda^3_{(1)})
=S(\Lambda^3_{(1)})S(a_{(1)})$.
The four basis indices of $f^{(4)}$ may be suppressed in subsequent
steps, with their sums understood.

\subsubsection{Step 5: the inverse right Frobeniusator}
\label{app:qd-step5}

The inverse Frobeniusator in \maindoceqref{eq:Bp-step5} is given by \maindoceqref{eq:qd-inverse-right-frobeniusator-coinduction}.
The input consists of the upper pair in
\eqref{eq:qd-app-step3-output} and the original map
$f_2\in\mathcal H_2$:
\begin{align}
    \bigl(S(\Lambda^4_{(3)})
        \otimes S(\Lambda^2_{(3)})\bigr)
        \otimes f_2.
\end{align}
The counit $p$ uses the diagonal right action and gives
\begin{align}
    q_5(a\otimes b)
    &\coloneqq\sum
        S(\Lambda^4_{(3)})f_2(a\otimes b)_{(1)}
        \otimes
        S(\Lambda^2_{(3)})f_2(a\otimes b)_{(2)}.
    \label{eq:qd-app-step5-counit}
\end{align}
In the original Res/Coind model, the inverse mate
\eqref{eq:dc-qd-inverse-right-Frobeniusator} therefore becomes
\begin{align}
    r_5(a\otimes b)
    &\coloneqq\sum(\Id_H\otimes\mu_H)
        \bigl(q_5(a\otimes b_{(1)})
            \otimes S(b_{(2)})\bigr)\notag\\
    &=\sum
        S(\Lambda^4_{(3)})
            f_2(a\otimes b_{(1)})_{(1)}
        \otimes
        S(\Lambda^2_{(3)})
            f_2(a\otimes b_{(1)})_{(2)}S(b_{(2)}).
    \label{eq:qd-app-step5-inverse-frobeniusator}
\end{align}
Here the target $\mathcal H_2\otimes H$ is viewed inside
$\Hom{\mathbb C}(H^{\otimes2},H^{\otimes2})$ by evaluating its first
factor.  The antipode multiplies the second output on the right, as
dictated by the right evaluation in the inverse mate.

The final section acts on the second output of the coinduction
module.  Its argument substitution is
$b\mapsto\Lambda^6_{(1)}b$, followed by insertion of
$S(\Lambda^6_{(2)})$ as the new middle regular factor.  Expanding the
coproduct of $\Lambda^6_{(1)}b$ yields
\begin{align}
    g_5(a\otimes b)
    &\coloneqq\sum
        S(\Lambda^4_{(3)})
            f_2(a\otimes\Lambda^6_{(1)}b_{(1)})_{(1)}
        \otimes S(\Lambda^6_{(3)})\notag\\
    &\qquad\otimes
        S(\Lambda^2_{(3)})
            f_2(a\otimes\Lambda^6_{(1)}b_{(1)})_{(2)}
            S(b_{(2)})S(\Lambda^6_{(2)}).
    \label{eq:qd-app-step5-section}
\end{align}
The last two antipodes have this order because
$S(\Lambda^6_{(2)}b_{(2)})
=S(b_{(2)})S(\Lambda^6_{(2)})$.
The first output factor carries the right regular action, whereas the
last two factors are forgotten:
\begin{align}
    g_5\in
    \Hom{H}\!\left(H^{\otimes2},
        H\otimes\operatorname{Forg}(H^{\otimes2})\right)
    \cong\mathcal H_2\otimes H^{\otimes2}.
\end{align}
With the basis
$E_{\lambda\delta}\coloneqq h_\lambda\otimes h_\delta$ and dual basis
$E^{\lambda\delta}\coloneqq h^\lambda\otimes h^\delta$, the splitting is
\begin{align}
    q&\longmapsto\sum_{\lambda,\delta}
        \bigl[(a\otimes b)\longmapsto
            (\Id_H\otimes E^{\lambda\delta})
                q(a\otimes b)\bigr]
        \otimes E_{\lambda\delta}.
\end{align}
The Step~5 output is consequently
\begin{align}
    \sum_{\lambda,\delta}f^{(5)}_{\lambda\delta}
        \otimes
        (h_\lambda\otimes h_\delta),
\end{align}
with
\begin{align}
    f^{(5)}_{\lambda\delta}(a\otimes b)
    &\coloneqq\sum h^\lambda\!\left(S(\Lambda^6_{(3)})\right)\notag\\
    &\quad\cdot h^\delta\!\left(
        S(\Lambda^2_{(3)})
        f_2(a\otimes\Lambda^6_{(1)}b_{(1)})_{(2)}
        S(b_{(2)})S(\Lambda^6_{(2)})
    \right)\notag\\
    &\quad\cdot S(\Lambda^4_{(3)})
        f_2(a\otimes\Lambda^6_{(1)}b_{(1)})_{(1)}.
    \label{eq:qd-app-step5-coefficient}
\end{align}
The $\lambda$ in the basis index $h_\lambda$ is a summation index;
the map $\lambda\colon H\to\mathbb C$ remains the normalized integral
of $H^*$.

\subsubsection{Step 6: composition and the coassociator}

For \maindoceqref{eq:Bp-step6}, we use the coassociator \maindoceqref{eq:qd-coassociator-coinduction}, the concrete form of the mate \maindoceqref{eq:coassoc-multifus}.
The active factors are the map $f^{(4)}$ obtained in Step 4 and the
original map $f_6$ at site 6.  The indices $\mu,\nu,\rho,\sigma$ of
$f^{(4)}$ are suppressed.
Thus the input to this step is $f^{(4)}\otimes f_6$.
Applying the lower retraction $p$ gives
\begin{align}
    a\otimes b\otimes c
    \longmapsto
    \left[
        x\otimes y
        \longmapsto
        f^{(4)}
        \bigl(ax\otimes
            f_6(b\otimes c)y\bigr)
    \right].
    \label{eq:qd-computation-step6-p}
\end{align}
The coassociator $c^{\Cat{A}}$ then changes the right-nested expression
to the left-nested one:
\begin{align}
    a\otimes b\otimes c
    \longmapsto
    \left[
        x\otimes y
        \longmapsto
        \sum f^{(4)}
        \bigl(ax_{(1)}\otimes
            f_6(bx_{(2)}\otimes cy)\bigr)
    \right].
    \label{eq:qd-computation-step6-c}
\end{align}
Substituting the expression for $f^{(4)}$ gives the following complete
coefficient calculation:
\begin{align}
    &\sum f^{(4)}
        \bigl(ax_{(1)}\otimes
            f_6(bx_{(2)}\otimes cy)\bigr)
        \notag\\
    &\quad=
    \sum
    \lambda\Bigl(
        \Lambda^1_{(1)}h_\nu S(\Lambda^3_{(1)})
        S(x_{(1)})S(a_{(1)})S(\Lambda^2_{(1)})
    \Bigr)
        \notag\\
    &\qquad\cdot
    h^\mu\Biggl(
        f_4\Biggl(
            \begin{aligned}
                &k_3\Lambda^2_{(2)}a_{(2)}x_{(2)}
                    \Lambda^3_{(2)}
                \\
                &\quad\otimes
                    h_5 f_6(bx_{(3)}
                        \otimes cy)_{(1)}
                    \Lambda^3_{(3)}
            \end{aligned}
        \Biggr)
    \Biggr)
        \notag\\
    &\qquad\cdot
    h^\rho\bigl(S(\Lambda^3_{(4)})\Lambda^5_{(1)}\bigr)
    h^\sigma\bigl(
        k_5 f_6(bx_{(3)}\otimes cy)_{(2)}
            \Lambda^5_{(2)}
    \bigr)
    S(\Lambda^5_{(3)}).
    \label{eq:qd-computation-step6-expanded}
\end{align}
Here the two occurrences of $f_6$ are the two components of the same
evaluated element.  The three components of $x$ arise when the
coproduct in the first argument of $f^{(4)}$ is expanded.

\subsubsection{Step 7: retraction and reassociation}

We now evaluate the reassociation in \maindoceqref{eq:Bp-step7}.
The active input is
\begin{align}
    (h_\lambda\otimes h_\delta)
        \otimes
    (h_1\otimes k_1).
    \label{eq:qd-computation-step7-input}
\end{align}
The lower retraction acts by the diagonal right $H$-action:
\begin{align}
    &p_{H\otimes_{\Cat{A}}H}
        \bigl((h_\lambda\otimes h_\delta)
            \otimes h_1\bigr)
        \otimes k_1
        \notag\\
    &\qquad=
    \sum h_\lambda h_1{}_{(1)}
        \otimes h_\delta h_1{}_{(2)}
        \otimes k_1.
    \label{eq:qd-computation-step7-p}
\end{align}
The associator subsequently changes only the parenthesization:
\begin{align}
    \sum
    (h_\lambda h_1{}_{(1)}
        \otimes h_\delta h_1{}_{(2)})
        \otimes k_1
    \longmapsto
    \sum h_\lambda h_1{}_{(1)}
        \otimes
        (h_\delta h_1{}_{(2)}\otimes k_1).
    \label{eq:qd-computation-step7-associator}
\end{align}

\subsubsection{Step 8: the upper counit and the last section}

The last operation is \maindoceqref{eq:Bp-step8}, with the upper counit \maindoceqref{eq:qd-upper-adjunction} and the lower section \maindoceqref{eq:qd-lower-section}.
The input combines the result of Step 7 with the nested map from
Step 6:
\begin{align}
    &\left(
        \sum h_\lambda h_1{}_{(1)}
            \otimes h_\delta h_1{}_{(2)}
            \otimes k_1
    \right)
        \notag\\
    &\qquad\otimes
    \left[
        \begin{aligned}
            a\otimes b\otimes c
            &\longmapsto
            \left[
                x\otimes y
                \longmapsto
                \sum f^{(4)}
                \bigl(ax_{(1)}\otimes
                    f_6(bx_{(2)}\otimes cy)\bigr)
            \right]
        \end{aligned}
    \right].
    \label{eq:qd-computation-step8-input}
\end{align}
Applying $p\otimes p$ along the two selected legs gives
\begin{align}
    &\sum h_\lambda h_1{}_{(1)}
        \otimes
    \left[
        \begin{aligned}
            a\otimes b\otimes c
            &\longmapsto
            \left[
                \begin{aligned}
                    x\otimes y
                    &\longmapsto
                    \sum f^{(4)}
                    \Bigl(
                        \begin{aligned}
                            &h_\delta h_1{}_{(2)}a x_{(1)}\\[-2pt]
                            &\quad\otimes f_6(k_1b x_{(2)}\otimes cy)
                        \end{aligned}
                    \Bigr)
                \end{aligned}
            \right]
        \end{aligned}
    \right].
    \label{eq:qd-computation-step8-p}
\end{align}

For completeness, the upper counit used here is the ordinary
restriction--coinduction counit.  Put
$V\coloneqq\Hom{H}(H\otimes H,H)$, with its right
$H\otimes H$-action.
The relevant component is
\begin{align}
    &(\epsilon^{\Cat{A}}\boxtimes\Id_{\Cat{A}})_V:
    \operatorname{Res}_{\Delta_H\otimes\Id_H}
    \Hom{H\otimes H}
        (H^{\otimes3},V)
    \longrightarrow V,
        \notag\\
    &\hspace{45mm}
    F\longmapsto F(1_H\otimes1_H
        \otimes1_H).
    \label{eq:qd-computation-step8-counit}
\end{align}
In the source, $H^{\otimes3}$ is a right
$H\otimes H$-module through
$\Delta_H\otimes\Id_H$.
The evaluation may also be written as the two successive maps
\begin{align}
    F
    &\longmapsto
    \left[
        t\longmapsto
        F(1_H\otimes1_H
            \otimes t)
    \right]
        \notag\\
    &\longmapsto
    F(1_H\otimes1_H
        \otimes1_H).
    \label{eq:qd-computation-step8-counit-evaluation}
\end{align}
The last arrow is the regular-module evaluation isomorphism \maindoceqref{eq:qd-regular-evaluation}.
Consequently, applying $\epsilon^{\Cat{A}}$ to
\eqref{eq:qd-computation-step8-p} yields
\begin{align}
    \sum h_\lambda h_1{}_{(1)}
    \otimes
    \left[
        x\otimes y
        \longmapsto
        \sum f^{(4)}
        \bigl(
            h_\delta h_1{}_{(2)}x_{(1)}
            \otimes
            f_6(k_1x_{(2)}\otimes y)
        \bigr)
    \right].
    \label{eq:qd-computation-step8-after-counit}
\end{align}

Finally, the section $s$ inserts the seventh copy of the normalized
integral.  The action on the selected leg of $V$ is
$(q\btl h)(x\otimes y)
 \coloneqq q(hx\otimes y)$.
Thus, before expanding the coproduct implicit in $f^{(4)}$, the result is
\begin{align}
    &\sum
    \bigl(
        h_\lambda h_1{}_{(1)}
        \otimes S(\Lambda^7_{(3)})
    \bigr)
        \notag\\
    &\qquad\otimes
    \left[
        x\otimes y
        \longmapsto
        \sum f^{(4)}
        \bigl(
            h_\delta h_1{}_{(2)}\Lambda^7_{(1)}x_{(1)}
            \otimes
            f_6(k_1\Lambda^7_{(2)}x_{(2)}
                \otimes y)
        \bigr)
    \right].
    \label{eq:qd-computation-step8-s}
\end{align}
Expanding $f^{(4)}$ first gives
\begin{align}
    &\sum f^{(4)}
        \bigl(
            h_\delta h_1{}_{(2)}\Lambda^7_{(1)}x_{(1)}
            \otimes
            f_6(k_1\Lambda^7_{(2)}x_{(2)}
                \otimes y)
        \bigr)
        \notag\\
    &\quad=
    \sum \lambda\Biggl(
        \Lambda^1_{(1)}h_\nu
        S\Bigl(
            \{h_\delta h_1{}_{(2)}\Lambda^7_{(1)}
                x_{(1)}\}_{(1)}\Lambda^3_{(1)}
        \Bigr)
        S(\Lambda^2_{(1)})
    \Biggr)
        \notag\\
    &\qquad\cdot
    h^\mu\Biggl(
        f_4\Biggl(
            \begin{aligned}
                &k_3\Lambda^2_{(2)}
                    \{h_\delta h_1{}_{(2)}\Lambda^7_{(1)}
                        x_{(1)}\}_{(2)}
                    \Lambda^3_{(2)}
                \\
                &\quad\otimes
                    h_5 f_6(k_1\Lambda^7_{(2)}x_{(2)}
                        \otimes y)_{(1)}
                    \Lambda^3_{(3)}
            \end{aligned}
        \Biggr)
    \Biggr)
        \notag\\
    &\qquad\cdot
    h^\rho\bigl(S(\Lambda^3_{(4)})\Lambda^5_{(1)}\bigr)
    h^\sigma\Bigl(
        k_5 f_6(k_1\Lambda^7_{(2)}x_{(2)}
            \otimes y)_{(2)}
        \Lambda^5_{(2)}
    \Bigr)
    S(\Lambda^5_{(3)}).
    \label{eq:qd-computation-step8-nested-expansion}
\end{align}
Flattening the nested Sweedler indices gives the fully expanded
function
\begin{align}
    x\otimes y\longmapsto
    &\sum \lambda\Bigl(
        \Lambda^1_{(1)}h_\nu
        S\bigl(
            h_\delta{}_{(1)}h_1{}_{(2)}
                \Lambda^7_{(1)}x_{(1)}\Lambda^3_{(1)}
        \bigr)
        S(\Lambda^2_{(1)})
    \Bigr)
        \notag\\
    &\quad\cdot
    h^\mu\Biggl(
        f_4\Biggl(
            \begin{aligned}
                &k_3\Lambda^2_{(2)}
                    h_\delta{}_{(2)}h_1{}_{(3)}
                    \Lambda^7_{(2)}x_{(2)}\Lambda^3_{(2)}
                \\
                &\quad\otimes
                    h_5 f_6(k_1\Lambda^7_{(3)}x_{(3)}
                        \otimes y)_{(1)}
                    \Lambda^3_{(3)}
            \end{aligned}
        \Biggr)
    \Biggr)
        \notag\\
    &\quad\cdot
    h^\rho\bigl(S(\Lambda^3_{(4)})\Lambda^5_{(1)}\bigr)
    h^\sigma\Bigl(
        k_5 f_6(k_1\Lambda^7_{(3)}x_{(3)}
            \otimes y)_{(2)}
        \Lambda^5_{(2)}
    \Bigr)
    S(\Lambda^5_{(3)}).
    \label{eq:qd-computation-step8-expanded}
\end{align}
In this last display, the correlated odd-site factor in
\eqref{eq:qd-computation-step8-s} is
$h_\lambda h_1{}_{(1)}
 \otimes S(\Lambda^7_{(4)})$.
Both components of $f_6$ therefore have the same argument
$k_1\Lambda^7_{(3)}x_{(3)}\otimes y$.

\subsubsection{Assembling the six output sites}

Write $f^{\lambda\delta}\coloneqq f^{(5)}_{\lambda\delta}$, and let
$g_{\nu\delta}{}^{\mu\rho\sigma}$ be the last function obtained in Step~8,
with its arguments denoted by $e\otimes f$.
The untouched factors, together with the outputs of Steps~1--8, give
\begin{align}
    B_p\bigl(
        &(h_1\otimes k_1)\otimes f_2\otimes(h_3\otimes k_3)
        \otimes f_4\otimes(h_5\otimes k_5)\otimes f_6
    \bigr)\notag\\
    =\sum{}&
        (h_\lambda h_1{}_{(1)}\otimes S(\Lambda^7_{(4)}))
        \otimes f^{\lambda\delta}\notag\\
    &\otimes(h_3\Lambda^4_{(1)}
        \otimes S(\Lambda^1_{(2)})\Lambda^4_{(2)})
        \otimes E_\mu{}^\nu\notag\\
    &\otimes(h_\rho\otimes h_\sigma)
        \otimes g_{\nu\delta}{}^{\mu\rho\sigma}.
    \label{eq:dc-qd-basis-output}
\end{align}
Here the coefficient functions are
\begin{align}
    f^{\lambda\delta}(a\otimes b)
    =\sum{}&h^\lambda(S(\Lambda^6_{(3)}))\notag\\
    &\cdot h^\delta\!\left(
        S(\Lambda^2_{(3)})
        f_2(a\otimes\Lambda^6_{(1)}b_{(1)})_{(2)}
        S(b_{(2)})S(\Lambda^6_{(2)})
    \right)\notag\\
    &\cdot S(\Lambda^4_{(3)})
        f_2(a\otimes\Lambda^6_{(1)}b_{(1)})_{(1)},\\
    E_\mu{}^\nu(c\otimes d)
    &=\sum h^\nu(cS(d_{(1)}))\,h_\mu d_{(2)},\\
    g_{\nu\delta}{}^{\mu\rho\sigma}(e\otimes f)
    \coloneqq\sum{}&\lambda\Bigl(
        \begin{aligned}
            &\Lambda^1_{(1)}h_\nu S(\Lambda^3_{(1)})
                S(e_{(1)})S(\Lambda^7_{(1)})\\[-2pt]
            &\quad\cdot S(h_1{}_{(2)})S(h_\delta{}_{(1)})
                S(\Lambda^2_{(1)})
        \end{aligned}
    \Bigr)\notag\\
    &\cdot h^\mu\Biggl(
        f_4\Biggl(
            \begin{aligned}
                &k_3\Lambda^2_{(2)}h_\delta{}_{(2)}h_1{}_{(3)}
                    \Lambda^7_{(2)}e_{(2)}\\[-2pt]
                &\quad\otimes h_5\,
                    f_6(k_1\Lambda^7_{(3)}e_{(3)}\otimes f)_{(1)}
            \end{aligned}
        \Biggr)\Lambda^3_{(2)}
    \Biggr)\notag\\
    &\cdot h^\rho(S(\Lambda^3_{(3)})\Lambda^5_{(1)})\notag\\
    &\cdot h^\sigma\!\left(
        k_5f_6(k_1\Lambda^7_{(3)}e_{(3)}\otimes f)_{(2)}
        \Lambda^5_{(2)}
    \right)S(\Lambda^5_{(3)}).
    \label{eq:dc-qd-g-coefficient}
\end{align}
The last expression uses the $H$-linearity of $f_4$ to compress its two $\Lambda^3$-legs:
\begin{align}
    &\sum\Lambda^3_{(1)}\otimes
        f_4(A\Lambda^3_{(2)}\otimes B\Lambda^3_{(3)})
        \otimes S(\Lambda^3_{(4)})\notag\\
    &\qquad=\sum\Lambda^3_{(1)}\otimes
        f_4(A\otimes B)\Lambda^3_{(2)}
        \otimes S(\Lambda^3_{(3)}).
    \label{eq:dc-qd-compress-Lambda3}
\end{align}
Thus the multiplication by $\Lambda^3_{(2)}$ is outside $f_4$.
Both occurrences of $f_6$ in \eqref{eq:dc-qd-g-coefficient} have exactly the same input.

\subsubsection{Evaluation and contraction of the dual bases}

We evaluate sites~2, 4, and~6 at $a\otimes b$, $c\otimes d$, and $e\otimes f$, respectively.
The elementary contractions are
\begin{align}
    \sum_\lambda h^\lambda(S(\Lambda^6_{(3)}))
        h_\lambda h_1{}_{(1)}
      &=S(\Lambda^6_{(3)})h_1{}_{(1)},\\
    \sum_\nu h^\nu(cS(d_{(1)}))h_\nu
      &=cS(d_{(1)}),\\
    \sum_\mu h^\mu(z)h_\mu d_{(2)}&=zd_{(2)},\\
    \sum_\rho h^\rho(z)h_\rho&=z,
    &\sum_\sigma h^\sigma(z)h_\sigma&=z.
    \label{eq:dc-qd-basic-contractions}
\end{align}
After these contractions, the three even-site values and the remaining odd-site factors are
\begin{align}
    \sum{}&h^\delta\!\left(
        S(\Lambda^2_{(3)})
        f_2(a\otimes\Lambda^6_{(1)}b_{(1)})_{(2)}
        S(b_{(2)})S(\Lambda^6_{(2)})
    \right)\notag\\
    &\quad\cdot\lambda\Bigl(
        \begin{aligned}
            &\Lambda^1_{(1)}cS(d_{(1)})S(\Lambda^3_{(1)})
                S(e_{(1)})S(\Lambda^7_{(1)})\\[-2pt]
            &\quad\cdot S(h_1{}_{(2)})S(h_\delta{}_{(1)})
                S(\Lambda^2_{(1)})
        \end{aligned}
    \Bigr)\notag\\
    &\quad\cdot
        (S(\Lambda^6_{(3)})h_1{}_{(1)}\otimes S(\Lambda^7_{(4)}))\notag\\
    &\quad\otimes S(\Lambda^4_{(3)})
        f_2(a\otimes\Lambda^6_{(1)}b_{(1)})_{(1)}\notag\\
    &\quad\otimes(h_3\Lambda^4_{(1)}
        \otimes S(\Lambda^1_{(2)})\Lambda^4_{(2)})\notag\\
    &\quad\otimes f_4\Biggl(
        \begin{aligned}
            &k_3\Lambda^2_{(2)}h_\delta{}_{(2)}h_1{}_{(3)}
                \Lambda^7_{(2)}e_{(2)}\\[-2pt]
            &\quad\otimes h_5\,
                f_6(k_1\Lambda^7_{(3)}e_{(3)}\otimes f)_{(1)}
        \end{aligned}
    \Biggr)\Lambda^3_{(2)}d_{(2)}\notag\\
    &\quad\otimes\Bigl(
        S(\Lambda^3_{(3)})\Lambda^5_{(1)}\otimes
        k_5f_6(k_1\Lambda^7_{(3)}e_{(3)}\otimes f)_{(2)}
        \Lambda^5_{(2)}
    \Bigr)\notag\\
    &\quad\otimes S(\Lambda^5_{(3)}).
    \label{eq:dc-qd-before-delta-contraction}
\end{align}
This is still one joint Sweedler sum.

For the remaining $\delta$-contraction, put temporarily
\begin{align}
    P\coloneqq S(\Lambda^2_{(3)})
        f_2(a\otimes\Lambda^6_{(1)}b_{(1)})_{(2)}
        S(b_{(2)})S(\Lambda^6_{(2)}).
\end{align}
The dual-basis identity gives
\begin{align}
    \sum_\delta h^\delta(P)
        h_\delta{}_{(1)}\otimes h_\delta{}_{(2)}
    =\Delta(P).
    \label{eq:dc-qd-delta-contraction}
\end{align}
Thus $P$ is substituted into both coproduct legs of $h_\delta$, and the site~6 output remains $S(\Lambda^5_{(3)})$.
Applying \eqref{eq:dc-qd-coproduct-rules} and renumbering all correlated legs gives
\begin{align}
    \Delta(P)=\sum{}&
    \Bigl[
        S(\Lambda^2_{(4)})
        f_2(a\otimes\Lambda^6_{(1)}b_{(1)})_{(2)}
        S(b_{(3)})S(\Lambda^6_{(3)})
    \Bigr]\notag\\
    &\otimes\Bigl[
        S(\Lambda^2_{(3)})
        f_2(a\otimes\Lambda^6_{(1)}b_{(1)})_{(3)}
        S(b_{(2)})S(\Lambda^6_{(2)})
    \Bigr].
    \label{eq:dc-qd-expanded-P}
\end{align}
At site~1, the extra coproduct leg changes the first factor to $S(\Lambda^6_{(4)})h_1{}_{(1)}$.
Since $S^2=\Id_H$, the first leg contributes
\begin{align}
    S(P_{(1)})=\sum
        \Lambda^6_{(3)}b_{(3)}
        S\!\left(f_2(a\otimes\Lambda^6_{(1)}b_{(1)})_{(2)}\right)
        \Lambda^2_{(4)}.
\end{align}
Consequently, the scalar factor and the site~4 output in
\eqref{eq:dc-qd-before-delta-contraction} become, respectively,
\begin{align}
    \lambda\Biggl(
        \begin{aligned}
            &\Lambda^1_{(1)}cS(d_{(1)})S(\Lambda^3_{(1)})
                S(e_{(1)})S(\Lambda^7_{(1)})S(h_1{}_{(2)})\\[-2pt]
            &\quad\cdot\Lambda^6_{(3)}b_{(3)}
                S\!\left(f_2(a\otimes\Lambda^6_{(1)}b_{(1)})_{(2)}\right)
                \Lambda^2_{(4)}S(\Lambda^2_{(1)})
        \end{aligned}
    \Biggr)
\end{align}
and
\begin{align}
    f_4\Biggl(
        \begin{aligned}
            &k_3\Lambda^2_{(2)}S(\Lambda^2_{(3)})
                f_2(a\otimes\Lambda^6_{(1)}b_{(1)})_{(3)}\\[-2pt]
            &\qquad\cdot S(b_{(2)})S(\Lambda^6_{(2)})
                h_1{}_{(3)}\Lambda^7_{(2)}e_{(2)}\\[-2pt]
            &\quad\otimes h_5\,
                f_6(k_1\Lambda^7_{(3)}e_{(3)}\otimes f)_{(1)}
        \end{aligned}
    \Biggr)\Lambda^3_{(2)}d_{(2)}.
\end{align}
All other factors are as in \eqref{eq:dc-qd-before-delta-contraction}, with the stated renumbering at site~1.

The copy $\Lambda^2$ can now be eliminated jointly from these two factors.
Indeed, the antipode identities give
\begin{align}
    &\sum\Lambda^2_{(1)}\otimes
        \Lambda^2_{(2)}S(\Lambda^2_{(3)})\otimes\Lambda^2_{(4)}
      =\sum\Lambda^2_{(1)}\otimes1_H\otimes\Lambda^2_{(2)},\\
    &\sum\Lambda^2_{(4)}S(\Lambda^2_{(1)})
        \otimes\Lambda^2_{(2)}S(\Lambda^2_{(3)})\notag\\
    &\qquad=\sum\Lambda^2_{(2)}S(\Lambda^2_{(1)})\otimes1_H
      =\varepsilon(\Lambda^2)1_H\otimes1_H
      =1_H\otimes1_H.
    \label{eq:dc-qd-Lambda2-cancellation}
\end{align}
The reverse-order antipode identity used here follows from $S^{-1}=S$.

\begin{samepage}
We therefore obtain the full evaluated output
\begin{align}
    &\Bigl[B_p\bigl(
        (h_1\otimes k_1)\otimes f_2\otimes(h_3\otimes k_3)
        \otimes f_4\otimes(h_5\otimes k_5)\otimes f_6
    \bigr)\Bigr]\notag\\
    &\hspace{20mm}(a\otimes b;\,c\otimes d;\,e\otimes f)\notag\\
    &=\sum\lambda\Biggl(
        \begin{aligned}
            &\Lambda^1_{(1)}cS(d_{(1)})S(\Lambda^3_{(1)})
                S(e_{(1)})S(\Lambda^7_{(1)})S(h_1{}_{(2)})\\[-2pt]
            &\quad\cdot\Lambda^6_{(3)}b_{(3)}
                S\!\left(f_2(a\otimes\Lambda^6_{(1)}b_{(1)})_{(2)}\right)
        \end{aligned}
    \Biggr)\notag\\
    &\quad\cdot
        \underbrace{(S(\Lambda^6_{(4)})h_1{}_{(1)}
            \otimes S(\Lambda^7_{(4)}))}_{\text{site 1}}\notag\\
    &\quad\otimes
        \underbrace{S(\Lambda^4_{(3)})
            f_2(a\otimes\Lambda^6_{(1)}b_{(1)})_{(1)}}_{\text{site 2}}\notag\\
    &\quad\otimes
        \underbrace{(h_3\Lambda^4_{(1)}
            \otimes S(\Lambda^1_{(2)})\Lambda^4_{(2)})}_{\text{site 3}}\notag\\
    &\quad\otimes
        \underbrace{f_4\Biggl(
            \begin{aligned}
                &k_3 f_2(a\otimes\Lambda^6_{(1)}b_{(1)})_{(3)}
                    S(b_{(2)})S(\Lambda^6_{(2)})\\[-2pt]
                &\qquad\cdot h_1{}_{(3)}\Lambda^7_{(2)}e_{(2)}\\[-2pt]
                &\quad\otimes h_5\,
                    f_6(k_1\Lambda^7_{(3)}e_{(3)}\otimes f)_{(1)}
            \end{aligned}
        \Biggr)\Lambda^3_{(2)}d_{(2)}}_{\text{site 4}}\notag\\
    &\quad\otimes
        \underbrace{\Bigl(S(\Lambda^3_{(3)})\Lambda^5_{(1)}
            \otimes k_5f_6(k_1\Lambda^7_{(3)}e_{(3)}\otimes f)_{(2)}
            \Lambda^5_{(2)}\Bigr)}_{\text{site 5}}\notag\\
    &\quad\otimes\underbrace{S(\Lambda^5_{(3)})}_{\text{site 6}}.
    \label{eq:dc-qd-final-output}
\end{align}
\end{samepage}
The copies $\Lambda^1,\Lambda^3,\Lambda^4,\Lambda^5,\Lambda^6,\Lambda^7$ remain independent, and no additional normalization factor appears.
This is precisely the evaluated plaquette formula \maindoceqref{eq:qd-plaquette-evaluated} in the main text.
\endgroup

\end{document}

\bibliographystyle{myjalpha}
\bibliography{summaries/TQFTrefs}

\end{document}